\documentclass[a4paper,11pt]{article}
\usepackage{jheppub}
\usepackage{array}
\usepackage{longtable}
\makeatletter
\newcommand{\nobreakhline}{\noalign{\penalty\@M}\multispan\LT@cols\unskip\leaders\hrule\@height\arrayrulewidth\hfill\cr\noalign{\penalty\@M}}
\makeatother
\usepackage{tikz}
\usepackage[vcentermath]{youngtab}
\usetikzlibrary{decorations.pathreplacing}
\definecolor{nodeA}{RGB}{226,110,90}
\definecolor{nodeB}{RGB}{90,140,215}
\definecolor{nodeC}{RGB}{110,180,110}

\tikzset{iso/.style={x={(-0.46cm,-0.27cm)},y={(0.46cm,-0.27cm)},z={(0cm,0.54cm)},line join=round}}

\newcommand\Tr{\mathrm{Tr}}
\newcommand{\cI}{\mathcal{I}}
\newcommand{\PE}{\mathrm{PE}}
\newcommand{\fq}{\mathfrak{q}}
\newcommand{\II}{\mathbb{II}}
\hypersetup{pdftitle={The 6d (1,0) indices of M5-branes},pdfauthor={Tadashi Okazaki}}

\title{The 6d $(1,0)$ indices of M5-branes}
\abstract{
We propose formulas for the superconformal indices of the 6d $(1,0)$ theories on $m$ M5-branes probing ALE singularities or lying on the M9-brane.
These formulas generalize those for the 6d $(2,0)$ theory, which were motivated by the giant graviton expansions of the indices of M2-branes.
They come from the same reductions of M-theory to D4-branes.
One formula is the Higgsed Nekrasov partition function of 5d gauge theories for $\mathbb{C}^2/\mathbb{Z}_k$, for the M9-brane and for intersections of the two.
The other formula is the 5d Coulomb branch integral.
This integral also applies to the singularities of types $D$ and $E$ and to the orbifolds of $\mathbb{C}^2\times\mathbb{R}$ with a reflection of $\mathbb{R}$.
We also test the giant graviton expansions of the indices and propose the indices of the theories on the wrapped M2-branes.
For $\mathbb{C}^2/\mathbb{Z}_k$ they are the indices of the ADHM and ABJM theories on $S^1\times S^2/\mathbb{Z}_k$.
For the M9-brane, i.e.~the E-string theory of rank $m$, they are the half-indices of these theories with boundary conditions at the M9-brane.
In all our evaluations the half-index of $N$ M2-branes is a sum of characters of the $E_8$ current algebra at level $N$.
}

\author{Tadashi Okazaki}

\emailAdd{tokazaki@seu.edu.cn}
\affiliation{
School of Physics and Shing-Tung Yau Center, Southeast University,\\
Yifu Architecture Building, No.2 Sipailou, Xuanwu district, Nanjing, Jiangsu, 210096, China}
\allowdisplaybreaks[1]
\begin{document}
\maketitle

\section{Introduction and summary}
\label{sec_intro}
The 6d $(1,0)$ superconformal field theories (SCFTs) on $m$ M5-branes probing the singularity $\mathbb{C}^2/\mathbb{Z}_k$ \cite{Blum:1997mm,Brunner:1997gk,Hanany:1997gh} form a basic class of 6d SCFTs with eight supercharges.
They are the conformal matter of type $(A_{k-1},A_{k-1})$ \cite{DelZotto:2014hpa}.
On the tensor branch, i.e.~at nonzero vacuum expectation values of the scalars of the tensor multiplets, they are described by the 6d linear quiver gauge theory with $m-1$ gauge nodes $SU(k)$.
In M-theory the singularity extends along seven dimensions.
The M5-branes divide this singular locus into two halves.
The 7d vector multiplets of $SU(k)$ \cite{Witten:1995ex} on the two halves give the flavor symmetry $SU(k)\times SU(k)$ \cite{DelZotto:2014hpa}.
The superconformal index \cite{Bhattacharya:2008zy} is the partition function on $S^1\times S^5$.
It depends on the fugacities of the rotations of $S^5$ and of $\mathbb{C}^2$ and on those of the flavor symmetry.
For $m=1$ the theory is free.
In this case the index agrees with the partition functions of the 5d circular quiver gauge theories \cite{Benvenuti:2016dcs}.

The theories are holographically dual to M-theory on $AdS_7\times S^4/\mathbb{Z}_k$ \cite{Ferrara:1998vf,Ahn:1998pb}.
The four-sphere $S^4$ surrounds the M5-branes, and its two poles are the fixed points of $\mathbb{Z}_k$.
Each half of the singular locus becomes $AdS_7$ at one of these two fixed points.
The finite $m$ corrections to the index of the supergravity come from the M2-branes wrapped on the two-cycles which connect the two fixed points.
These M2-branes are in the bifundamental representation of $SU(k)\times SU(k)$.
Each of them contributes to the index with a weight, i.e.~a monomial of the fugacities.
This weight contains the $m$-th power of the fugacity of the rotation of a plane of $\mathbb{C}^2$ \cite{Fujiwara:2021xgu}.
For $m\ge2$ the index was computed in \cite{Fujiwara:2021xgu} below the order of the M2-branes wrapped twice.

The binary dihedral and polyhedral subgroups $\widehat{D}_{k-2}$ and $\widehat{E}_k$ of $SU(2)$ give the singularities of types $D_k$ and $E_k$.
The M5-branes probing them give the conformal matter of types $(D_k,D_k)$ and $(E_k,E_k)$ \cite{DelZotto:2014hpa}.
Their flavor symmetries contain $SO(2k)\times SO(2k)$ and $E_k\times E_k$.
We denote by $\Gamma$ one of the groups $\mathbb{Z}_k$, $\widehat{D}_{k-2}$ and $\widehat{E}_k$.
The singularities $\mathbb{C}^2/\Gamma$ are the asymptotically locally Euclidean (ALE) singularities.
The M9-brane is a boundary of M-theory on an interval.
It carries the $E_8$ gauge field \cite{Horava:1995qa,Horava:1996ma}.
When $m$ M5-branes lie on the M9-brane, they give the E-string theory of rank $m$ \cite{Ganor:1996mu,Seiberg:1996vs}.
Its holographic dual is M-theory on $AdS_7\times S^4/\mathbb{Z}_2$ \cite{Berkooz:1998bx}.
Here $\mathbb{Z}_2$ acts on $S^4$ as a reflection.
Hence $S^4/\mathbb{Z}_2$ is a hemisphere, and the M9-brane lies at its boundary $S^3$.
The M5-branes can also lie on the intersection of the M9-brane and $\mathbb{C}^2/\mathbb{Z}_k$ \cite{DelZotto:2014hpa,Mekareeya:2017jgc}.
Consider the space $\mathbb{C}^2\times\mathbb{R}$, where $\mathbb{R}$ is the direction of the singular locus transverse to the M5-branes.
The M9-brane is the fixed locus of the reflection of $\mathbb{R}$.
More generally the M5-branes can lie at the fixed point of an orbifold of $\mathbb{C}^2\times\mathbb{R}$ by a finite group with a reflection of $\mathbb{R}$.
For example, the orbifold $\mathbb{R}^5/\mathbb{Z}_2$ \cite{Dasgupta:1995zm,Witten:1995em} by the reflection of all the directions gives the 6d $(2,0)$ theories of type $D$ \cite{Aharony:1998rm}.

For the 6d $(2,0)$ theory, i.e.~for $k=1$, we proposed three formulas for the index in \cite{Okazaki:2026gwj}.
They were motivated by the expansions of the indices of M2-branes in terms of the M5-branes wrapped on five-spheres in the gravity dual of the M2-branes \cite{Arai:2020uwd,Gaiotto:2021xce,Hayashi:2024aaf}.
Such an expansion in terms of wrapped branes is called a giant graviton expansion \cite{Arai:2019xmp,Imamura:2021ytr,Gaiotto:2021xce,Murthy:2022ien}.
The coefficients of these expansions are the indices of the 6d $(2,0)$ theories on the wrapped M5-branes.
The gauge theories which describe the M2-branes correspond to reductions of M-theory along circles.
Under these reductions the wrapped M5-branes become D4-branes.
There are three such circles, which rotate the five-sphere in different ways.
The three formulas come from the 5d theory on the D4-branes for these three circles.
In this paper we propose that the reductions along such circles also give the indices of more general 6d $(1,0)$ theories, i.e.~of those on the M5-branes at the singularities above.
Under these reductions the M5-branes at the singularities also become D4-branes.
The 5d gauge theories on these D4-branes then give the indices.

For $k=1$ the 5d theory on the D4-branes is the 5d $\mathcal{N}=1^*$ $U(m)$ gauge theory, i.e.~the 5d $\mathcal{N}=1$ $U(m)$ gauge theory with a massive hypermultiplet in the adjoint representation.
The instantons of the 5d theory carry the momentum along the circle \cite{Douglas:2010iu,Lambert:2010iw,Kim:2011mv}.
The first formula is the Nekrasov partition function of this theory \cite{Nekrasov:2002qd,Nekrasov:2003rj,Kim:2011mv} times a perturbative factor.
The Coulomb branch parameters are specialized along the principal embedding of $\mathfrak{su}(2)$.
We called this formula the \textit{Higgsed Nekrasov partition function}.
This formula is a half-index, i.e.~the index of the 5d theory on $S^1\times B^4$ with a boundary condition, where $B^4$ is the four-dimensional ball.
At the boundary the $m$ D4-branes end on a single D6-brane.
The three scalar fields for the positions of the D4-branes along the D6-brane have a pole there, whose residues are given by the principal embedding of $\mathfrak{su}(2)$.
This is the Nahm pole boundary condition \cite{Gaiotto:2008sa,Witten:2011zz}.
The same formula was proposed independently in \cite{Bullimore:2026itn,Bullimore:2026mub}.
A giant graviton expansion of this formula in terms of the M2-branes wrapped in the gravity dual of the M5-branes was also conjectured in \cite{Bullimore:2026itn}.
For the second formula the D4-branes wrap a four-sphere \cite{Kim:2012gu}.
This formula is an integral over the holonomies of the 5d gauge group.
Its integrand contains the instanton partition functions at the two poles of the four-sphere and the contribution of 2d chiral fermions.
We called this formula the \textit{5d Coulomb branch integral}.
Here the D4-branes cross a D6-brane instead of ending on it.
The 2d chiral fermions come from the strings between the D4-branes and the D6-brane at their two-dimensional intersection.
They cancel the gauge anomaly at this intersection.
These two formulas are the 5d counterparts of the Nahm pole half-index and of the half-index of the D5-brane domain wall of the 4d $\mathcal{N}=4$ super Yang-Mills theory \cite{Gaiotto:2019jvo}.
The third formula is a sum over the fluxes on $\mathbb{CP}^2$, which we do not consider in this paper.

We extend the Higgsed Nekrasov partition function to the M5-branes probing $\mathbb{C}^2/\mathbb{Z}_k$, to those on the M9-brane and to those on intersections of the M9-brane and $\mathbb{C}^2/\mathbb{Z}_k$ (section \ref{sec_A}).
We extend the 5d Coulomb branch integral to the M5-branes probing $\mathbb{C}^2/\mathbb{Z}_k$, $\mathbb{C}^2/\widehat{D}_{k-2}$ and $\mathbb{C}^2/\widehat{E}_k$, to those on the M9-brane and to those at the fixed points of the other orbifolds of $\mathbb{C}^2\times\mathbb{R}$ with a reflection of $\mathbb{R}$ (section \ref{sec_B}).
We also test the giant graviton expansions of the indices and propose the indices of the theories on the wrapped M2-branes (section \ref{sec_M2}).
Conversely the indices of the M2-branes have expansions in terms of the M5-brane giant gravitons (section \ref{sec_M5}).
For $\mathbb{C}^2/\mathbb{Z}_k$ the Higgsed Nekrasov partition function and its expansion in terms of the wrapped M2-branes were proposed independently in \cite{Choi:2026ueu}.
To our knowledge the Higgsed Nekrasov partition functions for the M9-brane and for its intersections with $\mathbb{C}^2/\mathbb{Z}_k$ are new.
The same holds for the 5d Coulomb branch integrals of the 6d $(1,0)$ theories.

We test the formulas against the known indices, the index of the supergravity and the Hilbert series of the Higgs branches.
The ranks and the orders of our evaluations are listed in Appendix \ref{app_tests}.
The statements below on the expansions of the indices, such as their symmetries, their limits and their agreements, hold in all these evaluations unless we give a derivation.
Table \ref{tab_summary} lists the 5d gauge theories which we use for the M5-branes at each singularity.
It also lists the two-dimensional spaces in the gravity dual backgrounds of these M5-branes on which the M2-branes are wrapped.
\begin{table}[htbp]
\centering
\renewcommand{\arraystretch}{1.35}
\footnotesize
\setlength{\tabcolsep}{4pt}
\begin{tabular}{l|l|l|l}
singularity & Higgsed Nekrasov & 5d Coulomb branch & space wrapped \\[-3pt]
 & partition function & integral & by M2-branes \\ \hline
$\mathbb{C}^2/\mathbb{Z}_k$ & circular quiver (\ref{sec_A_ALE}) & circular quiver (\ref{sec_B_Zk}) & $S^2/\mathbb{Z}_k$ (\ref{sec_M2_index}) \\
$\mathbb{C}^2/\widehat{D}_{k-2}$, $\mathbb{C}^2/\widehat{E}_k$ & & affine quivers (\ref{sec_B_D}, \ref{sec_B_E}) & $S^2/\Gamma_0$ (\ref{sec_M2_DE}) \\
M9-brane & $USp(2m)$ (\ref{sec_A_M9brane}) & $USp(2m)$ (\ref{sec_B_M9}) & $HS^2$ (\ref{sec_M2_M9}) \\
M9-brane and $\mathbb{C}^2/\mathbb{Z}_k$ & linear quivers (\ref{sec_A_M9Zk}) & linear quivers (\ref{sec_B_M9Z2}, \ref{sec_B_refl_M9}) & $HS^2/\mathbb{Z}_k$ (\ref{sec_M2_M9_Zk}) \\
M9-brane and $\mathbb{C}^2/\widehat{D}_{k-2}$, $\mathbb{C}^2/\widehat{E}_k$ & & orthosymplectic quivers (\ref{sec_B_refl_M9}) & \\
other orbifolds with a reflection & & orthosymplectic quivers (\ref{sec_B_refl_fix}) & $S^2/\mathbb{Z}_{2k}$ (\ref{sec_M2_refl})
\end{tabular}
\caption{The 5d gauge theories of the two formulas for the M5-branes at each singularity.
The last column lists the two-dimensional spaces in the gravity dual backgrounds of these M5-branes on which the M2-branes are wrapped.
Here $HS^2$ is a hemisphere of $S^2$, and $\Gamma_0$ is a subgroup of the orbifold group.
The space $S^2/\mathbb{Z}_{2k}$ in the last line is the quotient by a rotation combined with a reflection.
We give these spaces for the cases which we study.
The numbers in the parentheses are those of the sections.}
\label{tab_summary}
\end{table}

\paragraph{\texorpdfstring{Higgsed Nekrasov partition function for \boldmath$\mathbb{C}^2/\mathbb{Z}_k$}{Higgsed Nekrasov partition function for C2/Zk}}
Along the circles of the two formulas the theory on $m$ M5-branes probing $\mathbb{C}^2/\mathbb{Z}_k$ reduces to that on $m$ D4-branes probing $\mathbb{C}^2/\mathbb{Z}_k$.
This 5d theory is the circular quiver gauge theory with the gauge group $U(m)^k$, i.e.~the $\mathbb{Z}_k$ projection of the 5d $\mathcal{N}=1^*$ $U(km)$ gauge theory \cite{Douglas:1996sw}.
The circle for the Higgsed Nekrasov partition function also rotates a plane of $\mathbb{C}^2$.
Among the groups $\Gamma$ only $\mathbb{Z}_k$ commutes with this rotation (section \ref{sec_A_red_Zk}).
In the Higgsed Nekrasov partition function the Nahm pole is a hook-shaped embedding of $\mathfrak{su}(2)$ into $\mathfrak{u}(km)$.
This embedding consists of one large block and $k-1$ blocks of dimension one.
We propose this embedding from the configuration of the D4-branes and the D6-brane in a similar manner as for the Nahm pole of the 4d $\mathcal{N}=4$ super Yang-Mills theory in \cite{Gaiotto:2019jvo} (section \ref{sec_hook}).
There a vacuum expectation value at the boundary leads from the Dirichlet boundary condition to the Nahm pole.
This vacuum expectation value is neutral under the symmetries whose fugacities remain in the half-index.
Here these symmetries include the flavor symmetry.
The hook-shaped embedding is the largest Nahm pole with this property.
The index of the 6d $(2,0)$ theory on $km$ M5-branes with the codimension two defect of this embedding is a Higgsed Nekrasov partition function \cite{Okazaki:2026gwj}.
We propose that the index for $\mathbb{C}^2/\mathbb{Z}_k$ is the $\mathbb{Z}_k$ projection of this partition function times two additional factors (section \ref{sec_A_Zk}).
The first factor removes a contribution which we interpret as that of the 7d vector multiplets on the singular locus.
The second factor is the index of $k(k-1)/2$ chiral multiplets with 4d $\mathcal{N}=1$ supersymmetry on the boundary of $S^1\times B^4$.
These 4d chiral multiplets have the form of the boundary multiplets which flip the boundary conditions of the 5d bifundamental hypermultiplets.

For $2\le m\le5$ the formula agrees with the index of \cite{Fujiwara:2021xgu}.
That index is a prediction of the gravity dual.
The formula gives in addition the contributions of the M2-branes wrapped twice.
For $m=2$ these contributions agree with the expansions of \cite{Kim:2026tej} (Appendix \ref{app_tests}).
The expansions of the formula have the symmetries of the 6d theory, including the enhanced flavor symmetries for $m=2$.
The poles of the formula describe the Higgsing by the vacuum expectation values of the scalars of the 5d bifundamental hypermultiplets \cite{Gaiotto:2012xa}.
At these poles the 6d theory flows to the theory for $\mathbb{C}^2/\mathbb{Z}_{k-1}$ \cite{Razamat:2019mdt} or to the 6d $(2,0)$ theory, also with codimension two defects (sections \ref{sec_A_Higgs} and \ref{sec_A_defect}).
Other poles give the indices of the theories whose type IIA description contains D6-branes ending on D8-branes (section \ref{sec_A_moment}).
We also propose a formula for the index of the 6d $(1,0)$ theory with a codimension two defect (section \ref{sec_A_defect10}).

\paragraph{\texorpdfstring{5d Coulomb branch integral for \boldmath$\mathbb{C}^2/\Gamma$}{5d Coulomb branch integral for C2/Gamma}}
We propose that the index for $\mathbb{C}^2/\Gamma$ is the 5d Coulomb branch integral of the circular quiver and of the affine $D_k$ and $E_k$ quiver gauge theories (section \ref{sec_B_ALE}).
The circle for this integral rotates only $S^5$.
This rotation commutes with all the orbifold groups.
The 2d chiral fermions couple to a single gauge group of the quiver, which is determined by the cancellation of the gauge anomaly.
For $\mathbb{C}^2/\mathbb{Z}_k$ with $m\le3$ the expansions of the two formulas agree.
In the large $m$ limit we expect that the index becomes that of the supergravity.
The expansions of the Higgsed Nekrasov partition function have this limit.
For the 5d Coulomb branch integral this limit follows for all these singularities from the perturbative part of the 5d theory and from the bound states of the D0-branes, i.e.~of the instantons (section \ref{sec_B_largem}).
For $m=1$ the 5d Coulomb branch integral shows the enhancement of the flavor symmetry to $E_8$ for the conformal matter of type $(D_4,D_4)$, i.e.~the E-string theory of rank one.
It also shows the enhancements to $SO(20)$, $SO(24)$ and $SO(28)$ for the types $(D_5,D_5)$, $(D_6,D_6)$ and $(D_7,D_7)$.
For the singularity of type $E_8$ our evaluations reach only the orders of the currents of the flavor symmetry and of the free tensor multiplet.
For most of the singularities of types $D$ and $E$ the evaluations use an extrapolation in the instanton numbers of the nodes of the quiver, which we test in Appendix \ref{app_tests_M5_DE}.
In the Higgs branch specialization of the fugacities (section \ref{sec_limits}) the formulas give the Hilbert series of the Higgs branches at the lowest orders for $\mathbb{Z}_2$, $\mathbb{Z}_3$ and $\mathbb{Z}_4$ with $m=2$ and for $D_4$, $D_5$, $D_6$, $D_7$ and $E_6$ with $m=1$ (section \ref{sec_B_Higgs}).

\paragraph{Formulas for the M9-brane}
For the M9-brane both formulas use the 5d $USp(2m)$ gauge theory with an antisymmetric hypermultiplet and eight fundamental flavors on the D4-branes on an O8-plane.
The Wilson line of $E_8$ along the circle couples one of the flavors to the momentum along the circle \cite{Kim:2014dza} (sections \ref{sec_A_M9} and \ref{sec_B_M9_red}).
This flavor has one unit of flux on the two-sphere which surrounds the D6-brane.
In the 5d Coulomb branch integral this flux cancels the gauge anomaly without 2d chiral fermions.
With up to eight instantons the Higgsed Nekrasov partition function gives the index through the second order in the fugacity of this momentum and to all orders in the other fugacities.
Here we assume that the terms of more instantons do not contribute at these orders.
We verify this for nine instantons.
The letters of the index, i.e.~the contributions of the single-particle states, are covariant under $E_8$.
They include the generators and the lowest relations of the Higgs branch, i.e.~of the moduli space of $m$ $E_8$ instantons \cite{Ganor:1996mu,Seiberg:1996vs,Cremonesi:2014xha}.
The E-strings are the M2-branes stretched between the M9-brane and an M5-brane.
For $m=1$ the relation of \cite{Kim:2014dza} between the partition function of the 5d theory and the elliptic genera turns the Higgsed Nekrasov partition function into a single sum of their elliptic genera (section \ref{sec_B_D}).
For $m\le3$ the 5d Coulomb branch integral gives the same letters (section \ref{sec_B_M9}).

For the intersections of the M9-brane and $\mathbb{C}^2/\mathbb{Z}_k$ the 5d theories are linear quiver gauge theories, i.e.~the $\mathbb{Z}_k$ projections of 5d $USp$ gauge theories.
The theories for these intersections depend on the holonomy of the $E_8$ gauge field at the infinity of $\mathbb{C}^2/\mathbb{Z}_k$.
We propose the Higgsed Nekrasov partition function for four holonomies for each even $k\ge4$, for three for each odd $k\ge3$ and for two for $k=2$ (section \ref{sec_A_M9Zk}).
For these holonomies a wrapped M2-brane has no states of negative momentum along the circle.
On the tensor branch the first of the $m$ tensor multiplets has the gauge algebra $\mathfrak{usp}(k')$ or $\mathfrak{su}(k)$, where $k'\ge0$ is an even integer with $k-4\le k'\le k$.
The other tensor multiplets have the gauge algebra $\mathfrak{su}(k)$.
For $m=1$ and $m=2$ the first terms of the indices from this formula show the enhanced flavor symmetries of the theories.
For example, for $m=2$ and $k'=0$ the flavor symmetries are $E_7\times SO(7)$, $E_6\times SU(6)$ and $SO(10)\times SU(8)$ for $k=2,3,4$.
We also propose the 5d Coulomb branch integral for the intersections, i.e.~the $\mathbb{Z}_k$ projections of that for the M9-brane (sections \ref{sec_B_M9Z2} and \ref{sec_B_refl_M9}).
The two formulas give the same letters in all the common evaluations.

\paragraph{Orbifolds with a reflection}
We extend the 5d Coulomb branch integral to the M5-branes at the fixed points of all the orbifolds of $\mathbb{C}^2\times\mathbb{R}$ by finite groups with a reflection of $\mathbb{R}$ which preserve the 6d $(1,0)$ supersymmetry (section \ref{sec_B_refl}).
Here we denote by $\Gamma$ the subgroup whose elements act trivially on $\mathbb{R}$.
When the reflection alone is an element of the group, the M5-branes lie on the intersection of the M9-brane and $\mathbb{C}^2/\Gamma$.
For these intersections we consider the holonomies of the $E_8$ gauge field which leave one of the eight flavors invariant (section \ref{sec_M5_index}).
In the other cases the elements which reflect $\mathbb{R}$ fix only the origin, and the M5-branes lie at this point.
These cases generalize $\mathbb{R}^5/\mathbb{Z}_2$ to 6d $(1,0)$ theories whose flavor symmetries contain $SU(k)$, $SO(2k)$ or $E_6$.
We propose the 6d theories on the tensor branch and find a relation between their anomaly polynomials and those for $\mathbb{C}^2/\Gamma$ (section \ref{sec_M5_index}).
The 5d theories on the D4-branes are quiver gauge theories with orthogonal, symplectic and unitary gauge groups.
The contribution of the D0-branes which are not bound to the D4-branes is fixed by the requirement that the index becomes that of the supergravity in the large $m$ limit.
At finite $m$ the formula shows the expected enhancements of the flavor symmetry.
For example, for $m=k+1$ the group $\mathbb{Z}_{2k}$ with $\Gamma=\mathbb{Z}_k$ gives a theory with the gauge algebras $\mathfrak{su}(2),\mathfrak{su}(3),\cdots,\mathfrak{su}(k)$ and two tensor multiplets without gauge algebras on the tensor branch.
For $k=2,3,4$ the formula shows the enhancement of its flavor symmetry $SU(k)\times U(1)$ to $SU(k+1)$.
For $k\ge4$ this theory is not in the classification of the 6d SCFTs from F-theory \cite{Heckman:2015bfa,Morrison:2016djb,Baume:2023onr}.
Hence its existence as a 6d SCFT is a conjecture.
Its anomaly polynomial satisfies the same relation as those of the theories in this classification.

\paragraph{M2-brane giant graviton expansion}
For $\mathbb{C}^2/\mathbb{Z}_k$ the M2-branes wrap a two-cycle which connects the two fixed points of $S^4/\mathbb{Z}_k$.
The Higgsed Nekrasov partition function gives the giant graviton expansion in terms of any number of these M2-branes.
We propose that the coefficients of this expansion are the indices of these M2-branes on $S^1\times S^2/\mathbb{Z}_k$.
The $U(N)$ ADHM theory with one flavor is the 3d $\mathcal{N}=4$ $U(N)$ gauge theory with an adjoint hypermultiplet and a fundamental hypermultiplet.
This theory and the $U(N)_1\times U(N)_{-1}$ ABJM theory \cite{Aharony:2008ug} describe $N$ M2-branes in flat space \cite{Kapustin:2010xq,Bashkirov:2010kz}.
The formula for the index of the ADHM theory on $S^1\times S^2/\mathbb{Z}_k$ follows from supersymmetric localization and was obtained independently in \cite{Choi:2026ueu} (section \ref{sec_M2_ADHM}).
We also propose a formula from the ABJM theory (section \ref{sec_M2_ABJM}).
The two formulas give the same indices.
These indices are the coefficients of the giant graviton expansion of the Higgsed Nekrasov partition function.
This agreement supports both the giant graviton expansion and the indices of the wrapped M2-branes.
We propose that this partition function gives the grand canonical index of these M2-branes, i.e.~the generating function of their indices (section \ref{sec_M2_GC}).

For the singularities of types $D$ and $E$ the M2-branes wrap the quotients $S^2/\Gamma_0$ of two-spheres in $S^4$, where $\Gamma_0$ is the subgroup of $\Gamma$ which preserves the two-sphere.
The M2-branes of the lowest weights wrap the three two-cycles for which $\Gamma_0$ is larger than the center of $\Gamma$ (section \ref{sec_M2_DE}).
We propose the indices of these M2-branes on $S^1\times S^2/\Gamma_0$ as the leading terms of the giant graviton expansions.
Together with the index of the supergravity they reproduce the lowest orders of the 5d Coulomb branch integral for $D_4$ with $m\le3$, for $D_5$ and $D_6$ with $m=1,2$ and for $D_7$ and $E_6$ with $m=1$.
For $m=1$ the Hilbert series of the Higgs branch contains the terms with the weights and the representations of these M2-branes for all the singularities of types $D$ and $E$, including $E_7$ and $E_8$ (section \ref{sec_M2_Higgs}).

For the M9-brane the wrapped M2-branes end on the M9-brane (section \ref{sec_M2_M9}).
We propose that the index of $N$ such M2-branes is the half-index of the ABJM theory, i.e.~the index on $S^1$ times a hemisphere with a chiral boundary condition at the M9-brane.
The boundary condition is that of \cite{Lambert:2015ita}.
The reflection which fixes the M9-brane exchanges the two gauge groups of the ABJM theory.
Hence a single gauge group $U(N)$ remains on the boundary.
The boundary also carries eight 2d chiral fermions in the fundamental representation of $U(N)$, which cancel the gauge anomaly.
We also propose a boundary condition of the ADHM theory which gives the same half-indices (sections \ref{sec_M2_M9_ADHM_bc} and \ref{sec_M2_M9_ADHM}).
This boundary condition describes $N$ D2-branes ending on the O8-plane with eight D8-branes and a D6-brane ending on one of these D8-branes in type IIA string theory.
The half-indices agree with the giant graviton expansion of the Higgsed Nekrasov partition function.
The half-index of a single M2-brane is the vacuum character of the current algebra of $E_8$ at level one \cite{Horava:1995qa,Kim:2014dza} times the contribution of the four complex scalar fields.
We show that the half-index of $N$ M2-branes is a sum of the characters at level $N$, as for $N$ E-strings \cite{Minahan:1998vr}.
This derivation uses the invariance under the Weyl group of $E_8$, which holds in all our evaluations.

We extend these half-indices to the intersections of the M9-brane and $\mathbb{C}^2/\mathbb{Z}_k$ (section \ref{sec_M2_M9_Zk}).
They agree with the giant graviton expansions of both formulas for these intersections.
For $(\mathbb{C}^2\times\mathbb{R})/\mathbb{Z}_{2k}$ the M2-branes wrap the quotient of a two-sphere by a rotation combined with a reflection.
We propose that their indices are those of the ABJM theory or of the ADHM theory on $S^1$ times this quotient (section \ref{sec_M2_refl}).
For $k=1$ the quotient is $\mathbb{RP}^2$.
In this case the indices reproduce those obtained in \cite{Okazaki:2026gwj} from the 6d $(2,0)$ theories of type $D$.
For $k\ge2$ and $m=k+1$ the wrapped M2-branes give the currents which enhance the flavor symmetry $SU(k)\times U(1)$ to $SU(k+1)$.

\paragraph{M5-brane giant graviton expansion}
The giant graviton expansions which motivated the three formulas are those of the indices of the M2-branes in flat space.
We find such an expansion also for the M2-branes on $S^1\times S^2/\mathbb{Z}_k$.
As for $k=1$ \cite{Okazaki:2026gwj}, we obtain it from the poles of the grand canonical index of these M2-branes.
The coefficients of this expansion contain the indices of the M5-branes probing $\mathbb{C}^2/\mathbb{Z}_k$.
For $k=2,3,4$ this expansion reproduces the formula for the indices of the M2-branes.
The large $N$ limits of these indices are determined by the grand canonical index of the M2-branes on $S^1\times S^2/\mathbb{Z}_{k-1}$, in accordance with the Higgsing of the 6d theory (section \ref{sec_M5_GG}).

\paragraph{The Kim-Razamat formula}
While this paper was being completed, the paper \cite{Kim:2026tej} appeared.
It proposes a formula for the indices of 6d $(1,0)$ theories from their tensor branches.
We call this formula the \textit{Kim-Razamat formula}.
The Kim-Razamat formula is an integral over the holonomies of the gauge group on the tensor branch.
Its integrand is the index of the fields on the tensor branch times a sum of the elliptic genera of the self-dual strings.
The strings become tensionless at the conformal point.
Our formulas have a different origin.
They come from the 5d theories on the D4-branes and are sums over the instantons of these theories.
It is highly non-trivial that the two kinds of formulas give the same index.
At present their equality is a conjecture.
This conjecture is supported by the agreement of the expansions in all the examples common to both (section \ref{sec_KR_eq}).
For the E-string theory of rank one the Higgsed Nekrasov partition function becomes the sum of the elliptic genera in the Kim-Razamat formula.

The results are complementary.
The Kim-Razamat formula also applies to theories outside the classes of this paper, such as the minimal theories with a pure 6d gauge theory on the tensor branch.
Our formulas apply to the 6d $(1,0)$ theories on M5-branes which are described by 5d gauge theories on D4-branes in type IIA string theory.
For these theories our formulas have three distinctive features.
First, the number $m$ of the M5-branes enters through the ranks of the 5d gauge groups, whereas on the tensor branch it determines the number of the gauge groups.
The Higgsed Nekrasov partition function gives the indices for all $m$ by a single function of the weight of an M2-brane.
The value of this function at zero weight is the index of the supergravity.
The expansion of this function in the weight is the giant graviton expansion.
Its coefficients give the indices of the M2-branes.
Thus this partition function relates the 6d theories directly to their gravity duals.
Second, the Higgsed Nekrasov partition function contains no integral.
The poles of its perturbative factor describe the Higgsing and also give the indices with codimension two defects.
Third, our formulas do not require the elliptic genera of the self-dual strings.
For the conformal matter of types $D$ and $E$ the 5d Coulomb branch integral uses only 5d gauge theories with unitary gauge groups.
In contrast the tensor branches in general contain many tensor multiplets and, for type $E$, also exceptional gauge groups.

\paragraph{\texorpdfstring{Independent proposal for \boldmath$\mathbb{C}^2/\mathbb{Z}_k$}{Independent proposal for C2/Zk}}
Shortly after \cite{Kim:2026tej} the paper \cite{Choi:2026ueu} appeared.
Its formula for the M5-branes coincides with our Higgsed Nekrasov partition function for $\mathbb{C}^2/\mathbb{Z}_k$ (section \ref{sec_A_Zk}).
For the index of the ADHM theory and the weights of $SU(k)\times SU(k)$ of the M2-branes we refer to the detailed derivation in \cite{Choi:2026ueu}.
Our results on the Higgsed Nekrasov partition function complement those of \cite{Choi:2026ueu}.
We propose the hook-shaped Nahm pole from the D4-branes and the D6-brane in a similar manner as in \cite{Gaiotto:2019jvo}, i.e.~by the condition that the vacuum expectation value at the boundary is neutral under the remaining symmetries.
We also interpret the two additional factors as the contributions of the 7d vector multiplets on the singular locus and of the 4d chiral multiplets on the boundary.
In \cite{Choi:2026ueu} the Nahm pole is obtained from the closure of a puncture of class $\mathcal{S}_k$ \cite{Gaiotto:2015usa}.
The two factors are obtained there from the expansions of the instanton partition function and from the flops of hypermultiplets, respectively.
The index of the ABJM theory on $S^1\times S^2/\mathbb{Z}_k$ and the M5-brane giant graviton expansion are left for future work in \cite{Choi:2026ueu}.
We give them in sections \ref{sec_M2_ABJM} and \ref{sec_M5}.
The paper \cite{Choi:2026ueu} does not consider the 5d Coulomb branch integral, the singularities of types $D$ and $E$, the M9-brane, the orbifolds with a reflection or the indices with codimension two defects.

\subsection{Structure}
Section \ref{sec_indices} defines the indices, reviews their known results and describes the 5d gauge theories.
There we also propose the 6d theories for the orbifolds with a reflection on their tensor branches (section \ref{sec_M5_index}).
Section \ref{sec_A} presents the Higgsed Nekrasov partition function.
Section \ref{sec_B} presents the 5d Coulomb branch integral and its large $m$ limit.
Section \ref{sec_KR} compares them with the Kim-Razamat formula.
Section \ref{sec_M2} gives the indices of the M2-branes and the giant graviton expansions in terms of these M2-branes.
Section \ref{sec_M5} gives the expansion of the indices of the M2-branes in terms of the M5-brane giant gravitons.
Appendix \ref{app_USp} gives the instanton partition functions of the 5d gauge theories with $USp$ and $SO$ gauge groups.
Appendix \ref{app_tests} summarizes the tests and gives the expansions of the indices.

\subsection{Future work}
\label{sec_future}
\label{sec_disc}
\begin{itemize}

\item For the singularities of types $D$ and $E$ we find only the leading terms of the giant graviton expansions (section \ref{sec_M2_DE}).
These terms come from single M2-branes wrapped on the three two-cycles $S^2/\Gamma_0$ for which $\Gamma_0$ is larger than the center of $\Gamma$.
The other two-cycles form a continuous family.
The expansions should also contain the contributions of the M2-branes wrapped on them and of several M2-branes wrapped on the same or different two-cycles.
It would be interesting to find the theories on these M2-branes and their indices.

\item In the Cardy limit, i.e.~in the limit of a small circle $S^1$, the index is determined by the anomaly polynomial \cite{DiPietro:2014bca,Nahmgoong:2019hko,Chang:2019uag,Lee:2020rns,Ohmori:2021dzb}.
In this limit the free energy of the M5-branes probing $\mathbb{C}^2/\Gamma$ and of those on the M9-brane has a term of order $m^3$ \cite{Nahmgoong:2019hko}.
For the 6d $(2,0)$ theory this term accounts for the entropy of the supersymmetric black holes in $AdS_7$ \cite{Choi:2018hmj,Nahmgoong:2019hko}.
For this theory the behavior of the index in the Cardy limit was conjectured and tested numerically in \cite{Bullimore:2026itn}.
It would be interesting to derive the behavior of the indices in the Cardy limit analytically and rigorously from our formulas by means of the supersymmetric zeta functions \cite{Nakayama:2025hzr}.
At finite $m$ the microstates of the black holes are expected to be fortuitous operators, i.e.~BPS operators which exist only in a finite range of $m$ \cite{Chang:2024zqi}.
Such an operator was found in the 6d $(2,0)$ theory on two M5-branes from the Higgsed Nekrasov partition function \cite{Kim:2026czh}.
Our formulas allow the search for the fortuitous operators of the 6d $(1,0)$ theories.

\item Among the orbifolds with a reflection the Higgsed Nekrasov partition function is known for $\mathbb{R}^5/\mathbb{Z}_2$, i.e.~for the 6d $(2,0)$ theories of type $D$ \cite{Okazaki:2026gwj,Bullimore:2026mub}.
In this paper we give it for the M9-brane and for its intersections with $\mathbb{C}^2/\mathbb{Z}_k$ with the holonomies of section \ref{sec_A_M9Zk}.
For $(\mathbb{C}^2\times\mathbb{R})/\mathbb{Z}_{2k}$ with $k\ge2$ and for the intersections of the M9-brane and $\mathbb{C}^2/\mathbb{Z}_k$ with other holonomies the circle for the Higgsed Nekrasov partition function also commutes with the orbifold group.
For the trivial holonomy a wrapped M2-brane has states of negative momentum along this circle, which the instantons do not carry (section \ref{sec_M2_M9Zk_GG}).
It would be interesting to find the Higgsed Nekrasov partition function for these theories.
Its expansion in the weight of the wrapped M2-branes should give the indices of these M2-branes in sections \ref{sec_M2_M9_Zk} and \ref{sec_M2_refl}.

\item Some of the theories for the orbifolds with a reflection are not in the classification of the 6d SCFTs from F-theory (section \ref{sec_M5_index}).
It was conjectured in \cite{Bhardwaj:2019hhd} that F-theory with its frozen phase \cite{Bhardwaj:2018jgp} gives all the 6d SCFTs.
It would be interesting to find out whether these theories are realized in F-theory with its frozen phase.
If they are not, their existence as 6d SCFTs is not compatible with this conjecture.

\item It would be interesting to find the counterparts of our formulas for other 6d $(1,0)$ theories.
Examples appear at the singularities of types $D$ and $E$.
There each M5-brane can split into fractional M5-branes \cite{DelZotto:2014hpa}.
Our formulas describe the theories for which all the fractional M5-branes coincide.
They do not describe the 6d SCFTs for which only a few adjacent fractional M5-branes coincide and the others are far away.
These include the theories with a single tensor multiplet of section \ref{sec_KR_diff}.
Other examples are the theories whose type IIA description contains D6-branes ending on D8-branes \cite{Gaiotto:2014lca,Heckman:2016ssk}.
The indices of the simplest ones follow from the Higgsed Nekrasov partition function by the Higgsing of section \ref{sec_A_moment}.
Their gravity duals are solutions of massive type IIA supergravity \cite{Apruzzi:2013yva,Gaiotto:2014lca}.
It would be interesting to obtain a formula for these theories in terms of the 5d theory directly and to compare its large $m$ limit with these solutions.

\end{itemize}

\section{\texorpdfstring{6d $(1,0)$ indices of M5-branes}{6d (1,0) indices of M5-branes}}
\label{sec_indices}
In this section we introduce the indices of the 6d $(1,0)$ theories (section \ref{sec_6d10_index}).
We define the indices of the 6d $(1,0)$ theories for the M5-branes probing $\mathbb{C}^2/\mathbb{Z}_k$, $\mathbb{C}^2/\widehat{D}_{k-2}$ and $\mathbb{C}^2/\widehat{E}_k$, for those on the M9-brane and for those at the fixed points of the other orbifolds of $\mathbb{C}^2\times\mathbb{R}$ with a reflection of $\mathbb{R}$.
We review their known results and propose the 6d theories for the orbifolds with a reflection on their tensor branches (section \ref{sec_M5_index}).
We also describe the 5d gauge theories on the D4-branes obtained by the reductions along a circle (section \ref{sec_neck}).
These are the quiver gauge theories for the singularities and the gauge theories with $USp$ and $SO$ gauge groups for the M9-brane and the other orbifolds with a reflection.
In terms of these 5d gauge theories we propose two formulas for the indices, the Higgsed Nekrasov partition function (section \ref{sec_A}) and the 5d Coulomb branch integral (section \ref{sec_B}).
These formulas are the main proposals of this paper.
We test them by their expansions in the fugacities.
Unless we give a derivation, the statements on these expansions hold in all our evaluations, whose ranks and orders are listed in Appendix \ref{app_tests}.
\subsection{\texorpdfstring{6d $(1,0)$ indices}{6d (1,0) indices}}
\label{sec_6d10_index}
\label{sec_free}
The superconformal index \cite{Bhattacharya:2008zy,Imamura:2012efi} of a 6d $(1,0)$ theory is defined by
\begin{align}
\label{DEF_6d10}
\cI^{\textrm{6d $(1,0)$}}(p_1,p_2,p_3;x)&=\Tr\,(-1)^Fp_1^{J_{12}+R}p_2^{J_{34}+R}p_3^{J_{56}+R}\prod_{\alpha}x_{\alpha}^{f_{\alpha}},
\end{align}
where $F$ is the fermion number and the trace is over the states of the theory on $\mathbb{R}\times S^5$ with $S^5\subset\mathbb{C}^3$.
The charges $J_{12}$, $J_{34}$ and $J_{56}$ are the Cartan generators of the rotations of the three planes of $\mathbb{C}^3$.
The charge $R$ is the Cartan generator of the R-symmetry $SU(2)_R$ with $R=\pm\frac12$ for its doublet.
We denote by $f_{\alpha}$ the Cartan generators of the other global symmetries and by $x_{\alpha}$ their fugacities.
The variables $p_1$, $p_2$ and $p_3$ are the fugacities of $J_{12}+R$, $J_{34}+R$ and $J_{56}+R$, and $x$ stands for the set of the fugacities $x_{\alpha}$.
Only the states annihilated by a supercharge with $J_{12}=J_{34}=J_{56}=-R=-\frac12$ and by its conjugate contribute.
The charges $J_{12}+R$, $J_{34}+R$, $J_{56}+R$ and $f_{\alpha}$ in the exponents commute with this supercharge.
The other states cancel in pairs of a boson and a fermion with the same charges.
We normalize the index so that the vacuum contributes $1$.
We call the monomial of the fugacities with which a state contributes to the trace the \textit{weight} of the state.
We use the same word for a field, for an operator and for a wrapped brane.
For a field in a representation of a gauge group the weight of each component is the weight of the field times the holonomies of the gauge group to the powers of the charges of this component.

We write the indices in terms of the multiple $q$-shifted factorials and of the plethystic exponential
\begin{align}
\label{qPoch}
(z;q_1,\cdots,q_r)_{\infty}&=\prod_{i_1,\cdots,i_r=0}^{\infty}\bigl(1-zq_1^{i_1}\cdots q_r^{i_r}\bigr),
\\
\label{PE_def}
\PE[f(x)]&=\exp\Bigl(\sum_{n=1}^{\infty}\frac{1}{n}f(x^n)\Bigr),
\end{align}
where $f(x)$ is a function of the fugacities $x$ and $f(x^n)$ is this function with all the fugacities raised to the $n$-th power.
Thus $\PE[x]=\frac{1}{1-x}$ and $\PE[-x]=1-x$ are the indices of the multi-particle states of a boson and of a fermion of the weight $x$.
We call the terms of $f$ the \textit{letters}.
The inverse of $\PE$ is the plethystic logarithm.

We write $e_1(\mathbf{p})=p_1+p_2+p_3$, $e_2(\mathbf{p})=p_1p_2+p_1p_3+p_2p_3$ and $e_3(\mathbf{p})=p_1p_2p_3$ for the elementary symmetric polynomials of $\mathbf{p}=(p_1,p_2,p_3)$.
The indices of the free 6d $(1,0)$ hypermultiplet whose two complex scalars have the weights $X$ and $e_3(\mathbf{p})X^{-1}$ and of the free 6d $(1,0)$ tensor multiplet are
\begin{align}
\label{hyper}
\cI^{\textrm{6d $(1,0)$ hyp}}(X)&=\PE\left[\frac{X+e_3(\mathbf{p})X^{-1}}{(1-p_1)(1-p_2)(1-p_3)}\right],
\\
\label{tensor}
\cI^{\textrm{6d $(1,0)$ tensor}}&=\PE\left[\frac{-e_2(\mathbf{p})+e_3(\mathbf{p})}{(1-p_1)(1-p_2)(1-p_3)}\right].
\end{align}
In these exponents the numerators come from the fields annihilated by the supercharge and from their equations of motion.
The denominator $(1-p_1)(1-p_2)(1-p_3)$ comes from their derivatives along the three planes of $\mathbb{C}^3$.
These derivatives have the weights $p_1$, $p_2$ and $p_3$.
We also call the terms of these numerators the letters.

We also use the indices of the 4d $\mathcal{N}=1$ chiral multiplets on the three-spheres in $S^5$.
We denote by $z_1$, $z_2$ and $z_3$ the coordinates of the planes of $\mathbb{C}^3$ rotated by $J_{12}$, $J_{34}$ and $J_{56}$.
The index of the 4d $\mathcal{N}=1$ chiral multiplet with the R-charge $r$ and the flavor fugacity $x$ on $S^1\times S^3_{12}$ with $S^3_{12}=S^5\cap\{z_3=0\}$ takes the form \cite{Romelsberger:2005eg,Dolan:2008qi}
\begin{align}
\label{Gamma_def}
\cI^{\textrm{4d $\mathcal{N}=1$ chiral}_{r}}(x;p_1;p_2)&=\Gamma\bigl((p_1p_2)^{\frac{r}{2}}x;p_1,p_2\bigr),
\end{align}
where
\begin{align}
\label{Gamma_ell}
\Gamma(x;p_1,p_2)&=\prod_{m,n=0}^{\infty}\frac{1-p_1^{m+1}p_2^{n+1}x^{-1}}{1-p_1^mp_2^nx}=\frac{(p_1p_2x^{-1};p_1,p_2)_{\infty}}{(x;p_1,p_2)_{\infty}}
\end{align}
is the elliptic gamma function.
Here $p_1$ and $p_2$ couple to $J_{12}$ and $J_{34}$ shifted by half the R-charge.
The index (\ref{Gamma_def}) is $\PE\bigl[i^{\textrm{4d $\mathcal{N}=1$ chiral}_r}(x;p_1;p_2)\bigr]$ with the single-particle index
\begin{align}
\label{chiral_single}
i^{\textrm{4d $\mathcal{N}=1$ chiral}_r}(x;p_1;p_2)&=\frac{(p_1p_2)^{\frac{r}{2}}x-(p_1p_2)^{\frac{2-r}{2}}x^{-1}}{(1-p_1)(1-p_2)}.
\end{align}
The letters of this index are those of the scalar and of the conjugate fermion.
The indices on $S^1\times S^3_{13}$ and $S^1\times S^3_{23}$ with $S^3_{13}=S^5\cap\{z_2=0\}$ and $S^3_{23}=S^5\cap\{z_1=0\}$ are $\cI^{\textrm{4d $\mathcal{N}=1$ chiral}_{r}}(x;p_1;p_3)$ and $\cI^{\textrm{4d $\mathcal{N}=1$ chiral}_{r}}(x;p_2;p_3)$.

\subsection{M5-brane indices}
\label{sec_M5_index}
\label{sec_setup}
The M5-branes extend along $\mathbb{C}^3$ and are transverse to $\mathbb{R}^5=\mathbb{C}^2\times\mathbb{R}$ (Table \ref{tab_directions}).
The radial quantization on $\mathbb{C}^3$ gives the theory on $\mathbb{R}\times S^5$.
The angular momenta $J_{12}$, $J_{34}$ and $J_{56}$ rotate the three planes of $\mathbb{C}^3$.
In flat space the world-volume theory of the M5-branes is the 6d $(2,0)$ theory.
Its R-symmetry $SO(5)$ rotates $\mathbb{R}^5$.
We denote by $R_{12}$ and $R_{34}$ the Cartan generators of $SO(5)$ which rotate the two planes of $\mathbb{C}^2$.
As a 6d $(1,0)$ theory the 6d $(2,0)$ theory has the R-symmetry $SU(2)_R$ and the global symmetry $SU(2)_L$ of $SO(4)=SU(2)_L\times SU(2)_R\subset SO(5)$.
The Cartan generators of $SU(2)_R$ and $SU(2)_L$ are $R=\frac12(R_{12}+R_{34})$ and $F_L=\frac12(R_{34}-R_{12})$.
The supercharge of the index (\ref{DEF_6d10}) has $R_{12}=R_{34}=\frac12$.
Hence it is a singlet of $SU(2)_L$.

\paragraph{\texorpdfstring{\boldmath$\mathbb{C}^2/\Gamma$}{C2/Gamma}}
We consider the M5-branes probing $\mathbb{C}^2/\Gamma$ with a finite subgroup $\Gamma\subset SU(2)_L$.
This orbifold preserves $SU(2)_R$ and the supercharge of the index.
The Poincar\'e supercharges of the 6d $(2,0)$ theory transform as $(\mathbf{2},\mathbf{1})\oplus(\mathbf{1},\mathbf{2})$ under $SU(2)_L\times SU(2)_R$.
Here and below we denote a representation by its dimension in boldface and its complex conjugate by a bar.
The eight supercharges in $(\mathbf{1},\mathbf{2})$ are invariant under $\Gamma$ and form the 6d $(1,0)$ supersymmetry.
For $\Gamma=\mathbb{Z}_k$ the generator is $e^{\frac{2\pi i}{k}(R_{34}-R_{12})}$.
We also consider the binary dihedral group $\widehat{D}_{k-2}$ of order $4(k-2)$ with $k\ge4$.
The singularity $\mathbb{C}^2/\widehat{D}_{k-2}$ is of type $D_k$.
The binary tetrahedral, octahedral and icosahedral groups $\widehat{E}_6$, $\widehat{E}_7$ and $\widehat{E}_8$ of the orders $24$, $48$ and $120$ give the singularities $\mathbb{C}^2/\widehat{E}_k$ of type $E_k$ \cite{MR584445,MR604577}.
The singular locus $\{0\}\times\mathbb{R}$ of $\mathbb{C}^2/\Gamma\times\mathbb{R}$ extends along $\mathbb{C}^3$ and the direction $\mathbb{R}$ transverse to the M5-branes.
We denote by $y$ the coordinate of this direction $\mathbb{R}$.
The M5-branes sit at a point of $\mathbb{R}$ (Figure \ref{fig_branes}(a)).
\begin{table}[htbp]
\centering
\begin{tabular}{l|cccccc|cccc|c}
 & \multicolumn{6}{c|}{$\mathbb{C}^3$} & \multicolumn{4}{c|}{$\mathbb{C}^2$} & $\mathbb{R}$ \\ \hline
rotations & \multicolumn{2}{c}{$J_{12}$} & \multicolumn{2}{c}{$J_{34}$} & \multicolumn{2}{c|}{$J_{56}$} & \multicolumn{2}{c}{$R_{12}$} & \multicolumn{2}{c|}{$R_{34}$} & \\
fugacities & \multicolumn{2}{c}{$p_1$} & \multicolumn{2}{c}{$p_2$} & \multicolumn{2}{c|}{$p_3$} & \multicolumn{2}{c}{$u_1$} & \multicolumn{2}{c|}{$u_2$} & \\ \hline
M5-branes & $\scriptstyle\bigcirc$ & $\scriptstyle\bigcirc$ & $\scriptstyle\bigcirc$ & $\scriptstyle\bigcirc$ & $\scriptstyle\bigcirc$ & $\scriptstyle\bigcirc$ & $\times$ & $\times$ & $\times$ & $\times$ & $\times$ \\
M9-brane & $\scriptstyle\bigcirc$ & $\scriptstyle\bigcirc$ & $\scriptstyle\bigcirc$ & $\scriptstyle\bigcirc$ & $\scriptstyle\bigcirc$ & $\scriptstyle\bigcirc$ & $\scriptstyle\bigcirc$ & $\scriptstyle\bigcirc$ & $\scriptstyle\bigcirc$ & $\scriptstyle\bigcirc$ & $\times$ \\
E-strings & $\times$ & $\times$ & $\times$ & $\times$ & $\scriptstyle\bigcirc$ & $\scriptstyle\bigcirc$ & $\times$ & $\times$ & $\times$ & $\times$ & $\scriptstyle\bigcirc$ \\ \hline
singular locus (origin of $\mathbb{C}^2/\Gamma$) & $\scriptstyle\bigcirc$ & $\scriptstyle\bigcirc$ & $\scriptstyle\bigcirc$ & $\scriptstyle\bigcirc$ & $\scriptstyle\bigcirc$ & $\scriptstyle\bigcirc$ & $\times$ & $\times$ & $\times$ & $\times$ & $\scriptstyle\bigcirc$ \\
\end{tabular}
\caption{The directions of the M5-branes, the M9-brane, the E-strings and the singular locus of $\mathbb{C}^2/\Gamma$, where $\scriptstyle\bigcirc$ and $\times$ denote the directions along and transverse to them. The singular locus lies at the origin of $\mathbb{C}^2/\Gamma$ and extends along $\mathbb{C}^3$ and $\mathbb{R}$. The second and third rows show the generators of the rotations of the planes and the fugacities which couple to them in the index (\ref{DEF_10}).}
\label{tab_directions}
\end{table}
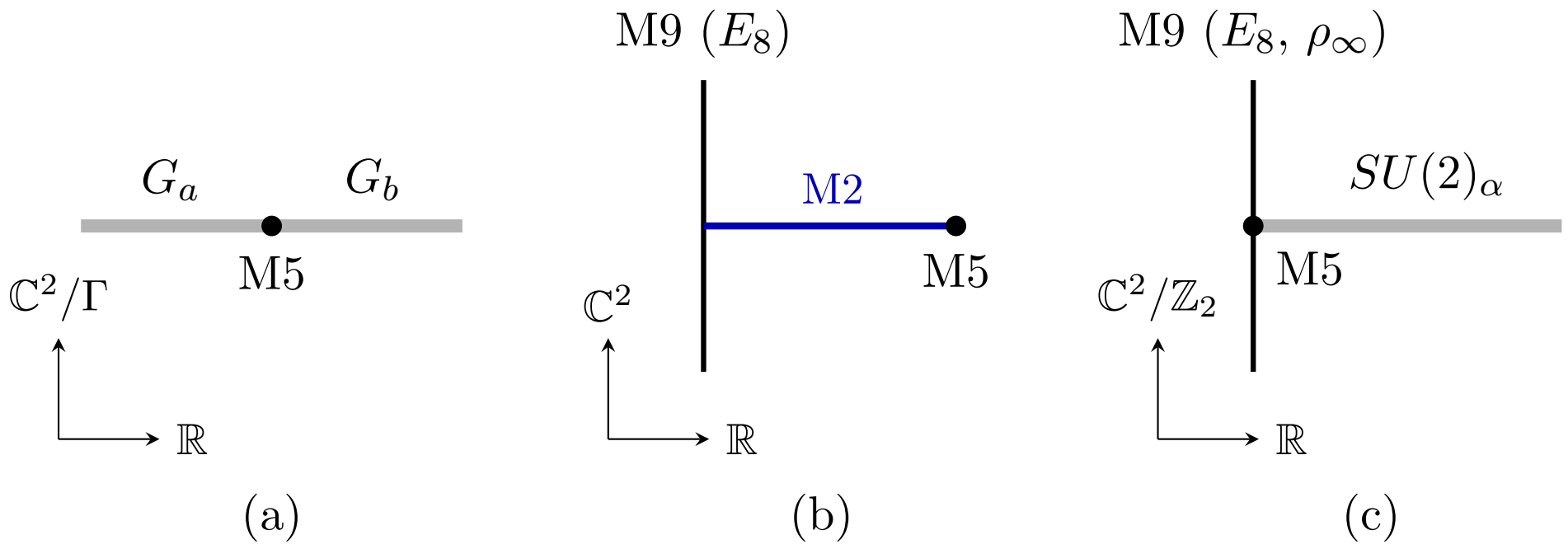
\begin{figure}[htbp]
\centering
\begin{tikzpicture}[scale=0.9,>=stealth]
\begin{scope}
\draw[->] (-0.6,-1.9) -- (0.3,-1.9) node[right] {\small $\mathbb{R}$};
\draw[->] (-0.6,-1.9) -- (-0.6,-1.0) node[above] {\small $\mathbb{C}^2/\Gamma$};
\draw[line width=3pt,gray!60] (-0.4,0) -- (3.0,0);
\fill (1.3,0) circle (2.6pt);
\node[below] at (1.3,-0.12) {M5};
\node[above] at (0.4,0.08) {$G_a$};
\node[above] at (2.2,0.08) {$G_b$};
\node at (1.3,-2.6) {(a)};
\end{scope}
\begin{scope}[xshift=4.9cm]
\draw[->] (-0.6,-1.9) -- (0.3,-1.9) node[right] {\small $\mathbb{R}$};
\draw[->] (-0.6,-1.9) -- (-0.6,-1.0) node[above] {\small $\mathbb{C}^2$};
\draw[very thick] (0.25,-1.3) -- (0.25,1.3);
\node[anchor=south] at (0.25,1.35) {M9 ($E_8$)};
\draw[line width=1.6pt,blue!70!black] (0.25,0) -- (2.5,0);
\node[above,blue!70!black] at (1.4,0.05) {\small M2};
\fill (2.5,0) circle (2.6pt);
\node[below] at (2.5,-0.1) {M5};
\node at (1.3,-2.6) {(b)};
\end{scope}
\begin{scope}[xshift=9.8cm]
\draw[->] (-0.6,-1.9) -- (0.3,-1.9) node[right] {\small $\mathbb{R}$};
\draw[->] (-0.6,-1.9) -- (-0.6,-1.0) node[above] {\small $\mathbb{C}^2/\mathbb{Z}_2$};
\draw[very thick] (0.25,-1.3) -- (0.25,1.3);
\node[anchor=south] at (0.25,1.35) {M9 ($E_8$, $\rho_{\infty}$)};
\draw[line width=3pt,gray!60] (0.25,0) -- (3.0,0);
\node[above] at (1.8,0.08) {$SU(2)_{\alpha}$};
\fill (0.25,0) circle (2.6pt);
\node[below right] at (0.3,-0.08) {M5};
\node at (1.3,-2.6) {(c)};
\end{scope}
\end{tikzpicture}
\caption{The configurations of the M5-branes in the directions $\mathbb{R}$ and $\mathbb{C}^2$, where the dots are the M5-branes and the gray lines are the singular loci. (a) The M5-branes probing $\mathbb{C}^2/\Gamma$, where $G_a$ and $G_b$ are the gauge groups of the 7d vector multiplets on the two halves of the singular locus. (b) The M5-branes near the M9-brane with an E-string, i.e.~an M2-brane stretched between them. (c) The M5-branes on the intersection of the M9-brane and $\mathbb{C}^2/\mathbb{Z}_2$, where $\rho_{\infty}$ is the holonomy of the $E_8$ gauge field and $SU(2)_{\alpha}$ is the gauge group of the 7d vector multiplet.}
\label{fig_branes}
\end{figure}

The global symmetries of the 6d $(1,0)$ theory on $m$ M5-branes probing $\mathbb{C}^2/\Gamma$ come from two sources.
The first is the commutant of $\Gamma$ in $SU(2)_L$.
This commutant is the $U(1)_L$ generated by $F_L$ for $\mathbb{Z}_k$ with $k\ge3$, $SU(2)_L$ itself for $k=2$ and the center $\{\pm1\}$ of $SU(2)_L$ for $\widehat{D}_{k-2}$ and $\widehat{E}_k$.
The second is the flavor symmetry $G_a\times G_b$ with $G=SU(k)$, $SO(2k)$ and $E_k$ \cite{DelZotto:2014hpa}.
M-theory on $\mathbb{C}^2/\Gamma$ has the 7d vector multiplet of $G$ on the singular locus $\{0\}\times\mathbb{R}$ of $\mathbb{C}^2/\Gamma\times\mathbb{R}$.
Its W-bosons are the M2-branes wrapped on the vanishing two-cycles of $\mathbb{C}^2/\Gamma$ \cite{Hull:1995mz,Witten:1995ex}.
The M5-branes divide the singular locus into two half-lines of $\mathbb{R}$.
The 6d gauge couplings of the gauge fields on the two half-lines vanish since the half-lines are infinite.
Hence these gauge fields give the flavor symmetry.
For $\mathbb{Z}_k$ and $m=2$ the flavor symmetry is enhanced to $SO(7)$ for $k=2$ \cite{Ohmori:2015pia} and to $SU(2k)$ for $k\ge3$ \cite{Bah:2017gph,Hanany:2018vph,Fujiwara:2021xgu}.
For $k=2$ and $m\ge3$ it is $SU(2)_a\times SU(2)_b\times SU(2)_L$ \cite{Fujiwara:2021xgu}.

\begin{figure}[htbp]
\centering
\begin{tikzpicture}[scale=1.0,>=stealth]
\def\R{1.4}\def\e{15}\def\ph{50}
\begin{scope}
\draw[thick] (0,0) circle (\R);
\draw[dashed] (\R,0) arc[x radius=\R, y radius={\R*sin(\e)}, start angle=0, end angle=180];
\draw (-\R,0) arc[x radius=\R, y radius={\R*sin(\e)}, start angle=180, end angle=360];
\draw[dashed,line width=1.4pt,blue!70!black] plot[domain=-90:-67.4,samples=20] ({\R*cos(\x)*sin(\ph)},{\R*(sin(\x)*cos(\e)-cos(\x)*cos(\ph)*sin(\e))});
\draw[line width=1.4pt,blue!70!black] plot[domain=-67.4:90,samples=60] ({\R*cos(\x)*sin(\ph)},{\R*(sin(\x)*cos(\e)-cos(\x)*cos(\ph)*sin(\e))});
\fill (0,{\R*cos(\e)}) circle (2.4pt) node[above=2pt] {$G_a$};
\fill (0,{-\R*cos(\e)}) circle (2.4pt) node[below=2pt] {$G_b$};
\node[blue!70!black] at (1.62,0.9) {\small M2};
\node at (0,-2.3) {(a)};
\end{scope}
\begin{scope}[xshift=5.2cm]
\fill[gray!15] (-\R,0) arc[start angle=180, end angle=0, radius=\R] arc[x radius=\R, y radius={\R*sin(\e)}, start angle=360, end angle=180];
\draw[thick] (-\R,0) arc[start angle=180, end angle=0, radius=\R];
\draw[densely dotted,gray] (\R,0) arc[start angle=0, end angle=-180, radius=\R];
\draw[dashed] (\R,0) arc[x radius=\R, y radius={\R*sin(\e)}, start angle=0, end angle=180];
\draw[line width=1.6pt] (-\R,0) arc[x radius=\R, y radius={\R*sin(\e)}, start angle=180, end angle=360];
\draw[line width=1.4pt,blue!70!black] plot[domain=0:90,samples=40] ({\R*cos(\x)*sin(\ph)},{\R*(sin(\x)*cos(\e)-cos(\x)*cos(\ph)*sin(\e))});
\draw[dashed,line width=1.4pt,blue!70!black] plot[domain=0:67.4,samples=30] ({\R*cos(\x)*sin(\ph+180)},{\R*(sin(\x)*cos(\e)-cos(\x)*cos(\ph+180)*sin(\e))});
\draw[line width=1.4pt,blue!70!black] plot[domain=67.4:90,samples=10] ({\R*cos(\x)*sin(\ph+180)},{\R*(sin(\x)*cos(\e)-cos(\x)*cos(\ph+180)*sin(\e))});
\node[blue!70!black] at (1.62,0.9) {\small M2};
\node[below] at (0,{-\R*sin(\e)-0.05}) {M9 ($E_8$)};
\node at (0,-2.3) {(b)};
\end{scope}
\end{tikzpicture}
\caption{The internal spaces with the M2-branes. (a) The internal space $S^4/\Gamma$ with an M2-brane of the weight $u_2^m$ for $\Gamma=\mathbb{Z}_k$. (b) The internal space $S^4/\mathbb{Z}_2$ of the M9-brane with an M2-brane of the weight $u_2^m$.}
\label{fig_S4}
\end{figure}
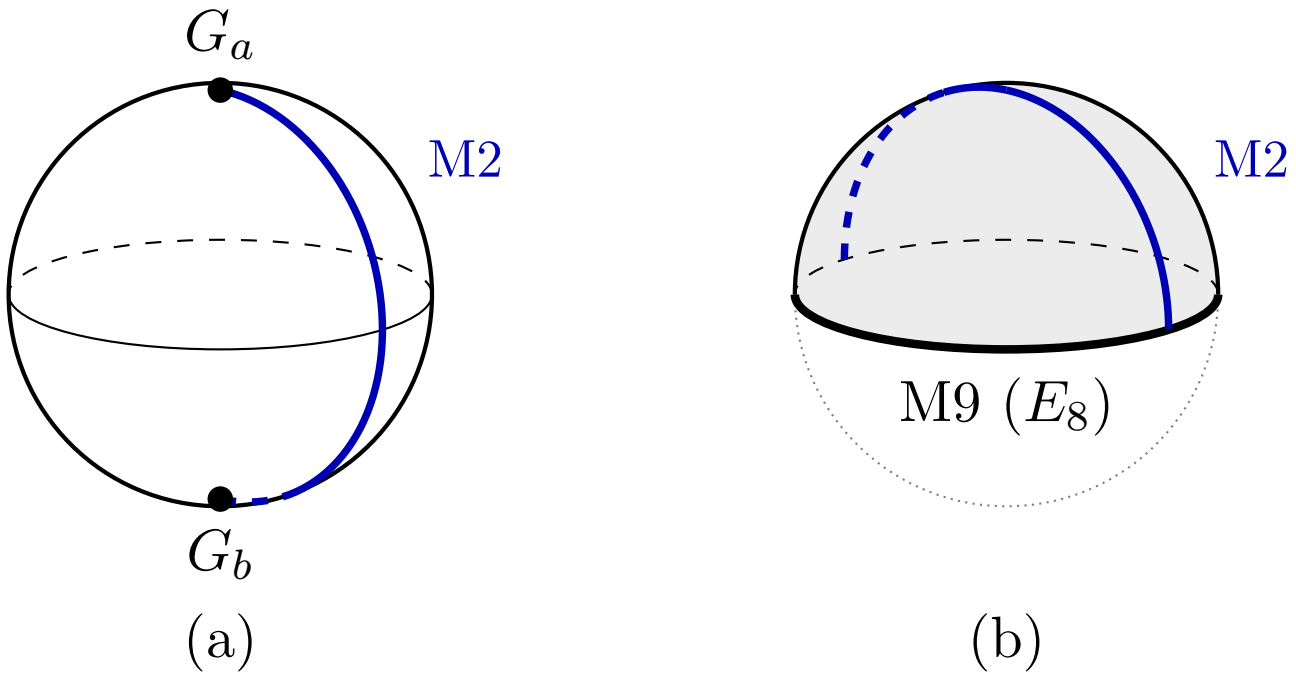

The near horizon limit of the M5-branes gives the gravity dual on $AdS_7\times S^4/\Gamma$ \cite{Ferrara:1998vf,Ahn:1998pb}.
In this limit the radial direction of $\mathbb{C}^2\times\mathbb{R}$ becomes that of $AdS_7$.
The group $\Gamma$ acts on the unit sphere $S^4\subset\mathbb{C}^2\times\mathbb{R}$ with the two fixed points $\{0\}\times\{\pm1\}$ (Figure \ref{fig_S4}(a)).
The two halves of the singular locus become these fixed points.
The gauge group of the 7d vector multiplets on $AdS_7$ at these points is the flavor symmetry \cite{DelZotto:2014hpa,Fujiwara:2021xgu}.

The theory is the conformal matter of type $(G,G)$ \cite{DelZotto:2014hpa}.
For $m=1$ it consists of the free tensor multiplet and the following theory.
\begin{itemize}
\item For $\mathbb{Z}_k$ it is the free 6d hypermultiplet in the bifundamental representation of $SU(k)\times SU(k)$.
\item For $\widehat{D}_{k-2}$ it is the minimal conformal matter of type $(D_k,D_k)$.
Its flavor symmetry is enhanced to $SO(4k)$ for $k\ge5$.
For $\widehat{D}_2$, i.e.~$k=4$, it is the E-string theory with the flavor symmetry $E_8$ \cite{Ganor:1996mu,Seiberg:1996vs,DelZotto:2014hpa}.
\item For $\widehat{E}_k$ it is the minimal conformal matter of type $(E_k,E_k)$ with the flavor symmetry $E_k\times E_k$.
\end{itemize}
On the tensor branch the M5-branes are separated in $\mathbb{R}$.
Their positions are the scalars of $m$ tensor multiplets.
The 7d gauge fields on the $m-1$ segments of the singular locus between adjacent M5-branes give the 6d gauge group $G^{m-1}$.
The inverse squared gauge couplings of this gauge group are proportional to the lengths of the segments.
Each M5-brane gives the theory for $m=1$ coupled to the gauge fields on the two sides of the M5-brane.
The gauge fields on the outer sides of the first and the last M5-branes are those on the half-lines and give the flavor symmetry $G_a\times G_b$.
For $\mathbb{Z}_k$ the theory for $m=1$ is the 6d bifundamental hypermultiplet, from which the name conformal matter comes \cite{DelZotto:2014hpa}.
Hence for $\mathbb{Z}_k$ the tensor branch is described by the 6d linear quiver gauge theory with $m-1$ gauge nodes $SU(k)$ and a flavor node $SU(k)$ at each end.
For $\widehat{D}_{k-2}$ and $\widehat{E}_k$ each M5-brane can split further into fractional M5-branes \cite{DelZotto:2014hpa}.
This splitting gives additional tensor multiplets and in general additional gauge groups (sections \ref{sec_B_D} and \ref{sec_B_E}).
We refer to the review \cite{Heckman:2018jxk} for the 6d SCFTs and their tensor branches.

We introduce the fugacities of these global symmetries in the index (\ref{DEF_6d10}).
For $\mathbb{C}^2/\mathbb{Z}_k$ we denote by $u_2/u_1$ with $u_1u_2=p_1p_2p_3$ the fugacity of $U(1)_L$.
We denote by $\alpha=(\alpha_1,\cdots,\alpha_k)$ and $\beta=(\beta_1,\cdots,\beta_k)$ with $\prod_A\alpha_A=\prod_A\beta_A=1$ the fugacities of $SU(k)_a\times SU(k)_b$.
The index of the 6d $(1,0)$ theory on $m$ M5-branes probing $\mathbb{C}^2/\mathbb{Z}_k$ is
\begin{align}
\label{DEF_10}
\cI^{m\,\mathrm{M5}}_{\mathbb{Z}_k}(u_1,u_2;p_1,p_2,p_3;\alpha,\beta)&=\Tr\,(-1)^Fp_1^{J_{12}+R}p_2^{J_{34}+R}p_3^{J_{56}+R}\Bigl(\frac{u_2}{u_1}\Bigr)^{F_L}\alpha^{F_a}\beta^{F_b}.
\end{align}
Since $(p_1p_2p_3)^R(u_2/u_1)^{F_L}=u_1^{R_{12}}u_2^{R_{34}}$, the fugacities $u_1$ and $u_2$ couple to the rotations $R_{12}$ and $R_{34}$ of the two planes of $\mathbb{C}^2$, as for the 6d $(2,0)$ theory in \cite{Okazaki:2026gwj}.
Here $\alpha^{F_a}$ stands for $\prod_A\alpha_A^{\lambda_A}$ on a state of the weight $\lambda=(\lambda_1,\cdots,\lambda_k)$ of $SU(k)_a$ in the basis of $U(k)$.
The factor $\beta^{F_b}$ is defined in the same way for $SU(k)_b$.
We include the free tensor multiplet of the center of mass.
For $k=1$ the index (\ref{DEF_10}) is the index $\cI^{m\,\mathrm{M5}}$ of the 6d $(2,0)$ theory.
We denote the characters of the fundamental, anti-fundamental and adjoint representations of $SU(k)$ by $\chi_{\mathbf{k}}(\alpha)=\sum_A\alpha_A$, $\chi_{\bar{\mathbf{k}}}(\alpha)=\sum_A\alpha_A^{-1}$ and $\chi_{\mathrm{adj}}(\alpha)=\chi_{\mathbf{k}}(\alpha)\chi_{\bar{\mathbf{k}}}(\alpha)-1$.
In general we denote by $\chi^{\mathfrak{g}}_{\mathcal{R}}$ the character of the representation $\mathcal{R}$ of the Lie algebra $\mathfrak{g}$.
We omit the superscript when the argument specifies $\mathfrak{g}$, e.g.~$\chi_{\mathbf{k}}(\alpha)$ of $\mathfrak{su}(k)$.
For the flavor symmetry $G_a\times G_b$ with the Lie algebra $\mathfrak{g}\oplus\mathfrak{g}$ we denote by $a$ and $b$ the fugacities of the two factors.
The character of the representation $(\mathcal{R},\mathcal{R}')$ is then $\chi^{\mathfrak{g}\oplus\mathfrak{g}}_{(\mathcal{R},\mathcal{R}')}=\chi_{\mathcal{R}}(a)\chi_{\mathcal{R}'}(b)$.
The character of a direct sum is the sum of the characters.
For $k=2$ we write $\alpha=(\alpha,\alpha^{-1})$ and $\beta=(\beta,\beta^{-1})$.
We denote by $\chi_n(\alpha)=\sum_{j=0}^{n-1}\alpha^{n-1-2j}$ the character of the $n$-dimensional representation of $SU(2)$.
For $k=2$ and $m=2$ the vector representation of $SO(7)$ decomposes under $SU(2)_a\times SU(2)_b\times SU(2)_L$ as $(\mathbf{2},\mathbf{2},\mathbf{1})\oplus(\mathbf{1},\mathbf{1},\mathbf{3})$.
Its weights are $(\alpha\beta)^{\pm1}$, $(\alpha/\beta)^{\pm1}$, $(u_1/u_2)^{\pm1}$ and $1$.
Hence the Weyl group of $SO(7)$ is generated by those of $SU(2)_a$, $SU(2)_b$ and $SU(2)_L$ and by the exchange $\alpha\beta\leftrightarrow u_1/u_2$ at fixed $p_i$.
The first three groups are generated by $\alpha\rightarrow\alpha^{-1}$, $\beta\rightarrow\beta^{-1}$ and $u_1\leftrightarrow u_2$, respectively.
For $k\ge3$ and $m=2$ the fundamental representation of $SU(2k)$ decomposes under $SU(k)_a\times SU(k)_b\times U(1)_L$ as $(\mathbf{k},\mathbf{1})\oplus(\mathbf{1},\mathbf{k})$.
Its weights are $(u_1/u_2)^{\frac12}\alpha_A$ and $(u_2/u_1)^{\frac12}\beta_A$.
Hence the Weyl group of $SU(2k)$ is generated by those of $SU(k)_a$ and $SU(k)_b$ and the exchange $(u_1/u_2)^{\frac12}\alpha_1\leftrightarrow(u_2/u_1)^{\frac12}\beta_1$ at fixed $p_i$.

For $\Gamma=\widehat{D}_{k-2},\widehat{E}_k$ there is no fugacity of $SU(2)_L$, i.e.~$u_1=u_2=u$ with $u^2=p_1p_2p_3$.
We define the index of the 6d $(1,0)$ theory on $m$ M5-branes probing $\mathbb{C}^2/\Gamma$ by
\begin{align}
\label{DEF_D}
\cI^{m\,\mathrm{M5}}_{\Gamma}(p_1,p_2,p_3;a,b)&=\Tr\,(-1)^Fp_1^{J_{12}+R}p_2^{J_{34}+R}p_3^{J_{56}+R}\,a^{F_a}b^{F_b},\qquad\Gamma=\widehat{D}_{k-2},\widehat{E}_k,
\end{align}
where $(p_1p_2p_3)^R=u^{2R}$.
Hence the states of half-integral $R$ have odd powers of $u$.
The fugacities $a$ and $b$ are those of $G_a\times G_b$, i.e.~$a=(a_1,\cdots,a_k)$ and $b=(b_1,\cdots,b_k)$ for both $SO(2k)_a\times SO(2k)_b$ and $(E_k)_a\times(E_k)_b$.
For $SO(2k)$ we write $e^{\lambda}(a)=\prod_{i=1}^ka_i^{\lambda_i}$ for a weight $\lambda=(\lambda_1,\cdots,\lambda_k)$ of $\mathfrak{so}(2k)$ in the orthonormal basis.
Then the character of the vector representation is $\chi_{\mathbf{2k}}(a)=\sum_{i=1}^k(a_i+a_i^{-1})$.
For $E_k$ we write $e^{\lambda}(a)=\prod_{J=1}^ka_J^{\lambda_J}$ for a weight $\lambda=\sum_{J=1}^k\lambda_J\omega_J$ of $\mathfrak{e}_k$ with the fundamental weights $\omega_J$.
In the same way $a^{F_a}$ and $b^{F_b}$ stand for $e^{\lambda}(a)$ and $e^{\mu}(b)$ on a state of the weights $\lambda$ and $\mu$ of $G_a\times G_b$.

\paragraph{M9-brane}
The M9-brane gives another class of 6d $(1,0)$ theories on the M5-branes, the E-string theories.
The E-string theory is originally the theory on an M5-brane near the M9-brane, the boundary of the heterotic M-theory which carries the $E_8$ gauge field \cite{Horava:1995qa,Horava:1996ma,Ganor:1996mu,Seiberg:1996vs}.
The heterotic M-theory is M-theory on an interval.
Each of its two boundaries carries the 10d vector multiplet of $E_8$.
The $248$ generators of $E_8$ are required by the cancellation of the gravitational anomaly on the boundary \cite{Horava:1995qa,Horava:1996ma}.
Near one of the boundaries the direction $\mathbb{R}$ becomes the half-line $y\ge0$, i.e.~the quotient of $\mathbb{R}$ by the reflection $y\rightarrow-y$.
The M9-brane is the boundary $y=0$ and extends along $\mathbb{C}^3$ and $\mathbb{C}^2$ (Table \ref{tab_directions}).
The distance of an M5-brane at $y$ from the M9-brane is the scalar of a tensor multiplet.
When this distance is nonzero, the low energy theory is this free tensor multiplet together with strings, the E-strings \cite{Ganor:1996mu,Seiberg:1996vs}.
The E-strings come from the M2-branes stretched between the two branes along a plane in $\mathbb{C}^3$ (Table \ref{tab_directions} and Figure \ref{fig_branes}(b)).
Their tension is proportional to the distance between the two branes.
When the M5-brane hits the M9-brane, the E-strings become tensionless.
Then the M5-brane can dissolve into an $E_8$ instanton on the M9-brane.
Hence the Higgs branch is the centered moduli space of one $E_8$ instanton \cite{Ganor:1996mu,Seiberg:1996vs}.
The M5-brane probing $\mathbb{C}^2/\widehat{D}_2$ gives the same theory in a different way.
On the tensor branch the M5-brane fractionates into two half M5-branes on the singularity.
The distance between the two half M5-branes is the scalar of the tensor multiplet.
The M2-branes stretched between them are the E-strings \cite{DelZotto:2014hpa,Gadde:2015tra}.
For the description in type IIA string theory we replace the ALE singularity $\mathbb{C}^2/\widehat{D}_2$ by the asymptotically locally flat (ALF) space of type $D_4$.
The two spaces have the same singularity and give the same low energy theory on the M5-brane.
Far from the singularity the ALF space has a circle of constant radius.
The ALE singularity is the limit in which this radius becomes infinite.
The reduction along this circle gives an O6-plane with four D6-branes in place of the singularity \cite{Sen:1997kz}.
The M5-brane becomes an NS5-brane.
This NS5-brane splits on the O6-plane into two halves.
The E-strings are the D2-branes between the two halves \cite{Hanany:1997gh,DelZotto:2014hpa,Gadde:2015tra,Hanany:2018uhm}.
Only $SO(8)_a\times SO(8)_b$ of the D6-branes on the two sides is manifest in this description.
The full flavor symmetry of the theory is $E_8$.
A single E-string carries the current algebra of $E_8$ at level one \cite{Ganor:1996mu,Klemm:1996hh,Kim:2014dza}.
For $\mathbb{C}^2/\widehat{D}_2$ the theory on the tensor branch consists of two free tensor multiplets and the E-strings.
One of these tensor multiplets is that of the center of mass of the M5-brane.

We also consider $m$ M5-branes on the M9-brane.
Their world-volume theory consists of the E-string theory of rank $m$ \cite{Ganor:1996mu,Seiberg:1996vs} and a free 6d hypermultiplet.
The scalars of this hypermultiplet are the position of the center of mass in the directions $\mathbb{C}^2=\mathbb{R}^4$ of the M9-brane transverse to the M5-branes.
The M9-brane breaks $SO(5)$ to the rotations $SU(2)_L\times SU(2)_R$ of $\mathbb{R}^4$.
The flavor symmetry is $E_8\times SU(2)_L$.
The factor $E_8$ comes from the gauge field on the M9-brane.
The near horizon limit gives the gravity dual on $AdS_7\times S^4/\mathbb{Z}_2$ \cite{Berkooz:1998bx}.
Here the reflection $y\rightarrow-y$ acts on $S^4\subset\mathbb{C}^2\times\mathbb{R}$.
Hence $S^4/\mathbb{Z}_2$ is a hemisphere.
Its boundary is the fixed locus $S^3$ of the reflection, i.e.~the M9-brane with the $E_8$ gauge field (Figure \ref{fig_S4}(b)).
We define the index
\begin{align}
\label{DEF_M9}
\cI^{m\,\mathrm{M5}}_{\mathrm{M9}}(u_1,u_2;p_1,p_2,p_3;x)&=\Tr\,(-1)^Fp_1^{J_{12}+R}p_2^{J_{34}+R}p_3^{J_{56}+R}\Bigl(\frac{u_2}{u_1}\Bigr)^{F_L}\prod_{l=1}^8x_l^{F_l},
\end{align}
where $u_1u_2=p_1p_2p_3$ as in the definition (\ref{DEF_10}).
Here $F_l$ with $l=1,\cdots,8$ are the Cartan generators of $SO(16)\subset E_8$ which rotate the eight planes of the vector representation $\mathbf{16}$, and $x=(x_1,\cdots,x_8)$ are their fugacities.
The adjoint representation of $E_8$ decomposes as
\begin{align}
\label{E8_SO16}
\chi^{\mathfrak{e}_8}_{\mathbf{248}}(x)&=\chi^{\mathfrak{so}(16)}_{\mathbf{120}}(x)+\chi^{\mathfrak{so}(16)}_{\mathbf{128}}(x).
\end{align}
The spinor representation $\mathbf{128}$ has the weights $\prod_lx_l^{\pm\frac12}$ with an even number of the minus signs.
For $m=1$ the index (\ref{DEF_M9}) is the index of the E-string theory times that of the free 6d hypermultiplet.

\paragraph{\texorpdfstring{M9-brane and \boldmath$\mathbb{C}^2/\mathbb{Z}_k$ with even $k$}{M9-brane and C2/Zk with even k}}
The M5-branes can also lie on the intersection of the M9-brane and the singularity $\mathbb{C}^2/\mathbb{Z}_2$ of the directions $\mathbb{C}^2$ along the M9-brane.
There the 6d theory depends on the holonomy $\rho_{\infty}$ of the $E_8$ gauge field at the infinity of $\mathbb{C}^2/\mathbb{Z}_2$.
This holonomy is a homomorphism from $\mathbb{Z}_2$ to $E_8$ \cite{DelZotto:2014hpa,Mekareeya:2017jgc}.
The 6d theories for such homomorphisms are also called orbi-instantons \cite{Fazzi:2022hal}.
We take
\begin{align}
\label{rho_n}
\rho_{\infty}&=e^{i\pi\sum_{l=1}^nF_l}
\end{align}
with $n=0,2,4,6$.
The centralizer of this element in $E_8$ is $E_8$ for $n=0$, $E_7\times SU(2)$ for $n=2,6$ and $Spin(16)/\mathbb{Z}_2$ for $n=4$.
The holonomies with $n=2$ and $n=6$ are conjugate in $E_8$.
For $n=4$ the centralizer is a different subgroup $Spin(16)/\mathbb{Z}_2$ from that of the decomposition (\ref{E8_SO16}).
The 7d $SU(2)$ gauge theory on the singular locus ends on the M9-brane.
The gauge group of this 7d theory acts on the M5-branes at the intersection as a flavor symmetry $SU(2)_{\alpha}$ (Figure \ref{fig_branes}(c)).
For one M5-brane with $n=4$ the theory is the minimal conformal matter of type $(D_5,D_5)$ with the flavor symmetry $SO(20)$ \cite{Zafrir:2018hkr}.
For two M5-branes with $n=2,6$ and for three M5-branes with $n=0$ the flavor symmetries \cite{DelZotto:2014hpa,Mekareeya:2017jgc} are $E_7\times SO(7)$ and $E_8\times G_2$, respectively.
Here the number of the M5-branes is that of the tensor multiplets of the 6d theory.
We denote by $F_{\alpha}$ the Cartan generator of $SU(2)_{\alpha}$ with the eigenvalues $\pm\frac12$ on the doublet.
We define the index
\begin{align}
\label{DEF_M9Z2}
\cI^{m\,\mathrm{M5}}_{\mathrm{M9},\mathbb{Z}_2,n}(u_1,u_2;p_1,p_2,p_3;x;\alpha)&=\Tr\,(-1)^Fp_1^{J_{12}+R}p_2^{J_{34}+R}p_3^{J_{56}+R}\Bigl(\frac{u_2}{u_1}\Bigr)^{\!F_L}\prod_{l=1}^8x_l^{F_l}\alpha^{2F_{\alpha}}.
\end{align}
For the singularity $\mathbb{C}^2/\mathbb{Z}_k$ with even $k\ge4$ we take the holonomy which maps the generator of $\mathbb{Z}_k$ to the element (\ref{rho_n}) with $n=4$.
The centralizer of this element is again $Spin(16)/\mathbb{Z}_2$ \cite{Mekareeya:2017jgc}.
The 7d $SU(k)$ gauge theory on the singularity gives the flavor symmetry $SU(k)_{\alpha}$.
The group $\mathbb{Z}_k\subset SU(2)_L$ preserves the subgroup $U(1)_L$ of $SU(2)_L$ generated by $F_L$.
We define the index $\cI^{m\,\mathrm{M5}}_{\mathrm{M9},\mathbb{Z}_k,4}$ by the trace (\ref{DEF_M9Z2}) with $\alpha^{2F_{\alpha}}$ replaced by the element $\mathrm{diag}(\alpha_1,\cdots,\alpha_k)$ of $SU(k)_{\alpha}$ with $\prod_A\alpha_A=1$.
For $k=2$ it is the index (\ref{DEF_M9Z2}) with $n=4$, $\alpha_1=\alpha$ and $\alpha_2=\alpha^{-1}$.

\paragraph{Orbifolds with a reflection}
The M9-brane is the fixed locus of the reflection $y\rightarrow-y$ of $\mathbb{R}$.
We also consider the orbifolds of $\mathbb{C}^2\times\mathbb{R}$ by other finite groups which contain elements reflecting $\mathbb{R}$.
Each element of these groups acts on $\mathbb{C}^2$ as an element of $SU(2)_L$.
On $\mathbb{R}$ this element acts either trivially or as the reflection.
The rotations of $SU(2)_L$ and the reflection preserve $SU(2)_R$ and the supercharge of the index.
Hence these orbifolds also preserve $SU(2)_R$ and this supercharge.
We denote by $\Gamma$ the subgroup of the elements which act trivially on $\mathbb{R}$.
At $y\neq0$ the singularity is $\mathbb{C}^2/\Gamma$.
The elements which reflect $\mathbb{R}$ identify the two halves of its singular locus.
Hence the 7d vector multiplets on the singular locus give a single factor $G$ of the flavor symmetry.
There are two cases.

In the first case the reflection of $\mathbb{R}$ alone is an element of the group.
The group is then the product of $\mathbb{Z}_2$ and $\Gamma$.
The M5-branes lie on the intersection of the M9-brane and $\mathbb{C}^2/\Gamma$.
The holonomy $\rho_{\infty}$ of the $E_8$ gauge field is then a homomorphism from $\Gamma$ to $E_8$ \cite{Aspinwall:1997ye,DelZotto:2014hpa,Heckman:2015bfa,Mekareeya:2017jgc,Frey:2018vpw,Bao:2026hjz}.
The orbifolds with $\Gamma=\mathbb{Z}_k$ above are of this form.
For general $\Gamma$ we consider the holonomies which act on the vector representation $\mathbf{16}$ of the group $SO(16)$ of the decomposition (\ref{E8_SO16}), i.e.~those for which $\mathbf{16}$ is a representation of $\Gamma$.
For the 5d Coulomb branch integral we assume that $\Gamma$ acts trivially on the components of $\mathbf{16}$ of the weights $x_8^{\pm1}$.
We denote by $\cI^{m\,\mathrm{M5}}_{\mathrm{M9},\Gamma,\rho_{\infty}}$ the index of $m$ M5-branes for the holonomy $\rho_{\infty}$, i.e.~the trace (\ref{DEF_M9Z2}) with $\alpha^{2F_{\alpha}}$ replaced by $a^{F_a}$ for $G$.
For $\Gamma=\widehat{D}_{k-2},\widehat{E}_k$ we set $u_1=u_2=u$.
The fugacities $x_l$ are restricted to those of the commutant of $\rho_{\infty}$ in $E_8$.
For general $\Gamma$ and $\rho_{\infty}$ we define the number $m$ by the gauge group of the 5d theory (section \ref{sec_neck_refl}).
This number depends on the choice of $\rho_{\infty}$ among the conjugate elements of $E_8$ (section \ref{sec_neck_refl}).

In the second case every element which reflects $\mathbb{R}$ also acts non-trivially on $\mathbb{C}^2$.
The group is then isomorphic to a finite subgroup $\widetilde{\Gamma}$ of $SU(2)_L$ which contains $\Gamma$ as a subgroup of index two.
We denote this orbifold by $(\mathbb{C}^2\times\mathbb{R})/\widetilde{\Gamma}$.
The pairs of these groups are
\begin{align}
\label{pairs_refl}
(\widetilde{\Gamma},\Gamma)&=(\mathbb{Z}_{2k},\mathbb{Z}_k),\quad(\widehat{D}_n,\mathbb{Z}_{2n}),\quad(\widehat{D}_{2n},\widehat{D}_n),\quad(\widehat{E}_7,\widehat{E}_6)
\end{align}
with $k\ge1$ and $n\ge2$.
Here $n$ is not the label of the holonomy (\ref{rho_n}).
The elements outside $\Gamma$ fix only the origin of $\mathbb{C}^2\times\mathbb{R}$.
For $(\mathbb{Z}_2,\mathbb{Z}_1)$ the orbifold is $\mathbb{R}^5/\mathbb{Z}_2$.
The world-volume theory of $m$ M5-branes at its fixed point is the 6d $(2,0)$ theory of type $D_m$ \cite{Aharony:1998rm}.
The reduction of this theory along a circle gives the 5d $SO(2m)$ gauge theory.
For the other pairs we also define the number $m$ by a gauge group $SO(2m)$ of the 5d theory (section \ref{sec_neck_refl}).

The other pairs generalize the 6d $(2,0)$ theories of type $D$ to 6d $(1,0)$ theories whose flavor symmetries contain $G$.
We propose that these theories on the tensor branch are those of Table \ref{tab_refl}.
They satisfy the following conditions.
The number of the tensor multiplets plus the rank of the 6d gauge group is the rank of the 5d gauge group of section \ref{sec_neck_refl} without the $U(1)$ factors.
The gauge anomalies cancel.
The flavor symmetry contains $G$.
The strings on the tensor branch come from the M2-branes stretched between the M5-branes and their images.
Hence the tensor multiplets form two branches at one end, as the nodes of the Dynkin diagram of $D_m$.
\begin{table}[htbp]
\centering
\renewcommand{\arraystretch}{1.3}
\small
\begin{tabular}{l|c|l|c}
$(\widetilde{\Gamma},\Gamma)$ & $G$ & gauge algebras & $\delta$ \\ \hline
$(\mathbb{Z}_{2k},\mathbb{Z}_k)$ & $SU(k)$ & $\{\varnothing,\varnothing\},\mathfrak{su}(2),\mathfrak{su}(3),\cdots,\mathfrak{su}(k-1),\mathfrak{su}(k)^{m-k}$ & $-\frac k2$ \\
$(\widehat{D}_n,\mathbb{Z}_{2n})$ & $SU(2n)$ & $\{\mathfrak{su}(n),\mathfrak{su}(n)\},\mathfrak{su}(2n)^{m-2}$ & $-1$ \\
$(\widehat{D}_{2n},\widehat{D}_n)$ & $SO(2n+4)$ & $\{\mathfrak{su}(2),\mathfrak{su}(2)\},\mathfrak{so}(7),\mathfrak{usp}(0),\mathfrak{so}(9),\mathfrak{usp}(2),\cdots,$ & $-\frac{n+1}{2}$ \\
 & & $\quad\mathfrak{so}(2n+3),\mathfrak{usp}(2n-4),(\mathfrak{so}(2n+4),\mathfrak{usp}(2n-4))^{m-n-1}$ & \\
$(\widehat{E}_7,\widehat{E}_6)$ & $E_6$ & $\{(\mathfrak{su}(3),\varnothing),(\mathfrak{su}(3),\varnothing)\},(\mathfrak{e}_6,\varnothing,\mathfrak{su}(3),\varnothing)^{m-2}$ & $-\frac32$
\end{tabular}
\caption{The 6d theories on $m$ M5-branes at the fixed point of $(\mathbb{C}^2\times\mathbb{R})/\widetilde{\Gamma}$ on the tensor branch.
We take $m\ge\max(k,2)$, $m\ge2$, $m\ge n+1$ and $m\ge2$ in the four cases.
Each entry is a tensor multiplet with its gauge algebra.
A tensor multiplet without a gauge algebra is denoted by $\varnothing$ or by $\mathfrak{usp}(0)$.
A power is the number of the repetitions.
Successive tensor multiplets are adjacent, i.e.~the Dirac pairing of their strings is $-1$.
The Dirac pairing of a string with itself is $2$ for the first two lines and for $\mathfrak{su}(2)$ in the third line.
It is $3$ for $\mathfrak{so}(7)$ and for $\mathfrak{su}(3)$ in the last line, $4$ for the other $\mathfrak{so}$ algebras, $6$ for $\mathfrak{e}_6$ and $1$ for the $\mathfrak{usp}$ algebras and for $\varnothing$ in the last line.
The braces contain two sequences.
The last tensor multiplet of each sequence is adjacent to the entry which follows the braces.
The last entry is adjacent to the flavor symmetry $G$.
When no entry follows the braces, both sequences are adjacent to $G$.
For $k=1$ the entries after the braces are $m-2$ copies of $\varnothing$.
The last column is the M5-brane charge (\ref{delta_refl}) of the fixed point.}
\label{tab_refl}
\end{table}

The matter of these theories is the following.
In the first two lines of Table \ref{tab_refl} it consists of the bifundamental hypermultiplets of the adjacent gauge algebras.
For $(\mathbb{Z}_{2k},\mathbb{Z}_k)$ with $m>k\ge2$ the first $\mathfrak{su}(k)$ has one additional fundamental hypermultiplet.
For $(\widehat{D}_{2n},\widehat{D}_n)$ each $\mathfrak{su}(2)$ and $\mathfrak{so}(7)$ have a half-hypermultiplet in the representation $(\mathbf{2},\mathbf{8})$, where $\mathbf{8}$ is the spinor representation of $\mathfrak{so}(7)$.
The adjacent $\mathfrak{so}$ and $\mathfrak{usp}$ algebras have half-hypermultiplets in the bifundamental representation.
For $n\ge3$ the first $\mathfrak{usp}(2n-4)$ has one additional half-hypermultiplet in the fundamental representation.
For $(\widehat{E}_7,\widehat{E}_6)$ there are no charged hypermultiplets.

The tensor multiplets without gauge algebras are of two kinds.
For $(\mathbb{Z}_2,\mathbb{Z}_1)$ they are those of the 6d $(2,0)$ theory.
For $(\mathbb{Z}_{2k},\mathbb{Z}_k)$ with $k\ge2$ they are those of two 6d $(2,0)$ theories of type $A_1$.
As a 6d $(1,0)$ theory each of these two theories has a flavor symmetry $SU(2)$, which is gauged by $\mathfrak{su}(2)$.
Each of them contributes to the gauge anomaly as a 6d half-hypermultiplet in the fundamental representation of $\mathfrak{su}(2)$ \cite{Morrison:2016djb,Bhardwaj:2019hhd}.
In the last two lines of the table the tensor multiplets without gauge algebras are those of the E-string theory of rank one, in which subalgebras of $\mathfrak{e}_8$ are gauged.

The fixed point carries M5-brane charge.
For $\mathbb{R}^5/\mathbb{Z}_2$ this charge is $-\frac12$ \cite{Witten:1995em,Aharony:1998rm}.
In general we find this charge from the anomaly polynomials of the theories of Table \ref{tab_refl}.
We compute these polynomials on the tensor branch \cite{Ohmori:2014kda,Intriligator:2014eaa}.
We denote by $\mathcal{A}_{\Gamma}(Q)$ the anomaly polynomial of the theory on $Q$ M5-branes probing $\mathbb{C}^2/\Gamma$ with the free tensor multiplet of the center of mass and with the field strengths of $G_a$ and $G_b$ equal to that of $G$.
We set the background field of $SU(2)_L$ to zero.
We find that the anomaly polynomial of the theory on $m$ M5-branes at the fixed point is
\begin{align}
\label{anom_refl}
\mathcal{A}_{\widetilde{\Gamma},\Gamma}(m)&=\frac12\mathcal{A}_{\Gamma}\bigl(2(m+\delta)\bigr)+\frac{1}{|\widetilde{\Gamma}|}\sum_{g\in\widetilde{\Gamma}\setminus\Gamma}\mathcal{B}(s_g),
\\
\label{delta_refl}
\delta&=-\frac{1}{|\widetilde{\Gamma}|}\sum_{g\in\widetilde{\Gamma}\setminus\Gamma}s_g,\qquad s_g=\frac{4}{\det(1-g)}.
\end{align}
Here $|\widetilde{\Gamma}|$ is the order of $\widetilde{\Gamma}$, and $\det(1-g)$ is the determinant of the action of $1-g$ on $\mathbb{C}^2$.\footnote{We have checked the relation (\ref{anom_refl}) for $(\mathbb{Z}_{2k},\mathbb{Z}_k)$ with $k\le8$, for $(\widehat{D}_n,\mathbb{Z}_{2n})$ with $n\le5$, for $(\widehat{D}_{2n},\widehat{D}_n)$ with $n\le6$ and for $(\widehat{E}_7,\widehat{E}_6)$.}
The function $\mathcal{B}$ is the polynomial
\begin{align}
\label{anom_F}
\mathcal{B}(s)&=\frac{3s^3-7s^2+8s-2}{48}\,c_2^2+\frac{s^2+s-1}{48}\,c_2\,p_1(T)+\frac{(37s-7)\,p_1(T)^2-4(31s-1)\,p_2(T)}{5760},
\end{align}
where $c_2$ is the second Chern class of $SU(2)_R$.
We denote by $p_1(T)$ and $p_2(T)$ the Pontryagin classes of the tangent bundle $T$ of the 6d spacetime.
The first term of the relation (\ref{anom_refl}) is one half of the anomaly polynomial of $2(m+\delta)$ M5-branes on the covering space $(\mathbb{C}^2/\Gamma)\times\mathbb{R}$.
The $m$ M5-branes and their images are $2m$ of these M5-branes.
Hence $\delta$ is the M5-brane charge of the fixed point.
The second term is the contribution of the fixed point itself.
Both $\delta$ and the second term are sums over the elements outside $\Gamma$, which fix only the origin.
For $\mathbb{R}^5/\mathbb{Z}_2$ the relation (\ref{anom_refl}) was derived in \cite{Yi:2001bz} from the anomaly inflow.
In this case the second term is one half of the anomaly polynomial of a free 6d $(2,0)$ tensor multiplet.

The charge $\delta$ also follows from the resolution of $\mathbb{C}^2/\Gamma$.
The elements outside $\Gamma$ act on the product of the resolved space and $\mathbb{R}$ as an involution with isolated fixed points.
Near each of these points the quotient is $\mathbb{R}^5/\mathbb{Z}_2$ with the charge $-\frac12$.
The numbers of these points are $k$, $2$, $n+1$ and $3$ for the four classes of the pairs (\ref{pairs_refl}).
Their total charge is $\delta$ for all the pairs.

For $(\mathbb{Z}_{2k},\mathbb{Z}_k)$ with $m=k$ the gauge algebras of Table \ref{tab_refl} are those of $(\mathbb{Z}_{2k-2},\mathbb{Z}_{k-1})$ with the same $m$.
In this case the relation (\ref{anom_refl}) gives the anomaly polynomial of the theory for $(\mathbb{Z}_{2k-2},\mathbb{Z}_{k-1})$ and of $k$ free hypermultiplets.\footnote{We have checked this for $2\le k\le6$.}
Since the gauge algebras and the anomaly polynomials agree, we expect that the theory for $(\mathbb{Z}_{2k},\mathbb{Z}_k)$ with $m=k$ consists of these two parts.
The free hypermultiplets are in the fundamental representation of $G=SU(k)$.
For $k=2$ our evaluations of the index confirm this (section \ref{sec_B_refl_fix}).
In this case the first part is the 6d $(2,0)$ theory of type $D_2$, i.e.~two copies of the 6d $(2,0)$ theory of type $A_1$.

The theories of Table \ref{tab_refl} for $(\widehat{D}_n,\mathbb{Z}_{2n})$, $(\mathbb{Z}_4,\mathbb{Z}_2)$, $(\mathbb{Z}_6,\mathbb{Z}_3)$, $(\widehat{D}_4,\widehat{D}_2)$ and $(\widehat{E}_7,\widehat{E}_6)$ are among the 6d SCFTs with arbitrarily many tensor multiplets which were found from F-theory in \cite{Baume:2023onr}.
There these theories are also described by M5-branes probing $\mathbb{C}^2/\Gamma$ together with OM5-branes.
For $(\widehat{D}_n,\mathbb{Z}_{2n})$ they are the theories of NS5-branes and D6-branes at an ON$^0$-plane in type IIA string theory \cite{Hanany:1999sj,Hayashi:2015vhy}.
The theories for $(\mathbb{Z}_{2k},\mathbb{Z}_k)$ with $k\ge4$ and $m\ge5$ and for $(\widehat{D}_{2n},\widehat{D}_n)$ with $n\ge3$ are not in the classification from F-theory.
In F-theory the tensor multiplets correspond to curves in the base of an elliptically fibered Calabi-Yau threefold.
For $(\mathbb{Z}_{2k},\mathbb{Z}_k)$ the curve with $\mathfrak{su}(2)$ intersects two curves without gauge algebras.
In this case the matter at the intersection of the curves with $\mathfrak{su}(2)$ and $\mathfrak{su}(3)$ is in the representation $(\mathbf{2}\oplus\mathbf{1},\mathbf{3})$ instead of $(\mathbf{2},\mathbf{3})$ \cite{Morrison:2016djb}.
This matter contains three of the six fundamental hypermultiplets of $\mathfrak{su}(3)$.
The other three are not enough for a bifundamental hypermultiplet of $\mathfrak{su}(3)\oplus\mathfrak{su}(4)$.
Hence in this case $\mathfrak{su}(4)$ cannot follow $\mathfrak{su}(3)$ in F-theory \cite{Morrison:2016djb,Baume:2023onr}.
No explanation in field theory of the representation $(\mathbf{2}\oplus\mathbf{1},\mathbf{3})$ was found in \cite{Morrison:2016djb}.
For $(\widehat{D}_{2n},\widehat{D}_n)$ only the theories with $n=2$ were found from F-theory \cite{Baume:2023onr}.

In M-theory all the pairs (\ref{pairs_refl}) are on the same footing.
However, the cancellation of the anomalies on the tensor branch does not prove that a 6d SCFT exists.
Hence we conjecture the existence of the theories which are not in the classification.
The following results support this conjecture.
\begin{itemize}
\item The M5-brane charge $\delta$ of the fixed point which follows from their anomaly polynomials is that of the resolved space.
\item The theories for $(\mathbb{Z}_2,\mathbb{Z}_1)$, $(\mathbb{Z}_4,\mathbb{Z}_2)$, $(\mathbb{Z}_6,\mathbb{Z}_3)$ and $(\widehat{D}_4,\widehat{D}_2)$ determine the cubic polynomial $\mathcal{B}$.
With this polynomial the relation (\ref{anom_refl}) also holds for the theories which are not in the classification.
\item In our evaluations the index for $(\mathbb{Z}_6,\mathbb{Z}_3)$ with $m=4$ contains the currents of the flavor symmetry $SU(4)$ of four fundamental hypermultiplets of $\mathfrak{su}(3)$ (section \ref{sec_B_refl_fix}).
Hence the theory has the flavor currents to which the gauge algebra $\mathfrak{su}(4)$ of the next tensor multiplet would couple.
\item In our evaluations the index for $(\mathbb{Z}_8,\mathbb{Z}_4)$ with $m=5$ has the flavor symmetry $SU(5)$ expected from Table \ref{tab_refl} (section \ref{sec_B_refl_fix}).
\end{itemize}

The commutant of $\widetilde{\Gamma}$ in $SU(2)_L$ is $U(1)_L$ for $(\mathbb{Z}_{2k},\mathbb{Z}_k)$ with $k\ge2$ and the center of $SU(2)_L$ for the other 6d $(1,0)$ theories.
We define the index of the 6d theory on $m$ M5-branes at the fixed point of $(\mathbb{C}^2\times\mathbb{R})/\widetilde{\Gamma}$ by
\begin{align}
\label{DEF_refl}
\cI^{m\,\mathrm{M5}}_{\widetilde{\Gamma},\Gamma}(u_1,u_2;p_1,p_2,p_3;a)&=\Tr\,(-1)^Fp_1^{J_{12}+R}p_2^{J_{34}+R}p_3^{J_{56}+R}\Bigl(\frac{u_2}{u_1}\Bigr)^{F_L}a^{F_a}.
\end{align}
Here $u_1u_2=p_1p_2p_3$.
We set $u_1=u_2=u$ when there is no fugacity of $SU(2)_L$.
The fugacities $a$ are those of $G$ in the notation above.
For $G=SU(k)$ we also write $\alpha$ for $a$.
There is no tensor multiplet of the center of mass, since the M5-branes do not move freely along $\mathbb{R}$.

We next review the known results for $m=1$ and for large $m$.
We also indicate the sections in which we obtain the results which are not known.
We then introduce the specializations of the fugacities.

\subsubsection{\texorpdfstring{$m=1$}{m=1}}
\label{sec_M5_m1}
For $\Gamma=\mathbb{Z}_k$ and $m=1$ the theory is free.
Its index is
\begin{align}
\label{free_10}
\cI^{1\,\mathrm{M5}}_{\mathbb{Z}_k}&=\PE\left[\frac{\overbrace{-e_2(\mathbf{p})+e_3(\mathbf{p})}^{\text{6d tensor multiplet}}+\overbrace{u_1\chi_{\mathbf{k}}(\alpha)\chi_{\bar{\mathbf{k}}}(\beta)+u_2\chi_{\bar{\mathbf{k}}}(\alpha)\chi_{\mathbf{k}}(\beta)}^{\text{6d bifundamental hypermultiplet}}}{(1-p_1)(1-p_2)(1-p_3)}\right].
\end{align}
The two complex scalars of the 6d hypermultiplet have the weights $u_1\alpha_A/\beta_B$ and $u_2\beta_B/\alpha_A$.
For $k=1$ this is the index of the free $(2,0)$ tensor multiplet.

For $\Gamma=\widehat{D}_{k-2},\widehat{E}_k$ and $m=1$ the minimal conformal matter is interacting.
Its index is written formally as an integral over the tensor branch of the product of three partition functions on $\mathbb{R}^4\times T^2$ from the three fixed points of the base $\mathbb{CP}^2$ of $S^5$.
These partition functions are the topological string amplitudes on the elliptic Calabi-Yau threefold.
The amplitudes are the sums of the elliptic genera of the strings on the tensor branch \cite{Lockhart:2012vp,Kim:2014dza}.
The Cardy limit of the index is determined by the anomaly polynomial \cite{DiPietro:2014bca,Nahmgoong:2019hko,Chang:2019uag,Lee:2020rns,Ohmori:2021dzb}.
The expansion of the index in the fugacities was obtained recently from the \textit{Kim-Razamat formula} for the E-string theory and for the minimal conformal matter of type $(D_5,D_5)$ \cite{Kim:2026tej} (section \ref{sec_KR}).
We obtain its first terms from the 5d Coulomb branch integral (sections \ref{sec_B_D} and \ref{sec_B_E}).
For the E-string theory the Higgsed Nekrasov partition function for the M9-brane also gives the index as a sum of the elliptic genera (section \ref{sec_B_D}).
The Higgs branch is known for $\widehat{D}_{k-2}$ \cite{Hanany:2018uhm}.
For $\widehat{D}_2$ it is the centered moduli space of one $E_8$ instanton \cite{Ganor:1996mu,Seiberg:1996vs}.
The Hilbert series of this moduli space is given in \cite{Benvenuti:2010pq}.
A magnetic quiver of a 6d theory is a 3d $\mathcal{N}=4$ quiver gauge theory whose Coulomb branch is the Higgs branch of the 6d theory \cite{Cabrera:2019izd}.
For $\widehat{E}_6$ the first terms of the Hilbert series of the Higgs branch follow from the magnetic quiver proposed in \cite{Bennett:2024llh}.

For the M9-brane and $m=1$ the free 6d hypermultiplet of the center of mass in the index (\ref{DEF_M9}) has two complex scalars of the weights $u_1$ and $u_2$.
The symmetry $SU(2)_L$ acts only on this hypermultiplet.
Since the theory on one M5-brane probing $\mathbb{C}^2/\widehat{D}_2$ consists of the E-string theory and the free tensor multiplet, we expect
\begin{align}
\label{m1_M9}
\cI^{1\,\mathrm{M5}}_{\mathrm{M9}}\,\cI^{\textrm{6d $(1,0)$ tensor}}&=\cI^{\textrm{6d $(1,0)$ hyp}}(u_1)\,\cI^{1\,\mathrm{M5}}_{\widehat{D}_2}
\end{align}
with the fugacities $x=(a_1,\cdots,a_4,b_1,\cdots,b_4)$ of $SO(8)_a\times SO(8)_b\subset SO(16)$.
The Higgs branch is the product of $\mathbb{C}^2$ and the Higgs branch for $\widehat{D}_2$.
We obtain the first terms of this index from both formulas for the M9-brane (sections \ref{sec_A_M9_prop} and \ref{sec_B_M9}).

For one M5-brane on the intersection of the M9-brane and $\mathbb{C}^2/\mathbb{Z}_k$ with even $k$ and with the holonomy given by the element (\ref{rho_n}) with $n=4$ the theory is the minimal conformal matter of type $(D_{\frac k2+4},D_{\frac k2+4})$ \cite{DelZotto:2014hpa,Mekareeya:2017jgc,Zafrir:2018hkr}.
Its tensor branch is described by the 6d $USp(k)$ gauge theory with $k+8$ flavors.
Its flavor symmetry is $SO(2k+16)$.
This theory is also that on one M5-brane probing $\mathbb{C}^2/\widehat{D}_{\frac k2+2}$ without the free tensor multiplet.
Hence we expect
\begin{align}
\label{m1_M9Z2N}
\cI^{1\,\mathrm{M5}}_{\mathrm{M9},\mathbb{Z}_k,4}\,\cI^{\textrm{6d $(1,0)$ tensor}}&=\cI^{1\,\mathrm{M5}}_{\widehat{D}_{\frac k2+2}},
\end{align}
where the fugacities of $Spin(16)/\mathbb{Z}_2\times SU(k)_{\alpha}\times U(1)_L$ and those of $SO(k+8)_a\times SO(k+8)_b$ parametrize a common maximal torus of $SO(2k+16)$.
The Higgs branch is that for $\widehat{D}_{\frac k2+2}$.
We obtain the first terms of this index from both formulas for this intersection (sections \ref{sec_A_M9Zk_prop} and \ref{sec_B_M9Z2}).

\subsubsection{\texorpdfstring{Large $m$ limit}{Large m limit}}
\label{sec_M5_dual}
From the gravity dual we expect that in the large $m$ limit the index (\ref{DEF_10}) becomes the index of the supergravity on $AdS_7\times S^4/\mathbb{Z}_k$ \cite{Fujiwara:2021xgu} multiplied by that of the free tensor multiplet.
This product is the index of the Kaluza-Klein modes and of the 7d vector multiplets of $SU(k)_a\times SU(k)_b$ at the two fixed points of $S^4/\mathbb{Z}_k$,
\begin{subequations}
\label{grav_Zk}
\begin{align}
\cI^{AdS_7\times S^4/\mathbb{Z}_k}&=\PE\left[\frac{\overbrace{H_{\mathbb{C}^2/\mathbb{Z}_k}\prod_{i<j}(1-p_ip_j)-1+e_3(\mathbf{p})}^{\text{Kaluza-Klein modes}}+\overbrace{e_3(\mathbf{p})\bigl(\chi_{\mathrm{adj}}(\alpha)+\chi_{\mathrm{adj}}(\beta)\bigr)}^{\text{7d vector multiplets}}}{(1-p_1)(1-p_2)(1-p_3)}\right],\\
\label{grav_Zk_KK}
H_{\mathbb{C}^2/\mathbb{Z}_k}&=\frac{1-e_3(\mathbf{p})^k}{\bigl(1-e_3(\mathbf{p})\bigr)(1-u_1^k)(1-u_2^k)}.
\end{align}
\end{subequations}
Here $H_{\mathbb{C}^2/\mathbb{Z}_k}$ is the Hilbert series of the holomorphic functions on $\mathbb{C}^2/\mathbb{Z}_k$, where the coordinates of $\mathbb{C}^2$ have the weights $u_1$ and $u_2$.
These functions are generated by those of the weights $u_1^k$, $u_2^k$ and $u_1u_2$ with a relation of the weight $e_3(\mathbf{p})^k$.
For $k=1$ the exponent is the single-particle index $i^{AdS_7\times S^4}$ of the supergravity on $AdS_7\times S^4$ including the free tensor multiplet \cite{Bhattacharya:2008zy,Okazaki:2026gwj}.
For $k\ge2$ the Kaluza-Klein modes are those of them which are invariant under $\mathbb{Z}_k$, i.e.~the terms whose powers of $u_1$ and $u_2$ differ by multiples of $k$.
Since $u_1u_2=e_3(\mathbf{p})$, this projection acts only on the Hilbert series $\frac{1}{(1-u_1)(1-u_2)}$ of $\mathbb{C}^2$.
For $k=1$ the index (\ref{grav_Zk}) is the large $m$ limit of the index of the 6d $(2,0)$ theory.
In the following we call the index (\ref{grav_Zk}), which includes the free multiplet of the center of mass, the index of the supergravity.
We use the same convention for the other singularities.

For $m\ge2$ the index was computed in \cite{Fujiwara:2021xgu} from the supergravity on $AdS_7\times S^4/\mathbb{Z}_k$ and from the M2-branes wrapped once on the two-cycles of $S^4/\mathbb{Z}_k$ (Figure \ref{fig_S4}(a)).
The weights of these M2-branes contain $u_1^m$ or $u_2^m$.
The result is expected to be exact below the order at which the M2-branes wrapped twice contribute.
We use the grading in which $p_i$ have the degree $2$ and $u_1$ and $u_2$ have the degree $3$.\footnote{The variables of \cite{Fujiwara:2021xgu} are related to ours by $p_i=q^{\frac43}y_i$, $u_1=q^2u$ and $u_2=q^2u^{-1}$ with $y_1y_2y_3=1$.
Hence the degree is three halves of the power of $q$.
The index of \cite{Fujiwara:2021xgu} does not contain the free tensor multiplet.
We compare our formulas with it multiplied by the index (\ref{tensor}) of this multiplet.}
In this grading this order is the degree $6m$.
We count the degree by the powers of a parameter $\varepsilon$, i.e.~$p_i=\mathcal{O}(\varepsilon^2)$ and $u_1,u_2=\mathcal{O}(\varepsilon^3)$.
Then $\mathcal{O}(\varepsilon^d)$ stands for the terms of the degrees at least $d$.
The first two terms from the degree $6m$ are given in \cite{Choi:2026ueu} for $m=2,3$ with $k=2,3$.
For $m=2$ with $k=2,3,4$ the index was obtained beyond the degree $6m$ from the Kim-Razamat formula \cite{Kim:2026tej} (section \ref{sec_KR}).
From the Higgsed Nekrasov partition function we obtain the giant graviton expansion in terms of these M2-branes (section \ref{sec_M2}).

Consider the M5-branes probing $\mathbb{C}^2/\Gamma$ with $\Gamma=\widehat{D}_{k-2},\widehat{E}_k$.
In the same way we expect that in the large $m$ limit the indices $\cI^{m\,\mathrm{M5}}_{\widehat{D}_{k-2}}$ and $\cI^{m\,\mathrm{M5}}_{\widehat{E}_k}$ become the index of the supergravity on $AdS_7\times S^4/\Gamma$ multiplied by that of the free tensor multiplet.
To our knowledge this index has not been written in the literature.
We write it in section \ref{sec_B_D} as a generalization of the index of \cite{Fujiwara:2021xgu} for $\mathbb{Z}_k$.
We compare this index with the 5d Coulomb branch integral in sections \ref{sec_B_D} and \ref{sec_B_E}.
We discuss the contributions of the M2-branes beyond this index in section \ref{sec_M2_DE}.

For the M5-branes on the M9-brane we expect that in the large $m$ limit the index (\ref{DEF_M9}) becomes the index of the supergravity on $AdS_7\times S^4/\mathbb{Z}_2$ \cite{Berkooz:1998bx} multiplied by that of the free 6d hypermultiplet of the center of mass.
The short multiplets of this supergravity were identified in \cite{Gimon:1999yu}.
They come from the Kaluza-Klein modes invariant under the reflection and from those of the 10d vector multiplet of $E_8$ on the fixed locus $S^3$.
To our knowledge their index has not been written in the literature.
We write it in section \ref{sec_A_M9_prop} in the same way as the index of \cite{Fujiwara:2021xgu} for $\mathbb{Z}_k$ and compare it with both formulas in sections \ref{sec_A_M9_prop} and \ref{sec_B_largem}.
Beyond the supergravity we expect the contributions of the wrapped M2-branes ending on the M9-brane (Figure \ref{fig_S4}(b)).
The weights of these M2-branes contain $u_1^m$ or $u_2^m$.
We discuss their contributions in section \ref{sec_M2_M9}.

For the M5-branes on the intersections of the M9-brane and $\mathbb{C}^2/\Gamma$ and for those at the fixed points of $(\mathbb{C}^2\times\mathbb{R})/\widetilde{\Gamma}$ we expect in the same way that the indices become those of the supergravity on $AdS_7\times S^4/(\mathbb{Z}_2\times\Gamma)$ and $AdS_7\times S^4/\widetilde{\Gamma}$, respectively.
We write these indices in section \ref{sec_B_largem}.
There we also study the large $m$ limit of the 5d Coulomb branch integral and compare the indices at finite $m$ with those of the supergravity.

\subsubsection{Special fugacity limits}
\label{sec_limits}
We introduce the specializations of the fugacities which simplify the index and relate it to the Higgs branch.
We illustrate these specializations with the indices for $m=1$ and for large $m$.
For $\Gamma=\mathbb{Z}_k$ and for the M9-brane we take the limits $p_i\rightarrow0$ with $u_2$ fixed.
Then $u_1=p_1p_2p_3/u_2\rightarrow0$.
The weight in the definition (\ref{DEF_10}) is $u_2^{R_{34}-R_{12}}p_1^{J_{12}+R_{12}}p_2^{J_{34}+R_{12}}p_3^{J_{56}+R_{12}}$.
Hence the limit $p_i\rightarrow0$ keeps only the states with the vanishing exponent of $p_i$, provided that these exponents are non-negative.
This is the case for the free 6d multiplets and the index (\ref{grav_Zk}).
For $\Gamma=\widehat{D}_{k-2},\widehat{E}_k$ the fugacities are $u_1=u_2=u$.
Hence the limits $p_i\rightarrow0$ also send $u$ to zero.
As for the 6d $(2,0)$ theory with $u_1$ and $u_2$ exchanged \cite{Okazaki:2026gwj}, we give these limits the following names.

\paragraph{Refined twisted limit}
For $p_3\rightarrow0$ only the states with $J_{56}+R_{12}=0$ contribute.
We call this limit the \textit{refined twisted limit}.
In this limit the free index (\ref{free_10}) and the index (\ref{grav_Zk}) of the supergravity become
\begin{align}
\label{lim_rt_ex}
\cI^{1\,\mathrm{M5}}_{\mathbb{Z}_k}\Bigr|_{p_3=0}&=\PE\left[\frac{u_2\chi_{\bar{\mathbf{k}}}(\alpha)\chi_{\mathbf{k}}(\beta)-p_1p_2}{(1-p_1)(1-p_2)}\right],
\\
\label{lim_rt_grav}
\cI^{AdS_7\times S^4/\mathbb{Z}_k}\Bigr|_{p_3=0}&=\PE\left[\frac{u_2^k-p_1p_2}{(1-u_2^k)(1-p_1)(1-p_2)}\right].
\end{align}
The scalars of the weight $u_2$ in the 6d hypermultiplet and the Kaluza-Klein modes of the weights $u_2^{kn}$ with $n\ge1$ are accompanied by their descendants with the weight $\frac{1}{(1-p_1)(1-p_2)}$.
The letter $-p_1p_2$ comes from the fermion of the free 6d tensor multiplet.

\paragraph{Twisted limit}
For $p_2,p_3\rightarrow0$ only the states with $J_{34}+R_{12}=J_{56}+R_{12}=0$ contribute.
We call this limit the \textit{twisted limit}.
The refined twisted limit refines this limit by the fugacity $p_2$.
In this limit the indices (\ref{lim_rt_ex}) and (\ref{lim_rt_grav}) become $\PE\bigl[u_2\chi_{\bar{\mathbf{k}}}(\alpha)\chi_{\mathbf{k}}(\beta)/(1-p_1)\bigr]$ and $\PE\bigl[u_2^k/((1-u_2^k)(1-p_1))\bigr]$.

\paragraph{Half-BPS limit}
For $p_1,p_2,p_3\rightarrow0$ only the states with $J_{12}+R_{12}=J_{34}+R_{12}=J_{56}+R_{12}=0$ contribute, with the weights $u_2^{R_{34}-R_{12}}$.
They include the holomorphic functions on the Higgs branch with $R_{12}=0$, i.e.~those of the scalars of the weight $u_2$ in the 6d hypermultiplets.
The states with $R_{12}=0$ are annihilated by the four supercharges with $R_{12}=R_{34}=\frac12$, half of the eight Poincar\'e supercharges of the 6d $(1,0)$ superconformal algebra.
Unlike for the 6d $(2,0)$ theory, the unitarity bounds of the 6d $(1,0)$ algebra \cite{Buican:2016hpb,Cordova:2016emh} allow the states with $R_{12}<0$ in this limit.
Nevertheless, the limit of the Higgsed Nekrasov partition function for $\mathbb{C}^2/\mathbb{Z}_k$ is the Hilbert series of the holomorphic functions with $R_{12}=0$ (section \ref{sec_A_prop}).
The same holds for the M9-brane in all our evaluations (section \ref{sec_A_M9_prop}).
In this limit the indices (\ref{lim_rt_ex}) and (\ref{lim_rt_grav}) become
\begin{align}
\label{lim_half_ex}
\cI^{1\,\mathrm{M5}}_{\mathbb{Z}_k}\Bigr|_{p_1=p_2=p_3=0}&=\PE\bigl[u_2\chi_{\bar{\mathbf{k}}}(\alpha)\chi_{\mathbf{k}}(\beta)\bigr],
\\
\label{lim_half_grav}
\cI^{AdS_7\times S^4/\mathbb{Z}_k}\Bigr|_{p_1=p_2=p_3=0}&=\prod_{n=1}^{\infty}\frac{1}{1-u_2^{kn}}.
\end{align}
The first is the Hilbert series of the holomorphic functions of the $k^2$ scalars of the weight $u_2$.
The second keeps the letters of the half-BPS index $\prod_{n\ge1}(1-u_2^n)^{-1}$ of the 6d $(2,0)$ theory for large $m$ \cite{Bhattacharya:2008zy,Okazaki:2026gwj} which are invariant under $\mathbb{Z}_k$.

\paragraph{Higgs branch specialization}
We next specialize the fugacities so that the index can be compared with the Hilbert series of the Higgs branch.
For all $\Gamma$ we write the index at general fugacities as
\begin{align}
\label{N_def}
\cI^{m\,\mathrm{M5}}_{\Gamma}&=\cI^{\textrm{6d $(1,0)$ tensor}}\,\PE\left[\frac{N^{(m)}_{\Gamma}}{(1-p_1)(1-p_2)(1-p_3)}\right].
\end{align}
This relation defines the numerator $N^{(m)}_{\Gamma}$ as a function of all the fugacities.
For example, for $\Gamma=\mathbb{Z}_k$ and $m=1$ the free index (\ref{free_10}) gives $N^{(1)}_{\mathbb{Z}_k}=u_1\chi_{\mathbf{k}}(\alpha)\chi_{\bar{\mathbf{k}}}(\beta)+u_2\chi_{\bar{\mathbf{k}}}(\alpha)\chi_{\mathbf{k}}(\beta)$.
We then evaluate $N^{(m)}_{\Gamma}$ at the points
\begin{align}
\label{Higgs_points}
(p_1,p_2,p_3)&=e_3(\mathbf{p})^{\frac13}\bigl(1,e^{\frac{2\pi i}{3}},e^{\frac{4\pi i}{3}}\bigr),
\end{align}
with $u_1u_2=e_3(\mathbf{p})$ for $\Gamma=\mathbb{Z}_k$ and $u^2=e_3(\mathbf{p})$ for $\Gamma=\widehat{D}_{k-2},\widehat{E}_k$.
At these points $e_1(\mathbf{p})=e_2(\mathbf{p})=0$ and $(1-p_1)(1-p_2)(1-p_3)=1-e_3(\mathbf{p})$.
Hence the letters of $N^{(m)}_{\Gamma}$ with the factors $e_1(\mathbf{p})$ or $e_2(\mathbf{p})$, e.g.~$e_1(\mathbf{p})e_3(\mathbf{p})$, vanish.
The numerator counts the letters without their derivatives.
The derivatives give the denominator $1-e_3(\mathbf{p})$.
We compare $N^{(m)}_{\Gamma}$ at these points with the plethystic logarithm of the Hilbert series of the Higgs branch at the conformal point.
In this Hilbert series a holomorphic function with the charges $R_{12}$ and $R_{34}$ has the weight $u_1^{R_{12}}u_2^{R_{34}}$, i.e.~$u^{2R}$ for $\Gamma=\widehat{D}_{k-2},\widehat{E}_k$.
We call this evaluation the \textit{Higgs branch specialization}.
For example, the numerator $N^{(1)}_{\mathbb{Z}_k}$ does not change at these points.
This numerator is the plethystic logarithm of the Hilbert series of the Higgs branch $\mathbb{H}^{k^2}$ of the free 6d hypermultiplets.
In general the two functions are not identical.
At higher orders the numerator can also contain letters of $e_3(\mathbf{p})$ which are absent in the plethystic logarithm of the Hilbert series.
For example, for $k=1$ and $m\rightarrow\infty$ the lowest of these letters is $-(u_1u_2)^2$.

\subsection{5d gauge theories}
\label{sec_neck}
In this subsection we describe the 5d gauge theories on the D4-branes.
We write the two formulas in terms of these theories.
The reduction of the 6d $(1,0)$ theory on $m$ M5-branes probing $\mathbb{C}^2/\Gamma$ along a circle which commutes with $\Gamma$ gives the 5d theory on $m$ D4-branes probing $\mathbb{C}^2/\Gamma$.
The reductions of 6d $(1,0)$ theories along a circle to 5d gauge theories were studied in \cite{Haghighat:2013tka,Zafrir:2015rga,Ohmori:2015tka}.
For the 6d theory on $S^1\times\mathbb{R}^{1,4}$ in place of $\mathbb{C}^3$, M-theory on the circle $S^1$ is type IIA string theory.
In this theory the M5-branes become D4-branes along $\mathbb{R}^{1,4}$ (Table \ref{tab_IIA}).
The circle $S^1$ translates along the M5-branes.
Hence it acts freely and has a constant radius.
The circles of the two formulas rotate $S^5$.
They also act freely away from their fixed loci.
Away from the fixed loci the reductions are locally those along $S^1$.
The momentum along $S^1$ becomes the charge of the D0-branes.
The D0-branes are the instantons of the 5d gauge theory on the D4-branes \cite{Douglas:1995bn,Douglas:2010iu,Lambert:2010iw,Kim:2011mv}.
The M2-branes wrapped on $S^1$ become F1-strings.
The 5d gauge coupling squared is proportional to the radius of $S^1$.
The masses of the instantons are inversely proportional to this coupling squared.
Hence they are those of the Kaluza-Klein modes along $S^1$ \cite{Douglas:2010iu,Lambert:2010iw}.
The D0-branes and the F1-strings extend along the time direction of $\mathbb{R}^{1,4}$.
The positions of the D4-branes in $\mathbb{R}$ and $\mathbb{C}^2$ are the scalars of the vector multiplets and of the hypermultiplets of the 5d gauge theory.

\begin{figure}[htbp]
\centering
\begin{tikzpicture}[scale=0.9,>=stealth]
\begin{scope}
\draw[gray!70] (-1.7,0) -- (1.7,0);
\draw[gray!70] (0,-1.7) -- (0,1.7);
\node[anchor=south west] at (1.05,1.25) {\small $\mathbb{C}^2$};
\draw[dashed,gray] (0,0) circle (1.2);
\fill[gray!60] (0,0) circle (3pt);
\foreach \t in {110,200,290} {\draw[thick,fill=white] (\t:1.2) circle (2.6pt);}
\fill (20:1.2) circle (2.6pt);
\node[anchor=west] at (20:1.3) {D4};
\draw[->,thick,gray] (32:0.62) arc (32:98:0.62);
\node at (65:0.88) {\scriptsize $\mathbb{Z}_k$};
\node at (0,-2.6) {(a)};
\end{scope}
\begin{scope}[xshift=4.6cm]
\draw[line width=3pt,gray!60] (-0.4,-0.6) -- (4.2,-0.6);
\draw[->] (4.2,-0.6) -- (4.6,-0.6) node[right] {\small $\mathbb{R}$};
\draw[->] (-0.4,-0.6) -- (-0.4,1.1) node[above] {\small $\mathbb{C}^2/\mathbb{Z}_3$};
\foreach \x/\l in {0.2/0,0.8/1,1.4/2,2.1/0,2.8/2,3.6/1} {\fill (\x,-0.6) circle (2.6pt); \node[below] at (\x,-0.72) {\small $\l$};}
\node at (1.9,-2.6) {(b)};
\end{scope}
\end{tikzpicture}
\caption{The D4-branes probing $\mathbb{C}^2/\Gamma$. (a) A D4-brane (black) and its images (white) on the covering space $\mathbb{C}^2$ of $\mathbb{C}^2/\mathbb{Z}_k$ for $k=4$, where the gray dot is the singularity. (b) The fractional D4-branes on the singular locus (gray) for $\Gamma=\mathbb{Z}_3$ and $m=2$, where the numbers are their types $I$, i.e.~the nodes of the affine Dynkin diagram. The two fractional D4-branes of each type $I$ give $U(2)$ of the node $I$. Their positions in $\mathbb{R}$ are its Coulomb branch parameters.}
\label{fig_fractional}
\end{figure}
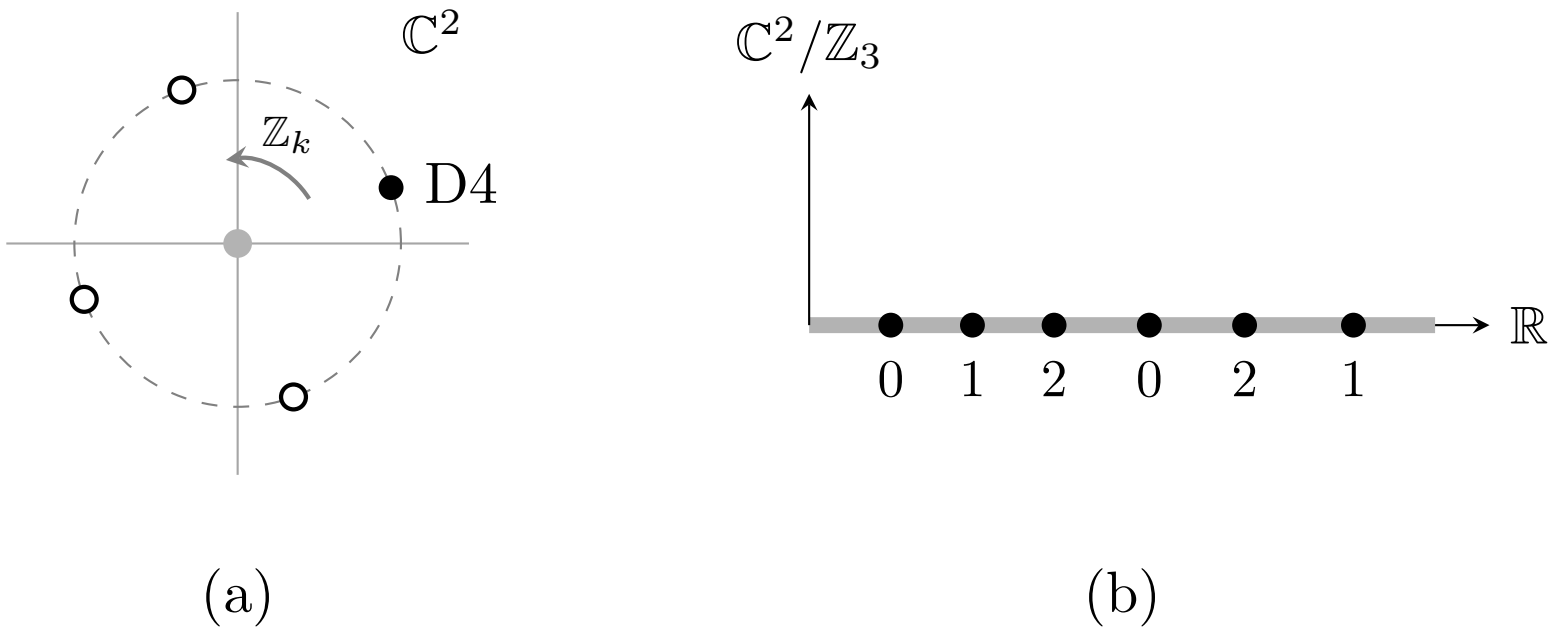

The 5d $\mathcal{N}=1^*$ $U(N)$ gauge theory is the 5d $\mathcal{N}=1$ $U(N)$ gauge theory with a hypermultiplet in the adjoint representation.
It is the maximally supersymmetric Yang-Mills theory on $N$ D4-branes with the mass of the adjoint hypermultiplet.
This mass preserves eight of the sixteen supercharges.
On the covering space $\mathbb{C}^2$ of $\mathbb{C}^2/\Gamma$ a D4-brane away from the singularity has $|\Gamma|-1$ images (Figure \ref{fig_fractional}(a)).
The Chan-Paton factors of the $m$ D4-branes therefore span $\mathbb{C}^m\otimes\mathcal{R}_{\mathrm{reg}}$ with the regular representation $\mathcal{R}_{\mathrm{reg}}$ of $\Gamma$.
Hence the 5d theory is the $\Gamma$ projection of the 5d $\mathcal{N}=1^*$ $U(|\Gamma|m)$ gauge theory \cite{Douglas:1996sw,Johnson:1996py}.
The $U(|\Gamma|m)$ gauge theory describes the 6d $(2,0)$ theory on $|\Gamma|m$ M5-branes.
We label the irreducible representations $\mathcal{R}_I$ of $\Gamma$ by the nodes $I$ of the affine Dynkin diagram of its type through the McKay correspondence \cite{MR604577}.
We call the dimensions $d_I$ of $\mathcal{R}_I$ the \textit{marks}.
The group $\Gamma$ acts on the Chan-Paton factors through $\mathcal{R}_{\mathrm{reg}}$ and on the two complex scalars of the adjoint hypermultiplet as the doublet $\mathbf{2}$ of $SU(2)_L$.
By Schur's lemma the components of the vector multiplet invariant under $\Gamma$ give $U(md_I)$.
The components of the adjoint hypermultiplet invariant under $\Gamma$ give the bifundamental hypermultiplets of the pairs of nodes $I$ and $J$ with $\mathcal{R}_J\subset\mathcal{R}_I\otimes\mathbf{2}$.
By the McKay correspondence these pairs are joined by the edges of the affine Dynkin diagram \cite{MR604577,Douglas:1996sw,Johnson:1996py}.
Hence the $\Gamma$ projection is the 5d $\mathcal{N}=1$ quiver gauge theory of this diagram.
Its node $I$ carries $U(md_I)$.
Its edges carry the bifundamental hypermultiplets.

Since $\mathcal{R}_{\mathrm{reg}}=\bigoplus_Id_I\mathcal{R}_I$, a D4-brane at the singularity splits into the fractional D4-branes, $d_I$ of each type $I$.
Those of the types $I\neq0$ are the D6-branes wrapped on the vanishing two-cycles of $\mathbb{C}^2/\Gamma$ with the B-field.
The affine node $I=0$ corresponds to the trivial representation.
The fractional D4-brane of this type is a D6-brane wrapped on minus the sum of these cycles weighted by $d_I$ with a unit of the flux of its gauge field \cite{Douglas:1996xg,Diaconescu:1997br}.
The $md_I$ fractional D4-branes of the type $I$ give $U(md_I)$ (Figure \ref{fig_fractional}(b)).
Their positions in $\mathbb{R}$ on the singular locus are the Coulomb branch parameters of the node $I$.
The D4-branes away from the singularity parametrize the Higgs branch.
In the same way the D0-branes at the singularity split into the fractional D0-branes, the instantons of the nodes.
\begin{table}[htbp]
\centering
\begin{tabular}{l|ccccc|cccc|c}
 & \multicolumn{5}{c|}{$\mathbb{R}^{1,4}$} & \multicolumn{4}{c|}{$\mathbb{C}^2$} & $\mathbb{R}$ \\ \hline
D4-branes & $\scriptstyle\bigcirc$ & $\scriptstyle\bigcirc$ & $\scriptstyle\bigcirc$ & $\scriptstyle\bigcirc$ & $\scriptstyle\bigcirc$ & $\times$ & $\times$ & $\times$ & $\times$ & $\times$ \\
O8-plane and D8-branes & $\scriptstyle\bigcirc$ & $\scriptstyle\bigcirc$ & $\scriptstyle\bigcirc$ & $\scriptstyle\bigcirc$ & $\scriptstyle\bigcirc$ & $\scriptstyle\bigcirc$ & $\scriptstyle\bigcirc$ & $\scriptstyle\bigcirc$ & $\scriptstyle\bigcirc$ & $\times$ \\
D0-branes & $\scriptstyle\bigcirc$ & $\times$ & $\times$ & $\times$ & $\times$ & $\times$ & $\times$ & $\times$ & $\times$ & $\times$ \\
F1-strings & $\scriptstyle\bigcirc$ & $\times$ & $\times$ & $\times$ & $\times$ & $\times$ & $\times$ & $\times$ & $\times$ & $\scriptstyle\bigcirc$ \\ \hline
singular locus (origin of $\mathbb{C}^2/\Gamma$) & $\scriptstyle\bigcirc$ & $\scriptstyle\bigcirc$ & $\scriptstyle\bigcirc$ & $\scriptstyle\bigcirc$ & $\scriptstyle\bigcirc$ & $\times$ & $\times$ & $\times$ & $\times$ & $\scriptstyle\bigcirc$ \\
\end{tabular}
\caption{The directions of the D4-branes, the O8-plane, the D8-branes, the D0-branes, the F1-strings and the singular locus of $\mathbb{C}^2/\Gamma$ in type IIA string theory, where $\scriptstyle\bigcirc$ and $\times$ denote the directions along and transverse to them. The singular locus lies at the origin of $\mathbb{C}^2/\Gamma$ and extends along $\mathbb{R}^{1,4}$ and $\mathbb{R}$.}
\label{tab_IIA}
\end{table}

The instanton partition functions of these quiver gauge theories are built from the factors of the Nekrasov partition function of the 5d $\mathcal{N}=1^*$ $U(m)$ gauge theory.
This partition function \cite{Nekrasov:2002qd,Nekrasov:2003rj,Kim:2011mv} is
\begin{align}
\label{Nek}
Z_m(\fq;q_1,q_2;\kappa;w)&=\sum_{\vec{\lambda}}\Bigl(\frac{\fq}{\kappa^m}\Bigr)^{|\vec{\lambda}|}
\prod_{a,b=1}^m\frac{N_{\lambda_a\lambda_b}(\kappa w_a/w_b)}{N_{\lambda_a\lambda_b}(w_a/w_b)},
\\
N_{\lambda\mu}(X)&=\prod_{s\in\lambda}\bigl(1-Xq_1^{-\ell_{\mu}(s)}q_2^{a_{\lambda}(s)+1}\bigr)\prod_{s\in\mu}\bigl(1-Xq_1^{\ell_{\lambda}(s)+1}q_2^{-a_{\mu}(s)}\bigr),
\end{align}
where the sum is over the $m$-tuples $\vec{\lambda}=(\lambda_1,\cdots,\lambda_m)$ of partitions.
We denote by $|\lambda|$ the number of the boxes of a partition $\lambda$ and write $|\vec{\lambda}|=\sum_a|\lambda_a|$.
For the box $s=(i,j)$ in the $i$-th row and the $j$-th column the arm and leg lengths with respect to a partition $\nu$ with the rows $\nu_1\ge\nu_2\ge\cdots$ are $a_{\nu}(s)=\nu_i-j$ and $\ell_{\nu}(s)=\nu^T_j-i$.
Here $\nu^T_j$ is the number of the rows of $\nu$ of length at least $j$, and $\nu_i=0$ for $i$ larger than the number of the rows.
The parameter $\kappa^{-1}$ is the exponentiated mass of the adjoint hypermultiplet.
The two complex scalars of the adjoint hypermultiplet have the weights $\kappa q_1q_2$ and $\kappa^{-1}$.
Here $q_1$ and $q_2$ are the fugacities of the rotations of the two planes of the spatial directions $\mathbb{R}^4$ of $\mathbb{R}^{1,4}$, i.e.~the $\Omega$-deformation parameters.
The parameters $w_a$ are the exponentiated Coulomb branch parameters.
The instanton fugacity is $\fq$.
The partitions label the fixed points of these rotations and of the gauge transformations on the moduli space of $U(m)$ instantons on $\mathbb{R}^4$.
The factors $N_{\lambda_a\lambda_b}$ give the contributions of the vector multiplet and of the adjoint hypermultiplet at the fixed points \cite{Nekrasov:2002qd,Nakajima:2003pg}.

\subsubsection{Circular quiver}
\label{sec_neck_A}
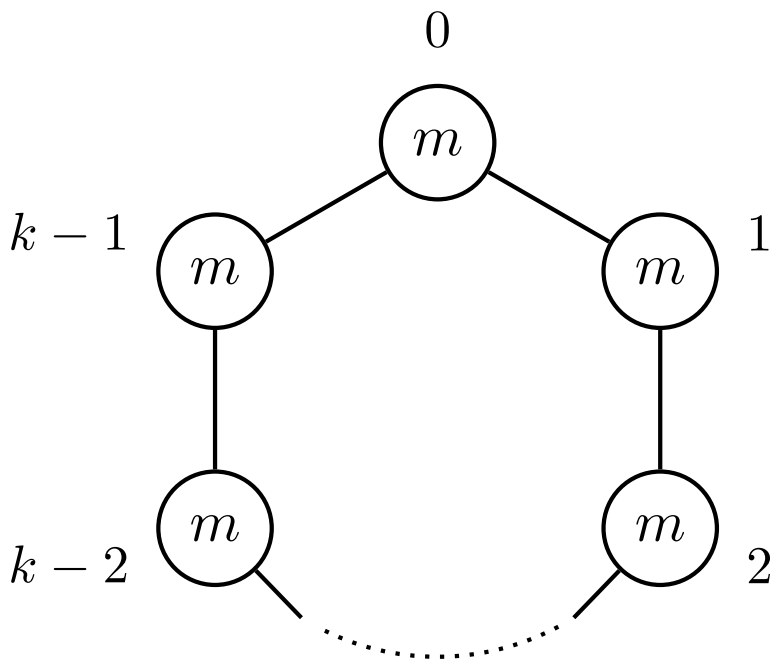
\begin{figure}[htbp]
\centering
\begin{tikzpicture}[scale=1.0]
\def\R{1.7}
\foreach \i/\ang/\lab/\anc in {0/90/0/south,1/30/1/west,2/-30/2/west,3/-150/k-2/east,4/150/k-1/east} {
  \node[draw,circle,thick,minimum size=7.5mm,inner sep=0pt] (n\i) at (\ang:\R) {$m$};
  \node[anchor=\anc] at (\ang:\R+0.5) {\small $\lab$};
}
\draw[thick] (n4) -- (n0) -- (n1) -- (n2);
\draw[thick] (n3) -- (n4);
\draw[thick] (n2) -- (-58:\R);
\draw[thick] (n3) -- (-122:\R);
\draw[thick,dotted] (-62:\R) arc (-62:-118:\R);
\end{tikzpicture}
\caption{The 5d $\mathcal{N}=1$ circular quiver gauge theory on $m$ D4-branes probing $\mathbb{C}^2/\mathbb{Z}_k$.
The circles are the gauge groups $U(m)$ of the nodes $I=0,\cdots,k-1$, and the lines are the bifundamental hypermultiplets.}
\label{fig_quiver}
\end{figure}

For $\Gamma=\mathbb{Z}_k$ all the marks are $d_I=1$.
The 5d theory is the 5d $\mathcal{N}=1$ circular quiver gauge theory with the gauge group $U(m)^k$ and the bifundamental hypermultiplets (Figure \ref{fig_quiver}), i.e.~the $\mathbb{Z}_k$ projection of the 5d $\mathcal{N}=1^*$ $U(km)$ gauge theory.
In the reductions along the circles which commute with $\mathbb{Z}_k$ the orbifold $\mathbb{Z}_k$ acts on the scalars of the weights $\kappa q_1q_2$ and $\kappa^{-1}$ with the charges $1$ and $-1$.
Hence $\kappa$ has the charge $1$ under $\mathbb{Z}_k$, while $q_1$ and $q_2$ are neutral.
We call the $km$ components of the fundamental representation of $U(km)$ the \textit{colors}.
The orbifold distributes them over the $k$ nodes $I=0,\cdots,k-1$ of the circular quiver, $m$ of them on each node.
We identify the node $I+k$ with the node $I$.
We denote by $w^{(I)}_a$ with $a=1,\cdots,m$ the Coulomb branch parameters of the node $I$.
They have the charge $I$ under $\mathbb{Z}_k$.
The projection keeps the factors of the Nekrasov partition function (\ref{Nek}) for $U(km)$ which are invariant under $\mathbb{Z}_k$.
This gives the instanton partition function $Z^{\mathbb{Z}_k}_m=Z^{\mathbb{Z}_k}_m(\fq_0,\cdots,\fq_{k-1};q_1,q_2;\kappa;w)$ of the circular quiver \cite{Fucito:2004gi,Nekrasov:2013xda}
\begin{align}
\label{Nek_Zk}
Z^{\mathbb{Z}_k}_m&=\sum_{\vec{\lambda}}\prod_{I=0}^{k-1}\Bigl(\frac{\fq_I}{\kappa^m}\Bigr)^{|\vec{\lambda}|_I}
\frac{\overbrace{\prod_{I=0}^{k-1}\prod_{a,b=1}^mN_{\lambda^{(I)}_a\lambda^{(I+1)}_b}\bigl(\kappa w^{(I)}_a/w^{(I+1)}_b\bigr)}^{\text{5d bifundamental hypermultiplets}}}{\underbrace{\prod_{I=0}^{k-1}\prod_{a,b=1}^mN_{\lambda^{(I)}_a\lambda^{(I)}_b}\bigl(w^{(I)}_a/w^{(I)}_b\bigr)}_{\text{5d vector multiplets}}},
\end{align}
where the sum is over the $km$-tuples $\vec{\lambda}$ of partitions $\lambda^{(I)}_a$ and $|\vec{\lambda}|_I=\sum_{a=1}^m|\lambda^{(I)}_a|$.
For $k=1$ it is the partition function (\ref{Nek}).
Each node has its own instanton fugacity $\fq_I$.
A regular instanton consists of a fractional instanton of each node.
Its weight $\prod_I\fq_I/\kappa^{km}$ is that of an instanton of $U(km)$ in the partition function (\ref{Nek}) with $\fq=\prod_I\fq_I$.
Since a regular instanton carries a unit of the momentum along the circle, $\prod_I\fq_I$ is the fugacity of this momentum.
The other $k-1$ combinations of $\fq_I$ are fugacities of the flavor symmetry.

\begin{figure}[htbp]
\centering
\begin{tikzpicture}[scale=1.0,>=stealth]
\draw[->] (-0.9,-1.6) -- (-0.1,-1.6) node[right] {\small $\widetilde{S}^1$};
\draw[->] (-0.9,-1.6) -- (-0.9,-0.8) node[above] {\small $\mathbb{R}$};
\draw[dashed,gray] (0,-1.3) -- (0,1.3);
\draw[dashed,gray] (7.2,-1.3) -- (7.2,1.3);
\foreach \x in {0.6,2.3,4.0,6.0} {\draw[very thick] (\x,-1.3) -- (\x,1.3);}
\node[above] at (2.3,1.3) {NS5};
\draw[thick,dotted] (4.4,0) -- (5.6,0);
\foreach \y in {0.35,-0.45} {\draw[thick,red!70!black] (0.6,\y) -- (2.3,\y);}
\foreach \y in {0.7,-0.15} {\draw[thick,red!70!black] (2.3,\y) -- (4.0,\y);}
\foreach \y in {0.15,-0.7} {\draw[thick,red!70!black] (6.0,\y) -- (7.2,\y); \draw[thick,red!70!black] (0,\y) -- (0.6,\y);}
\draw[thick,red!70!black] (4.0,0.5) -- (4.35,0.5);
\draw[thick,red!70!black] (4.0,-0.3) -- (4.35,-0.3);
\draw[thick,red!70!black] (5.65,0.4) -- (6.0,0.4);
\draw[thick,red!70!black] (5.65,-0.5) -- (6.0,-0.5);
\node[red!70!black,above] at (1.45,0.35) {\small D5};
\draw[<->] (0.6,-1.05) -- (2.3,-1.05);
\node[below] at (1.45,-1.05) {\small $\fq_0$};
\draw[<->] (2.3,-1.05) -- (4.0,-1.05);
\node[below] at (3.15,-1.05) {\small $\fq_1$};
\draw[<->] (6.0,-1.05) -- (7.2,-1.05);
\draw[<-] (0,-1.05) -- (0.6,-1.05);
\node[below] at (6.6,-1.05) {\small $\fq_{k-1}$};
\end{tikzpicture}
\caption{The D5-branes and the $k$ NS5-branes in the directions $\widetilde{S}^1$ and $\mathbb{R}$ in type IIB string theory, where the two dashed lines are identified.}
\label{fig_IIB}
\end{figure}
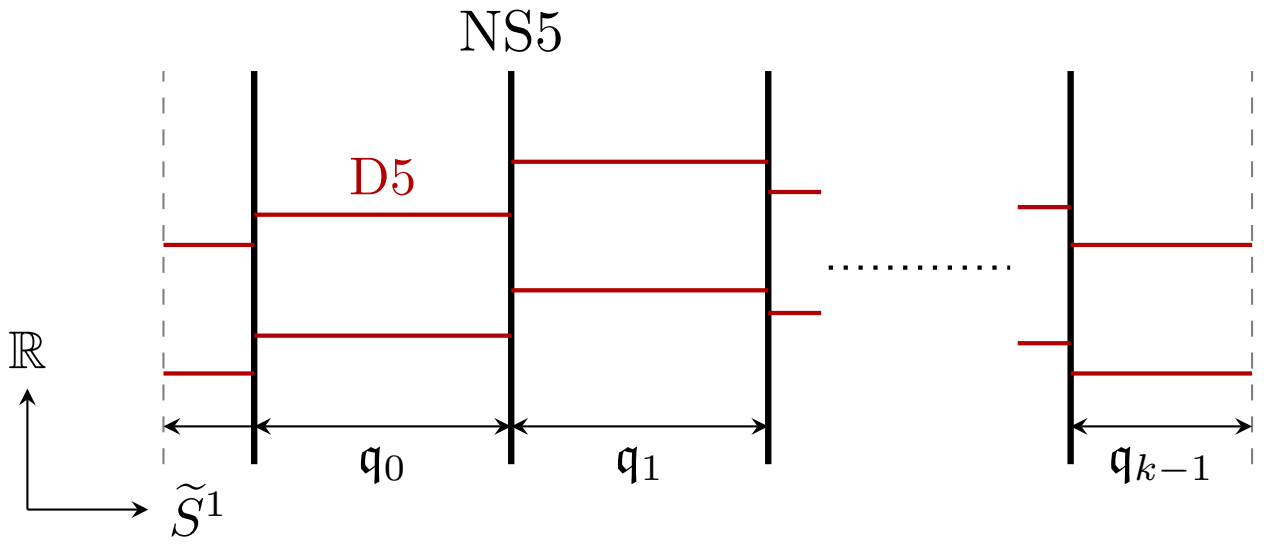

The $U(1)$ factors of the $k$ nodes form $U(1)^k$.
We call its diagonal subgroup the overall $U(1)$ and the other $k-1$ factors the \textit{relative $U(1)$ factors} of $U(m)^k$.
The circular quiver is manifest in type IIB string theory \cite{Ooguri:1995wj,Brunner:1997gf,Karch:1998yv}.
This description also shows that the relative $U(1)$ factors are not dynamical.
We replace $\mathbb{C}^2/\mathbb{Z}_k$ by the $k$-center Taub-NUT space, i.e.~the ALF space of type $A_{k-1}$.
The circle at infinity of this space is generated by $F_L$.
The T-duality along this circle maps the $k$ centers to $k$ NS5-branes at points of the dual circle $\widetilde{S}^1$ and the D4-branes to D5-branes along $\widetilde{S}^1$ (Figure \ref{fig_IIB}).
The D5-branes extend along $\widetilde{S}^1\times\mathbb{R}^{1,4}$ and the NS5-branes along $\mathbb{R}^{1,4}\times\mathbb{R}$.
Hence they form a web of 5-branes in the plane $\widetilde{S}^1\times\mathbb{R}$ \cite{Aharony:1997ju,Aharony:1997bh}.
The fractional D4-branes of the type $I$ become the D5-branes between the $I$-th and the $(I+1)$-th NS5-branes.
These D5-branes give $U(m)$ of the node $I$.
The strings between the D5-branes on the two sides of an NS5-brane give the 5d bifundamental hypermultiplet.
The periods of the B-field on the vanishing two-cycles become the positions of the NS5-branes on $\widetilde{S}^1$.
The distance between the $I$-th and the $(I+1)$-th NS5-branes is proportional to the inverse square of the gauge coupling of the node $I$.
Hence $\fq_I$ decreases exponentially with this distance and $\prod_I\fq_I$ with the circumference of $\widetilde{S}^1$.
The positions of the D5-branes in $\mathbb{R}$ are the Coulomb branch parameters.
The D5-branes wound on $\widetilde{S}^1$ leave the NS5-branes along the Higgs branch.
Where D5-branes end on an NS5-brane from its two sides at different positions in $\mathbb{R}$, the NS5-brane bends.
The difference of its asymptotic positions on $\widetilde{S}^1$ at the two ends of $\mathbb{R}$ is given by the difference of the sums of the positions of the D5-branes on its two sides.
Hence the relative $U(1)$ factors of $U(m)^k$ are not dynamical.
Their Coulomb branch parameters are fixed by the asymptotic positions of the NS5-branes, i.e.~by the periods of the B-field on the two halves of the singular locus.
These periods are the holonomies of the gauge fields of $SU(k)_a$ and $SU(k)_b$ along $S^1$.

\subsubsection{\texorpdfstring{Affine $D$-type quiver}{Affine D-type quiver}}
\label{sec_neck_D}
\begin{figure}[htbp]
\centering
\begin{tikzpicture}[scale=1.0]
\tikzset{nd/.style={draw,circle,thick,minimum size=8.5mm,inner sep=0pt}}
\node[nd] (n0) at (-1.3,1.0) {$m$};
\node[nd] (n1) at (-1.3,-1.0) {$m$};
\node[nd] (n2) at (0,0) {$2m$};
\node[nd] (n3) at (1.6,0) {$2m$};
\node[nd] (n4) at (4.0,0) {$2m$};
\node[nd] (n5) at (5.3,1.0) {$m$};
\node[nd] (n6) at (5.3,-1.0) {$m$};
\node[anchor=east] at (-1.75,1.0) {\small $0$};
\node[anchor=east] at (-1.75,-1.0) {\small $1$};
\node[anchor=north] at (0,-0.5) {\small $2$};
\node[anchor=north] at (1.6,-0.5) {\small $3$};
\node[anchor=north] at (4.0,-0.5) {\small $k-2$};
\node[anchor=west] at (5.75,1.0) {\small $k-1$};
\node[anchor=west] at (5.75,-1.0) {\small $k$};
\draw[thick] (n0) -- (n2) -- (n3);
\draw[thick] (n1) -- (n2);
\draw[thick] (n3) -- (2.4,0);
\draw[thick,dotted] (2.5,0) -- (3.1,0);
\draw[thick] (3.2,0) -- (n4);
\draw[thick] (n5) -- (n4) -- (n6);
\end{tikzpicture}
\caption{The 5d $\mathcal{N}=1$ affine $D_k$ quiver gauge theory on $m$ D4-branes probing $\mathbb{C}^2/\widehat{D}_{k-2}$.
The circles are the gauge groups $U(md_I)$ of the nodes $I=0,\cdots,k$, and the lines are the bifundamental hypermultiplets.}
\label{fig_quiver_D}
\end{figure}
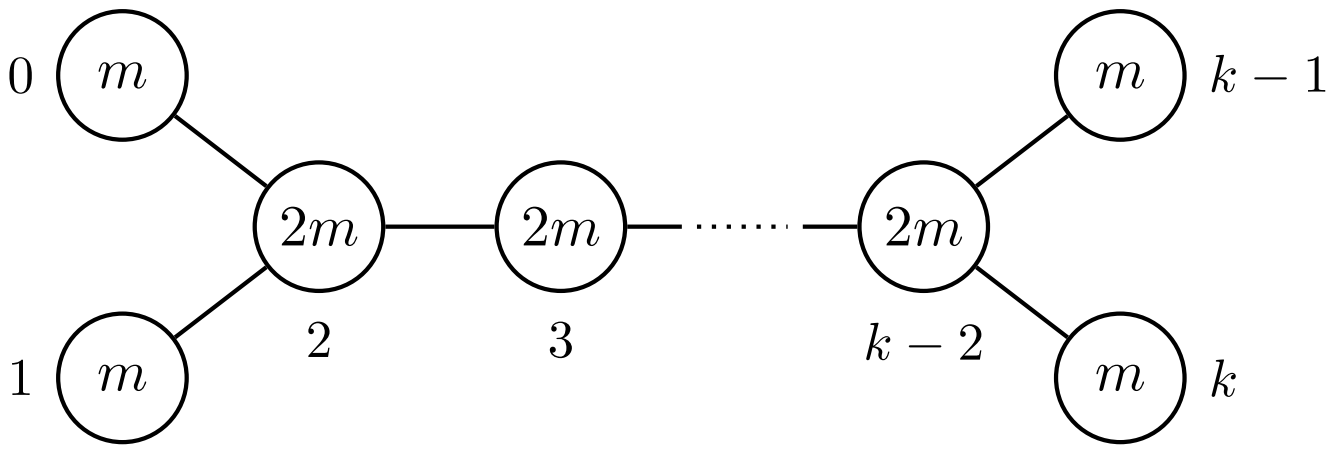

For $\Gamma=\widehat{D}_{k-2}$ the reduction along a circle which commutes with $SU(2)_L$ gives the 5d $\mathcal{N}=1$ affine $D_k$ quiver gauge theory \cite{Hayashi:2015fsa,Kim:2018lfo} with the gauge group $\prod_{I=0}^kU(md_I)$ and the bifundamental hypermultiplets (Figure \ref{fig_quiver_D}).
It is the $\widehat{D}_{k-2}$ projection of the 5d $\mathcal{N}=1^*$ $U(4(k-2)m)$ gauge theory.
As for the circular quiver, the $k$ relative $U(1)$ factors of the gauge group are not dynamical (section \ref{sec_B_D}).
The nodes $I=0,1,\cdots,k$ are those of the affine Dynkin diagram of $D_k$ with the marks $d_0=d_1=d_{k-1}=d_k=1$ and $d_I=2$ for $2\le I\le k-2$.
The edges join the nodes $0$ and $1$ to the node $2$, the nodes $I$ and $I+1$ for $2\le I\le k-3$ and the node $k-2$ to the nodes $k-1$ and $k$.
Since the circle commutes with $SU(2)_L$, the two scalars of the adjoint hypermultiplet form a doublet of $SU(2)_L$.
Since there is no fugacity of $SU(2)_L$ for $\widehat{D}_{k-2}$ (section \ref{sec_M5_index}), they have the same weight, i.e.~$\kappa=(q_1q_2)^{-\frac12}$.
The bifundamental hypermultiplets inherit this mass.
We denote by $\langle IJ\rangle$ the edge between the node $I$ at an even distance from the node $0$ in the diagram and the node $J$ at an odd distance.
The instanton partition function $Z^{D_k}_m=Z^{D_k}_m(\fq_0,\cdots,\fq_k;q_1,q_2;w)$ is then
\begin{subequations}
\label{Nek_D}
\begin{align}
Z^{D_k}_m&=\sum_{\vec{\lambda}}\prod_{I=0}^k\bigl((-1)^{md_I}\fq_I\bigr)^{|\vec{\lambda}|_I}\!
\frac{\overbrace{\prod_{\langle IJ\rangle}\prod_{a,b}N^{\mathrm{sh}}_{\lambda^{(I)}_a\lambda^{(J)}_b}\bigl((q_1q_2)^{-\frac12}w^{(I)}_a/w^{(J)}_b\bigr)}^{\text{5d bifundamental hypermultiplets}}}{\underbrace{\prod_{I=0}^k\prod_{a,b}N^{\mathrm{sh}}_{\lambda^{(I)}_a\lambda^{(I)}_b}\bigl(w^{(I)}_a/w^{(I)}_b\bigr)}_{\text{5d vector multiplets}}},\\
N^{\mathrm{sh}}_{\lambda\mu}(X)&=\prod_{s\in\lambda}\mathrm{sh}\bigl(Xq_1^{-\ell_{\mu}(s)}q_2^{a_{\lambda}(s)+1}\bigr)\prod_{s\in\mu}\mathrm{sh}\bigl(Xq_1^{\ell_{\lambda}(s)+1}q_2^{-a_{\mu}(s)}\bigr),
\end{align}
\end{subequations}
where $\mathrm{sh}(x)=x^{\frac12}-x^{-\frac12}$.
The Coulomb branch parameters of the node $I$ are $w^{(I)}_a$ with $a=1,\cdots,md_I$.
The sum is over the $(2k-2)m$-tuples $\vec{\lambda}$ of partitions $\lambda^{(I)}_a$ with $|\vec{\lambda}|_I=\sum_{a=1}^{md_I}|\lambda^{(I)}_a|$.
Since $N^{\mathrm{sh}}_{\lambda\mu}(X)=(-1)^{|\lambda|+|\mu|}N^{\mathrm{sh}}_{\mu\lambda}\bigl((q_1q_2X)^{-1}\bigr)$, at this mass the contribution of an edge does not depend on its orientation up to a sign.

\subsubsection{\texorpdfstring{Affine $E$-type quiver}{Affine E-type quiver}}
\label{sec_neck_E}
\begin{figure}[htbp]
\centering
\tikzset{nd/.style={draw,circle,thick,minimum size=8.5mm,inner sep=0pt}}
\begin{tikzpicture}[scale=0.92]
\node at (-4.6,0) {$E_6$};
\foreach \x/\lab/\r/\nm in {-3/1/m/a1,-1.5/3/2m/a3,0/4/3m/a4,1.5/5/2m/a5,3/6/m/a6} {
  \node[nd] (\nm) at (\x,0) {$\r$};
  \node[anchor=north] at (\x,-0.5) {\small $\lab$};
}
\node[nd] (a2) at (0,1.4) {$2m$};
\node[anchor=west] at (0.5,1.4) {\small $2$};
\node[nd] (a0) at (0,2.8) {$m$};
\node[anchor=west] at (0.5,2.8) {\small $0$};
\draw[thick] (a1) -- (a3) -- (a4) -- (a5) -- (a6);
\draw[thick] (a4) -- (a2) -- (a0);
\end{tikzpicture}

\vspace{5mm}
\begin{tikzpicture}[scale=0.92]
\node at (-6.1,0) {$E_7$};
\foreach \x/\lab/\r/\nm in {-4.5/0/m/b0,-3/1/2m/b1,-1.5/3/3m/b3,0/4/4m/b4,1.5/5/3m/b5,3/6/2m/b6,4.5/7/m/b7} {
  \node[nd] (\nm) at (\x,0) {$\r$};
  \node[anchor=north] at (\x,-0.5) {\small $\lab$};
}
\node[nd] (b2) at (0,1.4) {$2m$};
\node[anchor=west] at (0.5,1.4) {\small $2$};
\draw[thick] (b0) -- (b1) -- (b3) -- (b4) -- (b5) -- (b6) -- (b7);
\draw[thick] (b4) -- (b2);
\end{tikzpicture}

\vspace{5mm}
\begin{tikzpicture}[scale=0.92]
\node at (-4.6,0) {$E_8$};
\foreach \x/\lab/\r/\nm in {-3/1/2m/c1,-1.5/3/4m/c3,0/4/6m/c4,1.5/5/5m/c5,3/6/4m/c6,4.5/7/3m/c7,6/8/2m/c8,7.5/0/m/c0} {
  \node[nd] (\nm) at (\x,0) {$\r$};
  \node[anchor=north] at (\x,-0.5) {\small $\lab$};
}
\node[nd] (c2) at (0,1.4) {$3m$};
\node[anchor=west] at (0.5,1.4) {\small $2$};
\draw[thick] (c1) -- (c3) -- (c4) -- (c5) -- (c6) -- (c7) -- (c8) -- (c0);
\draw[thick] (c4) -- (c2);
\end{tikzpicture}
\caption{The 5d $\mathcal{N}=1$ affine $E_k$ quiver gauge theories on $m$ D4-branes probing $\mathbb{C}^2/\widehat{E}_k$.
The circles are the gauge groups $U(md_I)$ of the nodes $I=0,\cdots,k$, and the lines are the bifundamental hypermultiplets.}
\label{fig_quiver_E}
\end{figure}
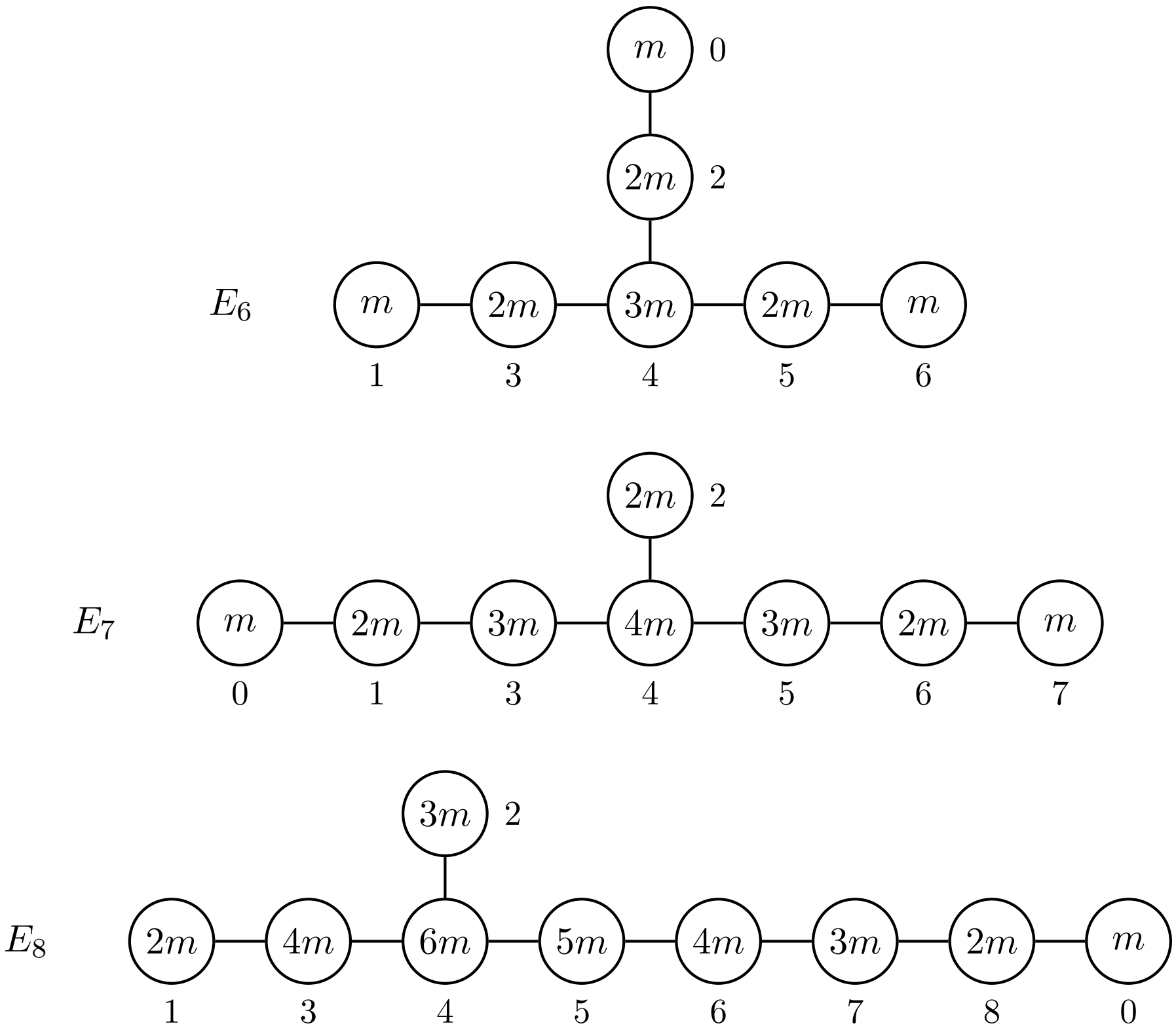

For $\Gamma=\widehat{E}_k$ the reduction gives the 5d $\mathcal{N}=1$ affine $E_k$ quiver gauge theory \cite{Kim:2018lfo} with the gauge group $\prod_{I=0}^kU(md_I)$ (Figure \ref{fig_quiver_E}).
It is the $\widehat{E}_k$ projection of the 5d $\mathcal{N}=1^*$ $U(|\widehat{E}_k|m)$ gauge theory.
As for the affine $D_k$ quiver, the $k$ relative $U(1)$ factors of the gauge group are not dynamical (section \ref{sec_B_E}).
The nodes $I=0,1,\cdots,k$ are those of the affine Dynkin diagram of $E_k$.
The node $0$ is the affine node, and the nodes $1,\cdots,k$ correspond to the simple roots of $\mathfrak{e}_k$.
The marks $d_I$ satisfy $\sum_{I=0}^kd_I^2=|\widehat{E}_k|$.
The instanton partition function $Z^{E_k}_m(\fq_0,\cdots,\fq_k;q_1,q_2;w)$ is the sum (\ref{Nek_D}) with these nodes and edges.
The sum is over the $hm$-tuples of partitions with $h=\sum_{I=0}^kd_I=12,18,30$.

\subsubsection{\texorpdfstring{$USp(2m)$ gauge theory}{USp(2m) gauge theory}}
\label{sec_neck_M9}
\begin{figure}[htbp]
\centering
\begin{tikzpicture}[scale=0.9,>=stealth]
\begin{scope}
\draw[->] (-2.6,-1.9) -- (-1.7,-1.9) node[right] {\small $\mathbb{R}$};
\draw[->] (-2.6,-1.9) -- (-2.6,-1.0) node[above] {\small $\mathbb{C}^2$};
\fill[gray!12] (-2.4,-1.3) rectangle (0,1.3);
\fill[gray!30] (-0.25,-1.3) rectangle (0,1.3);
\draw[very thick] (0,-1.3) -- (0,1.3);
\node[anchor=south] at (0,1.35) {O8$^-$ + 8 D8};
\draw[line width=1.3pt,blue!70!black] (0,0) -- (1.6,0);
\node[below,blue!70!black] at (0.8,-0.05) {\small F1};
\draw[line width=1.3pt,blue!70!black] (1.6,0) .. controls (1.0,1.0) and (-1.0,1.0) .. (-1.6,0);
\node[above,blue!70!black] at (0.75,0.72) {\small F1};
\fill (1.6,0) circle (2.6pt);
\node[right] at (1.7,0) {D4};
\draw[thick,fill=white] (-1.6,0) circle (2.6pt);
\node[below] at (-1.6,-0.1) {image};
\node at (0,-2.6) {(a)};
\end{scope}
\begin{scope}[xshift=4.9cm]
\draw[->] (-0.6,-1.9) -- (0.3,-1.9) node[right] {\small $\mathbb{R}$};
\draw[->] (-0.6,-1.9) -- (-0.6,-1.0) node[above] {\small $\mathbb{C}^2/\mathbb{Z}_2$};
\fill[gray!30] (0,-1.3) rectangle (0.25,1.3);
\draw[very thick] (0.25,-1.3) -- (0.25,1.3);
\node[anchor=south] at (0.25,1.35) {O8$^-$ + 8 D8 ($\rho_{\infty}$)};
\draw[line width=3pt,gray!60] (0.25,0) -- (3.4,0);
\draw[line width=1.1pt,blue!70!black] (0.25,0.05) .. controls (0.7,0.75) and (1.1,0.75) .. (1.4,0.05);
\node[above,blue!70!black] at (0.85,0.62) {\small $8-n$};
\draw[line width=1.1pt,blue!70!black] (0.25,-0.05) .. controls (0.9,-0.95) and (2.0,-0.95) .. (2.5,-0.05);
\node[below,blue!70!black] at (1.4,-0.75) {\small $n$};
\fill (1.4,0) circle (2.6pt);
\node[above] at (1.5,0.12) {$a$};
\draw[thick,fill=white] (2.5,0) circle (2.6pt);
\node[above] at (2.6,0.12) {$b$};
\node at (1.5,-2.6) {(b)};
\end{scope}
\end{tikzpicture}
\caption{The D4-branes on the O8-plane in the directions $\mathbb{R}$ and $\mathbb{C}^2$. (a) The D4-branes on the O8-plane with the eight D8-branes. (b) The fractional D4-branes of the two types $a$ and $b$ on the intersection of the O8-plane and $\mathbb{C}^2/\mathbb{Z}_2$.}
\label{fig_typeI}
\end{figure}
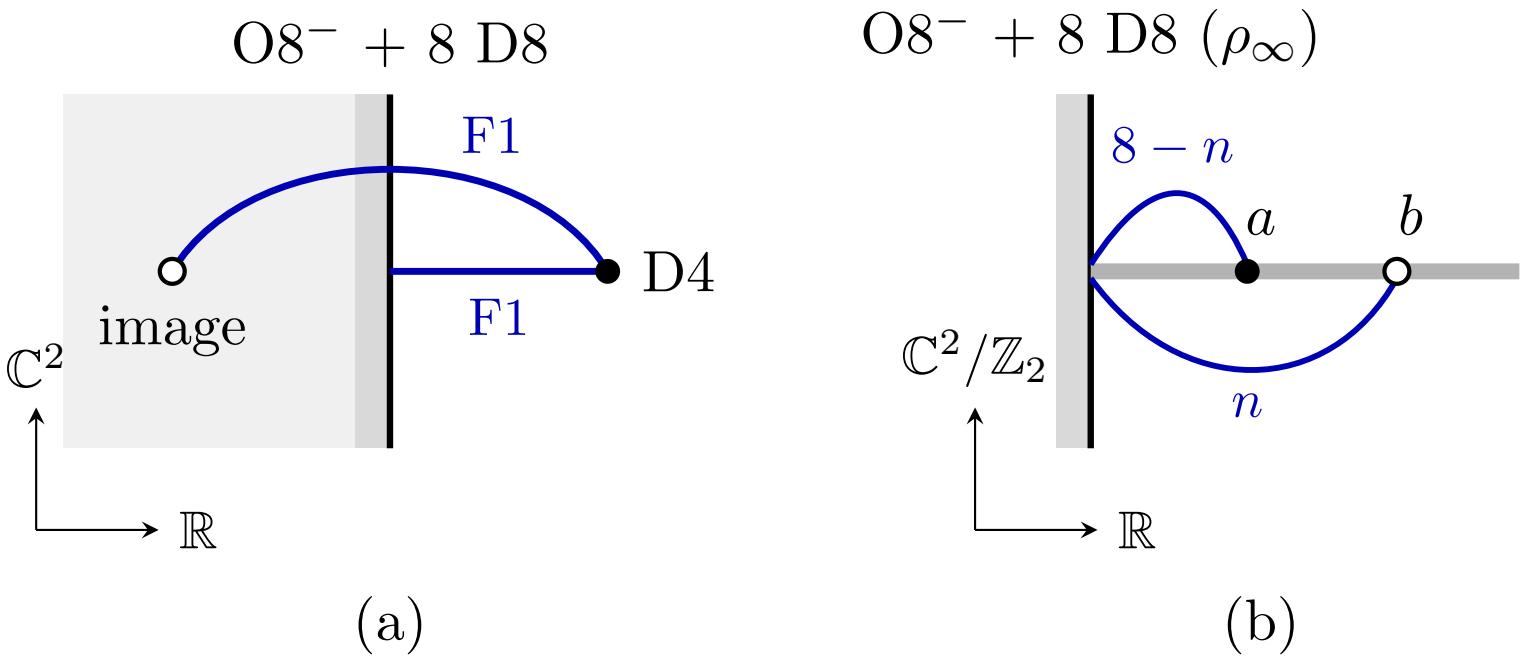

The reduction of the E-string theory of rank $m$ along a circle has a description by a 5d gauge theory only with a Wilson line of $E_8$.
Without it the reduction gives a strongly coupled 5d theory with the flavor symmetry $E_8$ \cite{Ganor:1996pc,Kim:2014dza}.
The Wilson line $e^{2\pi iF_8}$ breaks $E_8$ to $SO(16)$ \cite{Kim:2014dza}.
It is $1$ on $\mathbf{120}$ and $-1$ on $\mathbf{128}$ in the decomposition (\ref{E8_SO16}).
With this Wilson line the M9-brane on the circle becomes an O8-plane with eight D8-branes in type IIA string theory \cite{Polchinski:1995df,Horava:1995qa}.
The $m$ M5-branes become $m$ D4-branes on the O8-plane.
The eight D8-branes cancel the D8-brane charge $-8$ of the O8-plane, as in type I$'$ string theory \cite{Polchinski:1995df}.
As for the M9-brane in section \ref{sec_M5_index}, the O8-plane is the boundary $y=0$ of the half-line $y\ge0$ in $\mathbb{R}$.
On the covering space $\mathbb{R}$ a D4-brane at $y$ has its image at $-y$ (Figure \ref{fig_typeI}(a)).
The theory on the D4-branes is the 5d $\mathcal{N}=1$ $USp(2m)$ gauge theory with a hypermultiplet in the antisymmetric representation and eight hypermultiplets in the fundamental representation \cite{Seiberg:1996bd,Douglas:1996xp,Ganor:1996pc,Intriligator:1997pq}.
Its instantons are the D0-branes.
The orientifold projection of the 5d $\mathcal{N}=1^*$ $U(2m)$ gauge theory on the D4-branes and their images gives the vector multiplet of $USp(2m)$ and the antisymmetric hypermultiplet.
The strings between the D4-branes and the D8-branes give the fundamental hypermultiplets.
The positions $\pm y$ of a D4-brane and its image are its Coulomb branch parameters.
The F1-strings from the D4-brane to the D8-branes and to its image give the fundamental hypermultiplets of the masses proportional to $y$ and the W-boson of the mass proportional to $2y$.
The F1-string to the D8-branes is the M2-brane of Figure \ref{fig_branes}(b) wrapped on $S^1$, i.e.~an E-string wrapped on $S^1$.
The instanton number is $2P_{\mathrm{KK}}+n_{\mathrm{E}}-2F_8$ with the momentum $P_{\mathrm{KK}}$ along the circle and the winding number $n_{\mathrm{E}}$ of the E-strings \cite{Kim:2014dza}.
The states of $\mathbf{128}$ have half-integral $F_8$.
Hence without wound E-strings they carry odd instanton numbers.
The instanton partition function of this $USp(2m)$ gauge theory is given in Appendix \ref{app_USp_m}.

\subsubsection{Linear quiver gauge theories}
\label{sec_neck_M9Z2}
For the M5-branes on the intersection of the M9-brane and $\mathbb{C}^2/\mathbb{Z}_2$ the reduction with the Wilson line of section \ref{sec_neck_M9} gives D4-branes on the O8-plane which probe $\mathbb{C}^2/\mathbb{Z}_2$.
Here $\mathbb{Z}_2$ acts on the directions $\mathbb{C}^2$ of the O8-plane transverse to the D4-branes.
The theory on the D4-branes is the $\mathbb{Z}_2$ projection of the 5d $USp$ gauge theory of section \ref{sec_neck_M9}.
It is the 5d $\mathcal{N}=1$ $USp(2m_a)\times USp(2m_b)$ gauge theory with a hypermultiplet in the bifundamental representation \cite{Bergman:2012kr}.
This hypermultiplet comes from the antisymmetric hypermultiplet.
The symmetry $SU(2)_L$ acts on the bifundamental hypermultiplet.
The gauge groups $USp(2m_a)$ and $USp(2m_b)$ come from the fractional D4-branes of the two types $a$ and $b$ on the singular locus, $m_a$ and $m_b$ of them (Figure \ref{fig_typeI}(b)).
The types $a$ and $b$ correspond to the trivial and the non-trivial representation of $\mathbb{Z}_2$.
The holonomy (\ref{rho_n}) acts on the Chan-Paton factors of the D8-branes by $-1$ for $l=1,\cdots,n$ and by $1$ for $l=n+1,\cdots,8$.
Hence the flavors $l=1,\cdots,n$ couple to $USp(2m_b)$ and the flavors $l=n+1,\cdots,8$ to $USp(2m_a)$.
We take the ranks
\begin{align}
\label{rank_M9Z2}
m_a-m_b&=\frac{4-n}{2},
\end{align}
for which the gauge groups $USp(2m_a)$ and $USp(2m_b)$ have $2m_a+4$ and $2m_b+4$ flavors including those from the bifundamental hypermultiplet, as in the 5d descriptions of \cite{Zafrir:2018hkr} for $n=2,4,6$.
We label the theory by $m=\max(m_a,m_b)$, i.e.~the number of the tensor multiplets of the 6d theory \cite{Mekareeya:2017jgc,Zafrir:2018hkr}.
We call $m$ the number of M5-branes in the index (\ref{DEF_M9Z2}).
For $n=0$ we take the same relation.
Then we have $m\ge2$ since the ranks are non-negative.
For $(n,m)=(0,2)$, $(2,1)$ and $(6,1)$ one of the two gauge groups is empty.
For $n=4$ and $m=1$ the 5d theory is the $SU(2)\times SU(2)$ gauge theory with $4+4$ flavors.
This theory is a 5d description of the minimal conformal matter of type $(D_5,D_5)$ \cite{Zafrir:2018hkr,Hayashi:2015fsa}.
A D0-brane on the orbifold splits into two fractional D0-branes, i.e.~the instantons of the two gauge groups.
The pair of them carries the instanton number of the D0-brane of section \ref{sec_neck_M9}.
When one of the gauge groups is empty, the fractional D0-branes of its type remain (Appendix \ref{app_USp_Z2}).
For $\mathbb{C}^2/\mathbb{Z}_k$ with even $k$ and with the holonomy of section \ref{sec_M5_index} the projection gives the 5d linear quiver gauge theory with the gauge groups $USp(2m)\times SU(2m)^{\frac k2-1}\times USp(2m)$ and the bifundamental hypermultiplets of the adjacent gauge groups \cite{Bergman:2012kr}.
The flavors $l=1,\cdots,4$ couple to the last gauge group and the flavors $l=5,\cdots,8$ to the first.
The $U(1)$ factors of $U(2m)$ are frozen.
A D0-brane on the orbifold carries one instanton of each of the $\frac k2+1$ gauge groups.
For $m=1$ all gauge groups are $SU(2)=USp(2)$.
The theory is then the 5d $SU(2)^{\frac k2+1}$ linear quiver gauge theory with $4+4$ flavors.

\subsubsection{Orthosymplectic quiver gauge theories}
\label{sec_neck_refl}
For the orbifolds with a reflection of section \ref{sec_M5_index} the reduction along a circle which commutes with $SU(2)_L$ gives the D4-branes on an orientifold of $(\mathbb{C}^2/\Gamma)\times\mathbb{R}$.
On the covering space the D4-branes and their images give the quiver of the affine Dynkin diagram of $\Gamma$ with the nodes $I$ and the representations $\mathcal{R}_I$ of $\Gamma$.
The elements outside $\Gamma$ become the orientifold projection.
For the M9-brane the orientifold plane is the O8-plane of section \ref{sec_neck_M9}.
For $\mathbb{R}^5/\mathbb{Z}_2$ it is the O4$^-$-plane \cite{Hori:1998iv,Gimon:1998be}.
In this case the 5d theory is the maximally supersymmetric $SO(2m)$ gauge theory.
In general the 5d theories are quiver gauge theories with orthogonal, symplectic and unitary gauge groups.
These quivers are called orthosymplectic quivers.

The orientifold projection of a quiver gauge theory acts as follows.
We denote by $g$ the element of $SU(2)_L$ by which an element outside $\Gamma$ acts on $\mathbb{C}^2$.
For the intersection of the M9-brane and $\mathbb{C}^2/\Gamma$ the element $g$ runs over $\Gamma$.
In this case the projection is that of \cite{Douglas:1996sw,Blum:1997mm}.
For $(\mathbb{C}^2\times\mathbb{R})/\widetilde{\Gamma}$ the element $g$ runs over the elements of $\widetilde{\Gamma}$ outside $\Gamma$.
In this case we apply the same rules to these elements.
\begin{itemize}
\item The projection maps the node of $\mathcal{R}_I$ to that of the complex conjugate of the representation $h\mapsto\mathcal{R}_I(ghg^{-1})$ of $\Gamma$.
Two nodes which are exchanged give a single gauge group $U(N)$.
\item A node which is mapped to itself gives $SO(N)$ or $USp(2N)$.
For such a node the number
\begin{align}
\label{FS_refl}
s_I&=\frac{1}{|\Gamma|}\sum_{g}\chi_I(g^2)
\end{align}
is $1$ or $-1$, where $\chi_I$ is the character of $\mathcal{R}_I$.
For the intersection of the M9-brane and $\mathbb{C}^2/\Gamma$ this number is the Frobenius-Schur indicator of $\mathcal{R}_I$.
In this case the gauge group is $USp(2N)$ for $s_I=1$ and $SO(N)$ for $s_I=-1$.
For $(\mathbb{C}^2\times\mathbb{R})/\widetilde{\Gamma}$ the gauge group is $SO(N)$ for $s_I=1$ and $USp(2N)$ for $s_I=-1$.
\item An edge between $SO(N)$ and $USp(2N')$ carries a 5d half-hypermultiplet in the bifundamental representation.
An edge which ends on a unitary gauge group carries a 5d bifundamental hypermultiplet.
When the two nodes of a unitary gauge group are joined by an edge, this edge gives a 5d hypermultiplet in the antisymmetric representation.
For $\Gamma=\mathbb{Z}_2$ two edges join the two nodes.
For the M9-brane the projection exchanges these edges, and they give one 5d bifundamental hypermultiplet of the two $USp$ gauge groups.
\item For the intersection of the M9-brane and $\mathbb{C}^2/\Gamma$ the representation $\mathbf{16}$ of section \ref{sec_M5_index} decomposes under $\Gamma$ as $\bigoplus_I\mathcal{R}_I\otimes\mathcal{F}_I$.
The node $I$ couples to 5d half-hypermultiplets in the fundamental representation with the flavor space $\mathcal{F}_I$.
For two nodes which are exchanged these half-hypermultiplets form 5d fundamental hypermultiplets of $U(N)$.
\end{itemize}
As in the relation (\ref{rank_M9Z2}) we fix the ranks for $\Gamma\neq\mathbb{Z}_1$ by the numbers of the flavors.
Here we count the bifundamental hypermultiplets among the flavors.
The gauge group $SO(N)$ has $N-4$ flavors in the vector representation.
The gauge group $USp(2N)$ has $2N+4$ fundamental flavors.
The gauge group $SU(N)$ has $2N$ fundamental flavors without an antisymmetric hypermultiplet and $N+4$ fundamental flavors with it.
The $U(1)$ factors of the unitary gauge groups are not dynamical.
The 5d Chern-Simons levels of the unitary gauge groups vanish.
The solutions for the ranks depend on one integer.

For the intersection of the M9-brane and $\mathbb{C}^2/\Gamma$ the node of the trivial representation always gives a $USp$ gauge group.
We take this group to be $USp(2m)$ and call $m$ the number of M5-branes.
The only exception is the holonomy (\ref{rho_n}) with $n=6$, for which we take this group to be $USp(2m-2)$ as in section \ref{sec_neck_M9Z2}.
An additional M5-brane adds two copies of the regular representation of $\Gamma$ to the Chan-Paton factors, one for the D4-brane and one for its image.
This raises $m$ by one.
For $\Gamma=\mathbb{Z}_k$ with even $k$ and the holonomies of section \ref{sec_M5_index} the quivers are the linear quivers of section \ref{sec_neck_M9Z2} with the same number $m$.
In particular the conjugate holonomies with $n=2$ and $n=6$ give the same 6d theory with the same number $m$.

\begin{figure}[htbp]
\centering
\begin{tikzpicture}[scale=1.0]
\tikzset{nd/.style={draw,circle,thick,minimum size=5.5mm,inner sep=0pt}}
\begin{scope}
\foreach \x/\lab/\nm in {0/SO(2m)/a0,1.8/U(2m-4)/a1,3.6/U(2m-8)/a2,6.2/USp(2m-2k)/a3} {
  \node[nd] (\nm) at (\x,0) {};
  \node[anchor=north] at (\x,-0.3) {\footnotesize $\lab$};
}
\draw[thick] (a0) -- (a1) -- (a2) -- (4.3,0);
\draw[thick,dotted] (4.4,0) -- (5.4,0);
\draw[thick] (5.5,0) -- (a3);
\node[anchor=west] at (7.1,0) {\small (a)};
\end{scope}
\begin{scope}[yshift=-1.75cm]
\foreach \x/\lab/\nm in {0/SO(2m)/b0,1.8/U(2m-4)/b1,3.6/U(2m-8)/b2,6.2/U(2m-2k+2)/b3} {
  \node[nd] (\nm) at (\x,0) {};
  \node[anchor=north] at (\x,-0.3) {\footnotesize $\lab$};
}
\draw[thick] (b0) -- (b1) -- (b2) -- (4.3,0);
\draw[thick,dotted] (4.4,0) -- (5.4,0);
\draw[thick] (5.5,0) -- (b3);
\draw[thick] (b3.125) .. controls +(-0.4,0.75) and +(0.4,0.75) .. (b3.55);
\node[anchor=west] at (6.4,0.55) {\footnotesize A};
\node[anchor=west] at (7.1,0) {\small (b)};
\end{scope}
\begin{scope}[yshift=-0.95cm,xshift=11.0cm]
\node[nd] (c0) at (90:1.05) {};
\node[nd] (c1) at (18:1.05) {};
\node[nd] (c2) at (-54:1.05) {};
\node[nd] (c3) at (162:1.05) {};
\node[anchor=south] at (0,1.3) {\footnotesize $SO(2m)$};
\node[anchor=west] at (1.24,0.33) {\footnotesize $USp(2m-4)$};
\node[anchor=west] at (0.86,-0.88) {\footnotesize $SO(2m)$};
\node[anchor=east] at (-1.24,0.33) {\footnotesize $USp(2m-4)$};
\draw[thick] (c3) -- (c0) -- (c1) -- (c2);
\draw[thick] (c3) -- (-162:0.98);
\draw[thick] (c2) -- (-90:0.98);
\draw[thick,dotted] (-158:0.98) arc (-158:-94:0.98);
\node at (0,-1.6) {\small (c)};
\end{scope}
\begin{scope}[yshift=-4.65cm,xshift=1.2cm]
\node[nd] (d0) at (0,0) {};
\node[nd] (d1) at (-0.95,0.95) {};
\node[nd] (d2) at (0.95,0.95) {};
\node[nd] (d3) at (0,-1.1) {};
\node[anchor=south] at (-0.95,1.2) {\footnotesize $SO(2m)$};
\node[anchor=south] at (0.95,1.2) {\footnotesize $SO(2m)$};
\node[anchor=west] at (0.25,-0.05) {\footnotesize $USp(4m-8)$};
\node[anchor=west] at (0.25,-1.1) {\footnotesize $U(2m-4)$};
\draw[thick] (d1) -- (d0) -- (d2);
\draw[thick] (d0) -- (d3);
\node at (0,-1.75) {\small (d)};
\end{scope}
\begin{scope}[yshift=-5.45cm,xshift=9.0cm]
\foreach \x/\lab/\nm in {-3.6/SO(2m)/e1,-1.95/USp(4m-8)/e2,0/SO(6m-8)/e0,1.95/USp(4m-8)/e3,3.6/SO(2m)/e4} {
  \node[nd] (\nm) at (\x,0) {};
  \node[anchor=north] at (\x,-0.3) {\footnotesize $\lab$};
}
\node[nd] (e5) at (0,0.95) {};
\node[nd] (e6) at (0,1.9) {};
\node[anchor=west] at (0.25,0.95) {\footnotesize $USp(4m-8)$};
\node[anchor=west] at (0.25,1.9) {\footnotesize $SO(2m)$};
\draw[thick] (e1) -- (e2) -- (e0) -- (e3) -- (e4);
\draw[thick] (e0) -- (e5) -- (e6);
\node at (0,-0.95) {\small (e)};
\end{scope}
\end{tikzpicture}
\caption{The 5d $\mathcal{N}=1$ gauge theories for the orbifolds $(\mathbb{C}^2\times\mathbb{R})/\widetilde{\Gamma}$.
The circles are the gauge groups.
The lines between $SO$ and $USp$ gauge groups are half-hypermultiplets in the bifundamental representation.
The other lines are bifundamental hypermultiplets.
(a) $(\widetilde{\Gamma},\Gamma)=(\mathbb{Z}_{2k},\mathbb{Z}_k)$ with even $k\ge4$.
(b) $(\mathbb{Z}_{2k},\mathbb{Z}_k)$ with odd $k\ge3$, where the line A is a hypermultiplet in the antisymmetric representation.
(c) $(\widehat{D}_n,\mathbb{Z}_{2n})$ with $2n$ gauge groups.
(d) $(\widehat{D}_4,\widehat{D}_2)$.
(e) $(\widehat{E}_7,\widehat{E}_6)$.}
\label{fig_quiver_refl}
\end{figure}
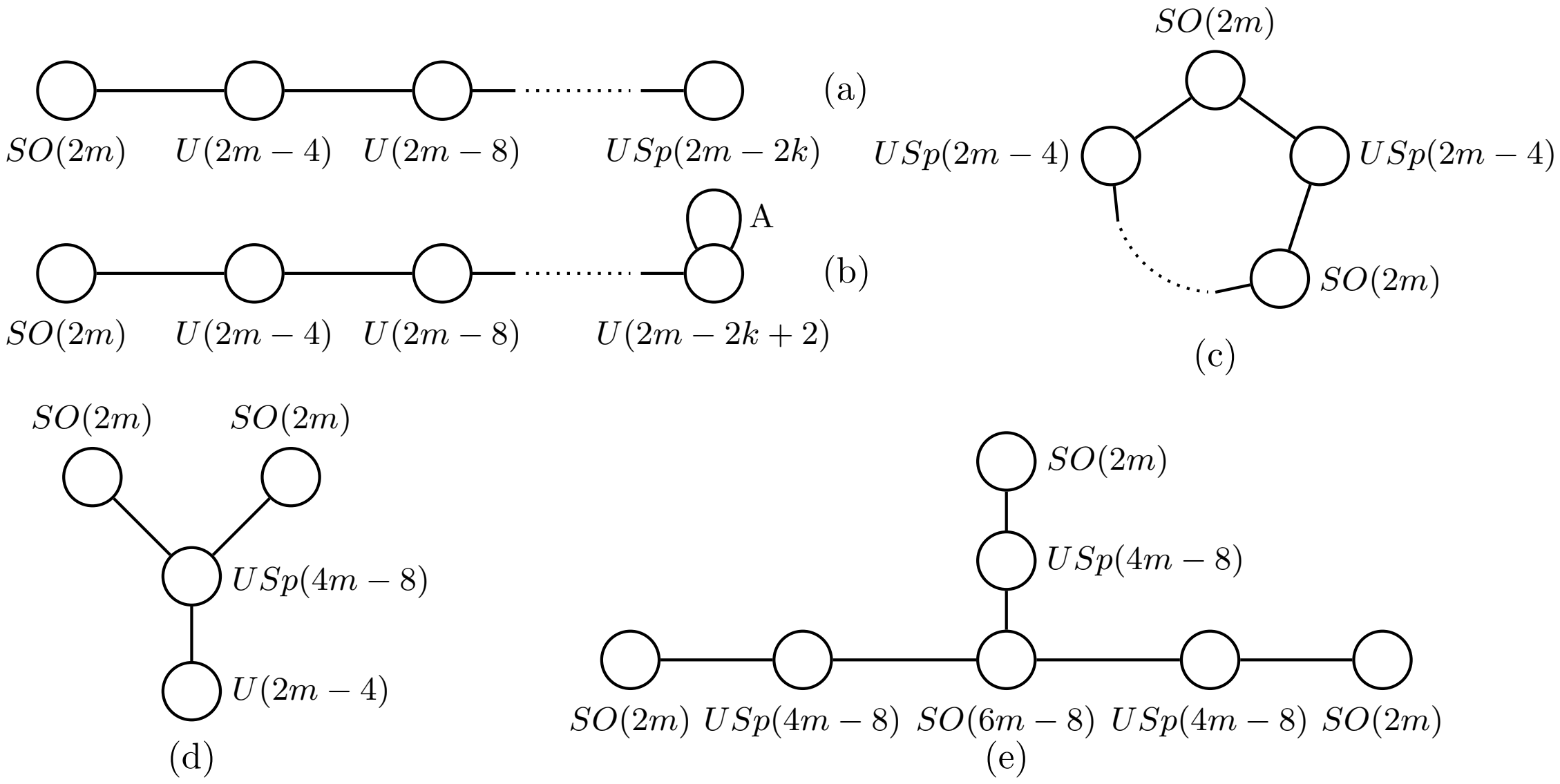

For $(\mathbb{C}^2\times\mathbb{R})/\widetilde{\Gamma}$ the node of the trivial representation always gives an $SO$ gauge group.
We take this group to be $SO(2m)$ and call $m$ the number of M5-branes.
We do not consider the gauge group $SO(2m+1)$, which arises for $\mathbb{R}^5/\mathbb{Z}_2$ when the reflection is combined with a half shift along the circle \cite{Hori:1998iv,Gimon:1998be}.
Then the gauge groups are the following (Figure \ref{fig_quiver_refl}).
\begin{itemize}
\item For $(\mathbb{Z}_{2k},\mathbb{Z}_k)$ with $k\ge2$ they are $SO(2m)\times U(2m-4)\times U(2m-8)\times\cdots$.
They form a linear quiver.
For even $k$ the last gauge group is $USp(2m-2k)$.
For odd $k$ it is $U(2m-2k+2)$ with an antisymmetric hypermultiplet.
For $k=2$ the quiver consists of $SO(2m)\times USp(2m-4)$ with a full bifundamental hypermultiplet.
\item For $(\widehat{D}_n,\mathbb{Z}_{2n})$ they are $n$ copies of $SO(2m)$ and $n$ copies of $USp(2m-4)$.
They alternate along a circular quiver.
This 5d theory was obtained in \cite{Hayashi:2015vhy} from the 6d theory of Table \ref{tab_refl}.
\item For $(\widehat{D}_4,\widehat{D}_2)$ they are $USp(4m-8)$ at the center of the affine Dynkin diagram of $D_4$ and $SO(2m)\times SO(2m)\times U(2m-4)$ around it.
For general $n$ the two nodes at one end of the affine Dynkin diagram of $D_{n+2}$ carry $SO(2m)$.
The middle nodes carry $USp(4m-8)$, $SO(4m-8)$, $USp(4m-16)$, $SO(4m-16)$ and so on.
The two nodes at the other end carry $USp(2m-2n-2)$ for odd $n$ and form $U(2m-2n)$ for even $n$.
\item For $(\widehat{E}_7,\widehat{E}_6)$ they are $SO(6m-8)$ at the center of the affine Dynkin diagram of $E_6$, $USp(4m-8)$ at the three nodes next to it and $SO(2m)$ at the three ends.
\end{itemize}

\section{Higgsed Nekrasov partition function}
\label{sec_A}
In this section we extend the \textit{Higgsed Nekrasov partition function} \cite{Okazaki:2026gwj} of the 6d $(2,0)$ theory to the index (\ref{DEF_10}) of the M5-branes probing $\mathbb{C}^2/\mathbb{Z}_k$.
We also extend this partition function to the index (\ref{DEF_M9}) of the M5-branes on the M9-brane and to that of the M5-branes on intersections of the M9-brane and $\mathbb{C}^2/\mathbb{Z}_k$.
For these M5-branes the 5d theories on the D4-branes are the circular quiver gauge theory, the $USp(2m)$ gauge theory and the linear quiver gauge theories of section \ref{sec_neck}, respectively.
We first recall the reduction of the 6d $(2,0)$ theory along the circle generated by $J_{56}+R_{12}$ and the derivation of its formula from the half-index with the Dirichlet boundary condition (section \ref{sec_A_red}).
We then propose the formula for $\mathbb{C}^2/\mathbb{Z}_k$ (section \ref{sec_A_ALE}).
Among the singularities $\mathbb{C}^2/\Gamma$ this reduction applies only to $\mathbb{C}^2/\mathbb{Z}_k$.
We follow the same steps for the M9-brane (section \ref{sec_A_M9brane}) and for its intersections with $\mathbb{C}^2/\mathbb{Z}_k$ (section \ref{sec_A_M9Zk}).
Finally we study the Higgsing and the codimension two defects of the theories for $\mathbb{C}^2/\mathbb{Z}_k$ (section \ref{sec_A_poles}).

\subsection{\texorpdfstring{6d $(2,0)$ theory}{6d (2,0) theory}}
\label{sec_A_red}
\begin{figure}[htbp]
\centering
\begin{tikzpicture}[scale=0.9,>=stealth]
\begin{scope}
\fill[red!7] (-2.0,-0.42) -- (1.45,-0.42) -- (2.0,0.42) -- (-1.45,0.42) -- cycle;
\draw[red!60!black] (-2.0,-0.42) -- (1.45,-0.42) -- (2.0,0.42) -- (-1.45,0.42) -- cycle;
\node[red!60!black,anchor=west] at (1.55,-0.25) {\small D6};
\fill[gray!15] (-1.25,0) arc[start angle=180,end angle=0,radius=1.25] arc[x radius=1.25,y radius=0.3,start angle=0,end angle=-180];
\draw[thick] (-1.25,0) arc[start angle=180,end angle=0,radius=1.25];
\draw[dashed,red!60!black] (1.25,0) arc[x radius=1.25,y radius=0.3,start angle=0,end angle=180];
\draw[line width=1.6pt,red!70!black] (-1.25,0) arc[x radius=1.25,y radius=0.3,start angle=180,end angle=360];
\fill (0,1.25) circle (2.4pt);
\node[above] at (0,1.3) {\small center};
\node at (0,0.62) {$B^4$};
\node[below] at (0,-0.5) {\small boundary $S^3_{12}$};
\draw[->] (-2.35,0) -- (-2.35,0.95) node[above] {\small $x$};
\node at (0,-1.55) {(a)};
\end{scope}
\begin{scope}[xshift=5.3cm,yshift=-0.2cm]
\draw[->] (-2.3,-1.0) -- (-1.55,-1.0) node[right] {\small $y$};
\draw[->] (-2.3,-1.0) -- (-2.3,-0.25) node[above] {\small $x$};
\draw[line width=1.8pt,red!70!black] (-1.4,0) -- (1.4,0);
\node[red!60!black,anchor=west] at (1.45,0) {\small D6};
\draw[line width=1.4pt] (0,0) -- (0,2.0);
\node[anchor=west] at (0.08,1.75) {\small $m$ D4};
\node[anchor=north] at (0,-0.08) {\small $[m]$};
\node at (0,-1.35) {(b)};
\end{scope}
\begin{scope}[xshift=10.0cm,yshift=-0.2cm]
\draw[->] (-2.3,-1.0) -- (-1.55,-1.0) node[right] {\small $y$};
\draw[->] (-2.3,-1.0) -- (-2.3,-0.25) node[above] {\small $x$};
\fill[gray!15] (-1.4,0) rectangle (1.4,2.0);
\draw[line width=1.8pt,red!70!black] (-1.4,0) -- (1.4,0);
\node[red!60!black,anchor=west] at (1.45,0) {\small D6};
\draw[line width=1.4pt] (0,0) -- (0,2.0);
\node[anchor=west] at (0.08,1.75) {\small $m$ D4};
\node at (-0.75,1.0) {\small $SU(k)_a$};
\node at (0.75,1.0) {\small $SU(k)_b$};
\node[anchor=north] at (0,-0.08) {\small $[(m-1)k+1,1^{k-1}]$};
\node at (0,-1.35) {(c)};
\end{scope}
\begin{scope}[xshift=2.6cm,yshift=-4.6cm]
\draw[->] (-2.3,-1.25) -- (-1.55,-1.25) node[right] {\small $y$};
\draw[->] (-2.3,-1.25) -- (-2.3,-0.5) node[above] {\small $x$};
\fill[gray!12] (-1.4,-0.7) rectangle (0,2.0);
\fill[gray!30] (-0.22,-0.7) rectangle (0,2.0);
\draw[very thick] (0,-0.7) -- (0,2.0);
\node[anchor=south] at (0,2.02) {\small O8$^-$ + 8 D8};
\draw[line width=1.8pt,red!70!black] (0,0) -- (1.4,0);
\draw[line width=1.2pt,red!70!black,densely dashed] (-1.4,0) -- (0,0);
\fill[red!70!black] (0,0) circle (2.2pt);
\node[red!60!black,anchor=west] at (1.45,0) {\small D6};
\draw[line width=1.4pt] (0.13,0) -- (0.13,1.75);
\node[anchor=west] at (0.2,1.35) {\small $m$ D4};
\node[anchor=west] at (0.2,0.95) {\small $USp(2m)$};
\node[anchor=north west] at (0.15,-0.08) {\small $[m]\subset USp(2m)$};
\node at (0,-1.65) {(d)};
\end{scope}
\begin{scope}[xshift=8.6cm,yshift=-4.1cm]
\draw[gray!70] (-1.5,0) -- (1.5,0) node[right,black] {\small $v_1$};
\draw[gray!70] (0,-1.3) -- (0,1.5) node[above,black] {\small $v_2$};
\draw[line width=1.8pt,red!70!black] (0,-1.2) -- (0,1.2);
\node[red!60!black,anchor=west] at (0.08,1.15) {\small $v_1=0$};
\draw[dashed,line width=1.2pt,red!70!black] (-1.2,0) -- (1.2,0);
\draw[->,thick,gray!40!black] (60:1.0) arc (60:20:1.0);
\node[anchor=west] at (0.95,0.62) {\small $\widehat{D}_{k-2},\widehat{E}_k$};
\fill[gray!60] (0,0) circle (2.6pt);
\node at (0,-2.15) {(e)};
\end{scope}
\end{tikzpicture}
\caption{The D4-branes ending on the D6-brane in the reduction along the circle generated by $J_{56}+R_{12}$ for the Higgsed Nekrasov partition function.
(a) The quotient $B^4$ of $S^5$ drawn at $z_2=0$. Its boundary $S^3_{12}$ at $x=0$ lies on the D6-brane, and its center $x=1$ carries the instantons.
(b) The D4-branes of the 6d $(2,0)$ theory with the principal Nahm pole.
(c) The D4-branes probing $\mathbb{C}^2/\mathbb{Z}_k$ with the hook-shaped Nahm pole, where the singular locus (gray) ends on the D6-brane.
(d) The D4-branes on the O8-plane, where the D6-brane meets the O8-plane at $y=0$ and the dashed line is its image under the reflection of $\mathbb{R}$.
(e) The plane $v_1=0$ of the D6-brane in $\mathbb{C}^2$. The group $\mathbb{Z}_k$ preserves this plane, and the non-Abelian groups map it to other planes.}
\label{fig_D6_A}
\end{figure}
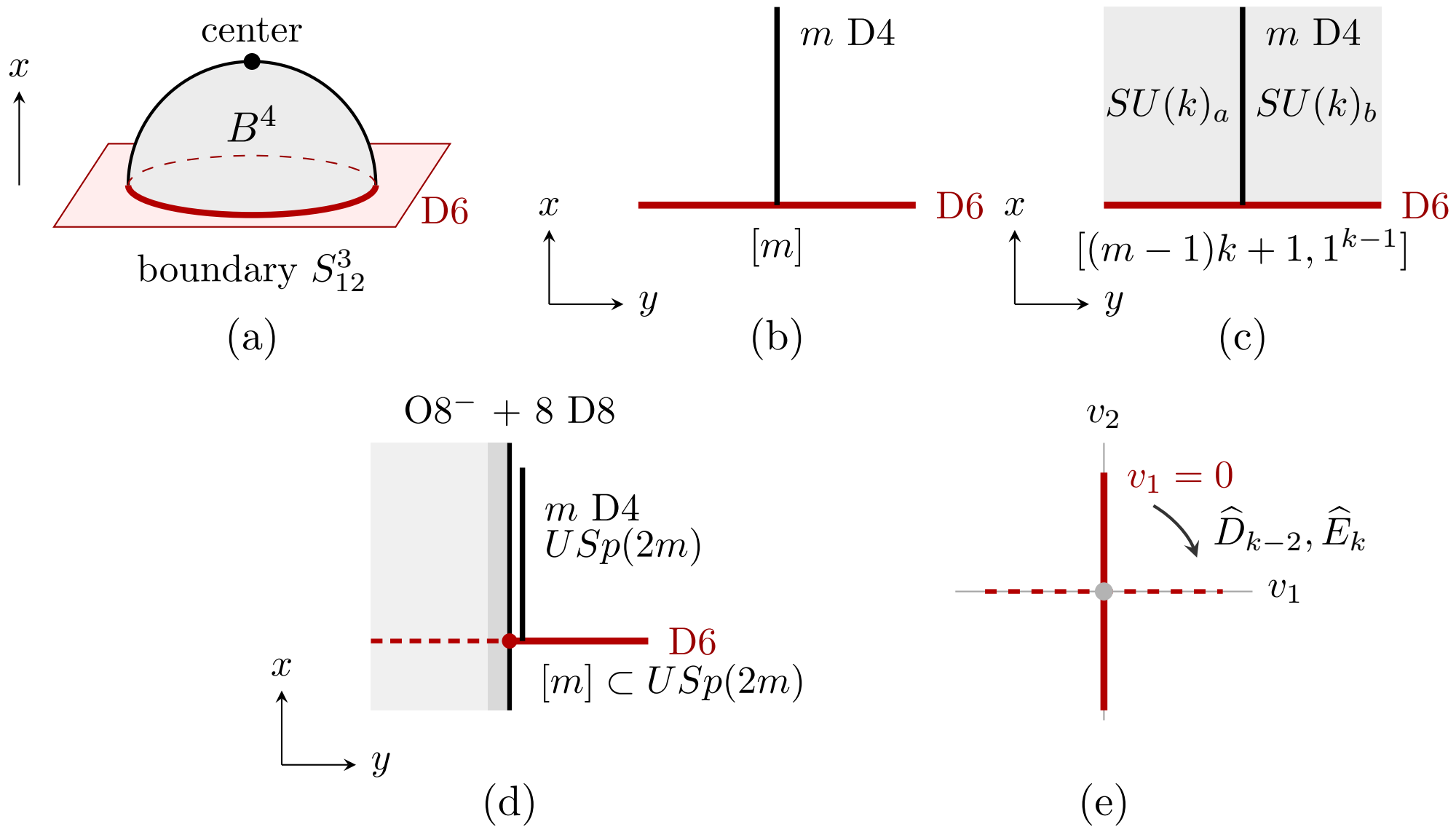

We recall the reduction which gives the Higgsed Nekrasov partition function of the 6d $(2,0)$ theory and the derivation of this formula from the half-index with the Dirichlet boundary condition.
The circle generated by $J_{56}+R_{12}$ commutes with the supercharge of the index.
The reduction of the 6d $(2,0)$ theory along this circle gives the D4-branes on $S^1$ times the quotient $B^4$ of $S^5$.
These D4-branes end on a D6-brane along $S^1\times S^3_{12}$.
We denote by $v_1$ and $v_2$ the coordinates of the planes of $\mathbb{C}^2$ rotated by $R_{12}$ and $R_{34}$.
The circle rotates $z_3$ and $v_1$.
The quotient of their planes by this circle is $\mathbb{R}^3$ with the coordinates \cite{Okazaki:2026gwj}
\begin{subequations}
\label{coord_A}
\begin{align}
x&=|z_3|^2-|v_1|^2,\\
\zeta&=z_3\bar{v}_1.
\end{align}
\end{subequations}
The circle of section \ref{sec_neck} translates along the M5-branes and acts freely.
Unlike that circle, this circle shrinks on its fixed locus $z_3=v_1=0$ of codimension four.
Around this locus the circle is the fiber of the Hopf fibration of the space $\mathbb{C}^2$ of $z_3$ and $v_1$ over this $\mathbb{R}^3$, as near the center of the Kaluza-Klein monopole \cite{Townsend:1995kk}.
Hence the fixed locus gives the D6-brane at the origin $x=\zeta=0$ (Table \ref{tab_IIA_A}).
The D6-brane extends along the planes of $z_1$, $z_2$ and $v_2$ and the line $\mathbb{R}$ transverse to the M5-branes.
The coordinate of this line is $y$ as in section \ref{sec_M5_index}.
The M5-branes at the origin of $\mathbb{C}^2$ give the D4-branes along the planes of $z_1$ and $z_2$ and the half-line $x\ge0$ with $\zeta=0$.
These D4-branes end on the D6-brane (Figure \ref{fig_D6_A}(b)).
Away from the D6-brane the circle acts freely.
There the reduction is locally that along the circle of section \ref{sec_neck}.
Hence the D4-branes carry the same 5d gauge theory.
The quotient of the five-sphere $S^5$ in $\mathbb{C}^3$ is $B^4=\{|z_1|^2+|z_2|^2+x=1,\ x\ge0\}$.
Its boundary $x=0$ is $S^3_{12}$ on the D6-brane.
Its center $x=1$ is the fixed point of the rotations of $z_1$ and $z_2$.
The instantons sit at this point (Figure \ref{fig_D6_A}(a)).
\begin{table}[htbp]
\centering
\begin{tabular}{l|cccc|ccc|cc|c}
 & \multicolumn{4}{c|}{$z_1$, $z_2$} & $x$ & \multicolumn{2}{c|}{$\zeta$} & \multicolumn{2}{c|}{$v_2$} & $y$ \\ \hline
D4-branes & $\scriptstyle\bigcirc$ & $\scriptstyle\bigcirc$ & $\scriptstyle\bigcirc$ & $\scriptstyle\bigcirc$ & $+$ & $\times$ & $\times$ & $\times$ & $\times$ & $\times$ \\
D6-brane & $\scriptstyle\bigcirc$ & $\scriptstyle\bigcirc$ & $\scriptstyle\bigcirc$ & $\scriptstyle\bigcirc$ & $\times$ & $\times$ & $\times$ & $\scriptstyle\bigcirc$ & $\scriptstyle\bigcirc$ & $\scriptstyle\bigcirc$ \\
O8-plane and D8-branes & $\scriptstyle\bigcirc$ & $\scriptstyle\bigcirc$ & $\scriptstyle\bigcirc$ & $\scriptstyle\bigcirc$ & $\scriptstyle\bigcirc$ & $\scriptstyle\bigcirc$ & $\scriptstyle\bigcirc$ & $\scriptstyle\bigcirc$ & $\scriptstyle\bigcirc$ & $\times$ \\ \hline
singular locus (origin of $\mathbb{C}^2/\mathbb{Z}_k$) & $\scriptstyle\bigcirc$ & $\scriptstyle\bigcirc$ & $\scriptstyle\bigcirc$ & $\scriptstyle\bigcirc$ & $+$ & $\times$ & $\times$ & $\times$ & $\times$ & $\scriptstyle\bigcirc$ \\
\end{tabular}
\caption{The directions of the D4-branes, the D6-brane, the O8-plane, the D8-branes and the singular locus of $\mathbb{C}^2/\mathbb{Z}_k$ in type IIA string theory for the reduction along the circle generated by $J_{56}+R_{12}$, where $x$ and $\zeta$ are the coordinates (\ref{coord_A}).
The symbols $\scriptstyle\bigcirc$ and $\times$ denote the directions along and transverse to them, and $+$ denotes the half-line $x\ge0$.}
\label{tab_IIA_A}
\end{table}

The index of the 6d $(2,0)$ theory on $m$ M5-branes is proposed in \cite{Okazaki:2026gwj} to be
\begin{align}
\label{HN_20}
\cI^{m\,\mathrm{M5}}&=\underbrace{\prod_{t=1}^{m}\frac{(p_1p_2u_2^{t-1};p_1,p_2)_{\infty}}{(u_2^{t};p_1,p_2)_{\infty}}}_{\text{perturbative part}}
\nonumber\\
&\quad\times\underbrace{Z_m\Bigl(\fq=p_3;\,q_1=p_1,q_2=p_2;\,\kappa=\frac{u_2}{p_1p_2};\,w_a=u_2^{\frac{m+1-2a}{2}}\Bigr)}_{\text{instantons at the center of $B^4$}},
\end{align}
where $Z_m$ is the Nekrasov partition function (\ref{Nek}).
We call the whole index (\ref{HN_20}), including its perturbative part, the Higgsed Nekrasov partition function.
In the weight $u_2^{R_{34}-R_{12}}p_1^{J_{12}+R_{12}}p_2^{J_{34}+R_{12}}p_3^{J_{56}+R_{12}}$ of section \ref{sec_limits} the fugacity $p_3$ of the rotation of $S^5$ along the circle couples to its generator $J_{56}+R_{12}$.
Hence $p_3$ counts the momentum along the circle.
The fugacities $p_1$ and $p_2$ are the $\Omega$-deformation parameters of the rotations of $z_1$ and $z_2$ at the center of $B^4$.
The two scalars of the 5d adjoint hypermultiplet have the weights $\kappa q_1q_2=u_2$ and $\kappa^{-1}=p_1p_2/u_2$.
These weights fix $\kappa$.

The formula (\ref{HN_20}) has since been compared with the tensor branch and applied.
In the Kim-Razamat formula \cite{Kim:2026tej} the index is a sum of the elliptic genera of the M-strings, i.e.~of the M2-branes stretched between the M5-branes (section \ref{sec_KR_eq}).
In the expansions of \cite{Kim:2026tej} this sum agrees with the formula (\ref{HN_20}) for $m=2$ and, through the order $p_3^2$, for $m=3$.
For $m=2$ the formula was expanded through the degree $54$ in \cite{Kim:2026czh}.
Through the degree $53$ this expansion agrees with the index of the composite operators of the stress tensor multiplet subject to the known relations.
The difference at the degree $54$ shows a fortuitous operator \cite{Kim:2026czh}.
In our evaluations the formula (\ref{HN_20}) for $m=2$ reproduces the expansions of \cite{Kim:2026tej} through the degree $24$ and the coefficients of \cite{Kim:2026czh} at unit fugacities through the degree $54$ (Appendix \ref{app_tests}).

The formula (\ref{HN_20}) is a half-index.
Consider a 5d gauge theory $\mathcal{T}$ on a half-space with a boundary condition $\mathcal{B}$ which preserves at least the 4d $\mathcal{N}=1$ supersymmetry.
Its half-index is defined by
\begin{align}
\label{DEF_II}
\II^{\mathcal{T}}_{\mathcal{B}}&=\Tr\,(-1)^Fp_1^{J_{12}+R_{12}}p_2^{J_{34}+R_{12}}p_3^{J_{56}+R_{12}}u_2^{R_{34}-R_{12}}\prod_{\alpha}x_{\alpha}^{f_{\alpha}},
\end{align}
where the trace is taken over the local operators on the boundary.
The superscript and the subscript of $\II$ indicate the theory $\mathcal{T}$ and the boundary condition $\mathcal{B}$, respectively, as in \cite{Okazaki:2019bok,Okazaki:2026epb}.
The charges in the exponents are those of the index in section \ref{sec_limits}, and $J_{56}+R_{12}$ is the instanton number of the 5d theory.
We denote by $f_{\alpha}$ the Cartan generators of the other global symmetries, including those of the boundary, and by $x_{\alpha}$ their fugacities.
The local operators on the boundary correspond to the states on $B^4$ with the boundary condition $\mathcal{B}$ on $S^3_{12}$.
Hence the half-index is the index of the 5d theory on $S^1\times B^4$ with this boundary condition.

The formula (\ref{HN_20}) follows from the \textit{Dirichlet half-index}, i.e.~the half-index with the Dirichlet boundary condition, by a Higgsing at the boundary.
This method was proposed in \cite{Gaiotto:2019jvo} for the Nahm pole half-indices of the 4d $\mathcal{N}=4$ super Yang-Mills theory.
It was applied to the 3d $\mathcal{N}=4$ gauge theories in \cite{Okazaki:2026epb}.
The Dirichlet boundary condition describes $m$ D4-branes which end on $m$ different D6-branes.
The Nahm pole boundary condition describes $m$ D4-branes which end on a single D6-brane.
A vacuum expectation value of a scalar field on the boundary triggers the renormalization group flow from the former to the latter, as for the D3-branes ending on D5-branes \cite{Gaiotto:2008sa,Gaiotto:2019jvo}.

Under the Dirichlet boundary condition the gauge group $U(m)$ becomes a global symmetry of the boundary.
The fugacities of this global symmetry are the Coulomb branch parameters $w$.
Under this boundary condition the scalar of the weight $u_2$ obeys the Neumann boundary condition.
We denote this boundary condition by $\mathcal{D}$ and the 5d $\mathcal{N}=1^*$ $U(m)$ gauge theory by its gauge group.
The Dirichlet half-index is \cite{Gaiotto:2015una,Okazaki:2026gwj}
\begin{align}
\label{Dir_20}
\II^{U(m)}_{\mathcal{D}}&=\underbrace{\prod_{a,b=1}^m\frac{(p_1p_2w_a/w_b;p_1,p_2)_{\infty}}{(u_2w_a/w_b;p_1,p_2)_{\infty}}}_{\text{perturbative part}}\;
\underbrace{Z_m\Bigl(\fq=p_3;\,q_1=p_1,q_2=p_2;\,\kappa=\frac{u_2}{p_1p_2};\,w\Bigr)}_{\text{instantons at the center of $B^4$}}.
\end{align}
Here the $m$ parameters $w_a$ are not specialized.
The components of the scalar of the weight $u_2$ have the weights $u_2w_a/w_b$.
On the boundary $S^1\times S^3_{12}$, where the circle of the reduction shrinks, $p_1$ and $p_2$ couple to $J_{12}+R_{12}$ and $J_{34}+R_{12}$ in the weight of section \ref{sec_limits}.
Hence the R-charge $r$ in the index (\ref{Gamma_def}) is $2R_{12}$.
The fugacity $u_2$ is that of the flavor symmetry generated by $R_{34}-R_{12}$.
The components of the scalar have the R-charge $0$ and the flavor fugacities $u_2w_a/w_b$.
The Higgsing gives a vacuum expectation value to the $m-1$ components with $a=b+1$.
This vacuum expectation value is the nilpotent element $\rho(t_+)$ of the principal embedding $\rho=[m]$ of $\mathfrak{su}(2)$ into $\mathfrak{u}(m)$.
Here $t_+$ is the raising operator of $\mathfrak{su}(2)$, and $[m]$ denotes one irreducible block of dimension $m$.
The resulting boundary condition is the Nahm pole boundary condition \cite{Gaiotto:2008sa,Witten:2011zz} of the principal embedding.
Since these components have the R-charge $0$, the vacuum expectation value preserves the R-symmetry.
A vacuum expectation value breaks every symmetry under which it is charged.
Hence the trace (\ref{DEF_II}) after the flow contains only the fugacities of the symmetries under which the components with the vacuum expectation value are neutral.
Thus the weights of these components must be $1$, as proposed in \cite{Gaiotto:2019jvo}.
We call these conditions the \textit{neutral conditions}.
Here they are the $m-1$ conditions
\begin{align}
\label{Higgs_cond}
u_2\frac{w_{a+1}}{w_a}&=1,\qquad a=1,\cdots,m-1.
\end{align}
The half-index (\ref{Dir_20}) does not depend on an overall factor of $w_a$.
Up to this factor the solution of these conditions is
\begin{align}
\label{w_principal}
w_a&=u_2^{\frac{m+1-2a}{2}},\qquad a=1,\cdots,m.
\end{align}
This is the specialization in the formula (\ref{HN_20}).
Thus the Higgsing fixes all the Coulomb branch parameters, in accordance with the D4-branes which end on a single D6-brane (Figure \ref{fig_D6_A}(b)).
We denote by $t_3$ the Cartan generator of $\mathfrak{su}(2)$ with $[t_3,t_+]=t_+$.
In the trace (\ref{DEF_II}) the specialization replaces the generator $R_{34}-R_{12}$, which couples to $u_2$, by $R_{34}-R_{12}-\rho(t_3)$.
The charges broken by the vacuum expectation value drop out, and this combination remains as a symmetry of the Nahm pole.

At the specialization (\ref{w_principal}) the ratios $w_a/w_b$ form the representations of the spins $t=0,\cdots,m-1$.
The weights of the representation of the spin $t$ are $u_2^{\mu}$ with $\mu=-t,\cdots,t$.
By the definitions (\ref{Gamma_def}) and (\ref{Gamma_ell}) the factors of the perturbative part of the half-index (\ref{Dir_20}) for each spin split as
\begin{align}
\label{spin_split}
\prod_{\mu=-t}^{t}\frac{(p_1p_2u_2^{\mu};p_1,p_2)_{\infty}}{(u_2^{\mu+1};p_1,p_2)_{\infty}}
&=\frac{(p_1p_2u_2^{t};p_1,p_2)_{\infty}}{(u_2^{t+1};p_1,p_2)_{\infty}}\prod_{\nu=-t+1}^{t}\cI^{\textrm{4d $\mathcal{N}=1$ chiral}_{0}}\bigl(u_2^{\nu};p_1;p_2\bigr).
\end{align}
Hence we obtain
\begin{align}
\label{Dir_Nahm_20}
\II^{U(m)}_{\mathcal{D}}\bigr|_{w=(\ref{w_principal})}
&=\underbrace{\prod_{t=1}^{m}\frac{(p_1p_2u_2^{t-1};p_1,p_2)_{\infty}}{(u_2^{t};p_1,p_2)_{\infty}}\,Z_m}_{\II^{U(m)}_{\mathrm{Nahm}}}\;
\underbrace{\prod_{t=1}^{m-1}\prod_{\nu=-t+1}^{t}\cI^{\textrm{4d $\mathcal{N}=1$ chiral}_{0}}\bigl(u_2^{\nu};p_1;p_2\bigr)}_{\text{Goldstone modes}}.
\end{align}
The first factor is the half-index $\II^{U(m)}_{\mathrm{Nahm}}$ of the Nahm pole boundary condition.
The factors of the Goldstone modes are the indices of $m(m-1)$ 4d $\mathcal{N}=1$ chiral multiplets with the R-charge $0$ on the boundary $S^1\times S^3_{12}$.
These chiral multiplets are the Goldstone modes of the global symmetry $U(m)$ of the boundary broken by the vacuum expectation value.
The $m-1$ factors with $\nu=0$ diverge.
Hence the relation (\ref{Dir_Nahm_20}) is understood as an identity of the arguments of $\PE$.
The same holds for its generalizations below.
Each of them has the flavor fugacity $w_a/w_b=u_2^{\nu}$ of a generator of $\mathfrak{gl}(m)$ which does not commute with $\rho(t_+)$.
Since $\rho(t_+)$ lowers the power of $u_2$ by one, the generators of the spin $t$ with $\nu=-t+1,\cdots,t$ are broken and that with $\nu=-t$ commutes with $\rho(t_+)$.
Hence the number of the Goldstone modes is the dimension of the orbit of $\rho(t_+)$ under $GL(m,\mathbb{C})$.
The $m-1$ Goldstone modes $\cI^{\textrm{4d $\mathcal{N}=1$ chiral}_{0}}(1;p_1;p_2)$ with $\nu=0$ are the fluctuations of the components with the vacuum expectation value.
The flavor fugacities of these components are $1$ at the specialization.
These Goldstone modes give the pole of the Dirichlet half-index at the specialization.
The instanton partition function is finite there.
Indeed the denominators $N_{\lambda_a\lambda_b}(w_a/w_b)$ in the partition function (\ref{Nek}) depend only on the ratios $w_a/w_b=u_2^{b-a}$.
These ratios are generic.
For $m=2$ the Goldstone modes are the 4d chiral multiplets with the R-charge $0$ and the flavor fugacities $1$ and $u_2$.
Removing the Goldstone modes, we obtain the half-index $\II^{U(m)}_{\mathrm{Nahm}}$, i.e.~the formula (\ref{HN_20}).
In the same way the free 3d hypermultiplets are removed in the Nahm pole half-index of the 4d $\mathcal{N}=4$ super Yang-Mills theory \cite{Gaiotto:2019jvo}.

We also recall the Higgsing for a general embedding $\rho$.
We use the relation of this Higgsing to the Dirichlet half-index for $\mathbb{C}^2/\mathbb{Z}_k$.
For a general embedding $\rho=[n_1,\cdots,n_s]$ with the irreducible blocks of the dimensions $n_i$ the same Higgsing gives the index with the codimension two defect of type $\rho$ on $S^1\times S^3_{12}$ \cite{Okazaki:2026gwj}.
The index of the 6d $(2,0)$ theory with codimension two defects was studied earlier in \cite{Bullimore:2014upa}.
The conditions for the vacuum expectation value $\rho(t_+)$ specialize the Coulomb branch parameters as
\begin{align}
\label{w_rho}
w&=\bigl(y_iu_2^{\frac{n_i+1-2r}{2}}\bigr)_{i=1,\cdots,s;\ r=1,\cdots,n_i}.
\end{align}
The fugacities $y_i$ of the commutant of $\rho$ remain.
The index is
\begin{align}
\label{A_rho}
\cI^{m\,\mathrm{M5}}_{\rho}&=\prod_{i,j=1}^s\prod_{t\in K_{ij}}\frac{(p_1p_2u_2^{t}y_i/y_j;p_1,p_2)_{\infty}}{(u_2^{t+1}y_i/y_j;p_1,p_2)_{\infty}}\;Z_m,
\end{align}
where the arguments of $Z_m$ are those in the half-index (\ref{Dir_20}) and $K_{ij}$ is the set of the spins in $\mathbb{C}^{n_i}\otimes(\mathbb{C}^{n_j})^*$ under $\rho(\mathfrak{su}(2))$.
The representations of these spins have the weights $y_iu_2^{\mu}/y_j$ with $\mu=-t,\cdots,t$.
The relation (\ref{Dir_Nahm_20}) becomes
\begin{align}
\label{Dir_Nahm}
\II^{U(m)}_{\mathcal{D}}\bigr|_{w=(\ref{w_rho})}
&=\II^{U(m)}_{\mathrm{Nahm},\rho}\;\underbrace{\prod_{i,j=1}^s\prod_{t\in K_{ij}}\prod_{\nu=-t+1}^{t}\cI^{\textrm{4d $\mathcal{N}=1$ chiral}_{0}}\Bigl(\frac{y_i}{y_j}u_2^{\nu};p_1;p_2\Bigr)}_{\text{Goldstone modes}}.
\end{align}
Here $\II^{U(m)}_{\mathrm{Nahm},\rho}$ is the half-index of the Nahm pole boundary condition of the embedding $\rho$, i.e.~the index (\ref{A_rho}).
The number $\sum_{i,j}\sum_{t\in K_{ij}}2t=m^2-\sum_{i,j}\min(n_i,n_j)$ of the Goldstone modes is the dimension of the orbit of $\rho(t_+)$ under $GL(m,\mathbb{C})$.
Among these Goldstone modes $m-s$ are $\cI^{\textrm{4d $\mathcal{N}=1$ chiral}_{0}}(1;p_1;p_2)$.

\subsection{\texorpdfstring{$\mathbb{C}^2/\mathbb{Z}_k$}{C2/Zk}}
\label{sec_A_ALE}
For the M5-branes probing $\mathbb{C}^2/\mathbb{Z}_k$ we first describe the reduction (section \ref{sec_A_red_Zk}) and fix the Nahm pole (section \ref{sec_hook}).
We then propose the formula (section \ref{sec_A_Zk}) and study its properties (section \ref{sec_A_prop}).

\subsubsection{\texorpdfstring{Type IIA reduction for $\mathbb{C}^2/\mathbb{Z}_k$}{Type IIA reduction for C2/Zk}}
\label{sec_A_red_Zk}
Since $\mathbb{Z}_k$ is Abelian, it lies in the maximal torus $U(1)_L$ of $SU(2)_L$.
This torus commutes with $R_{12}$ and $R_{34}$ separately.
Hence for the M5-branes probing $\mathbb{C}^2/\mathbb{Z}_k$ the circle generated by $J_{56}+R_{12}$ commutes with $\mathbb{Z}_k$.
The reduction to type IIA string theory gives $m$ D4-branes probing $\mathbb{C}^2/\mathbb{Z}_k$.
The instanton partition function of the theory on these D4-branes is the sum (\ref{Nek_Zk}) of section \ref{sec_neck_A}.
As in section \ref{sec_neck_A} the product of the instanton fugacities is the fugacity of the momentum along the circle,
\begin{align}
\label{q_prod}
\prod_{I=0}^{k-1}\fq_I&=p_3.
\end{align}

The generator of $\mathbb{Z}_k$ maps $(z_3,v_1,v_2)$ to $(z_3,\omega^{-1}v_1,\omega v_2)$ with $\omega=e^{\frac{2\pi i}{k}}$.
In the coordinates (\ref{coord_A}) it maps $(\zeta,v_2)$ to $(\omega\zeta,\omega v_2)$ with $x$ fixed, i.e.~$(\bar{\zeta},v_2)$ to $(\omega^{-1}\bar{\zeta},\omega v_2)$.
Hence the D4-branes probe the orbifold $\mathbb{C}^2/\mathbb{Z}_k$ of the planes of $\zeta$ and $v_2$.
The D4-branes end on a single D6-brane.
This D6-brane extends along the plane of $v_2$ through the fixed point $\zeta=v_2=0$.
It comes from the fixed locus of the circle.
In contrast the fractional D4-branes of section \ref{sec_neck} are the D6-branes wrapped on the vanishing two-cycles.
We take the D4-branes at $y=0$.
The singular locus $v_1=v_2=0$ of M-theory extends along $\mathbb{C}^3$ and $\mathbb{R}$.
This locus is mapped to the half-space $x\ge0$ at $\zeta=v_2=0$ (Table \ref{tab_IIA_A}).
This half-space extends along the planes of $z_1$ and $z_2$ and the line of $y$ and ends on the D6-brane at $x=0$.
In type IIA string theory the points $\zeta=v_2=0$ with $x<0$ are also fixed by $\mathbb{Z}_k$.
There the generator of $\mathbb{Z}_k$ acts in M-theory as a shift along the circle of the reduction.
Hence no gauge field arises there.
The gauge fields of $SU(k)_a\times SU(k)_b$ live on this half-space.
The D4-branes divide the half-space into the two halves $y>0$ and $y<0$ (Figure \ref{fig_D6_A}(c)).

For the M5-branes probing $\mathbb{C}^2/\widehat{D}_{k-2}$ and $\mathbb{C}^2/\widehat{E}_k$ this reduction does not apply.
These non-Abelian groups lie in no torus of $SU(2)_L$ and do not commute with $R_{12}$.
They map the plane $v_1=0$, along which the D6-brane extends, to other planes (Figure \ref{fig_D6_A}(e)).
Moreover no other circle gives D4-branes which end on a D6-brane for these singularities.
For such D4-branes the fixed locus of the circle has to be of codimension two in $\mathbb{C}^3$ and of codimension four in the eleven-dimensional space as in section \ref{sec_A_red}.
Hence the circle has to rotate only one plane of $\mathbb{C}^3$ and only one plane of $\mathbb{C}^2$.
In contrast the rotations of $\mathbb{C}^2$ which commute with the non-Abelian groups form $SU(2)_R$ and rotate two orthogonal planes by the same angle.
For example the circle generated by $J_{56}+\frac12(R_{12}+R_{34})$ commutes with these groups and rotates $z_3$ and both planes of $\mathbb{C}^2$.
Its fixed locus in the product of the plane of $z_3$ and $\mathbb{C}^2/\Gamma$ is the point $z_3=0$ at the singularity.
This fixed locus is of codimension six and gives no D6-brane.
Thus the D4-branes can end on a D6-brane only for $\Gamma=\mathbb{Z}_k$.
Hence among the singularities $\mathbb{C}^2/\Gamma$ the reduction which gives the Higgsed Nekrasov partition function exists only for $\mathbb{C}^2/\mathbb{Z}_k$.
The theory on one M5-brane probing $\mathbb{C}^2/\widehat{D}_2$ consists of the E-string theory of rank one and the free tensor multiplet.
The E-string theory is also realized with the M9-brane.
The Higgsed Nekrasov partition function applies to this realization (section \ref{sec_A_M9brane}).

\subsubsection{Hook-shaped Nahm pole}
\label{sec_hook}
We now fix the Nahm pole for the M5-branes probing $\mathbb{C}^2/\mathbb{Z}_k$ by requirements on the configuration of the D4-branes, the D6-brane and the singular locus in section \ref{sec_A_red_Zk}.
The boundary condition of the 5d circular quiver gauge theory is the $\mathbb{Z}_k$ projection of the Nahm pole boundary condition of the 5d $\mathcal{N}=1^*$ $U(km)$ gauge theory.
The three scalars along the D6-brane are the real scalar $\sigma=\bigoplus_I\sigma_I$ of the 5d vector multiplets of $U(m)^k$ and the complex scalar $Z=\bigoplus_IZ_{I,I+1}$ of the 5d bifundamental hypermultiplets.
The scalar $Z$ describes the positions of the D4-branes along the plane of $v_2$.
The component $Z_{I,I+1}$ maps the colors of the node $I+1$ to those of the node $I$ and has the weight $u_2$.
Unlike the 5d $\mathcal{N}=1^*$ $U(km)$ gauge theory, the circular quiver has no triplet of scalars in the adjoint representation of the gauge group $U(m)$ of each node.
This is because the complex scalar of the adjoint hypermultiplet has the charge $1$ under $\mathbb{Z}_k$ and becomes the scalars of the bifundamental hypermultiplets.
The real scalars $\sigma_I$ and the complex scalar $Z$ still form a triplet of $\mathfrak{su}(2)$ on the space $\mathbb{C}^{km}$ of all the colors.
On this space the generator of $\mathbb{Z}_k$ multiplies the colors of the node $I$ by $\omega^I$.
Hence the Nahm pole is an embedding of $\mathfrak{su}(2)$ into $\mathfrak{u}(km)$ rather than into $\mathfrak{u}(m)$ for each node.
Near the boundary at $x=0$ the scalars $\sigma_I$ and $Z$ obey the $\mathbb{Z}_k$ projection of the Nahm equations of the 5d $\mathcal{N}=1^*$ $U(km)$ gauge theory,
\begin{align}
\label{Nahm_Zk_R}
D_x\sigma_I+\frac12\bigl(Z_{I,I+1}Z_{I,I+1}^{\dagger}-Z_{I-1,I}^{\dagger}Z_{I-1,I}\bigr)&=0,
\\
\label{Nahm_Zk_C}
D_xZ_{I,I+1}+\sigma_IZ_{I,I+1}-Z_{I,I+1}\sigma_{I+1}&=0,
\end{align}
where $D_x$ is the covariant derivative along $x$.
The Nahm pole boundary condition for an embedding $\rho$ of $\mathfrak{su}(2)$ into $\mathfrak{u}(km)$ is
\begin{align}
\label{Nahm_pole_Zk}
\sigma&\simeq\frac{\rho(t_3)}{x},
\\
\label{Nahm_pole_Zk_Z}
Z&\simeq\frac{\rho(t_+)}{x},
\end{align}
where $[t_3,t_{\pm}]=\pm t_{\pm}$ and $[t_+,t_-]=2t_3$.
Since $\sigma$ preserves the nodes and $Z$ lowers them by one, $\rho$ obeys
\begin{align}
\label{Nahm_equiv}
\gamma\,\rho(t_3)\,\gamma^{-1}&=\rho(t_3),
\\
\label{Nahm_equiv_plus}
\gamma\,\rho(t_+)\,\gamma^{-1}&=\omega^{-1}\rho(t_+),
\\
\label{Nahm_gamma}
\gamma&=\bigoplus_{I=0}^{k-1}\omega^I\mathbf{1}_m.
\end{align}
Such boundary conditions of the 5d circular quiver gauge theory are the orbifold Nahm poles of the punctures of the 4d $\mathcal{N}=1$ theories of class $\mathcal{S}_k$ \cite{Gaiotto:2015usa}.
Consider the solutions of the equations (\ref{Nahm_Zk_R}) and (\ref{Nahm_Zk_C}) with simple poles given by a single triplet of $\mathfrak{su}(2)$.
These solutions are classified by the Young diagrams with $km$ boxes filled with the $k$-th roots of unity \cite{Heckman:2016xdl}.

By the relation (\ref{Nahm_equiv_plus}) the raising operator maps the colors on each node to those on the previous node.
Hence each irreducible block of dimension $n$ of the embedding $\rho$ consists of a chain of $n$ colors on consecutive nodes.
The gauge group $U(m)^k$ is broken at the boundary to the commutant of $\rho$.
The commutant remains as a global symmetry of the boundary and contains a $U(1)$ factor for each block.
The fugacities of these $U(1)$ factors are the Coulomb branch parameters of the blocks.
We now determine the embedding from the symmetries which the vacuum expectation value of $Z$ has to preserve.

\paragraph{Neutral conditions}
As in section \ref{sec_A_red} the Nahm pole follows from the Dirichlet boundary condition by the Higgsing at the boundary \cite{Gaiotto:2019jvo}.
Under the Dirichlet boundary condition $U(m)^k$ is a global symmetry of the boundary with the fugacities $w^{(I)}_a$.
The Higgsing gives the vacuum expectation value $\rho(t_+)$ to the components of $Z$ which connect the neighboring colors of each chain.
In our notation the color $b$ of the node $I-1$ follows the color $a$ of the node $I$ along the chain when $\rho(t_+)$ maps the latter to the former.
The component of $Z$ which connects them has the weight $u_2w^{(I-1)}_b/w^{(I)}_a$.
Hence the neutral conditions are
\begin{align}
\label{Higgs_cond_Zk}
u_2\frac{w^{(I-1)}_b}{w^{(I)}_a}&=1
\end{align}
for all the neighboring colors.
At these values the factor $N_{\lambda^{(I-1)}_b\lambda^{(I)}_a}(\kappa w^{(I-1)}_b/w^{(I)}_a)=N_{\lambda^{(I-1)}_b\lambda^{(I)}_a}((q_1q_2)^{-1})$ of the 5d bifundamental hypermultiplet in the sum (\ref{Nek_Zk}) truncates the sum to $\lambda^{(I-1)}_b\subseteq\lambda^{(I)}_a$, as in \cite{Okazaki:2026gwj}.

For the 6d $(2,0)$ theory all the colors form a single chain.
Here this is not possible for the following reason.
As in the type IIB description of section \ref{sec_neck_A} the relative $U(1)$ factors of $U(m)^k$ are not gauged.
Their holonomies are the ratios of the determinants $\prod_aw^{(I)}_a$ of the Coulomb branch parameters of the nodes.
These holonomies are fugacities of the flavor symmetry $SU(k)_a\times SU(k)_b$, in accordance with the holonomies of the gauge fields on the singular locus.
A vacuum expectation value which preserves the flavor symmetry must be neutral under it.
Hence the conditions (\ref{Higgs_cond_Zk}) must have a solution for arbitrary values of these ratios.
A single chain of all the colors, i.e.~the embedding $[km]$, violates this requirement.
In this case the conditions fix all the ratios.
They are then the values at which $k-1$ operators in the bifundamental representation of $SU(k)_a\times SU(k)_b$ have the weight $1$ (section \ref{sec_A_Higgs}).
The vacuum expectation values of these operators break the flavor symmetry and Higgs the 6d theory.

\paragraph{Largest Nahm pole}
The M5-branes have no defect at $z_3=0$.
For the 6d $(2,0)$ theory the Nahm pole without a defect is that of the principal embedding.
It is the largest one.
The smaller Nahm poles give the codimension two defects.
Here an embedding with the blocks of the dimensions $n_1\ge n_2\ge\cdots$ is larger than one with the blocks of the dimensions $n'_1\ge n'_2\ge\cdots$ if $n_1+\cdots+n_r\ge n'_1+\cdots+n'_r$ for all $r$.
This is the order of the nilpotent orbits of $\rho(t_+)$ by the inclusion of their closures \cite{Chacaltana:2012zy}.
Accordingly we take for $\mathbb{C}^2/\mathbb{Z}_k$ the largest Nahm pole whose vacuum expectation value is neutral under the flavor symmetry.
The smaller Nahm poles with this property give the codimension two defects of the 6d $(1,0)$ theory (section \ref{sec_A_defect10}).

The Nahm poles with this property have at least $k$ blocks for the following reason.
The neutral conditions (\ref{Higgs_cond_Zk}) determine the Coulomb branch parameters of each block up to the fugacity of the block.
A common factor of the fugacities of all the blocks cancels in the ratios of the determinants of the nodes.
Hence the $k-1$ independent ratios can take arbitrary values only if there are at least $k$ blocks.
Each block contains at least one color.
Thus the $r$ largest blocks contain at most $km-(k-r)$ of the $km$ colors for $r\le k$.
The largest embedding saturates this bound for all $r\le k$.
It is the hook-shaped embedding
\begin{align}
\label{hook}
\rho&=[(m-1)k+1,1^{k-1}],
\end{align}
where $1^{k-1}$ denotes $k-1$ blocks of dimension one.
We call the block with the pole the \textit{large block} and the blocks of dimension one the \textit{single blocks}.
A chain of $(m-1)k+1$ colors on consecutive nodes visits one node $m$ times and each of the other nodes $m-1$ times.
The single blocks are on the other $k-1$ nodes, one on each.
Hence the fugacities of the blocks give arbitrary values of the $k-1$ ratios.

This embedding has the following properties.
\begin{itemize}
\item The Nahm pole freezes the Coulomb branch parameters of the 6d theory but not the holonomies of the gauge fields on the singular locus.
On the tensor branch the 6d $(1,0)$ theory consists of $m$ tensor multiplets and the vector multiplets of the gauge group $SU(k)^{m-1}$ \cite{Blum:1997mm,Brunner:1997gk,Hanany:1997gh}.
Hence it has $m+(m-1)(k-1)=(m-1)k+1$ of the $km$ Coulomb branch parameters of $U(m)^k$.
This number is the dimension of the large block.
The other $k-1$ parameters, those of the single blocks, are the holonomies of the gauge fields on the singular locus.
These gauge fields are not dynamical in the 6d theory.
\item Only one block has a pole, in accordance with the D4-branes which end on a single D6-brane.
\item The commutant of the embedding has the $k$ fugacities of the blocks.
The Nekrasov partition function depends only on the $k-1$ ratios of these fugacities.
These ratios and the $k-1$ combinations of $\fq_I$ other than the product (\ref{q_prod}) are $2(k-1)$ fugacities.
This number is the rank of $SU(k)_a\times SU(k)_b$.
\end{itemize}
We label the nodes so that the node visited $m$ times is the node $k-1$.
Then the large block consists of the chain of $(m-1)k+1$ colors on the nodes $I\equiv-1,-2,\cdots,-(m-1)k-1$ modulo $k$.
The single blocks lie on the nodes $0,1,\cdots,k-2$.
For $k=1$ the embedding (\ref{hook}) is the principal embedding $[m]$ of the Higgsed Nekrasov partition function (\ref{HN_20}).
For $m=1$ it is the trivial embedding $[1^k]$.
The Coulomb branch parameters are then not frozen and become the fugacities of the boundary symmetry.

For $k=2$ the embedding (\ref{hook}) is $[2m-1,1]$, i.e.~the Nahm pole of the simple puncture of the 6d $(2,0)$ theory of type $A_{2m-1}$ \cite{Gaiotto:2009we,Chacaltana:2012zy}.
For general $k$ the embedding (\ref{hook}) is that of a completely closed puncture of the 4d $\mathcal{N}=1$ theories of class $\mathcal{S}_k$.
In these theories a chain of $(m-1)k$ vacuum expectation values of mesons closes a maximal puncture completely and forms a nilpotent matrix with a single large Jordan block \cite{Gaiotto:2015usa}.
In \cite{Choi:2026ueu} the Nahm pole (\ref{hook}) is taken from this closure of the puncture.
Its derivation from the D4-branes and the D6-brane is left there for future work.
In a similar manner as in \cite{Gaiotto:2019jvo} the argument above determines this Nahm pole from the D4-branes and the D6-brane.
It explains why exactly $(m-1)k$ components of $Z$ have vacuum expectation values and why the $k-1$ single blocks remain.
Thus it complements the description of the Nahm pole by the closure of the puncture.

\subsubsection{\texorpdfstring{Formula for $\mathbb{C}^2/\mathbb{Z}_k$}{Formula for C2/Zk}}
\label{sec_A_Zk}
We first state the formula for the hook-shaped Nahm pole (\ref{hook}).
We derive its perturbative part and its instanton partition function from the Dirichlet half-index of the circular quiver.
We then interpret the two factors of the formula which are absent for the 6d $(2,0)$ theory.
We also compare the formula with the known indices for $m\le5$.

The colors $a=1,\cdots,m-1$ of all the nodes and the color $a=m$ of the node $k-1$ form the chain.
In this chain the color $a$ of the node $I$ is the $(ak-I)$-th.
The colors $a=m$ of the nodes $I=0,\cdots,k-2$ are the single blocks.
We take the holonomies of the relative $U(1)$ factors, i.e.~the ratios of the determinants of the Coulomb branch parameters of the neighboring nodes, to be
\begin{align}
\label{det_ratio}
\frac{\prod_{a=1}^mw^{(I-1)}_a}{\prod_{a=1}^mw^{(I)}_a}&=\frac{\beta_{k-I}}{\alpha_{k-I}},\qquad I=0,\cdots,k-1.
\end{align}
Together with the neutral conditions (\ref{Higgs_cond_Zk}), these holonomies give the Coulomb branch parameters up to an overall factor,
\begin{subequations}
\label{w_Zk}
\begin{align}
w^{(I)}_a&=\frac{\beta_k}{\alpha_k}\,u_2^{m+I-ak},&a&=1,\cdots,m-1,\\
w^{(I)}_m&=u_2^{-(m-1)I}\prod_{A=k-I}^{k-1}\frac{\alpha_A}{\beta_A},
\end{align}
\end{subequations}
with $I=0,\cdots,k-1$.
Since $\prod_A\alpha_A=\prod_A\beta_A=1$, the parameter $w^{(k-1)}_m$ of the last color of the chain is also given by the first line with $a=m$.

We define the function
\begin{align}
\label{Zextra}
&Z_{\mathrm{extra}}(\fq;q_1,q_2;\alpha,\beta)=(\fq;q_1,q_2,\fq)_{\infty}^{k-1}\prod_{1\le A<B\le k}(\alpha_A/\alpha_B;q_1,q_2,\fq)_{\infty}(\fq\alpha_B/\alpha_A;q_1,q_2,\fq)_{\infty}
\nonumber\\
&\quad\times(\fq q_1q_2;q_1,q_2,\fq)_{\infty}^{k-1}\prod_{1\le A<B\le k}(q_1q_2\beta_A/\beta_B;q_1,q_2,\fq)_{\infty}(\fq q_1q_2\beta_B/\beta_A;q_1,q_2,\fq)_{\infty}
\end{align}
of the flavor fugacities, $\fq$ and the $\Omega$-deformation parameters.
We interpret this function below as the contribution of the 7d vector multiplets on the singular locus.

We propose that the index of the 6d $(1,0)$ theory on $m$ M5-branes probing $\mathbb{C}^2/\mathbb{Z}_k$ is
\begin{align}
\label{A_Zk}
&\cI^{m\,\mathrm{M5}}_{\mathbb{Z}_k}
=\underbrace{\frac{\prod_{n=0}^{m-1}(p_1p_2u_2^{kn};p_1,p_2)_{\infty}}{\prod_{n=1}^{m-1}(u_2^{kn};p_1,p_2)_{\infty}\prod_{A}(u_2^m\beta_A/\alpha_A;p_1,p_2)_{\infty}}}_{\text{perturbative part}}
\underbrace{\prod_{A<B}\cI^{\textrm{4d $\mathcal{N}=1$ chiral}_{0}}\Bigl(u_2^m\frac{\beta_B}{\alpha_A};p_1;p_2\Bigr)}_{\text{4d boundary chiral multiplets}}
\nonumber\\
&\times\underbrace{Z^{\mathbb{Z}_k}_m\Bigl(\fq_0,\cdots,\fq_{k-1};\,q_1=p_1,q_2=p_2;\,\kappa=\frac{u_2}{p_1p_2};\,w\Bigr)}_{\text{instantons at the center of $B^4$}}\;\frac{1}{Z_{\mathrm{extra}}(p_3;\,p_1,p_2;\,\alpha,\beta)},
\end{align}
with the Coulomb branch parameters (\ref{w_Zk}), $u_1u_2=p_1p_2p_3$ and the instanton fugacities
\begin{align}
\label{q_Zk}
\fq_I&=\frac{\alpha_{k-1-I}}{\beta_{k-I}},\qquad I=0,\cdots,k-2,
\\
\label{q_Zk_last}
\fq_{k-1}&=p_3\frac{\alpha_k}{\beta_1}.
\end{align}
These instanton fugacities satisfy the relation (\ref{q_prod}).
We call the formula (\ref{A_Zk}), including the two additional factors, the Higgsed Nekrasov partition function of the circular quiver gauge theory.
For $m=1$ the factors $Z^{\mathbb{Z}_k}_1$ and $1/Z_{\mathrm{extra}}$ separately contain letters of the degree zero.
These letters cancel in the product, and we expand the product.
For $m\ge2$ the sum over the instantons of the nodes $0,\cdots,k-2$ does not converge in the region in which we expand the index.
In this case we define the formula by the ratio of instanton partition functions in the expression (\ref{A_Zk_ratio}) below.
The same formula was proposed independently in \cite{Choi:2026ueu}.\footnote{The variables $N$, $K$, $x$ and $y$ of \cite{Choi:2026ueu} are our $m$, $k$, $u_1$ and $u_2$. The flavor fugacities of \cite{Choi:2026ueu} are $\mu_{A-1}=\alpha_A^{-1}$ and $\nu_{A-1}=\beta_A^{-1}$ with $A=1,\cdots,k$. In these variables the two instanton sums agree term by term. The index of \cite{Choi:2026ueu} does not contain the free tensor multiplet.}
For $k=2$ the parameters are $w^{(0)}_m=1$ and $w^{(I)}_a=\frac{\alpha}{\beta}u_2^{m+I-2a}$ for the other colors.
The instanton fugacities are then $\fq_0=\alpha\beta$ and $\fq_1=\frac{p_3}{\alpha\beta}$.
The perturbative part follows from that of the index (\ref{A_rho}) for the embedding (\ref{hook}) in two steps.
We keep the factors which are invariant under $\mathbb{Z}_k$.
We then remove the $k-1$ factors $(p_1p_2;p_1,p_2)_{\infty}$ of the 5d vector multiplets of the relative $U(1)$ factors of $U(m)^k$.
Under $\mathbb{Z}_k$ the fugacity $u_2$ has the charge $1$ and the Coulomb branch parameters of the node $I$ have the charge $I$.
We take the invariant part before the specialization (\ref{w_Zk}).
In the parameters (\ref{w_Zk}) the ratios $\beta_A/\alpha_A$ then have the charge $-m$.
Hence the letters $u_2^m\beta_A/\alpha_A$ are invariant.
The remaining factor $(p_1p_2;p_1,p_2)_{\infty}$ of the overall $U(1)$ is the index of the free tensor multiplet at $p_3=0$.

The perturbative part and the factor $Z^{\mathbb{Z}_k}_m$ of the formula (\ref{A_Zk}) follow from the Dirichlet half-index of the circular quiver by the Higgsing at the boundary as in section \ref{sec_A_red}.
The letters of the 5d circular quiver gauge theory are those of the 5d $\mathcal{N}=1^*$ $U(km)$ gauge theory which are invariant under $\mathbb{Z}_k$.
Hence its Dirichlet half-index, which we denote by $\II^{U(m)^k}_{\mathcal{D}}$, is
\begin{align}
\label{Dir_Zk}
\II^{U(m)^k}_{\mathcal{D}}&=\underbrace{\prod_{I=0}^{k-1}\prod_{a,b=1}^m\frac{(p_1p_2w^{(I)}_a/w^{(I)}_b;p_1,p_2)_{\infty}}{(u_2w^{(I)}_a/w^{(I+1)}_b;p_1,p_2)_{\infty}}}_{\text{perturbative part}}\;
\underbrace{Z^{\mathbb{Z}_k}_m}_{\text{instantons}},
\end{align}
where the arguments of $Z^{\mathbb{Z}_k}_m$ are those in the formula (\ref{A_Zk}).
Here the $km$ parameters $w^{(I)}_a$ are not specialized.
The scalars of the 5d bifundamental hypermultiplets with the Neumann boundary condition have the weights $u_2w^{(I)}_a/w^{(I+1)}_b$.
The Higgsing gives the vacuum expectation value $\rho(t_+)$ of the embedding (\ref{hook}) to the $(m-1)k$ components which connect the neighboring colors of the chain.
The parameters (\ref{w_Zk}) are the solution of the neutral conditions (\ref{Higgs_cond_Zk}) of these components with the holonomies (\ref{det_ratio}) of the relative $U(1)$ factors.
The product $p_1p_2$ is neutral under $\mathbb{Z}_k$.
Hence the two letters $X$ and $-p_1p_2X^{-1}$ of each Goldstone mode $\cI^{\textrm{4d $\mathcal{N}=1$ chiral}_{0}}(X;p_1;p_2)$ in the relation (\ref{Dir_Nahm}) for the embedding (\ref{hook}) are either both invariant under $\mathbb{Z}_k$ or both not.
The part of the relation (\ref{Dir_Nahm}) invariant under $\mathbb{Z}_k$ is therefore
\begin{align}
\label{Dir_Nahm_Zk}
\II^{U(m)^k}_{\mathcal{D}}\bigr|_{w=(\ref{w_Zk})}
&=\II^{U(m)^k}_{\mathrm{Nahm}}\;\underbrace{(p_1p_2;p_1,p_2)_{\infty}^{k-1}}_{\text{relative $U(1)$ factors}}\;
\underbrace{\prod_{g\in\mathcal{F}}\cI^{\textrm{4d $\mathcal{N}=1$ chiral}_{0}}(g;p_1;p_2)}_{\text{Goldstone modes}}.
\end{align}
Here $\II^{U(m)^k}_{\mathrm{Nahm}}$ is the product of the perturbative part and of the factor $Z^{\mathbb{Z}_k}_m$ in the formula (\ref{A_Zk}).
We denote by $\mathcal{F}$ the set of the flavor fugacities, with multiplicities, of the Goldstone modes in the relation (\ref{Dir_Nahm}) which are invariant under $\mathbb{Z}_k$.
These modes are the Goldstone modes of $U(m)^k$ broken by the Nahm pole.
The set $\mathcal{F}$ has $km^2-m-k+1$ elements, since the commutant of $\rho(t_+)$ in $\mathfrak{gl}(m)^k$ has the dimension $m+k-1$.
This commutant is spanned by the powers $\rho(t_+)^{kn}$ with $n=0,\cdots,m-1$ on the large block and by the projections to the $k-1$ single blocks.
Among the Goldstone modes the $(m-1)k$ factors $\cI^{\textrm{4d $\mathcal{N}=1$ chiral}_{0}}(1;p_1;p_2)$, one for each pair of neighboring colors of the chain, come from the components of $Z$ with the vacuum expectation value.
For $k=2$ and $m=2$ the Goldstone modes are the 4d chiral multiplets with the R-charge $0$ and the flavor fugacities $1$, $1$, $u_2^2$, $\alpha/\beta$ and $\beta/\alpha$.
The relative $U(1)$ factors are not gauged (section \ref{sec_hook}).
We remove their 5d vector multiplets and the Goldstone modes.
Then we obtain $\II^{U(m)^k}_{\mathrm{Nahm}}$.
The denominators of the sum (\ref{Nek_Zk}) contain only the ratios $w^{(I)}_a/w^{(I)}_b$ of the same node.
At the parameters (\ref{w_Zk}) these ratios for $a\neq b$ are powers of $u_2^k$ or depend on the flavor fugacities.
Hence each term of the sum is regular there.
We take the specialization term by term.

In addition to this Higgsing, the formula (\ref{A_Zk}) contains the factor $1/Z_{\mathrm{extra}}$ and the 4d boundary chiral multiplets.
Both are absent for the 6d $(2,0)$ theory.
We interpret the factor $Z_{\mathrm{extra}}$ as the contribution of the 7d vector multiplets of $SU(k)_a\times SU(k)_b$ on the singular locus.
These multiplets are not part of the 6d theory.
The division by $Z_{\mathrm{extra}}$ removes this contribution from the instanton partition function.
Since $(x;q_1,q_2,\fq)_{\infty}=\prod_{n=0}^{\infty}(\fq^nx;q_1,q_2)_{\infty}$, the arguments of the factors of $Z_{\mathrm{extra}}$ are the positive roots of the affine Lie algebras $\widehat{\mathfrak{su}}(k)_a$ and $\widehat{\mathfrak{su}}(k)_b$, the latter multiplied by $q_1q_2$.
For $\widehat{\mathfrak{su}}(k)_a$ the sum of these roots is
\begin{align}
\label{Zextra_roots}
\frac{\sum_{A<B}\bigl(\frac{\alpha_A}{\alpha_B}+\fq\frac{\alpha_B}{\alpha_A}\bigr)+(k-1)\fq}{1-\fq}&=\sum_{n=0}^{\infty}\fq^n\sum_{A<B}\frac{\alpha_A}{\alpha_B}+\sum_{n=1}^{\infty}\fq^n\sum_{A>B}\frac{\alpha_A}{\alpha_B}+(k-1)\sum_{n=1}^{\infty}\fq^n.
\end{align}
The simple roots of $\widehat{\mathfrak{su}}(k)_a$ and $\widehat{\mathfrak{su}}(k)_b$ for the node $I$ have the weights $\fq_I$ times the ratios (\ref{det_ratio}) with the labels $I$ and $I+1$, respectively.
These weights are $\alpha_{k-1-I}/\alpha_{k-I}$ and $\beta_{k-1-I}/\beta_{k-I}$ for $I\le k-2$ and $\fq\alpha_k/\alpha_1$ and $\fq\beta_k/\beta_1$ with $\fq=p_3$ for $I=k-1$.
Thus the instanton fugacities of the nodes combine with the holonomies (\ref{det_ratio}) of the relative $U(1)$ factors into the affine roots of the flavor symmetry.
The same happens in the enhancements of the flavor symmetries by the 5d instantons \cite{Kim:2012gu,Bergman:2013aca,Yonekura:2015ksa,Benvenuti:2016dcs}.
For $k=2$ the factors for $SU(2)_a$ are $(\fq;q_1,q_2,\fq)_{\infty}(\alpha^2;q_1,q_2,\fq)_{\infty}(\fq\alpha^{-2};q_1,q_2,\fq)_{\infty}$.
The simple roots of $\widehat{\mathfrak{su}}(2)_a$ are $\alpha^2=\fq_0\alpha/\beta$ and $\fq\alpha^{-2}=\fq_1\beta/\alpha$.
Factors of this kind are also removed from the instanton partition functions of the 5d theories on the D4-branes on the O8-plane \cite{Kim:2012gu,Hwang:2014uwa}.
The same holds for the 5d theories engineered by the brane webs with parallel external legs \cite{Bergman:2013ala,Bergman:2013aca,Bao:2013pwa,Hayashi:2013qwa,Hwang:2014uwa,Benvenuti:2016dcs}.
With $\fq=p_3$ and $(q_1,q_2)=(p_1,p_2)$ the factors are $(x;p_1,p_2,p_3)_{\infty}=\PE\bigl[-\frac{x}{(1-p_1)(1-p_2)(1-p_3)}\bigr]$.
Hence we have
\begin{align}
\label{Zextra_D3}
Z_{\mathrm{extra}}(p_3;p_1,p_2;\alpha,\beta)&=\PE\Biggl[-\underbrace{\frac{\sum_{A<B}\bigl(\frac{\alpha_A}{\alpha_B}+p_3\frac{\alpha_B}{\alpha_A}\bigr)+(k-1)p_3}{(1-p_1)(1-p_2)(1-p_3)}}_{\text{7d vector multiplet of $SU(k)_a$}}
\nonumber\\
&\qquad-\underbrace{\frac{p_1p_2\bigl(\sum_{A<B}\bigl(\frac{\beta_A}{\beta_B}+p_3\frac{\beta_B}{\beta_A}\bigr)+(k-1)p_3\bigr)}{(1-p_1)(1-p_2)(1-p_3)}}_{\text{7d vector multiplet of $SU(k)_b$}}\Biggr].
\end{align}
In the picture of the D6-brane these vector multiplets live on the two halves of the half-space in section \ref{sec_A_red_Zk} (Figure \ref{fig_D6_A}(c)).
The powers of $p_3$ are the momenta along the circle.
The sum over these momenta gives the denominator $(1-p_1)(1-p_2)(1-p_3)$ of the letters of fields on $\mathbb{C}^3$.
This denominator is the one expected for the 7d vector multiplets on the singular locus $\mathbb{C}^3\times\mathbb{R}$ in M-theory.
The M5-branes divide this locus into the two halves.

As in section \ref{sec_hook} the ratio $u_2$ of the parameters of neighboring colors of the chain truncates the sum (\ref{Nek_Zk}).
For the chain the truncated sum keeps the partitions with $\lambda^{(k-1)}_1\supseteq\lambda^{(k-2)}_1\supseteq\cdots\supseteq\lambda^{(0)}_1\supseteq\lambda^{(k-1)}_2\supseteq\cdots\supseteq\lambda^{(k-1)}_m$.
This sum also runs over the partitions $\lambda^{(0)}_m,\cdots,\lambda^{(k-2)}_m$ of the single blocks.
The Young diagrams of the chain lie on the nodes $k-1,k-2,\cdots,0,k-1,\cdots$ in turn.
At the zeroth order in $\fq_{k-1}$ the Young diagram $\lambda^{(k-1)}_1$ of the first color of the chain is empty.
Then the chain is empty and only the single blocks remain.
They form the $U(1)^{k-1}$ linear quiver with one flavor at each end.
Its instanton partition function is the product formula of the refined topological vertex on the strip \cite{Iqbal:2004ne,Iqbal:2007ii,Taki:2007dh,Benvenuti:2016dcs},
\begin{align}
\label{Z_qzero}
Z^{\mathbb{Z}_k}_m\bigr|_{\fq_{k-1}=0}&=\PE\left[\frac{1}{(1-p_1)(1-p_2)}\sum_{A<B}\Bigl(u_2^m\frac{\beta_A}{\alpha_B}-\frac{\alpha_A}{\alpha_B}-p_1p_2\frac{\beta_A}{\beta_B}+\frac{p_1p_2}{u_2^m}\frac{\alpha_A}{\beta_B}\Bigr)\right].
\end{align}
The terms $-\alpha_A/\alpha_B-p_1p_2\beta_A/\beta_B$ cancel those of $1/Z_{\mathrm{extra}}$ at $p_3=0$.
The last terms have negative degrees for $m\ge2$.
The 4d boundary chiral multiplets replace these terms by the letters $u_2^m\beta_B/\alpha_A$.
This replacement makes the index at $p_3=0$ invariant under the Weyl group of $SU(k)_a\times SU(k)_b$ for all $m$ (section \ref{sec_A_prop}).
In \cite{Choi:2026ueu} this replacement is obtained by the flops of hypermultiplets of the instantons.
By the relations (\ref{det_ratio}), (\ref{q_Zk}) and (\ref{q_Zk_last}) the ratio $\alpha_A/\alpha_B$ with $A<B$ is the product of $\fq_I$ and of the ratios (\ref{det_ratio}) for $I=k-B,\cdots,k-1-A$.
Hence the letters $u_2^m\beta_A/\alpha_B$ with $A<B$ carry positive fractional instanton numbers of the nodes $I\le k-2$ and are produced by the instantons at the center of $B^4$.
The letters $u_2^m\beta_B/\alpha_A$ with $A<B$ carry negative ones.
The latter are not produced by the instantons.
They are carried by the 4d boundary chiral multiplets on $S^1\times S^3_{12}$.
Unlike the Goldstone modes in the relation (\ref{Dir_Nahm_Zk}), these 4d chiral multiplets are present also for $m=1$, where the boundary condition has no pole.
Hence they are degrees of freedom on the boundary in addition to those of the 5d circular quiver gauge theory.
The 5d bifundamental hypermultiplets at the single blocks obey the boundary condition without the pole.
The letters $u_2^m\beta_A/\alpha_A$ of these hypermultiplets, the letters $u_2^m\beta_A/\alpha_B$ with $A<B$ produced by the instantons and the letters $u_2^m\beta_B/\alpha_A$ with $A<B$ of the 4d boundary chiral multiplets together form the bifundamental representation of $SU(k)_a\times SU(k)_b$.
For $2\le A\le k-1$ these hypermultiplets connect neighboring single blocks.
For $A=1$ and $A=k$ they connect the single blocks on the nodes $k-2$ and $0$ to the last and the first colors of the chain, respectively.
The bifundamental representation is not manifest in the 5d description.
Combining the factor (\ref{Zextra_D3}), the product formula (\ref{Z_qzero}) and the 4d boundary chiral multiplets, we write the formula (\ref{A_Zk}) as
\begin{align}
\label{A_Zk_ratio}
\cI^{m\,\mathrm{M5}}_{\mathbb{Z}_k}&=\PE\left[\frac{\sum_{n=1}^{m-1}u_2^{kn}+u_2^m\chi_{\bar{\mathbf{k}}}(\alpha)\chi_{\mathbf{k}}(\beta)-p_1p_2\sum_{n=0}^{m-1}u_2^{kn}}{(1-p_1)(1-p_2)}\right]
\nonumber\\
&\times\PE\left[\frac{p_3}{1-p_3}\,\frac{\chi_{\mathrm{adj}}(\alpha)+p_1p_2\chi_{\mathrm{adj}}(\beta)}{(1-p_1)(1-p_2)}\right]
\frac{Z^{\mathbb{Z}_k}_m}{Z^{\mathbb{Z}_k}_m|_{\fq_{k-1}=0}},
\end{align}
with the arguments of $Z^{\mathbb{Z}_k}_m$ in the formula (\ref{A_Zk}).

The instanton fugacities $\fq_0,\cdots,\fq_{k-2}$ are ratios of the flavor fugacities.
For $m\ge2$ the letters $p_1p_2u_2^{-m}\alpha_A/\beta_B$ in the product formula (\ref{Z_qzero}) have negative degrees.
Hence the sum over the instantons of the nodes $0,\cdots,k-2$ in the formula (\ref{A_Zk}) does not converge in the region in which we expand the index.
We therefore define the formula (\ref{A_Zk}) for $m\ge2$ by the expression (\ref{A_Zk_ratio}).
At fixed ratios (\ref{det_ratio}) we regard $\fq_0,\cdots,\fq_{k-1}$ as independent variables and expand the ratio $Z^{\mathbb{Z}_k}_m/Z^{\mathbb{Z}_k}_m|_{\fq_{k-1}=0}$ in them.
We take the sum of the terms of $\prod_I\fq_I^{n_I}$ with $n_I\le2n_{k-1}$ for all $I\le k-2$.

The other terms vanish if the expression (\ref{A_Zk_ratio}) has the following symmetry of the index.
The index is invariant under the transformation $(\alpha,\beta)\rightarrow(\beta^{-1},\alpha^{-1})$, which exchanges the two ends of the 6d linear quiver (section \ref{sec_A_prop}).
The first line of the expression (\ref{A_Zk_ratio}) is invariant under this transformation.
The second line is then also invariant.
The transformation preserves $p_3$ and the ratios (\ref{det_ratio}).
It maps $\fq_I$ with $I\le k-2$ to $\fq_I^{-1}$ times a product of these ratios.
Since the product of all $\fq_I$ is $p_3$, it maps the terms with the exponents $n_I$ to those with $2n_{k-1}-n_I$ for $I\le k-2$ and with the same $n_{k-1}$.
The exponents in the second line are non-negative.
Hence an invariant second line contains no terms with $n_I>2n_{k-1}$.
The same then holds for the ratio, since the letters of the adjoint characters satisfy $n_I\le2n_{k-1}$.
In all our evaluations (Appendix \ref{app_tests_M5_Zk}) the coefficients of these terms vanish.
The coefficient of $\fq_{k-1}^n$ in this sum is a polynomial of degree at most $2n$ in each $\fq_I$ with $I\le k-2$.
Then each order in $p_3$ of the expression (\ref{A_Zk_ratio}) is a finite sum.
Since $\fq_{k-1}=p_3/\prod_{I\le k-2}\fq_I$, for $k=2$ its term of the order $p_3^n$ is a Laurent polynomial in $\alpha\beta$ of degree at most $n$ in $\alpha\beta$ and in $(\alpha\beta)^{-1}$.

We now relate the two additional factors to flips of boundary conditions at the boundary $S^1\times S^3_{12}$.
We begin with the 4d boundary chiral multiplets.
We write the flavor fugacities as
\begin{align}
\label{frac_frame_a}
\alpha_A&=\alpha'_A\,p_3^{c_A},
\\
\label{frac_frame_b}
\beta_A&=\beta'_A\,p_3^{c_A},
\\
\label{frac_frame_c}
c_A&=\frac{k+1}{2k}-\frac{A}{k}.
\end{align}
Since $\sum_Ac_A=0$, the fugacities $\alpha'_A$ and $\beta'_A$ also satisfy $\prod_A\alpha'_A=\prod_A\beta'_A=1$.
Then the instanton fugacities (\ref{q_Zk}) and (\ref{q_Zk_last}) of all the nodes take the same form $\fq_I=p_3^{\frac1k}\alpha'_{k-1-I}/\beta'_{k-I}$ with $\alpha'_0=\alpha'_k$.
Hence in these variables each node carries the fraction $\frac1k$ of the momentum along the circle, as the fractional D0-branes at the orbifold point of $\mathbb{C}^2/\mathbb{Z}_k$ \cite{Douglas:1996sw}.
The element $\exp(2\pi i\,\textrm{diag}(c_A))$ of $U(k)$ is $\textrm{diag}(\omega^{-A})$ with $\omega=e^{\frac{2\pi i}{k}}$ up to a phase.
The shift can be regarded as a holonomy of the gauge fields of $SU(k)_a\times SU(k)_b$ along the circle.
The power of $p_3$ of a letter is then its fractional momentum.
For the letter $u_2^m\beta_B/\alpha_A$ in the bifundamental representation of $SU(k)_a\times SU(k)_b$ this momentum is $\frac{A-B}{k}$.
The instanton partition function counts the modes of a 6d hypermultiplet of fractional momentum $\ell$ by their letter $X$ for $\ell>0$ and by the letter $p_1p_2X^{-1}$ of the conjugate for $\ell<0$.
The letters $u_2^m\beta_A/\alpha_B$ and $p_1p_2u_2^{-m}\alpha_A/\beta_B$ with $A<B$ in the product formula (\ref{Z_qzero}) show this.
Consider a 6d hypermultiplet with the letter $X=X'p_3^{\ell}$ and $-1<\ell<0$.
The letters (\ref{hyper}) of its modes and those of the modes of the fractional momenta $\ell+n$ with $n\in\mathbb{Z}$ assigned by this rule differ by
\begin{align}
\label{flip_letters}
\sum_{n\ge0}\bigl(Xp_3^n+p_1p_2X^{-1}p_3^{n+1}\bigr)-\sum_{n\ge1}Xp_3^n-\sum_{n\ge0}p_1p_2X^{-1}p_3^n&=X-p_1p_2X^{-1}
\end{align}
divided by $(1-p_1)(1-p_2)$.
These are the letters (\ref{chiral_single}) of the 4d chiral multiplet with the R-charge $0$ and the flavor fugacity $X$.
The letters $u_2^m\beta_B/\alpha_A$ with $A<B$ in the bifundamental representation are such letters.
They are those of the 6d bifundamental hypermultiplet in the index (\ref{free_10}) for $m=1$ and the weights of the M2-branes wrapped on the two-cycles of $S^4/\mathbb{Z}_k$ for $m\ge2$ \cite{Fujiwara:2021xgu}.
Hence for each of them the 4d chiral multiplet with the index $\cI^{\textrm{4d $\mathcal{N}=1$ chiral}_{0}}(X;p_1;p_2)$ replaces the conjugate letter counted by the instanton partition function by the letter $X$ of the 6d index.
This 4d chiral multiplet lives on $S^1\times S^3_{12}$, i.e.~on the fixed locus of the circle of the reduction.
There the D4-branes, the D6-brane and the singular locus meet (section \ref{sec_A_red_Zk}).
The coupling of this chiral multiplet to the boundary value of the conjugate scalar flips the boundary condition \cite{Gaiotto:2015una}.
The Neumann boundary condition of the conjugate scalar is replaced by that of the scalar of the letter $X$.
The Dirichlet boundary condition of a 3d $\mathcal{N}=2$ chiral multiplet is flipped to the Neumann boundary condition by a 2d chiral multiplet in the same way \cite{Dimofte:2017tpi}.

The factor $Z_{\mathrm{extra}}$ is related to the 7d vector multiplets in a similar way.
A 7d vector multiplet consists of a 6d $(1,0)$ vector multiplet and a 6d $(1,0)$ hypermultiplet in the adjoint representation.
The two complex scalars of this hypermultiplet have the weights $\alpha_A/\alpha_B$ and $e_3(\mathbf{p})\alpha_B/\alpha_A$ in the notation of the definition (\ref{hyper}).
With these weights the letters of this hypermultiplet are minus those of the 6d $(1,0)$ vector multiplet \cite{Kim:2026tej} up to a constant term.
For $\beta=\alpha$ we find
\begin{align}
&\underbrace{Z_{\mathrm{extra}}(p_3;p_1,p_2;\alpha,\alpha)\,\PE\Bigl[-\frac{(k-1)p_1p_2}{(1-p_1)(1-p_2)}\Bigr]}_{\text{$Z_{\mathrm{extra}}$ and relative $U(1)$ factors}}\;
\underbrace{\PE\left[\frac{(1+e_3(\mathbf{p}))\chi_{\mathrm{adj}}(\alpha)}{(1-p_1)(1-p_2)(1-p_3)}\right]}_{\text{6d adjoint hypermultiplet}}
\nonumber\\
\label{Zextra_flip}
&=\underbrace{\cI^{\textrm{4d $\mathcal{N}=1$ chiral}_{0}}(1;p_1;p_2)^{k-1}\prod_{1\le B<A\le k}\cI^{\textrm{4d $\mathcal{N}=1$ chiral}_{0}}\Bigl(\frac{\alpha_A}{\alpha_B};p_1;p_2\Bigr)}_{\text{4d chiral multiplets}}
\end{align}
as an identity of the arguments of $\PE$.
Here the constant terms $k-1$ of the Cartan components appear on both sides.
In the variables (\ref{frac_frame_a}) the roots $\alpha_A/\alpha_B$ with $A>B$ have the fractional momenta $\frac{B-A}{k}$ between $-1$ and $0$.
Thus for $\beta=\alpha$ the factor $Z_{\mathrm{extra}}$ and the 5d vector multiplets of the relative $U(1)$ factors give the contribution of the 6d $(1,0)$ vector multiplets contained in the 7d vector multiplets.
In this contribution the modes of negative fractional momentum and the constant modes of the Cartan components are flipped by 4d chiral multiplets on $S^1\times S^3_{12}$ as in the relation (\ref{flip_letters}).
The formula (\ref{A_Zk}) does not contain this contribution, since the 7d vector multiplets are not part of the 6d theory.

The two additional factors follow from physical requirements.
For $m=1$ the 6d theory is free, and the index must be the free index (\ref{free_10}).
For $m\ge2$ we divide by the same function $Z_{\mathrm{extra}}$.
The limit in which the D4-branes are far apart supports this choice, as we show below.
In this limit the function $Z_{\mathrm{extra}}$ is the factor of the instanton partition function which depends on the Coulomb branch parameters only through the ratios (\ref{det_ratio}).
We assume that the specialization (\ref{w_Zk}) does not change this factor.
The 4d boundary chiral multiplets make the index at $p_3=0$ invariant under the Weyl group of the flavor symmetry $SU(k)_a\times SU(k)_b$.
We also assume that no other factors appear at the higher orders in $p_3$.
The comparisons for $m\ge2$ below test these assumptions.

\paragraph{\texorpdfstring{\boldmath$m=1$}{m=1}}
For $m=1$ the formula (\ref{A_Zk}) reproduces the free index (\ref{free_10}) for all $k$.
For $m=1$ the Coulomb branch parameters are not frozen.
We denote by $w^{(I)}=w^{(I)}_1$ the parameter of the node $I$.
The instanton partition function of the circular quiver with the gauge group $U(1)^k$ is the trace of a product of $k$ vertex operators of free bosons, one for each 5d bifundamental hypermultiplet \cite{Carlsson:2013jka}.
This trace gives the closed form proposed in \cite{Benvenuti:2016dcs}.
In terms of the roots of $\widehat{\mathfrak{su}}(k)$ it is
\begin{align}
\label{Z_U1}
Z^{\mathbb{Z}_k}_1=\PE\Biggl[&\underbrace{\sum_{I=0}^{k-1}\sum_{\substack{\ell\ge1\\ k\nmid\ell}}\frac{\fq_I\cdots\fq_{I+\ell-1}}{(1-q_1)(1-q_2)}\Bigl(\frac{w^{(I)}}{\kappa w^{(I+\ell-1)}}-\frac{w^{(I-1)}}{w^{(I+\ell-1)}}-q_1q_2\frac{w^{(I)}}{w^{(I+\ell)}}+q_1q_2\kappa\frac{w^{(I-1)}}{w^{(I+\ell)}}\Bigr)}_{\text{real roots}}
\nonumber\\
&+\underbrace{\frac{\fq}{1-\fq}\,\frac{\sum_{I=0}^{k-1}\bigl(\frac{w^{(I+1)}}{\kappa w^{(I)}}+q_1q_2\kappa\frac{w^{(I)}}{w^{(I+1)}}\bigr)-q_1-q_2-(k-1)(1+q_1q_2)}{(1-q_1)(1-q_2)}}_{\text{imaginary roots}}\Biggr],
\end{align}
where $\fq=\prod_I\fq_I$ and the labels of the nodes are taken modulo $k$.
In our variables the instanton fugacities and the masses of the 5d bifundamental hypermultiplets of \cite{Benvenuti:2016dcs} are $\fq_I/\kappa$ and $\kappa w^{(I)}/w^{(I+1)}$.
The sum over $(I,\ell)$ is that over the real positive roots of $\widehat{\mathfrak{su}}(k)$.
Each of these roots is the sum of the simple roots of the $\ell$ consecutive nodes $I,I+1,\cdots,I+\ell-1$.
The powers $\fq^n$ are the imaginary roots.
Consider the weights $\fq_I\cdots\fq_{I+\ell-1}w^{(I-1)}/w^{(I+\ell-1)}$ and $\fq_I\cdots\fq_{I+\ell-1}w^{(I)}/w^{(I+\ell)}$ in the second and third terms.
With the arguments of the formula (\ref{A_Zk}) and the relation (\ref{det_ratio}) they are those of the real positive roots of $\widehat{\mathfrak{su}}(k)_a$ and $\widehat{\mathfrak{su}}(k)_b$ in the relation (\ref{Zextra_roots}).
These terms are called spurious in \cite{Benvenuti:2016dcs}.
They come from the D1-branes stretched between the parallel external NS5-branes of the web of 5-branes (section \ref{sec_neck_A}).
Together with the terms $-(k-1)(1+q_1q_2)$ of the imaginary roots they cancel $1/Z_{\mathrm{extra}}$.
The other terms together with the perturbative part and the 4d boundary chiral multiplets give the free index.

\paragraph{\texorpdfstring{Factor \boldmath$Z_{\mathrm{extra}}$ for $m\ge2$}{Factor Zextra for m>=2}}
The closed form (\ref{Z_U1}) also gives the factor $Z_{\mathrm{extra}}$ for $m\ge2$ at general Coulomb branch parameters.
We take general Coulomb branch parameters in the limit $|w^{(I)}_1|\ll|w^{(I)}_2|\ll\cdots\ll|w^{(I)}_m|$ with fixed ratios $w^{(I)}_a/w^{(J)}_a$.
In this limit the $m$ D4-branes are far apart along the singular locus, as the M5-branes on the tensor branch.
The factors $N_{\lambda\mu}(X)$ in the sum (\ref{Nek_Zk}) become $1$ for $X\rightarrow0$ and monomials for $X\rightarrow\infty$.
Hence the instanton partition function factorizes into those of the single D4-branes,
\begin{align}
\label{Z_sep}
Z^{\mathbb{Z}_k}_m(\fq_0,\cdots,\fq_{k-1};q_1,q_2;\kappa;w)&\longrightarrow\prod_{a=1}^mZ^{\mathbb{Z}_k}_1\bigl(\fq^{(a)}_0,\cdots,\fq^{(a)}_{k-1};q_1,q_2;\kappa;w_a\bigr),
\\
\label{q_sep}
\fq^{(a)}_I&=\fq_I\prod_{b<a}\frac{w^{(I)}_b}{w^{(I+1)}_b}\prod_{b>a}\frac{w^{(I-1)}_b}{w^{(I)}_b},
\end{align}
where $w_a$ denotes the parameters $w^{(I)}_a$ with $I=0,\cdots,k-1$.
The second and third terms of the real roots in the closed form (\ref{Z_U1}) for the $a$-th factor have the weights $R^{(a-1)}_{I,\ell}$ and $q_1q_2R^{(a)}_{I,\ell}$ with
\begin{align}
\label{R_sep}
R^{(a)}_{I,\ell}&=\fq_I\cdots\fq_{I+\ell-1}\prod_{b\le a}\frac{w^{(I)}_b}{w^{(I+\ell)}_b}\prod_{b>a}\frac{w^{(I-1)}_b}{w^{(I+\ell-1)}_b},\qquad a=0,\cdots,m.
\end{align}
For $a=1,\cdots,m-1$ the terms of $R^{(a)}_{I,\ell}$ in the $a$-th and $(a+1)$-th factors add up to the letters $-\frac{(1+q_1q_2)R^{(a)}_{I,\ell}}{(1-q_1)(1-q_2)}$.
These letters are those of the modes with positive fractional momentum of the 6d vector multiplet of the $a$-th gauge group $SU(k)$ on the tensor branch.
The weights $R^{(0)}_{I,\ell}$ and $R^{(m)}_{I,\ell}$ depend on the Coulomb branch parameters only through the ratios (\ref{det_ratio}).
They are the real roots of $\widehat{\mathfrak{su}}(k)_a$ and $\widehat{\mathfrak{su}}(k)_b$ in the function (\ref{Zextra}) for all $m$.
The terms $-(k-1)(1+q_1q_2)$ of the imaginary roots are divided in the same way.
Thus for all $m$ the instanton partition function in this limit is $Z_{\mathrm{extra}}$ times the contributions of the 6d fields on the tensor branch with nonzero momentum along the circle.
In M-theory the 7d vector multiplets on the intervals between the M5-branes give the 6d vector multiplets.
Those on the two half-lines outside the M5-branes give $Z_{\mathrm{extra}}$.
In \cite{Choi:2026ueu} the function $Z_{\mathrm{extra}}$ is obtained from the terms of the instanton partition function which do not depend on the Coulomb branch parameters.
There this function is checked by expansions for small $m$ and $k$.

\paragraph{\texorpdfstring{\boldmath$m=2$}{m=2}}
For $m=2$ and $k\le5$ the formula (\ref{A_Zk}) agrees with the index of \cite{Fujiwara:2021xgu} in its range of validity, i.e.~below the degree $12$.
Beyond this range the M2-branes wrapped twice \cite{Fujiwara:2021xgu} contribute.
The formula also gives these contributions.
In this range it agrees with the indices of \cite{Kim:2026tej} through the degrees $22$, $16$ and $14$ for $k=2,3,4$.
For $k=2$ the numerator in the definition (\ref{N_def}) is
\begin{align}
\label{Z2_m2_SO7}
N^{(2)}_{\mathbb{Z}_2}&=e_3\bigl(\chi^{\mathfrak{so}(7)}_{\mathbf{21}}+e_1\bigr)-e_2e_3\chi^{\mathfrak{so}(7)}_{\mathbf{7}}-e_3^2\bigl(\chi^{\mathfrak{so}(7)}_{\mathbf{35}}+1\bigr)+\mathcal{O}(\varepsilon^{13}),
\end{align}
where $e_i=e_i(\mathbf{p})$.
Here $\chi^{\mathfrak{so}(7)}_{\mathbf{7}}=\chi_2(\alpha)\chi_2(\beta)+\chi_3(v)$ with $v=(u_2/u_1)^{\frac12}$ is the character of the vector representation of $SO(7)\supset SU(2)_a\times SU(2)_b\times SU(2)_L$.
The representations $\mathbf{21}$ and $\mathbf{35}$ are the second and third antisymmetric powers of $\mathbf{7}$.
In the Higgs branch specialization $e_1(\mathbf{p})=e_2(\mathbf{p})=0$ of section \ref{sec_limits} this numerator is $u_1u_2\chi^{\mathfrak{so}(7)}_{\mathbf{21}}-(u_1u_2)^2(\chi^{\mathfrak{so}(7)}_{\mathbf{35}}+1)$.
The Higgs branch is proposed in \cite{Hanany:2018vph} to be the closure of the next-to-minimal nilpotent orbit of $\mathfrak{so}(7)$.
Its relations at the second order are those of $\mathbf{35}\oplus\mathbf{1}$ in the symmetric square $\mathrm{Sym}^2\mathbf{21}=\mathbf{1}\oplus\mathbf{27}\oplus\mathbf{35}\oplus\mathbf{168}$.

For $k=3,4$ the numerators are \cite{Kim:2026tej}
\begin{align}
\label{N_Z3}
N^{(2)}_{\mathbb{Z}_3}&=e_3\bigl(\chi_{\mathbf{35}}+e_1-e_2\bigr)+e_3^{\frac32}(1-e_2)\chi_{\mathbf{20}}-e_3^2\chi_{\mathbf{35}}-e_3^{\frac52}\bigl(\chi_{\mathbf{70}}+\chi_{\overline{\mathbf{70}}}\bigr)+\mathcal{O}(\varepsilon^{17}),
\\
\label{N_Z4}
N^{(2)}_{\mathbb{Z}_4}&=e_3\bigl(\chi_{\mathbf{63}}+e_1-e_2\bigr)+e_3^2\bigl((1-e_2)\chi_{\mathbf{70}}-\chi_{\mathbf{63}}\bigr)+\mathcal{O}(\varepsilon^{17})
\end{align}
with the characters of $SU(6)$ for $k=3$ and of $SU(8)$ for $k=4$.
The weights of $SU(2k)$ are given in section \ref{sec_setup}.
Here $\mathbf{20}$ of $SU(6)$ and $\mathbf{70}$ of $SU(8)$ are the third and fourth antisymmetric powers of the fundamental representations.
The representation $\mathbf{70}$ of $SU(6)$ is the complement of $\mathbf{20}$ in the product of the fundamental representation and its antisymmetric square.
In all our evaluations the formula (\ref{A_Zk}) gives these numerators, i.e.~through the degrees $16$ and $14$.
For $k=2$ Table \ref{tab_M5_Z2} of Appendix \ref{app_tests_M5_exp} shows the expansions for $m=2,3$ in terms of the characters.

\paragraph{\texorpdfstring{Higher \boldmath$m$}{Higher m}}
For $m=3,4,5$ the formula (\ref{A_Zk}) also agrees with the index of \cite{Fujiwara:2021xgu} through the computed degrees (Appendix \ref{app_tests}).
These degrees lie below the degree $6m$.
In general the weights of the M2-branes wrapped on the two-cycles of $S^4/\mathbb{Z}_k$ contain the powers $u_1^m$ and $u_2^m$.
Hence the range of validity of the index of \cite{Fujiwara:2021xgu}, below the degree $6m$, grows with $m$.
For $m\rightarrow\infty$ with $|u_1|,|u_2|<1$ the index is expected to become that of the supergravity (\ref{grav_Zk}).

\subsubsection{\texorpdfstring{Properties for $\mathbb{C}^2/\mathbb{Z}_k$}{Properties for C2/Zk}}
\label{sec_A_prop}
The formula (\ref{A_Zk}) takes closed forms at the zeroth and first orders in $p_3$.
We compare these closed forms with the free index and with the large $m$ limit.
We also list the symmetries of the index (\ref{DEF_10}).

\paragraph{Refined twisted limit}
In the refined twisted limit $p_3\rightarrow0$ of section \ref{sec_limits} with $u_2$ fixed the last two factors of the expression (\ref{A_Zk_ratio}) are $1$.
The index then becomes
\begin{align}
\label{p3zero}
\cI^{m\,\mathrm{M5}}_{\mathbb{Z}_k}\Bigr|_{p_3=0}&=\PE\left[\frac{\sum_{n=1}^{m-1}u_2^{kn}+u_2^m\chi_{\bar{\mathbf{k}}}(\alpha)\chi_{\mathbf{k}}(\beta)-p_1p_2\sum_{n=0}^{m-1}u_2^{kn}}{(1-p_1)(1-p_2)}\right].
\end{align}
The letter $u_2^m\chi_{\bar{\mathbf{k}}}(\alpha)\chi_{\mathbf{k}}(\beta)$ is the leading term of the contribution of the M2-brane wrapped on a two-cycle of $S^4/\mathbb{Z}_k$ in \cite{Fujiwara:2021xgu}.
This M2-brane is in the bifundamental representation of $SU(k)_a\times SU(k)_b$.
The other letters are the letters of the index (\ref{HN_20}) of the 6d $(2,0)$ theory on $km$ M5-branes at $p_3=0$ which are invariant under $u_2\rightarrow e^{\frac{2\pi i}{k}}u_2$, except the letter $u_2^{km}$.
For $m\rightarrow\infty$ with $|u_2|<1$ the closed form (\ref{p3zero}) becomes the refined twisted limit (\ref{lim_rt_grav}) of the index (\ref{grav_Zk}) of the supergravity.
For $m=1$ the closed form is the refined twisted limit (\ref{lim_rt_ex}) of the free index (\ref{free_10}).
For $k=1$ the formula (\ref{A_Zk}) is the Higgsed Nekrasov partition function (\ref{HN_20}).
Then the closed form (\ref{p3zero}) is the refined twisted limit of the index (\ref{HN_20}), i.e.~its perturbative part.
This limit was obtained in \cite{Okazaki:2026gwj} from the indices of the M2-branes.

\paragraph{Half-BPS limit}
In the half-BPS limit the closed form (\ref{p3zero}) gives
\begin{align}
\label{lim_Zk_half}
\cI^{m\,\mathrm{M5}}_{\mathbb{Z}_k}\Bigr|_{p_1=p_2=p_3=0}&=\PE\Bigl[\sum_{n=1}^{m-1}u_2^{kn}+u_2^m\chi_{\bar{\mathbf{k}}}(\alpha)\chi_{\mathbf{k}}(\beta)\Bigr].
\end{align}
This limit is the Hilbert series of the holomorphic functions of the scalars $Q_1,\cdots,Q_m$ of the weight $u_2$ in the 6d bifundamental hypermultiplets on the tensor branch.
Here the functions are invariant under the gauge group $SU(k)^{m-1}$ and under the permutations $S_m$ of the M5-branes.
The gauging of $S_m$ at the conformal point is the proposal of \cite{Hanany:2018vph} for the Higgs branch.
The gravity dual supports this gauging \cite{Bergman:2020bvi}.
There are two kinds of generators.
The first kind consists of the elementary symmetric polynomials of the degrees $n=1,\cdots,m-1$ in the baryons $B_i=\det Q_i$, which have the weights $u_2^{kn}$.
The second kind is the meson $M=Q_1\cdots Q_m$ of the weight $u_2^m$ in the bifundamental representation of $SU(k)_a\times SU(k)_b$.
The relation $\prod_iB_i=\det M$ \cite{Bergman:2020bvi} removes the polynomial of the degree $m$ from the generators.
In type IIA string theory the meson is dual to a fundamental string stretched between the two poles of the internal space \cite{Bergman:2020bvi}.
In M-theory this string is the M2-brane wrapped on a two-cycle through the two fixed points of $S^4/\mathbb{Z}_k$.

\paragraph{\texorpdfstring{First order in \boldmath$p_3$}{First order in p3}}
In the formula (\ref{A_Zk}) the powers of $p_3$ count the momentum along the circle.
This momentum is carried by the instantons.
By the fugacities (\ref{q_Zk}) and (\ref{q_Zk_last}) only the fractional instantons at the node $k-1$ carry the power of $p_3$ in the variables $\alpha$ and $\beta$, in accordance with the relation (\ref{q_prod}).
Hence the term of the order $p_3$ with $u_2$ fixed comes from two sources.
The first source consists of the configurations with a single fractional instanton at the node $k-1$.
These configurations contain any numbers of fractional instantons at the other nodes.
The second source is the term of the order $p_3$ of the second factor of the expression (\ref{A_Zk_ratio}).
The terms of this order also have a closed form.
In all our evaluations we find
\begin{align}
\label{p3first}
&\frac{\cI^{m\,\mathrm{M5}}_{\mathbb{Z}_k}}{\cI^{m\,\mathrm{M5}}_{\mathbb{Z}_k}\bigr|_{p_3=0}}
=1+\frac{p_3}{(1-p_1)(1-p_2)(1-p_1p_2u_2^{k(m-1)})}\bigl[p_1p_2(1-u_2^{k(m-1)})(\chi_{\mathrm{adj}}(\alpha)+\chi_{\mathrm{adj}}(\beta))
\nonumber\\
&\quad+(1-p_1p_2)\Bigl(u_2^m\chi_{\bar{\mathbf{k}}}(\alpha)\chi_{\mathbf{k}}(\beta)+p_1p_2u_2^{k(m-1)-m}\chi_{\mathbf{k}}(\alpha)\chi_{\bar{\mathbf{k}}}(\beta)
\nonumber\\
&\qquad+(p_1p_2+u_2^k)\sum_{n=0}^{m-2}u_2^{kn}-(p_1+p_2)\sum_{n=0}^{m-1}u_2^{kn}\Bigr)\bigr]+\mathcal{O}(p_3^2).
\end{align}
For $m=1$ the closed form (\ref{p3first}) is the term of the order $p_3$ of the free index (\ref{free_10}).
For $k=1$ it is that of the formula (\ref{HN_20}).
The single instanton of this formula gives the denominator $1-p_1p_2u_2^{m-1}$.
This denominator becomes $1-p_1p_2u_2^{k(m-1)}$ for general $k$.
For $m\rightarrow\infty$ with $|u_2|<1$ the letters in the bifundamental representations drop out.
The closed form (\ref{p3first}) then becomes the term of the order $p_3$ of the index (\ref{grav_Zk}) of the supergravity.
Hence the formula is consistent with the large $m$ limit at the zeroth and first orders in $p_3$.
The expansions of the whole formula (\ref{A_Zk}) become the index (\ref{grav_Zk}) of the supergravity in this limit (Appendix \ref{app_tests}).

\paragraph{Symmetries}
The index (\ref{DEF_10}) is invariant under the following transformations.
\begin{itemize}
\item The permutations of $p_1$, $p_2$ and $p_3$.
\item The Weyl group of $SU(k)_a\times SU(k)_b$, which permutes the components of $\alpha$ and those of $\beta$.
\item The exchange $u_1\leftrightarrow u_2$ combined with $(\alpha,\beta)\rightarrow(\alpha^{-1},\beta^{-1})$, which exchanges $R_{12}$ and $R_{34}$ and conjugates the representations of the flavor symmetry.
\item The transformation $(\alpha,\beta)\rightarrow(\beta^{-1},\alpha^{-1})$, which exchanges the two ends of the 6d linear quiver on the tensor branch.
\end{itemize}
For $k=2$ the last two are $u_1\leftrightarrow u_2$ and $\alpha\leftrightarrow\beta$ up to the Weyl group of $SU(2)_a\times SU(2)_b$.
The exchange $u_1\leftrightarrow u_2$ generates the Weyl group of $SU(2)_L$.
The formula (\ref{A_Zk}) is manifestly symmetric only under $p_1\leftrightarrow p_2$.
Its expansions have all these symmetries.
For $m=2$ they are also symmetric under the exchanges $\alpha\beta\leftrightarrow u_1/u_2$ for $k=2$ and $(u_1/u_2)^{\frac12}\alpha_1\leftrightarrow(u_2/u_1)^{\frac12}\beta_1$ for $k=3,4$.
Together with the above symmetries these exchanges generate the Weyl groups of $SO(7)$ and $SU(2k)$, respectively (section \ref{sec_setup}).

\subsection{M9-brane}
\label{sec_A_M9brane}
The Higgsed Nekrasov partition function also exists for the index (\ref{DEF_M9}) of $m$ M5-branes on the M9-brane.
We first describe the reduction (section \ref{sec_A_M9}).
We then propose the formula (section \ref{sec_A_M9_formula}) and study its properties (section \ref{sec_A_M9_prop}).

\subsubsection{Type IIA reduction for the M9-brane}
\label{sec_A_M9}
Since $R_{12}$ rotates a plane of the directions $\mathbb{C}^2$ of the M9-brane, the circle generated by $J_{56}+R_{12}$ lies along the M9-brane.
The reduction along this circle to type IIA string theory with the Wilson line of section \ref{sec_neck_M9} gives the D4-branes on $S^1\times B^4$.
These D4-branes lie on the O8-plane with the eight D8-branes and end on the D6-brane along $S^1\times S^3_{12}$ as in section \ref{sec_A_red}.
The D6-brane extends along the half-line $y\ge0$ of $\mathbb{R}$ and meets the O8-plane and the D8-branes at $y=0$ (Table \ref{tab_IIA_A} and Figure \ref{fig_D6_A}(d)).
The theory on the D4-branes is the 5d $USp(2m)$ gauge theory of section \ref{sec_neck_M9}.
The Wilson line shifts the momentum along the circle by $-F_8$.
The eigenvalues of $F_8$ are $0$ and $\pm1$ on $\mathbf{120}$ and $\pm\frac12$ on $\mathbf{128}$.
Since the circle shrinks on its fixed locus, we realize the Wilson line by the reduction along the circle generated by $J_{56}+R_{12}-F_8$.
As in section \ref{sec_A_red} the fugacity $p_3$ couples to $J_{56}+R_{12}$.
The weight $p_3^{J_{56}+R_{12}}x_8^{F_8}$ of a state is $(p_3^{\frac12})^{2(J_{56}+R_{12}-F_8)}(x_8p_3)^{F_8}$.
Hence the instanton number of the 5d theory is $2(J_{56}+R_{12}-F_8)$, the instanton fugacity is $p_3^{\frac12}$ and the eighth flavor has the fugacity $x_8p_3$.
The modes of the eighth flavor with zero momentum along this circle carry one unit of $J_{56}+R_{12}$.
Hence this flavor has a unit flux on the two-sphere which surrounds the fixed locus in the space $\mathbb{R}^3$ of the coordinates (\ref{coord_A}).
The end of a D6-brane on a D8-brane is a unit magnetic charge for the gauge field on the D8-brane \cite{Strominger:1995ac,Gaiotto:2014lca}.
We interpret the flux as that of the D6-brane ending on the D8-brane of the eighth flavor.
The orientifold projection allows only an even number of D6-branes to cross the O8-plane \cite{Hanany:1997gh}, in agreement with this interpretation.
The parameters of the $\Omega$-deformation are $q_1=p_1$ and $q_2=p_2$.
The scalar fields of the 5d antisymmetric hypermultiplet have the weights $\kappa q_1q_2=u_2$ and $\kappa^{-1}=p_1p_2/u_2$, as those of the 5d adjoint hypermultiplet in the index (\ref{HN_20}).

\subsubsection{Formula for the M9-brane}
\label{sec_A_M9_formula}
We first state the formula.
We then derive it from the Dirichlet half-index of the $USp(2m)$ gauge theory.
We propose that the index of $m$ M5-branes on the M9-brane is
\begin{align}
\label{HN_M9}
&\cI^{m\,\mathrm{M5}}_{\mathrm{M9}}(u_1,u_2;p_1,p_2,p_3;x)
=\underbrace{\prod_{j=0}^{m-1}\frac{(p_1^2p_2^2x_8^2p_3^2u_2^{m-1+j};p_1,p_2)_{\infty}}{(u_2^{j+1};p_1,p_2)_{\infty}\prod_{l=1}^7\prod_{s=\pm1}(p_1p_2x_8p_3u_2^jx_l^s;p_1,p_2)_{\infty}}}_{\text{perturbative part}}
\nonumber\\
&\times\underbrace{Z^{USp(2m)}\Bigl(\fq=p_3^{\frac12};\,q_1=p_1,q_2=p_2;\,\kappa=\frac{u_2}{p_1p_2};\,y^{\mathrm{H}};\,w\Bigr)}_{\text{instantons at the center of $B^4$}},
\end{align}
where $u_1u_2=p_1p_2p_3$.
The fugacities of the eight flavors and the Coulomb branch parameters are
\begin{align}
\label{yH_M9}
y^{\mathrm{H}}&=\bigl(x_1,\cdots,x_7,x_8p_3\bigr),
\\
\label{w_M9}
w_i&=(p_1p_2)^{\frac12}x_8p_3\,u_2^{m-i},\qquad i=1,\cdots,m.
\end{align}
The function $Z^{USp(2m)}$ is the instanton partition function of the 5d $USp(2m)$ gauge theory with the instanton fugacity $\fq$, the fugacities $y^{\mathrm{H}}_l$ of the eight flavors and the Coulomb branch parameters $w_i$ (Appendix \ref{app_USp_m}).
It is the index of the quantum mechanics of the D0-branes on the D4-branes, the D8-branes and the O8-plane without the contribution of the D0-branes which are not bound to the D4-branes \cite{Kim:2012gu,Hwang:2014uwa}.
From eight instantons this index has contributions of degenerate poles, which we also define in Appendix \ref{app_USp_deg}.
The E-strings come from the M2-branes stretched between the M9-brane and the M5-branes.
The M-strings come from those stretched between the M5-branes \cite{Haghighat:2013gba}.
On the tensor branch the instanton partition function of the 5d $USp(2m)$ gauge theory gives the elliptic genera of the E-strings and of the M-strings.
This relation was found for $m=1$ in \cite{Kim:2014dza} and was tested for $m=2$ at low orders in \cite{Gadde:2015tra}.
Through the factor $x_8p_3$ of the Coulomb branch parameters (\ref{w_M9}) the electric charges of the states contribute to $F_8$.
The weight $(p_1p_2p_3)^{\frac12}$ of an E-string contributes $\frac12$ to $J_{56}+R_{12}$.
Hence the instanton number $2(J_{56}+R_{12}-F_8)$ is the number $2P_{\mathrm{KK}}+n_{\mathrm{E}}-2F_8$ of section \ref{sec_neck_M9} with the momentum $P_{\mathrm{KK}}=J_{56}+R_{12}-\frac{n_{\mathrm{E}}}{2}$.

The formula (\ref{HN_M9}) follows from the Dirichlet half-index of the $USp(2m)$ gauge theory by the Higgsing at the boundary as in section \ref{sec_A_red}.
Under the Dirichlet boundary condition $USp(2m)$ becomes a global symmetry of the boundary with the fugacities $w_i$.
We take the Neumann boundary condition for the scalar of the weight $u_2$ of the 5d antisymmetric hypermultiplet and for the scalars of the weights $(p_1p_2)^{\frac12}y^{\mathrm{H}}_lw_i^{\pm1}$ of the 5d fundamental hypermultiplets.
For this theory the definition (\ref{DEF_II}) contains the factor $\prod_lx_l^{F_l}$ of the index (\ref{DEF_M9}), and the instanton number is $2(J_{56}+R_{12}-F_8)$.
The Dirichlet half-index is
\begin{align}
\label{Dir_M9}
\II^{USp(2m)}_{\mathcal{D}}&=\underbrace{\frac{\prod_{\mu\in\mathrm{adj}}(p_1p_2w^{\mu};p_1,p_2)_{\infty}}{\prod_{\mu\in\mathrm{asym}}(u_2w^{\mu};p_1,p_2)_{\infty}\prod_{l,\,\mu\in\mathrm{fund}}((p_1p_2)^{\frac12}y^{\mathrm{H}}_lw^{\mu};p_1,p_2)_{\infty}}}_{\text{perturbative part}}
\underbrace{Z^{USp(2m)}}_{\text{instantons}},
\end{align}
where $l=1,\cdots,8$ and the arguments of $Z^{USp(2m)}$ are those in the formula (\ref{HN_M9}).
Here $w^{\mu}$ runs over the weights, with multiplicities, of the adjoint and fundamental representations of $USp(2m)$ and of the antisymmetric square of the latter.
The Higgsing gives vacuum expectation values to two kinds of scalar fields.
The antisymmetric square contains the adjoint representation of $U(m)\subset USp(2m)$.
The fundamental representation of $U(m)$ has the weights $w_i$.
Consider the scalar field of the weight $u_2$ in the 5d antisymmetric hypermultiplet.
Its components of the weights $u_2w_{i+1}/w_i$ have the vacuum expectation value $\rho(t_+)$ of the principal embedding $\rho=[m]$ into $\mathfrak{u}(m)$ as in section \ref{sec_A_red}.
The component of the weight $(p_1p_2)^{\frac12}x_8p_3/w_m$ of the scalar field in the eighth flavor also has a vacuum expectation value.
This vacuum expectation value fixes the center of $U(m)$.
Hence the fugacities are specialized by the $m$ conditions
\begin{subequations}
\label{Higgs_cond_M9}
\begin{align}
u_2\frac{w_{i+1}}{w_i}&=1,\qquad i=1,\cdots,m-1,\\
\frac{(p_1p_2)^{\frac12}x_8p_3}{w_m}&=1.
\end{align}
\end{subequations}
The solution of these conditions is the specialization (\ref{w_M9}).
Hence no Coulomb branch parameter remains.

As for the Nahm pole (\ref{Nahm_pole_Zk}), the real scalar $\sigma$ of the 5d vector multiplet has the Nahm pole $\sigma\simeq\sigma_0/x$ near the boundary at $x=0$.
Here $x$ is the first of the coordinates (\ref{coord_A}) and differs from the fugacities $x_l$ of $E_8$.
The matrix $\sigma_0=\mathrm{diag}(s_1,\cdots,s_m,-s_1,\cdots,-s_m)$ is in the Cartan subalgebra of $\mathfrak{usp}(2m)$ in the basis in which $w_i^{\pm1}$ are the fugacities of the fundamental representation.
We write $\langle\sigma_0,\mu\rangle=\sum_in_is_i$ for the charges $\mu=(n_1,\cdots,n_m)$ of the weight $\prod_iw_i^{n_i}$.
We take the masses of the flavors to be constant.
As in the equation (\ref{Nahm_Zk_C}), the component $\Phi_{\mu}$ with the charges $\mu$ of the scalar fields of the 5d hypermultiplets obeys $\partial_x\Phi_{\mu}+\langle\sigma_0,\mu\rangle\Phi_{\mu}/x=0$ near the boundary.
Hence it behaves as $x^{-\langle\sigma_0,\mu\rangle}$.
The components with the vacuum expectation values behave as $1/x$.
Therefore $s_{i+1}-s_i=-s_m=1$, i.e.~$s_i=i-m-1$.
The counterpart of the equation (\ref{Nahm_Zk_R}) is then solved by nonzero vacuum expectation values of these components.
The components with $\langle\sigma_0,\mu\rangle>0$ are singular at the boundary, whereas those with $\langle\sigma_0,\mu\rangle<0$ vanish there.

At the specialization (\ref{w_M9}) the factors of the half-index (\ref{Dir_M9}) split as in the decomposition (\ref{spin_split}), and
\begin{align}
\label{Dir_Nahm_M9}
\II^{USp(2m)}_{\mathcal{D}}
&=\II^{USp(2m)}_{\mathrm{Nahm}}\underbrace{\prod_{g\in\mathcal{F}^{\mathrm{M9}}}\cI^{\textrm{4d $\mathcal{N}=1$ chiral}_{0}}(g;p_1;p_2)}_{\text{Goldstone modes}}
\underbrace{\prod_{i,l}\cI^{\textrm{4d $\mathcal{N}=1$ chiral}_{1}}\Bigl(\frac{x_l}{w_i};p_1;p_2\Bigr)}_{\text{seven flavors}}
\end{align}
with $i=1,\cdots,m$ and $l=1,\cdots,7$, where $\II^{USp(2m)}_{\mathrm{Nahm}}$ is the half-index of the Nahm pole boundary condition, i.e.~the formula (\ref{HN_M9}).
The set $\mathcal{F}^{\mathrm{M9}}$ consists of $w_i/w_j$, $u_2w_j/w_i$, $w_iw_j$ and $u_2/(w_iw_j)$ with $i<j$ and of $w_i^2$ and $(p_1p_2)^{\frac12}x_8p_3/w_i$.
These $2m^2$ weights are those of the Goldstone modes of $USp(2m)$ broken by the vacuum expectation values.
The number of these modes is the dimension of the orbit of the vacuum expectation values under $Sp(2m,\mathbb{C})$.
Indeed, on the space $\mathbb{C}^{2m+1}$ of the $2m$ colors and the eighth flavor the vacuum expectation values form a single nilpotent block $t_+$.
The subalgebra of $\mathfrak{sp}(2m)$ which preserves them is spanned by the $m$ powers $t_+^n$ with $n=m+1,\cdots,2m$.
Hence the orbit has the dimension $m(2m+1)-m=2m^2$.
Among the Goldstone modes the $m$ factors $\cI^{\textrm{4d $\mathcal{N}=1$ chiral}_{0}}(1;p_1;p_2)$ come from the components with the vacuum expectation values.
The $7m$ factors of the seven flavors in the relation (\ref{Dir_Nahm_M9}) are the indices of 4d chiral multiplets with the R-charge $1$.
These 4d chiral multiplets are not Goldstone modes.
The division by their indices removes the components of the seven flavors with the weights $(p_1p_2)^{\frac12}x_l/w_i$.
These components are singular at the boundary since $\langle\sigma_0,\mu\rangle=-s_i=m+1-i>0$.
The division also adds the partners of these components with the weights $(p_1p_2)^{\frac12}w_i/x_l$ in the 5d hypermultiplets.
Hence the seven flavors contribute the letters $(p_1p_2)^{\frac12}w_i(x_l+x_l^{-1})$.
These letters form the vector representation of $SO(14)$.
No choice of the components of the 5d fundamental hypermultiplets with the Neumann boundary condition is invariant under both $USp(2m)$ and $SO(14)$.
Hence the Dirichlet half-index (\ref{Dir_M9}) breaks $SO(14)$ to $U(7)$.
Removing the Goldstone modes and the 4d chiral multiplets of the seven flavors, we obtain the formula (\ref{HN_M9}).
By the conditions (\ref{Higgs_cond_M9}) the parameters $w_i$ depend on $x_8$.
Hence the formula (\ref{HN_M9}) is manifestly covariant only under $SO(14)\times U(1)\subset E_8$ with the fugacities $x_1,\cdots,x_7$ and $x_8$.

The perturbative part of the formula (\ref{HN_M9}) comes from the components of the 5d fields whose charges $\mu$ satisfy $\langle\sigma_0,\mu\rangle<0$ and from the Cartan components.
The weights $\prod_iw_i^{n_i}$ of the former have positive degrees at the parameters (\ref{w_M9}).
Indeed, at these parameters the perturbative part is
\begin{align}
\label{A_M9_w}
&\PE\Biggl[\frac{1}{(1-p_1)(1-p_2)}\Biggl(\underbrace{m(u_2-p_1p_2)}_{\text{Cartan components}}+\underbrace{\Bigl(u_2+\frac{p_1p_2}{u_2}-1-p_1p_2\Bigr)\sum_{1\le i<j\le m}\Bigl(\frac{w_i}{w_j}+w_iw_j\Bigr)}_{\text{5d vector and antisymmetric hypermultiplets}}
\nonumber\\
&\qquad-\underbrace{(1+p_1p_2)\sum_{i=1}^mw_i^2}_{\text{long roots of the 5d vector multiplet}}+\underbrace{(p_1p_2)^{\frac12}\sum_{i=1}^mw_i\sum_{l=1}^8\bigl(y^{\mathrm{H}}_l+(y^{\mathrm{H}}_l)^{-1}\bigr)}_{\text{5d fundamental hypermultiplets}}\Biggr)\Biggr].
\end{align}
For the 6d $(2,0)$ theory the roots $w_i/w_j$ with $i<j$ of $U(m)$ likewise have $\langle\sigma_0,\mu\rangle<0$ for $\sigma_0=\rho(t_3)$.
The contributions of the 5d vector multiplet and of the 5d adjoint hypermultiplet for these roots and for the Cartan components give the perturbative part of the index (\ref{HN_20}) at the specialization (\ref{w_principal}).

\subsubsection{Properties for the M9-brane}
\label{sec_A_M9_prop}
The formula (\ref{HN_M9}) takes closed forms at the zeroth and first orders in $p_3$.
We compare these closed forms with the index of the supergravity for large $m$.
We then study the higher orders in $p_3$, the dependence on $m$, the symmetries of the index (\ref{DEF_M9}) and the Higgs branch.
We expand the formula (\ref{HN_M9}) in $p_3$ with $u_2$ fixed.
The parameters $y^{\mathrm{H}}$ and $w$ of this formula depend on $x_8$ and $p_3$ only through $x_8p_3$.
Hence the terms of the order $p_3^n$ with the eigenvalue $F_8$ come from $2(n-F_8)$ instantons.
Since the number of the instantons is non-negative, these terms have $F_8\le n$.
The Weyl group of $E_8$ contains an element which reverses the signs of $F_7$ and $F_8$.
Hence for an index invariant under this group these terms have $|F_8|\le n$.
We have evaluated the terms of up to nine instantons for $m\le5$.
These terms satisfy this bound.
We assume it for the terms of more instantons.
Then the terms through the order $p_3$ come from at most four instantons, and those of the order $p_3^2$ come from at most eight instantons.
The closed forms and the letters below describe all the evaluated terms.

\paragraph{\texorpdfstring{Large \boldmath$m$ limit}{Large m limit}}
In the large $m$ limit we expect that the index becomes that of the supergravity on $AdS_7\times S^4/\mathbb{Z}_2$ \cite{Berkooz:1998bx,Gimon:1999yu}.
Here $\mathbb{Z}_2$ reflects the direction $\mathbb{R}$ of the internal sphere $S^4\subset\mathbb{C}^2\times\mathbb{R}$.
The fixed locus $S^3$ of the reflection carries the 10d vector multiplet of $E_8$.
The supercharges which are odd under the reflection are the doublets of $SU(2)_L$.
The chiral primary operators of the $n$-th Kaluza-Klein multiplet contribute the letters $h_n$ with
\begin{align}
\label{h_j}
h_j&=\sum_{a=0}^ju_1^au_2^{j-a}.
\end{align}
The function $h_j$ is $(u_1u_2)^{\frac j2}$ times the character of the representation of $SU(2)_L$ of the dimension $j+1$.
Hence the reflection acts on this multiplet as $(-1)^{2F_L-n}$.
By the relation $(1-p_1)(1-p_2)(1-p_3)\,i^{AdS_7\times S^4}=\frac{(1-p_1p_2)(1-p_1p_3)(1-p_2p_3)}{(1-u_1)(1-u_2)}-1+e_3(\mathbf{p})$
we identify the letters of the $n$-th multiplet as $h_n-e_2(\mathbf{p})h_{n-1}+e_1(\mathbf{p})e_3(\mathbf{p})h_{n-2}-e_3(\mathbf{p})^2h_{n-3}$ with $h_j=0$ for $j<0$, together with $e_3(\mathbf{p})$ for $n=1$.
Here each factor $-p_ip_j$ comes from an odd supercharge.
The reflection keeps $h_n+e_1(\mathbf{p})e_3(\mathbf{p})h_{n-2}$.
The moment map operators of a flavor symmetry are the scalars of its current multiplet.
They are in the adjoint representation of the flavor symmetry and in the triplet of $SU(2)_R$.
Their components with $R=1$ contribute the letters $e_3(\mathbf{p})$ times the character of the adjoint representation.
For the Kaluza-Klein modes of the 10d vector multiplet on $S^3$ we take the letters $e_3(\mathbf{p})h_j\chi^{\mathfrak{e}_8}_{\mathbf{248}}$ with $j\ge0$.
They are the contributions of the moment map operators of $E_8$ times the holomorphic functions on $\mathbb{C}^2$ of the polynomial degree $j$.
We obtain
\begin{align}
\label{grav_M9}
\cI^{AdS_7\times S^4/\mathbb{Z}_2}&=\PE\left[\frac{1}{\prod_{i=1}^3(1-p_i)}\Biggl(\frac{\overbrace{1+e_1e_3}^{\text{Kaluza-Klein modes}}+\overbrace{e_3\chi^{\mathfrak{e}_8}_{\mathbf{248}}}^{\text{10d vector multiplet}}}{(1-u_1)(1-u_2)}-1\Biggr)\right],
\end{align}
where $e_i=e_i(\mathbf{p})$.
This index includes the free 6d hypermultiplet with the letters $h_1=u_1+u_2$.
We compare the formula (\ref{HN_M9}) with this index below.

\paragraph{Refined twisted limit}
By the bound $|F_8|\le n$ at the order $p_3^n$ only the perturbative part contributes in the refined twisted limit $p_3\rightarrow0$ of section \ref{sec_limits} with $u_2$ fixed.
The index then becomes
\begin{align}
\label{M9_p3zero}
\cI^{m\,\mathrm{M5}}_{\mathrm{M9}}\Bigr|_{p_3=0}&=\PE\left[\frac{\sum_{j=1}^mu_2^j}{(1-p_1)(1-p_2)}\right].
\end{align}
The letters of this limit are those of the index (\ref{HN_20}) of the 6d $(2,0)$ theory on $m$ M5-branes at $p_3=0$ without the fermionic letters $-p_1p_2u_2^j$ with $j=0,\cdots,m-1$.
For $m\rightarrow\infty$ with $|u_2|<1$ the closed form (\ref{M9_p3zero}) becomes the refined twisted limit $\PE\bigl[\frac{u_2}{(1-u_2)(1-p_1)(1-p_2)}\bigr]$ of the index (\ref{grav_M9}) of the supergravity.
In this index the reflection removes the fermionic letters $-p_1p_2u_2^{n-1}$ of the Kaluza-Klein modes.
The closed form (\ref{M9_p3zero}) differs from the limit of the index of the supergravity by the letters $-\frac{u_2^{m+1}}{(1-u_2)(1-p_1)(1-p_2)}$.
These letters are the refined twisted limit of the contribution of a single wrapped M2-brane ending on the M9-brane (section \ref{sec_M2_M9}).
For $m=1$ the closed form is the refined twisted limit $\PE\bigl[\frac{u_2}{(1-p_1)(1-p_2)}\bigr]$ of the index of the free 6d hypermultiplet of the center of mass.
The E-string theory in the relation (\ref{m1_M9}) contributes from the order $p_3$.

\paragraph{Half-BPS limit}
In the half-BPS limit the closed form (\ref{M9_p3zero}) gives
\begin{align}
\label{lim_M9_half}
\cI^{m\,\mathrm{M5}}_{\mathrm{M9}}\Bigr|_{p_1=p_2=p_3=0}&=\prod_{j=1}^m\frac{1}{1-u_2^j}.
\end{align}
This is the limit (\ref{lim_Zk_half}) for $k=1$, i.e.~the half-BPS limit of the index of the 6d $(2,0)$ theory on $m$ M5-branes.
It is the Hilbert series of the holomorphic functions of the scalars of the weight $u_2$ in the $m$ 6d hypermultiplets on the tensor branch which are invariant under the permutations $S_m$ of the M5-branes.
These scalars describe the positions of the M5-branes along the plane of $v_2$ in the M9-brane.

\paragraph{\texorpdfstring{First order in \boldmath$p_3$}{First order in p3}}
At the order $p_3$ the perturbative part gives the terms with $F_8=1$.
The terms with $F_8=\frac12$, $0$, $-\frac12$ and $-1$ come from one, two, three and four instantons.
The terms of this order also have a closed form.
For $m\le5$ the formula (\ref{HN_M9}) gives
\begin{align}
\label{M9_letters}
\frac{\cI^{m\,\mathrm{M5}}_{\mathrm{M9}}}{\PE\Bigl[\frac{u_1+u_2}{(1-p_1)(1-p_2)(1-p_3)}\Bigr]}
&=\PE\Biggl[\frac{\sum_{j=2}^{m}h_j+\bigl(e_3\chi^{\mathfrak{e}_8}_{\mathbf{248}}+e_1e_3\bigr)\sum_{j=0}^{m-1}h_j}{(1-p_1)(1-p_2)(1-p_3)}+\mathcal{O}(p_3^2)\Biggr]
\end{align}
to all orders in $p_1$, $p_2$ and $u_2$, with $e_i=e_i(\mathbf{p})$ and with the functions $h_j$ in the definition (\ref{h_j}).
The denominator on the left-hand side of the relation (\ref{M9_letters}) is the index $\cI^{\textrm{6d $(1,0)$ hyp}}(u_2)$ in the definition (\ref{hyper}) of the free 6d hypermultiplet of the center of mass.
The letters of this hypermultiplet are $h_1=u_1+u_2$.
For $m=1$ the letters (\ref{M9_letters}) are $e_3(\mathbf{p})\chi^{\mathfrak{e}_8}_{\mathbf{248}}+e_1(\mathbf{p})e_3(\mathbf{p})$.
They are the contributions of the moment map operators of $E_8$ and of the stress tensor multiplet of the E-string theory.
For $m\rightarrow\infty$ with $|u_2|<1$ the letters (\ref{M9_letters}) become those of the index (\ref{grav_M9}) of the supergravity.
The latter are $h_j$ with $j\ge1$ and $e_3(\mathbf{p})h_j\chi^{\mathfrak{e}_8}_{\mathbf{248}}$ and $e_1(\mathbf{p})e_3(\mathbf{p})h_j$ with $j\ge0$.
Hence the formula is consistent with the large $m$ limit at the zeroth and first orders in $p_3$.

\paragraph{\texorpdfstring{Higher orders in \boldmath$p_3$}{Higher orders in p3}}
At the order $p_3^2$ only the terms $u_2^j$ of $h_j$ and the terms of $e_1(\mathbf{p})$ and $e_2(\mathbf{p})$ at $p_3=0$ enter.
We write the letters of this order as the completion of these terms which is covariant under $E_8\times SU(2)_L$ and symmetric in $p_i$.
The terms of this order are those of the letters (\ref{M9_letters}) with the additional letters
\begin{align}
\label{M9_letters_2}
&-\frac{e_3^2}{(1-p_1)(1-p_2)(1-p_3)}\Bigl[\bigl(\chi^{\mathfrak{e}_8}_{\mathbf{3875}}+e_1\chi^{\mathfrak{e}_8}_{\mathbf{248}}+1+e_1^2-e_2\bigr)h_{[m-1,2m-2]}
\nonumber\\
&\qquad+\bigl(\chi^{\mathfrak{e}_8}_{\mathbf{248}}+e_1\bigr)h_{[m-1,2m-3]}+h_{[m-2,2m-4]}\Bigr]
\end{align}
in the exponent with $e_i=e_i(\mathbf{p})$.
Here we write $h_{[a,b]}=\sum_{j=a}^bh_j$ with $h_{[a,b]}=0$ for $b<a$.
The terms with $F_8=\frac12$ come from three instantons and contain only the letters in $\mathbf{3875}$ and $\mathbf{248}$.
The terms with $F_8=0$ come from four instantons and also contain the letters in the singlet of $E_8$.
These letters agree with the terms of at most eight instantons for $m\le5$.

At the order $p_3^3$ up to nine instantons give the terms with $F_8\ge-\frac32$.
For $m\le5$ these terms are those of the letters (\ref{M9_letters}) and (\ref{M9_letters_2}) with the additional letters
\begin{align}
\label{M9_letters_3}
&\frac{e_3^3}{(1-p_1)(1-p_2)(1-p_3)}\Bigl[\bigl(\chi^{\mathfrak{e}_8}_{\mathbf{147250}}+e_1\chi^{\mathfrak{e}_8}_{\mathbf{30380}}+(1+e_1+e_1^2-e_2)\chi^{\mathfrak{e}_8}_{\mathbf{3875}}
\nonumber\\
&\quad+(1+e_1+e_1^2+e_1^3-2e_1e_2)\chi^{\mathfrak{e}_8}_{\mathbf{248}}+e_1+e_1^2-e_2+e_1e_2+e_1^4-3e_1^2e_2+e_2^2\bigr)h_{[2m-2,3m-3]}
\nonumber\\
&+\bigl(\chi^{\mathfrak{e}_8}_{\mathbf{30380}}+(1+e_1)\chi^{\mathfrak{e}_8}_{\mathbf{3875}}+((1+e_1)^2-e_2)\chi^{\mathfrak{e}_8}_{\mathbf{248}}+1+e_1+e_1^2+e_1^3-2e_1e_2\bigr)h_{[2m-2,3m-4]}
\nonumber\\
&-\bigl(\chi^{\mathfrak{e}_8}_{\mathbf{30380}}+e_1\chi^{\mathfrak{e}_8}_{\mathbf{3875}}+(1+e_1+e_1^2-e_2)\chi^{\mathfrak{e}_8}_{\mathbf{248}}+e_1+e_2+e_1^3-2e_1e_2\bigr)h_{[m-2,2m-4]}
\nonumber\\
&+\bigl(\chi^{\mathfrak{e}_8}_{\mathbf{3875}}+(1+e_1)\chi^{\mathfrak{e}_8}_{\mathbf{248}}+1+e_1+e_1^2-e_2\bigr)\bigl(h_{[2m-2,3m-5]}+h_{2m-3}-h_{[m-2,2m-5]}\bigr)
\nonumber\\
&+\bigl(\chi^{\mathfrak{e}_8}_{\mathbf{248}}+e_1\bigr)\bigl(h_{[2m-3,3m-6]}-h_{[m-3,2m-6]}\bigr)+h_{[2m-4,3m-7]}-h_{[m-3,2m-7]}\Bigr]
\end{align}
in the exponent with $e_i=e_i(\mathbf{p})$.
Again only the terms $u_2^j$ of $h_j$ and those of $e_1$ and $e_2$ at $p_3=0$ enter.
The letters in the representation $\mathbf{27000}$ are absent.
The terms without the characters of $E_8$ are the letters in the singlet of $E_8$.
They come with $F_8=0$ from six instantons.
The letters (\ref{M9_letters_2}) and (\ref{M9_letters_3}) contain $h_j$ only with $j\ge m-2$ and $j\ge m-3$.
Hence for $m\rightarrow\infty$ with $|u_2|<1$ the terms of the formula (\ref{HN_M9}) through the order $p_3^2$ become those of the index (\ref{grav_M9}), as for the closed form (\ref{p3first}).
The terms of the order $p_3^3$ with $F_8\ge-\frac32$ become those of this index as well.
For $m=2$ the letters (\ref{M9_letters}) and the letter $-e_3(\mathbf{p})^2$ among the letters (\ref{M9_letters_2}) are the letters of the E-string theory of rank two obtained in \cite{Kim:2026tej}.

\paragraph{\texorpdfstring{Dependence on \boldmath$m$}{Dependence on m}}
At fixed $u_2$ and $p_i$ the formula (\ref{HN_M9}) depends on $m$ only through the weight $u_2^m$ of the wrapped M2-brane ending on the M9-brane (Figure \ref{fig_S4}(b)).
For the perturbative part this follows from the sum $\sum_{j=0}^{m-1}u_2^j=\frac{1-u_2^m}{1-u_2}$ in its plethystic logarithm.
For the instanton partition function it follows from the integrand (\ref{Z_Ok}) of Appendix \ref{app_USp_QM}.
We denote by $f$ the weights of the fundamental representation of the gauge group $O(n)$ of the quantum mechanics of $n$ D0-branes.
We write $\mathrm{sh}(x)=2\sinh\frac x2$, which is $\mathrm{sh}(e^x)$ in the notation of the partition function (\ref{Nek_D}).
The set of the weights $f$ is invariant under $f\rightarrow-f$.
At the parameters (\ref{w_M9}) the contributions of neighboring colors cancel in the factor of the strings between the D0-branes and the D4-branes.
The contribution of the last color also cancels that of the eighth flavor in the factor of the strings between the D0-branes and the D8-branes.
The result is
\begin{align}
\label{telescope_M9}
&\prod_f\mathrm{sh}\bigl(f+\log(x_8p_3)\bigr)\prod_{i=1}^m\prod_{s=\pm1}\frac{\mathrm{sh}\bigl(f+s\log w_i+\frac12\log\frac{u_2^2}{p_1p_2}\bigr)}{\mathrm{sh}\bigl(f+s\log w_i+\frac12\log(p_1p_2)\bigr)}
\nonumber\\
&=\prod_f\frac{\mathrm{sh}\bigl(f+\log(x_8p_3u_2^m)\bigr)\,\mathrm{sh}\bigl(f+\log(u_1x_8)\bigr)}{\mathrm{sh}\bigl(f+\log(u_1x_8u_2^m)\bigr)}.
\end{align}
The other factors of the integrand do not depend on $m$.
Hence each instanton term depends on $m$ only through $u_2^m$.
Thus the formula remains defined when $u_2^m$ is replaced by a general variable.
We use this extension for the giant graviton expansion in section \ref{sec_M2_M9_GG}.

\paragraph{Symmetries}
The index (\ref{DEF_M9}) is invariant under the following transformations.
\begin{itemize}
\item The permutations of $p_1$, $p_2$ and $p_3$.
\item The Weyl group of $E_8$.
\item The exchange $u_1\leftrightarrow u_2$, which generates the Weyl group of $SU(2)_L$.
\end{itemize}
The formula (\ref{HN_M9}) is manifestly symmetric only under $p_1\leftrightarrow p_2$ and covariant only under $SO(14)\times U(1)\subset E_8$.
The terms with negative $F_8$ come from more instantons than those with positive $F_8$.
At the orders $p_3$ and $p_3^2$ and at the order $p_3^3$ with $F_8\ge-\frac32$ they are the images of the terms with positive $F_8$ under the Weyl group of $E_8$ (Appendix \ref{app_tests_M5}).
Hence all the evaluated terms are those of letters in representations of $E_8$.
The exchange $u_1\leftrightarrow u_2$ and the permutations which move $p_3$ relate the terms of different orders in $p_3$.
The letters (\ref{M9_letters}) of the terms through the order $p_3$ are invariant under all these transformations.

\paragraph{Higgs branch}
The letters $h_2$ and $e_3(\mathbf{p})\chi^{\mathfrak{e}_8}_{\mathbf{248}}$ are the contributions of the moment map operators of $SU(2)_L$ and $E_8$.
The letter $e_1(\mathbf{p})e_3(\mathbf{p})$ is the contribution of the stress tensor multiplet.
The Higgs branch of the world-volume theory of $m$ M5-branes on the M9-brane is the moduli space of $m$ $E_8$ instantons on $\mathbb{C}^2$.
On this branch the M5-branes dissolve into the instantons \cite{Ganor:1996mu,Seiberg:1996vs}.
In the Higgs branch specialization $e_1(\mathbf{p})=e_2(\mathbf{p})=0$ of section \ref{sec_limits} we write $e_3(\mathbf{p})=u^2$.
Then the letter $h_j$ has the weight $u^j$ times a character of $SU(2)_L$.
Together with the letter $h_1$ of the free 6d hypermultiplet, the letters $\sum_{j=2}^mh_j$ and $e_3(\mathbf{p})\chi^{\mathfrak{e}_8}_{\mathbf{248}}\sum_{j=0}^{m-1}h_j$ in the exponent (\ref{M9_letters}) are then the contributions of the generators of this moduli space proposed in \cite{Cremonesi:2014xha}.
These generators are in the representations of $SU(2)_L$ of the dimensions $j+1$ with the weights $u^j$ and in their products with $\mathbf{248}$ with the weights $u^{j+2}$.
In this specialization the letters (\ref{M9_letters_2}) become $-e_3(\mathbf{p})^2\bigl((\chi^{\mathfrak{e}_8}_{\mathbf{3875}}+1)h_{[m-1,2m-2]}+\chi^{\mathfrak{e}_8}_{\mathbf{248}}h_{[m-1,2m-3]}+h_{[m-2,2m-4]}\bigr)$.
The terms with $h_j$ have the weights $u^{4+j}$.
The letters which start at the order $p_3^n$ have the weights $u^{2n}$ and higher.
Hence the letters (\ref{M9_letters}) and (\ref{M9_letters_2}) give all the letters through the weight $u^5$.
For $m=1$ the letters of the weight $u^4$ are the contributions $-e_3(\mathbf{p})^2(\chi^{\mathfrak{e}_8}_{\mathbf{3875}}+1)$ of the relations of the moduli space of one $E_8$ instanton \cite{Benvenuti:2010pq}.
For $m=2$ the letters $-e_3(\mathbf{p})^2$ of the weight $u^4$ and $-e_3(\mathbf{p})^2h_1(\chi^{\mathfrak{e}_8}_{\mathbf{3875}}+\chi^{\mathfrak{e}_8}_{\mathbf{248}}+1)$ of the weight $u^5$ are the contributions of the relations of the moduli space of two $E_8$ instantons \cite{Hanany:2012dm,Keller:2012da,Cremonesi:2014xha}.
These relations are in the singlet and in the doublet of $SU(2)_L$ times $\mathbf{248}\oplus\mathbf{3875}\oplus\mathbf{1}$.
Here $\mathbf{248}$ is the adjoint representation, and $\mathbf{3875}\oplus\mathbf{1}$ is the symmetric square of the adjoint representation without its highest component.
For $m=3$ the only letter through the weight $u^5$ which is not the contribution of a generator is $-e_3(\mathbf{p})^2h_1$.

\subsection{\texorpdfstring{M9-brane and $\mathbb{C}^2/\mathbb{Z}_k$}{M9-brane and C2/Zk}}
\label{sec_A_M9Zk}
We extend the Higgsed Nekrasov partition function to the M5-branes on intersections of the M9-brane and $\mathbb{C}^2/\mathbb{Z}_k$.
We first describe the reduction and the Nahm pole (section \ref{sec_A_M9Zk_red}).
We then propose the formula (section \ref{sec_A_M9Zk_formula}) and study its properties (section \ref{sec_A_M9Zk_prop}).

\subsubsection{\texorpdfstring{Type IIA reduction for the M9-brane and $\mathbb{C}^2/\mathbb{Z}_k$}{Type IIA reduction for the M9-brane and C2/Zk}}
\label{sec_A_M9Zk_red}
The 6d theory on the M5-branes depends on the holonomy $\rho_{\infty}$ of the $E_8$ gauge field at the infinity of $\mathbb{C}^2/\mathbb{Z}_k$ (section \ref{sec_M5_index}).
We write the image of the generator of $\mathbb{Z}_k$ under this holonomy as
\begin{align}
\label{rho_xi}
\rho_{\infty}&=e^{\frac{2\pi i}{k}\sum_{l=1}^8\xi_lF_l}
\end{align}
with a vector $\xi=(\xi_1,\cdots,\xi_8)$ of integers whose sum is even.
The circle generated by $J_{56}+R_{12}-F_8$ in section \ref{sec_A_M9} commutes with $\mathbb{Z}_k$ and with $\rho_{\infty}$.
The reduction along this circle gives D4-branes on the O8-plane with the eight D8-branes.
These D4-branes probe $\mathbb{C}^2/\mathbb{Z}_k$ and end on the D6-brane as in section \ref{sec_A_red_Zk}.
The theory on the D4-branes is the $\mathbb{Z}_k$ projection of the 5d $USp$ gauge theory of section \ref{sec_neck_M9}.
The generator of $\mathbb{Z}_k$ acts on the fugacities in the letters as
\begin{align}
\label{Zk_M9}
u_1&\rightarrow\omega^{-1}u_1,\qquad u_2\rightarrow\omega u_2,\qquad x_l\rightarrow\omega^{-\xi_l}x_l
\end{align}
with $\omega=e^{\frac{2\pi i}{k}}$ and with $p_i$ fixed.

The projection gives a 5d linear quiver gauge theory with the nodes $j=0,1,\cdots,\lfloor\frac k2\rfloor$ (sections \ref{sec_neck_M9Z2} and \ref{sec_neck_refl}).
The Coulomb branch parameters of the node $j$ are multiplied by $\omega^{\pm j}$ under $\mathbb{Z}_k$.
The node $j=0$ and, for even $k$, the node $j=\frac k2$ carry $USp$ gauge groups.
The other nodes carry unitary gauge groups.
The flavor $l$ couples to the node $j$ with $\xi_l\equiv\pm j$ modulo $k$.

The D4-branes end on the D6-brane with the $\mathbb{Z}_k$ projection of the Nahm pole of section \ref{sec_A_M9_formula}.
We count the parameters $w_i^{\pm1}$ as one color and denote by $M$ the number of the colors with the pole.
These colors form a chain.
As in the conditions (\ref{Higgs_cond_M9}) the vacuum expectation values connect the neighboring colors of the chain and the last color to the eighth flavor.
The vacuum expectation values are invariant under $\mathbb{Z}_k$ when the Coulomb branch parameter $w_i$ of the $i$-th color of the chain is multiplied by $\omega^{M-i-\xi_8}$.
Hence the chain runs back and forth along the linear quiver from one node to the next.
As in section \ref{sec_hook} the vacuum expectation values must be neutral under the flavor symmetry.
The $U(1)$ factors of the unitary gauge groups are not gauged, and their holonomies are fugacities of the flavor symmetry.
Hence at least one color of each unitary gauge group lies outside the chain.
We consider the holonomies $\rho_{\infty}$ for which the chain contains all the other colors.
We call the remaining color of each unitary gauge group a single block as in section \ref{sec_hook}.
The Coulomb branch parameters of the single blocks determine the holonomies of the $U(1)$ factors.
With the ranks of section \ref{sec_neck_refl} the number $M$ is then the number of the tensor multiplets plus the rank of the 6d gauge group.
Thus the pole freezes the Coulomb branch parameters of the 6d theory on the tensor branch but not the holonomies of the gauge fields on the singular locus.

Table \ref{tab_M9Zk} lists the holonomies for which we propose the formula and our choices of the vectors $\xi$.
For these holonomies the chain contains all the colors but one of each unitary gauge group.
The vectors $\xi$ are chosen by the following condition.
The instantons of the 5d theory carry only non-negative eigenvalues of $J_{56}+R_{12}-F_8$ (section \ref{sec_A_M9}).
Hence the expansion in the instantons can give the index only when no state with a negative eigenvalue contributes to it.
Since this generator contains $F_8$, the condition depends on the choice of $\xi$ among the vectors which are related by the Weyl group of $E_8$.
We verify it for the states of a single wrapped M2-brane in section \ref{sec_M2_M9Zk_GG}.
The table contains four holonomies for each even $k\ge4$, three for each odd $k\ge3$ and two for $k=2$.
On the tensor branch of the 6d theory the first of the $m$ tensor multiplets has the gauge algebra $\mathfrak{usp}(k')$ or $\mathfrak{su}(k)$, where $k'\ge0$ is an even integer with $k-4\le k'\le k$.
The other $m-1$ tensor multiplets have the gauge algebra $\mathfrak{su}(k)$.
The 5d linear quiver gauge theory has the gauge group
\begin{align}
\label{G5_M9Zk}
&USp(2m)\times\begin{cases}
U(2m)^{\frac k2-1}\times USp(2m)&\mathfrak{usp}(k),\ k\ \text{even}\cr
U(2m)^{\frac{k-1}{2}}&\mathfrak{usp}(k-1),\ k\ \text{odd}\cr
U(2m)^{\frac k2-1}\times USp(2m-2)&\mathfrak{usp}(k-2),\ k\ \text{even}\cr
U(2m)^{\frac{k-3}{2}}\times U(2m-1)&\mathfrak{usp}(k-3),\ k\ \text{odd}\cr
U(2m)^{\frac k2-2}\times U(2m-1)\times USp(2m-2)&\mathfrak{usp}(k-4),\ k\ \text{even}\cr
U(2m+1)^{\frac k2-1}\times USp(2m)&\mathfrak{su}(k),\ k\ \text{even}\cr
U(2m+1)^{\frac{k-1}{2}}&\mathfrak{su}(k),\ k\ \text{odd},\cr
\end{cases}
\end{align}
where the second column is the first gauge algebra on the tensor branch.
Here the factors are in the order of the nodes $j=0,\cdots,\lfloor\frac k2\rfloor$.
We denote this 5d theory by $\mathcal{T}_{\rho_{\infty}}$.
For odd $k$ the last unitary gauge group also has a hypermultiplet in the antisymmetric representation.
For $\mathfrak{usp}(k-4)$ the gauge group $USp(2m-2)$ has the $\theta$ angle $\pi$.
The holonomy of the first line is that of the index $\cI^{m\,\mathrm{M5}}_{\mathrm{M9},\mathbb{Z}_k,4}$ of section \ref{sec_M5_index}.
For $k=2$ those of the first and the third line are the holonomies (\ref{rho_n}) with $n=4$ and $n=2$.
\begin{table}[htbp]
\centering
\renewcommand{\arraystretch}{1.3}
\setlength{\tabcolsep}{4pt}
\footnotesize
\begin{tabular}{c|c|c|c|c}
6d gauge algebras & $k$ & centralizer & $\xi$ & $M$ \\ \hline
$\mathfrak{usp}(k),\mathfrak{su}(k)^{m-1}$ & even & $Spin(16)/\mathbb{Z}_2$ & $\bigl((\frac k2)^4,0^4\bigr)$ & $km-\frac k2+1$ \\
$\mathfrak{usp}(k{-}1),\mathfrak{su}(k)^{m-1}$ & odd & $SO(14)\times U(1)$ & $\bigl((\frac{k-1}{2})^3,0^4,\frac{k-1}{2}\bigr)$ & $km-\frac{k-1}{2}$ \\
$\mathfrak{usp}(k{-}2),\mathfrak{su}(k)^{m-1}$ & even & $SO(12)\times SU(2)\times U(1)$ & $\bigl((\frac k2)^2,\frac k2{-}1,0^4,\frac k2{-}1\bigr)$ & $km-\frac k2$ \\
$\mathfrak{usp}(k{-}3),\mathfrak{su}(k)^{m-1}$ & odd & $SO(10)\times SU(3)\times U(1)$ & $\bigl((\frac{k-1}{2})^2,\frac{k+1}{2},0^4,\frac{k-3}{2}\bigr)$ & $km-\frac{k+1}{2}$ \\
$\mathfrak{usp}(k{-}4),\mathfrak{su}(k)^{m-1}$ & even & $SO(8)\times SU(4)\times U(1)$ & $\bigl((\frac k2)^3,0^4,\frac k2{-}2\bigr)$ & $km-\frac k2-1$ \\
$\mathfrak{su}(k)^m$ & even & $SU(8)\times U(1)$ & $\bigl((\frac k2)^2,-\frac k2,\frac k2{-}1,0^3,-1\bigr)$ & $km$ \\
$\mathfrak{su}(k)^m$ & odd & $SU(8)\times U(1)$ & $\bigl((\frac{k-1}{2})^3,-\frac{k+1}{2},0^3,-1\bigr)$ & $km$
\end{tabular}
\caption{The holonomies (\ref{rho_xi}) with the vectors $\xi$ for which we propose the formula (\ref{HN_M9Zk}).
The first column contains the gauge algebras of the $m$ tensor multiplets on the tensor branch \cite{Heckman:2015bfa,Mekareeya:2017jgc} in the notation of Table \ref{tab_refl}.
The order $k\ge2$ has the parity in the second column, and $k\ge4$ in the fifth and the sixth line.
The centralizers of $\rho_{\infty}$ are given up to discrete quotients except in the first line.
For small $k$ some of them are larger.
They are $E_7\times SU(2)$ for $k=2$ in the third line, $E_6\times SU(3)$ for $k=3$ in the fourth line, $SO(10)\times SU(4)$ and $SU(8)\times SU(2)$ for $k=4$ in the fifth and the sixth line and $SU(9)$ for $k=3$ in the last line.
A power in $\xi$ is the number of equal components.
The number $M$ is that of the colors in the chain.}
\label{tab_M9Zk}
\end{table}

\subsubsection{\texorpdfstring{Formula for the M9-brane and $\mathbb{C}^2/\mathbb{Z}_k$}{Formula for the M9-brane and C2/Zk}}
\label{sec_A_M9Zk_formula}
We first state the formula for all the holonomies of Table \ref{tab_M9Zk}.
We then give the letters and the Coulomb branch parameters for each holonomy and explain the origin of the parts of the formula.
We propose that the index of $m$ M5-branes on the intersection of the M9-brane and $\mathbb{C}^2/\mathbb{Z}_k$ is
\begin{align}
\label{HN_M9Zk}
&\cI^{m\,\mathrm{M5}}_{\mathrm{M9},\mathbb{Z}_k,\rho_{\infty}}
=\underbrace{\PE\Biggl[\frac{\bigl[\sum_{i=1}^M\bigl(u_2^i+(p_1p_2)^{\frac12}w_i\sum_{l=1}^7(x_l+x_l^{-1})-p_1p_2w_1w_i\bigr)\bigr]_{\mathbb{Z}_k}+\sum_{g\in\mathcal{X}_0}g}{(1-p_1)(1-p_2)}\Biggr]}_{\text{perturbative part}}
\nonumber\\
&\times\underbrace{\prod_{g\in\mathcal{X}_-}\cI^{\textrm{4d $\mathcal{N}=1$ chiral}_{0}}(g;p_1;p_2)}_{\text{4d boundary chiral multiplets}}\;
\underbrace{Z^{\mathrm{M9}}_{\mathbb{Z}_k,\rho_{\infty}}\bigl(\fq;\,y^{\mathrm{H}};\,w,W\bigr)}_{\text{instantons at the center of $B^4$}},
\end{align}
where $u_1u_2=p_1p_2p_3$ and $y^{\mathrm{H}}$ are the fugacities (\ref{yH_M9}) of the eight flavors.
The bracket with the subscript $\mathbb{Z}_k$ denotes the part which is invariant under the action (\ref{Zk_M9}).
Without this projection and with $M=m$ the first term of the exponent gives the perturbative part of the formula (\ref{HN_M9}).
The sets $\mathcal{X}_0$ and $\mathcal{X}_-$ of letters are defined below the relation (\ref{q_M9Zk}).
The function $Z^{\mathrm{M9}}_{\mathbb{Z}_k,\rho_{\infty}}$ is the instanton partition function of the 5d linear quiver gauge theory with the instanton fugacities $\fq_j$ of the nodes (Appendix \ref{app_USp_Zk}).
Its parameters $q_1=p_1$, $q_2=p_2$ and $\kappa=\frac{u_2}{p_1p_2}$ are those of the formula (\ref{HN_M9}).
The Coulomb branch parameters of the chain are
\begin{align}
\label{w_M9Zk}
w_i&=(p_1p_2)^{\frac12}x_8p_3\,u_2^{M-i},\qquad i=1,\cdots,M.
\end{align}
We denote by $W_j$ with $1\le j<\frac k2$ the Coulomb branch parameter of the single block of the node $j$ which is multiplied by $\omega^j$ under $\mathbb{Z}_k$.

We denote by $\alpha_A$ with $\prod_A\alpha_A=1$ the fugacities of the flavor symmetry $SU(k)_{\alpha}$ and write
\begin{align}
\label{alpha_M9Zk}
\alpha_{2j-1}&=\tau_j\beta_j,\qquad \alpha_{2j}=\tau_j^{-1}\beta_j,\qquad j=1,\cdots,\Bigl\lfloor\frac k2\Bigr\rfloor.
\end{align}
For odd $k$ the last fugacity $\alpha_k=\prod_j\beta_j^{-2}$ does not contain $\tau_j$.
For even $k$ we choose the signs of $\tau_j$ and $\beta_j$ such that $\prod_j\beta_j=1$.
The parameters $\beta_j$ are not fugacities of $SU(k)_b$, which is absent here.
The instanton fugacities of the nodes are
\begin{align}
\label{q_M9Zk}
\fq_j&=\begin{cases}
\tau_{j+1}/\tau_j&\text{for the first line of Table \ref{tab_M9Zk}}\cr
\tau_{\lfloor\frac k2\rfloor+1-j}/\tau_{\lfloor\frac k2\rfloor-j}&\text{for the other lines}\cr
\end{cases}
\end{align}
with $\tau_0=1$ and $\tau_{\lfloor\frac k2\rfloor+1}=p_3^{\frac12}$.
The only exception is $\fq_{\frac k2-1}=-\tau_2/\tau_1$ for the fifth line.
As for $\mathbb{C}^2/\mathbb{Z}_k$ the instanton fugacity which contains $p_3^{\frac12}$ is that of the node of the first color $w_1$ of the chain.
This node is $j=\frac k2$ for the first line and $j=0$ for the other lines.
Up to this sign the product of the fugacities $\fq_j$ is the instanton fugacity $p_3^{\frac12}$ of the formula (\ref{HN_M9}).

The formula contains a set $\mathcal{X}$ of letters, which we list below.
The letters of $\mathcal{X}$ have the eigenvalue $0$ of $J_{56}+R_{12}-F_8$ and are charged under $SU(k)_{\alpha}$.
The letters with a single fugacity of $SU(k)_{\alpha}$ are the contributions of a single wrapped M2-brane without momentum along the circle (section \ref{sec_M2_M9Zk_GG}).
The letters with two of these fugacities are the contributions of two wrapped M2-branes with different fugacities.
At fixed $x_8p_3$ the elements of $\mathcal{X}$ contain $\tau_1,\cdots,\tau_{\lfloor\frac k2\rfloor}$ only through powers of the instanton fugacities $\fq_j$.
We call the exponents of $\fq_j$ the instanton numbers of the element.
For each element they are either all non-negative or all non-positive.
For example, for the first line an element with the single factor $\alpha_{2j-1}$ or $\alpha_{2j}$ has the instanton numbers $1$ or $-1$ at the nodes $0,\cdots,j-1$, respectively.
The set $\mathcal{X}_0$ consists of the elements whose instanton numbers vanish, and $\mathcal{X}_-$ consists of those with negative instanton numbers.
The elements of $\mathcal{X}$ and the parameters $W_j$ are the following.
\begin{itemize}
\item For the first line of Table \ref{tab_M9Zk}, i.e.~for the centralizer $Spin(16)/\mathbb{Z}_2$, they are
\begin{align}
\label{L_D8}
\sum_{g\in\mathcal{X}}g&=u_2^m(p_1p_2x_8p_3)^{\frac12}\sum_{A=1}^k\alpha_A\sum x_5^{\pm\frac12}x_6^{\pm\frac12}x_7^{\pm\frac12}+u_2^{2m}\sum_{A<B}\alpha_A\alpha_B,
\\
\label{W_D8}
W_j&=\frac{1}{(p_1p_2)^{\frac12}x_8p_3\,u_2^{(2m-1)j}}\prod_{i=1}^j\frac{1}{\beta_i^2},\qquad j=1,\cdots,\frac k2-1.
\end{align}
Here the sum over the signs is over an even number of the minus signs.
The second term is absent for $k=2$, since the bracket in the formula (\ref{HN_M9Zk}) already contains the letter $u_2^{2m}$ in this case.
\item For the other lines we define the fugacities
\begin{align}
\label{alpha_tilde}
\widetilde{\alpha}_A&=\Bigl(\frac{u_2}{u_1x_8}\Bigr)^{\frac{\xi_8}{k}}\,\prod_{l=1}^7x_l^{-\frac{\xi_l}{k}}\;\alpha_A
\end{align}
and
\begin{align}
\label{x_hat}
(\hat{x}_1,\hat{x}_2,\hat{x}_3,\hat{x}_4)&=\begin{cases}
(x_1,x_2,x_3,u_1x_8)&\text{for the second and the fifth line}\cr
(x_1,x_2,u_1x_8,x_3)&\text{for the third and the fourth line}\cr
(x_1,x_2,x_3^{-1},x_4)&\text{for the sixth line}\cr
(x_1,x_2,x_3,x_4^{-1})&\text{for the last line}.\cr
\end{cases}
\end{align}
We set $m'=m$ for the second to the fifth line and $m'=m+1$ for the last two lines.
The letters are
\begin{align}
\label{L_gen}
\sum_{g\in\mathcal{X}}g&=u_2^{m'}\sum_{A=1}^k\widetilde{\alpha}_A\times\begin{cases}
1+\hat{x}_1\hat{x}_2+\hat{x}_1\hat{x}_3+\hat{x}_2\hat{x}_3&k\ \text{even}\cr
1+(\hat{x}_1+\hat{x}_2+\hat{x}_3)\,\hat{x}_4&k\ \text{odd}\cr
\end{cases}
\nonumber\\
&\quad+u_2^{2m'-1}\,\hat{x}_1\hat{x}_2\hat{x}_3\hat{x}_4\sum_{A<B}\widetilde{\alpha}_A\widetilde{\alpha}_B.
\end{align}
The second term of the letters (\ref{L_gen}) is absent for $k=2$.
The parameters of the single blocks are
\begin{align}
\label{W_gen}
W_{\lfloor\frac k2\rfloor-j}&=\prod_{i=1}^{j}\bigl(u_2^{2m'-2}\,\hat{x}_1\hat{x}_2\hat{x}_3\hat{x}_4\,\widetilde{\alpha}_{2i-1}\widetilde{\alpha}_{2i}\bigr)\times\begin{cases}
(p_1p_2)^{-\frac12}u_2\,\hat{x}_4^{-1}&k\ \text{even}\cr
(p_1p_2)^{-\frac12}u_2^{m'}\hat{x}_4\,\widetilde{\alpha}_k&k\ \text{odd}\cr
\end{cases}
\end{align}
with $1\le j\le\frac k2-1$ for even $k$ and $0\le j\le\frac{k-3}{2}$ for odd $k$.
For example, for $k=2$ in the third line, i.e.~for the centralizer $E_7\times SU(2)$, there are no single blocks, and
\begin{align}
\label{L_E7}
\sum_{g\in\mathcal{X}}g&=u_2^m\Bigl(\sum_{s=\pm1}(x_1x_2)^{\frac s2}+u_1x_8\sum_{s=\pm1}\bigl(\tfrac{x_1}{x_2}\bigr)^{\frac s2}\Bigr)\sum_{A=1}^2\alpha_A.
\end{align}
\end{itemize}
The generator of $\mathbb{Z}_k$ also multiplies the fugacities of $SU(k)_{\alpha}$ by a common phase.
This phase is $\omega^{-m}$ for $\alpha_A$ in the first line and $\omega^{-m'}$ for $\widetilde{\alpha}_A$ in the other lines.
Then all the elements of $\mathcal{X}$ are invariant, and $W_j$ is multiplied by $\omega^j$.
For $k=1$ and $\xi=0$ the chain has $M=m$ colors, and the set $\mathcal{X}$ is empty.
The formula (\ref{HN_M9Zk}) is then the formula (\ref{HN_M9}) for the M9-brane.

The parts of the formula have the following origin.
The perturbative part and the instanton partition function follow from the Dirichlet half-index of the 5d linear quiver gauge theory by the Higgsing at the boundary as in section \ref{sec_A_M9_formula}.
Consider the half-index (\ref{Dir_M9}) of the $USp$ gauge theory with the $M$ colors of the chain and the single blocks.
The letters of the half-index of the linear quiver are the letters of this half-index which are invariant under $\mathbb{Z}_k$.
At the parameters $w_i$ and $W_j$ of the formula this half-index is\footnote{We have checked this relation for all the lines of Table \ref{tab_M9Zk} with $k\le8$ and $m\le3$.}
\begin{align}
\label{Dir_Nahm_M9Zk}
\II^{\mathcal{T}_{\rho_{\infty}}}_{\mathcal{D}}\bigr|_{w,W}
&=\II^{\mathcal{T}_{\rho_{\infty}}}_{\mathrm{Nahm}}\;\underbrace{(p_1p_2;p_1,p_2)_{\infty}^{\lceil\frac k2\rceil-1}}_{\text{$U(1)$ factors}}\;
\underbrace{\prod_{g\in\mathcal{F}^{\mathrm{M9}}_{\mathbb{Z}_k}}\cI^{\textrm{4d $\mathcal{N}=1$ chiral}_{0}}(g;p_1;p_2)}_{\text{4d chiral multiplets}},
\end{align}
where $\II^{\mathcal{T}_{\rho_{\infty}}}_{\mathrm{Nahm}}$ is the product of the perturbative part and of the instanton partition function in the formula (\ref{HN_M9Zk}).
The exponent $\lceil\frac k2\rceil-1$ is the number of the unitary gauge groups.
The set $\mathcal{F}^{\mathrm{M9}}_{\mathbb{Z}_k}$ consists of the following weights.
The first are the weights of the 4d chiral multiplets in the relation (\ref{Dir_Nahm_M9}) for $M$ colors which are invariant under $\mathbb{Z}_k$.
Here the scalar field of a 4d chiral multiplet with the R-charge $1$ and the flavor fugacity $z$ has the weight $(p_1p_2)^{\frac12}z$.
The second are the weights $W_jw_i^{\pm1}$ and $W_j^{-1}w_i^{\pm1}$ which are invariant under $\mathbb{Z}_k$.
For the fourth and the fifth line there is in addition the weight $u_2/(w_MW_j)$ of the last unitary node $j=\lceil\frac k2\rceil-1$.
For the fourth line there is also the weight $(p_1p_2)^{\frac12}x_3/W_{\frac{k-1}{2}}$.
As for $\mathbb{C}^2/\mathbb{Z}_k$ we remove these 4d chiral multiplets and the 5d vector multiplets of the $U(1)$ factors.
The instanton partition function does not contain the contribution of the D0-branes which are not bound to the D4-branes.
This contribution includes that of the 7d vector multiplet of $SU(k)_{\alpha}$ on the singular locus, as the factor $Z_{\mathrm{extra}}$ for $\mathbb{C}^2/\mathbb{Z}_k$.

For each $A$ there are four letters with the single factor $\alpha_A$ or $\widetilde{\alpha}_A$.
The letters with positive instanton numbers are produced by the instantons at the center of $B^4$, as for $\mathbb{C}^2/\mathbb{Z}_k$.
Those of $\mathcal{X}_0$ are the letters of the 5d hypermultiplets which connect the single blocks to each other, to the ends of the chain and to the flavors.
The parameters $W_j$ follow from the requirement that the letters of these 5d hypermultiplets are the elements of $\mathcal{X}_0$.
For example, for the first line of Table \ref{tab_M9Zk} the scalar fields of the 5d hypermultiplets with the weights $u_2/(w_MW_1)$, $u_2W_j/W_{j+1}$ and $u_2w_1W_{\frac k2-1}$ give the letters $u_2^{2m}\beta_i^2$ with $i=1$, $i=j+1$ and $i=\frac k2$, respectively.
The Nahm pole does not determine which of the two scalars of the 5d hypermultiplet between $W_j$ and the last color $w_M$ of the chain keeps its letter.
We keep the letter of positive degree, as required by the covariance under $SU(k)_{\alpha}$.
The letters of $\mathcal{X}_-$ are not produced by the instantons.
They are carried by the 4d boundary chiral multiplets as in the formula (\ref{A_Zk}).
Together all the letters of $\mathcal{X}$ form representations of $SU(k)_{\alpha}$.
In all our evaluations the instanton partition function also contains the letters $p_1p_2g^{-1}$ for the elements $g$ of $\mathcal{X}_-$.
These letters cancel those of the fermions in the 4d boundary chiral multiplets.
Some of these letters have negative degrees.
Hence, as for $\mathbb{C}^2/\mathbb{Z}_k$, we define the product of the last two factors in the formula (\ref{HN_M9Zk}) by the expression
\begin{align}
\label{HN_M9Zk_def}
\prod_{g\in\mathcal{X}_-}\cI^{\textrm{4d $\mathcal{N}=1$ chiral}_{0}}(g;p_1;p_2)\;Z^{\mathrm{M9}}_{\mathbb{Z}_k,\rho_{\infty}}&=\prod_{g\in\mathcal{X}\setminus\mathcal{X}_0}\frac{1}{(g;p_1,p_2)_{\infty}}\;\frac{Z^{\mathrm{M9}}_{\mathbb{Z}_k,\rho_{\infty}}}{Z^{\mathrm{M9}}_{\mathbb{Z}_k,\rho_{\infty}}\bigr|_{\fq_*=0}},
\end{align}
where $\fq_*$ is the instanton fugacity which contains $p_3^{\frac12}$.
We expand this ratio in the instanton fugacities and denote by $n_*$ the exponent of $\fq_*$.
As in the expression (\ref{A_Zk_ratio}) we take the sum of the terms whose exponents $n_j$ of all the $\fq_j$ satisfy $n_j\le2n_*$.
The other terms vanish if the formula is invariant under the Weyl group of $SU(k)_{\alpha}$, which is a symmetry of the index.
Since the product of the perturbative part and of the factors of $\mathcal{X}\setminus\mathcal{X}_0$ is invariant, the ratio is then also invariant.
The permutations $\alpha_{2j-1}\leftrightarrow\alpha_{2j}$ map $\tau_j$ to $\tau_j^{-1}$ in the relation (\ref{alpha_M9Zk}).
By the relation (\ref{q_M9Zk}) the product of these permutations maps the terms with the exponents $n_j$ to those with $2n_*-n_j$ and with the same $n_*$.
Since the exponents are non-negative, an invariant ratio contains no terms with $n_j>2n_*$.
In all our evaluations the coefficients of these terms vanish.

\subsubsection{\texorpdfstring{Properties for the M9-brane and $\mathbb{C}^2/\mathbb{Z}_k$}{Properties for the M9-brane and C2/Zk}}
\label{sec_A_M9Zk_prop}
We study the dependence of the formula (\ref{HN_M9Zk}) on $m$, the refined twisted limit and the indices for $m=1$ and $m=2$.
For $\mathbb{C}^2/\mathbb{Z}_2$ we also give closed forms of the first letters for general $m$.
We expand the formula in $p_3^{\frac12}$ at fixed $x_8p_3$, $u_2$, $p_1$ and $p_2$.
The terms of the order $p_3^{\frac K2}$ have the eigenvalue $\frac K2$ of $J_{56}+R_{12}-F_8$.
We evaluate the terms with $K\le2$ which need at most three holonomies of the quantum mechanics and, for $k=2$, also those with $K=3$ (Appendix \ref{app_tests_M5}).
For $k=4,5$ we also evaluate the terms with two instantons of each gauge group, which need $k$ holonomies.
These terms contain the letter $e_1(\mathbf{p})e_3(\mathbf{p})$ and the letters of the Cartan generators.
We write the letters below as the completion of the evaluated terms which is covariant under the flavor symmetry and symmetric in $p_i$.

\paragraph{\texorpdfstring{Dependence on \boldmath$m$}{Dependence on m}}
The number $M$ of the colors of the chain is given in Table \ref{tab_M9Zk}.
It is $km$ up to a term which does not depend on $m$.
For the parameters (\ref{w_M9Zk}) the contributions of the neighboring colors of the chain to the quantum mechanics of the D0-branes cancel as in the relation (\ref{telescope_M9}), up to signs which do not depend on $m$.
Hence the parameters $w_i$ enter only through $u_2^m$.
The perturbative part, the set $\mathcal{X}$ and the parameters $W_j$ also depend on $m$ only through $u_2^m$.
Hence each instanton term of the formula (\ref{HN_M9Zk}) depends on $m$ only through the weight $u_2^m$ of the wrapped M2-brane.
For $m\rightarrow\infty$ with $|u_2|<1$ this weight vanishes.
In this limit the evaluated terms of the formula become those of the index of the supergravity for the intersection (section \ref{sec_B_largem}).
The terms of the first order in $u_2^m$ are the contributions of a single wrapped M2-brane (section \ref{sec_M2_M9_Zk}).

\paragraph{Refined twisted limit}
For the holonomies of Table \ref{tab_M9Zk} with $\xi_8=0$ the Weyl group of the centralizer of $\rho_{\infty}$ contains the element which reverses the signs of $F_7$ and $F_8$.
As for the M9-brane without a singularity, the terms of the order $p_3^n$ then have $|F_8|\le n$ for an index invariant under this Weyl group.
We assume this bound.
Here the order in $p_3$ is that at fixed $x_l$.
Then only the letters without $p_3$ contribute in the refined twisted limit $p_3\rightarrow0$ with $u_2$ fixed.
For the first line of Table \ref{tab_M9Zk} the index becomes
\begin{align}
\label{M9Zk_p3zero_D8}
\cI^{m\,\mathrm{M5}}_{\mathrm{M9},\mathbb{Z}_k,4}\Bigr|_{p_3=0}&=\PE\left[\frac{\sum_{j=1}^{m-1}u_2^{kj}+u_2^{2m}\sum_{A<B}\alpha_A\alpha_B}{(1-p_1)(1-p_2)}\right].
\end{align}
The other holonomies with $\xi_8=0$ are those with the first gauge algebra $\mathfrak{usp}(0)$, i.e.~with the centralizers $E_7\times SU(2)$, $E_6\times SU(3)$ and $SO(10)\times SU(4)$ for $k=2,3,4$.
For them the index becomes
\begin{align}
\label{M9Zk_p3zero_E}
\cI^{m\,\mathrm{M5}}_{\mathrm{M9},\mathbb{Z}_k,\rho_{\infty}}\Bigr|_{p_3=0}&=\PE\left[\frac{\sum_{j=1}^{m-1}u_2^{kj}+u_2^m\chi_{\mathbf{k}}(\alpha)\chi_{\mathbf{k}}(x)}{(1-p_1)(1-p_2)}\right].
\end{align}
Here $\chi_{\mathbf{k}}(\alpha)=\sum_A\alpha_A$, and $\chi_{\mathbf{k}}(x)$ is the character of the fundamental representation of the factor $SU(k)$ of the centralizer,
\begin{align}
\label{chi_k_x}
\chi_{\mathbf{k}}(x)&=\begin{cases}
(x_1x_2)^{\frac12}+(x_1x_2)^{-\frac12}&k=2\\[3pt]
\bigl(\frac{x_3}{x_1x_2}\bigr)^{\frac13}\bigl(x_1+x_2+x_3^{-1}\bigr)&k=3\\[3pt]
\sum x_1^{\pm\frac12}x_2^{\pm\frac12}x_3^{\pm\frac12}&k=4,
\end{cases}
\end{align}
where the last sum is over an odd number of the minus signs.

The letters $u_2^{kj}$ are the contributions of the elementary symmetric polynomials of the baryons of the weight $u_2^k$ on the tensor branch, as for $\mathbb{C}^2/\mathbb{Z}_k$.
The letters with $\alpha_A$ have the following interpretation.
There the $m-1$ algebras $\mathfrak{su}(k)$ of Table \ref{tab_M9Zk} and $SU(k)_{\alpha}$ are connected by $m-1$ bifundamental hypermultiplets.
For the first line the first $\mathfrak{su}(k)$ is connected to $\mathfrak{usp}(k)$ by another bifundamental hypermultiplet.
The products of the scalars of the weight $u_2$ from $SU(k)_{\alpha}$ to $\mathfrak{usp}(k)$ and back contain $2m$ scalars.
Since the invariant tensor of $\mathfrak{usp}(k)$ is antisymmetric, these products are in the antisymmetric representation of $SU(k)_{\alpha}$.
For the other three holonomies the first $\mathfrak{su}(k)$ has $k$ additional fundamental hypermultiplets with the flavor symmetry $SU(k)$ of the centralizer.
The products of $m$ scalars from these hypermultiplets to $SU(k)_{\alpha}$ are in the bifundamental representation.
For $\xi_8\neq0$ the fugacities $\widetilde{\alpha}_A$ contain powers of $p_3$.
In this case the limit depends on the fugacity of the $U(1)$ factor of the centralizer which is held fixed, and we do not consider it.

\paragraph{\texorpdfstring{\boldmath$m=1$}{m=1}}
For $m=1$ the 6d theory has a single tensor multiplet.
For the gauge algebra $\mathfrak{usp}(k')$ with $k'>0$ the theory contains the minimal conformal matter of type $(D_n,D_n)$ with $n=\frac{k'}{2}+4$ and the flavor symmetry $SO(2k'+16)$ (section \ref{sec_M5_m1}).
For $k'=0$ it contains the E-string theory of rank one.
For $k'<k$ there are also free 6d hypermultiplets, which we describe below.
For the last two lines of Table \ref{tab_M9Zk} the gauge algebra is $\mathfrak{su}(k)$.
Then the theory has $k+8$ hypermultiplets in the fundamental representation and one hypermultiplet in the antisymmetric representation.
For $k\le6$ the evaluated terms of the formula (\ref{HN_M9Zk}) are those of
\begin{align}
\label{m1_M9Zk}
\cI^{1\,\mathrm{M5}}_{\mathrm{M9},\mathbb{Z}_k,\rho_{\infty}}&=\PE\left[\frac{N_{\mathrm{hyp}}+e_3(\mathbf{p})\chi^{\mathfrak{g}}_{\mathrm{adj}}+e_1(\mathbf{p})e_3(\mathbf{p})+e_3(\mathbf{p})^{\frac32}\chi^{\mathfrak{g}}_{\mathcal{R}}}{(1-p_1)(1-p_2)(1-p_3)}+\mathcal{O}(\varepsilon^{12})\right].
\end{align}
The letters $N_{\mathrm{hyp}}$ are those of the free 6d hypermultiplets,
\begin{align}
\label{N_hyp}
N_{\mathrm{hyp}}&=\sum_{A=1}^k\sum_{b=1}^{k-k'}\bigl(u_2\,\widetilde{\alpha}_Az_b+u_1\,\widetilde{\alpha}_A^{-1}z_b^{-1}\bigr).
\end{align}
Here $z_b$ are the $k-k'$ terms of the polynomial in the braces of the letters (\ref{L_gen}) which do not contain $x_8$, i.e.~$1$ for the second line, $1$ and $x_1x_2$ for the third line, $1$, $x_1x_3$ and $x_2x_3$ for the fourth line and $1$, $x_1x_2$, $x_1x_3$ and $x_2x_3$ for the fifth line.
For the other lines there are no free hypermultiplets.
These hypermultiplets are the additional fundamental hypermultiplets of the first $\mathfrak{su}(k)$ on the tensor branch.
The cancellation of the gauge anomaly of this $\mathfrak{su}(k)$ requires $k-k'$ of them.
For $m=1$ the group $SU(k)$ is not gauged, and these hypermultiplets are free.

The flavor symmetry $\mathfrak{g}$ and the representation $\mathcal{R}$ are
\begin{align}
\label{m1_M9Zk_hyp}
(\mathfrak{g},\mathcal{R})&=\begin{cases}
\bigl(\mathfrak{so}(2k'+16),\,\varnothing\bigr)&\mathfrak{usp}(k'),\ k'\ge4\cr
\bigl(\mathfrak{so}(20),\,\mathbf{512}\bigr)&\mathfrak{usp}(2)\cr
\bigl(\mathfrak{e}_8,\,\varnothing\bigr)&k'=0\cr
\bigl(\mathfrak{su}(12),\,\mathbf{220}\oplus\mathrm{c.c.}\bigr)&\mathfrak{su}(3)\cr
\bigl(\mathfrak{su}(12)\oplus\mathfrak{su}(2),\,(\mathbf{66},\mathbf{2})\oplus\mathrm{c.c.}\bigr)&\mathfrak{su}(4)\cr
\bigl(\mathfrak{su}(13)\oplus\mathfrak{u}(1),\,\mathbf{78}\oplus\overline{\mathbf{13}}\oplus\mathrm{c.c.}\bigr)&\mathfrak{su}(5)\cr
\bigl(\mathfrak{su}(14)\oplus\mathfrak{u}(1),\,\mathbf{91}\oplus\mathbf{1}\oplus\mathrm{c.c.}\bigr)&\mathfrak{su}(6).\cr
\end{cases}
\end{align}
Here $\mathrm{c.c.}$ denotes the complex conjugate representation, and the representations also carry charges under $\mathfrak{u}(1)$.
The symbol $\varnothing$ means that there are no letters with $\mathcal{R}$.
The representation $\mathbf{512}$ is a spinor representation of $SO(20)$.
For $\mathfrak{su}(k)$ the letters of $\mathcal{R}$ come from two kinds of operators.
The first are the products of two scalar fields of the fundamental hypermultiplets and one scalar field of the antisymmetric hypermultiplet.
The second are the baryons with three scalar fields.
For $k=3$ the antisymmetric representation is the anti-fundamental representation.
Hence there are twelve fundamental hypermultiplets with the flavor symmetry $SU(12)$, and $\mathbf{220}$ is the third antisymmetric power of $\mathbf{12}$.
For $k=4$ the antisymmetric representation is real and gives the factor $\mathfrak{su}(2)$.

The adjoint representation of $\mathfrak{g}$ decomposes as follows.
For the first line of Table \ref{tab_M9Zk} the group $SO(2k+16)$ contains $Spin(16)/\mathbb{Z}_2\times SU(k)_{\alpha}\times U(1)_L$, and we have
\begin{align}
\label{SO4N16_adj}
\chi^{\mathfrak{so}(2k+16)}_{\mathrm{adj}}&=\chi^{\rho_{\infty}}_{\mathbf{120}}+\chi_{\mathrm{adj}}(\alpha)+1+\chi^{\rho_{\infty}}_{\mathbf{16}}\bigl(v\chi_{\mathbf{k}}(\alpha)+v^{-1}\chi_{\bar{\mathbf{k}}}(\alpha)\bigr)
\nonumber\\
&\quad+\sum_{A<B}\bigl(v^2\alpha_A\alpha_B+v^{-2}\alpha_A^{-1}\alpha_B^{-1}\bigr).
\end{align}
Here $v=(u_2/u_1)^{\frac12}$ is the fugacity of $U(1)_L$.
The centralizer $Spin(16)/\mathbb{Z}_2$ of $\rho_{\infty}$ contains $SO(8)\times SO(8)$ with the fugacities $x_a=(x_5,\cdots,x_8)$ and $x_b=(x_1,\cdots,x_4)$.
Its characters are
\begin{align}
\label{chi_rho_16}
\chi^{\rho_{\infty}}_{\mathbf{16}}&=\chi_{\mathbf{8}_s}(x_a)+\chi_{\mathbf{8}_s}(x_b),
\\
\label{chi_rho_120}
\chi^{\rho_{\infty}}_{\mathbf{120}}&=\chi_{\mathbf{28}}(x_a)+\chi_{\mathbf{28}}(x_b)+\chi_{\mathbf{8}_s}(x_a)\chi_{\mathbf{8}_s}(x_b),
\\
\label{chi_rho_128}
\chi^{\rho_{\infty}}_{\mathbf{128}}&=\chi_{\mathbf{8}_v}(x_a)\chi_{\mathbf{8}_v}(x_b)+\chi_{\mathbf{8}_c}(x_a)\chi_{\mathbf{8}_c}(x_b),
\\
\label{chi_rho_128p}
\chi^{\rho_{\infty}}_{\mathbf{128}'}&=\chi_{\mathbf{8}_v}(x_a)\chi_{\mathbf{8}_c}(x_b)+\chi_{\mathbf{8}_c}(x_a)\chi_{\mathbf{8}_v}(x_b),
\end{align}
where $\mathbf{8}_v$ has the weights $x_l^{\pm1}$ and $\mathbf{8}_s$ and $\mathbf{8}_c$ have the weights $\prod_lx_l^{\pm\frac12}$ with even and odd numbers of the minus signs.

For the second to the fifth line with $k'>0$ the vector representation of $SO(2k'+16)$ has the weights $\bigl((x_1x_2x_3x_8)^{\frac12}\widetilde{\alpha}_A\bigr)^{\pm1}$ and the weights of the vector representation of the factor $SO(16-2(k-k'))$ of the centralizer.
The latter are contained in the sixteen weights $x_4^{\pm\frac12}x_5^{\pm\frac12}x_6^{\pm\frac12}x_7^{\pm\frac12}$ with an even number of the minus signs, $x_ix_j(x_1x_2x_3x_8)^{-\frac12}$ with $i<j$ in $\{1,2,3,8\}$ and $(x_1x_2x_3x_8)^{\pm\frac12}$.
They are those which differ from $\bigl(z_b(x_1x_2x_3x_8)^{-\frac12}\bigr)^{\pm1}$ with $b=1,\cdots,k-k'$.
For $k'=0$ the adjoint representation $\mathbf{248}$ of the flavor symmetry $E_8$ of the E-string theory decomposes as
\begin{align}
\label{E8_dec_m1}
\mathbf{248}&=\begin{cases}
(\mathbf{133},\mathbf{1})\oplus(\mathbf{1},\mathbf{3})\oplus(\mathbf{56},\mathbf{2})&E_7\times SU(2)_{\alpha}\cr
(\mathbf{78},\mathbf{1})\oplus(\mathbf{1},\mathbf{8})\oplus(\mathbf{27},\mathbf{3})\oplus(\overline{\mathbf{27}},\bar{\mathbf{3}})&E_6\times SU(3)_{\alpha}\cr
(\mathbf{45},\mathbf{1})\oplus(\mathbf{1},\mathbf{15})\oplus(\mathbf{10},\mathbf{6})\oplus(\mathbf{16},\mathbf{4})\oplus(\overline{\mathbf{16}},\bar{\mathbf{4}})&SO(10)\times SU(4)_{\alpha}.\cr
\end{cases}
\end{align}
This $E_8$ contains the factor $E_7$, $E_6$ or $SO(10)$ of the centralizer and $SU(k)_{\alpha}$.
It differs from the $E_8$ of the M9-brane.
For the last two lines with $k\ge4$ the group $SU(k+8)$ contains $SU(k)_{\alpha}$ and the factor $SU(8)$ of the centralizer.
Its fundamental representation $\mathbf{k+8}$ has the weights $v\widetilde{\alpha}_A$ and $(vy)^{-1}$ up to a common factor.
Here $y$ runs over the four terms of the polynomial in the braces of the letters (\ref{L_gen}) and the four monomials $\bigl(\frac{\hat{x}_1\hat{x}_2\hat{x}_3\hat{x}_4}{x_8}\bigr)^{\frac12}x_5^{\pm\frac12}x_6^{\pm\frac12}x_7^{\pm\frac12}$ with an even number of the minus signs.
For $k=3$ the group is $SU(12)$, which contains $SU(3)_{\alpha}$ and the centralizer $SU(9)$.
In this case $y$ also takes the value $(x_4x_8)^{-1}$.
The holonomies with the same $\mathfrak{usp}(k')$ and different $k$ give the same function of the fugacities of $SO(2k'+16)$ when the free hypermultiplets are removed.
The quantum mechanics which give this function have different gauge groups.

\paragraph{\texorpdfstring{\boldmath$m=2$}{m=2}}
For $m=2$ the second tensor multiplet has the gauge algebra $\mathfrak{su}(k)$.
Its fundamental hypermultiplets enhance the flavor symmetry.
For the first gauge algebra $\mathfrak{usp}(k')$ this $\mathfrak{su}(k)$ has $2k-k'$ fundamental hypermultiplets besides the bifundamental hypermultiplet of $\mathfrak{usp}(k')\oplus\mathfrak{su}(k)$.
Hence $SU(k)_{\alpha}$, the factor $SU(k-k')$ of the centralizer and a $U(1)$ factor combine into $SU(2k-k')$.
For $k\le6$ the evaluated terms of the formula (\ref{HN_M9Zk}) show these flavor symmetries.
These terms are those of
\begin{align}
\label{m2_M9Zk}
\cI^{2\,\mathrm{M5}}_{\mathrm{M9},\mathbb{Z}_k,\rho_{\infty}}&=\PE\left[\frac{e_3(\mathbf{p})\chi^{\mathfrak{g}}_{\mathrm{adj}}+e_1(\mathbf{p})e_3(\mathbf{p})+e_3(\mathbf{p})^{\frac32}\chi^{\mathfrak{g}}_{\mathcal{R}}}{(1-p_1)(1-p_2)(1-p_3)}+\mathcal{O}(\varepsilon^{12})\right].
\end{align}
For $\mathfrak{usp}(k')$ with $k\ge4$ and $k'>0$ the flavor symmetry and the representation $\mathcal{R}$ are
\begin{align}
\label{m2_M9Zk_R}
\mathfrak{g}&=\mathfrak{so}(16-2k+2k')\oplus\mathfrak{su}(2k-k')\oplus\mathfrak{u}(1),
\nonumber\\
\mathcal{R}&=\begin{cases}
(\mathbf{16-2k+2k'},\mathbf{2k-k'})\oplus\mathrm{c.c.}&k'\ge4\cr
(\mathbf{20-2k},\mathbf{2k-2})\oplus(\mathbf{2^{9-k}},\mathbf{1})\oplus\mathrm{c.c.}&k'=2.\cr
\end{cases}
\end{align}
Here $\mathbf{2^{9-k}}$ is a spinor representation of $SO(20-2k)$.
In the other cases they are
\begin{align}
\label{m2_M9Zk_R2}
(\mathfrak{g},\mathcal{R})&=\begin{cases}
\bigl(\mathfrak{so}(14)\oplus\mathfrak{su}(4)\oplus\mathfrak{u}(1),\,(\mathbf{14},\mathbf{4})\oplus(\overline{\mathbf{64}},\mathbf{1})\oplus(\mathbf{1},\bar{\mathbf{4}})\oplus\mathrm{c.c.}\bigr)&\!\!k'=2,\,k=3\cr
\bigl(\mathfrak{e}_6\oplus\mathfrak{su}(6),\,(\mathbf{27},\mathbf{6})\oplus\mathrm{c.c.}\oplus(\mathbf{1},\mathbf{20})\bigr)&\!\!k'=0,\,k=3\cr
\bigl(\mathfrak{so}(10)\oplus\mathfrak{su}(8),\,(\mathbf{16},\mathbf{8})\oplus\mathrm{c.c.}\bigr)&\!\!k'=0,\,k=4\cr
\bigl(\mathfrak{su}(9)\oplus\mathfrak{su}(3)\oplus\mathfrak{u}(1),\,(\mathbf{9},\mathbf{3})\oplus(\mathbf{84},\mathbf{1})\oplus(\mathbf{1},\mathbf{1})\oplus\mathrm{c.c.}\bigr)&\!\!\mathfrak{su}(3)\cr
\bigl(\mathfrak{su}(8)\oplus\mathfrak{su}(2)\oplus\mathfrak{su}(4)\oplus\mathfrak{u}(1),\,(\mathbf{8},\mathbf{1},\mathbf{4})\oplus(\mathbf{28},\mathbf{2},\mathbf{1})\oplus\mathrm{c.c.}\bigr)&\!\!\mathfrak{su}(4)\cr
\bigl(\mathfrak{su}(8)\oplus\mathfrak{su}(5)\oplus\mathfrak{u}(1)^2,\,(\mathbf{8},\mathbf{5})\oplus(\mathbf{28},\mathbf{1})\oplus(\mathbf{8},\mathbf{1})\oplus\mathrm{c.c.}\bigr)&\!\!\mathfrak{su}(5)\cr
\bigl(\mathfrak{su}(8)\oplus\mathfrak{su}(6)\oplus\mathfrak{u}(1)^2,\,(\mathbf{8},\mathbf{6})\oplus(\mathbf{28},\mathbf{1})\oplus(\mathbf{1},\mathbf{1})\oplus\mathrm{c.c.}\bigr)&\!\!\mathfrak{su}(6).\cr
\end{cases}
\end{align}
For $k=2$ the letters are given by the closed forms below, and $E_7\times SU(2)$ is enhanced to $E_7\times SO(7)$.

The weights are the following.
For $\mathfrak{usp}(k')$ with $k'<k$ the fundamental representation of $SU(2k-k')$ has the weights $v\widetilde{\alpha}_A$ and $(vz_b)^{-1}$ up to a common factor.
In $\mathcal{R}$ with $k'>0$ this factor is $(x_1x_2x_3x_8)^{\frac12}$.
For the first line of Table \ref{tab_M9Zk} the letters of the representation $\mathcal{R}$ are $\chi^{\rho_{\infty}}_{\mathbf{16}}\bigl(v^2\chi_{\mathbf{k}}(\alpha)+v^{-2}\chi_{\bar{\mathbf{k}}}(\alpha)\bigr)$.
For $\mathfrak{su}(k)$ with $k\ge4$ the letters in $(\mathbf{8},\mathbf{k})$ are $v^3\sum_A\widetilde{\alpha}_A\sum_yy$ with the eight weights $y$ given above for $m=1$.
The operators of these letters have the following form on the tensor branch.
\begin{itemize}
\item The operators in $(\mathbf{16-2k+2k'},\mathbf{2k-k'})$ are products of three scalars.
These scalars connect the flavors of $\mathfrak{usp}(k')$ to those of $\mathfrak{su}(k)$ by the bifundamental hypermultiplet.
In the same way the operators in $(\mathbf{8},\mathbf{k})$ and $(\mathbf{9},\mathbf{3})$ connect the fundamental hypermultiplets of the first $\mathfrak{su}(k)$ to those of the second one.
\item The operators in $(\mathbf{2^{9-k}},\mathbf{1})$ come from the operators in $\mathbf{512}$ of the theory with the gauge algebra $\mathfrak{usp}(2)$ alone.
They are the components which are invariant under the second gauge algebra.
\item The operators in $(\mathbf{27},\mathbf{6})$ and $(\mathbf{16},\mathbf{8})$ are products of a moment map operator of the E-string theory and a scalar of the fundamental hypermultiplets of $\mathfrak{su}(k)$.
\item The operators in $(\mathbf{28},\mathbf{1})$ and $(\mathbf{28},\mathbf{2},\mathbf{1})$ are products of two scalar fields of the fundamental hypermultiplets and one scalar field of the antisymmetric hypermultiplet of the first $\mathfrak{su}(k)$.
\item The remaining operators are baryons with three scalar fields.
\end{itemize}

\paragraph{\texorpdfstring{Letters for \boldmath$\mathbb{C}^2/\mathbb{Z}_2$}{Letters for C2/Z2}}
For $k=2$ the letters through the order $p_3^{\frac32}$ at fixed $x_l$ have closed forms.
For $m\le5$ the evaluated terms of the formula (\ref{HN_M9Zk}) for the holonomies (\ref{rho_n}) with $n=4$ and $n=2$ are those of
\begin{align}
\label{M9Z2_closed}
\cI^{m\,\mathrm{M5}}_{\mathrm{M9},\mathbb{Z}_2,n}&=\PE\left[\frac{\widetilde{N}^{(m)}_{n}}{(1-p_1)(1-p_2)(1-p_3)}+\mathcal{O}(p_3^2)\right]
\end{align}
to all orders in $p_1$, $p_2$ and $u_2$ with
\begin{align}
\label{M9Z2_closed_4}
\widetilde{N}^{(m)}_{4}&=\sum_{j=1}^mh_{2j}+\bigl(e_3\chi^{\rho_{\infty}}_{\mathbf{120}}+e_1e_3\bigr)\sum_{j=0}^{m-1}h_{2j}+e_3\chi^{\rho_{\infty}}_{\mathbf{128}}\sum_{j=0}^{m-1}h_{2j+1}+e_3\chi_{\mathbf{3}}(\alpha)\bigl(1-h_{2m}\bigr)
\nonumber\\
&\quad+\chi_{\mathbf{2}}(\alpha)\Bigl[u\chi^{\rho_{\infty}}_{\mathbf{16}}\bigl(h_m-u^2h_{3m-2}\bigr)+u^3\chi^{\rho_{\infty}}_{\mathbf{128}'}\bigl(h_{m-1}-h_{3m-1}\bigr)\Bigr],
\\
\label{M9Z2_closed_2}
\widetilde{N}^{(m)}_{2}&=\sum_{j=1}^{m-1}h_{2j}+\bigl(e_3\chi^{\mathfrak{e}_7}_{\mathbf{133}}+e_1e_3\bigr)\sum_{j=0}^{m-1}h_{2j}+e_3\chi_{\mathbf{3}}(x_+)\sum_{j=0}^{m-2}h_{2j}+e_3\chi^{\mathfrak{e}_7}_{\mathbf{56}}\chi_{\mathbf{2}}(x_+)\sum_{j=0}^{m-2}h_{2j+1}
\nonumber\\
&\quad+e_3\chi_{\mathbf{3}}(\alpha)+\chi_{\mathbf{2}}(\alpha)\Bigl[\chi_{\mathbf{2}}(x_+)h_m+e_3\chi^{\mathfrak{e}_7}_{\mathbf{56}}h_{m-1}\Bigr].
\end{align}
Here $e_i=e_i(\mathbf{p})$, $u=(p_1p_2p_3)^{\frac12}$ and $x_+=(x_1x_2)^{\frac12}$, and $h_j$ are the functions (\ref{h_j}).
We denote by $\chi_{\mathbf{j}}(\alpha)$ and $\chi_{\mathbf{j}}(x_+)$ the characters of the representations of the dimension $j$ of $SU(2)_{\alpha}$ and of the factor $SU(2)$ of the centralizer $E_7\times SU(2)$.
For $n=2$ the group $E_7$ contains $SO(12)\times SU(2)_-$ with the fugacities $x=(x_3,\cdots,x_8)$ of $SO(12)$ and $x_-=(x_1/x_2)^{\frac12}$ of $SU(2)_-$.
Its characters are
\begin{align}
\label{E7_133}
\chi^{\mathfrak{e}_7}_{\mathbf{133}}&=\chi_{\mathbf{66}}(x)+\chi_{\mathbf{3}}(x_-)+\chi_{\mathbf{32}'}(x)\chi_{\mathbf{2}}(x_-),
\\
\label{E7_56}
\chi^{\mathfrak{e}_7}_{\mathbf{56}}&=\chi_{\mathbf{12}}(x)\chi_{\mathbf{2}}(x_-)+\chi_{\mathbf{32}}(x),
\end{align}
where the spinor representations $\mathbf{32}$ and $\mathbf{32}'$ of $SO(12)$ have the weights $\prod_{l=3}^8x_l^{\pm\frac12}$ with even and odd numbers of the minus signs.
We evaluate the terms with $F_8\ge0$ and with at most three instantons of each gauge group.
The other terms are the images of these terms under the Weyl groups of the centralizer and of $SU(2)_{\alpha}$.
The letters with $\chi_{\mathbf{2}}(\alpha)$ which contain $h_m$ and $h_{m-1}$ are the contributions of a single wrapped M2-brane.
The differences of the finite sums over $j$ from the infinite sums for $m\rightarrow\infty$ and the letter with $h_{2m}$ are the contributions of two M2-branes.
The letters with $h_{3m-2}$ and $h_{3m-1}$ come from three M2-branes.

\paragraph{Symmetries}
The formula (\ref{HN_M9Zk}) is manifestly symmetric only under $p_1\leftrightarrow p_2$.
Its evaluated terms are those of letters which are covariant under the centralizer of $\rho_{\infty}$ and under $SU(k)_{\alpha}$.
The Weyl group of $SU(k)_{\alpha}$ mixes the letters of the perturbative part, of the instantons and of the 4d boundary chiral multiplets.

\subsection{Higgsing and codimension two defects}
\label{sec_A_poles}
We study the poles of the formula (\ref{A_Zk}) for $\mathbb{C}^2/\mathbb{Z}_k$ in the flavor fugacities.
In the type IIA description these poles come from the scalars of the 5d bifundamental hypermultiplets which connect the blocks of the Nahm pole (section \ref{sec_A_Zk}).
When the weight of such a scalar is $1$, the scalar has a vacuum expectation value and the 6d theory is Higgsed (section \ref{sec_A_Higgs}).
The poles of the moment map operators of the flavor symmetry give the theories in which D6-branes end on D8-branes (section \ref{sec_A_moment}).
When a derivative of such a scalar along the boundary has a vacuum expectation value, the Higgsing gives the index with a codimension two defect of the 6d $(2,0)$ theory (section \ref{sec_A_defect}) or of the 6d $(1,0)$ theory (section \ref{sec_A_defect10}).

\subsubsection{Higgsing}
\label{sec_A_Higgs}
The perturbative part of the formula (\ref{A_Zk}) contains the factors $1/(u_2^m\beta_B/\alpha_B;p_1,p_2)_{\infty}$.
These factors come from the scalar $Z$ of the 5d bifundamental hypermultiplets.
The weight of a component of $Z$ is $u_2$ times the ratio of the Coulomb branch parameters of the two colors which it connects.
At the parameters (\ref{w_Zk}) the weight $u_2^m\beta_B/\alpha_B$ is that of a component which connects two blocks of the embedding (\ref{hook}).
The component with $B=1$ connects the single block on the node $k-2$ to the last color of the chain.
The component with $2\le B\le k-1$ connects the single blocks on the nodes $k-1-B$ and $k-B$ (section \ref{sec_A_Zk}).
These components give operators of the 5d gauge theory on the boundary $S^1\times S^3_{12}$ on the D6-brane.
A pole of the index at which the weight of an operator is $1$ corresponds to the vacuum expectation value of this operator \cite{Gaiotto:2012xa}.
Such a vacuum expectation value combines the two blocks into one block, in the same way as the vacuum expectation value $\rho(t_+)$ combines the colors of the chain into the large block.
Hence at
\begin{align}
\label{Higgs_pole}
u_2^m\frac{\beta_B}{\alpha_B}&=1,\qquad B=1,\cdots,j,
\end{align}
the single blocks on the nodes $k-2,k-3,\cdots,k-1-j$ are added in turn to the end of the chain.
The embeddings of section \ref{sec_A_red} give the defects of the 6d $(2,0)$ theory.
Unlike these, the embeddings $[(m-1)k+1+j,1^{k-1-j}]$ obtained in this way describe the Higgsing of the 6d $(1,0)$ theory.

For $j=k-1$ all the single blocks are added to the chain.
Then the embedding is the principal embedding $[km]$ with $w^{(I)}_a=u_2^{km-ak+I}$ for $a=1,\cdots,m$ and $I=0,\cdots,k-1$.
Since $\prod_A\alpha_A=\prod_A\beta_A=1$, the remaining weight $u_2^m\beta_k/\alpha_k$ is then $u_2^{km}$.
In all our evaluations the instanton partition function (\ref{Nek_Zk}) becomes
\begin{align}
\label{Higgs_Z}
Z^{\mathbb{Z}_k}_m&=\underbrace{Z_m\Bigl(p_3;\,p_1,p_2;\,\frac{u_2^k}{p_1p_2};\,w'\Bigr)}_{\text{regular instantons}}\;
\PE\left[\frac{p_3(1-p_1p_2)(u_2^{km}-1)}{(1-p_1)(1-p_2)(1-p_3)}\sum_{A=1}^{k-1}\frac{\alpha_k}{\alpha_A}\right],
\end{align}
where $Z_m$ is the Nekrasov partition function (\ref{Nek}) of the 5d $\mathcal{N}=1^*$ $U(m)$ gauge theory with $w'_a/w'_{a+1}=u_2^k$.
It is the instanton partition function in the formula (\ref{HN_20}) for the 6d $(2,0)$ theory with $u_2$ replaced by $u_2^k$.
In the sum (\ref{Nek_Zk}) it is the part of the regular instantons, i.e.~the part in which each node has the same number of fractional instantons.
For $m=1$ the relation (\ref{Higgs_Z}) follows from the closed form (\ref{Z_U1}).
With the other factors of the formula (\ref{A_Zk}) we obtain, for $\beta_A/\alpha_A\rightarrow u_2^{-m}$ with $A=1,\cdots,k-1$,
\begin{align}
\label{Higgs_index}
&\cI^{m\,\mathrm{M5}}_{\mathbb{Z}_k}(u_1,u_2;p_1,p_2,p_3;\alpha,\beta)\rightarrow
\underbrace{\cI^{m\,\mathrm{M5}}\bigl(u_1u_2^{1-k},u_2^k;p_1,p_2,p_3\bigr)}_{\text{6d $(2,0)$ theory}}
\nonumber\\
&\times\underbrace{\prod_{A,B=1}^{k-1}\cI^{\textrm{6d $(1,0)$ hyp}}\Bigl(\frac{\alpha_A}{\alpha_B}\Bigr)\prod_{A=1}^{k-1}\cI^{\textrm{6d $(1,0)$ hyp}}\Bigl(u_2^{km}\frac{\alpha_k}{\alpha_A}\Bigr)\cI^{\textrm{6d $(1,0)$ hyp}}\Bigl(\frac{\alpha_A}{\alpha_k}\Bigr)}_{\text{$k^2-1$ free 6d hypermultiplets}},
\end{align}
where $\cI^{m\,\mathrm{M5}}(u_1,u_2;p_1,p_2,p_3)$ is the index (\ref{HN_20}) of the 6d $(2,0)$ theory on $m$ M5-branes.
In the relation (\ref{Higgs_index}) its fugacities $(u_1,u_2)$ are replaced by $(u_1u_2^{1-k},u_2^k)$.
Here the arrow means that the two sides agree after the factors which give the poles, such as $1/(1-X)$ at $X=1$, are removed from both sides.
The second factor is the index (\ref{hyper}) of $k^2-1$ free 6d hypermultiplets with $X=1$, $\alpha_A/\alpha_B$, $u_2^{km}\alpha_k/\alpha_A$ and $\alpha_A/\alpha_k$.
The $k-1$ hypermultiplets with $X=1$ contain the scalars with the vacuum expectation values.
The factors $1/(1-X)$ of these scalars give the poles.
The $2(k-1)$ hypermultiplets with $X=u_2^{km}\alpha_k/\alpha_A$ and $\alpha_A/\alpha_k$ come from three sources.
These sources are the second factor of the relation (\ref{Higgs_Z}), the 4d boundary chiral multiplets with $B=k$ and the terms of $1/Z_{\mathrm{extra}}$ of the roots $\alpha_A/\alpha_k$ and $\beta_A/\beta_k$.
Thus the 6d $(1,0)$ theory on $m$ M5-branes probing $\mathbb{C}^2/\mathbb{Z}_k$ is Higgsed to the 6d $(2,0)$ theory on $m$ M5-branes in flat space and $k^2-1$ free 6d hypermultiplets.
Up to the factors $u_2^{km}$ the weights $X$ are the weights of the adjoint representation of $SU(k)$ with the fugacities $\alpha$.
We interpret this Higgsing in the $k$-center Taub-NUT space of section \ref{sec_neck_A}.
The vacuum expectation values separate $k-1$ of the $k$ centers from the M5-branes.
The M5-branes stay on the remaining center, where the space is smooth.
Indeed the fugacities $u_1u_2^{1-k}$ and $u_2^k$ in the relation (\ref{Higgs_index}) are the weights of the coordinates $v_1v_2^{1-k}$ and $v_2^k$ of $\mathbb{C}^2$ around this center.
The flavor symmetry $SU(k)_a\times SU(k)_b$ is broken to a subgroup $S(U(k-1)\times U(1))$.
Its factor $SU(k-1)$ lies in the diagonal subgroup.
Its factor $U(1)$ mixes with the symmetry generated by $R_{34}-R_{12}$.

For $j=1$ the embedding is $[(m-1)k+2,1^{k-2}]$.
Its chain visits $m$ times each of the nodes $k-1$ and $k-2$.
In our evaluations for $(k,m)=(3,2),(3,3),(4,2)$ (Appendix \ref{app_tests_M5_Zk}) the formula (\ref{A_Zk}) becomes, for $\beta_1/\alpha_1\rightarrow u_2^{-m}$ with the other fugacities generic,
\begin{align}
\label{Higgs_partial}
\cI^{m\,\mathrm{M5}}_{\mathbb{Z}_k}&\rightarrow
\underbrace{\cI^{m\,\mathrm{M5}}_{\mathbb{Z}_{k-1}}\bigl(u_1u_2^{-\frac{1}{k-1}},u_2^{\frac{k}{k-1}};p_1,p_2,p_3;\alpha',\beta'\bigr)}_{\text{6d $(1,0)$ theory for $\mathbb{C}^2/\mathbb{Z}_{k-1}$}}\;
\underbrace{\prod_{A=1\,\text{or}\,B=1}\cI^{\textrm{6d $(1,0)$ hyp}}(X_{AB})}_{\text{$2k-1$ free 6d hypermultiplets}},
\end{align}
where
\begin{subequations}
\label{Higgs_partial_var}
\begin{align}
X_{AB}&=u_2^m\frac{\beta_B}{\alpha_A},\\
\alpha'_{A-1}&=\alpha_1^{\frac{1}{k-1}}\alpha_A,\qquad A=2,\cdots,k,\\
\beta'_{A-1}&=\beta_1^{\frac{1}{k-1}}\beta_A,\qquad A=2,\cdots,k.
\end{align}
\end{subequations}
The fugacities $\alpha'$ and $\beta'$ are those of $SU(k-1)_a\times SU(k-1)_b$.
With these fugacities the weights $u_2^{\frac{km}{k-1}}\beta'_{B-1}/\alpha'_{A-1}$ of the M2-branes in the theory for $\mathbb{Z}_{k-1}$ are $X_{AB}$ with $A,B\ge2$.
In the sum (\ref{Nek_Zk}) we take the part with the same number of fractional instantons on the nodes $k-1$ and $k-2$.
In this part the Young diagrams of the colors $a$ of the two nodes are equal for each $a$, since they are nested along the chain.
Then the factors of the 5d bifundamental hypermultiplet between the two nodes cancel those of one of the two 5d vector multiplets.
Hence this part is term by term the sum (\ref{Nek_Zk}) in the index for $\mathbb{Z}_{k-1}$ on the right-hand side of the relation (\ref{Higgs_partial}).
In this sum the two nodes become the node $k-2$ of the quiver for $\mathbb{Z}_{k-1}$.
The instanton fugacities (\ref{q_Zk}) and (\ref{q_Zk_last}) of this quiver are $u_2^{\frac{m}{k-1}}\fq_I$ for $I\le k-3$ and $u_2^{-\frac{m(k-2)}{k-1}}\fq_{k-2}\fq_{k-1}$ for $I=k-2$.
The 6d hypermultiplet with $X_{11}=1$ contains the scalar with the vacuum expectation value.
The factor $1/(1-X_{11})$ of this scalar gives the pole.
Thus the 6d $(1,0)$ theory on $m$ M5-branes probing $\mathbb{C}^2/\mathbb{Z}_k$ is Higgsed to that on $m$ M5-branes probing $\mathbb{C}^2/\mathbb{Z}_{k-1}$ and $2k-1$ free 6d hypermultiplets.
This is the flow of \cite{Razamat:2019mdt} triggered by the vacuum expectation value of the meson $M$ of section \ref{sec_A_prop}.
The flavor symmetry $SU(k)_a\times SU(k)_b$ is broken to $SU(k-1)_a\times SU(k-1)_b\times U(1)$.
Under this subgroup the 6d hypermultiplets with $X_{A1}$ and $X_{1B}$ with $A,B\ge2$ are in the anti-fundamental representation of $SU(k-1)_a$ and in the fundamental representation of $SU(k-1)_b$, respectively.
In the Taub-NUT space this vacuum expectation value separates one center from the M5-branes.
The M5-branes stay on the other $k-1$ coincident centers.
The fugacities $u_1u_2^{-\frac{1}{k-1}}$ and $u_2^{\frac{k}{k-1}}$ in the relation (\ref{Higgs_partial}) are the weights of the coordinates $v'_1$ and $v'_2$ of $\mathbb{C}^2/\mathbb{Z}_{k-1}$ around these centers.
These coordinates satisfy $v'_1v'_2=v_1v_2$ and $(v'_2)^{k-1}=v_2^k$.
The number $2k-1$ is the difference of the numbers $k^2-1$ and $(k-1)^2-1$ of the free 6d hypermultiplets in the relation (\ref{Higgs_index}) for $\mathbb{Z}_k$ and $\mathbb{Z}_{k-1}$.
The replacement of $(u_1,u_2)$ in the relation (\ref{Higgs_index}) is the composition of those in the relation (\ref{Higgs_partial}) for $\mathbb{Z}_k,\mathbb{Z}_{k-1},\cdots,\mathbb{Z}_2$.

\subsubsection{Higgsing by moment map operators}
\label{sec_A_moment}
The index also has poles at which the weight $e_3(\mathbf{p})\alpha_A/\alpha_B$ of a moment map operator of $SU(k)_a$ is $1$.
The vacuum expectation value of this operator is a nilpotent element of $\mathfrak{su}(k)$ with the Jordan blocks $[2,1^{k-2}]$.
We replace $\mathbb{C}^2/\mathbb{Z}_k$ by the $k$-center Taub-NUT space of section \ref{sec_neck_A}.
The reduction along the circle of this space gives $k$ D6-branes in place of the singular locus and NS5-branes in place of the M5-branes.
This reduction differs from those which give the D4-branes.
The group $SU(k)_a$ is the gauge group of the D6-branes on one side of the NS5-branes.
The vacuum expectation value describes the D6-branes on this side which end on D8-branes \cite{Gaiotto:2014lca,Heckman:2016ssk}.
On the tensor branch the gauge group next to $SU(k)_a$ becomes $SU(k-1)$.
Hence the poles give the indices of 6d theories whose gauge groups on the tensor branch have different ranks.
These poles are used in \cite{Kim:2026tej} for $m=2$ with $k=2,3,4$ and for $m=3$ with $k=2$ (section \ref{sec_KR_eq}).

At the pole $e_3(\mathbf{p})\alpha_1/\alpha_2=1$ the Goldstone modes of the broken generators of $SU(k)_a$ form free 6d hypermultiplets.
We define the index $\cI^{m\,\mathrm{M5}}_{\mathbb{Z}_k,[2,1^{k-2}]}$ of the 6d theory after the Higgsing by
\begin{align}
\label{Higgs_moment}
\cI^{m\,\mathrm{M5}}_{\mathbb{Z}_k}&\rightarrow\cI^{m\,\mathrm{M5}}_{\mathbb{Z}_k,[2,1^{k-2}]}\;\cI^{\textrm{6d $(1,0)$ hyp}}(1)\prod_{A=3}^{k}\cI^{\textrm{6d $(1,0)$ hyp}}\Bigl(\frac{\alpha_A}{\alpha_1}\Bigr),
\end{align}
where the arrow is that of the relation (\ref{Higgs_index}).
The factor $\cI^{\textrm{6d $(1,0)$ hyp}}(1)$ contains the pole.
We evaluate the Higgsed Nekrasov partition function (\ref{A_Zk}) at this pole through the degree $10$.
We write $e_i=e_i(\mathbf{p})$ in the following expansions.
For $(k,m)=(2,3)$ we find
\begin{align}
\label{Higgs_moment_G2}
\cI^{3\,\mathrm{M5}}_{\mathbb{Z}_2,[2]}&=\cI^{\textrm{6d $(1,0)$ tensor}}\,\PE\left[\frac{e_3\chi^{\mathfrak{g}_2}_{\mathbf{14}}+e_1e_3-e_2e_3\chi^{\mathfrak{g}_2}_{\mathbf{7}}}{(1-p_1)(1-p_2)(1-p_3)}+\mathcal{O}(\varepsilon^{11})\right].
\end{align}
On the tensor branch this theory has a tensor multiplet without a gauge algebra and one with the gauge algebra $\mathfrak{su}(2)$ besides the free tensor multiplet of the center of mass.
The characters of $G_2\supset SU(2)_b\times SU(2)_L$ are $\chi^{\mathfrak{g}_2}_{\mathbf{14}}=\chi_3(\beta)+\chi_3(v)+\chi_2(\beta)\chi_4(v)$ and $\chi^{\mathfrak{g}_2}_{\mathbf{7}}=\chi_3(v)+\chi_2(\beta)\chi_2(v)$ with $v=(u_2/u_1)^{\frac12}$.
The letters $e_3\chi_2(\beta)\chi_4(v)$ come from the M2-branes of the weights $u_1^3$ and $u_2^3$.
The leading terms of these M2-branes combine into the character $\chi_4(v)$ of $SU(2)_L$.
Thus the flavor symmetry $SU(2)_b\times SU(2)_L$ is enhanced to $G_2$.
For $k=2$ and $m=4$ we also take the pole $e_3\beta_1/\beta_2=1$ of $SU(2)_b$.
Then the tensor branch has a tensor multiplet with the gauge algebra $\mathfrak{su}(2)$ between two tensor multiplets without gauge algebras besides the center of mass.
We denote by $\cI^{4\,\mathrm{M5}}_{\mathbb{Z}_2,[2],[2]}$ the index after both Higgsings without the two free 6d hypermultiplets.
We find
\begin{align}
\label{Higgs_moment_SU3}
\cI^{4\,\mathrm{M5}}_{\mathbb{Z}_2,[2],[2]}&=\cI^{\textrm{6d $(1,0)$ tensor}}\,\PE\left[\frac{e_3\chi^{\mathfrak{su}(3)}_{\mathbf{8}}+e_1e_3-e_2e_3\bigl(\chi^{\mathfrak{su}(3)}_{\mathbf{3}}+\chi^{\mathfrak{su}(3)}_{\bar{\mathbf{3}}}\bigr)}{(1-p_1)(1-p_2)(1-p_3)}+\mathcal{O}(\varepsilon^{11})\right].
\end{align}
Here the representation $\mathbf{3}$ of $SU(3)\supset SU(2)_L$ is the triplet of $SU(2)_L$, i.e.~$\chi^{\mathfrak{su}(3)}_{\mathbf{8}}=\chi_3(v)+\chi_5(v)$.
The theory after these Higgsings is also that on three M5-branes at the fixed point of $(\mathbb{C}^2\times\mathbb{R})/\mathbb{Z}_4$ with $\Gamma=\mathbb{Z}_2$ (Table \ref{tab_refl}).
In section \ref{sec_B_refl_fix} the 5d Coulomb branch integral gives the same letters with the manifest symmetry $SU(2)\times U(1)\subset SU(3)$.
For $(k,m)=(3,3)$ the tensor branch has the gauge algebras $\mathfrak{su}(2)$ and $\mathfrak{su}(3)$ besides the center of mass.
The flavor symmetry is $SU(4)\times U(1)$, where $SU(4)$ acts on the four fundamental hypermultiplets of $\mathfrak{su}(3)$.
We find
\begin{align}
\label{Higgs_moment_SU4}
\cI^{3\,\mathrm{M5}}_{\mathbb{Z}_3,[2,1]}&=\cI^{\textrm{6d $(1,0)$ tensor}}\,\PE\left[\frac{e_3\bigl(\chi^{\mathfrak{su}(4)}_{\mathbf{15}}+1\bigr)+e_1e_3+e_3^{\frac32}\chi_{\mathrm{ch}}-e_2e_3}{(1-p_1)(1-p_2)(1-p_3)}+\mathcal{O}(\varepsilon^{11})\right],
\end{align}
where $\chi_{\mathrm{ch}}$ is the character of two copies of $\mathbf{4}\oplus\bar{\mathbf{4}}$ of $SU(4)$ with different charges under $U(1)$.
The letters $e_3^{\frac32}\chi_{\mathrm{ch}}$ are the contributions of two kinds of operators.
The operators of the first kind are the baryons of $\mathfrak{su}(3)$.
The operators of the second kind connect the fundamental hypermultiplet of $\mathfrak{su}(2)$ to those of $\mathfrak{su}(3)$ by the bifundamental hypermultiplet.

\subsubsection{\texorpdfstring{Codimension two defects of the 6d $(2,0)$ theory}{Codimension two defects of the 6d (2,0) theory}}
\label{sec_A_defect}
The factors $1/(u_2^m\beta_B/\alpha_B;p_1,p_2)_{\infty}$ of the perturbative part also give poles at
\begin{align}
\label{defect_pole}
u_2^m\frac{\beta_B}{\alpha_B}&=p_1^{-r}p_2^{-s},\qquad r,s=0,1,2,\cdots.
\end{align}
At a pole with $(r,s)\neq(0,0)$ the operator with the vacuum expectation value is the component of $Z$ of the weight $u_2^m\beta_B/\alpha_B$ with $r$ and $s$ derivatives along the directions $z_1$ and $z_2$ of the boundary.
This operator carries the angular momenta $r$ and $s$ in the planes of $z_1$ and $z_2$ rotated by $J_{12}$ and $J_{34}$.
Hence the expectation value of this component is proportional to $z_1^rz_2^s$ and vanishes at $z_1=0$ or at $z_2=0$.
There the two blocks which this component connects are not combined into one block.
Hence the Higgsed theory has a defect at these loci \cite{Gaiotto:2012xa,Gaiotto:2014ina,Razamat:2019mdt}.
These loci have codimension two on the M5-branes.

We consider the simplest case.
In the conditions (\ref{Higgs_pole}) with $j=k-1$ we replace the condition for $B=1$ by the pole with $(r,s)=(1,0)$,
\begin{subequations}
\label{defect_point}
\begin{align}
u_2^m\frac{\beta_1}{\alpha_1}&=\frac{1}{p_1},\\
u_2^m\frac{\beta_B}{\alpha_B}&=1,\qquad B=2,\cdots,k-1.
\end{align}
\end{subequations}
The Coulomb branch parameter of the single block on the node $k-2$ is then that of the last color of the chain divided by $u_2p_1$.
The other single blocks are added to this single block as for the principal embedding.
In our evaluations for $(k,m)=(2,2),(2,3),(3,2)$ (Appendix \ref{app_tests_M5_Zk}) the formula (\ref{A_Zk}) becomes
\begin{align}
\label{Higgs_defect}
&\cI^{m\,\mathrm{M5}}_{\mathbb{Z}_k}\rightarrow
\underbrace{\cI^{m\,\mathrm{M5}}_{[m-1,1]}\bigl(u_1u_2^{1-k},u_2^k;p_3,p_2,p_1;y\bigr)}_{\text{6d $(2,0)$ theory with the defect on $S^1\times S^3_{23}$}}\;
\underbrace{\prod_{X=u_2^k,X_{k1},X_{1k}}\frac{1}{\cI^{\textrm{4d $\mathcal{N}=1$ chiral}_{0}}(X;p_2;p_3)}}_{\text{4d chiral multiplets on $S^1\times S^3_{23}$}}
\nonumber\\
&\qquad\times\underbrace{\prod_{(A,B)\neq(k,k)}\cI^{\textrm{6d $(1,0)$ hyp}}(X_{AB})}_{\text{$k^2-1$ free 6d hypermultiplets}}.
\end{align}
Here $X_{AB}$ are given in the relations (\ref{Higgs_partial_var}).
The fugacity $y$ is
\begin{align}
\label{defect_y}
y&=\frac{\alpha_1}{\alpha_k}\,u_2^{-\frac{km}{2}}p_1^{-1}.
\end{align}
The function $\cI^{m\,\mathrm{M5}}_{[m-1,1]}(u_1,u_2;p_3,p_2,p_1;y)$ is the index (\ref{A_rho}) of the 6d $(2,0)$ theory on $m$ M5-branes with the defect of type $\rho=[m-1,1]$ and with $y=y_1/y_2$.
In this index $p_1$ and $p_3$ are exchanged.
Namely the defect is on $S^1\times S^3_{23}$, the instanton fugacity is $p_1$ and the $\Omega$-deformation parameters are $p_3$ and $p_2$.
The second factor of the relation (\ref{Higgs_defect}) consists of the inverses of the indices of three 4d chiral multiplets with the R-charge $0$ on $S^1\times S^3_{23}$.
Their flavor fugacities $X$ are the letters $u_2\frac{y_i}{y_j}u_2^t$ with $(i,j)\neq(1,1)$ in the perturbative part of the index (\ref{A_rho}) for $\rho=[m-1,1]$ with $u_2$ replaced by $u_2^k$.
Two of them are $X_{k1}=u_2^{\frac{km}{2}}y$ and $X_{1k}=u_2^{\frac{km}{2}}y^{-1}$.
Since $1/\cI^{\textrm{4d $\mathcal{N}=1$ chiral}_{0}}(X;p_2;p_3)=\cI^{\textrm{4d $\mathcal{N}=1$ chiral}_{2}}(X^{-1};p_2;p_3)$, the three factors have the form of the flips of the operators with these letters by the 4d chiral multiplets with the R-charge $2$ and the inverse flavor fugacities on the defect.
At the point (\ref{defect_point}) the weights of the 6d hypermultiplets are $X_{A1}=p_1^{-1}\alpha_1/\alpha_A$, $X_{AB}=\alpha_B/\alpha_A$ for $2\le B\le k-1$ and $X_{Ak}=u_2^{km}p_1\alpha_k/\alpha_A$.
These weights are those of the relation (\ref{Higgs_index}) with $X_{A1}$ and $X_{Ak}$ multiplied by $p_1^{-1}$ and $p_1$, respectively.
The factors of $p_1$ arise since the angular momentum $J_{12}$ mixes with the broken flavor symmetry.
The factors $1/(1-X_{BB})$ with $2\le B\le k-1$ and $1/(1-p_1X_{11})$ of the 6d hypermultiplets give the poles.
The remaining hypermultiplet with $X_{kk}=u_2^{km}p_1$ is contained in the first factor.

Thus the vacuum expectation value which vanishes at $z_1=0$ Higgses the 6d $(1,0)$ theory on $m$ M5-branes probing $\mathbb{C}^2/\mathbb{Z}_k$ to two decoupled theories.
The first is the 6d $(2,0)$ theory on $m$ M5-branes with the codimension two defect of type $[m-1,1]$ on $S^1\times S^3_{23}$.
The second is the theory of $k^2-1$ free 6d hypermultiplets.
The index is also divided by the indices of the three 4d chiral multiplets on the defect in the relation (\ref{Higgs_defect}).
The Nahm pole of this defect is that of the simple puncture \cite{Chacaltana:2012zy}.
The fugacity $y$ of the commutant of $[m-1,1]$ is the fugacity $\alpha_1/\alpha_k$ of the Cartan subgroup of the diagonal subgroup of $SU(k)_a\times SU(k)_b$ up to the factor $u_2^{-\frac{km}{2}}p_1^{-1}$ in the definition (\ref{defect_y}).
The formula (\ref{Higgs_defect}) also tests the index (\ref{A_rho}) for general values of the fugacity $y$.
We interpret this defect as follows.
At the pole (\ref{defect_point}) the vacuum expectation value of the component with $B=1$ is proportional to $z_1$.
Hence one of the $k-1$ centers is separated from the M5-branes by a distance which vanishes at $z_1=0$.
This center meets the M5-branes along the locus $z_1=0$ of codimension two.
The defect lies on this locus.

By the symmetry of the formula (\ref{A_Zk}) under $p_1\leftrightarrow p_2$ the pole with $(r,s)=(0,1)$ gives the defect on $S^1\times S^3_{13}$.
By the symmetry under the permutations of $p_i$ (section \ref{sec_A_prop}) the index also has the pole at $u_2^m\beta_1/\alpha_1=p_3^{-1}$.
This pole gives the defect on $S^1\times S^3_{12}$, i.e.~the index (\ref{A_rho}) for $\rho=[m-1,1]$ without the exchange of $p_1$ and $p_3$.
By the Weyl group of $SU(k)_a\times SU(k)_b$ the same holds at the pole at which another weight $u_2^m\beta_B/\alpha_B$ is $p_1^{-1}$.

\subsubsection{\texorpdfstring{Codimension two defects of the 6d $(1,0)$ theory}{Codimension two defects of the 6d (1,0) theory}}
\label{sec_A_defect10}
We propose a formula for the index of the 6d $(1,0)$ theory with a codimension two defect.
As for the 6d $(2,0)$ theory in section \ref{sec_A_red}, we describe the defect by another embedding of the circular quiver.
We consider the embedding
\begin{align}
\label{hook_split}
\rho&=[(m-1)k,1^k].
\end{align}
This embedding of the circular quiver for $\mathbb{Z}_k$ is obtained from the embedding (\ref{hook}) by detaching the last color of the chain.
Its large block is the chain of the colors $a=1,\cdots,m-1$ of all the nodes.
This chain visits each node $m-1$ times.
The $k$ single blocks are the colors $a=m$ of the nodes $I=0,\cdots,k-1$.
We specialize the Coulomb branch parameters with a fugacity $y$ as
\begin{subequations}
\label{w_split}
\begin{align}
w^{(I)}_a&=y\Bigl(\frac{\beta_k}{\alpha_k}\Bigr)^{\frac12}u_2^{\frac{m}{2}+I-ak},&a&=1,\cdots,m-1,\\
w^{(I)}_m&=u_2^{-(m-1)I}\prod_{A=k-I}^{k-1}\frac{\alpha_A}{\beta_A},
\end{align}
\end{subequations}
with $I=0,\cdots,k-1$.
These parameters satisfy the relation (\ref{det_ratio}) for any $y$, since each node carries the same number of colors of the chain.
Hence $y$ is the fugacity of the commutant of the embedding (\ref{hook_split}) which the flavor fugacities do not fix.
The parameters $w^{(I)}_m$ of the single blocks are those of the specialization (\ref{w_Zk}).
There $w^{(k-1)}_m$ is the parameter of the last color of the chain of the embedding (\ref{hook}).
For $y=(u_2^m\beta_k/\alpha_k)^{\frac12}$ the parameters of the chain are also those of the specialization (\ref{w_Zk}).
When the weights $u_2^m\beta_A/\alpha_A$ with $A=1,\cdots,k-1$ are $1$, the $k$ single blocks of the embedding (\ref{hook_split}) are combined into a block of dimension $k$.
The embedding is then $[(m-1)k,k]$.
Its blocks visit each node $m-1$ times and once, in accordance with the defect of type $[m-1,1]$ of the 6d $(2,0)$ theory in the relation (\ref{Higgs_defect}).

We define the weights $c=u_2^{m-k(m-1)}\beta_k/\alpha_k$ and $\zeta_{\pm}=(u_2^m\beta_k/\alpha_k)^{\frac12}y^{\pm1}$.
For $m\ge2$ we propose that the index of the 6d $(1,0)$ theory on $m$ M5-branes probing $\mathbb{C}^2/\mathbb{Z}_k$ with the codimension two defect of the embedding (\ref{hook_split}) on $S^1\times S^3_{12}$ is
\begin{align}
\label{A_Zk_defect}
&\cI^{m\,\mathrm{M5}}_{\mathbb{Z}_k,[(m-1)k,1^k]}=
\underbrace{\prod_{A<B\le k-1}\cI^{\textrm{4d $\mathcal{N}=1$ chiral}_{0}}\Bigl(u_2^m\frac{\beta_B}{\alpha_A};p_1;p_2\Bigr)}_{\text{4d boundary chiral multiplets}}\;
\underbrace{Z^{\mathbb{Z}_k}_m}_{\text{instantons}}\;\frac{1}{Z_{\mathrm{extra}}(p_3;\,p_1,p_2;\,\alpha,\beta)}
\nonumber\\
&\times\underbrace{\frac{(p_1p_2;p_1,p_2)_{\infty}\prod_{n=0}^{m-2}(p_1p_2u_2^{kn};p_1,p_2)_{\infty}\prod_{s=\pm}(p_1p_2\zeta_s/c;p_1,p_2)_{\infty}}{(c;p_1,p_2)_{\infty}\prod_{s=\pm}(\zeta_s;p_1,p_2)_{\infty}\prod_{n=1}^{m-1}(u_2^{kn};p_1,p_2)_{\infty}\prod_{A=1}^{k-1}(u_2^m\beta_A/\alpha_A;p_1,p_2)_{\infty}}}_{\text{perturbative part}},
\end{align}
where the arguments of $Z^{\mathbb{Z}_k}_m$ are those in the formula (\ref{A_Zk}) with the Coulomb branch parameters (\ref{w_split}).
For $k\ge2$ and $m\ge2$ the letter $c$ has a non-positive degree.
Hence the formula (\ref{A_Zk_defect}) is not a series in the degrees of section \ref{sec_M5_dual}.
We regard it as a function of the fugacities and evaluate it numerically in the region in which the instanton sum converges (Appendix \ref{app_tests_M5_Zk}).
Here $Z^{\mathbb{Z}_k}_m$ is the sum over all the instantons.
We do not use the expression (\ref{A_Zk_ratio}) for the parameters (\ref{w_split}).
As for the formula (\ref{A_Zk}), the perturbative part follows from that of the index (\ref{A_rho}) for the embedding (\ref{hook_split}).
We keep the factors which are invariant under $\mathbb{Z}_k$ and take the Coulomb branch parameters (\ref{w_split}).
We then remove the factors of the 5d vector multiplets of the $k-1$ relative $U(1)$ factors of $U(m)^k$.
Accordingly the perturbative part and the factor $Z^{\mathbb{Z}_k}_m$ follow from the Dirichlet half-index by the Higgsing at the boundary as in the relation (\ref{Dir_Nahm_Zk}).
Here we remove the $km^2-m-k-1$ Goldstone modes of the embedding (\ref{hook_split}).
The letter $u_2^m\beta_k/\alpha_k$ of the perturbative part of the formula (\ref{A_Zk}) is replaced by the letters $c$, $\zeta_+$ and $\zeta_-$ with $\zeta_+\zeta_-=u_2^m\beta_k/\alpha_k$.
The 4d boundary chiral multiplets with $B=k$ are absent.
For $k=1$ the formula (\ref{A_Zk_defect}) is the index (\ref{A_rho}) of the 6d $(2,0)$ theory with the defect of type $\rho=[m-1,1]$ and with $y=y_1/y_2$.

The defect of the embedding $[(m-1)(k-1),1^{k-1}]$ for $\mathbb{Z}_{k-1}$ arises when only the weight $u_2^m\beta_1/\alpha_1$ is at the pole (\ref{defect_pole}) with $(r,s)=(1,0)$, i.e.~$u_2^m\beta_1/\alpha_1=p_1^{-1}$, with the other fugacities generic.
In our evaluations for $(k,m)=(3,2),(3,3),(4,2),(5,2)$ the formula (\ref{A_Zk}) becomes numerically (Appendix \ref{app_tests_M5_Zk})
\begin{align}
\label{Higgs_defect10}
\cI^{m\,\mathrm{M5}}_{\mathbb{Z}_k}&\rightarrow
\underbrace{\cI^{m\,\mathrm{M5}}_{\mathbb{Z}_{k-1},[(m-1)(k-1),1^{k-1}]}\bigl(u_1u_2^{-\frac{1}{k-1}},u_2^{\frac{k}{k-1}};p_3,p_2,p_1;\alpha',\beta';y\bigr)}_{\text{6d $(1,0)$ theory for $\mathbb{C}^2/\mathbb{Z}_{k-1}$ with the defect on $S^1\times S^3_{23}$}}
\nonumber\\
&\qquad\times\underbrace{\prod_{X=c',X_{k1},X_{1k}}\frac{1}{\cI^{\textrm{4d $\mathcal{N}=1$ chiral}_{0}}(X;p_2;p_3)}}_{\text{4d chiral multiplets on $S^1\times S^3_{23}$}}\;
\underbrace{\prod_{A=1\,\text{or}\,B=1}\cI^{\textrm{6d $(1,0)$ hyp}}(X_{AB})}_{\text{$2k-1$ free 6d hypermultiplets}}.
\end{align}
Here $X_{AB}$ and $\alpha'$ are given in the relations (\ref{Higgs_partial_var}).
With the Kronecker delta $\delta_{A,k}$ the other variables are
\begin{subequations}
\label{defect10_var}
\begin{align}
\beta'_{A-1}&=(p_1\beta_1)^{\frac{1}{k-1}}p_1^{-\delta_{A,k}}\beta_A,\qquad A=2,\cdots,k,\\
y&=X_{k1}\Bigl(\frac{p_1}{X_{kk}}\Bigr)^{\frac12},\\
c'&=u_2^{-k(m-1)}p_1^{-1}X_{kk}.
\end{align}
\end{subequations}
The index (\ref{A_Zk_defect}) for $\mathbb{Z}_{k-1}$ is evaluated with $p_1$ and $p_3$ exchanged, as in the relation (\ref{Higgs_defect}).
With the fugacities (\ref{defect10_var}) the weights $u_2^{\frac{km}{k-1}}\beta'_{B-1}/\alpha'_{A-1}$ of the M2-branes of the theory for $\mathbb{Z}_{k-1}$ are $X_{AB}$ for $2\le B\le k-1$ and $p_1^{-1}X_{Ak}$ for $B=k$.
These weights are those of the relation (\ref{Higgs_partial}) with $X_{Ak}$ multiplied by $p_1^{-1}$.
As above this factor arises since the angular momentum $J_{12}$ mixes with the broken flavor symmetry.
The letters $c$, $\zeta_+$ and $\zeta_-$ of the perturbative part of the formula (\ref{A_Zk_defect}) for $\mathbb{Z}_{k-1}$ are $c'$, $X_{k1}$ and $X_{1k}$.
These are the flavor fugacities of the 4d chiral multiplets on $S^1\times S^3_{23}$.
The factor $1/(1-p_1X_{11})$ of $\cI^{\textrm{6d $(1,0)$ hyp}}(X_{11})$ gives the pole.
For $k=2$ the formula (\ref{Higgs_defect10}) is the formula (\ref{Higgs_defect}).

Thus the vacuum expectation value which vanishes at $z_1=0$ Higgses the theory for $\mathbb{C}^2/\mathbb{Z}_k$ to that for $\mathbb{C}^2/\mathbb{Z}_{k-1}$ with the codimension two defect of the embedding $[(m-1)(k-1),1^{k-1}]$ on $S^1\times S^3_{23}$ and to $2k-1$ free 6d hypermultiplets.
The fugacity $y$ of the defect is that of the $U(1)$ factor of the unbroken flavor symmetry $SU(k-1)_a\times SU(k-1)_b\times U(1)$ up to factors of $p_1$, $u_2$ and the fugacities of $SU(k-1)_a\times SU(k-1)_b$.
Consider the poles of the other letters $u_2^m\beta_B/\alpha_B$ and those with $p_1$ replaced by $p_2$ or $p_3$.
By the symmetries of the formula (\ref{A_Zk}) these poles give the same defect on the corresponding three-spheres, as for the relation (\ref{Higgs_defect}).
On $\mathbb{R}^4\times T^2$ position-dependent vacuum expectation values were used in \cite{Chen:2020jla} to obtain the partition functions of the 6d $(1,0)$ theories on M5-branes probing $\mathbb{C}^2/\mathbb{Z}_k$ with codimension two defects.

\section{5d Coulomb branch integral}
\label{sec_B}
In this section we extend the \textit{5d Coulomb branch integral} \cite{Okazaki:2026gwj} of the 6d $(2,0)$ theory to the 6d $(1,0)$ theories.
We consider the M5-branes probing $\mathbb{C}^2/\Gamma$, those on the M9-brane and those at the fixed points of the other orbifolds of $\mathbb{C}^2\times\mathbb{R}$ with a reflection of $\mathbb{R}$.
We first recall the formula for the 6d $(2,0)$ theory (section \ref{sec_B_red}).
We then propose the formulas for $\mathbb{C}^2/\Gamma$ (section \ref{sec_B_ALE}).
We next propose the formulas for the M9-brane and for its intersections with $\mathbb{C}^2/\mathbb{Z}_k$ for even $k$ (section \ref{sec_B_M9brane}) and extend them to all the orbifolds with a reflection (section \ref{sec_B_refl}).
Finally we study the large $m$ limit of these formulas in a general form and compare the indices at finite $m$ with those of the supergravity (section \ref{sec_B_largem}).

\subsection{\texorpdfstring{6d $(2,0)$ theory}{6d (2,0) theory}}
\label{sec_B_red}
The 5d Coulomb branch integral of \cite{Okazaki:2026gwj} for the 6d $(2,0)$ theory comes from the reduction along the circle generated by $J_{34}-J_{56}$.
This reduction gives the D4-branes on $S^1\times S^4$ crossing a D6-brane along $S^1\times\{|z_1|=1\}$.
The circle rotates $z_2$ and $z_3$ in the opposite directions.
The quotient of their planes by the circle is $\mathbb{R}^3$ with the coordinates
\begin{subequations}
\label{coord_B}
\begin{align}
x'&=|z_2|^2-|z_3|^2,\\
\zeta'&=z_2z_3.
\end{align}
\end{subequations}
As in section \ref{sec_A_red}, this circle shrinks on its fixed locus $z_2=z_3=0$ of codimension four.
This locus gives the D6-brane at $x'=\zeta'=0$ along the plane of $z_1$, $\mathbb{C}^2$ and $\mathbb{R}$ (Table \ref{tab_IIA_B}).
The M5-branes give the D4-branes along the plane of $z_1$ and this $\mathbb{R}^3$.
These D4-branes cross the D6-brane along the plane of $z_1$ (Figure \ref{fig_D6_B}(b)).
The quotient of the five-sphere is $S^4=\{|z_1|^2+(x'^2+4|\zeta'|^2)^{\frac12}=1\}$.
This four-sphere meets the D6-brane on the fixed circle $|z_1|=1$ of the reduction.
Its north pole $x'=1$ and south pole $x'=-1$ at $z_1=\zeta'=0$ are the fixed points of the rotations of $z_1$ and $\zeta'$ (Figure \ref{fig_D6_B}(a)).
The D4-D6 strings have eight directions with the Neumann boundary condition at one end and the Dirichlet boundary condition at the other.
Hence they give 2d chiral fermions on the intersection, as for the I-branes \cite{Green:1996dd,Itzhaki:2005tu,Dijkgraaf:2007sw}.
These are $m$ complex fermions in the fundamental representation of $U(m)$.

The 2d chiral fermions cancel the gauge anomaly which the D6-brane induces on the fixed circle \cite{Lambert:2018mfb,Gustavsson:2022jpo,Okazaki:2026gwj}.
The D6-brane is a magnetic source of the RR one-form.
The flux of its field strength through the two-sphere which links the fixed circle in $S^4$ is one.
The 5d gauge theory on the D4-branes contains the Chern-Simons coupling of the RR one-form to the instanton density \cite{Green:1996dd}.
Its coefficient is the charge of an instanton of the instanton number one under this one-form, i.e.~the momentum $P$ of this instanton along the circle.
In the flux of the D6-brane the gauge variation of this coupling is localized on the fixed circle.
It is the gauge anomaly of a current algebra at the level $-P$.
We normalize the level such that the level one is that of $m$ complex 2d chiral fermions in the fundamental representation of $U(m)$, of $2m$ complex 2d chiral fermions in the fundamental representation of $USp(2m)$ and of $2m$ real 2d chiral fermions in the vector representation of $SO(2m)$.
An instanton of $U(m)$ has $P=1$.
Hence the $m$ complex 2d chiral fermions cancel this anomaly.
The gauge anomaly on the fixed circle must vanish also for the other gauge groups below.
Together with the open strings this condition determines the 2d matter on the fixed circle for all the singularities.
\begin{table}[htbp]
\centering
\begin{tabular}{l|cc|ccc|cccc|c}
 & \multicolumn{2}{c|}{$z_1$} & $x'$ & \multicolumn{2}{c|}{$\zeta'$} & \multicolumn{4}{c|}{$\mathbb{C}^2$} & $y$ \\ \hline
D4-branes & $\scriptstyle\bigcirc$ & $\scriptstyle\bigcirc$ & $\scriptstyle\bigcirc$ & $\scriptstyle\bigcirc$ & $\scriptstyle\bigcirc$ & $\times$ & $\times$ & $\times$ & $\times$ & $\times$ \\
D6-brane & $\scriptstyle\bigcirc$ & $\scriptstyle\bigcirc$ & $\times$ & $\times$ & $\times$ & $\scriptstyle\bigcirc$ & $\scriptstyle\bigcirc$ & $\scriptstyle\bigcirc$ & $\scriptstyle\bigcirc$ & $\scriptstyle\bigcirc$ \\
O8-plane and D8-branes & $\scriptstyle\bigcirc$ & $\scriptstyle\bigcirc$ & $\scriptstyle\bigcirc$ & $\scriptstyle\bigcirc$ & $\scriptstyle\bigcirc$ & $\scriptstyle\bigcirc$ & $\scriptstyle\bigcirc$ & $\scriptstyle\bigcirc$ & $\scriptstyle\bigcirc$ & $\times$ \\
orientifold plane of $(\mathbb{C}^2\times\mathbb{R})/\widetilde{\Gamma}$ & $\scriptstyle\bigcirc$ & $\scriptstyle\bigcirc$ & $\scriptstyle\bigcirc$ & $\scriptstyle\bigcirc$ & $\scriptstyle\bigcirc$ & $\times$ & $\times$ & $\times$ & $\times$ & $\times$ \\ \hline
singular locus (origin of $\mathbb{C}^2/\Gamma$) & $\scriptstyle\bigcirc$ & $\scriptstyle\bigcirc$ & $\scriptstyle\bigcirc$ & $\scriptstyle\bigcirc$ & $\scriptstyle\bigcirc$ & $\times$ & $\times$ & $\times$ & $\times$ & $\scriptstyle\bigcirc$ \\
\end{tabular}
\caption{The directions of the D4-branes, the D6-brane, the orientifold planes, the D8-branes and the singular locus of $\mathbb{C}^2/\Gamma$ in type IIA string theory for the reduction along the circle generated by $J_{34}-J_{56}$, where $x'$ and $\zeta'$ are the coordinates (\ref{coord_B}).
The symbols $\scriptstyle\bigcirc$ and $\times$ denote the directions along and transverse to them.}
\label{tab_IIA_B}
\end{table}
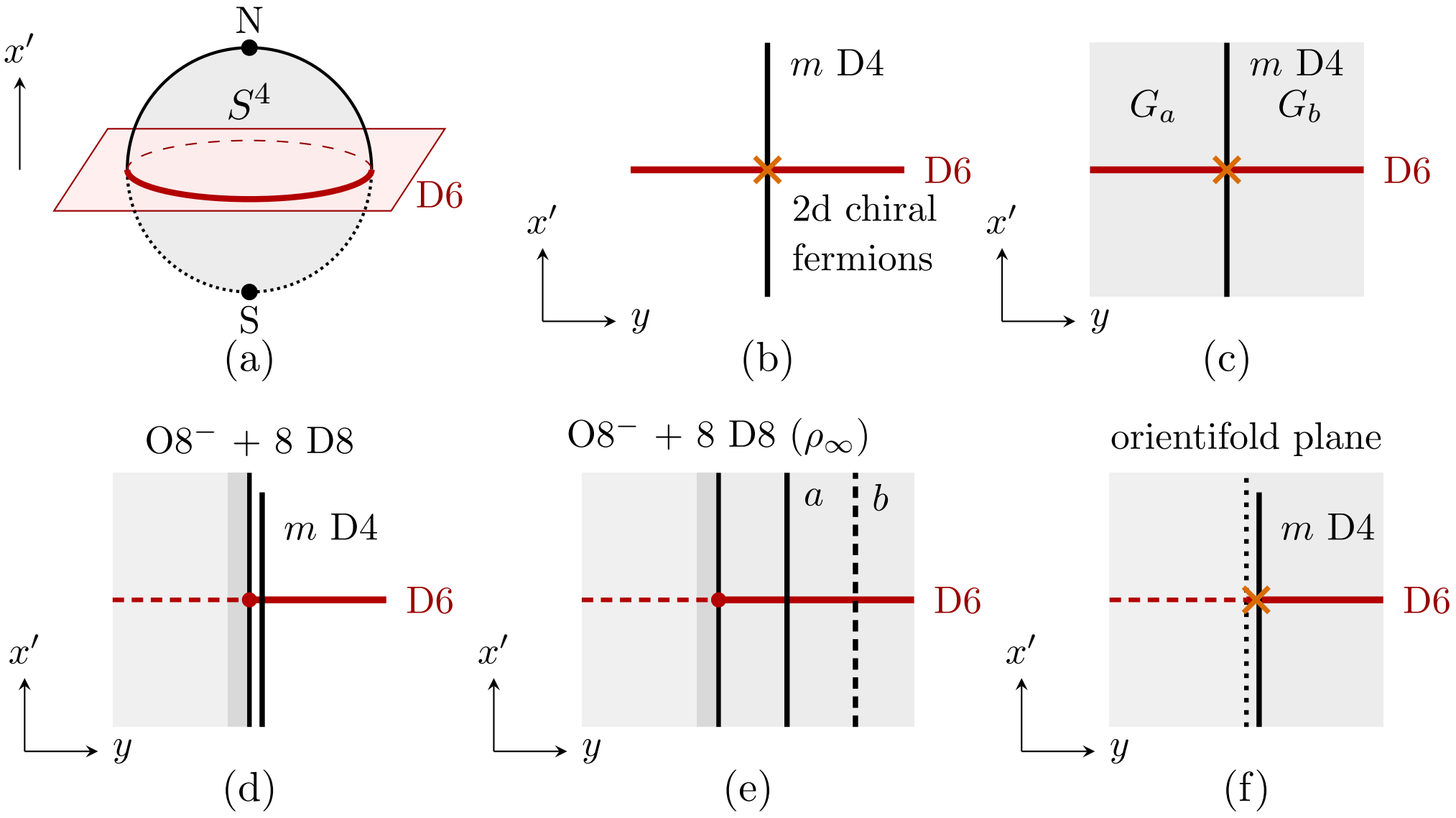
\begin{figure}[htbp]
\centering
\begin{tikzpicture}[scale=0.9,>=stealth]
\begin{scope}
\fill[gray!15] (0,0) circle (1.25);
\fill[red!7,opacity=0.85] (-2.0,-0.42) -- (1.45,-0.42) -- (2.0,0.42) -- (-1.45,0.42) -- cycle;
\draw[red!60!black] (-2.0,-0.42) -- (1.45,-0.42) -- (2.0,0.42) -- (-1.45,0.42) -- cycle;
\node[red!60!black,anchor=west] at (1.55,-0.25) {\small D6};
\draw[thick] (1.25,0) arc[start angle=0,end angle=180,radius=1.25];
\draw[thick,densely dotted] (-1.25,0) arc[start angle=180,end angle=360,radius=1.25];
\draw[dashed,red!60!black] (1.25,0) arc[x radius=1.25,y radius=0.3,start angle=0,end angle=180];
\draw[line width=1.6pt,red!70!black] (-1.25,0) arc[x radius=1.25,y radius=0.3,start angle=180,end angle=360];
\fill (0,1.25) circle (2.4pt) node[above] {\small N};
\fill (0,-1.25) circle (2.4pt) node[below] {\small S};
\node at (0,0.7) {$S^4$};
\draw[->] (-2.35,0) -- (-2.35,0.95) node[above] {\small $x'$};
\node at (0,-1.95) {(a)};
\end{scope}
\begin{scope}[xshift=5.3cm]
\draw[->] (-2.3,-1.55) -- (-1.55,-1.55) node[right] {\small $y$};
\draw[->] (-2.3,-1.55) -- (-2.3,-0.8) node[above] {\small $x'$};
\draw[line width=1.8pt,red!70!black] (-1.4,0) -- (1.4,0);
\node[red!60!black,anchor=west] at (1.45,0) {\small D6};
\draw[line width=1.4pt] (0,-1.3) -- (0,1.3);
\node[anchor=west] at (0.08,1.1) {\small $m$ D4};
\draw[line width=1.3pt,orange!85!black] (-0.13,-0.13) -- (0.13,0.13) (-0.13,0.13) -- (0.13,-0.13);
\node[anchor=north west,align=left] at (0.1,-0.1) {\small 2d chiral\\[-2pt]\small fermions};
\node at (0,-1.95) {(b)};
\end{scope}
\begin{scope}[xshift=10.0cm]
\draw[->] (-2.3,-1.55) -- (-1.55,-1.55) node[right] {\small $y$};
\draw[->] (-2.3,-1.55) -- (-2.3,-0.8) node[above] {\small $x'$};
\fill[gray!15] (-1.4,-1.3) rectangle (1.4,1.3);
\draw[line width=1.8pt,red!70!black] (-1.4,0) -- (1.4,0);
\node[red!60!black,anchor=west] at (1.45,0) {\small D6};
\draw[line width=1.4pt] (0,-1.3) -- (0,1.3);
\node[anchor=west] at (0.08,1.1) {\small $m$ D4};
\node at (-0.75,0.65) {\small $G_a$};
\node at (0.75,0.65) {\small $G_b$};
\draw[line width=1.3pt,orange!85!black] (-0.13,-0.13) -- (0.13,0.13) (-0.13,0.13) -- (0.13,-0.13);
\node at (0,-1.95) {(c)};
\end{scope}
\begin{scope}[xshift=0cm,yshift=-4.4cm]
\draw[->] (-2.3,-1.55) -- (-1.55,-1.55) node[right] {\small $y$};
\draw[->] (-2.3,-1.55) -- (-2.3,-0.8) node[above] {\small $x'$};
\fill[gray!12] (-1.4,-1.3) rectangle (0,1.3);
\fill[gray!30] (-0.22,-1.3) rectangle (0,1.3);
\draw[very thick] (0,-1.3) -- (0,1.3);
\node[anchor=south] at (0,1.32) {\small O8$^-$ + 8 D8};
\draw[line width=1.8pt,red!70!black] (0,0) -- (1.4,0);
\draw[line width=1.2pt,red!70!black,densely dashed] (-1.4,0) -- (0,0);
\fill[red!70!black] (0,0) circle (2.2pt);
\node[red!60!black,anchor=west] at (1.45,0) {\small D6};
\draw[line width=1.4pt] (0.13,-1.3) -- (0.13,1.1);
\node[anchor=west] at (0.2,0.75) {\small $m$ D4};
\node at (0,-1.95) {(d)};
\end{scope}
\begin{scope}[xshift=4.8cm,yshift=-4.4cm]
\draw[->] (-2.3,-1.55) -- (-1.55,-1.55) node[right] {\small $y$};
\draw[->] (-2.3,-1.55) -- (-2.3,-0.8) node[above] {\small $x'$};
\fill[gray!12] (-1.4,-1.3) rectangle (0,1.3);
\fill[gray!30] (-0.22,-1.3) rectangle (0,1.3);
\fill[gray!15] (0,-1.3) rectangle (2.0,1.3);
\draw[very thick] (0,-1.3) -- (0,1.3);
\node[anchor=south] at (0,1.32) {\small O8$^-$ + 8 D8 ($\rho_{\infty}$)};
\draw[line width=1.8pt,red!70!black] (0,0) -- (2.0,0);
\draw[line width=1.2pt,red!70!black,densely dashed] (-1.4,0) -- (0,0);
\fill[red!70!black] (0,0) circle (2.2pt);
\node[red!60!black,anchor=west] at (2.05,0) {\small D6};
\draw[line width=1.4pt] (0.7,-1.3) -- (0.7,1.3);
\draw[line width=1.4pt,densely dashed] (1.4,-1.3) -- (1.4,1.3);
\node[anchor=west] at (0.72,1.05) {\small $a$};
\node[anchor=west] at (1.42,1.05) {\small $b$};
\node at (0.3,-1.95) {(e)};
\end{scope}
\begin{scope}[xshift=10.2cm,yshift=-4.4cm]
\draw[->] (-2.3,-1.55) -- (-1.55,-1.55) node[right] {\small $y$};
\draw[->] (-2.3,-1.55) -- (-2.3,-0.8) node[above] {\small $x'$};
\fill[gray!12] (-1.4,-1.3) rectangle (0,1.3);
\fill[gray!15] (0,-1.3) rectangle (1.4,1.3);
\draw[very thick,dotted] (0,-1.3) -- (0,1.3);
\node[anchor=south] at (0,1.32) {\small orientifold plane};
\draw[line width=1.8pt,red!70!black] (0,0) -- (1.4,0);
\draw[line width=1.2pt,red!70!black,densely dashed] (-1.4,0) -- (0,0);
\node[red!60!black,anchor=west] at (1.45,0) {\small D6};
\draw[line width=1.4pt] (0.13,-1.3) -- (0.13,1.1);
\node[anchor=west] at (0.2,0.75) {\small $m$ D4};
\draw[line width=1.3pt,orange!85!black] (-0.03,-0.13) -- (0.23,0.13) (-0.03,0.13) -- (0.23,-0.13);
\node at (0,-1.95) {(f)};
\end{scope}
\end{tikzpicture}
\caption{The D4-branes crossing the D6-brane in the reduction along the circle generated by $J_{34}-J_{56}$ for the 5d Coulomb branch integral.
(a) The quotient $S^4$ of $S^5$ drawn at $\zeta'=0$.
It meets the D6-brane on the circle $|z_1|=1$.
Its poles N and S at $x'=1$ and $x'=-1$ carry the instantons.
(b) The D4-branes of the 6d $(2,0)$ theory with the 2d chiral fermions (cross) on the intersection.
(c) The D4-branes probing $\mathbb{C}^2/\Gamma$, where the D6-brane fills $\mathbb{C}^2/\Gamma$ and the singular locus (gray) extends across it.
The 2d chiral fermions couple to the node $k-1$ for $\mathbb{Z}_k$ and to the node $0$ for $\widehat{D}_{k-2}$ and $\widehat{E}_k$.
(d) The D4-branes on the O8-plane, where the flux of the eighth flavor appears in place of the 2d chiral fermions and the dashed line is the image of the D6-brane.
The D4-branes lie on the O8-plane and are drawn slightly displaced.
(e) The fractional D4-branes of the two types $a$ and $b$ on the intersection of the O8-plane and $\mathbb{C}^2/\mathbb{Z}_2$, which are also drawn slightly displaced.
(f) The D4-branes on the orientifold plane (dotted) at the fixed point of $(\mathbb{C}^2\times\mathbb{R})/\widetilde{\Gamma}$, where the D6-brane crosses the D4-branes and gives $2m$ real 2d chiral fermions (cross).}
\label{fig_D6_B}
\end{figure}

The index of the 6d $(2,0)$ theory on $m$ M5-branes is proposed in \cite{Okazaki:2026gwj} to be the integral over the holonomies $w_a$ of the 5d $\mathcal{N}=1^*$ $U(m)$ gauge theory on $S^1\times S^4$ \cite{Kim:2012gu} with the parameters
\begin{subequations}
\label{par_B}
\begin{align}
q_1&=p_1,\\
q_2&=p_2p_3,\\
\kappa&=u_1^{-1}.
\end{align}
\end{subequations}
The integrand contains the contribution $\prod_a\theta(w_a)$ of the 2d chiral fermions from the D4-D6 strings with
\begin{align}
\label{theta_fermion}
\theta(w)&=(p_1^{\frac12}w;p_1)_{\infty}(p_1^{\frac12}w^{-1};p_1)_{\infty}.
\end{align}
We denote by $Z_m(\fq;w)$ the Nekrasov partition function (\ref{Nek}) with the parameters (\ref{par_B}).
The integrand also contains the contribution $Z_m(p_2;w)$ of the instantons at the north pole $x'=1$ and the contribution $Z_m(p_3;w)$ of the anti-instantons at the south pole $x'=-1$.
This formula is motivated by the half-index of the domain wall of the D3-branes which cross a D5-brane \cite{Gaiotto:2019jvo}.
This half-index is an integral over the gauge holonomies.
Its integrand is that of the Schur index of the 4d $\mathcal{N}=4$ $U(N)$ super Yang-Mills theory times the index of the 3d fundamental hypermultiplet from the D3-D5 strings.
For the D4-branes which cross the D6-brane the 4d theory is replaced by the 5d theory on $S^1\times S^4$ with the instantons at the two poles.
The 3d hypermultiplet is replaced by the 2d chiral fermions.

\subsection{\texorpdfstring{$\mathbb{C}^2/\Gamma$}{C2/Gamma}}
\label{sec_B_ALE}
For the M5-branes probing $\mathbb{C}^2/\Gamma$ we first describe the reduction (section \ref{sec_B_red_G}).
We then propose the formulas for the circular quiver and for the affine $D_k$ and $E_k$ quivers (sections \ref{sec_B_Zk}, \ref{sec_B_D} and \ref{sec_B_E}).
Finally we compare the formulas with the Hilbert series of the Higgs branches (section \ref{sec_B_Higgs}).

\subsubsection{\texorpdfstring{Type IIA reduction for $\mathbb{C}^2/\Gamma$}{Type IIA reduction for C2/Gamma}}
\label{sec_B_red_G}
The circle generated by $J_{34}-J_{56}$ rotates only the planes of $\mathbb{C}^3$ along the M5-branes and no plane of $\mathbb{C}^2$.
Hence it commutes with $SU(2)_L$ and with any $\Gamma\subset SU(2)_L$, Abelian or not.
Its fixed locus in $\mathbb{C}^3\times\mathbb{C}^2/\Gamma\times\mathbb{R}$ is the plane of $z_1$ times $\mathbb{C}^2/\Gamma\times\mathbb{R}$.
Hence the D6-brane fills $\mathbb{C}^2/\Gamma$ and is invariant under $\Gamma$ (Figure \ref{fig_D6_B}(c)).
As a result the reduction of the 6d $(1,0)$ theory on $m$ M5-branes probing $\mathbb{C}^2/\Gamma$ to type IIA string theory gives $m$ D4-branes probing $\mathbb{C}^2/\Gamma$ which cross this D6-brane.
These D4-branes carry the 5d quiver gauge theories of section \ref{sec_neck} on $S^1\times S^4$.
For the circular quiver and for the affine $D_k$ and $E_k$ quivers we take the $\Gamma$ projection of the formula of \cite{Okazaki:2026gwj} for the 6d $(2,0)$ theory.
In contrast the D6-brane of the circle $J_{56}+R_{12}$ for the Higgsed Nekrasov partition function lies at the origin of a plane of $\mathbb{C}^2$.
The non-Abelian groups move this plane (section \ref{sec_A_red_Zk} and Figure \ref{fig_D6_A}(e)).

The D6-brane which fills $\mathbb{C}^2/\Gamma$ carries a one-dimensional representation of $\Gamma$.
The massless states of the D4-D6 strings are neutral under the rotations of $\mathbb{C}^2$.
Hence the $\Gamma$ projection keeps the 2d chiral fermions in the fundamental representation of a single node with the mark $d_I=1$.
The cancellation of the gauge anomaly determines this node.
The fractional instantons of a single node carry the momentum $P=1$ along the circle, and those of the other nodes have $P=0$.
Accordingly only the instanton fugacity of this node contains the fugacity of the momentum, as in the relations (\ref{q_Zk}) and (\ref{q_Zk_last}).
Hence the D6-brane induces the gauge anomaly only for the former node, and the 2d chiral fermions couple to it.

\subsubsection{Circular quiver}
\label{sec_B_Zk}
For $\mathbb{C}^2/\mathbb{Z}_k$ the reduction gives the 5d circular quiver gauge theory of section \ref{sec_neck_A}.
We write the holonomies of $U(m)^k$ as $\xi z^{(I)}_i$ with $I=0,\cdots,k-1$ and $i=1,\cdots,m$.
Here $\xi$ is the holonomy of the overall $U(1)$.
We propose that the index of $m$ M5-branes probing $\mathbb{C}^2/\mathbb{Z}_k$ is
\begin{align}
\label{B_Zk}
&\cI^{m\,\mathrm{M5}}_{\mathbb{Z}_k}
=\frac{1}{(m!)^k}\oint\frac{d\xi}{2\pi i\xi}\oint\prod_{I=0}^{k-1}\prod_{i=1}^{m-1}\frac{dz^{(I)}_i}{2\pi iz^{(I)}_i}\;
\underbrace{\bigl[(p_1;p_1,p_2p_3)_{\infty}(p_2p_3;p_1,p_2p_3)_{\infty}\bigr]^{km-k+1}}_{\text{5d vector multiplets, Cartan}}
\nonumber\\
&\times\underbrace{\prod_I\prod_{i\neq j}\Bigl(\frac{z^{(I)}_i}{z^{(I)}_j};p_1,p_2p_3\Bigr)_{\infty}\Bigl(p_1p_2p_3\frac{z^{(I)}_i}{z^{(I)}_j};p_1,p_2p_3\Bigr)_{\infty}}_{\text{5d vector multiplets, roots}}
\underbrace{\prod_I\!\prod_{i,j}\prod_{s=\pm1}\!\frac{1}{(u(vz^{(I)}_i/z^{(I+1)}_j)^s;p_1,p_2p_3)_{\infty}}}_{\text{5d bifundamental hypermultiplets}}
\nonumber\\
&\times\underbrace{\prod_{i=1}^m\theta(\xi z^{(k-1)}_i)}_{\text{2d chiral fermions}}\;
\underbrace{\frac{Z^{\mathbb{Z}_k}_m(\fq^{\mathrm{N}};z)}{Z_{\mathrm{extra}}(p_2;\,p_1,p_2p_3;\,\alpha,\beta)}
\frac{Z^{\mathbb{Z}_k}_m(\fq^{\mathrm{S}};z)}{Z_{\mathrm{extra}}(p_3;\,p_1,p_2p_3;\,\beta^{-1},\alpha^{-1})}}_{\text{instantons at the two poles}},
\end{align}
where $\theta$ is the function (\ref{theta_fermion}), $u=(p_1p_2p_3)^{\frac12}$ and $v=(u_2/u_1)^{\frac12}$.
The two scalars of the 5d bifundamental hypermultiplets have the weights $uv=u_2$ and $uv^{-1}=u_1$.
The contours are the unit circles.
The holonomies $z^{(I)}_m$ are fixed by
\begin{align}
\label{hol_B}
\prod_{i=1}^mz^{(I)}_i&=\prod_{A=1}^{k-1-I}\frac{\beta_A}{\alpha_A},\qquad I=0,\cdots,k-1.
\end{align}
The instanton fugacities at the north and south poles are
\begin{align}
\label{q_B}
\fq^{\mathrm{N}}_I&=\frac{\alpha_{k-1-I}}{\beta_{k-I}},
\\
\label{q_B_N}
\fq^{\mathrm{N}}_{k-1}&=p_2\frac{\alpha_k}{\beta_1},
\\
\label{q_B_S}
\fq^{\mathrm{S}}_I&=\frac{\alpha_{k-I}}{\beta_{k-1-I}},
\\
\label{q_B_S1}
\fq^{\mathrm{S}}_{k-1}&=p_3\frac{\alpha_1}{\beta_k},
\end{align}
with $I=0,\cdots,k-2$.
The function $Z^{\mathbb{Z}_k}_m(\fq;z)=Z^{\mathbb{Z}_k}_m(\fq;q_1=p_1,q_2=p_2p_3;\kappa=u_1^{-1};z)$ is the instanton partition function (\ref{Nek_Zk}) with the Coulomb branch parameters $w=z$.
The factors $Z_{\mathrm{extra}}$ are the functions (\ref{Zextra}) with the parameters of each pole.
These functions are the same for all $m$ (section \ref{sec_A_Zk}).
The holonomy $\xi$ of the overall $U(1)$ enters only through the 2d chiral fermions.
Their integral over $\xi$ gives $\frac{1}{(p_1;p_1)_{\infty}}$ for $m=1$, as for the 6d $(2,0)$ theory.
For $I=k-1$ the relation (\ref{hol_B}) is $\prod_iz^{(k-1)}_i=1$.

The $k$ products $\prod_iz^{(I)}_i$ are not integrated over.
Their ratios are the holonomies of the $k-1$ relative $U(1)$ factors.
The ratios $\prod_iz^{(I-1)}_i/\prod_iz^{(I)}_i=\beta_{k-I}/\alpha_{k-I}$ are the ratios (\ref{det_ratio}) of the determinants of the Coulomb branch parameters in the Higgsed Nekrasov partition function.
We call the factor of the Cartan components of the 5d vector multiplets in the formula (\ref{B_Zk}) the \textit{Cartan part}.
After the removal of the 5d vector multiplets of the relative $U(1)$ factors the Cartan part consists of $km-k+1$ factors $(p_1;p_1,p_2p_3)_{\infty}(p_2p_3;p_1,p_2p_3)_{\infty}$.
The 2d chiral fermions couple to the node $k-1$, whose fractional instantons carry the momentum along the circle.
The products of the instanton fugacities of the nodes are $p_2$ and $p_3$ at the two poles as in the relation (\ref{q_prod}).
The instanton fugacities at the south pole are those at the north pole with $p_2$ replaced by $p_3$ and $(\alpha,\beta)$ by $(\beta^{-1},\alpha^{-1})$ for the anti-instantons.
The 4d boundary chiral multiplets of the formula (\ref{A_Zk}) do not appear.
For $k=2$ the fugacities are $\fq^{\mathrm{N}}=(\alpha\beta,\frac{p_2}{\alpha\beta})$ and $\fq^{\mathrm{S}}=(\frac{1}{\alpha\beta},p_3\alpha\beta)$.
The relation (\ref{hol_B}) for $I=0$ is then $\prod_iz^{(0)}_i=\beta/\alpha$.

The formula (\ref{B_Zk}) is manifestly symmetric under $p_2\leftrightarrow p_3$ combined with $(\alpha,\beta)\rightarrow(\beta^{-1},\alpha^{-1})$.
This transformation exchanges the two poles.
For $m=1$ the closed form (\ref{Z_U1}) of the instanton partition function in the formula (\ref{B_Zk}) gives the free index (\ref{free_10}) for all $k$.
For $m=2$ the formula (\ref{B_Zk}) agrees with the formula (\ref{A_Zk}) through the degrees $20$, $12$ and $8$ for $k=2,3,4$ (Appendix \ref{app_tests}).
For $m=3$ it agrees with the formula (\ref{A_Zk}) through the degrees $12$ and $6$ for $k=2,3$.
The two formulas come from different reductions of the same 6d theory.
In the formula (\ref{B_Zk}) the instantons at the two poles of $S^4$ are integrated over the holonomies.
In the formula (\ref{A_Zk}) only the instantons at the center of $B^4$ contribute, and no integral remains.
For $k=m=2$ the 2d chiral fermions at the other node would not cancel the gauge anomaly.
The two formulas would then differ from the degree $8$.
In the limit $p_3\rightarrow0$ with $u_2$ fixed we have $q_2=p_2p_3\rightarrow0$ and $\kappa\rightarrow\infty$ with $\kappa q_1q_2=u_2$.
In this limit the formula (\ref{B_Zk}) for $m=2$ gives the closed form (\ref{p3zero}) through the computed degrees.
This agreement holds although $p_2$ then enters only through the instantons and $Z_{\mathrm{extra}}$ at the north pole.
For $k=1$ the formula (\ref{B_Zk}) is the 5d Coulomb branch integral of \cite{Okazaki:2026gwj} for the 6d $(2,0)$ theory.

\subsubsection{\texorpdfstring{Affine $D$-type quiver}{Affine D-type quiver}}
\label{sec_B_D}
For $\mathbb{C}^2/\widehat{D}_{k-2}$ the reduction gives the 5d affine $D_k$ quiver gauge theory of section \ref{sec_neck_D}.
We write the holonomies of the gauge group $\prod_{I=0}^kU(md_I)$ with the marks $d_I$ as $\xi z^{(I)}_i$ with $i=1,\cdots,md_I$.
We propose that the index of $m$ M5-branes probing $\mathbb{C}^2/\widehat{D}_{k-2}$ is
\begin{align}
\label{B_D}
&\cI^{m\,\mathrm{M5}}_{\widehat{D}_{k-2}}
=\frac{1}{\prod_{I=0}^k(md_I)!}\oint\frac{d\xi}{2\pi i\xi}\oint\prod_{I=0}^k\prod_{i=1}^{md_I-1}\frac{dz^{(I)}_i}{2\pi iz^{(I)}_i}\;
\underbrace{\bigl[(p_1;p_1,p_2p_3)_{\infty}(p_2p_3;p_1,p_2p_3)_{\infty}\bigr]^{mh-k}}_{\text{5d vector multiplets, Cartan}}
\nonumber\\
&\times\underbrace{\prod_I\prod_{i\neq j}\Bigl(\frac{z^{(I)}_i}{z^{(I)}_j};p_1,p_2p_3\Bigr)_{\infty}\Bigl(p_1p_2p_3\frac{z^{(I)}_i}{z^{(I)}_j};p_1,p_2p_3\Bigr)_{\infty}}_{\text{5d vector multiplets, roots}}
\;\underbrace{\prod_{\langle IJ\rangle}\prod_{i,j}\prod_{s=\pm1}\frac{1}{\bigl(u(z^{(I)}_i/z^{(J)}_j)^s;p_1,p_2p_3\bigr)_{\infty}}}_{\text{5d bifundamental hypermultiplets}}
\nonumber\\
&\times\underbrace{\prod_{i=1}^m\theta(\xi z^{(0)}_i)}_{\text{2d chiral fermions}}\;
\underbrace{\frac{Z^{D_k}_m(\fq^{\mathrm{N}};z)}{Z_{\mathrm{extra}}(p_2;\,p_1,p_2p_3;\,a,b)}
\frac{Z^{D_k}_m(\fq^{\mathrm{S}};z)}{Z_{\mathrm{extra}}(p_3;\,p_1,p_2p_3;\,b^{-1},a^{-1})}}_{\text{instantons at the two poles}},
\end{align}
where $\theta$ is the function (\ref{theta_fermion}), $u=(p_1p_2p_3)^{\frac12}$ and $h=\sum_{I=0}^kd_I=2k-2$ is the Coxeter number of $D_k$.
The product over $\langle IJ\rangle$ is over the edges of the quiver.
The contours are the unit circles.
The holonomies $z^{(I)}_{md_I}$ are fixed by
\begin{align}
\label{hol_D}
\prod_{i=1}^mz^{(0)}_i&=1,
\\
\label{hol_D_I}
\prod_{i=1}^{md_I}z^{(I)}_i&=e^{\omega_I}(b/a),\qquad I=1,\cdots,k.
\end{align}
Here $\omega_I$ are the fundamental weights of $\mathfrak{so}(2k)$, and $e^{\lambda}(b/a)=e^{\lambda}(b)/e^{\lambda}(a)$ in the notation of section \ref{sec_M5_index}.
The instanton fugacities at the north and south poles are
\begin{align}
\label{q_D}
\fq^{\mathrm{N}}_I&=e^{\alpha_I}(c),
\\
\label{q_D_N0}
\fq^{\mathrm{N}}_0&=p_2e^{-\psi}(c),
\\
\label{q_D_S}
\fq^{\mathrm{S}}_I&=e^{-\alpha_I}(c),
\\
\label{q_D_S0}
\fq^{\mathrm{S}}_0&=p_3e^{\psi}(c).
\end{align}
Here $I=1,\cdots,k$ and $c_i=(a_ib_i)^{\frac12}$.
The simple roots and the highest root of $\mathfrak{so}(2k)$ are $\alpha_I$ and $\psi$.
The function $Z^{D_k}_m(\fq;z)$ is the instanton partition function (\ref{Nek_D}) with $q_1=p_1$ and $q_2=p_2p_3$ and with the Coulomb branch parameters $w=z$.
The factor $Z_{\mathrm{extra}}$ is the function (\ref{Zextra}) with the positive roots and the rank of $SU(k)$ replaced by those of $SO(2k)$,
\begin{align}
\label{Zextra_D}
&Z_{\mathrm{extra}}(\fq;q_1,q_2;a,b)=(\fq;q_1,q_2,\fq)_{\infty}^{k}\prod_{\alpha>0}(e^{\alpha}(a);q_1,q_2,\fq)_{\infty}(\fq e^{-\alpha}(a);q_1,q_2,\fq)_{\infty}
\nonumber\\
&\quad\times(\fq q_1q_2;q_1,q_2,\fq)_{\infty}^{k}\prod_{\alpha>0}(q_1q_2e^{\alpha}(b);q_1,q_2,\fq)_{\infty}(\fq q_1q_2e^{-\alpha}(b);q_1,q_2,\fq)_{\infty},
\end{align}
where the products are over the positive roots of $\mathfrak{so}(2k)$.

The instanton fugacities of the nodes $I\ge1$ do not contain $p_i$.
Hence we define the product of the instanton partition function and $1/Z_{\mathrm{extra}}$ at each pole as a formal series in independent variables $\fq_I$.
The relations (\ref{roots_D}) and (\ref{roots_D_b}) below express the arguments of $Z_{\mathrm{extra}}$ by $\fq_I$ and the holonomies.
We expand $1/Z_{\mathrm{extra}}$ in positive powers of $\fq_I$.
We then set $\fq_I$ to the values (\ref{q_D})--(\ref{q_D_S0}).
In all our evaluations only finitely many terms of this series contribute at each degree.

The formula (\ref{B_D}) has the same structure as the formula (\ref{B_Zk}).
The holonomies $\prod_iz^{(I)}_i$ of the $k$ relative $U(1)$ factors are not integrated over and are the fundamental weights evaluated at $b/a$.
For $\mathbb{Z}_k$ the relation (\ref{hol_B}) gives in the same way the fundamental weights of $SU(k)$ evaluated at $\beta/\alpha$.
The Cartan part contains $mh-k$ factors.
This number is that of the tensor multiplets and the Cartan generators of the gauge group of the 6d theory on the tensor branch \cite{DelZotto:2014hpa}.
It is the counterpart of $km-k+1$ in the formula (\ref{B_Zk}).
With the Cartan matrix $C_{IJ}$ of the affine Lie algebra of $\mathfrak{so}(2k)$, the instanton fugacities at the north pole combine with the holonomies into the affine simple roots
\begin{align}
\label{roots_D}
\fq^{\mathrm{N}}_I\prod_{J=0}^k\Bigl(\prod_{j=1}^{md_J}z^{(J)}_j\Bigr)^{-\frac12C_{IJ}}&=e^{\alpha_I}(a),
\\
\label{roots_D_b}
\fq^{\mathrm{N}}_I\prod_{J=0}^k\Bigl(\prod_{j=1}^{md_J}z^{(J)}_j\Bigr)^{\frac12C_{IJ}}&=e^{\alpha_I}(b),
\end{align}
with $e^{\alpha_0}=p_2e^{-\psi}$.
The positive roots of this affine Lie algebra appear in the factor $Z_{\mathrm{extra}}$ at the north pole, as for the Higgsed Nekrasov partition function in section \ref{sec_A_Zk}.
Those at the south pole combine into the affine simple roots of $b^{-1}$ and $a^{-1}$.
The 2d chiral fermions couple to the node $0$, whose fractional instantons carry the momentum along the circle.
Although $\widehat{D}_{k-2}$ requires $k\ge4$ in section \ref{sec_M5_index}, the formula (\ref{B_D}) is also defined for $k=3$ with $\widehat{D}_1=\mathbb{Z}_4$.
For $k=3$ the affine Dynkin diagram is the cycle with the edges $\langle02\rangle$, $\langle03\rangle$, $\langle12\rangle$ and $\langle13\rangle$ and the marks $d_I=1$.
The exponentiated mass $\kappa=(q_1q_2)^{-\frac12}=u^{-1}$ in the partition function (\ref{Nek_D}) is then that of the parameters (\ref{par_B}) at $u_1=u_2=u$.
The sum (\ref{Nek_D}) is then the sum (\ref{Nek_Zk}) for the nodes in the order $0,2,1,3$ along the cycle at $\kappa=u^{-1}$ with each $\fq_I$ multiplied by $(W_{I_+}/W_{I_-})^{\frac12}$.
Here $W_I=\prod_aw^{(I)}_a$, and $I_+$ and $I_-$ are the nodes which follow and precede the node $I$ along the cycle.
Hence for $m=1$ the closed form (\ref{Z_U1}) gives the free index (\ref{free_10}) for $\mathbb{Z}_4$ at $u_1=u_2=u$.
In this index the fundamental representations of $SU(4)_a\times SU(4)_b$ are the spinor representations of $SO(6)_a\times SO(6)_b$.

As for $\mathbb{Z}_k$ in section \ref{sec_M5_dual}, we consider the large $m$ limit of the indices $\cI^{m\,\mathrm{M5}}_{\widehat{D}_{k-2}}$ and $\cI^{m\,\mathrm{M5}}_{\widehat{E}_k}$.
In this limit the formula (\ref{B_D}), which we extend to $\widehat{E}_k$ in section \ref{sec_B_E}, gives the index of the supergravity on $AdS_7\times S^4/\Gamma$ multiplied by that of the free tensor multiplet (section \ref{sec_B_largem}),
\begin{align}
\label{grav_G}
\cI^{AdS_7\times S^4/\Gamma}&=\PE\left[\frac{\overbrace{H_{\mathbb{C}^2/\Gamma}\prod_{i<j}(1-p_ip_j)-1+e_3(\mathbf{p})}^{\text{Kaluza-Klein modes}}+\overbrace{e_3(\mathbf{p})\bigl(\chi_{\mathrm{adj}}(a)+\chi_{\mathrm{adj}}(b)\bigr)}^{\text{7d vector multiplets}}}{(1-p_1)(1-p_2)(1-p_3)}\right].
\end{align}
This is the index (\ref{grav_Zk}) at $u_1=u_2=u$ with the Hilbert series $H_{\mathbb{C}^2/\Gamma}$ of the holomorphic functions on $\mathbb{C}^2/\Gamma$ in place of that for $\mathbb{Z}_k$.
These functions are polynomials in the coordinates of $\mathbb{C}^2$ generated by three invariants with a relation of the polynomial degree $2h$, where $h$ is the Coxeter number of $D_k$ or $E_k$.
An invariant of the polynomial degree $d$ has the weight $u^d=e_3(\mathbf{p})^{\frac{d}{2}}$.
Hence the Hilbert series are \cite{MR584445}
\begin{align}
\label{Hilb_G}
H_{\mathbb{C}^2/\widehat{D}_{k-2}}&=\frac{1+e_3(\mathbf{p})^{k-1}}{\bigl(1-e_3(\mathbf{p})^2\bigr)\bigl(1-e_3(\mathbf{p})^{k-2}\bigr)},
\\
\label{Hilb_E6}
H_{\mathbb{C}^2/\widehat{E}_6}&=\frac{1+e_3(\mathbf{p})^6}{\bigl(1-e_3(\mathbf{p})^3\bigr)\bigl(1-e_3(\mathbf{p})^4\bigr)},
\\
\label{Hilb_E7}
H_{\mathbb{C}^2/\widehat{E}_7}&=\frac{1+e_3(\mathbf{p})^9}{\bigl(1-e_3(\mathbf{p})^4\bigr)\bigl(1-e_3(\mathbf{p})^6\bigr)},
\\
\label{Hilb_E8}
H_{\mathbb{C}^2/\widehat{E}_8}&=\frac{1+e_3(\mathbf{p})^{15}}{\bigl(1-e_3(\mathbf{p})^6\bigr)\bigl(1-e_3(\mathbf{p})^{10}\bigr)}.
\end{align}
The Coxeter numbers of $D_k$, $E_6$, $E_7$ and $E_8$ are $h=2k-2,12,18,30$.
The number $h$ is also the polynomial degree of one of the three invariants.
The polynomial degrees of the other two are $(4,2k-4)$, $(6,8)$, $(8,12)$ and $(12,20)$, respectively.
The sum of these two degrees is $h+2$ and their product is $2|\Gamma|$.
Below the degree $12$ the numerator of the exponent of the index (\ref{grav_G}) is $-e_2(\mathbf{p})+e_3(\mathbf{p})+e_1(\mathbf{p})e_3(\mathbf{p})+e_3(\mathbf{p})\bigl(\chi_{\mathrm{adj}}(a)+\chi_{\mathrm{adj}}(b)\bigr)$.

For $k=4$ and $m=1$ the quiver has the gauge group $U(2)$ at the node $2$ and $U(1)$ at the other four nodes.
The holonomies of these four nodes are fixed by the relations (\ref{hol_D}) and (\ref{hol_D_I}).
Thus the only dynamical gauge group is $SU(2)$.
Each of the four nodes of rank one carries its own instanton fugacity and is equivalent to two flavors of $SU(2)$ in the 5-brane web \cite{Bergman:2014kza,Hayashi:2014hfa,Hayashi:2015fsa,Hayashi:2021pcj}.
Hence the 5d theory is the $SU(2)$ gauge theory with $8$ flavors.
The UV completion of this theory is the E-string theory on a circle \cite{Ganor:1996pc,Hayashi:2015fsa,Hayashi:2021pcj}.
The gauge coupling and the eight masses of this gauge theory combine into the fugacity of the momentum along the circle and the eight fugacities of $E_8$ \cite{Ganor:1996pc}.
In the same way the five instanton fugacities and the four fixed holonomies of the nodes combine in the relations (\ref{q_D})--(\ref{q_D_N0}) and (\ref{hol_D_I}) into $p_2$ and $(a,b)$.
The 6d theory consists of the E-string theory and the free tensor multiplet.
For $k=4$ and $m=1$ the formula (\ref{B_D}) gives the numerator in the definition (\ref{N_def})
\begin{align}
\label{Estring}
N^{(1)}_{\widehat{D}_2}&=e_3\bigl(\chi^{\mathfrak{e}_8}_{\mathbf{248}}+e_1\bigr)-e_3^2\bigl(\chi^{\mathfrak{e}_8}_{\mathbf{3875}}+e_1\chi^{\mathfrak{e}_8}_{\mathbf{248}}+1+e_1^2-e_2\bigr)
\nonumber\\
&\quad+e_3^3\bigl(\chi^{\mathfrak{e}_8}_{\mathbf{147250}}+e_1\chi^{\mathfrak{e}_8}_{\mathbf{30380}}+(1+e_1)(\chi^{\mathfrak{e}_8}_{\mathbf{3875}}+\chi^{\mathfrak{e}_8}_{\mathbf{248}})+e_1\bigr)+\mathcal{O}(\varepsilon^{21}),
\end{align}
where $e_i=e_i(\mathbf{p})$ and
\begin{align}
\label{E8_248}
\chi^{\mathfrak{e}_8}_{\mathbf{248}}&=\chi_{\mathbf{28}}(a)+\chi_{\mathbf{28}}(b)+\chi_{\mathbf{8}_v}(a)\chi_{\mathbf{8}_v}(b)+\chi_{\mathbf{8}_s}(a)\chi_{\mathbf{8}_s}(b)+\chi_{\mathbf{8}_c}(a)\chi_{\mathbf{8}_c}(b)
\end{align}
is the character of the adjoint representation of $E_8\supset SO(8)_a\times SO(8)_b$.
Here $\mathbf{8}_v$, $\mathbf{8}_s$ and $\mathbf{8}_c$ are the vector, spinor and conjugate spinor representations of $SO(8)$.
The characters $\chi^{\mathfrak{e}_8}_{\mathbf{3875}}$, $\chi^{\mathfrak{e}_8}_{\mathbf{30380}}$ and $\chi^{\mathfrak{e}_8}_{\mathbf{147250}}$ are those of the representations $\mathbf{3875}$, $\mathbf{30380}$ and $\mathbf{147250}$ of $E_8$.
The terms $e_3(\mathbf{p})\chi^{\mathfrak{e}_8}_{\mathbf{248}}-e_3(\mathbf{p})^2(\chi^{\mathfrak{e}_8}_{\mathbf{3875}}+1)+e_3(\mathbf{p})^3(\chi^{\mathfrak{e}_8}_{\mathbf{248}}+\chi^{\mathfrak{e}_8}_{\mathbf{3875}}+\chi^{\mathfrak{e}_8}_{\mathbf{147250}})$ without $e_1(\mathbf{p})$ and $e_2(\mathbf{p})$ are those of the plethystic logarithm of the Hilbert series of the centered moduli space of one $E_8$ instanton \cite{Benvenuti:2010pq}.
This space is the Higgs branch of the E-string theory.
Here $e_3(\mathbf{p})=u^2$ is the weight of the coordinates of this space.
The letters in $(\mathbf{8}_v,\mathbf{8}_v)$, $(\mathbf{8}_s,\mathbf{8}_s)$ and $(\mathbf{8}_c,\mathbf{8}_c)$ lie beyond the supergravity (\ref{grav_G}).
These letters complete the contributions of the moment map operators of $SO(8)_a\times SO(8)_b$ to those of $E_8$.
The letters of the expansion (\ref{Estring}) are the letters (\ref{M9_letters}), (\ref{M9_letters_2}) and (\ref{M9_letters_3}) of the Higgsed Nekrasov partition function (\ref{HN_M9}) for $m=1$.
In the latter the index of the free 6d hypermultiplet replaces that of the free 6d tensor multiplet, in accordance with the relation (\ref{m1_M9}).

For $k=4$ and $m=2$ the formula (\ref{B_D}) gives
\begin{align}
\label{D4_m2}
&\cI^{2\,\mathrm{M5}}_{\widehat{D}_2}=\cI^{AdS_7\times S^4/\widehat{D}_2}\,\Biggl[1+u^4\chi^{\mathfrak{so}(8)\oplus\mathfrak{so}(8)}_{(\mathbf{8}_v,\mathbf{8}_v)\oplus(\mathbf{8}_s,\mathbf{8}_s)\oplus(\mathbf{8}_c,\mathbf{8}_c)}\,\PE\biggl[\frac{e_1(\mathbf{p})-e_2(\mathbf{p})e_3(\mathbf{p})}{1-e_3(\mathbf{p})^2}\biggr]
\nonumber\\
&\qquad+u^8\Bigl(3\chi_{\mathbf{28}}(a)\chi_{\mathbf{28}}(b)+\sum_{i=v,s,c}\bigl(\chi_{\mathbf{35}_i}(a)\chi_{\mathbf{35}_i}(b)+\chi_{\mathbf{56}_i}(a)\chi_{\mathbf{56}_i}(b)\bigr)\Bigr)+\mathcal{O}(\varepsilon^{25})\Biggr].
\end{align}
Here the letters of the fractional instanton numbers beyond the computed ones are extrapolated from the lower ones as described in Appendix \ref{app_tests_M5_DE}.
The function $\cI^{AdS_7\times S^4/\widehat{D}_2}$ is the index (\ref{grav_G}) of the supergravity.
The representations $\mathbf{35}_i$ and $\mathbf{56}_i$ of $SO(8)$ are given by $\mathrm{Sym}^2\mathbf{8}_i=\mathbf{1}\oplus\mathbf{35}_i$ and $\mathbf{8}_j\otimes\mathbf{8}_k=\mathbf{8}_i\oplus\mathbf{56}_i$ for $\{i,j,k\}=\{v,s,c\}$.
The terms of the weight $u^8$ are the components of $\mathrm{Sym}^2$ of $(\mathbf{8}_v,\mathbf{8}_v)\oplus(\mathbf{8}_s,\mathbf{8}_s)\oplus(\mathbf{8}_c,\mathbf{8}_c)$ in the representations $(\mathcal{R},\mathcal{R})$ of $SO(8)\times SO(8)$ with $\mathcal{R}=\mathbf{35}_i,\mathbf{56}_i,\mathbf{28}$.
For $k=4$ and $m=3$ the formula (\ref{B_D}) agrees with the index (\ref{grav_G}) through the degree $17$.
At the degree $18$ it agrees with the index (\ref{grav_G}) times $1+u^6\chi^{\mathfrak{so}(8)\oplus\mathfrak{so}(8)}_{(\mathbf{8}_v,\mathbf{8}_v)\oplus(\mathbf{8}_s,\mathbf{8}_s)\oplus(\mathbf{8}_c,\mathbf{8}_c)}$.
For $k=4$ and $m=4$ it agrees with the index (\ref{grav_G}) through the degree $12$.

For $k=5,6,7$ and $m=1$ the numerators are
\begin{align}
\label{SO4k}
N^{(1)}_{\widehat{D}_{k-2}}&=e_3\chi^{\mathfrak{so}(4k)}_{\mathrm{adj}}+e_1e_3+u^{k-2}\chi^{\mathfrak{so}(4k)}_{\mathrm{spin}}-e_3^2\chi^{\mathfrak{so}(4k)}_{\mathrm{sym}}+\mathcal{O}(\varepsilon^{13}),
\end{align}
where $e_i=e_i(\mathbf{p})$ and
\begin{align}
\label{SO4k_adj}
\chi^{\mathfrak{so}(4k)}_{\mathrm{adj}}&=\chi_{\mathrm{adj}}(a)+\chi_{\mathrm{adj}}(b)+\chi_{\mathbf{2k}}(a)\chi_{\mathbf{2k}}(b),
\\
\label{SO4k_spin}
\chi^{\mathfrak{so}(4k)}_{\mathrm{spin}}&=\chi_{S}(a)\chi_{\bar{S}}(b)+\chi_{S'}(a)\chi_{\bar{S}'}(b)
\end{align}
are the characters of the adjoint representation and of the spinor representation of the dimension $2^{2k-1}$ of $SO(4k)\supset SO(2k)_a\times SO(2k)_b$.
Here $S$ and $S'$ are the two spinor representations of $SO(2k)$ with the conjugates $\bar{S}$ and $\bar{S}'$.
The function $\chi^{\mathfrak{so}(4k)}_{\mathrm{sym}}$ is the character of the traceless symmetric representation.
For $k=5$ the three representations of $SO(20)$ are $\mathbf{190}$, $\mathbf{512}$ and $\mathbf{209}$.
For $k=5$ the expansion (\ref{SO4k}) agrees with the index of \cite{Kim:2026tej}.
The expansion (\ref{SO4k}) shows the enhancement of the flavor symmetry $SO(2k)_a\times SO(2k)_b$ to $SO(4k)$ for the minimal conformal matter of type $(D_k,D_k)$ \cite{DelZotto:2014hpa,Hayashi:2015fsa}.
The letters $-e_3(\mathbf{p})^2\chi^{\mathfrak{so}(4k)}_{\mathrm{sym}}$ are the lowest relations among the moment map operators.
The spinor letters start at the degree $3(k-2)$ and are beyond the computed degrees for $k=7$.
For $k=5$ and $m=2$ the formula (\ref{B_D}) gives
\begin{align}
\label{D5_m2}
\cI^{2\,\mathrm{M5}}_{\widehat{D}_3}&=\cI^{AdS_7\times S^4/\widehat{D}_3}\,\Biggl[1+u^4\chi_{\mathbf{10}}(a)\chi_{\mathbf{10}}(b)\,\PE\biggl[\frac{e_1(\mathbf{p})-e_3(\mathbf{p})+e_3(\mathbf{p})^2\bigl(1-e_2(\mathbf{p})\bigr)}{1-e_3(\mathbf{p})^3}\biggr]
\nonumber\\
&\qquad+u^6\chi^{\mathfrak{so}(10)\oplus\mathfrak{so}(10)}_{(\mathbf{16},\overline{\mathbf{16}})\oplus(\overline{\mathbf{16}},\mathbf{16})}+\mathcal{O}(\varepsilon^{19})\Biggr].
\end{align}
For $k=5$ and $m=3$ it agrees with the index (\ref{grav_G}) through the degree $12$.
For $k=6$ and $m=2$ it agrees with the index (\ref{grav_G}) times $1+u^4\chi_{\mathbf{12}}(a)\chi_{\mathbf{12}}(b)$ through the degree $12$.
In the evaluations above for $k=4$ the letters in $(\mathbf{8}_v,\mathbf{8}_v)$, $(\mathbf{8}_s,\mathbf{8}_s)$ and $(\mathbf{8}_c,\mathbf{8}_c)$ have the weight $u^{2m}$ for $m\le3$.
For $k=5$ and $m=1,2$ those in $(\mathbf{10},\mathbf{10})$ and in the spinor representations have the weights $u^{2m}$ and $u^{3m}$.
For $k=6$ and $m=1,2$ those in $(\mathbf{12},\mathbf{12})$ have the weight $u^{2m}$.
For $k=6$ and $m=1$ those in the spinor representations have the weight $u^4$.
In section \ref{sec_M2_DE} we identify these letters with the contributions of the wrapped M2-branes.
The exponents of the plethystic exponentials in the expansions (\ref{D4_m2}) and (\ref{D5_m2}) are written in the form of the index of a single M2-brane given there.
The computed degrees contain their letters $e_1(\mathbf{p})$ and $-e_2(\mathbf{p})e_3(\mathbf{p})$ in the expansion (\ref{D4_m2}) and $e_1(\mathbf{p})$ and $-e_3(\mathbf{p})$ in the expansion (\ref{D5_m2}).
All the evaluations of the formula (\ref{B_D}) with $m\ge2$ or $k\ge5$ use the same extrapolation as the expansion (\ref{D4_m2}).

\paragraph{Elliptic genera of the E-strings}
The Higgsed Nekrasov partition function (\ref{HN_M9}) for the M9-brane with $m=1$ gives the index of the E-string theory in terms of the elliptic genera of the E-strings.
On the tensor branch the theory on one M5-brane probing $\mathbb{C}^2/\widehat{D}_2$ consists of two free tensor multiplets and the E-strings of section \ref{sec_M5_index}.
The elliptic genus $\mathcal{E}_n$ of $n$ E-strings wound on a torus is given in \cite{Kim:2014dza}.
Consider the partition function of the 5d $USp(2)$ gauge theory with eight flavors, the instanton fugacity $\fq$, the fugacities $y_l$ of the flavors and the Coulomb branch parameter $w$.
Divided by its limit $w\rightarrow0$ this partition function is the generating function of the elliptic genera in the orders tested in \cite{Kim:2014dza}.
We have checked this relation for at most three E-strings through the order $\fq^6$.
The modular parameter is $\fq^2$, the fugacity of the E-strings is $w\fq y_8^{-1}$ and that of the eighth flavor is $y_8\fq^{-2}$ \cite{Kim:2014dza}.
In the formula (\ref{HN_M9}) with $m=1$ we have $\fq=p_3^{\frac12}$, $y_8=x_8p_3$ and $w=(p_1p_2)^{\frac12}x_8p_3$.
Hence the modular parameter is $p_3$, the fugacity of the E-strings is $u=(p_1p_2p_3)^{\frac12}$ and that of the eighth flavor is $x_8$.
The other factors of the formula (\ref{HN_M9}), including the limit $w\rightarrow0$, form the indices of the free 6d hypermultiplet of the center of mass and of the free 6d tensor multiplet.
With the relation (\ref{m1_M9}) and $x=(a,b)$ we obtain
\begin{align}
\label{Estring_EG}
\cI^{1\,\mathrm{M5}}_{\widehat{D}_2}&=\bigl(\cI^{\textrm{6d $(1,0)$ tensor}}\bigr)^2\sum_{n=0}^{\infty}u^n\,\mathcal{E}_n(p_3;p_1,p_2;a,b),
\end{align}
where $\mathcal{E}_0=1$ and $\mathcal{E}_n$ is the elliptic genus of $n$ E-strings with the modular parameter $p_3$ and the fugacities $p_1$ and $p_2$ of the rotations of the planes of $z_1$ and $z_2$.
Its flavor fugacities are those of $SO(16)\supset SO(8)_a\times SO(8)_b$ whose vector representation has the weights $a_l^{\pm1}$ and $b_l^{\pm1}$.
The elliptic genera of one and two E-strings are given in closed form in \cite{Klemm:1996hh,Haghighat:2014pva,Kim:2014dza}.
The factor $(\cI^{\textrm{6d $(1,0)$ tensor}})^2$ is the index of the two free tensor multiplets.
Thus the sum (\ref{Estring_EG}) is the partition function on the tensor branch with the fugacity of the strings specialized to $u$.
Unlike the expression of the index in \cite{Lockhart:2012vp} it contains no integral over the tensor branch.
Without the free tensor multiplet of the center of mass this sum is the Kim-Razamat formula for the E-string theory of rank one \cite{Kim:2026tej} (section \ref{sec_KR_eq}).
In the Kim-Razamat formula the fugacity $u$ of the strings follows from the integral over the scalar of the tensor multiplet.
In the Higgsed Nekrasov partition function it follows from the Coulomb branch parameter (\ref{w_M9}), which is fixed by the Nahm pole.

In the plethystic logarithm of the sum (\ref{Estring_EG}) the terms of $n$ E-strings with $n=2,3$ start at the order $p_3^n$ in all our evaluations.
This reflects the reducibility of the curves of the local half K3 surface of the class $n$ times the base plus $l$ times the elliptic fiber with $l<n$ for $n\ge2$ \cite{Klemm:1996hh,Minahan:1998vr}.
Through the order $p_3^3$ and to all orders in $p_1$ and $p_2$ the letters of the index (\ref{Estring_EG}) are those of the free tensor multiplet and the letters (\ref{M9_letters}), (\ref{M9_letters_2}) and (\ref{M9_letters_3}) with $m=1$.
The latter agree with the letters obtained in \cite{Kim:2026tej} from at most four E-strings.
Since the index is symmetric under the permutations of $p_i$, these letters give the index through the degree $22$, in agreement with the expansion (\ref{Estring}).

\subsubsection{\texorpdfstring{Affine $E$-type quiver}{Affine E-type quiver}}
\label{sec_B_E}
For $\mathbb{C}^2/\widehat{E}_k$ the reduction gives the 5d affine $E_k$ quiver gauge theory of section \ref{sec_neck_E}.
We write the holonomies of the gauge group $\prod_{I=0}^kU(md_I)$ with the marks $d_I$ as $\xi z^{(I)}_i$ with $i=1,\cdots,md_I$.
We propose that the index of $m$ M5-branes probing $\mathbb{C}^2/\widehat{E}_k$ is
\begin{align}
\label{B_E}
&\cI^{m\,\mathrm{M5}}_{\widehat{E}_k}
=\frac{1}{\prod_{I=0}^k(md_I)!}\oint\frac{d\xi}{2\pi i\xi}\oint\prod_{I=0}^k\prod_{i=1}^{md_I-1}\frac{dz^{(I)}_i}{2\pi iz^{(I)}_i}\;
\underbrace{\bigl[(p_1;p_1,p_2p_3)_{\infty}(p_2p_3;p_1,p_2p_3)_{\infty}\bigr]^{mh-k}}_{\text{5d vector multiplets, Cartan}}
\nonumber\\
&\times\underbrace{\prod_I\prod_{i\neq j}\Bigl(\frac{z^{(I)}_i}{z^{(I)}_j};p_1,p_2p_3\Bigr)_{\infty}\Bigl(p_1p_2p_3\frac{z^{(I)}_i}{z^{(I)}_j};p_1,p_2p_3\Bigr)_{\infty}}_{\text{5d vector multiplets, roots}}
\;\underbrace{\prod_{\langle IJ\rangle}\prod_{i,j}\prod_{s=\pm1}\frac{1}{\bigl(u(z^{(I)}_i/z^{(J)}_j)^s;p_1,p_2p_3\bigr)_{\infty}}}_{\text{5d bifundamental hypermultiplets}}
\nonumber\\
&\times\underbrace{\prod_{i=1}^m\theta(\xi z^{(0)}_i)}_{\text{2d chiral fermions}}\;
\underbrace{\frac{Z^{E_k}_m(\fq^{\mathrm{N}};z)}{Z_{\mathrm{extra}}(p_2;\,p_1,p_2p_3;\,a,b)}
\frac{Z^{E_k}_m(\fq^{\mathrm{S}};z)}{Z_{\mathrm{extra}}(p_3;\,p_1,p_2p_3;\,b^{-1},a^{-1})}}_{\text{instantons at the two poles}},
\end{align}
where $\theta$ is the function (\ref{theta_fermion}), $u=(p_1p_2p_3)^{\frac12}$ and $h=\sum_{I=0}^kd_I=12,18,30$ is the Coxeter number of $E_k$.
This is the formula (\ref{B_D}) with the affine $D_k$ quiver replaced by the affine $E_k$ quiver.
The holonomies $z^{(I)}_{md_I}$ and the instanton fugacities are given by the relations (\ref{hol_D})--(\ref{q_D_S0}).
In these relations the fundamental weights $\omega_I$, the simple roots $\alpha_I$ and the highest root $\psi$ are now those of $\mathfrak{e}_k$, and $e^{\lambda}(c)=\bigl(e^{\lambda}(a)e^{\lambda}(b)\bigr)^{\frac12}$.
The function $Z^{E_k}_m(\fq;z)$ is the instanton partition function of section \ref{sec_neck_E} with $q_1=p_1$ and $q_2=p_2p_3$ and with the Coulomb branch parameters $w=z$.
The factor $Z_{\mathrm{extra}}$ is the function (\ref{Zextra_D}) with the products over the positive roots of $\mathfrak{e}_k$, whose rank is also $k$.
We define the series at the two poles as for the formula (\ref{B_D}).

The instanton fugacities combine with the holonomies into the affine simple roots of $E_k$ as in the relations (\ref{roots_D}) and (\ref{roots_D_b}).
The Cartan part contains $mh-k$ factors, where $k$ is the rank of $E_k$.
The numbers $m(2k-2)-k$ in the formula (\ref{B_D}) and $mk-(k-1)$ in the formula (\ref{B_Zk}) have the same form.
The Coxeter numbers of $D_k$ and $A_{k-1}$ are $2k-2$ and $k$, and their ranks are $k$ and $k-1$.
On the tensor branch \cite{DelZotto:2014hpa} the theory consists of $m$ minimal conformal matters of type $(E_k,E_k)$, the $m-1$ tensor multiplets with the gauge algebras $\mathfrak{e}_k$ between them and the free tensor multiplet.
Each minimal conformal matter has the following tensor multiplets and gauge algebras.
\begin{itemize}
\item For $E_6$ it has $3$ tensor multiplets and the gauge algebra $\mathfrak{su}(3)$ of rank $2$.
\item For $E_7$ it has $5$ tensor multiplets and the gauge algebra $\mathfrak{su}(2)\oplus\mathfrak{so}(7)\oplus\mathfrak{su}(2)$ of rank $5$.
\item For $E_8$ it has $11$ tensor multiplets and the gauge algebra $\mathfrak{su}(2)\oplus\mathfrak{g}_2\oplus\mathfrak{f}_4\oplus\mathfrak{g}_2\oplus\mathfrak{su}(2)$ of rank $10$.
\end{itemize}
Hence the number of the tensor multiplets and the Cartan generators is $(3+2+1+6)m-6$, $(5+5+1+7)m-7$ and $(11+10+1+8)m-8$, i.e.~$mh-k$.

For $k=6$ and $m=1$ the formula (\ref{B_E}) gives the numerator in the definition (\ref{N_def})
\begin{align}
\label{E6_m1}
N^{(1)}_{\widehat{E}_6}&=e_3\bigl(\chi_{\mathbf{78}}(a)+\chi_{\mathbf{78}}(b)\bigr)+e_1e_3-e_3^2+e_3^3
\nonumber\\
&\quad+u^4\chi^{\mathfrak{e}_6\oplus\mathfrak{e}_6}_{(\mathbf{27},\overline{\mathbf{27}})\oplus(\overline{\mathbf{27}},\mathbf{27})}+u^6\bigl(\chi_{\mathbf{78}}(a)\chi_{\mathbf{78}}(b)-\chi^{\mathfrak{e}_6\oplus\mathfrak{e}_6}_{(\mathbf{27},\overline{\mathbf{27}})\oplus(\overline{\mathbf{27}},\mathbf{27})}\bigr)+\mathcal{O}(\varepsilon^{19}),
\end{align}
where $e_i=e_i(\mathbf{p})$ and $\chi_{\mathbf{27}}$ and $\chi_{\mathbf{78}}$ are the characters of the fundamental and adjoint representations of $E_6$.
As for the expansion (\ref{D4_m2}), the terms of the highest fractional instanton numbers are extrapolated from the lower ones as described in Appendix \ref{app_tests_M5_DE}.
The evaluations below for the other values of $k$ and $m$ also use this extrapolation, except for that at the degree $18$ for $k=7$.
The terms of the first line are those of the index (\ref{grav_G}) of the supergravity.
The Kaluza-Klein modes give $-e_3(\mathbf{p})^2$ and $e_3(\mathbf{p})^3$ at the degrees $12$ and $18$.
Thus in the expansion (\ref{E6_m1}) the letters in $(\mathbf{27},\overline{\mathbf{27}})$ and $(\overline{\mathbf{27}},\mathbf{27})$ have the weight $u^4$ and those in $(\mathbf{78},\mathbf{78})$ the weight $u^6$.
The terms $e_3(\mathbf{p})\bigl(\chi_{\mathbf{78}}(a)+\chi_{\mathbf{78}}(b)\bigr)+u^4(\chi^{\mathfrak{e}_6\oplus\mathfrak{e}_6}_{(\mathbf{27},\overline{\mathbf{27}})\oplus(\overline{\mathbf{27}},\mathbf{27})}-1)+u^6\bigl(1+\chi_{\mathbf{78}}(a)\chi_{\mathbf{78}}(b)-\chi^{\mathfrak{e}_6\oplus\mathfrak{e}_6}_{(\mathbf{27},\overline{\mathbf{27}})\oplus(\overline{\mathbf{27}},\mathbf{27})}\bigr)$ are those of the plethystic logarithm of the Hilbert series of the Higgs branch of the minimal conformal matter of type $(E_6,E_6)$ \cite{Bennett:2024llh}.
Here $e_3(\mathbf{p})=u^2$ is the weight of the coordinates of this Higgs branch.
For $k=6$ the formula (\ref{B_E}) agrees with the index (\ref{grav_G}) through the degree $12$ for $m=2$ and through the degree $9$ for $m=3$.
For $k=7$ it agrees with the index (\ref{grav_G}) through the degree $12$ for $m=1$ and through the degree $7$ for $m=2$.
For $k=8$ and $m=1$ it agrees with the index (\ref{grav_G}) through the degree $7$.
At the degree $6$ it gives the moment map operators $e_3(\mathbf{p})\bigl(\chi_{\mathrm{adj}}(a)+\chi_{\mathrm{adj}}(b)\bigr)$ of $E_7\times E_7$ and $E_8\times E_8$.
Hence for $E_8$ the formula is tested only at the orders of these operators and of the free tensor multiplet.
For $k=7$ and $m=1$ at the degree $18$ we evaluate the component of the formula (\ref{B_E}) of the weight $e^{2\mu}(c)$, where $\mu$ is a weight of $\mathbf{56}$ (Appendix \ref{app_tests_M5_DE}).
In this component the formula agrees with the index (\ref{grav_G}) multiplied by $1+u^6\chi_{\mathbf{56}}(a)\chi_{\mathbf{56}}(b)$, i.e.~the formula gives in addition the letters in $(\mathbf{56},\mathbf{56})$ with the weight $u^6$.

\subsubsection{Higgs branches}
\label{sec_B_Higgs}
We evaluate the numerators of the letters of the formulas (\ref{A_Zk}), (\ref{B_D}) and (\ref{B_E}) in the Higgs branch specialization $e_1(\mathbf{p})=e_2(\mathbf{p})=0$ of section \ref{sec_limits}.
We compare them with the plethystic logarithms of the Hilbert series of the Higgs branches at the conformal point.
For $\mathbb{Z}_3$ and $\mathbb{Z}_4$ with $m=2$ the Higgs branch is conjectured in \cite{Hanany:2018vph} to be the Coulomb branch of a 3d $\mathcal{N}=4$ quiver gauge theory.
In this quiver the gauge groups $U(1),U(2),\cdots,U(k),\cdots,U(2),U(1)$ form a linear quiver.
A gauge group $U(2)$ with an adjoint hypermultiplet is attached to $U(k)$.
We compute the Hilbert series by the monopole formula \cite{Cremonesi:2013lqa}.
In the evaluations of Table \ref{tab_Higgs} the numerators agree with these plethystic logarithms through the degrees of its last column.
For $\widehat{D}_{k-2}$ with $k=5,6,7$ we take the Hilbert series from the Hall-Littlewood index of the class S theory with the same Higgs branch \cite{Gadde:2011uv,Lemos:2012ph,Mekareeya:2012tn} (section \ref{sec_M2_Higgs}).
The numerators for $\widehat{D}_{k-2}$ with $k=5,6$ include the letters $u^{k-2}\chi^{\mathfrak{so}(4k)}_{\mathrm{spin}}$.
The numerator for $\widehat{E}_6$ includes the letters $u^4\chi^{\mathfrak{e}_6\oplus\mathfrak{e}_6}_{(\mathbf{27},\overline{\mathbf{27}})\oplus(\overline{\mathbf{27}},\mathbf{27})}$ and $u^6\chi_{\mathbf{78}}(a)\chi_{\mathbf{78}}(b)$.
The numerator for $\mathbb{Z}_2$ with $m=2$ includes the letters of $\mathfrak{so}(7)$ in the expansion (\ref{Z2_m2_SO7}).
The numerators for $\mathbb{Z}_3$ and $\mathbb{Z}_4$ follow from the expansions (\ref{N_Z3}) and (\ref{N_Z4}).
For $\mathbb{Z}_2$ with $m=2$ the numerator contains in addition the letter $-(u_1u_2)^3\chi^{\mathfrak{so}(7)}_{\mathbf{7}}$ at the degree $18$ and the letters $(u_1u_2)^4(\chi^{\mathfrak{so}(7)}_{\mathbf{7}}+\chi^{\mathfrak{so}(7)}_{\mathbf{35}}+\chi^{\mathfrak{so}(7)}_{\mathbf{77}}-1)$ at the degree $24$.
Here $\mathbf{77}$ of $SO(7)$ is the traceless part of the symmetric cube of the vector representation.
At general fugacities the letter of the degree $18$ is part of the letters $e_3(\mathbf{p})^2\bigl(e_1(\mathbf{p})e_2(\mathbf{p})-e_3(\mathbf{p})\bigr)\chi^{\mathfrak{so}(7)}_{\mathbf{7}}$ of the index of \cite{Kim:2026tej}.
Thus beyond the lowest orders the Higgs branch specialization also keeps letters which are absent in the Hilbert series.
\begin{table}[htbp]
\centering
\renewcommand{\arraystretch}{1.3}
\begin{tabular}{c|c|l|l|c}
$\Gamma$ & $m$ & $N^{(m)}_{\Gamma}$ at $e_1(\mathbf{p})=e_2(\mathbf{p})=0$ & Higgs branch & degree \\ \hline
$\mathbb{Z}_2$ & $2$ & $u_1u_2\chi^{\mathfrak{so}(7)}_{\mathbf{21}}-(u_1u_2)^2(\chi^{\mathfrak{so}(7)}_{\mathbf{35}}+1)$ & $\overline{\mathrm{n.min}}_{\mathfrak{so}(7)}$ \cite{Hanany:2018vph} & $17$ \\
$\mathbb{Z}_3$ & $2$ & $u_1u_2\chi^{\mathfrak{su}(6)}_{\mathbf{35}}+(u_1u_2)^{\frac32}\chi^{\mathfrak{su}(6)}_{\mathbf{20}}-(u_1u_2)^2\chi^{\mathfrak{su}(6)}_{\mathbf{35}}$ & \cite{Hanany:2018vph} & $15$ \\
 & & $-(u_1u_2)^{\frac52}\bigl(\chi^{\mathfrak{su}(6)}_{\mathbf{70}}+\chi^{\mathfrak{su}(6)}_{\overline{\mathbf{70}}}\bigr)$ & & \\
$\mathbb{Z}_4$ & $2$ & $u_1u_2\chi^{\mathfrak{su}(8)}_{\mathbf{63}}+(u_1u_2)^2\bigl(\chi^{\mathfrak{su}(8)}_{\mathbf{70}}-\chi^{\mathfrak{su}(8)}_{\mathbf{63}}\bigr)$ & \cite{Hanany:2018vph} & $12$ \\
$\widehat{D}_2$ & $1$ & $u^2\chi^{\mathfrak{e}_8}_{\mathbf{248}}-u^4(\chi^{\mathfrak{e}_8}_{\mathbf{3875}}+1)$ & $\overline{\mathrm{min}}_{\mathfrak{e}_8}$ \cite{Benvenuti:2010pq} & $20$ \\
 & & $+u^6(\chi^{\mathfrak{e}_8}_{\mathbf{248}}+\chi^{\mathfrak{e}_8}_{\mathbf{3875}}+\chi^{\mathfrak{e}_8}_{\mathbf{147250}})$ & & \\
$\widehat{D}_{k-2}$ & $1$ & $u^2\chi^{\mathfrak{so}(4k)}_{\mathrm{adj}}+u^{k-2}\chi^{\mathfrak{so}(4k)}_{\mathrm{spin}}-u^4\chi^{\mathfrak{so}(4k)}_{\mathrm{sym}}$ for $k=5,6,7$ & \cite{Hanany:2018uhm} & $12$ \\
$\widehat{E}_6$ & $1$ & $u^2\bigl(\chi_{\mathbf{78}}(a)+\chi_{\mathbf{78}}(b)\bigr)+u^4(\chi^{\mathfrak{e}_6\oplus\mathfrak{e}_6}_{(\mathbf{27},\overline{\mathbf{27}})\oplus(\overline{\mathbf{27}},\mathbf{27})}-1)$ & \cite{Bennett:2024llh} & $18$ \\
 & & $+u^6\bigl(1+\chi_{\mathbf{78}}(a)\chi_{\mathbf{78}}(b)-\chi^{\mathfrak{e}_6\oplus\mathfrak{e}_6}_{(\mathbf{27},\overline{\mathbf{27}})\oplus(\overline{\mathbf{27}},\mathbf{27})}\bigr)$ & & 
\end{tabular}
\caption{The numerators of the letters at $e_1(\mathbf{p})=e_2(\mathbf{p})=0$ and the Higgs branches at the conformal point, compared through the degrees in the last column. Here $\overline{\mathrm{n.min}}$ and $\overline{\mathrm{min}}$ are the closures of the next-to-minimal and minimal nilpotent orbits.}
\label{tab_Higgs}
\end{table}

\subsection{M9-brane}
\label{sec_B_M9brane}
Like the Higgsed Nekrasov partition function of section \ref{sec_A_M9brane}, the 5d Coulomb branch integral also exists for the index (\ref{DEF_M9}) of $m$ M5-branes on the M9-brane.
We first describe the reduction (section \ref{sec_B_M9_red}).
We then propose the formula for the 5d $USp(2m)$ gauge theory (section \ref{sec_B_M9}).
We also propose the formulas for the 5d linear quiver gauge theories (section \ref{sec_B_M9Z2}).
These theories describe the M5-branes on the intersection of the M9-brane and $\mathbb{C}^2/\mathbb{Z}_k$ with even $k$.

\subsubsection{Type IIA reduction for the M9-brane}
\label{sec_B_M9_red}
The circle generated by $J_{34}-J_{56}$ lies along the M9-brane.
The reduction along this circle to type IIA string theory with the Wilson line of section \ref{sec_neck_M9} gives the $USp(2m)$ gauge theory on $S^1\times S^4$.
The D4-branes of this theory lie on the O8-plane and meet the D6-brane along $S^1\times\{|z_1|=1\}$.
The D6-brane extends along the half-line $y\ge0$ of $\mathbb{R}$ and meets the O8-plane and the D8-branes at $y=0$ (Table \ref{tab_IIA_B} and Figure \ref{fig_D6_B}(d)).
The Wilson line shifts the momentum $J_{34}-J_{56}$ by $F_8$.
As in section \ref{sec_A_M9}, we realize the Wilson line by the reduction along the circle generated by
\begin{align}
\label{P_M9}
P&=J_{34}-J_{56}+F_8.
\end{align}
The instanton number of the 5d theory is then $2P$.
The sign of $F_8$ in this generator is opposite to that in section \ref{sec_A_M9}.
The two choices are related by the element of the Weyl group of $E_8$ which inverts $x_7$ and $x_8$.
The weight $p_2^{J_{34}}p_3^{J_{56}}x_8^{F_8}$ of a state is $p_2^{P}(x_8/p_2)^{F_8}$ at the north pole of $S^4$, where $J_{56}$ vanishes.
This weight is $p_3^{-P}(x_8p_3)^{F_8}$ at the south pole, where $J_{34}$ vanishes.
Hence the instanton fugacities at the two poles are $p_2^{\frac12}$ and $p_3^{\frac12}$.
The eighth flavor has the fugacities $x_8/p_2$ and $x_8p_3$ at the two poles.
The modes of the eighth flavor with $P=0$ carry one unit of $J_{56}$ or $J_{34}$.
Hence this flavor has a unit flux on the two-sphere which links the fixed circle in $S^4$.
As in section \ref{sec_A_M9}, we interpret this flux as that of the D6-brane ending on the D8-brane of the eighth flavor.
In the perturbative part the two scalar fields of the eighth flavor have the weights $(p_1p_2p_3)^{\frac12}p_3x_8$ and $(p_1p_2p_3)^{\frac12}p_2x_8^{-1}$.

The flux of the eighth flavor cancels the gauge anomaly on the fixed circle.
An instanton of $USp(2m)$ has $P=\frac12$, since its instanton number is $2P$.
Hence the D6-brane induces the anomaly of the current algebra of $USp(2m)$ at the level $-\frac12$.
The Dirac operator of the eighth flavor on the two-sphere with the unit flux has one zero mode.
The 5d fermions in this mode can be regarded as a 3d fermion in the fundamental representation of $USp(2m)$ on a half-space which ends on the fixed circle.
A 3d fermion on a half-space contributes one half of the anomaly of a 2d chiral fermion, with a sign which depends on its boundary condition \cite{Dimofte:2017tpi}.
Here this is the level $\pm\frac12$.
The open strings determine the sign.
The D6-brane ends on the D8-brane of the eighth flavor and does not cross the D4-branes.
Hence there are no D4-D6 strings and no 2d chiral fermions, and the gauge anomaly cancels only for the sign $+\frac12$.
Thus the D4-D8 strings of the eighth flavor take the place of the D4-D6 strings.
Without the flux the anomaly could not be cancelled, since the fundamental representation of $USp(2m)$ is pseudo-real and 2d chiral fermions in this representation give only integer levels.

\subsubsection{\texorpdfstring{$USp(2m)$ gauge theory}{USp(2m) gauge theory}}
\label{sec_B_M9}
We propose that the index of $m$ M5-branes on the M9-brane is
\begin{align}
\label{B_M9}
&\cI^{m\,\mathrm{M5}}_{\mathrm{M9}}
=\frac{1}{2^mm!}\oint\prod_{i=1}^m\frac{dz_i}{2\pi iz_i}\;
\underbrace{\prod_{\mu\in\mathrm{fund}}\prod_{l=1}^8\frac{1}{(up_3^{\delta_{l,8}}x_lz^{\mu};p_1,p_2p_3)_{\infty}(up_2^{\delta_{l,8}}x_l^{-1}z^{\mu};p_1,p_2p_3)_{\infty}}}_{\text{5d fundamental hypermultiplets}}
\nonumber\\
&\times\underbrace{\prod_{\alpha\in\Delta}\bigl(z^{\alpha};p_1,p_2p_3\bigr)_{\infty}\bigl(p_1p_2p_3z^{\alpha};p_1,p_2p_3\bigr)_{\infty}}_{\text{5d vector multiplet, roots}}
\;\underbrace{\prod_{\mu\in\mathrm{asym}}\frac{1}{\bigl(u_1z^{\mu};p_1,p_2p_3\bigr)_{\infty}\bigl(u_2z^{\mu};p_1,p_2p_3\bigr)_{\infty}}}_{\text{5d antisymmetric hypermultiplet}}
\nonumber\\
&\times\underbrace{[(p_1;p_1,p_2p_3)_{\infty}(p_2p_3;p_1,p_2p_3)_{\infty}]^{m}}_{\text{5d vector multiplet, Cartan}}
\underbrace{Z^{USp(2m)}(p_2^{\frac12};y^{\mathrm{N}};z)Z^{USp(2m)}(p_3^{\frac12};y^{\mathrm{S}};z)}_{\text{instantons at the two poles}},
\end{align}
where $u=(p_1p_2p_3)^{\frac12}$ and $z_i$ are the holonomies of $USp(2m)$.
The contours are the unit circles.
The set $\Delta$ consists of the roots of $USp(2m)$.
For these roots $z^{\alpha}$ is $z_i^{\pm2}$ or $z_i^{\pm1}z_j^{\pm1}$ with $i<j$.
The products over $\mu$ are over the weights of the antisymmetric and fundamental representations.
For the antisymmetric representation $z^{\mu}$ is $z_i^{\pm1}z_j^{\pm1}$ with $i<j$ or $1$ for $m$ of the weights.
For the fundamental representation $z^{\mu}$ is $z_i^{\pm1}$.
The factors $p_3^{\delta_{l,8}}$ and $p_2^{\delta_{l,8}}$ come from the flux of the eighth flavor.
The fugacities of the eight flavors at the two poles are
\begin{align}
\label{yN_M9}
y^{\mathrm{N}}&=\bigl(x_1,\cdots,x_7,x_8p_2^{-1}\bigr),
\\
\label{yS_M9}
y^{\mathrm{S}}&=\bigl(x_1^{-1},\cdots,x_7^{-1},x_8^{-1}p_3^{-1}\bigr).
\end{align}
At the south pole the fugacities are inverted because of the anti-instantons.
The function $Z^{USp(2m)}(\fq;y;z)$ is the instanton partition function of section \ref{sec_A_M9_formula} at the Coulomb branch parameters $z_i$ (Appendix \ref{app_USp_m}).
In this function the parameters of the $\Omega$-deformation are $q_1=p_1$ and $q_2=p_2p_3$.
The scalar fields of the 5d antisymmetric hypermultiplet have the weights $u_1$ and $u_2$, i.e.~$\kappa=u_1^{-1}$ as in the parameters (\ref{par_B}).
The function $Z^{USp(2m)}$ contains the factor $1/Z^{\mathrm{D0}}$.
Here $Z^{\mathrm{D0}}$ is the contribution (\ref{Z_D0}) of the D0-branes which are not bound to the D4-branes.
Consider the part of $Z^{\mathrm{D0}}$ from the 10d vector multiplet of $E_8$.
With the fugacities $\fq=p_2^{\frac12}$ and $y=y^{\mathrm{N}}$ this part is the sum over the roots of the affine Lie algebra of $E_8$ with positive instanton numbers.
In the same way the factor (\ref{Zextra}) is given by the product over the positive roots of the affine Lie algebras of the 7d gauge groups.
In the index (\ref{grav_M9}) of the supergravity the states of the 10d vector multiplet of $E_8$ with $P\neq0$ come from the factors $1/Z^{\mathrm{D0}}$ at the two poles.
The other parts of the integrand give the states with $P=0$.
Those with $F_8=\pm1$ are the mesons $e_3(\mathbf{p})p_3x_8x_l^{\pm1}$ and $e_3(\mathbf{p})p_2x_8^{-1}x_l^{\pm1}$ with $l\le7$.
These mesons exist only with the flux of the eighth flavor.
Thus the flux completes the adjoint representation $\mathbf{248}$ of $E_8$.

The formula (\ref{B_M9}) has the structure of the formulas (\ref{B_Zk}) and (\ref{B_D}) with two differences.
First, the Cartan part contains $m$ factors and all the holonomies of $USp(2m)$ are integrated over.
Here $m$ is the number of the tensor multiplets of the E-string theory of rank $m$.
Second, the formula contains no 2d chiral fermions.
Instead the fixed circle enters through the flux of the eighth flavor.
Equivalently, the factor of the eighth flavor is the product of two factors.
The first is that of a 5d hypermultiplet without the flux, whose flavor fugacity is that at the north pole, i.e.~$x_8p_2^{-1}$.
The second is $\prod_i\prod_{s=\pm1}\bigl((p_1p_3/p_2)^{\frac12}x_8z_i^s;p_1\bigr)_{\infty}$.
The second factor consists of the modes with $F_8=1$ of complex 2d chiral fermions in the fundamental representation of $USp(2m)$, whose contribution is $\prod_i\prod_{s=\pm1}\theta\bigl((p_3/p_2)^{\frac12}x_8z_i^s\bigr)$.
These are one half of the modes, in accordance with the level $+\frac12$ in section \ref{sec_B_M9_red}.
For $m=1$ the 5d theory is the $SU(2)$ gauge theory with $8$ flavors of the formula (\ref{B_D}) for $\widehat{D}_2$.
The formula (\ref{B_D}) for $\widehat{D}_2$ gives the E-string theory times the free tensor multiplet.
In this formula the 2d chiral fermions couple to the overall $U(1)$.
We use the identity
\begin{align}
\label{tensor_split}
\cI^{\textrm{6d $(1,0)$ tensor}}&=\underbrace{\frac{(p_1;p_1,p_2p_3)_{\infty}(p_2p_3;p_1,p_2p_3)_{\infty}}{(p_1;p_1)_{\infty}}}_{\text{Cartan factor and 2d chiral fermions}}
\nonumber\\
&\quad\times\underbrace{\PE\Bigl[-\frac{p_1+p_2p_3}{(1-p_1)(1-p_2p_3)}\Bigl(\frac{p_2}{1-p_2}+\frac{p_3}{1-p_3}\Bigr)\Bigr]}_{\text{instantons of $U(1)$ at the two poles}}.
\end{align}
By this identity the 2d chiral fermions, one factor of the Cartan part and the instantons of the overall $U(1)$ form the free tensor multiplet.
Hence the formula (\ref{B_D}) for $\widehat{D}_2$ and $m=1$ divided by the index of the free tensor multiplet is an integral over the holonomy of $SU(2)$.
As in the formula (\ref{B_M9}), this integral has a single factor of the Cartan part and no 2d chiral fermions.

The terms of $Z^{USp(2m)}$ with $\fq^{k_{\mathrm{N}}}$ and $\fq^{k_{\mathrm{S}}}$ at the two poles contribute to the terms of the index with $2P=k_{\mathrm{N}}-k_{\mathrm{S}}$.
We remove the free 6d hypermultiplet of the center of mass and evaluate the terms with $k_{\mathrm{N}},k_{\mathrm{S}}\le2$.
We assume that the terms of seven or more instantons at a pole do not start below the degree $8$ (Appendix \ref{app_tests_M5_M9}).
Then the terms with $k_{\mathrm{N}},k_{\mathrm{S}}\le2$ give all the terms of the index with $|P|\le1$ below the degree $14$.
These terms of the formula (\ref{B_M9}) are those of the letters (\ref{M9_letters}) through the degree $11$ for $m=1,2$ and $12$ for $m=3$.
At the degree $12$ the formula gives in addition the letters $-e_3(\mathbf{p})^2\bigl(\chi^{\mathfrak{e}_8}_{\mathbf{3875}}+1\bigr)$ for $m=1$ and $-e_3(\mathbf{p})^2$ for $m=2$.
These are the letters (\ref{M9_letters_2}) at the degree $12$.
The other letters (\ref{M9_letters_2}) start at the degree $14$ for $m=1$ and $15$ for $m=2$.
The formula gives no letters at the degree $13$ for $m=1,2$.
Thus for $m=1$ these terms of the formula are those of the index (\ref{Estring}) of the E-string theory through the degree $13$.
The singlets $-e_3(\mathbf{p})^2$ are the contributions of the relations of the weight $u^4$.
The formula (\ref{B_M9}) gives these singlets with at most two instantons at each pole.
In contrast the formula (\ref{HN_M9}) requires four instantons for them.
The formula (\ref{B_M9}) gives all the letters above with the manifest symmetry $SO(14)\times U(1)\subset E_8$.
In this formula the roots of $E_8$ with $F_8=\pm1$ come from two instantons.
For $m=2,3$ the letters are covariant under $E_8\times SU(2)_L$ and symmetric in $p_i$.
Without the flux or with additional 2d chiral fermions the gauge anomaly does not cancel.
In these cases the integral does not give the letters above.

\subsubsection{Linear quiver gauge theories}
\label{sec_B_M9Z2}
The generator (\ref{P_M9}) commutes with $\mathbb{Z}_2\subset SU(2)_L$.
Hence for the index (\ref{DEF_M9Z2}) the reduction gives the quiver gauge theory of section \ref{sec_neck_M9Z2} on $S^1\times S^4$ (Figure \ref{fig_D6_B}(e)).
We take the $\mathbb{Z}_2$ projection of the formula (\ref{B_M9}).
We first consider $\mathbb{C}^2/\mathbb{Z}_2$ for general $m$ and then $\mathbb{C}^2/\mathbb{Z}_k$ with even $k$ for $m=1$.
We denote the holonomies of $USp(2m_a)\times USp(2m_b)$ by $z^{(a)}_i$ and $z^{(b)}_j$ with $i=1,\cdots,m_a$ and $j=1,\cdots,m_b$.
We propose that the index of $m$ M5-branes on the intersection of the M9-brane and $\mathbb{C}^2/\mathbb{Z}_2$ is
\begin{align}
\label{B_M9Z2}
&\cI^{m\,\mathrm{M5}}_{\mathrm{M9},\mathbb{Z}_2,n}
=\frac{1}{2^{m_a+m_b}m_a!\,m_b!}\oint\prod_{i=1}^{m_a}\frac{dz^{(a)}_i}{2\pi iz^{(a)}_i}\prod_{j=1}^{m_b}\frac{dz^{(b)}_j}{2\pi iz^{(b)}_j}\;
\underbrace{\prod_{\nu}\prod_{l=1}^{n}\prod_{s=\pm1}\frac{1}{(ux_l^{s}z^{\nu};p_1,p_2p_3)_{\infty}}}_{\text{$n$ flavors of $USp(2m_b)$}}
\nonumber\\
&\times\underbrace{\bigl[(p_1;p_1,p_2p_3)_{\infty}(p_2p_3;p_1,p_2p_3)_{\infty}\bigr]^{m_a+m_b}}_{\text{5d vector multiplets, Cartan}}
\;\underbrace{\prod_{\gamma\in\Delta_a\cup\Delta_b}\bigl(z^{\gamma};p_1,p_2p_3\bigr)_{\infty}\bigl(p_1p_2p_3z^{\gamma};p_1,p_2p_3\bigr)_{\infty}}_{\text{5d vector multiplets, roots}}
\nonumber\\
&\times\underbrace{\prod_{\mu}\prod_{l=n+1}^{8}\frac{1}{(up_3^{\delta_{l,8}}x_lz^{\mu};p_1,p_2p_3)_{\infty}(up_2^{\delta_{l,8}}x_l^{-1}z^{\mu};p_1,p_2p_3)_{\infty}}}_{\text{$8-n$ flavors of $USp(2m_a)$}}
\underbrace{\prod_{\mu,\nu}\prod_{c=1,2}\frac{1}{(u_cz^{\mu+\nu};p_1,p_2p_3)_{\infty}}}_{\text{5d bifundamental hypermultiplet}}
\nonumber\\
&\times\underbrace{Z^{USp\times USp}\bigl(\fq^{\mathrm{N}}_a,\fq^{\mathrm{N}}_b;y^{\mathrm{N}};z\bigr)\,Z^{USp\times USp}\bigl(\fq^{\mathrm{S}}_a,\fq^{\mathrm{S}}_b;y^{\mathrm{S}};z\bigr)}_{\text{instantons at the two poles}},
\end{align}
where $u=(p_1p_2p_3)^{\frac12}$ and the contours are the unit circles.
The sets $\Delta_a$ and $\Delta_b$ consist of the roots of $USp(2m_a)$ and $USp(2m_b)$.
The products over $\mu$ and $\nu$ are over the weights of the fundamental representations of these two groups.
For these weights $z^{\mu}$ is $(z^{(a)}_i)^{\pm1}$ and $z^{\nu}$ is $(z^{(b)}_j)^{\pm1}$.
The ranks obey the relation (\ref{rank_M9Z2}).
The instanton fugacities of the two gauge groups at the north and south poles are
\begin{align}
\label{q_M9Z2_Na}
\fq^{\mathrm{N}}_a&=p_2^{\frac12}\alpha^{-1},
\\
\label{q_M9Z2_Nb}
\fq^{\mathrm{N}}_b&=\alpha,
\\
\label{q_M9Z2_Sa}
\fq^{\mathrm{S}}_a&=p_3^{\frac12}\alpha,
\\
\label{q_M9Z2_Sb}
\fq^{\mathrm{S}}_b&=\alpha^{-1}.
\end{align}
The fugacities $y^{\mathrm{N}}$ and $y^{\mathrm{S}}$ of the flavors are given by the relations (\ref{yN_M9}) and (\ref{yS_M9}).
The products $\fq^{\mathrm{N}}_a\fq^{\mathrm{N}}_b$ and $\fq^{\mathrm{S}}_a\fq^{\mathrm{S}}_b$ are the instanton fugacities $p_2^{\frac12}$ and $p_3^{\frac12}$ of the formula (\ref{B_M9}).
The eighth flavor couples to $USp(2m_a)$ with the flux of the formula (\ref{B_M9}).
The fractional instantons of this gauge group carry the momentum $P$.
Hence the gauge anomaly cancels without 2d chiral fermions, as for the M9-brane.
The fugacity $\alpha$ of $SU(2)_{\alpha}$ is that of the fractional instantons of $USp(2m_b)$.
The Cartan part contains $m_a+m_b$ factors.
The function $Z^{USp\times USp}$ is a ratio (Appendix \ref{app_USp_Z2}).
Its numerator is the index of the $\mathbb{Z}_2$ projection of the quantum mechanics of the D0-branes.
Its denominator is the contribution of the D0-branes which are not bound to the D4-branes.
In the terms with at most one instanton of each gauge group it is the $\mathbb{Z}_2$ projection of the contribution of the 10d vector multiplet of $E_8$ to the factor (\ref{Z_D0}).
The gauge group of this quantum mechanics is $O(k_a)\times O(k_b)$ for $k_a$ and $k_b$ fractional D0-branes of the two types.
In the projected contribution of this 10d vector multiplet the parts of $\mathbf{128}$ on which the holonomy (\ref{rho_n}) is $\rho_{\infty}=\pm1$ are multiplied by the even and odd functions on $\mathbb{C}^2$.

The terms of $Z^{USp\times USp}$ with the instanton numbers $(k_a,k_b)$ at the north pole and $(k'_a,k'_b)$ at the south pole contribute to the terms of the index with $2P=k_a-k'_a$ and $2(P+F_{\alpha})=k_b-k'_b$.
We evaluate the terms with at most one instanton of each gauge group at each pole.
We assume that the terms with four or more instantons of a gauge group at a pole do not start below the degree $6$ (Appendix \ref{app_tests_M5_M9Z}).
Then for $m_a,m_b\ge1$ the evaluated terms give all the terms with $2P$ and $2(P+F_{\alpha})$ in $\{0,\pm1\}$ below the degree $12$.
These terms of the formula (\ref{B_M9Z2}) are those of
\begin{align}
\label{M9Z2_PE}
\cI^{m\,\mathrm{M5}}_{\mathrm{M9},\mathbb{Z}_2,n}&=\PE\left[\frac{N^{(m)}_{n}}{(1-p_1)(1-p_2)(1-p_3)}+\mathcal{O}(\varepsilon^{12})\right]
\end{align}
with
\begin{align}
\label{N_4_1}
N^{(1)}_{4}&=e_3\chi^{\mathfrak{so}(20)}_{\mathbf{190}}+e_1e_3+u^3\chi^{\mathfrak{so}(20)}_{\mathbf{512}},
\\
\label{N_4_2}
N^{(2)}_{4}&=e_3\bigl(\chi^{\rho_{\infty}}_{\mathbf{120}}+\chi_{\mathbf{3}}(v)+\chi_{\mathbf{3}}(\alpha)\bigr)+e_1e_3+u^3\bigl(\chi^{\rho_{\infty}}_{\mathbf{128}}\chi_{\mathbf{2}}(v)+\chi^{\rho_{\infty}}_{\mathbf{16}}\chi_{\mathbf{3}}(v)\chi_{\mathbf{2}}(\alpha)\bigr),
\\
\label{N_2_2}
N^{(2)}_{2}&=e_3\bigl(\chi^{\mathfrak{e}_7}_{\mathbf{133}}+\chi^{\mathfrak{so}(7)}_{\mathbf{21}}\bigr)+e_1e_3+u^3\chi^{\mathfrak{e}_7}_{\mathbf{56}}\chi^{\mathfrak{so}(7)}_{\mathbf{8}},
\\
\label{N_0_3}
N^{(3)}_{0}&=e_3\bigl(\chi^{\mathfrak{e}_8}_{\mathbf{248}}+\chi^{\mathfrak{g}_2}_{\mathbf{14}}\bigr)+e_1e_3,
\end{align}
where $e_i=e_i(\mathbf{p})$.
For $n=6$ and $m=2$ the terms are those with $N^{(2)}_2$ in which the roles of $(x_1,x_2)$ and $(x_7,x_8)$ are exchanged.
Here $\chi_{\mathbf{j}}(\alpha)$ and $\chi_{\mathbf{j}}(v)$ with $v=(u_2/u_1)^{\frac12}$ are the characters of the representations of $SU(2)_{\alpha}$ and $SU(2)_L$ of the dimension $j$.
Hence $h_j=u^j\chi_{\mathbf{j+1}}(v)$ for the functions (\ref{h_j}).
For $n=4$ the four flavors of $USp(2m_a)$ have the fugacities $x_a$ and those of $USp(2m_b)$ have the fugacities $x_b$ of the characters (\ref{chi_rho_16})--(\ref{chi_rho_128p}) of $Spin(16)/\mathbb{Z}_2$.
The group $SO(20)$ contains $Spin(16)/\mathbb{Z}_2\times SU(2)_L\times SU(2)_{\alpha}$.
The characters of $SO(20)$ decompose as
\begin{align}
\label{SO20_rho_190}
\chi^{\mathfrak{so}(20)}_{\mathbf{190}}&=\chi^{\rho_{\infty}}_{\mathbf{120}}+\chi_{\mathbf{3}}(v)+\chi_{\mathbf{3}}(\alpha)+\chi^{\rho_{\infty}}_{\mathbf{16}}\chi_{\mathbf{2}}(v)\chi_{\mathbf{2}}(\alpha),
\\
\label{SO20_rho_512}
\chi^{\mathfrak{so}(20)}_{\mathbf{512}}&=\chi^{\rho_{\infty}}_{\mathbf{128}}\chi_{\mathbf{2}}(v)+\chi^{\rho_{\infty}}_{\mathbf{128}'}\chi_{\mathbf{2}}(\alpha).
\end{align}
For $n=2$ the group $SO(7)$ contains $SU(2)_+\times SU(2)_{\alpha}\times SU(2)_L$ with the fugacity $x_+=(x_1x_2)^{\frac12}$ of $SU(2)_+$.
Its characters are
\begin{align}
\label{SO7_21}
\chi^{\mathfrak{so}(7)}_{\mathbf{21}}&=\chi_{\mathbf{3}}(x_+)+\chi_{\mathbf{3}}(\alpha)+\chi_{\mathbf{3}}(v)+\chi_{\mathbf{2}}(x_+)\chi_{\mathbf{2}}(\alpha)\chi_{\mathbf{3}}(v),
\\
\label{SO7_8}
\chi^{\mathfrak{so}(7)}_{\mathbf{8}}&=\bigl(\chi_{\mathbf{2}}(x_+)+\chi_{\mathbf{2}}(\alpha)\bigr)\chi_{\mathbf{2}}(v).
\end{align}
For $n=0$ the group $G_2$ contains $SU(2)_{\alpha}\times SU(2)_L$.
The character of the adjoint representation of $G_2$ is
\begin{align}
\label{G2_14}
\chi^{\mathfrak{g}_2}_{\mathbf{14}}&=\chi_{\mathbf{3}}(\alpha)+\chi_{\mathbf{3}}(v)+\chi_{\mathbf{2}}(\alpha)\chi_{\mathbf{4}}(v).
\end{align}

In the letters with $e_3(\mathbf{p})$ the evaluated terms do not distinguish $\chi_{\mathbf{3}}(\alpha)$ from $1$.
We take $\chi_{\mathbf{3}}(\alpha)$, as required by the symmetry $SU(2)_{\alpha}$.
At the degree $6$ the terms with two instantons of $USp(2m_b)$ at a pole confirm this choice (Appendix \ref{app_USp_Z2}).
The letters (\ref{N_4_1})--(\ref{N_0_3}) are symmetric in $p_i$.
They are covariant under $SO(20)$ for $n=4$ and $m=1$, under $E_7\times SO(7)$ for $n=2,6$ and $m=2$ and under $E_8\times G_2$ for $n=0$ and $m=3$.
These groups contain the centralizer of $\rho_{\infty}$, $SU(2)_{\alpha}$ and $SU(2)_L$.
These are the flavor symmetries of the 6d theories for these holonomies \cite{Mekareeya:2017jgc,DelZotto:2014hpa}.
For $n=4$ and $m=1$ the function (\ref{M9Z2_PE}) is the index (\ref{SO4k}) for $k=5$ of the minimal conformal matter of type $(D_5,D_5)$ without the free tensor multiplet, in accordance with the relation (\ref{m1_M9Z2N}).
The formula (\ref{B_D}) gives this index through the degree $12$ with the manifest symmetry $SO(10)\times SO(10)$.
The two formulas agree in these terms through the degree $11$.
The letters (\ref{N_4_1}), (\ref{N_4_2}) and (\ref{N_2_2}) are also those of the closed forms (\ref{M9Z2_closed_4}) and (\ref{M9Z2_closed_2}) of the Higgsed Nekrasov partition function through this degree.
For $n=2$ and $n=6$ the eighth flavor with the flux couples to the gauge groups with six and with two flavors.
The formula (\ref{B_M9Z2}) gives the same letters for the two holonomies.
Only the terms with at most one instanton of each gauge group at each pole contribute to these two agreements.
These terms do not depend on any prescription.
The letters of the weight $u^2$ are the contributions of the moment map operators of the flavor symmetries with $e_3(\mathbf{p})\chi_{\mathbf{3}}(v)=h_2$.
The letter $e_1(\mathbf{p})e_3(\mathbf{p})$ is the contribution of the stress tensor multiplet.
The letters $u^3\chi^{\rho_{\infty}}_{\mathbf{16}}\chi_{\mathbf{3}}(v)\chi_{\mathbf{2}}(\alpha)$ for $m=2$ and $e_3(\mathbf{p})\chi^{\rho_{\infty}}_{\mathbf{16}}\chi_{\mathbf{2}}(v)\chi_{\mathbf{2}}(\alpha)$ in the decomposition (\ref{SO20_rho_190}) for $m=1$ come from the fractional instantons.
The D0-D8 strings of these instantons give the spinor representations $\mathbf{8}_s$ of the two groups $SO(8)$.
The terms with $|P|\ge1$ or $|P+F_{\alpha}|\ge1$ require the terms of $Z^{USp\times USp}$ with two instantons of one of the gauge groups.

When one of the gauge groups is empty, all the numbers of its fractional instantons enter the terms below the degree $12$.
For $(n,m)=(2,1)$ and $(0,2)$ with $m_b=0$ we take the terms of these fractional instantons by the prescription of Appendix \ref{app_USp_Z2}.
The letters $e_3(\mathbf{p})\chi_{\mathbf{3}}(\alpha)$ and $e_3(\mathbf{p})\chi^{\mathfrak{e}_7}_{\mathbf{56}}\chi_{\mathbf{2}}(\alpha)$ below depend on this prescription.
For $n=2$ the closed form (\ref{M9Z2_closed_2}) of the Higgsed Nekrasov partition function with $m=1$ confirms these letters.
With these terms the formula (\ref{B_M9Z2}) gives the terms with $|2P|\le1$ and $|2(P+F_{\alpha})|\le2$ through the degree $8$.
The letters of these terms are
\begin{align}
\label{N_2_1}
N^{(1)}_{2}&=u\chi_{\mathbf{2}}(x_+)\chi_{\mathbf{2}}(v)\chi_{\mathbf{2}}(\alpha)+e_3\bigl(\chi^{\mathfrak{e}_7}_{\mathbf{133}}+\chi_{\mathbf{3}}(\alpha)+\chi^{\mathfrak{e}_7}_{\mathbf{56}}\chi_{\mathbf{2}}(\alpha)\bigr)+e_1e_3+\mathcal{O}(\varepsilon^{9}),
\\
\label{N_0_2}
N^{(2)}_{0}&=u\chi_{\mathbf{2}}(\alpha)\chi_{\mathbf{3}}(v)+e_3\bigl(\chi^{\mathfrak{e}_8}_{\mathbf{248}}+\chi_{\mathbf{3}}(\alpha)\bigr)+e_1e_3+\mathcal{O}(\varepsilon^{9}),
\end{align}
where $e_i=e_i(\mathbf{p})$.
For $n=2$ the second term is $e_3(\mathbf{p})$ times the character of $(\mathbf{133},\mathbf{1})+(\mathbf{1},\mathbf{3})+(\mathbf{56},\mathbf{2})$ of $E_7\times SU(2)_{\alpha}$, i.e.~of $\mathbf{248}$ of a group $E_8$ which contains $E_7\times SU(2)_{\alpha}$.
Hence the moment map operators form the adjoint representation of this $E_8$.
This group differs from the group $E_8$ of the M9-brane.
The letters of the degree $3$ are those of the free 6d hypermultiplets in the doublets of $SU(2)_+$ and $SU(2)_{\alpha}$.
For $n=0$ the letters are covariant under $E_8\times SU(2)_{\alpha}$.

For $\mathbb{C}^2/\mathbb{Z}_k$ with even $k$ and $m=1$ the gauge groups of the linear quiver of section \ref{sec_neck_M9Z2} are $USp(2)$.
The $\mathbb{Z}_k$ projection of the formula (\ref{B_M9}) extends the formula (\ref{B_M9Z2}) to this quiver.
We denote the holonomies of the gauge groups by $z_j$ with $j=0,\cdots,\frac k2$.
The gauge group with $j=0$ is that with the eighth flavor.
We propose that the index of one M5-brane on the intersection of the M9-brane and $\mathbb{C}^2/\mathbb{Z}_k$ with the holonomy given by the element (\ref{rho_n}) with $n=4$ is
\begin{align}
\label{B_M9Z2N}
&\cI^{1\,\mathrm{M5}}_{\mathrm{M9},\mathbb{Z}_k,4}
=\frac{1}{2^{\frac k2+1}}\oint\prod_{j=0}^{k/2}\frac{dz_j}{2\pi iz_j}
\underbrace{\bigl[(p_1;p_1,p_2p_3)_{\infty}(p_2p_3;p_1,p_2p_3)_{\infty}\bigr]^{\frac k2+1}}_{\text{5d vector multiplets, Cartan}}
\nonumber\\*
&\times\underbrace{\prod_{j=0}^{k/2}\prod_{s=\pm1}\bigl(z_j^{2s};p_1,p_2p_3\bigr)_{\infty}\bigl(p_1p_2p_3z_j^{2s};p_1,p_2p_3\bigr)_{\infty}}_{\text{5d vector multiplets, roots}}
\;\underbrace{\prod_{j=1}^{k/2}\prod_{s,s',s''=\pm1}\frac{1}{\bigl(u\mu_j^{s''}z_{j-1}^{s}z_j^{s'};p_1,p_2p_3\bigr)_{\infty}}}_{\text{5d bifundamental hypermultiplets}}
\nonumber\\
&\times\underbrace{\prod_{l=5}^{8}\prod_{s=\pm1}\frac{1}{(up_3^{\delta_{l,8}}x_lz_0^{s};p_1,p_2p_3)_{\infty}(up_2^{\delta_{l,8}}x_l^{-1}z_0^{s};p_1,p_2p_3)_{\infty}}}_{\text{four flavors of the first gauge group}}
\;\underbrace{\prod_{l=1}^{4}\prod_{s,s'=\pm1}\frac{1}{(ux_l^{s'}z_{k/2}^{s};p_1,p_2p_3)_{\infty}}}_{\text{four flavors of the last gauge group}}
\nonumber\\*
&\times\underbrace{Z^{USp(2)^{\frac k2+1}}\bigl(\fq^{\mathrm{N}};y^{\mathrm{N}};z\bigr)\,Z^{USp(2)^{\frac k2+1}}\bigl(\fq^{\mathrm{S}};y^{\mathrm{S}};z\bigr)}_{\text{instantons at the two poles}}.
\end{align}
We write the fugacities of $SU(k)_{\alpha}$ as
\begin{align}
\label{alpha_Z2N_odd}
\alpha_{2j-1}&=\tau_j\beta_j,
\\
\label{alpha_Z2N_even}
\alpha_{2j}&=\tau_j^{-1}\beta_j
\end{align}
with $j=1,\cdots,\frac k2$ and $\prod_j\beta_j=1$.
The masses of the 5d bifundamental hypermultiplets are
\begin{align}
\label{mu_Z2N}
\mu_j&=v\beta_j,
\end{align}
where $v=(u_2/u_1)^{\frac12}$ is the fugacity of $U(1)_L$.
The fugacities $\beta_j$ combine the $U(1)$ flavor symmetries of the 5d bifundamental hypermultiplets with the frozen $U(1)$ factors.
The instanton fugacities of the gauge groups at the north and south poles are
\begin{align}
\label{q_Z2N_N}
\fq^{\mathrm{N}}_j&=\frac{\tau_j}{\tau_{j+1}}\quad\text{with }\tau_0=p_2^{\frac12},
\\
\label{q_Z2N_S}
\fq^{\mathrm{S}}_j&=\frac{\tau_{j+1}}{\tau_j}\quad\text{with }\tau_0=p_3^{-\frac12},
\end{align}
where $\tau_{\frac k2+1}=1$.
The products of these fugacities over $j$ are the instanton fugacities $p_2^{\frac12}$ and $p_3^{\frac12}$ of the formula (\ref{B_M9}).
For $k=2$ the formula (\ref{B_M9Z2N}) with $\beta_1=1$ is the formula (\ref{B_M9Z2}) with $n=4$ and $m=1$.
The function $Z^{USp(2)^{\frac k2+1}}$ is the index of the $\mathbb{Z}_k$ projection of the quantum mechanics of the D0-branes divided by the contribution of the D0-branes which are not bound to the D4-branes.
Appendix \ref{app_USp_Z2N} gives its terms for one instanton of each of several adjacent gauge groups.

We again evaluate the terms with at most one instanton of each gauge group at each pole.
Here we assume that the terms with two or more instantons of a gauge group at a pole do not start below the degree $6$.
Then the evaluated terms give all the terms of the index below the degree $12$ whose charges under the fugacities (\ref{q_Z2N_N}) are $0$ or $\pm1$.
For $k=4,6$ these terms are those of
\begin{align}
\label{SO4N16_PE}
\cI^{1\,\mathrm{M5}}_{\mathrm{M9},\mathbb{Z}_k,4}&=\PE\left[\frac{e_3(\mathbf{p})\chi^{\mathfrak{so}(2k+16)}_{\mathrm{adj}}+e_1(\mathbf{p})e_3(\mathbf{p})}{(1-p_1)(1-p_2)(1-p_3)}+\mathcal{O}(\varepsilon^{12})\right],
\end{align}
with the character (\ref{SO4N16_adj}).
The letters are the contributions of the moment map operators of $SO(2k+16)$ and of the stress tensor multiplet.
The Higgsed Nekrasov partition function gives the same letters in the expansion (\ref{m1_M9Zk}).
The group $SO(2k+16)$ is the flavor symmetry of the minimal conformal matter of type $(D_{\frac k2+4},D_{\frac k2+4})$ \cite{DelZotto:2014hpa,Hayashi:2015fsa}.
For $k=2$ the character (\ref{SO4N16_adj}) is the decomposition (\ref{SO20_rho_190}).
For $k\ge4$ part of these letters, e.g.~$e_3(\mathbf{p})\chi_{\mathbf{8}_s}(x_a)\chi_{\mathbf{8}_s}(x_b)$ in $e_3(\mathbf{p})\chi^{\rho_{\infty}}_{\mathbf{120}}$, comes from the terms (\ref{Z_Z2N_range}) of the instantons of several gauge groups.
We give these terms in Appendix \ref{app_USp_Z2N}.
The formula (\ref{B_D}) for $\widehat{D}_{\frac k2+2}$ does not need these terms.
For $\widehat{D}_4$ and $\widehat{D}_5$, i.e.~for $k=4,6$ here, it gives the same letters in the expansion (\ref{SO4k}) through the degree $11$ for all the charges.
The vector representation of $SO(2k+16)$ has the weights of $\chi^{\rho_{\infty}}_{\mathbf{16}}$ and $\tau_j^{\pm1}\mu_j^{\pm1}$.
Hence the instanton fugacities and the masses of the 5d bifundamental hypermultiplets combine into the Cartan generators of $SO(2k)\subset SO(2k+16)$.

\subsection{Orbifolds with a reflection}
\label{sec_B_refl}
We extend the 5d Coulomb branch integral to all the orbifolds with a reflection of section \ref{sec_M5_index}.
We first describe the reduction (section \ref{sec_B_refl_red}).
We then propose the formula for the M5-branes on the intersections of the M9-brane and $\mathbb{C}^2/\Gamma$ (section \ref{sec_B_refl_M9}).
We also propose the formula for the M5-branes at the fixed points of $(\mathbb{C}^2\times\mathbb{R})/\widetilde{\Gamma}$ (section \ref{sec_B_refl_fix}).
Both formulas use the 5d orthosymplectic quiver gauge theories of section \ref{sec_neck_refl}.

\subsubsection{Type IIA reduction for the orbifolds with a reflection}
\label{sec_B_refl_red}
The circle generated by $J_{34}-J_{56}$ rotates no direction of $\mathbb{C}^2\times\mathbb{R}$.
Hence the circle commutes with all the elements of the orbifold groups, including those which reflect $\mathbb{R}$.
The reduction along this circle to type IIA string theory gives D4-branes on $S^1\times S^4$ at the fixed point of an orientifold of $(\mathbb{C}^2/\Gamma)\times\mathbb{R}$ (section \ref{sec_neck_refl}).
On the covering space the D6-brane fills $\mathbb{C}^2\times\mathbb{R}$ as in section \ref{sec_B_red_G}.

For the intersection of the M9-brane and $\mathbb{C}^2/\Gamma$ the D4-branes lie on the intersection of $\mathbb{C}^2/\Gamma$ and the O8-plane with the eight D8-branes.
Figure \ref{fig_D6_B}(e) shows the case $\Gamma=\mathbb{Z}_2$.
The Wilson line is that of section \ref{sec_B_M9_red}, i.e.~the circle is generated by the charge (\ref{P_M9}).
This charge commutes with $\Gamma$, since $\Gamma$ acts trivially on the eighth flavor.
Hence the eighth flavor has a unit flux, and the D6-brane ends on the D8-brane of this flavor as for the M9-brane.
The gauge anomaly on the fixed circle then cancels as in section \ref{sec_B_M9_red}.

For $(\mathbb{C}^2\times\mathbb{R})/\widetilde{\Gamma}$ the elements outside $\Gamma$ fix only the origin of $\mathbb{C}^2\times\mathbb{R}$.
Hence the orientifold plane extends only along the directions of the D4-branes (Table \ref{tab_IIA_B} and Figure \ref{fig_D6_B}(f)).
For $(\mathbb{Z}_2,\mathbb{Z}_1)$ this orientifold plane is the O4$^-$-plane.
There are no D8-branes and no Wilson line.
Hence the momentum along the circle is $P=J_{34}-J_{56}$.
The D6-brane passes through the orientifold plane and crosses the D4-branes.

The orientifold projection explains the difference between the two cases.
On the O8-plane the D6-brane ends on a D8-brane, whereas for $(\mathbb{C}^2\times\mathbb{R})/\widetilde{\Gamma}$ it crosses the D4-branes.
The D4-D6 strings have eight directions with the Neumann boundary condition at one end and the Dirichlet boundary condition at the other.
The strings between the D1-branes and the D9-branes of type I string theory also have eight such directions.
In this case the orientifold projection gives gauge groups of the same type on the two kinds of D-branes \cite{Gimon:1996rq}.
Hence D6-branes which cross the orientifold plane in the representation $\mathcal{R}_I$ of $\Gamma$ have a gauge group of the same type as the D4-branes at the node $I$.
A single D6-brane is in a one-dimensional representation of $\Gamma$.
This D6-brane is allowed only for the type $SO(N)$, since the types $USp(2N)$ and $U(N)$ need at least two D6-branes on the covering space.
For the intersection of the M9-brane and $\mathbb{C}^2/\Gamma$ the nodes of the one-dimensional representations carry the gauge groups $USp(2N)$ or $U(N)$ (section \ref{sec_neck_refl}).
Hence the single D6-brane cannot cross the O8-plane, as for the M9-brane in section \ref{sec_A_M9}.
For $(\mathbb{C}^2\times\mathbb{R})/\widetilde{\Gamma}$ the node of the trivial representation carries the gauge group $SO(2m)$.
Hence the single D6-brane can cross the orientifold plane in the trivial representation.
The other one-dimensional representations whose nodes carry the gauge group $SO(2m)$ are related to the trivial representation by the symmetries of the quiver.

As in section \ref{sec_B_red_G} the D4-D6 strings give 2d chiral fermions only at the node of the representation of the D6-brane, which is here the trivial representation.
The orientifold projection identifies the strings of the two orientations.
Hence there are $2m$ real 2d chiral fermions in the vector representation of $SO(2m)$.
They form the current algebra of $SO(2m)$ at level one.
An instanton of this gauge group has $P=1$.
Hence these fermions cancel the gauge anomaly which the D6-brane induces.

\subsubsection{\texorpdfstring{Orthosymplectic quivers for the M9-brane and $\mathbb{C}^2/\Gamma$}{Orthosymplectic quivers for the M9-brane and C2/Gamma}}
\label{sec_B_refl_M9}
For the M5-branes on the intersection of the M9-brane and $\mathbb{C}^2/\Gamma$ the reduction gives the 5d orthosymplectic quiver gauge theory of section \ref{sec_neck_refl} on $S^1\times S^4$.
The node of the trivial representation of $\Gamma$ carries the gauge group $USp(2m)$.
The eight flavors from the D8-branes couple to the nodes according to the holonomy $\rho_{\infty}$.
The eighth flavor couples to $USp(2m)$.
We denote by $z$ the holonomies of the gauge group and by $z^{\lambda}$ the monomial of $z$ for a weight $\lambda$ of the gauge group.
The holonomies of the $U(1)$ factors of the unitary gauge groups are not integrated over.
They are fixed by the fugacities $a$ of $G$, by $v$ and by the fugacities $x_l$ of the flavors through the relation (\ref{roots_refl}).
We denote by $r_5$ the number of the other holonomies, i.e.~the rank of the gauge group without these factors.
We propose that the index of $m$ M5-branes on this intersection is
\begin{align}
\label{B_M9G}
&\cI^{m\,\mathrm{M5}}_{\mathrm{M9},\Gamma,\rho_{\infty}}=\frac{1}{|W|}\oint\prod_{i=1}^{r_5}\frac{dz_i}{2\pi iz_i}\;
\underbrace{\prod_{l=1}^8\prod_{\mu\in\mathrm{fund}_l}\frac{1}{(up_3^{\delta_{l,8}}x_lz^{\mu};p_1,p_2p_3)_{\infty}(up_2^{\delta_{l,8}}x_l^{-1}z^{-\mu};p_1,p_2p_3)_{\infty}}}_{\text{5d fundamental hypermultiplets}}
\nonumber\\
&\times\underbrace{\prod_{\gamma\in\Delta}\bigl(z^{\gamma};p_1,p_2p_3\bigr)_{\infty}\bigl(p_1p_2p_3z^{\gamma};p_1,p_2p_3\bigr)_{\infty}}_{\text{5d vector multiplets, roots}}\;
\underbrace{\prod_{\lambda}\frac{1}{\bigl(w_{\lambda}z^{\lambda};p_1,p_2p_3\bigr)_{\infty}}}_{\text{5d bifundamental and antisymmetric hypermultiplets}}
\nonumber\\
&\times\underbrace{\bigl[(p_1;p_1,p_2p_3)_{\infty}(p_2p_3;p_1,p_2p_3)_{\infty}\bigr]^{r_5}}_{\text{5d vector multiplets, Cartan}}\;
\underbrace{\frac{Z^{\mathrm{QM}}(\fq^{\mathrm{N}};z)}{Z^{\mathrm{D0}}(\fq^{\mathrm{N}})}\,\frac{Z^{\mathrm{QM}}(\fq^{\mathrm{S}};z^{-1})}{Z^{\mathrm{D0}}(\fq^{\mathrm{S}})}}_{\text{instantons at the two poles}},
\end{align}
where $u=(p_1p_2p_3)^{\frac12}$ and the contours are the unit circles.
Here $|W|$ is the order of the Weyl group and $\Delta$ is the set of the roots of the gauge group.
The product over $\lambda$ is over the components of the two scalar fields of the 5d bifundamental and antisymmetric hypermultiplets.
A component of the gauge weight $\lambda$ has the weight $w_{\lambda}z^{\lambda}$, where $w_{\lambda}$ is $u_1$ or $u_2$.
Both $u_1$ and $u_2$ are $u$ when there is no fugacity of $SU(2)_L$.
A 5d half-hypermultiplet contributes one half of the components of a hypermultiplet.
The set $\mathrm{fund}_l$ consists of the gauge weights of the components of the $l$-th flavor with the fugacity $x_l$.
For a flavor of $USp(2N)$ these are the $2N$ weights of the fundamental representation.
For a flavor of $SO(N)$ they are the $N$ weights of the vector representation.
For a flavor of $U(N)$ they are the $N$ weights of the fundamental or of the anti-fundamental representation.
When the representation $\mathcal{R}_I$ of a node has the dimension $d_I\ge2$, one flavor of this node corresponds to $d_I$ of the eight flavors with equal fugacities.
It appears only once in the product over $l$.
As in the formula (\ref{B_M9}) the eighth flavor has a unit flux, and there are no 2d chiral fermions.

The function $Z^{\mathrm{QM}}$ is the index of the quantum mechanics of the fractional D0-branes on the D4-branes (Appendix \ref{app_refl}).
At the south pole the holonomies and the fugacities other than $p_i$ are inverted because of the anti-instantons.
For $n$ instantons of $SO(N)$, $USp(2N)$ and $U(N)$ the gauge group of this quantum mechanics is $USp(2n)$, $O(n)$ and $U(n)$, respectively.
The function $Z^{\mathrm{D0}}$ is the contribution of the D0-branes which are not bound to the D4-branes.
This function contains the contribution of a single 7d vector multiplet of $G$, since the reflection identifies the two halves of the singular locus.
In contrast the factor (\ref{Zextra_D}) for $\mathbb{C}^2/\Gamma$ contains the contributions of the 7d vector multiplets of $G_a$ and $G_b$.
The function $Z^{\mathrm{D0}}$ also contains the contribution of the D0-branes which move away from the D4-branes along $\mathbb{R}$ and that of the states of the 10d vector multiplet of $E_8$ which are invariant under $\Gamma$.
Since these D0-branes are not bound to the D4-branes, $Z^{\mathrm{D0}}$ does not depend on $m$.
We determine $Z^{\mathrm{D0}}$ from the large $m$ limit in section \ref{sec_B_largem_D0}.
For the M9-brane without a singularity it is the factor (\ref{Z_D0}) of \cite{Hwang:2014uwa}.
The instanton fugacities at the two poles are given by $p_2$, $p_3$ and $a$ through the affine simple roots of $G$, as in the relations (\ref{roots_D}) (Appendix \ref{app_refl}).
For $\Gamma=\mathbb{Z}_1$, $\mathbb{Z}_2$ and $\mathbb{Z}_k$ with even $k$ the formula (\ref{B_M9G}) gives the formulas (\ref{B_M9}), (\ref{B_M9Z2}) and (\ref{B_M9Z2N}).

We evaluate the formula (\ref{B_M9G}) for $\Gamma=\mathbb{Z}_3$ and the holonomy $\rho_{\infty}$ whose centralizer in $E_8$ is locally $SO(14)\times U(1)$.
We take the holonomy (\ref{rho_xi}) with $\xi=(1^4,0^4)$.
Hence the first four flavors have the charges $\pm1$ under $\mathbb{Z}_3$, and the other four are neutral.
We take $m=2$.
The 5d theory is the $USp(4)\times SU(4)$ gauge theory with a bifundamental hypermultiplet, an antisymmetric hypermultiplet of $SU(4)$ and four flavors of each gauge group.
The 6d theory has two tensor multiplets with the gauge algebras $\mathfrak{usp}(2)$ and $\mathfrak{su}(3)$ on the tensor branch \cite{Heckman:2015bfa,Mekareeya:2017jgc}.
Its flavor symmetry is $SO(14)\times SU(4)\times U(1)$, where $SU(4)\times U(1)$ contains $SU(3)\times U(1)_L$ and the factor $U(1)$ of the centralizer of $\rho_{\infty}$.
Through the degree $11$ the terms of the formula (\ref{B_M9G}) with $|P|\le1$ (Table \ref{tab_tests_refl}) are those of
\begin{align}
\label{refl_M9Z3}
\cI^{2\,\mathrm{M5}}_{\mathrm{M9},\mathbb{Z}_3,\rho_{\infty}}&=\PE\left[\frac{e_3(\mathbf{p})\bigl(\chi^{\mathfrak{so}(14)}_{\mathbf{91}}+\chi^{\mathfrak{su}(4)}_{\mathbf{15}}+1\bigr)+e_1(\mathbf{p})e_3(\mathbf{p})+e_3(\mathbf{p})^{\frac32}\chi_{\frac32}}{(1-p_1)(1-p_2)(1-p_3)}+\mathcal{O}(\varepsilon^{12})\right].
\end{align}
The function $\chi_{\frac32}$ is
\begin{align}
\label{chi32_M9Z3}
\chi_{\frac32}&=vs\bigl(\chi_{\mathbf{14}}\chi_{\mathbf{4}}+\chi_{\bar{\mathbf{4}}}+\chi_{\overline{\mathbf{64}}}\bigr)+(vs)^{-1}\bigl(\chi_{\mathbf{14}}\chi_{\bar{\mathbf{4}}}+\chi_{\mathbf{4}}+\chi_{\mathbf{64}}\bigr)
\end{align}
with $s=(x_1x_2x_3x_4)^{\frac14}$, where the representations are those of $SO(14)$ and $SU(4)$.
The representation $\mathbf{4}$ has the weights $v^{\frac23}s^{-\frac13}\alpha_A$ with $A=1,2,3$ and $v^{-2}s$.
The representation $\mathbf{14}$ has the weights $s^{-2}x_ix_j$ with $i<j\le4$ and $\prod_{l=5}^8x_l^{\pm\frac12}$ with an even number of the minus signs.
The representation $\mathbf{64}$ has the weights $sx_i^{-1}x_j^{\pm1}$ with $i\le4<j$ and $s^{-1}x_i\prod_{l=5}^8x_l^{\pm\frac12}$ with $i\le4$ and an odd number of the minus signs.
After the exchange of $x_4$ and $x_8$, which relates this vector $\xi$ to that of Table \ref{tab_M9Zk}, these letters are those of the Higgsed Nekrasov partition function in the expansion (\ref{m2_M9Zk}).
Section \ref{sec_A_M9Zk_prop} describes their operators on the tensor branch.

For $\Gamma=\widehat{D}_2$ with $m=1$ we consider the holonomy for which $\mathbf{16}$ consists of four copies of each one-dimensional representation of $\widehat{D}_2$.
The 5d theory is the $SO(8)\times USp(2)^4$ gauge theory with two flavors of each $USp(2)$.
The perturbative part agrees through the degree $11$ with the contribution of the states with $P=0$ which are neutral under the flavor symmetry $G=SO(8)$ to the index of the supergravity (section \ref{sec_B_largem}).
The term with one instanton of the 5d gauge group $SO(8)$ gives the contribution of a W-boson of the 7d gauge group $G=SO(8)$.

\subsubsection{\texorpdfstring{Orthosymplectic quivers for $(\mathbb{C}^2\times\mathbb{R})/\widetilde{\Gamma}$}{Orthosymplectic quivers for (C2xR)/tildeGamma}}
\label{sec_B_refl_fix}
For the M5-branes at the fixed point of $(\mathbb{C}^2\times\mathbb{R})/\widetilde{\Gamma}$ the reduction gives the 5d orthosymplectic quiver gauge theories of Figure \ref{fig_quiver_refl} on $S^1\times S^4$.
The node of the trivial representation of $\Gamma$ carries the gauge group $SO(2m)$.
We denote its holonomies by $z^{(0)}_i$ with $i=1,\cdots,m$.
We propose that the index (\ref{DEF_refl}) is
\begin{align}
\label{B_refl}
&\cI^{m\,\mathrm{M5}}_{\widetilde{\Gamma},\Gamma}=\frac{1}{|W|}\oint\prod_{i=1}^{r_5}\frac{dz_i}{2\pi iz_i}\;
\underbrace{\bigl[(p_1;p_1,p_2p_3)_{\infty}(p_2p_3;p_1,p_2p_3)_{\infty}\bigr]^{r_5}}_{\text{5d vector multiplets, Cartan}}
\nonumber\\
&\times\underbrace{\prod_{\gamma\in\Delta}\bigl(z^{\gamma};p_1,p_2p_3\bigr)_{\infty}\bigl(p_1p_2p_3z^{\gamma};p_1,p_2p_3\bigr)_{\infty}}_{\text{5d vector multiplets, roots}}\;
\underbrace{\prod_{\lambda}\frac{1}{\bigl(w_{\lambda}z^{\lambda};p_1,p_2p_3\bigr)_{\infty}}}_{\text{5d hypermultiplets}}
\nonumber\\
&\times\underbrace{\prod_{i=1}^m\theta\bigl(z^{(0)}_i\bigr)}_{\text{2d chiral fermions}}\;
\underbrace{\frac{Z^{\mathrm{QM}}(\fq^{\mathrm{N}};z)}{Z^{\mathrm{D0}}(\fq^{\mathrm{N}})}\,\frac{Z^{\mathrm{QM}}(\fq^{\mathrm{S}};z^{-1})}{Z^{\mathrm{D0}}(\fq^{\mathrm{S}})}}_{\text{instantons at the two poles}},
\end{align}
where $\theta$ is the function (\ref{theta_fermion}).
The other symbols are those of the formula (\ref{B_M9G}) for the quivers of Figure \ref{fig_quiver_refl}.
There are no flavors from D8-branes, and $Z^{\mathrm{D0}}$ has no contribution of a 10d vector multiplet.
For the circular quivers of $(\widehat{D}_n,\mathbb{Z}_{2n})$ the function $Z^{\mathrm{QM}}$ depends on the sum of the discrete theta angles of the gauge groups $USp(2m-4)$ (Appendix \ref{app_refl}).
This sum is defined also for $m=2$, where these gauge groups are empty and only their fractional instantons remain.
We take this sum to vanish.
For $n=2$ and $m=2$ the terms with the other value differ from the expected index from the degree $6$.

The product of the functions $\theta(z^{(0)}_i)$ is the contribution of the $2m$ real 2d chiral fermions from the D4-D6 strings.
Without these 2d chiral fermions the index is not that of the supergravity for large $m$ (section \ref{sec_B_largem_pert}).

For $(\widetilde{\Gamma},\Gamma)=(\mathbb{Z}_2,\mathbb{Z}_1)$ the formula (\ref{B_refl}) is an integral over the holonomies of $SO(2m)$.
We propose that this integral is the index of the 6d $(2,0)$ theory of type $D_m$.
The index of this theory is also given by the Higgsed Nekrasov partition function of the 5d $\mathcal{N}=1^*$ $SO(2m)$ gauge theory \cite{Okazaki:2026gwj,Bullimore:2026mub}.
The partition function of this theory on $S^5$ was studied in \cite{Hwang:2016gfw}.
The short multiplets of this theory are labeled by the degrees $2,4,\cdots,2m-2$ and $m$ of the Casimir invariants of $SO(2m)$.
For $m=3,4,5$ the terms of the formula (\ref{B_refl}) with $|P|\le1$ are those of these multiplets (Appendix \ref{app_tests_M5_refl}).
In the terms which we have evaluated from both formulas the Higgsed Nekrasov partition function agrees with the formula (\ref{B_refl}).

For $(\mathbb{Z}_{2k},\mathbb{Z}_k)$ with $k\ge2$ and $m=k+1$ the last gauge algebra $\mathfrak{su}(k)$ of Table \ref{tab_refl} has $k+1$ fundamental hypermultiplets besides the matter which it shares with the preceding entries of the table.
Hence the flavor symmetry $SU(k)\times U(1)_L$ should be enhanced to $SU(k+1)$.
For $k=2,3,4$ the terms of the formula (\ref{B_refl}) with $|P|\le1$ through the degree $11$ (Table \ref{tab_tests_refl}) are those of
\begin{align}
\label{refl_SU}
\cI^{(k+1)\,\mathrm{M5}}_{\mathbb{Z}_{2k},\mathbb{Z}_k}&=\PE\left[\frac{e_3\chi^{\mathfrak{su}(k+1)}_{\mathrm{adj}}+e_1e_3-e_2e_3^{\frac k2}\bigl(\chi^{\mathfrak{su}(k+1)}_{\mathbf{k+1}}+\chi^{\mathfrak{su}(k+1)}_{\overline{\mathbf{k+1}}}\bigr)}{(1-p_1)(1-p_2)(1-p_3)}+\cdots\right],
\end{align}
where $e_i=e_i(\mathbf{p})$.
The dots are further letters of the degree $12$ and higher.
The fundamental representation of $SU(k+1)\supset SU(k)\times U(1)_L$ has the weights $v\alpha_A$ with $A=1,\cdots,k$ and $v^{-k}$.
The letters with $e_2e_3^{\frac k2}$ have the degree $3k+4$.
Hence they lie below the degree $12$ only for $k=2$, where they are among the computed terms.
For $k=3$ the terms with $P=\pm1$ of the degree $13$ confirm them (Appendix \ref{app_tests_M5_refl}).
For $k=4$ they are beyond the computed degrees.
We include them for all $k$ because their part which is neutral under $SU(k)$ belongs to the supergravity (section \ref{sec_B_largem_grav}).
Thus the formula shows the enhancement of the flavor symmetry to $SU(k+1)$.
For $k=2$ the letters are those of the Higgsed Nekrasov partition function in the relation (\ref{Higgs_moment_SU3}).
For $k=4$ the 6d theory is not in the classification from F-theory (section \ref{sec_M5_index}).
Nevertheless all the computed terms are covariant under $SU(5)$ and symmetric in $p_i$.
They contain the letter $e_1(\mathbf{p})e_3(\mathbf{p})$ of a single 6d stress tensor multiplet.
The letters with $e_2(\mathbf{p})e_3(\mathbf{p})^{\frac k2}$ have the following origin.
The letter $-e_2(\mathbf{p})$ of the fermions of the 6d tensor multiplet is odd under the reflection (section \ref{sec_A_M9_prop}).
Hence it is multiplied by the functions on $\mathbb{C}^2/\Gamma$ which are odd under $\widetilde{\Gamma}$, i.e.~which change their signs under the elements outside $\Gamma$.
The lowest of these functions have the weights $u_1^k$ and $u_2^k$.
They give the letters of the singlets of $SU(k)$ in the representations $\mathbf{k+1}$ and $\overline{\mathbf{k+1}}$.

For $(\mathbb{Z}_{2k},\mathbb{Z}_k)$ with $k\ge2$ and $m=k$ the theory is that for $(\mathbb{Z}_{2k-2},\mathbb{Z}_{k-1})$ with the same $m$ and a free hypermultiplet in the fundamental representation of $SU(k)$ (section \ref{sec_M5_index}).
Hence we expect
\begin{align}
\label{refl_mk}
\cI^{k\,\mathrm{M5}}_{\mathbb{Z}_{2k},\mathbb{Z}_k}&=\cI^{k\,\mathrm{M5}}_{\mathbb{Z}_{2k-2},\mathbb{Z}_{k-1}}\,\PE\left[\frac{u\bigl(v^k\chi_{\mathbf{k}}(\alpha)+v^{-k}\chi_{\bar{\mathbf{k}}}(\alpha)\bigr)}{(1-p_1)(1-p_2)(1-p_3)}\right].
\end{align}
For $k\ge3$ the first factor is the index (\ref{refl_SU}) with $k-1$ in place of $k$.
The fugacities of its flavor symmetry $SU(k)$ are $\alpha$.
This factor does not depend on $v$.
For $k=2$ the first factor is the square of the index of the 6d $(2,0)$ theory of type $A_1$ at $u_2/u_1=\alpha_1/\alpha_2$.
In this case the 5d gauge group is $SO(4)$, since the group $USp(2m-4)$ is empty.
The terms of the formula (\ref{B_refl}) with $|P|\le1$ through the degree $11$ agree with the relation (\ref{refl_mk}) for $k=2$ (Table \ref{tab_tests_refl}).

For $m\ge k+2$ the first of the $m-k$ gauge algebras $\mathfrak{su}(k)$ in Table \ref{tab_refl} has one fundamental hypermultiplet.
The bifundamental hypermultiplets connect this hypermultiplet to the flavor symmetry $SU(k)$.
The products of the scalar fields of these hypermultiplets give operators in $\mathbf{k}$ and $\bar{\mathbf{k}}$ of the weights $u^{m-k+1}v^m$ and $u^{m-k+1}v^{-m}$.
For $m=k+1$ these operators are the moment map operators of $SU(k+1)$ outside $SU(k)\times U(1)_L$.
For $m=k$ they are the scalar fields of the free hypermultiplet in the relation (\ref{refl_mk}).
For $(\mathbb{Z}_6,\mathbb{Z}_3)$ with $m=5$ our evaluations give the letters of these operators with the weight $u^3$, the current of $U(1)_L$ and the currents of the Cartan generators and of the simple roots of $SU(3)$.

For $(\widehat{D}_n,\mathbb{Z}_{2n})$ with $m=2$ the tensor branch has only the two gauge algebras $\mathfrak{su}(n)$ in the braces of Table \ref{tab_refl}.
Each of them has $2n$ fundamental hypermultiplets.
Hence the 6d theory consists of two copies of the theory on two M5-branes probing $\mathbb{C}^2/\mathbb{Z}_n$ without the free tensor multiplet.
For $n=2$ its flavor symmetry is $SO(7)\times SO(7)$, and $G=SU(4)$ is the diagonal subgroup of $SU(4)\times SU(4)\subset SO(7)\times SO(7)$.
In this case the 5d gauge group is $SO(4)\times SO(4)$, since the two groups $USp(2m-4)$ are empty.
Through the degree $11$ (Appendix \ref{app_tests_M5_refl}) the formula (\ref{B_refl}) gives the square of the index (\ref{Z2_m2_SO7}) without the free tensor multiplet.
Thus the 5d Coulomb branch integral reproduces here the index which the Higgsed Nekrasov partition function gives for $\mathbb{C}^2/\mathbb{Z}_2$.

For $(\widehat{D}_4,\widehat{D}_2)$ with $m=3$ the last tensor multiplet is that of the E-string theory and is adjacent to $\mathfrak{so}(7)$.
The commutant of $\mathfrak{so}(7)$ in $\mathfrak{e}_8$ is $\mathfrak{so}(9)$.
Accordingly the letters of the weight $e_3(\mathbf{p})$ form the adjoint representation of $SO(9)\supset SO(8)$.
For $(\widehat{E}_7,\widehat{E}_6)$ with $m=3$ our evaluations give the currents of the Cartan generators of $E_6$ and of the simple root of the central node.
The ranges of these evaluations are given in Appendix \ref{app_tests_M5_refl}.

\subsection{\texorpdfstring{Large $m$ limit}{Large m limit}}
\label{sec_B_largem}
For $m\rightarrow\infty$ we expect that the indices of the M5-branes become those of the supergravity on the gravity duals (section \ref{sec_M5_dual}).
The expansions of the Higgsed Nekrasov partition functions (\ref{A_Zk}), (\ref{HN_M9}) and (\ref{HN_M9Zk}) have this limit (sections \ref{sec_A_prop}, \ref{sec_A_M9_prop} and \ref{sec_A_M9Zk_prop}).
In this section we study this limit for the 5d Coulomb branch integral.
We first write the index of the supergravity (section \ref{sec_B_largem_grav}).
We then derive the limit of the perturbative part for all the orbifolds of sections \ref{sec_B_ALE}, \ref{sec_B_M9brane} and \ref{sec_B_refl} (section \ref{sec_B_largem_pert}).
This part gives the states of the supergravity without momentum along the circle except the W-bosons of the 7d gauge fields.
For the instantons we use the bound states of the D0-branes which are expected from M-theory (section \ref{sec_B_largem_D0}).
For $\mathbb{C}^2/\Gamma$ and for the M9-brane without a singularity the result is the index of the supergravity.
For the other orbifolds with a reflection we require this result.
This requirement fixes the factor $Z^{\mathrm{D0}}$ of the formulas (\ref{B_M9G}) and (\ref{B_refl}).

\subsubsection{Index of the supergravity}
\label{sec_B_largem_grav}
For $\mathbb{C}^2/\Gamma$ the gravity dual is $AdS_7\times S^4/\Gamma$.
For the orbifolds with a reflection it is $AdS_7\times S^4/(\mathbb{Z}_2\times\Gamma)$ or $AdS_7\times S^4/\widetilde{\Gamma}$.
We denote by $\Gamma'$ the orbifold group, i.e.~$\Gamma$, $\mathbb{Z}_2\times\Gamma$ or $\widetilde{\Gamma}$ in these three cases.
The M9-brane without a singularity is the case $\Gamma'=\mathbb{Z}_2\times\mathbb{Z}_1$.
We write $g$ for an element of $\Gamma'$ and also for the element of $SU(2)_L$ by which it acts on $\mathbb{C}^2$.
On $\mathbb{R}$ this element acts by a sign, which we denote by $\epsilon(g)$.
The elements with $\epsilon(g)=1$ form $\Gamma$.

The Kaluza-Klein modes are those on $AdS_7\times S^4$ which are invariant under $\Gamma'$.
Here the modes on $AdS_7\times S^4$ include the free tensor multiplet as in the index (\ref{grav_Zk}).
In their contribution to this index the factor $\prod_{i<j}(1-p_ip_j)=1-e_2(\mathbf{p})+e_1(\mathbf{p})e_3(\mathbf{p})-e_3(\mathbf{p})^2$ multiplies the holomorphic functions on $\mathbb{C}^2$.
The terms $1$ and $e_1(\mathbf{p})e_3(\mathbf{p})$ of this factor are even under the reflection of $\mathbb{R}$, and its terms $-e_2(\mathbf{p})$ and $-e_3(\mathbf{p})^2$ are odd (section \ref{sec_A_M9_prop}).
The remaining letter $e_3(\mathbf{p})$ is also odd.
Hence the invariant modes contribute
\begin{align}
\label{grav_KK}
&\frac{1}{(1-p_1)(1-p_2)(1-p_3)}\,\frac{1}{|\Gamma'|}\sum_{g\in\Gamma'}\Biggl[\frac{1+e_1e_3-\epsilon(g)(e_2+e_3^2)}{\det(1-ug)}-1+\epsilon(g)e_3\Biggr]
\end{align}
to the exponent of the index of the supergravity, where $e_i=e_i(\mathbf{p})$.
Here $ug$ is the action of $g$ on the two coordinates of $\mathbb{C}^2$ times their weights $u_1$ and $u_2$.
We denote by $H_{\mathbb{C}^2/\Gamma}$ and $H_{\mathbb{C}^2/\widetilde{\Gamma}}$ the Hilbert series of the holomorphic functions invariant under $\Gamma$ and $\widetilde{\Gamma}$, where we set $\widetilde{\Gamma}=\Gamma$ for the intersections with the M9-brane.
These Hilbert series satisfy
\begin{align}
\label{lm_Molien}
\frac{1}{|\Gamma|}\sum_{\epsilon(g)=1}\frac{1}{\det(1-ug)}&=H_{\mathbb{C}^2/\Gamma},
\\
\label{lm_Molien_refl}
\frac{1}{|\Gamma|}\sum_{\epsilon(g)=-1}\frac{1}{\det(1-ug)}&=2H_{\mathbb{C}^2/\widetilde{\Gamma}}-H_{\mathbb{C}^2/\Gamma}.
\end{align}

For $\mathbb{C}^2/\Gamma$ the index of the supergravity is the index (\ref{grav_Zk}) or (\ref{grav_G}).
It consists of the modes (\ref{grav_KK}) and of the 7d vector multiplets at the two fixed points of $\Gamma$ on $S^4$.
For the orbifolds with a reflection the two fixed points are exchanged by the elements with $\epsilon(g)=-1$.
Hence the internal space $S^4/\Gamma'$ has a single fixed point with the 7d vector multiplet of $G$.
We have $\Gamma'=\mathbb{Z}_2\times\Gamma$ for the intersections with the M9-brane and $\Gamma'=\widetilde{\Gamma}$ for the other orbifolds with a reflection.
The index of the supergravity on $AdS_7\times S^4/\Gamma'$ is then
\begin{align}
\label{grav_refl}
\cI^{AdS_7\times S^4/\Gamma'}&=\PE\Biggl[\frac{1}{\prod_{i=1}^3(1-p_i)}\Bigl(\underbrace{(1+e_1e_3)H_{\mathbb{C}^2/\widetilde{\Gamma}}-1-(e_2+e_3^2)\bigl(H_{\mathbb{C}^2/\Gamma}-H_{\mathbb{C}^2/\widetilde{\Gamma}}\bigr)}_{\text{Kaluza-Klein modes}}
\nonumber\\
&\qquad+\underbrace{e_3\chi_{\mathrm{adj}}(a)}_{\text{7d vector multiplet}}+\underbrace{\frac{e_3}{|\Gamma|}\sum_{g\in\Gamma}\frac{\chi^{\mathfrak{e}_8}_{\mathbf{248}}(\rho_{\infty}(g)x)}{\det(1-ug)}}_{\text{10d vector multiplet of the M9-brane}}\Bigr)\Biggr],
\end{align}
where the last term is present only for the intersections with the M9-brane.
For these intersections the index also depends on the holonomy $\rho_{\infty}$, which we omit in the notation.
We denote by $\rho_{\infty}(g)x$ the product of $\rho_{\infty}(g)$ and the element of $E_8$ with the fugacities $x$.
The last term is the projection of the 10d vector multiplet onto the states invariant under $\Gamma$.
For $(\widetilde{\Gamma},\Gamma)=(\mathbb{Z}_2,\mathbb{Z}_1)$ the index (\ref{grav_refl}) is the large $m$ limit of the index of the 6d $(2,0)$ theory of type $D_m$.

For the intersections of the M9-brane and $\mathbb{C}^2/\mathbb{Z}_k$ with even $k$ in section \ref{sec_M5_index} the eigenvalues of $\rho_{\infty}$ on $\mathbf{248}$ are $\pm1$.
Hence the parts of $\mathbf{248}$ with $\rho_{\infty}=1$ and $\rho_{\infty}=-1$ are multiplied by the monomials whose powers of $u_1$ and $u_2$ differ by multiples of $k$ and by $\frac k2$ modulo $k$, respectively.
We denote the characters of these two parts by $\chi^{+}_{\mathbf{248}}$ and $\chi^{-}_{\mathbf{248}}$.
The index (\ref{grav_refl}) is then
\begin{align}
\label{grav_M9Z}
\cI^{AdS_7\times S^4/(\mathbb{Z}_2\times\mathbb{Z}_k)}&=\PE\Biggl[\frac{1}{(1-p_1)(1-p_2)(1-p_3)}\Bigl(\underbrace{(1+e_1e_3)H_{\mathbb{C}^2/\mathbb{Z}_k}-1}_{\text{Kaluza-Klein modes}}
\nonumber\\
&\qquad+\underbrace{e_3\bigl(\chi^{+}_{\mathbf{248}}H_{\mathbb{C}^2/\mathbb{Z}_k}+\chi^{-}_{\mathbf{248}}H^{-}_{\mathbb{C}^2/\mathbb{Z}_k}\bigr)}_{\text{10d vector multiplet}}+\underbrace{e_3\chi_{\mathrm{adj}}(\alpha)}_{\text{7d vector multiplet}}\Bigr)\Biggr],
\end{align}
where $H_{\mathbb{C}^2/\mathbb{Z}_k}$ is the Hilbert series in the relation (\ref{grav_Zk_KK}) and
\begin{align}
\label{H_minus}
H^{-}_{\mathbb{C}^2/\mathbb{Z}_k}&=\frac{(u_1^{\frac k2}+u_2^{\frac k2})\bigl(1-e_3(\mathbf{p})^{\frac k2}\bigr)}{\bigl(1-e_3(\mathbf{p})\bigr)(1-u_1^k)(1-u_2^k)}
\end{align}
is the generating function of the latter monomials.
For $k=2$ the functions $H_{\mathbb{C}^2/\mathbb{Z}_2}$ and $H^{-}_{\mathbb{C}^2/\mathbb{Z}_2}$ are the generating functions $\frac{1+e_3(\mathbf{p})}{(1-u_1^2)(1-u_2^2)}$ and $\frac{u_1+u_2}{(1-u_1^2)(1-u_2^2)}$ of the even and odd holomorphic functions on $\mathbb{C}^2$.
For the holonomy (\ref{rho_n}) with $n=4$ the characters $\chi^{+}_{\mathbf{248}}$ and $\chi^{-}_{\mathbf{248}}$ are $\chi^{\rho_{\infty}}_{\mathbf{120}}$ and $\chi^{\rho_{\infty}}_{\mathbf{128}}$.
For $n=2$ they are $\chi^{\mathfrak{e}_7}_{\mathbf{133}}+\chi_{\mathbf{3}}(x_+)$ and $\chi^{\mathfrak{e}_7}_{\mathbf{56}}\chi_{\mathbf{2}}(x_+)$.
For $n=0$ they are $\chi^{\mathfrak{e}_8}_{\mathbf{248}}$ and $0$.
The characters for $n=6$ follow from those for $n=2$ by the exchange of $(x_1,x_2)$ and $(x_7,x_8)$.

We decompose the exponents by the momentum $P$ along the circle of the reduction.
For the intersections with the M9-brane this momentum is the charge (\ref{P_M9}), and in the other cases it is $P=J_{34}-J_{56}$.
We write $q_1=p_1$ and $q_2=p_2p_3$ as in the parameters (\ref{par_B}), so that $e_3=q_1q_2$.
For $n\ge0$ the terms of $\frac{1}{(1-p_2)(1-p_3)}$ with $P=n$ are $\frac{p_2^n}{1-q_2}$.
Those of $\frac{p_2+p_3}{(1-p_2)(1-p_3)}$ are $\frac{p_2^n(1+q_2)}{1-q_2}$ for $n\ge1$ and $\frac{2q_2}{1-q_2}$ for $n=0$.
Hence the terms of the Kaluza-Klein modes (\ref{grav_KK}) with $P=n$ are $\frac{p_2^n}{(1-q_1)(1-q_2)}$ times
\begin{align}
\label{grav_KKn}
&\frac{1}{|\Gamma'|}\sum_{g\in\Gamma'}\Biggl[\frac{(1-\epsilon e_3)(1-\epsilon q_1)(1-\epsilon q_2)+\delta_{n,0}\,\epsilon q_1(1-q_2)(1-\epsilon q_2)}{\det(1-ug)}-1+\epsilon e_3\Biggr]
\end{align}
with $\epsilon=\epsilon(g)$.
The terms with $P=-n$ follow by the exchange of $p_2$ and $p_3$.

\subsubsection{Perturbative part}
\label{sec_B_largem_pert}
The perturbative part comes from the open strings which end on the D4-branes.
We set $u_1=u_2=u$, so that $u^2=e_3$.\footnote{When all the elements of $\Gamma'$ act on $\mathbb{C}^2$ by diagonal matrices, the formulas for general $u_1$ and $u_2$ follow if $ug$ is replaced by the action of $g$ on the two coordinates times their weights $u_1$ and $u_2$.}
We denote by $t^{(n)}_I$ the trace of the $n$-th power of the holonomies of the node $I$ of the affine quiver of $\Gamma$, i.e.~before the orientifold projection, in the fundamental representation.
The Chan-Paton factors of this node are in the representation $\mathcal{R}_I$ of $\Gamma$ with the character $\chi_I$.
We denote by $T_n(g)=\sum_I\chi_I(g)^*t^{(n)}_I$ with $g\in\Gamma$ the trace of $g^{-1}$ times the $n$-th power of the holonomies over all the Chan-Paton factors.

The 5d fields are the states of the strings on $\mathbb{C}^2\times\mathbb{R}$ which are invariant under $\Gamma'$.
The projection onto these states is the average over $\Gamma'$.
In this average the D4-D4 strings contribute $|T_n(g)|^2$ for $\epsilon(g)=1$.
For $\epsilon(g)=-1$ they contribute $T_{2n}(g^2)$ with the sign of the orientifold projection, since $g$ exchanges the two ends of the strings.
Hence the perturbative part of the integrand together with the Haar measure has the general form
\begin{align}
\label{lm_gauss}
&\exp\Biggl[-\sum_{n=1}^{\infty}\frac{1}{n|\Gamma'|}\sum_{g\in\Gamma}\Bigl(K_n(g)\bigl|T_n(g)\bigr|^2-J_n(g)\bigl(T_n(g)+T_n(g)^*\bigr)\Bigr)\Biggr]
\end{align}
up to a constant which normalizes the measure of the traces.
The function
\begin{align}
\label{lm_K}
K_n(g)&=\frac{\det(1-u^ng)}{(1-q_1^n)(1-q_2^n)}
\end{align}
comes from the 5d vector multiplet and the 5d adjoint hypermultiplet on $\mathbb{C}^2\times\mathbb{R}$ and from the Haar measure.
Here the 5d vector multiplets of all the $U(1)$ factors are included.

The function $J_n(g)$ is the sum of three terms,
\begin{subequations}
\label{lm_J}
\begin{align}
J^{\mathrm{D6}}_n(g)&=-\frac{q_1^{\frac n2}}{1-q_1^n},\\
J^{\mathrm{D8}}_n(g)&=\frac{u^n\chi_{\mathbf{16}}(\rho_{\infty}(g)x'^n)}{(1-q_1^n)(1-q_2^n)},\\
J^{\mathrm{O}}_{2n}(h)&=\mp\sum_{\epsilon(g)=-1,\;g^2=h}\frac{\det(1+u^ng)}{(1-q_1^n)(1-q_2^n)}.
\end{align}
\end{subequations}
The first term comes from the 2d chiral fermions of the D4-D6 strings.
It is present for $\mathbb{C}^2/\Gamma$ and for $(\mathbb{C}^2\times\mathbb{R})/\widetilde{\Gamma}$.
It does not depend on $g$ when the representations $\mathcal{R}_I$ are labeled such that the node of the 2d chiral fermions is that of the trivial representation.
For $\mathbb{Z}_k$ this is the labeling in which the node $I$ of the formula (\ref{B_Zk}) has the charge $I+1$.
The second term comes from the flavors, i.e.~from the D4-D8 strings, and is present for the intersections with the M9-brane.
Here $\chi_{\mathbf{16}}(x')$ is the character of $\mathbf{16}$ in which the weights $x_8$ and $x_8^{-1}$ are replaced by $p_3x_8$ and $p_2x_8^{-1}$ because of the flux.
We write $x'^n$ when all these weights are raised to the $n$-th power.
The third term comes from the D4-D4 strings with $\epsilon(g)=-1$ and vanishes for the odd indices.
The upper sign is for the intersections with the M9-brane.
The lower sign is for $(\mathbb{C}^2\times\mathbb{R})/\widetilde{\Gamma}$.
These signs correspond to the gauge groups $USp(2m)$ and $SO(2m)$ of the node of the trivial representation, respectively.

As for the indices of 4d gauge theories \cite{Kinney:2005ej,Nakayama:2005mf}, the traces $t^{(n)}_I$ with $n\ge1$ become independent variables for $m\rightarrow\infty$.
For the orbifolds with a reflection the traces of a node and of its image are complex conjugates of each other.
By the orthogonality of the characters the functions $T_n(g)$ of the conjugacy classes $[g]$ of $\Gamma$ are independent linear combinations of the traces.
The exponent (\ref{lm_gauss}) is diagonal in these functions.
Hence the integral over the holonomies becomes a Gaussian integral over the traces with the value
\begin{align}
\label{lm_value}
&\prod_{n=1}^{\infty}\Biggl(\prod_{[g]}K_n(g)^{-\frac{|\Gamma|}{|\Gamma'|}}\Biggr)\exp\Biggl[\frac{1}{n|\Gamma'|}\sum_{g\in\Gamma}\frac{J_n(g)^2}{K_n(g)}\Biggr],
\end{align}
where the product over $[g]$ is over the conjugacy classes of $\Gamma$.
We normalize this value to $1$ at $p_i=0$, where only the Haar measure is left.
The products of the holonomies of each unitary gauge group are integrated over in this value, whereas they are fixed in the 5d Coulomb branch integral.
The integrand depends on these products only through the baryons, whose weights contain powers of $u$ which grow with $m$.
Hence for $m\rightarrow\infty$ the integral does not depend on these products.
We therefore only remove the 5d vector multiplets of the $U(1)$ factors.

For $\mathbb{C}^2/\Gamma$ and for $(\mathbb{C}^2\times\mathbb{R})/\widetilde{\Gamma}$ the perturbative part is then $\PE\bigl[\frac{f_0}{(1-q_1)(1-q_2)}\bigr]$ with
\begin{align}
\label{lm_pert}
f_0&=\frac{1}{|\Gamma'|}\sum_{g\in\Gamma'}\Biggl[\frac{\overbrace{(1-\epsilon e_3)(1-\epsilon q_1)(1-\epsilon q_2)}^{\text{D4-D4 strings}}+\overbrace{\epsilon q_1(1-q_2)(1-\epsilon q_2)}^{\text{D4-D6 strings}}}{\det(1-ug)}-1+\epsilon e_3\Biggr]+r_7e_3
\end{align}
and $\epsilon=\epsilon(g)$.\footnote{For the product over $[g]$ we use the identity $\prod_{n=1}^{\infty}\prod_{[g]}\det(1-u^ng)^{-1}=\PE\bigl[(1-e_3)H_{\mathbb{C}^2/\Gamma}-1\bigr]$.
The product of $\det(1-ug)$ over the conjugacy classes is $(1-u^k)^2$ for $\mathbb{Z}_k$.
For the other groups it is $(1-u^2)^{-1}\prod_{i=1}^3(1-u^{2l_i})$ with $(l_1,l_2,l_3)=(2,2,n)$ for $\widehat{D}_n$ and $(2,3,3)$, $(2,3,4)$ and $(2,3,5)$ for $\widehat{E}_6$, $\widehat{E}_7$ and $\widehat{E}_8$.
For the terms with $J^{\mathrm{O}}$ we use the relations $\det(1-u^2g^2)=\det(1-ug)\det(1+ug)$ and $\det(1-ug)+\det(1+ug)=2(1+e_3)$.
For even $|\Gamma|$ an element $h\neq-1$ of $\Gamma$ has either no square root $g$ with $\epsilon(g)=-1$ or the two square roots $\pm g$.
The number of the square roots of $h=-1$ follows from the numbers (\ref{FS_refl}), which satisfy $\sum_{g^2=h}1=\sum_Is_I\chi_I(h)$ with $s_I=0$ for the nodes of the unitary gauge groups.
For odd $|\Gamma|$ each $h$ has a single square root.}
We denote by $r_7$ the total rank of the 7d gauge groups.
It is $2r$ for $\mathbb{C}^2/\Gamma$ and $r$ for the orbifolds with a reflection, where $r$ is the rank of the 7d gauge group for $\Gamma$.

The sum over $g$ consists of the Kaluza-Klein modes (\ref{grav_KKn}) with $n=0$.
The term $r_7e_3$ is the contribution of the Cartan components of the 7d vector multiplets.
Hence the perturbative part is exactly the part with $P=0$ of the index of the supergravity without the W-bosons of the 7d gauge groups.
The D4-D4 strings contribute through $K_n(g)$ for $\epsilon=1$ and through the square of $J^{\mathrm{O}}$ for $\epsilon=-1$.
Thus the orientifold projection of the D4-D4 strings gives the projection of the Kaluza-Klein modes by the elements which reflect $\mathbb{R}$.
The D4-D6 strings contribute through the square of $J^{\mathrm{D6}}$ and through the product of $J^{\mathrm{D6}}$ and $J^{\mathrm{O}}$.
They give the term with $\delta_{n,0}$ of the Kaluza-Klein modes (\ref{grav_KKn}).
Hence the 2d chiral fermions are necessary for this agreement.

For the intersections with the M9-brane the term of the D4-D6 strings is absent.
Instead the D4-D8 strings add to $f_0$ the term
\begin{align}
\label{lm_flavor}
&\frac{e_3}{|\Gamma|}\sum_{g\in\Gamma}\frac{\chi_{\mathbf{120}}(\rho_{\infty}(g)x')}{\det(1-ug)}
\end{align}
from the square of $J^{\mathrm{D8}}$ and from the product of $J^{\mathrm{D8}}$ and $J^{\mathrm{O}}$.
Here $\chi_{\mathbf{120}}(x')=\frac12\bigl(\chi_{\mathbf{16}}(x')^2-\chi_{\mathbf{16}}(x'^2)\bigr)$ is the character of the antisymmetric product $\mathbf{120}$ of $\mathbf{16}$.
This term is the part of the 10d vector multiplet with $P=0$, except that the Cartan generator $F_8$ contributes $q_2$ instead of $1$ to $\chi_{\mathbf{120}}(x')$.
The states of $\mathbf{128}$ have half-integral $P$ and do not enter.
The missing part $e_3(1-q_2)H_{\mathbb{C}^2/\Gamma}$ is compensated by the absence of the term of the D4-D6 strings, whose average over $\Gamma'$ would be $-e_3(1-q_2)H_{\mathbb{C}^2/\Gamma}$.
Hence the perturbative part is again exactly the part with $P=0$ of the index of the supergravity without the W-bosons.
This agreement requires the flux of the eighth flavor.

\subsubsection{D0-branes}
\label{sec_B_largem_D0}
The states with $P\neq0$ and the W-bosons of the 7d gauge groups come from the D0-branes.
We consider the instantons at the north pole.
The instanton partition function is a sum of residues of the integrand of the quantum mechanics of the D0-branes in the holonomies $\Phi=e^{\phi}$ (Appendix \ref{app_USp}).
The real part of $\phi$ is the position of a D0-brane along $\mathbb{R}$.

We first consider one fractional D0-brane of the node $I$ of the circular quiver with $k\ge2$.
The residues inside the unit circle except that at $\Phi=0$ give the terms with one box of the sum (\ref{Nek_Zk}) over the Young diagrams.
Hence the contribution of this D0-brane is
\begin{align}
\label{lm_oneD0}
&\oint\frac{d\Phi}{2\pi i\Phi}\,\mathcal{K}_I(\Phi)-\mathcal{K}_I(0),
\nonumber\\
\mathcal{K}_I(\Phi)&=\frac{\fq_I(1-e_3)}{(1-q_1)(1-q_2)}\prod_{i=1}^m\frac uv\,\frac{\bigl(1-vz^{(I-1)}_i/\Phi\bigr)\bigl(1-v\Phi/z^{(I+1)}_i\bigr)}{\bigl(1-uz^{(I)}_i/\Phi\bigr)\bigl(1-u\Phi/z^{(I)}_i\bigr)},
\end{align}
where the contour is the unit circle.
On this circle each D4-brane of the node $I$ gives a factor of the order $u$.
Hence for $m\rightarrow\infty$ the integral vanishes at each order, and only the contribution of $\Phi=0$ remains.
There the D0-brane is far away from the D4-branes in one of the two directions of $\mathbb{R}$.
By the relations (\ref{hol_B}) and (\ref{q_B}) we have $\mathcal{K}_I(0)=\frac{1-e_3}{(1-q_1)(1-q_2)}e^{\alpha_I}(a)$ with the simple root $\alpha_I$ of the 7d gauge group on this side.
Thus this contribution depends on the holonomies only through their fixed products.
In the same way the instanton partition functions factor out of the Gaussian integral of section \ref{sec_B_largem_pert}.
For the M9-brane the residues at $\Phi^2=u_1$ and $\Phi^2=u_2$ enter with the opposite sign (Appendix \ref{app_USp_12}).
At these poles each D4-brane gives a factor of the order $u_2$ and $u_1$, respectively.
Hence these residues also vanish for $m\rightarrow\infty$.

For several D0-branes we use the bound states which are expected from M-theory.
The bound states of the D0-branes far away from the D4-branes are the modes with momentum along the circle of the 11d supergravity multiplet on $\mathbb{C}^2/\Gamma$ and of the 7d vector multiplets on its singular locus, together with the W-bosons.
The modes of the 11d supergravity multiplet give the terms with $\epsilon(g)=1$ of the Kaluza-Klein modes (\ref{grav_KKn}) with $n\ge1$.
For $\Gamma'=\mathbb{Z}_1$ the coefficient of $p_2^n$ in these terms is minus the first line of the expression (\ref{I_O2}).
For $n=1$ this is minus the limit of the integrand of one D0-brane at $\Phi=0$.
For the M9-brane this coefficient has the additional factor $\frac12$.
The modes of the 7d vector multiplets and the W-bosons give the plethystic exponential of
\begin{align}
\label{lm_D0}
&-\frac{|\Gamma|}{|\Gamma'|}\,\frac{1-e_3}{(1-q_1)(1-q_2)}\sum_{\alpha}e^{\alpha}(a).
\end{align}
Here the sum is over the positive roots of the affine Lie algebra of the 7d gauge group for $\Gamma$ with $e^{\alpha_0}=p_2e^{-\psi}$ as in the relations (\ref{roots_D}).
The positive roots include the imaginary roots, which have the weights $p_2^n$ with $n\ge1$ and the multiplicity $r$.
The factor $\frac{|\Gamma|}{|\Gamma'|}$ is $\frac12$ for the orbifolds with a reflection, since the reflection identifies the two directions of $\mathbb{R}$.

For $\mathbb{C}^2/\Gamma$ the factor $1/Z_{\mathrm{extra}}$ adds $\sum_{\alpha}\bigl(e^{\alpha}(a)+e_3e^{\alpha}(b)\bigr)$ divided by $(1-q_1)(1-q_2)$ to the exponent (\ref{lm_D0}).
The sum is $\frac{e_3}{(1-q_1)(1-q_2)}\sum_{\alpha}\bigl(e^{\alpha}(a)+e^{\alpha}(b)\bigr)$.
This is exactly the contribution of the states of the 7d vector multiplets with $P>0$ and of the W-bosons of the positive roots with $P=0$ to the index of the supergravity.
The instantons at the south pole give the states with $P<0$ and the W-bosons of the negative roots with $P=0$.
Hence with these bound states the 5d Coulomb branch integral for $\mathbb{C}^2/\Gamma$ gives exactly the index of the supergravity in the large $m$ limit.
For $\Gamma=\mathbb{Z}_1$ this is the large $m$ limit of the 5d Coulomb branch integral of \cite{Okazaki:2026gwj} for the 6d $(2,0)$ theory.

For the orbifolds with a reflection the terms with $\epsilon(g)=-1$ of the Kaluza-Klein modes (\ref{grav_KKn}) with $n\ge1$ come from the factor $1/Z^{\mathrm{D0}}$.
We determine this factor by the requirement that the D0-branes give the states with $P\neq0$ and the W-bosons in the index (\ref{grav_refl}).
At the north pole the 7d vector multiplet and the D0-branes which move away from the D4-branes along $\mathbb{R}$ then contribute to $Z^{\mathrm{D0}}$ the factors
\begin{subequations}
\label{ZD0_refl}
\begin{align}
\label{ZD0_refl_7d}
&\PE\Biggl[-\frac{1+e_3}{2(1-q_1)(1-q_2)}\sum_{\alpha}e^{\alpha}(a)\Biggr],
\\
\label{ZD0_refl_cont}
&\PE\Biggl[-\frac{1+e_3}{2(1-q_1)(1-q_2)}\,\frac{p_2}{1-p_2}\Bigl((1+q_1)(1+q_2)\bigl(2H_{\mathbb{C}^2/\widetilde{\Gamma}}-H_{\mathbb{C}^2/\Gamma}\bigr)-1\Bigr)\Biggr],
\end{align}
\end{subequations}
respectively, where the sum over $\alpha$ is that of the exponent (\ref{lm_D0}).
The inverse of the first factor and the exponent (\ref{lm_D0}) give the contribution $\frac{e_3}{(1-q_1)(1-q_2)}\sum_{\alpha}e^{\alpha}(a)$ of the single 7d vector multiplet.
The inverse of the second factor gives the terms with $\epsilon(g)=-1$ of the Kaluza-Klein modes (\ref{grav_KKn}) with $n\ge1$.
For the nodes with unitary gauge groups the terms of some of the real roots are divided differently between $Z^{\mathrm{QM}}$ and $Z^{\mathrm{D0}}$ (Appendix \ref{app_refl}).
The ratio $Z^{\mathrm{QM}}/Z^{\mathrm{D0}}$ is the same.
For the M9-brane without a singularity the second factor is given by the second term of the factor (\ref{Z_D0}), which was obtained in \cite{Hwang:2014uwa} in a different way.
For $(\widetilde{\Gamma},\Gamma)=(\mathbb{Z}_2,\mathbb{Z}_1)$ the second factor is the contribution of the D0-branes on the O4$^-$-plane which was obtained in \cite{Hwang:2016gfw} from the quantum mechanics.
For the intersections with the M9-brane $Z^{\mathrm{D0}}$ contains in addition the projection of the contribution of the 10d vector multiplet of $E_8$ (Appendix \ref{app_refl}).
The letters beyond the supergravity in sections \ref{sec_B_refl_M9} and \ref{sec_B_refl_fix} do not follow from this requirement.
At finite $m$ we evaluate $Z^{\mathrm{QM}}$ by its residues.
Hence the terms with $P=\pm1$ of the indices (\ref{refl_SU}) and (\ref{refl_M9Z3}) which are neutral under $G$ test the bound states which we use here.

At finite $m$ the letters of the indices differ from those of the supergravity.
The corrections start at the lowest orders of the contributions of the M2-branes wrapped in the gravity dual, which we study in section \ref{sec_M2}.
In the 5d Coulomb branch integral they have three origins.
At finite $m$ the traces $t^{(n)}_I$ satisfy relations.
The integrand depends on the fixed products of the holonomies through the baryons.
The integrals over the unit circles of $\Phi$ do not vanish.

\section{The Kim-Razamat formula}
\label{sec_KR}
The Kim-Razamat formula \cite{Kim:2026tej} gives the indices of 6d $(1,0)$ theories from their tensor branches.
In this section we describe this formula and its differences from our formulas (section \ref{sec_KR_diff}).
We then compare the indices and the Higgsings (section \ref{sec_KR_eq}).

On the tensor branch the low energy theory consists of the 6d tensor multiplets, the 6d vector multiplets of a gauge group $\mathcal{G}$ and the 6d hypermultiplets (section \ref{sec_M5_index}).
The theory also contains the self-dual strings.
Their tensions are given by the scalars of the tensor multiplets and vanish at the conformal point.
The idea of the Kim-Razamat formula is that the index at the conformal point counts the states of these fields together with those of the tensionless strings.
The states of the strings wound on a torus are counted by the elliptic genera \cite{Haghighat:2013gba,Haghighat:2013tka,Kim:2014dza,Gadde:2015tra}.
The formula is \cite{Kim:2026tej}
\begin{align}
\label{KR_formula}
\cI&=\oint d\mu_{\mathcal{G}}\;\PE\bigl[f_{\mathrm{pert}}\bigr]\sum_{n}X^n\,\mathcal{E}_n.
\end{align}
Here $d\mu_{\mathcal{G}}$ is the Haar measure of $\mathcal{G}$.
The function $f_{\mathrm{pert}}$ consists of the letters of the tensor multiplets, the vector multiplets and the hypermultiplets on the tensor branch.
The function $\mathcal{E}_n$ is the elliptic genus of the self-dual strings of the charges $n=(n_i)$ with the modular parameter $p_3$.
We write $X^n=\prod_iX_i^{n_i}$ with the weights $X_i$ of the strings.
In our variables these weights are $(p_1p_2p_3)^{\frac12}$ for the E-strings, $u_2$ for the M-strings and $u_2^k$ for the strings of the theories for $\mathbb{C}^2/\mathbb{Z}_k$ evaluated in \cite{Kim:2026tej}.

The background of the formula is the localization on $S^5$ \cite{Lockhart:2012vp,Kim:2012qf}.
There the integrand of the index is the product of the partition functions on $\mathbb{R}^4\times T^2$ at the three fixed points of the base $\mathbb{CP}^2$ of $S^5$ (section \ref{sec_M5_m1}).
In \cite{Kim:2026tej} a modular transformation is proposed to replace this product by a single partition function on $\mathbb{R}^4\times T^2$.
On the tensor branch this partition function is the sum over the strings.
The Gaussian integral over the scalars of the tensor multiplets then gives the weights $X_i$.
The modular transformation and the contour of this integral are proposals of \cite{Kim:2026tej}, which are supported there by tests.
The formula is tested there by the symmetries of the index, by the Higgs branch flows and by the compactifications to four dimensions.

\subsection{Differences from our formulas}
\label{sec_KR_diff}
Our formulas have a different origin.
They are indices of the 5d theories on the D4-branes obtained by the reductions along circles which rotate $S^5$ (sections \ref{sec_A} and \ref{sec_B}).
The two approaches differ in the following respects.
\begin{itemize}
\item The Kim-Razamat formula is a sum over the numbers of the strings, i.e.~of the M2-branes stretched between the M5-branes on the tensor branch.
Each term is an elliptic genus and contains all the powers of $p_3$.
Our formulas are sums over the instantons of the 5d theory, i.e.~expansions in the momentum along the circle.
Each term of the instanton sum of the Higgsed Nekrasov partition function depends on $m$ only through the weight of a wrapped M2-brane.
This property gives the giant graviton expansion (section \ref{sec_M2}).
\item For $\mathbb{C}^2/\mathbb{Z}_k$ the gauge group on the tensor branch is $\mathcal{G}=SU(k)^{m-1}$, whereas the 5d gauge group is $U(m)^k$.
In the Kim-Razamat formula the holonomies of $\mathcal{G}$ are integrated over, and the integral over the scalars of the tensor multiplets fixes the weights of the strings.
In the Higgsed Nekrasov partition function the Nahm pole freezes all these parameters (section \ref{sec_hook}).
Hence no integral remains.
In the 5d Coulomb branch integral all of them are integrated over as the holonomies of the 5d gauge group.
\item The Kim-Razamat formula requires the elliptic genera of the strings.
In \cite{Kim:2026tej} it is evaluated for theories with one or two tensor multiplets.
Among them are the theories with a single tensor multiplet and the gauge algebras $\mathfrak{su}(3)$, $\mathfrak{so}(8)$, $\mathfrak{f}_4$, $\mathfrak{e}_6$, $\mathfrak{e}_7$ and $\mathfrak{e}_8$ without hypermultiplets \cite{Morrison:2012np,Heckman:2018jxk} and $\mathfrak{g}_2$ with a fundamental hypermultiplet.
Each of them describes two adjacent fractional M5-branes of the conformal matter of type $(D_4,D_4)$ or $(E_k,E_k)$ which are far away from the others \cite{DelZotto:2014hpa}.
Our formulas do not apply to these theories, since they give the indices at the conformal points at which all the fractional M5-branes coincide.
Conversely our formulas apply for general numbers $m$ of the M5-branes to the 6d $(1,0)$ theories on M5-branes which are described by 5d gauge theories on D4-branes in type IIA string theory.
\end{itemize}

\subsection{Conjectured equality of the indices}
\label{sec_KR_eq}
On $\mathbb{R}^4\times T^2$ the sums over the strings and over the instantons are related.
On the tensor branch the instanton partition functions of the 5d theories give the elliptic genera of the M-strings and of the E-strings \cite{Haghighat:2013gba,Kim:2014dza,Gadde:2015tra}.
The indices, however, are built from these sums in different ways.
Hence this relation does not imply that the Kim-Razamat formula and our formulas give the same index.
Their equality is a conjecture at present.

This conjecture is supported by the expansions in the examples common to both.
These examples are the 6d $(2,0)$ theory on two M5-branes, the theories for $\mathbb{C}^2/\mathbb{Z}_k$ with $(k,m)=(2,2),(3,2),(4,2),(2,3)$, the E-string theories of rank one and two and the minimal conformal matter of type $(D_5,D_5)$.
In all of them the expansions agree through the degrees of Table \ref{tab_tests}.\footnote{The fugacities $(u,v,p)$ of \cite{Kim:2026tej} are our $(p_1,p_2,p_3)$, and $\mu^2$ there is $u_2/u_1$ up to the symmetries of section \ref{sec_A_prop}.
The indices of \cite{Kim:2026tej} do not contain the free 6d multiplets of the center of mass.
These are the tensor multiplet for $\mathbb{C}^2/\Gamma$, the hypermultiplet for the M9-brane and both for the 6d $(2,0)$ theory.}
For $\mathbb{C}^2/\mathbb{Z}_k$ with $m=2$ these degrees include the orders of the M2-branes wrapped twice, which start at the degree $12$.
At these orders the index of \cite{Fujiwara:2021xgu} is no longer valid.
For the 6d $(2,0)$ theory on three M5-branes the sum over the M-strings also agrees with the formula (\ref{HN_20}) through the order $p_3^2$ \cite{Kim:2026tej}.
For the E-string theory of rank one the Kim-Razamat formula is the sum (\ref{Estring_EG}) without the free tensor multiplet of the center of mass.
We obtain this sum from the Higgsed Nekrasov partition function (\ref{HN_M9}) with $m=1$ by the relation between the partition function of the 5d theory and the elliptic genera \cite{Kim:2014dza} (section \ref{sec_B_D}).
This relation is tested to finite orders.

Our formulas also give the weights of the strings in the Kim-Razamat formula by the Coulomb branch parameters which the Nahm pole fixes.
The weight $(p_1p_2p_3)^{\frac12}$ of the E-strings follows from the parameter (\ref{w_M9}).
The weight $u_2$ of the M-strings is the ratio of the neighboring parameters (\ref{w_principal}) for the 6d $(2,0)$ theory and (\ref{w_M9}) for the E-string theory of rank two.
The weight $u_2^k$ of the strings for $\mathbb{C}^2/\mathbb{Z}_k$ is the ratio of the parameters (\ref{w_Zk}) of the neighboring colors of a node.

The Higgsings can also be compared.
In \cite{Kim:2026tej} the residues of the indices at the poles of the moment map operators relate the theories for $\mathbb{Z}_4$, $\mathbb{Z}_3$ and $\mathbb{Z}_2$ with $m=2$ and the 6d $(2,0)$ theory on two M5-branes.
These flows are the relations (\ref{Higgs_partial}) and (\ref{Higgs_index}) for $m=2$.
The poles of \cite{Kim:2026tej} are at $e_3(\mathbf{p})\alpha_A/\alpha_B=1$, whereas ours are at $u_2^2\beta_B/\alpha_B=1$.
For $m=2$ both weights are $e_3(\mathbf{p})$ times roots of the enhanced flavor symmetry, whose Weyl group relates the two kinds of poles.
For $m\ge3$ the two kinds of poles are not related by a symmetry.
For $\mathbb{Z}_2$ with $m=3$ the flow of \cite{Kim:2026tej} to the 6d $(2,0)$ theory passes through the theory of the index (\ref{Higgs_moment_G2}).

\section{M2-brane giant graviton expansion}
\label{sec_M2}
In this section and the next we test the formulas of sections \ref{sec_A} and \ref{sec_B} further by the giant graviton expansions \cite{Arai:2019xmp,Imamura:2021ytr,Gaiotto:2021xce,Murthy:2022ien}, as for the 6d $(2,0)$ theory in \cite{Okazaki:2026gwj}.
We focus on the M5-branes probing $\mathbb{C}^2/\mathbb{Z}_k$ except in sections \ref{sec_M2_DE}, \ref{sec_M2_M9}, \ref{sec_M2_M9_Zk} and \ref{sec_M2_refl}.
These sections treat the singularities of types $D$ and $E$, the M9-brane, its intersections with $\mathbb{C}^2/\mathbb{Z}_k$ and the orbifolds $(\mathbb{C}^2\times\mathbb{R})/\mathbb{Z}_{2k}$.
The indices of the M5-branes admit expansions in terms of the M2-branes wrapping a two-sphere in $S^4$ \cite{Arai:2020uwd,Imamura:2022aua,Beccaria:2023sph,Hayashi:2024aaf}.
For the 6d $(2,0)$ theory the terms of a single wrapped M2-brane were obtained in \cite{Arai:2020uwd}.
The terms of several M2-branes are their superconformal indices in flat space with the fugacities changed appropriately \cite{Imamura:2022aua,Okazaki:2026gwj,Bullimore:2026itn}.
For the M5-branes probing $\mathbb{C}^2/\mathbb{Z}_k$ the M2-branes wrapped once on the two-cycles of $S^4/\mathbb{Z}_k$ give the finite $m$ corrections of \cite{Fujiwara:2021xgu}.

The M2-branes of the weight $u_2^m$ wrap a two-sphere in $S^4$ \cite{McGreevy:2000cw,Arai:2020uwd}.
This two-sphere lies at the origin of the plane rotated by $R_{34}$ and is rotated by $R_{12}$.
The group $\mathbb{Z}_k$ rotates this two-sphere about the axis through its two poles.
These poles are the two fixed points of $S^4/\mathbb{Z}_k$.
Hence the two-sphere becomes the two-cycle $S^2/\mathbb{Z}_k$ (Figure \ref{fig_S4}(a)).
The 7d gauge fields of $SU(k)_a$ and $SU(k)_b$ are located at these poles.
We call the pole of $SU(k)_a$ the north pole and the pole of $SU(k)_b$ the south pole.
The world-volume theory of $N$ such M2-branes is the 3d theory of $N$ M2-branes in flat space placed on $S^1\times S^2/\mathbb{Z}_k$.
We denote by $\cI^{N\,\mathrm{M2}}_{\mathbb{Z}_k}(x_1,x_2,x_3,x_4;\alpha,\beta)$ the index of $N$ M2-branes on $S^1\times S^2/\mathbb{Z}_k$ (section \ref{sec_M2_index}).
Here $x_a$ are the fugacities of the four planes of $\mathbb{C}^4$ transverse to the M2-branes.
The fugacities $\alpha$ and $\beta$ couple to the holonomies at the two poles of $S^2$.

We propose that the indices of the M5-branes admit the giant graviton expansion
\begin{align}
\label{GG_M2}
\cI^{m\,\mathrm{M5}}_{\mathbb{Z}_k}(u_1,u_2;p_1,p_2,p_3;\alpha,\beta)&=\cI^{AdS_7\times S^4/\mathbb{Z}_k}\sum_{N=0}^{\infty}u_2^{mN}\,\underbrace{\cI^{N\,\mathrm{M2}}_{\mathbb{Z}_k}(p_1,p_2,p_3,u_2^{-1};\alpha,\beta)}_{\text{$N$ M2-branes}}.
\end{align}
The coefficients are the indices of the M2-branes at the fugacities
\begin{align}
\label{var_M2}
(x_1,x_2,x_3,x_4)&=(p_1,p_2,p_3,u_2^{-1})
\end{align}
with $q=x_1x_2x_3x_4=u_1$.
The term of $N=0$ is the index (\ref{grav_Zk}) of the supergravity on $AdS_7\times S^4/\mathbb{Z}_k$.
Under the identification (\ref{var_M2}) the charge of a state of the M2-branes under $\mathbb{Z}_k$, i.e.~its power of $x_4$, is $R_{12}-R_{34}$.
Hence the action of $\mathbb{Z}_k$ is that of section \ref{sec_M5_index}.
In this expansion $u_2$ has the degree zero and $p_i$ have positive degrees.
At each order in $p_i$ the indices of the M2-branes are rational functions of $x_4$.
Here these functions are expanded in $u_2=x_4^{-1}$ by the analytic continuation of the giant graviton expansions \cite{Imamura:2022aua}.
The same expansion was proposed independently in \cite{Choi:2026ueu}.

We first give the indices of these M2-branes from the ADHM and ABJM theories (section \ref{sec_M2_index}).
We then propose a formula for their grand canonical index (section \ref{sec_M2_GC}).
Next we propose the leading terms of the expansions for the singularities of types $D$ and $E$ and test them on the Higgs branch (section \ref{sec_M2_DE}).
We also propose the half-indices of the M2-branes ending on the M9-brane from the ABJM and ADHM theories (section \ref{sec_M2_M9}) and extend them to the intersections of the M9-brane and $\mathbb{C}^2/\mathbb{Z}_k$ (section \ref{sec_M2_M9_Zk}).
Finally we propose the indices of the M2-branes for the orbifolds $(\mathbb{C}^2\times\mathbb{R})/\mathbb{Z}_{2k}$ (section \ref{sec_M2_refl}).

\subsection{\texorpdfstring{M2-brane indices on $S^1\times S^2/\mathbb{Z}_k$}{M2-brane indices on S1xS2/Zk}}
\label{sec_M2_index}
The $U(N)$ ADHM theory with one flavor describes $N$ M2-branes in flat space at low energies.
This theory is the 3d $\mathcal{N}=4$ $U(N)$ gauge theory with an adjoint hypermultiplet and a fundamental hypermultiplet.
It is dual to the $U(N)_1\times U(N)_{-1}$ ABJM theory \cite{Aharony:2008ug,Kapustin:2010xq,Bashkirov:2010kz}, where the subscripts are the Chern-Simons levels.
In the conventions of \cite{Okazaki:2019ony,Hayashi:2022ldo} the superconformal index of a 3d $\mathcal{N}=4$ theory $\mathcal{T}$ is defined by
\begin{align}
\label{DEF_M2}
\cI^{\mathcal{T}}(t,x;q)&=\Tr\,(-1)^Fq^{J+\frac{H+C}{4}}t^{H-C}\prod_{\alpha}x_{\alpha}^{f_{\alpha}},
\end{align}
where the trace is taken over the states on $S^2$.
The charge $J$ is the spin.
The charges $H$ and $C$ are the Cartan generators of the R-symmetry $SU(2)_H\times SU(2)_C$.
We denote by $f_{\alpha}$ the Cartan generators of the other global symmetries and by $x_{\alpha}$ their fugacities.
The theory of $N$ M2-branes in flat space has 3d $\mathcal{N}=8$ supersymmetry with the R-symmetry $SO(8)$.
As a 3d $\mathcal{N}=4$ theory it has two such generators $f_x$ and $f_z$, which belong to this $SO(8)$.
We denote their fugacities by $x$ and $z$.
In the ADHM theory $f_x$ generates the flavor symmetry of the adjoint hypermultiplet, and $f_z$ generates the topological symmetry.
It is convenient to use the fugacities
\begin{align}
\label{x_def}
x_1&=q^{\frac14}t^{-1}z^{-1},&x_2&=q^{\frac14}t^{-1}z,&x_3&=q^{\frac14}tx^{-1},&x_4&=q^{\frac14}tx
\end{align}
of the four planes $z_a$ of $\mathbb{C}^4$ transverse to the M2-branes.
These fugacities satisfy $x_1x_2x_3x_4=q$.
We denote by $R_a$ the generator of the rotation of the plane $z_a$.
Then we have $H=R_3+R_4$, $C=R_1+R_2$, $f_x=R_4-R_3$ and $f_z=R_2-R_1$.
Hence a state has the weight $\prod_{a=1}^4x_a^{R_a+J}$ in both theories.
The index $\cI^{N\,\mathrm{M2}}$ of $N$ M2-branes in flat space is the index of these two theories \cite{Kim:2009wb,Imamura:2011su,Hayashi:2022ldo,Okazaki:2026gwj},
\begin{align}
\label{M2_flat}
\cI^{N\,\mathrm{M2}}&=\cI^{U(N)\,\textrm{ADHM-}[1]}=\cI^{U(N)_1\times U(N)_{-1}\,\textrm{ABJM}},
\end{align}
where $\textrm{ADHM-}[1]$ stands for the ADHM theory with one flavor.

We consider $N$ M2-branes on $S^1\times S^2/\mathbb{Z}_k$, where $\mathbb{Z}_k$ is generated by $e^{\frac{2\pi i}{k}(J+R_4)}$.
This generator rotates $S^2$ and the plane $z_4$.
Hence the charge of a state under $\mathbb{Z}_k$ is its power of $x_4$.
Around the orbifold points at the two poles of $S^2$ the $U(N)$ gauge field of the 3d theory has holonomies.
Up to a common phase, which we describe in section \ref{sec_M2_ADHM}, their eigenvalues are $k$-th roots of unity.
We denote by $r=(r_1,\cdots,r_k)$ and $c=(c_1,\cdots,c_k)$ with $\sum_Ar_A=\sum_Bc_B=N$ the multiplicities of the eigenvalues $e^{\frac{2\pi i}{k}A}$ and $e^{\frac{2\pi i}{k}B}$ of the holonomies at the north and south poles.
These multiplicities are topological invariants of the gauge bundle on $S^2/\mathbb{Z}_k$.
Hence their contributions can be weighted independently.
The 7d gauge fields of $SU(k)_a$ and $SU(k)_b$ at the two poles couple to these multiplicities \cite{Choi:2026ueu}.
In the same way a D-brane on an orbifold couples to the gauge fields of the twisted sector through the representation of $\mathbb{Z}_k$ on its Chan-Paton space \cite{Douglas:1996sw}.
Each M2-brane carries a weight of the fundamental representation of $SU(k)$ at each pole.
The singular locus passes through the two poles with opposite orientations.
Hence each M2-brane has one of the $k^2$ weights $\beta_B/\alpha_A$ of the bifundamental representation.
Similarly, in the holographic duals of the quiver gauge theories on D3-branes at Abelian orbifolds the baryonic charges are carried by the wrapping numbers and the holonomies of the D3-branes wrapped on three-cycles \cite{Gukov:1998kn,Arai:2019wgv}.
We define the index $\cI^{N\,\mathrm{M2}}_{\mathbb{Z}_k}(x_1,x_2,x_3,x_4;\alpha,\beta)$ as the sum of the contributions of all the multiplicities $r$ and $c$ with the weights $\prod_A\alpha_A^{-r_A}\prod_B\beta_B^{c_B}$.
We call this index the \textit{orbifold index}.
The fugacities satisfy $\prod_A\alpha_A=\prod_A\beta_A=1$.
We propose that the relation (\ref{M2_flat}) also holds on $S^1\times S^2/\mathbb{Z}_k$,
\begin{align}
\label{M2_ADHM_ABJM}
\cI^{N\,\mathrm{M2}}_{\mathbb{Z}_k}&=\cI^{U(N)\,\textrm{ADHM-}[1]}_{\mathbb{Z}_k}=\cI^{U(N)_1\times U(N)_{-1}\,\textrm{ABJM}}_{\mathbb{Z}_k}.
\end{align}
We give the index of the ADHM theory in section \ref{sec_M2_ADHM} and that of the ABJM theory in section \ref{sec_M2_ABJM}.

\subsubsection{\texorpdfstring{ADHM theory on $S^1\times S^2/\mathbb{Z}_k$}{ADHM theory on S1xS2/Zk}}
\label{sec_M2_ADHM}
The index of the ADHM theory is the sum over the magnetic fluxes through $S^2$ of the integrals over the holonomies of the $U(N)$ gauge field around $S^1$ \cite{Kim:2009wb,Imamura:2011su,Hayashi:2022ldo}.
We denote by $s_i$ with $i=1,\cdots,N$ the holonomies of the $N$ colors, i.e.~of the components of the fundamental representation of $U(N)$.
In terms of the fugacities (\ref{x_def}) the scalars of the adjoint hypermultiplet have the weights $x_3$ and $x_4$, and the monopole operators of the topological charges $-1$ and $+1$ have the weights $x_1$ and $x_2$ \cite{Okazaki:2026gwj}.
On $S^2/\mathbb{Z}_k$ the holonomies of the $i$-th color at the north and south poles of $S^2$ are $e^{\frac{2\pi i}{k}a_i}$ and $e^{\frac{2\pi i}{k}b_i}$ with $a_i,b_i\in\{0,\cdots,k-1\}$.
Here we omit a common factor $e^{\frac{\pi i}{k}}$ of the holonomies, which does not act on the adjoint fields.
The scalar fields of the fundamental hypermultiplet have $R_4=\frac12$.
Hence the $k$-th power of the generator of $\mathbb{Z}_k$ acts on them by $-1$, and the common factor compensates this sign \cite{Choi:2026ueu}.
With this factor the components of these scalar fields for the $i$-th color with the gauge charges $1$ and $-1$ have the charges $a_i+1$ and $-a_i$ under $\mathbb{Z}_k$ at the north pole.
The flux of the $i$-th color through the covering $S^2$ is
\begin{align}
\label{flux_Zk}
\mathfrak{m}_i&=kn_i+a_i-b_i
\end{align}
with an integer $n_i$.
We denote by $[j]_k\in\{0,\cdots,k-1\}$ the residue of an integer $j$ modulo $k$.
The index of the ADHM theory on $S^1\times S^2/\mathbb{Z}_k$ is
\begin{align}
\label{ADHM_Zk}
&\cI^{U(N)\,\textrm{ADHM-}[1]}_{\mathbb{Z}_k}
=\frac{1}{N!}\sum_{n\in\mathbb{Z}^N}\sum_{a,b\in\{0,\cdots,k-1\}^N}\oint\prod_{i=1}^N\frac{ds_i}{2\pi is_i}\;
\underbrace{\prod_{i=1}^N\frac{\beta_{b_i}}{\alpha_{a_i}}}_{\text{holonomies}}\;
\underbrace{\prod_{i=1}^Nx_2^{\max(n_i,0)}x_1^{\max(-n_i,0)}}_{\text{monopole operators}}
\nonumber\\
&\times
\underbrace{\biggl[\frac{(q^{k-1}x_3x_4;q^k)_{\infty}(q^kx_3^{-1};q^k)_{\infty}(qx_4^{-1};q^k)_{\infty}}{(x_3;q^k)_{\infty}(q^{k-1}x_4;q^k)_{\infty}(x_1x_2;q^k)_{\infty}}\biggr]^N}_{\text{diagonal components}}\;
\underbrace{\prod_{i=1}^N\frac{((x_3x_4)^{\frac12}x_1x_2q^{\ell^{\pm}_i}s_i^{\pm};q^k)_{\infty}}{((x_3x_4)^{\frac12}q^{\ell^{\pm}_i}s_i^{\pm};q^k)_{\infty}}}_{\text{fundamental hypermultiplet}}
\nonumber\\
&\times
\underbrace{\prod_{\substack{i\neq j\\ d_{ij}\equiv0}}\Bigl(1-q^{\ell_{ij}}\frac{s_i}{s_j}\Bigr)
\prod_{i\neq j}\frac{(q^{\ell'_{ij}}x_3x_4\frac{s_i}{s_j};q^k)_{\infty}(q^{1+\ell'_{ij}}x_3^{-1}\frac{s_i}{s_j};q^k)_{\infty}(q^{1+\ell_{ij}}x_4^{-1}\frac{s_i}{s_j};q^k)_{\infty}}{(q^{\ell_{ij}}x_1x_2\frac{s_i}{s_j};q^k)_{\infty}(q^{\ell_{ij}}x_3\frac{s_i}{s_j};q^k)_{\infty}(q^{\ell'_{ij}}x_4\frac{s_i}{s_j};q^k)_{\infty}}}_{\text{off-diagonal components of the vector multiplet and of the adjoint hypermultiplet}},
\end{align}
where $\alpha_0=\alpha_k$ and $\beta_0=\beta_k$.
The fluxes $\mathfrak{m}_i$ are given by the relation (\ref{flux_Zk}).
The powers of $q$ are
\begin{subequations}
\label{rho_Zk}
\begin{align}
\ell^+_i&=\frac{|\mathfrak{m}_i|}{2}+\begin{cases}[-1-a_i]_k&\mathfrak{m}_i\ge0\cr [-1-b_i]_k&\mathfrak{m}_i<0,\cr\end{cases}\\
\ell^-_i&=\frac{|\mathfrak{m}_i|}{2}+\begin{cases}[b_i]_k&\mathfrak{m}_i\ge0\cr [a_i]_k&\mathfrak{m}_i<0,\cr\end{cases}\\
\ell_{ij}&=\frac{|\mathfrak{m}_i-\mathfrak{m}_j|}{2}+[-d_{ij}]_k,\\
\ell'_{ij}&=\frac{|\mathfrak{m}_i-\mathfrak{m}_j|}{2}+[-1-d_{ij}]_k,\\
d_{ij}&=\begin{cases}a_i-a_j&\mathfrak{m}_i\ge \mathfrak{m}_j\cr b_i-b_j&\mathfrak{m}_i<\mathfrak{m}_j.\cr\end{cases}
\end{align}
\end{subequations}
The integrand is expanded in $x_a$.
The integral takes its term independent of $s_i$.
For $k=1$ this is the index of the ADHM theory in flat space.
The same formula was obtained independently in \cite{Choi:2026ueu}.\footnote{The weights $(p_1,p_2,p_3,h)$ of \cite{Choi:2026ueu} are $(x_3,x_2,x_1,x_4)$. The labels $d_i$, $\eta_i$ and $\eta'_i$ of \cite{Choi:2026ueu} are $n_i$, $k-1-a_i$ and $k-1-b_i$. The flavor fugacities are $\mu_{\eta}=\alpha_{k-1-\eta}^{-1}$ and $\nu_{\eta}=\beta_{k-1-\eta}^{-1}$ with $\eta=0,\cdots,k-1$.}

This formula follows from the supersymmetric localization.
The fields on $S^2/\mathbb{Z}_k$ are the fields on the covering $S^2$ which are invariant under $\mathbb{Z}_k$ combined with a gauge transformation.
Hence the integrand of each configuration is the $\mathbb{Z}_k$ projection of the integrand in flat space, as for the index on the lens space \cite{Benini:2011nc}.
Each factor $(w;q)_{\infty}$ of the latter is replaced by $(q^{\ell}w;q^k)_{\infty}$, where $-\ell$ is the charge of the letter $w$ under $\mathbb{Z}_k$ modulo $k$.
For a component of a field which feels a non-negative flux this charge follows from the holonomies at the north pole.
For a component which feels a negative flux it follows from those at the south pole.
This gives the second terms of the powers (\ref{rho_Zk}).
The first terms are the powers in flat space.
The derivation is given in detail in \cite{Choi:2026ueu}, including the factor $\beta_{b_i}/\alpha_{a_i}$ of the holonomies and the coupling of the topological symmetry to $n_i$.

In all our evaluations the formula (\ref{ADHM_Zk}) is invariant under the permutations of $\alpha_A$ and of $\beta_B$.
Hence the index is a sum of the characters of $SU(k)\times SU(k)$.
Its leading term for $x_a\rightarrow0$ is the character of the symmetric power $\mathrm{Sym}^N(\bar{\mathbf{k}},\mathbf{k})$ of the bifundamental representation.
Tables \ref{tab_M2_Z2} and \ref{tab_M2_Z3} of Appendix \ref{app_tests_M2_exp} show the expansions for $k=2,3$.
For $N=1$ a rescaling of $s_1$ by a power of $q$ removes the dependence of the contribution of the fundamental hypermultiplet on the holonomies at the two poles.
Hence the index is
\begin{align}
\label{M2_Zk_N1}
\cI^{1\,\mathrm{M2}}_{\mathbb{Z}_k}&=\chi_{\bar{\mathbf{k}}}(\alpha)\chi_{\mathbf{k}}(\beta)\,\PE\left[\frac{q^{k-1}x_4\bigl(1-e_2(\mathbf{x})\bigr)+e_1(\mathbf{x})-e_3(\mathbf{x})}{1-q^k}\right],
\end{align}
where $e_1(\mathbf{x})=x_1+x_2+x_3$, $e_2(\mathbf{x})=x_1x_2+x_1x_3+x_2x_3$ and $e_3(\mathbf{x})=x_1x_2x_3$.
The exponent consists of the letters $\sum_{a=1}^4\frac{x_a-qx_a^{-1}}{1-q}$ of a single M2-brane \cite{Bhattacharya:2008zy,Okazaki:2026gwj} which are invariant under $\mathbb{Z}_k$.
This is the contribution of the M2-brane wrapped once on a two-cycle of $S^4/\mathbb{Z}_k$ in \cite{Fujiwara:2021xgu}.
For general $N$ the same rescaling applies when all the colors have the same holonomies $e^{\frac{2\pi i}{k}A}$ at the north pole and $e^{\frac{2\pi i}{k}B}$ at the south pole.
Hence the coefficient of $(\beta_B/\alpha_A)^N$ in the index is
\begin{align}
\label{M2_Zk_top}
\cI^{N\,\mathrm{M2}}_{\mathbb{Z}_k}(x_1,x_2,x_3,x_4;\alpha,\beta)\Bigr|_{(\beta_B/\alpha_A)^N}&=\cI^{N\,\mathrm{M2}}(x_1,x_2,x_3,q^{k-1}x_4),
\end{align}
i.e.~the index of $N$ M2-branes in flat space with $x_4$ replaced by $q^{k-1}x_4$.

\subsubsection{\texorpdfstring{ABJM theory on $S^1\times S^2/\mathbb{Z}_k$}{ABJM theory on S1xS2/Zk}}
\label{sec_M2_ABJM}
The ABJM theory is the 3d Chern-Simons matter theory with the gauge group $U(N)\times U(N)$ at the levels $1$ and $-1$ and with four bifundamental chiral multiplets.
Its index in flat space is the sum over the fluxes $\mathfrak{m}^{(I)}\in\mathbb{Z}^N$ of the integrals over the holonomies $s^{(I)}_i$ of the $I$-th gauge group with $I=1,2$ \cite{Kim:2009wb}.
The scalar fields of the bifundamental chiral multiplets $A_1$, $A_2$, $B_1$ and $B_2$ have the weights $x_1$, $x_2$, $x_3$ and $x_4$.
The weights of their components contain in addition the factor $s^{(1)}_i/s^{(2)}_j$ for $A_1$ and $A_2$ and the factor $s^{(2)}_j/s^{(1)}_i$ for $B_1$ and $B_2$.

In \cite{Choi:2026ueu} the index of the ABJM theory on $S^1\times S^2/\mathbb{Z}_k$ is left for future work as a test of the duality with the ADHM theory.
For the ABJM theory the large $N$ limit of the index on $S^1$ times the spindle was obtained in \cite{Colombo:2024mts}.
The spindle is the two-sphere with two orbifold points of the orders $n_+$ and $n_-$.

We propose a formula for the index of the ABJM theory on $S^1\times S^2/\mathbb{Z}_k$.
We need the one-loop determinant of each component of a 3d chiral multiplet on $S^1\times S^2/\mathbb{Z}_k$.
Let $w$ be the weight of the scalar field of this component.
Let $\mathfrak{p}_+$ and $\mathfrak{p}_-$ be integers which give the charges of this field under $\mathbb{Z}_k$ at the north and south poles.
We choose them such that $\mathfrak{p}_+-\mathfrak{p}_-$ is the flux which the field feels.
The modes invariant under $\mathbb{Z}_k$ have the weights $w_l=wq^{kl-\frac{\mathfrak{p}_++\mathfrak{p}_-}{2}}$ and $w_l^{-1}$ with integers $l$.
We denote by $l_+$ and $l_-$ the larger and the smaller of $\lceil\mathfrak{p}_+/k\rceil$ and $\lceil\mathfrak{p}_-/k\rceil$, where $\lceil x\rceil$ is the smallest integer not less than $x$.
The determinant is
\begin{align}
\label{chiral_Zk}
\prod_{l\ge l_+}\frac{1}{1-w_l}\prod_{l_-\le l<l_+}w_l^{-\frac12}\prod_{l<l_-}\bigl(1-w_l^{-1}\bigr).
\end{align}
For coprime orders $n_+$ and $n_-$ this determinant was obtained by the localization on the spindle with the anti-twist \cite{Inglese:2023wky,Inglese:2023tyc}.
For $n_+=n_-$ the anti-twist means that the background gauge field of the R-symmetry has no flux.
At $n_+=n_-=k$ the expression of \cite{Inglese:2023tyc} agrees with the determinant (\ref{chiral_Zk}) up to the phase $e^{\frac{\pi i}{2}(l_+-l_-)}$.
The contribution of a 3d vector multiplet is that of a 3d chiral multiplet in the adjoint representation whose scalar field has the weight $q$ \cite{Inglese:2023tyc}.
The weights $w_l$ with $l_-\le l<l_+$ are those of the fermionic zero modes.
The vacuum carries minus one half of the charges of these zero modes.
We call the charges of the vacuum the \textit{zero-point charges}.
They give the second product.
We fix the sign of each configuration by the spin-statistics relation $(-1)^F=e^{2\pi iJ}$.
In the fluxes $\mathfrak{m}$ a letter with the gauge charges $g$ has $e^{2\pi iJ}=(-1)^{F+g\cdot\mathfrak{m}}$ \cite{Aharony:2013dha}.
Hence a configuration whose vacuum has the spin $J_0$ and the gauge charges $g_0$ carries the sign
\begin{align}
\label{sign_Zk}
(-1)^{2J_0+g_0\cdot\mathfrak{m}}.
\end{align}
The zero mode of the weight $w_l$ has the spin $kl-\frac{\mathfrak{p}_++\mathfrak{p}_-}{2}+\frac12$ and contributes the factor $-i(-1)^{kl-\mathfrak{p}_-}$ to this sign.
The product of these determinants and signs for the ADHM theory is the integrand of the formula (\ref{ADHM_Zk}), in which the signs cancel.

The holonomies at each pole form a homomorphism from $\mathbb{Z}_k$ to $U(N)\times U(N)$.
This homomorphism breaks the gauge group to its centralizer.
We take this homomorphism in the diagonal subgroup.
Then the holonomies of the two gauge groups have the same multiplicities.
We motivate this restriction as follows.
The $N$ M2-branes can move away from the origin of $\mathbb{C}^4$.
Then the $N\times N$ matrix $A_1$ has an invertible vacuum expectation value.
The scalar field $A_1$ is neutral under the action of $\mathbb{Z}_k$ on $\mathbb{C}^4$.
Hence at a pole its vacuum expectation value obeys $g_1A_1g_2^{-1}=A_1$ with the holonomies $g_1$ and $g_2$ of the two gauge groups.
Thus $g_1=A_1g_2A_1^{-1}$, and the two holonomies have the same eigenvalues.
In the other configurations some M2-branes would be confined to the orbifold point.
In the ADHM theory each M2-brane likewise carries one eigenvalue at each pole.
For the $i$-th color of the $I$-th gauge group we denote the integers of section \ref{sec_M2_ADHM} by $n^{(I)}_i$, $a^{(I)}_i$ and $b^{(I)}_i$ and the flux by $\mathfrak{m}^{(I)}_i=kn^{(I)}_i+a^{(I)}_i-b^{(I)}_i$.
We write $a^{(2)}\sim a^{(1)}$ when the sequences $a^{(I)}=(a^{(I)}_1,\cdots,a^{(I)}_N)$ with $I=1,2$ agree up to the order of their components.
The formula is
\begin{align}
\label{ABJM_Zk}
&\cI^{U(N)_1\times U(N)_{-1}\,\textrm{ABJM}}_{\mathbb{Z}_k}
=\frac{1}{(N!)^2}\sum_{n^{(1)},n^{(2)}\in\mathbb{Z}^N}\;\sum_{\substack{a^{(I)},b^{(I)}\in\{0,\cdots,k-1\}^N\\ a^{(2)}\sim a^{(1)},\ b^{(2)}\sim b^{(1)}}}\prod_{i=1}^N\frac{\beta_{b^{(1)}_i}}{\alpha_{a^{(1)}_i}}\oint\prod_{I=1}^2\prod_{i=1}^N\frac{ds^{(I)}_i}{2\pi is^{(I)}_i}
\nonumber\\
&\times
\underbrace{\varphi^{(1)}\varphi^{(2)*}\varphi^{(12)}}_{\text{sign}}
\underbrace{\prod_{i=1}^N\frac{(s^{(1)}_i)^{n^{(1)}_i}}{(s^{(2)}_i)^{n^{(2)}_i}}\,q^{-\frac{n^{(1)}_i(a^{(1)}_i+b^{(1)}_i)-n^{(2)}_i(a^{(2)}_i+b^{(2)}_i)}{2}}}_{\text{Chern-Simons terms}}
\underbrace{\prod_{I=1}^2\prod_{\substack{i\neq j\\ d^{(II)}_{ij}\equiv0}}\frac{1-q^{\frac{|\mathfrak{m}^{(I)}_i-\mathfrak{m}^{(I)}_j|}{2}}s^{(I)}_i/s^{(I)}_j}{\bigl(q^{\frac{|\mathfrak{m}^{(I)}_i-\mathfrak{m}^{(I)}_j|}{2}}s^{(I)}_i/s^{(I)}_j\bigr)^{\frac12}}}_{\text{vector multiplets}}
\nonumber\\
&\times
\underbrace{\prod_{i,j=1}^N\Bigl(q^{\frac{\ell^{(12)}_{ij}-\ell'^{(21)}_{ji}-3}{2}}x_1x_2x_4s^{(1)}_i/s^{(2)}_j\Bigr)^{\eta_{ij}}\Bigl(q^{\frac{\ell^{(21)}_{ji}-\ell'^{(12)}_{ij}-1}{2}}x_3s^{(2)}_j/s^{(1)}_i\Bigr)^{\eta'_{ij}}}_{\text{zero-point charges of }A_1,A_2,B_1,B_2}
\nonumber\\
&\times
\underbrace{\prod_{i,j=1}^N\prod_{a=1}^2\frac{(q^{\mu_{ij}+1+\ell'^{(21)}_{ji}}x_a^{-1}s^{(2)}_j/s^{(1)}_i;q^k)_{\infty}}{(q^{\mu_{ij}+\ell^{(12)}_{ij}}x_as^{(1)}_i/s^{(2)}_j;q^k)_{\infty}}}_{A_1,\,A_2}
\nonumber\\
&\times
\underbrace{\prod_{i,j=1}^N\frac{(q^{\mu_{ij}+1+\ell'^{(12)}_{ij}}x_3^{-1}s^{(1)}_i/s^{(2)}_j;q^k)_{\infty}}{(q^{\mu_{ij}+\ell^{(21)}_{ji}}x_3s^{(2)}_j/s^{(1)}_i;q^k)_{\infty}}}_{B_1}\;
\underbrace{\prod_{i,j=1}^N\frac{(q^{\mu_{ij}+1+\ell^{(12)}_{ij}}x_4^{-1}s^{(1)}_i/s^{(2)}_j;q^k)_{\infty}}{(q^{\mu_{ij}+\ell'^{(21)}_{ji}}x_4s^{(2)}_j/s^{(1)}_i;q^k)_{\infty}}}_{B_2},
\end{align}
where
\begin{subequations}
\label{rho_ABJM}
\begin{align}
\mu_{ij}&=\frac{|\mathfrak{m}^{(1)}_i-\mathfrak{m}^{(2)}_j|}{2},\\
\eta_{ij}&=\frac{k-2\mu_{ij}-1-\ell^{(12)}_{ij}-\ell'^{(21)}_{ji}}{2k},\\
\eta'_{ij}&=\frac{k-2\mu_{ij}-1-\ell^{(21)}_{ji}-\ell'^{(12)}_{ij}}{2k},\\
\ell^{(IJ)}_{ij}&=[-d^{(IJ)}_{ij}]_k,\\
\ell'^{(IJ)}_{ij}&=[-1-d^{(IJ)}_{ij}]_k,\\
d^{(IJ)}_{ij}&=\begin{cases}a^{(I)}_i-a^{(J)}_j&\mathfrak{m}^{(I)}_i\ge \mathfrak{m}^{(J)}_j\cr b^{(I)}_i-b^{(J)}_j&\mathfrak{m}^{(I)}_i<\mathfrak{m}^{(J)}_j.\cr\end{cases}
\end{align}
\end{subequations}
Here $d^{(II)}_{ij}$ is the function $d_{ij}$ in the relations (\ref{rho_Zk}) for the $I$-th gauge group.
The phases are
\begin{subequations}
\label{sign_ABJM}
\begin{align}
\varphi^{(I)}&=\prod_{\substack{i,j\\ \mathfrak{m}^{(I)}_i>\mathfrak{m}^{(I)}_j}}(-1)^{n^{(I)}_i-n^{(I)}_j}\,e^{\frac{\pi i}{2}\left(\mathrm{sgn}(b^{(I)}_i-b^{(I)}_j)-\mathrm{sgn}(a^{(I)}_i-a^{(I)}_j)\right)},\\
\varphi^{(12)}&=\prod_{i,j=1}^Ne^{\frac{\pi i}{2}\mathrm{sgn}(\mathfrak{m}^{(1)}_i-\mathfrak{m}^{(2)}_j)\bigl(\delta_{b^{(1)}_i,b^{(2)}_j}-\delta_{a^{(1)}_i,a^{(2)}_j}\bigr)}.
\end{align}
\end{subequations}
The sum over the sequences $a^{(I)}$ and $b^{(I)}$ contains each of them once.
The symbol $*$ denotes the complex conjugate.
For such holonomies the sign $\varphi^{(1)}\varphi^{(2)*}\varphi^{(12)}$ is $\pm1$.
The integral takes the term independent of $s^{(I)}_i$.
The configurations in which the powers of $s^{(I)}_i$ are not integers do not contribute.
For $k=1$ we have $\ell^{(IJ)}_{ij}=\ell'^{(IJ)}_{ij}=0$ and $\eta_{ij}=\eta'_{ij}=-\mu_{ij}$.
The zero-point charges of $A_1$, $A_2$, $B_1$ and $B_2$ are then $\prod_{i,j}q^{\mu_{ij}}$.
Moreover we have $\varphi^{(12)}=1$.
The sign $\varphi^{(1)}\varphi^{(2)*}=(-1)^{(N-1)\sum_i(\mathfrak{m}^{(1)}_i+\mathfrak{m}^{(2)}_i)}$ is $1$ by the Gauss law $\sum_i\mathfrak{m}^{(1)}_i=\sum_i\mathfrak{m}^{(2)}_i$ imposed by the integral over the overall phase of $s^{(I)}_i$.
Hence the formula (\ref{ABJM_Zk}) reduces to the index in flat space \cite{Kim:2009wb}.

The letters are projected as in the formula (\ref{ADHM_Zk}).
The factors of the vector multiplets, of $A_1$, $A_2$, $B_1$ and $B_2$ and of their zero-point charges in the formula (\ref{ABJM_Zk}) are the determinants (\ref{chiral_Zk}) of these multiplets.
With the holonomies in the diagonal subgroup the multiplicities $r$ and $c$ and their weights are those of the formula (\ref{ADHM_Zk}).

The holonomy $e^{\frac{2\pi i}{k}a^{(I)}_i}$ at a pole is a flux $a^{(I)}_i/k$ localized at the pole, i.e.~a vortex line with a fractional vortex number.
Through the Chern-Simons coupling this flux induces a fractional charge.
Hence the line alone is not invariant under the large gauge transformations around $S^1$.
The Chern-Simons terms of the formula (\ref{ABJM_Zk}) are those of the vortex-Wilson lines \cite{Hayashi:2025guk}.
These lines carry in addition the Wilson lines of the opposite charges for the $U(1)$ factors of the centralizer.
Hence these lines couple to the integers $n^{(I)}_i$.
The Wilson lines at the two poles in the flux carry the angular momenta which give the powers of $q$ in the Chern-Simons terms.
The Chern-Simons terms also agree with the effective Chern-Simons terms of \cite{Inglese:2023tyc}.
There the Chern-Simons term at the level one on the spindle is replaced by the product of the $q$-Pochhammer symbols in the determinants of two 3d chiral multiplets with a mass term.
We write these symbols as in \cite{Inglese:2023tyc}.
The scalar field then contributes the weights $w_l$ with $l\ge\lceil\mathfrak{p}_+/k\rceil$ and the fermion those with $l<\lceil\mathfrak{p}_-/k\rceil$ for both signs of the flux.
In the form (\ref{chiral_Zk}) the determinants of the two chiral multiplets would cancel each other.
For the anti-twist at $n_+=n_-=k$ we take two chiral multiplets whose scalar fields have the weights $q^{\frac12}(s^{(I)}_i)^{\pm1}$ and the charges $(\mathfrak{p}_+,\mathfrak{p}_-)=(kn^{(I)}_i+a^{(I)}_i+1,b^{(I)}_i+1)$ and $(-kn^{(I)}_i-a^{(I)}_i,-b^{(I)}_i)$ at the two poles.
Then this product is $(-q^{\frac{k-1}{2}}s^{(I)}_i)^{n^{(I)}_i}q^{-\frac{n^{(I)}_i(a^{(I)}_i+b^{(I)}_i)}{2}}$.
This product for $I=1$ and its inverse for $I=2$ are the Chern-Simons terms of the formula (\ref{ABJM_Zk}) times $(-q^{\frac{k-1}{2}})^{\pm n^{(I)}_i}$.
These factors cancel by the Gauss law $\sum_in^{(1)}_i=\sum_in^{(2)}_i$.

The sign $\varphi^{(1)}\varphi^{(2)*}\varphi^{(12)}$ is the sign (\ref{sign_Zk}).
The Chern-Simons terms contribute the factor $(-1)^{k\sum_i(n^{(1)}_i+n^{(2)}_i)}$ to this sign.
This factor is $1$ by the Gauss law.
The phases $\varphi^{(I)}$ and $\varphi^{(12)}$ are the products of the factors $-i$ of the zero modes of the vector multiplet of the $I$-th gauge group and of those of $A_1$, $A_2$, $B_1$ and $B_2$.
The factors $(-1)^{kl-\mathfrak{p}_-}$ of all the zero modes multiply to $(-1)^{N^{(2)}_0}$.
Here $N^{(2)}_0$ is the number of the zero modes of the vector multiplet of the second gauge group.
This factor turns $\varphi^{(2)}$ into its complex conjugate.
For $N\le2$ we have $\varphi^{(12)}=1$.
With the phases of \cite{Inglese:2023tyc} the sign is multiplied by $(-1)^{\sum_A\binom{r_A}{2}+\sum_B\binom{c_B}{2}}$.
This factor depends only on the multiplicities $r_A$ and $c_B$ of the holonomies at the two poles.

The terms of the other configurations also do not have the form of contributions to an index.
For $N=1$ we evaluate the terms with the holonomies outside the diagonal subgroup with the same determinants and Chern-Simons terms and with the sign (\ref{sign_Zk}).
In some of them the vacua have half-integer gauge charges.
In others the sums over the integers $n^{(I)}_i$ have negative powers of $x_a$.
In the remaining ones the vacua for $n^{(I)}_i=0$ are gauge invariant with the weight $1$ and the spin $-\frac12$.
They would be further states of the weight $1$ besides the vacuum, with the sign $-1$.
For $N=2$ with $k=2$ the sums over the configurations with given multiplicities outside the diagonal subgroup have no terms, negative powers of $x_a$ or the leading term $-1$ through the total degree $2$ in $x_a$.
Here the total degree of a monomial is the sum of its powers of $x_1$, $x_2$, $x_3$ and $x_4$.

The formula (\ref{ABJM_Zk}) agrees with the formula (\ref{ADHM_Zk}) in the expansions in $x_a$ for $N=1,2$ with $k=2,\cdots,5$ and for $N=3$ with $k=2,3$ (Appendix \ref{app_tests_M2}).
For $N=1$ the powers of $q$ in the Chern-Simons terms cancel between the two gauge groups.
Hence only the terms with $N\ge2$ test these powers.
With the restriction and the Chern-Simons terms fixed as above, the agreement for $N\ge2$ is a test of the duality of the two theories on $S^2/\mathbb{Z}_k$.
The configurations with $\varphi^{(12)}=-1$ contribute to these expansions for $N\ge3$ from the total degree $5$.

\subsection{Grand canonical index of the M2-branes}
\label{sec_M2_GC}
We define the grand canonical index of the M2-branes on $S^1\times S^2/\mathbb{Z}_k$ as the generating function of their indices,
\begin{align}
\label{GC_def}
\Xi_{\mathbb{Z}_k}(\Lambda;x_1,x_2,x_3,x_4;\alpha,\beta)&=\sum_{N=0}^{\infty}\Lambda^N\,\cI^{N\,\mathrm{M2}}_{\mathbb{Z}_k}(x_1,x_2,x_3,x_4;\alpha,\beta),
\end{align}
where $\Lambda$ is the fugacity of the number $N$ of the M2-branes.
We also write it as $\Xi_{\mathbb{Z}_k}(\Lambda)$.
In terms of this function the giant graviton expansion (\ref{GG_M2}) is
\begin{align}
\label{GG_Xi}
\frac{\cI^{m\,\mathrm{M5}}_{\mathbb{Z}_k}(u_1,u_2;p_1,p_2,p_3;\alpha,\beta)}{\cI^{AdS_7\times S^4/\mathbb{Z}_k}}&=\Xi_{\mathbb{Z}_k}(u_2^m;p_1,p_2,p_3,u_2^{-1};\alpha,\beta).
\end{align}
Thus a single function contains the indices of the M2-branes for all $N$ and those of the M5-branes for all $m$.

The Higgsed Nekrasov partition function (\ref{A_Zk_ratio}) for the M5-branes depends on $m$ only through $u_2^m$ for the following reason.
In each term of the instanton sum (\ref{Nek_Zk}) only finitely many colors of the chain of section \ref{sec_hook} carry nonempty Young diagrams.
The factors of the other colors cancel along the chain up to powers of $u_2^m$ except those of its last color.
Hence $m$ enters only through these powers and through the ratios of the parameters (\ref{w_Zk}) of the first color of the chain, its last color and the single blocks.
These ratios also depend on $m$ only through $u_2^m$, as for $k=1$ \cite{Okazaki:2026gwj,Bullimore:2026itn,Bullimore:2026mub}.
Thus each term of the instanton sum is a function of $u_2^m$ whose form does not depend on $m$.
For the terms with more nonempty Young diagrams than the chain has colors this function vanishes at the value $u_2^m$.
We replace $u_2^m$ by a general $\Lambda$ in these functions and write them in the fugacities (\ref{var_M2}) of the M2-branes.
We denote by $\mathcal{Z}(\Lambda)$ the ratio $Z^{\mathbb{Z}_k}_m/Z^{\mathbb{Z}_k}_m|_{\fq_{k-1}=0}$ of the instanton partition functions after this replacement.
As in section \ref{sec_A_Zk} we keep its terms of $\prod_I\fq_I^{n_I}$ with $n_I\le2n_{k-1}$.
In all our evaluations the other terms vanish also for a general $\Lambda$.
The large $m$ limit is the limit $\Lambda\rightarrow0$.
In this limit the formula becomes the index of the supergravity (section \ref{sec_A_prop}).
Dividing the formula by this index, we propose that the grand canonical index is
\begin{align}
\label{GC_Zk}
\Xi_{\mathbb{Z}_k}(\Lambda)&=\PE\Biggl[\underbrace{\frac{\Lambda\chi_{\bar{\mathbf{k}}}(\alpha)\chi_{\mathbf{k}}(\beta)}{(1-x_1)(1-x_2)}}_{\text{M2-branes at $z_4=0$}}+\underbrace{\frac{\Lambda^kx_4^k(1-x_1x_2)}{(1-x_4^k)(1-x_1)(1-x_2)}}_{\text{$k$ M2-branes away from $z_4=0$}}\Biggr]\;\underbrace{\frac{\mathcal{Z}(\Lambda)}{\mathcal{Z}(0)}}_{\text{corrections in $x_3$}}.
\end{align}
In all our evaluations (Appendix \ref{app_tests_GG}) the coefficients of $\Lambda^N$ are the indices (\ref{ADHM_Zk}) of the ADHM theory on $S^1\times S^2/\mathbb{Z}_k$.
In these evaluations we compute the terms of the function (\ref{GC_Zk}) through the order $x_3^2$ for $k=2$ and through the order $x_3$ for $k\ge3$.
We obtain the other terms at the same total degrees by the symmetry of the indices (\ref{ADHM_Zk}) under the permutations of $x_1$, $x_2$ and $x_3$.
Thus the Higgsed Nekrasov partition function has the giant graviton expansion (\ref{GG_M2}) in these evaluations.
For $k=1$ the formula (\ref{GC_Zk}) is that of \cite{Okazaki:2026gwj}.

Two limits of the generating function of the indices (\ref{ADHM_Zk}) are derived in \cite{Choi:2026ueu}.
For $x_3=0$ the last factor of the formula (\ref{GC_Zk}) is $1$.
The generating function is then equal to this formula.
Hence at $p_3=0$ the Higgsed Nekrasov partition function has the giant graviton expansion (\ref{GG_M2}) for all $m$.
For $x_4=0$ the generating function is
\begin{align}
\label{GC_Zk_x4zero}
\Xi_{\mathbb{Z}_k}(\Lambda)\Bigr|_{x_4=0}&=\PE\left[\Lambda\chi_{\bar{\mathbf{k}}}(\alpha)\chi_{\mathbf{k}}(\beta)\frac{1-x_1x_2x_3}{(1-x_1)(1-x_2)(1-x_3)}\right].
\end{align}
The expansions of the formula (\ref{GC_Zk}) have this limit.
At the first order in $x_3$ the formula (\ref{GC_Zk}) follows from the closed form (\ref{p3first}) by the same replacement of $u_2^m$ by $\Lambda$.
Divided by the factor at $x_3=0$ the terms of the orders $\Lambda$ and $\Lambda^{k-1}$ agree with those derived from the formula (\ref{ADHM_Zk}) in \cite{Choi:2026ueu}.

The M2-branes of the weight $u_1^m$ wrap the other two-cycle $S^2/\mathbb{Z}_k$ at the origin of the plane rotated by $R_{12}$.
They give no separate terms in the expansion (\ref{GG_M2}), in which $u_2$ has the degree zero.
In the same way the giant gravitons wrapped on the other cycles decouple in the simple-sum expansions of the 4d orbifold theories \cite{Fujiwara:2023bdc}.
For $k\ge2$ the leading term $u_1^m\chi_{\mathbf{k}}(\alpha)\chi_{\bar{\mathbf{k}}}(\beta)$ of these M2-branes \cite{Fujiwara:2021xgu} is contained in the term of $N=k-1$ \cite{Choi:2026ueu}.
In the grading of section \ref{sec_M5_dual} the fugacities $u_1$ and $u_2$ have the same degree.
In this grading the M2-branes of both weights contribute separately as in \cite{Fujiwara:2021xgu}.

\subsection{\texorpdfstring{M2-branes on $S^1\times S^2/\Gamma_0$}{M2-branes on S1xS2/Gamma0}}
\label{sec_M2_DE}
For the M5-branes probing $\mathbb{C}^2/\Gamma$ with $\Gamma=\widehat{D}_{k-2},\widehat{E}_k$ the indices should also admit the giant graviton expansions in terms of the M2-branes wrapped on the two-cycles of $S^4/\Gamma$.
These two-cycles are quotients $S^2/\Gamma_0$ by subgroups $\Gamma_0\subset\Gamma$ (section \ref{sec_M2_DE_orb}).
We find the leading terms of these expansions in the series of the 5d Coulomb branch integral of sections \ref{sec_B_D} and \ref{sec_B_E}.
We test these terms on the Higgs branch for $m=1$ (section \ref{sec_M2_Higgs}).

\subsubsection{Orbifold indices of single M2-branes}
\label{sec_M2_DE_orb}
A complex line through the origin of $\mathbb{C}^2$ is a plane $c_1v_1+c_2v_2=0$ with constants $c_1$ and $c_2$, where $v_1$ and $v_2$ are the coordinates of section \ref{sec_A_red}.
This plane and the direction of $\mathbb{R}^5$ transverse to $\mathbb{C}^2$ span a three-dimensional subspace of $\mathbb{R}^5$.
The intersection of this subspace with $S^4$ is a two-sphere through the two fixed points of $\Gamma$.
We call this two-sphere the \textit{two-sphere over the line}.
Its image in $S^4/\Gamma$ is the two-cycle $S^2/\Gamma_0$.
Here $\Gamma_0$ is the stabilizer of the line, i.e.~the subgroup of $\Gamma$ which maps the line to itself.
The lines of an orbit of $\Gamma$ give the same two-cycle.
This two-cycle connects the two fixed points of $S^4/\Gamma$.
The 7d gauge fields of the two factors of the flavor symmetry are located at these points.
Hence the M2-branes wrapped on this two-cycle transform under both factors.
For $\mathbb{C}^2/\mathbb{Z}_k$ the two coordinate lines $v_2=0$ and $v_1=0$ are invariant under $\mathbb{Z}_k$.
The M2-branes wrapped on $S^2/\mathbb{Z}_k$ over these lines transform in $(\bar{\mathbf{k}},\mathbf{k})$ and $(\mathbf{k},\bar{\mathbf{k}})$ of $SU(k)\times SU(k)$ with the weights $u_2^m$ and $u_1^m$ \cite{Fujiwara:2021xgu}.
For $\Gamma=\widehat{D}_{k-2},\widehat{E}_k$ with $u_1=u_2=u$ the M2-brane wrapped on $S^2/\Gamma_0$ has the weight $u^{m|\Gamma|/|\Gamma_0|}$.
The exponent of this weight is $1/|\Gamma_0|$ of that of the weight $u^{m|\Gamma|}$ of the M2-brane wrapped on $S^2$ for the $m|\Gamma|$ M5-branes on the covering space.
Hence the lines with the stabilizers larger than the center $\{\pm1\}$ of $\Gamma$ give the M2-branes of lower weights than the other lines.

The complex lines of $\mathbb{C}^2$ are the points of the two-sphere $\mathbb{CP}^1$.
The group $\Gamma/\{\pm1\}$ acts on this two-sphere by the rotations of a regular polyhedron.
The polyhedron is a regular $(k-2)$-gon with two faces for $\widehat{D}_{k-2}$ and the tetrahedron, the octahedron and the icosahedron for $\widehat{E}_6$, $\widehat{E}_7$ and $\widehat{E}_8$.
The lines with the stabilizers larger than $\{\pm1\}$ are the vertices, the midpoints of the edges and the centers of the faces of the polyhedron.
They form three orbits of $\Gamma$.
Each of these orbits consists of $|\Gamma|/|\Gamma_0|$ lines with $\Gamma_0=\mathbb{Z}_{2\nu}$.
Here $2\pi/\nu$ is the smallest angle of the rotations about the axis through the point (Table \ref{tab_McKay}).
Hence $S^4/\Gamma$ has three two-cycles $S^2/\Gamma_0$ with $\Gamma_0$ larger than $\{\pm1\}$.
For example for $\widehat{D}_{k-2}$ generated by $(v_1,v_2)\mapsto(\omega v_1,\omega^{-1}v_2)$ with $\omega=e^{\frac{\pi i}{k-2}}$ and $(v_1,v_2)\mapsto(-v_2,v_1)$ the centers of the faces are the two coordinate lines with $\Gamma_0=\mathbb{Z}_{2(k-2)}$.
The vertices and the midpoints of the edges are the two orbits of the lines $v_2=i\zeta v_1$ with $\zeta^{k-2}=1$ and with $\zeta^{k-2}=-1$.
For these lines we have $\Gamma_0=\mathbb{Z}_4$.

The M2-branes over the lines of an orbit transform in a representation $(\mathcal{R},\bar{\mathcal{R}})$ of the two factors of the flavor symmetry.
We expect the representations $\mathcal{R}$ in Table \ref{tab_McKay} from the resolution of $\mathbb{C}^2/\Gamma$.
The three orbits correspond to the three legs of the Dynkin diagram beyond the trivalent node.
The quotient of $\mathbb{CP}^1$ by $\Gamma/\{\pm1\}$ is the central curve of the resolution of $\mathbb{C}^2/\Gamma$.
Its orbifold point of the order $\nu$ at each orbit is resolved into the leg of $\nu-1$ nodes \cite{MR584445}.
We denote by $I$ the node at the end of the leg of the orbit.
The proper transform of the image in $\mathbb{C}^2/\Gamma$ of a line of the orbit meets only the exceptional curve of the node $I$, once and transversally.
Hence the M2-brane over the line carries the charge $\delta_{IJ}$ under the $U(1)$ gauge field of the exceptional curve of the node $J$, i.e.~the fundamental weight $\omega_I$.
The other weights of $\mathcal{R}$ come from the bound states of this M2-brane with the M2-branes wrapped on the exceptional curves.
Hence we expect $\mathcal{R}$ to be the representation of the highest weight $\omega_I$.
\begin{table}[htbp]
\centering
\renewcommand{\arraystretch}{1.3}
\begin{tabular}{c|c|ccc}
$\Gamma$ & polyhedron & edges & faces & vertices \\ \hline
$\widehat{D}_{k-2}$ & $(k-2)$-gon & $\bigl(4,\ k-2,\ \mathbf{2}^{k-1}_c\bigr)$ & $\bigl(2(k-2),\ 2,\ \mathbf{2k}\bigr)$ & $\bigl(4,\ k-2,\ \mathbf{2}^{k-1}_s\bigr)$ \\
$\widehat{E}_6$ & tetrahedron & $\bigl(4,\ 6,\ \mathbf{78}\bigr)$ & $\bigl(6,\ 4,\ \overline{\mathbf{27}}\bigr)$ & $\bigl(6,\ 4,\ \mathbf{27}\bigr)$ \\
$\widehat{E}_7$ & octahedron & $\bigl(4,\ 12,\ \mathbf{912}\bigr)$ & $\bigl(6,\ 8,\ \mathbf{133}\bigr)$ & $\bigl(8,\ 6,\ \mathbf{56}\bigr)$ \\
$\widehat{E}_8$ & icosahedron & $\bigl(4,\ 30,\ \mathbf{147250}\bigr)$ & $\bigl(6,\ 20,\ \mathbf{3875}\bigr)$ & $\bigl(10,\ 12,\ \mathbf{248}\bigr)$
\end{tabular}
\caption{The triples $\bigl(|\Gamma_0|,\ |\Gamma|/|\Gamma_0|,\ \mathcal{R}\bigr)$ of the order of the stabilizer, the number of the lines and the representation for the edges, the faces and the vertices of the polyhedron.
For $\widehat{D}_{k-2}$ the representations $\mathbf{2}^{k-1}_s$ and $\mathbf{2}^{k-1}_c$ are the two spinor representations of $SO(2k)$.}
\label{tab_McKay}
\end{table}

The evaluations of sections \ref{sec_B_D} and \ref{sec_B_E} reach the orders of these M2-branes for $\widehat{D}_2$ with $m\le3$, for $\widehat{D}_3$ and $\widehat{D}_4$ with $m=1,2$ and for $\widehat{D}_5$ and $\widehat{E}_6$ with $m=1$.
Here $\widehat{D}_{k-2}$ with $k=4,5,6,7$ give the singularities of types $D_4$, $D_5$, $D_6$ and $D_7$.
For $\widehat{E}_7$ with $m=1$ the evaluations reach these orders in the component of the weight $e^{2\mu}(c)$ with a weight $\mu$ of $\mathbf{56}$.
In all these evaluations the letters of the lowest degrees beyond the index of the supergravity are those of the M2-branes over the lines of an orbit.
They have the weight $u^{m|\Gamma|/|\Gamma_0|}$ and are in $(\mathcal{R},\bar{\mathcal{R}})$ with $\mathcal{R}$ of Table \ref{tab_McKay}.
These letters are given in sections \ref{sec_B_D} and \ref{sec_B_E} for all three orbits of $\widehat{D}_2$, $\widehat{D}_3$, $\widehat{D}_4$ and $\widehat{E}_6$, for the faces of $\widehat{D}_5$ and for the vertices of $\widehat{E}_7$.
These letters are the leading terms of the contributions of single M2-branes in the giant graviton expansions.
Since $u_1=u_2=u$, the M2-branes of all three orbits $\mathcal{L}$ of the lines with the stabilizers $\Gamma_{\mathcal{L}}=\mathbb{Z}_{2\nu_{\mathcal{L}}}$ enter the same expansion.
In contrast the expansion (\ref{GG_M2}) for $\mathbb{C}^2/\mathbb{Z}_k$ has separate terms only for the M2-branes of the weight $u_2^m$.
We propose the giant graviton expansion
\begin{align}
\label{GG_DE}
\cI^{m\,\mathrm{M5}}_{\Gamma}&=\cI^{AdS_7\times S^4/\Gamma}\Bigl[1+\sum_{\mathcal{L}}u^{\frac{m|\Gamma|}{|\Gamma_{\mathcal{L}}|}}\,\cI^{1\,\mathrm{M2}}_{\mathcal{L}}+\cdots\Bigr],
\\
\label{M2_DE_N1}
\cI^{1\,\mathrm{M2}}_{\mathcal{L}}&=\chi^{\mathfrak{g}\oplus\mathfrak{g}}_{(\mathcal{R}_{\mathcal{L}},\bar{\mathcal{R}}_{\mathcal{L}})}\,\PE\left[\frac{e_1(\mathbf{p})-e_3(\mathbf{p})+e_3(\mathbf{p})^{\nu_{\mathcal{L}}-1}\bigl(1-e_2(\mathbf{p})\bigr)}{1-e_3(\mathbf{p})^{\nu_{\mathcal{L}}}}\right],
\end{align}
where the dots are the terms of several M2-branes.
Here $\mathfrak{g}=\mathfrak{so}(2k),\mathfrak{e}_k$ and $\mathcal{R}_{\mathcal{L}}$ is the representation in Table \ref{tab_McKay}.
The index (\ref{M2_DE_N1}) is the orbifold index of a single M2-brane on $S^1\times S^2/\Gamma_{\mathcal{L}}$.
Here $S^2$ is the two-sphere over a line of the orbit.
The exponent of this index consists of the letters of a single M2-brane \cite{Bhattacharya:2008zy,Okazaki:2026gwj} which are invariant under $\Gamma_{\mathcal{L}}$.
These letters are the invariant terms of $\sum_{a=1}^4\frac{x_a-qx_a^{-1}}{1-q}$ at $(x_1,x_2,x_3,x_4)=(p_1,p_2,p_3,u^{-1})$ and $q=u$.
The generator of $\Gamma_{\mathcal{L}}$ rotates $S^2$ and the plane $z_4$ of section \ref{sec_M2_index}.
Hence $x_4$ and $q$ have the charge $1$.
For $|\Gamma_{\mathcal{L}}|=4$ the exponent is $\frac{e_1(\mathbf{p})-e_2(\mathbf{p})e_3(\mathbf{p})}{1-e_3(\mathbf{p})^2}$.
The flavor fugacities enter the index (\ref{M2_DE_N1}) through the characters.
Thus all the pairs of the weights of $\mathcal{R}_{\mathcal{L}}$ and $\bar{\mathcal{R}}_{\mathcal{L}}$ at the two poles have the same letters, as the $k^2$ pairs in the index (\ref{M2_Zk_N1}).
This is expected for the minuscule representations, i.e.~those in Table \ref{tab_McKay} for $\widehat{D}_{k-2}$, $\mathbf{27}$ and $\overline{\mathbf{27}}$ of $E_6$ and $\mathbf{56}$ of $E_7$.
The weights of these representations form a single orbit of the Weyl group.
For the other representations the weights form several orbits of the Weyl group.
The index (\ref{M2_DE_N1}) can then be corrected by terms of smaller representations of the flavor symmetry.
The expansions (\ref{Estring}), (\ref{SO4k}), (\ref{D4_m2}), (\ref{D5_m2}) and (\ref{E6_m1}) agree with the expansion (\ref{GG_DE}) through the degrees below those of two M2-branes.
For $\Gamma=\widehat{E}_6$ the term $-u^6\chi^{\mathfrak{e}_6\oplus\mathfrak{e}_6}_{(\mathbf{27},\overline{\mathbf{27}})\oplus(\overline{\mathbf{27}},\mathbf{27})}$ of the expansion (\ref{E6_m1}) is the letter $-e_3(\mathbf{p})$ of the index (\ref{M2_DE_N1}) with $|\Gamma_{\mathcal{L}}|=6$.
For $\Gamma=\widehat{D}_3$ with $m=2$ the same letter appears in the expansion (\ref{D5_m2}) at the degree $18$.
For $\Gamma=\widehat{D}_2$ with $m=2$ the expansion (\ref{D4_m2}) tests the exponent of the index (\ref{M2_DE_N1}) with $|\Gamma_{\mathcal{L}}|=4$.
The expansion tests the letters $e_1(\mathbf{p})$ and $-e_2(\mathbf{p})e_3(\mathbf{p})$ at the degrees $14$ and $22$ and the cancellation of $-e_3(\mathbf{p})$ and $e_3(\mathbf{p})^{\nu_{\mathcal{L}}-1}$ at the degree $18$.
Its terms of the weight $u^8$ are those of two M2-branes.

\subsubsection{Test on the Higgs branch}
\label{sec_M2_Higgs}
For $m=1$ the Higgs branch of the 6d $(1,0)$ theory gives a test of the expansion (\ref{GG_DE}) for all $\Gamma=\widehat{D}_{k-2},\widehat{E}_k$.
This test does not use the formulas of sections \ref{sec_A} and \ref{sec_B}.
For $\widehat{E}_8$ and for all but one component of the flavor charges for $\widehat{E}_7$ it is the only test, since our evaluations of the formula (\ref{B_E}) do not reach the orders of these M2-branes.

The 6d $(1,0)$ theory on a single M5-brane probing $\mathbb{C}^2/\Gamma$ compactified on $T^2$ is the class S theory \cite{Gaiotto:2009we} of type $G=SO(2k),E_k$ on a sphere with two full punctures and a simple puncture \cite{Ohmori:2015pua}.
This class S theory has the same Higgs branch.
The Hilbert series of the Higgs branch is the Hall-Littlewood index of the class S theory \cite{Gadde:2011uv,Lemos:2012ph,Mekareeya:2012tn}.
With the weight $t=e_3(\mathbf{p})=u^2$ of the moment map operators it is the sum over the dominant weights $\lambda$ of $G$,
\begin{align}
\label{HL_G}
H^{\mathrm{Higgs}}_{\Gamma}(t;a,b)&=\underbrace{\PE\bigl[t\bigl(\chi_{\mathrm{adj}}(a)+\chi_{\mathrm{adj}}(b)\bigr)\bigr]}_{\text{full punctures}}\;\underbrace{H_{\mathbb{C}^2/\Gamma}}_{\text{simple puncture}}\;\prod_{i=1}^{k}(1-t^{d^G_i})
\nonumber\\
&\quad\times\sum_{\lambda}t^{(\lambda,\omega_c)}\,\underbrace{\frac{W_{\lambda}(t)^2}{W(t)^2}\,t^{(\lambda,\rho_G-\omega_c)}P_{\lambda}(t^{\rho_G-\omega_c};t)}_{(\lambda,\alpha_c)+1+\mathcal{O}(t)}\,P_{\lambda}(a;t)\,P_{\bar{\lambda}}(b;t).
\end{align}
Here $P_{\lambda}(a;t)=\chi_{\lambda}(a)+\mathcal{O}(t)$ are the Hall-Littlewood polynomials \cite{MR1354144} for the root system of $G$ \cite{MR1817334}, and $P_{\lambda}(t^v;t)$ is the value at $e^{\mu}(a)=t^{(\mu,v)}$.
We denote by $\bar{\lambda}$ the highest weight of the conjugate representation and by $\alpha_c$ and $\omega_c$ the simple root and the fundamental weight of the trivalent node of the Dynkin diagram.
The roots have $(\alpha,\alpha)=2$.
The degrees of the Casimir invariants of $G$ are $d^G_i$, and $\rho_G$ is the Weyl vector.
The function $W_{\lambda}(t)$ is the sum of $t^{\ell(w)}$ over the elements $w$ of the stabilizer of $\lambda$ in the Weyl group, where $\ell(w)$ is the length of $w$.
The function $W(t)$ is the same sum over the whole Weyl group.
The simple puncture corresponds to the subregular nilpotent orbit.
Its factor is the Hilbert series (\ref{Hilb_G})--(\ref{Hilb_E8}) of $\mathbb{C}^2/\Gamma$.
The singularity $\mathbb{C}^2/\Gamma$ is the intersection of the Slodowy slice of this orbit with the nilpotent cone \cite{MR584445}.
For $\widehat{D}_2$ the sum (\ref{HL_G}) reproduces the Hilbert series of the closure of the minimal nilpotent orbit of $E_8\supset SO(8)_a\times SO(8)_b$ \cite{Benvenuti:2010pq} through the order $t^4$.

This sum is the counterpart of the expansion (\ref{GG_DE}) on the Higgs branch.
The term of $\lambda=0$ is the counterpart of the index of the supergravity.
The term of $\lambda$ has the leading term $\bigl((\lambda,\alpha_c)+1\bigr)u^{2(\lambda,\omega_c)}\chi_{\lambda}(a)\chi_{\bar{\lambda}}(b)$.
The fundamental weight $\omega_I$ of the node $I$ at the end of a leg satisfies
\begin{align}
\label{McKay_weight}
2(\omega_I,\omega_c)&=\frac{|\Gamma|}{|\Gamma_0|}
\end{align}
for all $\Gamma=\widehat{D}_{k-2},\widehat{E}_k$ and all the legs.
Hence the terms of $\lambda=\omega_I$ are the single M2-branes of Table \ref{tab_McKay} with the weights $u^{|\Gamma|/|\Gamma_0|}$ and the representations $(\mathcal{R},\bar{\mathcal{R}})$, including those of $\widehat{E}_7$ and $\widehat{E}_8$.
The other dominant weights $\lambda$ give the weights $u^{2(\lambda,\omega_c)}$ of several M2-branes or of an M2-brane over a general line, i.e.~a line with $\Gamma_0=\{\pm1\}$.

The terms of $\lambda=\omega_I$ also test the index (\ref{M2_DE_N1}) of a single M2-brane.
For the minuscule and the adjoint representations $\mathcal{R}$ the underbraced factors of these terms agree with the Higgs branch specialization $\PE\bigl[\frac{-t+t^{\nu_{\mathcal{L}}-1}}{1-t^{\nu_{\mathcal{L}}}}\bigr]$ of the plethystic exponential of this index through the orders below those of two M2-branes.
This agreement tests the letter $-e_3(\mathbf{p})$ for $\mathbf{27}$ of $E_6$, $\mathbf{56}$ and $\mathbf{133}$ of $E_7$ and $\mathbf{248}$ of $E_8$ and the letter $e_3(\mathbf{p})^{\nu_{\mathcal{L}}-1}$ for $\mathbf{133}$ and $\mathbf{248}$.
For $\mathbf{56}$ and $\mathbf{248}$ the underbraced factors agree with this function also through the orders $t^5$ and $t^7$, to which the denominator $1-e_3(\mathbf{p})^{\nu_{\mathcal{L}}}$ contributes.
For $\mathbf{912}$ of $E_7$ and $\mathbf{3875}$ and $\mathbf{147250}$ of $E_8$ the Higgs branch confirms the leading terms.
For the representations which are not minuscule the Hall-Littlewood polynomials also contain smaller representations.
These are the corrections to the index (\ref{M2_DE_N1}) expected in section \ref{sec_M2_DE_orb}.

\subsection{M2-branes ending on the M9-brane}
\label{sec_M2_M9}
For the M5-branes on the M9-brane the internal space of the gravity dual is the hemisphere $S^4/\mathbb{Z}_2$ bounded by the M9-brane.
The M2-branes of the weight $u_2^m$ wrap one half of a two-sphere in this hemisphere (Figure \ref{fig_S4}(b)).
We denote this half by $HS^2$.
The boundary of $HS^2$ is a circle on the M9-brane.
Hence these M2-branes end on the M9-brane.
The world-volume theory of $N$ such M2-branes is the theory of $N$ M2-branes in flat space on $S^1\times HS^2$ with a boundary condition at the M9-brane.
The index of a 3d theory on $S^1\times HS^2$ with a boundary condition is called a half-index \cite{Gadde:2013wq,Gadde:2013sca,Yoshida:2014ssa,Dimofte:2017tpi}.
It is the 3d counterpart of the half-index of the 5d theory on $S^1\times B^4$ in section \ref{sec_A}.

Consider a 3d $\mathcal{N}=4$ theory $\mathcal{T}$ on a half-space with a boundary condition $\mathcal{B}$ which preserves at least the 2d $\mathcal{N}=(0,2)$ supersymmetry.
In the conventions of \cite{Gaiotto:2019jvo,Okazaki:2019bok,Okazaki:2026epb} its half-index is defined by
\begin{align}
\label{DEF_II3d}
\II^{\mathcal{T}}_{\mathcal{B}}(t,x;q)&=\Tr\,(-1)^Fq^{J+\frac{H+C}{4}}t^{H-C}\prod_{\alpha}x_{\alpha}^{f_{\alpha}},
\end{align}
where the trace is taken over the local operators on the boundary.
As in the definition (\ref{DEF_II}) the superscript indicates the theory, and the subscript indicates the boundary condition.
The charge $J$ is the generator of the rotation of the boundary.
The other charges are those of the index (\ref{DEF_M2}), where $f_{\alpha}$ now include the Cartan generators of the global symmetries of the boundary.
The combination $R=\frac{H+C}{2}$ is the R-charge of the 2d $\mathcal{N}=(0,2)$ supersymmetry.
The charges $H-C$ and $f_{\alpha}$ commute with this supersymmetry.
Hence $q$ couples to $J+\frac R2$, and $t$ and $x_{\alpha}$ are the fugacities of flavor symmetries, as in the half-indices of the 2d $\mathcal{N}=(0,2)$ boundary conditions \cite{Dimofte:2017tpi}.
Only the operators which are annihilated by a supercharge of this supersymmetry and by its conjugate contribute.

The local operators on the boundary correspond to the states on $HS^2$ with the boundary condition $\mathcal{B}$ when we quantize the theory with the time along $S^1$.
Here $J$ rotates $HS^2$ about its axis (Figure \ref{fig_HS2}(a)).
Hence the half-index is the index of the theory $\mathcal{T}$ on $S^1\times HS^2$ with this boundary condition.

This definition applies both to the ABJM theory and to the ADHM theory of section \ref{sec_M2_index}, which describe $N$ M2-branes in flat space.
In both theories we indicate the boundary condition at the M9-brane by the subscript $\mathrm{M9}$.
This boundary condition is chiral, since the M2-branes ending on the M9-brane preserve the 2d $\mathcal{N}=(0,8)$ supersymmetry (section \ref{sec_M2_M9_bc}).
In contrast, the M2-branes ending on M5-branes preserve the non-chiral 2d $\mathcal{N}=(4,4)$ supersymmetry \cite{Berman:2009xd}.

We first describe the boundary condition of the ABJM theory (section \ref{sec_M2_M9_bc}).
We then propose a formula for the half-index of this theory and identify it with that of the M2-branes ending on the M9-brane (section \ref{sec_M2_M9_half}).
We also propose a boundary condition of the ADHM theory (section \ref{sec_M2_M9_ADHM_bc}), whose half-index is the same (section \ref{sec_M2_M9_ADHM}).
Next we compare the half-index with the index of the M5-branes (section \ref{sec_M2_M9_GG}).
Finally we relate the half-index to the characters of the current algebra of $E_8$ at level $N$ (section \ref{sec_M2_M9_E8}).

\subsubsection{Boundary condition of the ABJM theory}
\label{sec_M2_M9_bc}
We use the $U(N)_1\times U(N)_{-1}$ ABJM theory of section \ref{sec_M2_ABJM}, which describes $N$ M2-branes in flat space.
The boundary conditions of this theory at the M5-brane and at the M9-brane were studied in \cite{Berman:2009xd}.
We use the boundary condition of \cite{Lambert:2015ita} at the M9-brane, which also contains the fields on the boundary.
We denote the gauge fields of the two gauge groups by $V^{(1)}$ and $V^{(2)}$.
The scalar fields of the bifundamental chiral multiplets $A_1$, $A_2$, $B_1$ and $B_2$ are $N\times N$ matrices, which we denote by the same symbols.
A gauge transformation $(g_1,g_2)$ acts on them as $A_a\rightarrow g_1A_ag_2^{-1}$ and $B_a\rightarrow g_2B_ag_1^{-1}$ with $a=1,2$.
The superpotential of the theory is
\begin{align}
\label{W_ABJM}
\mathcal{W}&\propto\Tr(A_1B_1A_2B_2)-\Tr(A_1B_2A_2B_1).
\end{align}

\paragraph{Action of the reflection}
The M9-brane is the fixed locus of the reflection $y\rightarrow-y$.
The M2-branes extend along $y$.
Hence the reflection also reverses one direction of their world-volume.
The reversal of one direction changes the signs of the levels of the Chern-Simons terms.
The gauge groups $U(N)_1\times U(N)_{-1}$ have the opposite levels.
Hence the reflection is a symmetry of the ABJM theory when it is combined with the exchange of the two gauge groups \cite{Aharony:2008ug}.
The parity transformation of \cite{Aharony:2008ug} also acts on the scalar fields by the hermitian conjugation.
Hence it reflects four of the directions transverse to the M2-branes in addition.
The M9-brane extends along all these directions and requires the reflection of $y$ alone.
We therefore take the action of \cite{Lambert:2015ita} on the fields,
\begin{subequations}
\label{M9_parity}
\begin{align}
A_a(y)&\rightarrow A_a(-y)^{\mathsf{T}},&B_a(y)&\rightarrow B_a(-y)^{\mathsf{T}},\\
V^{(1)}(y)&\rightarrow-V^{(2)}(-y)^{\mathsf{T}},&V^{(2)}(y)&\rightarrow-V^{(1)}(-y)^{\mathsf{T}}.
\end{align}
\end{subequations}
Here $\mathsf{T}$ is the transpose.
The relations for the gauge fields hold for their components along the M9-brane.
The components along $y$ have the opposite sign.
The action on the fermions follows from the supersymmetry.
The action (\ref{M9_parity}) does not change the diagonal components of $A_a$ and $B_a$, i.e.~the positions of the M2-branes along the M9-brane.
The transpose of $g_1A_ag_2^{-1}$ is $g_2^*A_a^{\mathsf{T}}(g_1^*)^{-1}$, where $*$ is the complex conjugate.
Thus the transposition exchanges the two gauge groups.
It also exchanges the two terms of the superpotential (\ref{W_ABJM}).
Hence the superpotential changes its sign, as required for the reversal of a direction in a 3d $\mathcal{N}=2$ theory.

\paragraph{Neumann and Dirichlet boundary conditions}
The M9-brane is the boundary of the quotient by the reflection.
On this quotient we keep only the fields which are invariant under the action (\ref{M9_parity}).
This condition relates the fields at $y$ and $-y$ and fixes the boundary condition at $y=0$.
A component which is even under this action can take any value at $y=0$, but its derivative along $y$ vanishes there.
This is the Neumann boundary condition.
A component which is odd vanishes at $y=0$.
This is the Dirichlet boundary condition.
Thus the even components fluctuate on the boundary, and the odd components are frozen there.
We denote these boundary conditions (b.c.)\ by $\mathcal{N}$ and $\mathcal{D}$ for vector multiplets and by N and D for chiral multiplets and hypermultiplets.

For the gauge fields the invariance gives $V^{(2)}=-(V^{(1)})^{\mathsf{T}}$ at $y=0$.
This is the gauge field of the subgroup $\{(g,g^*)\}$ of $U(N)\times U(N)$, which is isomorphic to $U(N)$.
The gauge fields of this subgroup satisfy the Neumann boundary condition $\mathcal{N}$.
Hence $U(N)$ is the gauge group on the boundary.
The gauge fields of the other generators of $U(N)\times U(N)$ satisfy the Dirichlet boundary condition $\mathcal{D}$.

Under the gauge group on the boundary the scalar fields transform as $A_a\rightarrow gA_ag^{\mathsf{T}}$ and $B_a\rightarrow g^*B_a(g^*)^{\mathsf{T}}$.
Hence the symmetric parts of $A_a$ and $B_a$ are in the symmetric representation of $U(N)$ and in its conjugate.
The antisymmetric parts are in the antisymmetric representation and in its conjugate.
The symmetric parts are even under the action (\ref{M9_parity}) and satisfy the Neumann boundary condition N.
Their diagonal components describe the motion of the $N$ M2-branes along the M9-brane.
The antisymmetric parts are odd and satisfy the Dirichlet boundary condition D.

\paragraph{Consistency of the boundary condition}
The boundary condition should preserve the supercharge of the index and should have no gauge anomaly.
The M2-branes have the 3d $\mathcal{N}=8$ supersymmetry with the R-symmetry $SO(8)$.
The reflection of $y$ acts on each of the eight supercharges by the chirality matrix of the boundary up to a sign.
The M9-brane extends along all eight directions transverse to the M2-branes.
Hence the reflection commutes with $SO(8)$, and this sign is the same for the eight supercharges.
Thus the supercharges which are invariant under the reflection have the same chirality on the boundary.
They form the chiral 2d $\mathcal{N}=(0,8)$ supersymmetry.
In the Lagrangian of the ABJM theory only a subalgebra of this supersymmetry is manifest \cite{Berman:2009xd,Lambert:2015ita}, as for the 3d $\mathcal{N}=8$ supersymmetry at the Chern-Simons level $1$ \cite{Aharony:2008ug,Bashkirov:2010kz}.
We use the 2d $\mathcal{N}=(0,2)$ subalgebra which contains the supercharge of the index.
At the boundary a 3d $\mathcal{N}=2$ chiral multiplet splits into a 2d $\mathcal{N}=(0,2)$ chiral multiplet and a 2d $\mathcal{N}=(0,2)$ Fermi multiplet \cite{Gadde:2013sca,Dimofte:2017tpi}.
A 2d $\mathcal{N}=(0,2)$ chiral multiplet consists of a complex scalar field and a right-moving fermion.
A 2d $\mathcal{N}=(0,2)$ Fermi multiplet contains a left-moving fermion and no scalar field.
The 2d chiral multiplet remains on the boundary for the Neumann boundary condition and the 2d Fermi multiplet for the Dirichlet boundary condition.
Without couplings on the boundary the 2d $\mathcal{N}=(0,2)$ supersymmetry requires that the superpotential is constant there \cite{Okazaki:2013kaa}.
For symmetric matrices we have
\begin{align}
\label{W_zero}
\Tr(A_1B_1A_2B_2)&=\Tr\bigl((A_1B_1A_2B_2)^{\mathsf{T}}\bigr)=\Tr(B_2A_2B_1A_1)=\Tr(A_1B_2A_2B_1).
\end{align}
Hence the superpotential (\ref{W_ABJM}) vanishes on the boundary.

The gauge anomaly on the boundary has the following contributions.
The Chern-Simons terms of the two gauge groups have the opposite levels.
Their contributions cancel for $V^{(2)}=-(V^{(1)})^{\mathsf{T}}$.
A fermion of a 3d multiplet contributes one half of the anomaly of a 2d chiral fermion in the same representation \cite{Dimofte:2017tpi}.
The sign of the contribution is opposite for the Neumann and Dirichlet boundary conditions, since the fermions which remain on the boundary move in the opposite directions.
The vector multiplets form two adjoint representations of $U(N)$.
One of them satisfies the Neumann boundary condition, and the other satisfies the Dirichlet boundary condition.
Hence their contributions also cancel.
We take the contribution of a 2d chiral fermion in the fundamental representation as the unit.
For the subgroup $SU(N)$ the symmetric and antisymmetric representations then contribute $N+2$ and $N-2$, respectively.
For the $U(1)$ factor they contribute $2(N+1)$ and $2(N-1)$ with the same difference.
Hence the four chiral multiplets contribute $4\cdot\frac12\bigl((N+2)-(N-2)\bigr)=8$.
This anomaly is cancelled by eight 2d chiral fermions in the fundamental representation of $U(N)$, which exist only on the boundary \cite{Lambert:2015ita}.
They are left-moving and form 2d $\mathcal{N}=(0,2)$ Fermi multiplets.

\paragraph{Single M2-brane}
For $N=1$ the scalar fields are numbers and satisfy the Neumann boundary condition.
The sum of the Chern-Simons terms is $\frac{1}{4\pi}\int(V^{(1)}-V^{(2)})\,d(V^{(1)}+V^{(2)})$.
Each of $A_a$ and $B_a$ has the opposite charges under $V^{(1)}$ and $V^{(2)}$.
Hence the field $V^{(1)}+V^{(2)}$ appears only in the Chern-Simons terms.
The integral over $V^{(1)}+V^{(2)}$ therefore sets $V^{(1)}-V^{(2)}$ to a trivial gauge field.
On the boundary we have $V^{(1)}-V^{(2)}=2V^{(1)}$.
Hence the gauge group $U(1)$ on the boundary is reduced to $\mathbb{Z}_2$.
The eight complex 2d chiral fermions have the charge $1$ and are odd under $\mathbb{Z}_2$.
The scalar fields have the charges $\pm2$ and are even.
Thus the boundary carries $16$ real 2d chiral fermions with the projection onto the states which are invariant under $\mathbb{Z}_2$.
The gauge field of $\mathbb{Z}_2$ has two holonomies around the boundary circle of $HS^2$.
The fermions are antiperiodic for the trivial holonomy and periodic for the other one, as we explain in section \ref{sec_M2_M9_half}.
In \cite{Lambert:2015ita} this projection was chosen by an argument of locality.
Here it follows from the Chern-Simons terms.
These are the fermions of the heterotic string for one factor of the gauge group $E_8\times E_8$ \cite{Gross:1984dd}.
They give the current algebra of $E_8$ at level one, as expected for an M2-brane ending on the M9-brane \cite{Horava:1995qa}.
In the half-index below this projection follows from the sum over the fluxes.

\subsubsection{Half-index of the ABJM theory}
\label{sec_M2_M9_half}
We now give the half-index (\ref{DEF_II3d}) of the ABJM theory with the boundary condition of section \ref{sec_M2_M9_bc}.
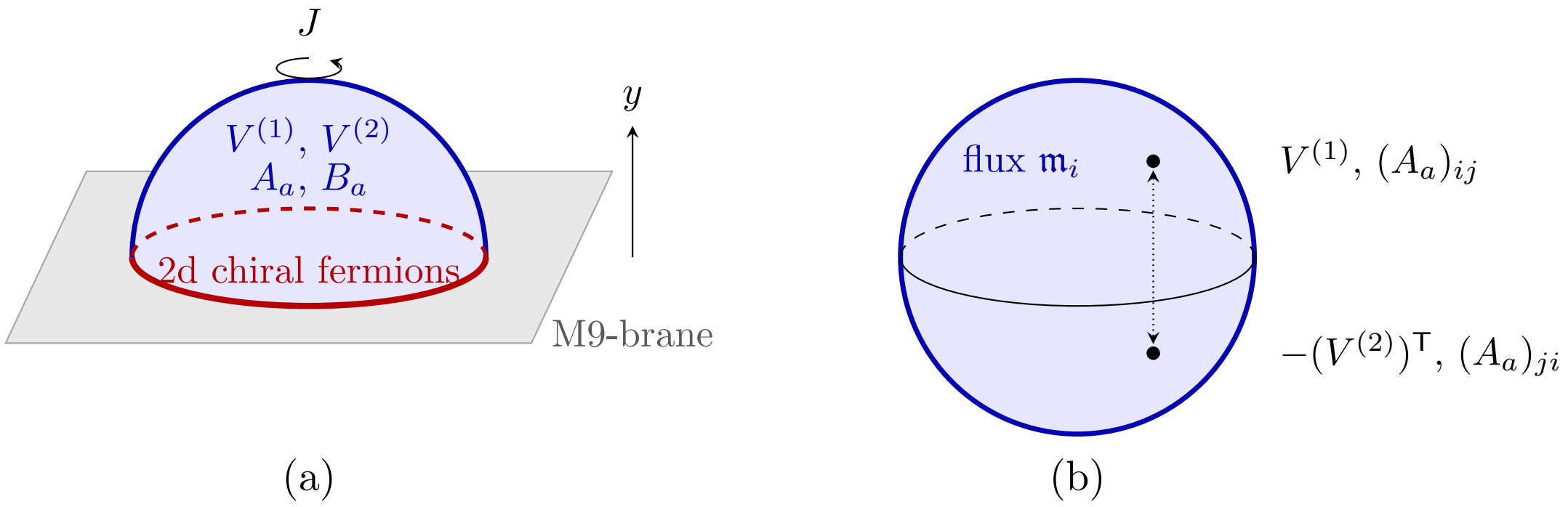
\begin{figure}[htbp]
\centering
\begin{tikzpicture}[scale=0.92,>=stealth]
\def\R{1.75}\def\e{16}
\begin{scope}
\fill[gray!18] (-3.0,-0.85) -- (2.2,-0.85) -- (3.0,0.85) -- (-2.2,0.85) -- cycle;
\draw[gray!70] (-3.0,-0.85) -- (2.2,-0.85) -- (3.0,0.85) -- (-2.2,0.85) -- cycle;
\fill[blue!10] (-\R,0) arc[start angle=180, end angle=0, radius=\R] arc[x radius=\R, y radius={\R*sin(\e)}, start angle=360, end angle=180];
\draw[line width=1.3pt,blue!70!black] (-\R,0) arc[start angle=180, end angle=0, radius=\R];
\draw[dashed,line width=1.0pt,red!70!black] (\R,0) arc[x radius=\R, y radius={\R*sin(\e)}, start angle=0, end angle=180];
\draw[line width=1.6pt,red!70!black] (-\R,0) arc[x radius=\R, y radius={\R*sin(\e)}, start angle=180, end angle=360];
\draw[->] (0,1.97) arc[x radius=0.32,y radius=0.1,start angle=90,end angle=410];
\node[above] at (0.0,2.05) {\small $J$};
\node[blue!70!black] at (0,1.18) {\small $V^{(1)},\,V^{(2)}$};
\node[blue!70!black] at (0,0.76) {\small $A_a,\,B_a$};
\node[red!70!black] at (0,-0.12) {\small 2d chiral fermions};
\node[gray!70!black,anchor=west] at (2.25,-0.75) {\small M9-brane};
\draw[->] (3.2,0.0) -- (3.2,1.3) node[above] {\small $y$};
\node at (0,-2.2) {(a)};
\end{scope}
\begin{scope}[xshift=7.6cm]
\fill[blue!10] (0,0) circle (\R);
\draw[line width=1.3pt,blue!70!black] (0,0) circle (\R);
\draw[dashed] (\R,0) arc[x radius=\R, y radius={\R*sin(\e)}, start angle=0, end angle=180];
\draw (-\R,0) arc[x radius=\R, y radius={\R*sin(\e)}, start angle=180, end angle=360];
\fill (0.75,0.95) circle (1.9pt); \fill (0.75,-0.95) circle (1.9pt);
\draw[<->,densely dotted] (0.75,0.86) -- (0.75,-0.86);
\node[anchor=west] at (1.85,0.95) {\small $V^{(1)}$, $(A_a)_{ij}$};
\node[anchor=west] at (1.85,-0.95) {\small $-(V^{(2)})^{\mathsf{T}}$, $(A_a)_{ji}$};
\node[blue!70!black] at (-0.55,0.95) {\small flux $\mathfrak{m}_i$};
\node at (0,-2.2) {(b)};
\end{scope}
\end{tikzpicture}
\caption{(a) The M2-branes on $HS^2$ ending on the M9-brane. The gauge fields and the chiral multiplets of the ABJM theory live on $HS^2$, and the eight 2d chiral fermions live on the boundary circle.
(b) The unfolding of $HS^2$ to $S^2$. The dotted line connects a point and its image under the reflection. The fields at the two points form a single $U(N)$ gauge field and, for each $a$ and each pair $i<j$, a single component of a chiral multiplet on $S^2$.}
\label{fig_HS2}
\end{figure}

\paragraph{Contributions of the fields}
The gauge invariant local operators on the boundary are products of the fields and of their derivatives, i.e.~of letters.
In the presence of fluxes they are monopole operators on the boundary which are dressed by the letters.
The gauge group on the boundary is $U(N)$.
The integral over its holonomies $s_i$ around $S^1$ selects the gauge invariant operators.
We write the weights of the fields in terms of the fugacities $x_a$ of the relations (\ref{x_def}).
A derivative along the boundary has the weight $q=x_1x_2x_3x_4$.
The fields contribute to the integrand as follows \cite{Gadde:2013sca,Yoshida:2014ssa,Dimofte:2017tpi}.
\begin{itemize}
\item Consider a component of a 3d chiral multiplet.
We denote by $w$ the weight of the scalar field of this component, which contains the holonomies $s_i$ to the powers of its gauge charges.
For the Neumann boundary condition N the scalar field and its derivatives contribute the letters $wq^n$ with $n\ge0$.
Their total contribution is $\frac{1}{(w;q)_{\infty}}$.
For the Dirichlet boundary condition D the scalar field vanishes on the boundary.
A fermion of the multiplet and its derivatives contribute the letters $-w^{-1}q^{n+1}$ with $n\ge0$.
Their total contribution is $(qw^{-1};q)_{\infty}$.
\item The vector multiplet contributes $(q;q)_{\infty}^N\prod_{i\neq j}(s_i/s_j;q)_{\infty}$ for the Neumann boundary condition $\mathcal{N}$ and $(q;q)_{\infty}^{-N}\prod_{i\neq j}(qs_i/s_j;q)_{\infty}^{-1}$ for the Dirichlet boundary condition $\mathcal{D}$.
\item On the boundary the Cartan components of the gauge fields satisfy $V^{(1)}_i+V^{(2)}_i=0$ by the Dirichlet boundary condition $\mathcal{D}$.
Hence the flux of $V^{(1)}_i+V^{(2)}_i$ through $HS^2$ is an integer $\mathfrak{m}_i$, as for a closed surface.
The half-index contains the sum over these fluxes \cite{Dimofte:2017tpi}.
\item The 2d chiral fermion $l$ with $l=1,\cdots,8$ is in the fundamental representation of $U(N)$.
Its component $i$ has the weight $w=s_iy_l$, and the complex conjugate of this component has the weight $w^{-1}$.
Here $y_l$ is the fugacity of the number $F_l$ of this fermion, which is one of the charges $f_{\alpha}$ in the definition (\ref{DEF_II3d}).
If this fermion is antiperiodic around the boundary circle, its component $i$ contributes the letters $-w^{\pm1}q^{n+\frac12}$ with $n\ge0$.
If it is periodic, it contributes the letters $-w^{\pm1}q^{n+1}$ and has a zero mode.
\end{itemize}
Table \ref{tab_M9_bc} summarizes the boundary conditions and the contributions of the fields.
\begin{table}[htbp]
\centering
\renewcommand{\arraystretch}{1.3}
\small
\setlength{\tabcolsep}{5pt}
\begin{tabular}{l|c|l}
fields & b.c. & contribution to the half-index \\ \hline
vector multiplet of $\{(g,g^*)\}\cong U(N)$ & $\mathcal{N}$ & $(q;q)_{\infty}^N\prod_{i\neq j}(s_i/s_j;q)_{\infty}$ and the integral over $s_i$ \\
vector multiplet of the other generators & $\mathcal{D}$ & $(q;q)_{\infty}^{-N}\prod_{i\neq j}(qs_i/s_j;q)_{\infty}^{-1}$ and the sum over $\mathfrak{m}_i$ \\
symmetric parts of $A_a$ and $B_a$ & N & $(w;q)_{\infty}^{-1}$ for each component \\
antisymmetric parts of $A_a$ and $B_a$ & D & $(qw^{-1};q)_{\infty}$ for each component \\
eight 2d chiral fermions & -- & $\Psi_{\mathfrak{m}_i}(s_iy_l)$ for each component
\end{tabular}
\caption{The boundary conditions (b.c.)\ of the ABJM theory at the M9-brane and the contributions of the fields to the half-index.
The products in the first four rows are those without fluxes.
Here $w$ is the weight of the scalar field.
The functions $\Psi_{\mathfrak{m}}$ are given in the relation (\ref{F_NS_R}).}
\label{tab_M9_bc}
\end{table}

\paragraph{Unfolding}
It is convenient to unfold $HS^2$ to the two-sphere $S^2$ (Figure \ref{fig_HS2}(b)).
On $S^2$ we consider the $U(N)$ gauge field which is $V^{(1)}$ on the upper hemisphere and the image $-(V^{(2)})^{\mathsf{T}}$ of $V^{(2)}$ on the lower hemisphere.
The Chern-Simons levels of $V^{(1)}$ and $V^{(2)}$ are $1$ and $-1$.
The reflection changes the sign of a Chern-Simons level.
Hence the gauge field on $S^2$ has the Chern-Simons level $1$ on both hemispheres.
Its fluxes through $S^2$ are the integers $\mathfrak{m}_i$.
The two vector multiplets form a single vector multiplet of $U(N)$ on $S^2$.
The components $(i,j)$ and $(j,i)$ with $i\neq j$ of the matrix $A_a$ form a single field on $S^2$.
This field is $(A_a)_{ij}$ on the upper hemisphere and the image of $(A_a)_{ji}$ on the lower hemisphere.
The boundary conditions of the symmetric and antisymmetric parts are the conditions that this field and its derivative are continuous at the equator.
At each point the field couples to the $i$-th component of the gauge field at this point and to the $j$-th component at its image.
The reflection changes the sign of a flux.
Hence the field feels the flux $\mathfrak{m}_i-\mathfrak{m}_j$ through $S^2$ and has the gauge charges of $s_is_j$.
Its contribution contains the letters of both boundary conditions N and D.
In this flux each letter is multiplied by $q^{\mu_{ij}}$ with $\mu_{ij}=\frac12|\mathfrak{m}_i-\mathfrak{m}_j|$.
We call this contribution the unfolding of N and D b.c.
In the same way the contribution of the vector multiplet on $S^2$ is the unfolding of $\mathcal{N}$ and $\mathcal{D}$ b.c.
The diagonal components $(A_a)_{ii}$ remain on $HS^2$ with the Neumann boundary condition N and feel no flux.
The same holds for $B_a$ with the opposite gauge charges.

\paragraph{Formula}
We propose that the half-index of the ABJM theory is
\begin{align}
\label{M9_half}
&\II^{U(N)_1\times U(N)_{-1}\,\textrm{ABJM}}_{\mathrm{M9}}
=\frac{1}{N!}\sum_{\mathfrak{m}\in\mathbb{Z}^N}\oint\prod_{i=1}^N\frac{ds_i}{2\pi is_i}\;
\underbrace{\prod_{i=1}^N(-s_i)^{\mathfrak{m}_i}}_{\text{Chern-Simons terms}}\quad
\underbrace{\prod_{i\neq j}\Bigl(1-q^{\mu_{ij}}\frac{s_i}{s_j}\Bigr)}_{\substack{\text{unfolding of $\mathcal{N}$ and $\mathcal{D}$ b.c.}\\ \text{of vector multiplets}}}
\nonumber\\*
&\times\underbrace{\prod_{i=1}^N\frac{1}{(x_1s_i^2;q)_{\infty}(x_2s_i^2;q)_{\infty}(x_3s_i^{-2};q)_{\infty}(x_4s_i^{-2};q)_{\infty}}}_{\text{N b.c.\ of $(A_a)_{ii}$ and $(B_a)_{ii}$}}\;
\underbrace{\prod_{i=1}^N\prod_{l=1}^8\Psi_{\mathfrak{m}_i}(s_iy_l)}_{\text{2d chiral fermions}}
\nonumber\\*
&\times\underbrace{\prod_{i<j}\prod_{b=1}^2\frac{(q^{1+\mu_{ij}}x_b^{-1}s_i^{-1}s_j^{-1};q)_{\infty}}{(q^{\mu_{ij}}x_bs_is_j;q)_{\infty}}
\prod_{b=3}^4\frac{(q^{1+\mu_{ij}}x_b^{-1}s_is_j;q)_{\infty}}{(q^{\mu_{ij}}x_bs_i^{-1}s_j^{-1};q)_{\infty}}}_{\text{unfolding of N and D b.c.\ of $(A_a)_{ij}$ and $(B_a)_{ij}$ with $i\neq j$}}
\end{align}
with the functions
\begin{align}
\label{F_NS_R}
\Psi_{\mathfrak{m}}(w)&=\begin{cases}
(q^{\frac12}w;q)_{\infty}(q^{\frac12}w^{-1};q)_{\infty}&\mathfrak{m}\ \text{even}\cr
q^{\frac18}\bigl(w^{\frac12}-w^{-\frac12}\bigr)(qw;q)_{\infty}(qw^{-1};q)_{\infty}&\mathfrak{m}\ \text{odd}.\cr
\end{cases}
\end{align}
The integrand is expanded in $x_a$, and the integral takes its term independent of $s_i$.
At the Chern-Simons level $1$ a flux $\mathfrak{m}_i$ carries the gauge charge $\mathfrak{m}_i$.
Hence the Chern-Simons terms give the powers $s_i^{\mathfrak{m}_i}$.
The sign $(-1)^{\mathfrak{m}_i}$ follows from the spin-statistics relation, as in section \ref{sec_M2_ABJM}.
The zero-point charges of the vector multiplets and of the off-diagonal components cancel as for the ABJM theory in flat space.
The functions $\Psi_{\mathfrak{m}}$ depend on the parity of the flux for the following reason.
In the localization the flux is uniform on $S^2$.
Hence each hemisphere carries one half of the flux $\mathfrak{m}_i$, and the holonomy of the gauge field around the boundary circle is $(-1)^{\mathfrak{m}_i}$.
The boundary circle is contractible in $HS^2$.
Hence the 2d chiral fermions are antiperiodic around it when this holonomy is trivial.
Thus they are antiperiodic for even $\mathfrak{m}_i$ and periodic for odd $\mathfrak{m}_i$.
In the latter case the factor $w^{\frac12}-w^{-\frac12}$ of the function (\ref{F_NS_R}) is the contribution of the zero mode, and $q^{\frac18}$ is that of the zero-point energy.
If all the fluxes $\mathfrak{m}_i$ are shifted by $2$, the integrand is multiplied by $\prod_is_i^2$.
Hence the sum over these shifts restricts $\prod_is_i$ to the values $\pm1$, as we found for $N=1$ in section \ref{sec_M2_M9_bc}.

\paragraph{Half-index of the M2-branes}
We denote by $\II^{N\,\mathrm{M2}}_{\mathrm{M9}}$ the half-index of $N$ M2-branes ending on the M9-brane.
We propose that this half-index is equal to the half-index (\ref{M9_half}) of the ABJM theory,
\begin{align}
\label{M2_ABJM_M9}
\II^{N\,\mathrm{M2}}_{\mathrm{M9}}&=\II^{U(N)_1\times U(N)_{-1}\,\textrm{ABJM}}_{\mathrm{M9}}.
\end{align}
The planes $z_a$ with the fugacities $x_a$ then lie along the M9-brane, and the charges $F_l$ are the Cartan generators of $E_8$.
The fugacities $y_l$ are those of the index (\ref{DEF_M9}), i.e.~$y_l=x_l$ for $l=1,\cdots,7$ and $y_8=x_8^{-1}$ in the notation of section \ref{sec_M5_index}.
Hence the charge $F_8$ of this section is minus that of section \ref{sec_M5_index}.
In this convention the weights of the representation $\mathbf{128}$ of $SO(16)$ have an odd number of the minus signs.
We use it because the spin-statistics relation fixes the signs of the half-index (\ref{M9_half}) and these signs select this chirality.
In this section we write $y_l$ to distinguish them from the fugacities $x_a$ of the planes, and we omit $y_l$ also from the arguments of the characters.

\paragraph{Single M2-brane}
For $N=1$ the half-index can be computed exactly.
The sum over the fluxes gives the average over $s_1=\pm1$,
\begin{align}
\label{Xi_M9_1}
\II^{1\,\mathrm{M2}}_{\mathrm{M9}}&=\underbrace{\frac12\sum_{s=\pm1}\Bigl(\prod_{l=1}^8\Psi_0(sy_l)-s\prod_{l=1}^8\Psi_1(sy_l)\Bigr)}_{\chi^{\widehat{\mathfrak{e}}_8}_{1}(q)}\;\prod_{a=1}^4\frac{1}{(x_a;q)_{\infty}}.
\end{align}
Here
\begin{align}
\label{E8_level1}
\chi^{\widehat{\mathfrak{e}}_8}_{1}(q)&=1+\chi^{\mathfrak{e}_8}_{\mathbf{248}}\,q+\bigl(\chi^{\mathfrak{e}_8}_{\mathbf{3875}}+\chi^{\mathfrak{e}_8}_{\mathbf{248}}+1\bigr)q^2+\bigl(\chi^{\mathfrak{e}_8}_{\mathbf{30380}}+\chi^{\mathfrak{e}_8}_{\mathbf{3875}}+2\chi^{\mathfrak{e}_8}_{\mathbf{248}}+1\bigr)q^3+\mathcal{O}(q^4)
\end{align}
is the character of the vacuum representation of the affine Lie algebra of $E_8$ at level one \cite{MR595581}.
The two terms in the parentheses of the half-index (\ref{Xi_M9_1}) are the contributions of the antiperiodic and periodic fermions.
The average over $s$ keeps the states with an even number of the antiperiodic fermions and the states of one chirality for the zero modes of the periodic fermions.
At the order $q$ these states are in the representations $\mathbf{120}$ and $\mathbf{128}$ of $SO(16)$, which form $\mathbf{248}$ of $E_8$.
In terms of the fluxes the $248$ currents arise as follows.
The fermions with $\mathfrak{m}_1=0$ give the $64$ currents of the manifest symmetry $U(8)$.
The fluxes $\pm1$, $\pm2$ and $\pm3$ give $56$, $28$ and $8$ currents each.
The second factor of the half-index (\ref{Xi_M9_1}) is the contribution of the four complex scalar fields.
The letters $-\frac{qx_a^{-1}}{1-q}$ of the fermions in the index (\ref{M2_Zk_N1}) of a single M2-brane for $k=1$ are absent because of the Neumann boundary condition.
Up to a power of $p_3$ the character (\ref{E8_level1}) with $p_3$ in place of $q$ is also a factor of the elliptic genus of a single E-string \cite{Klemm:1996hh,Kim:2014dza}, i.e.~of the M2-brane stretched between the M9-brane and an M5-brane.

\subsubsection{Boundary condition of the ADHM theory}
\label{sec_M2_M9_ADHM_bc}
The ADHM theory of section \ref{sec_M2_ADHM} gives a second description of the M2-branes ending on the M9-brane.
The boundary conditions of the Abelian ADHM theories for an M2-brane ending on M5-branes were studied in \cite{Okazaki:2025rjl}.
The $\mathcal{N}=(0,4)$ boundary conditions of the ADHM theories with Nahm poles were studied in \cite{Okazaki:2026epb}.

\paragraph{Type IIA configuration}
The ADHM theory is the world-volume theory of $N$ D2-branes in the presence of a D6-brane in type IIA string theory.
Its topological charge is the momentum along the M-theory circle.
The monopole operators of the weights $x_1$ and $x_2$ have the topological charges $-1$ and $+1$.
Hence the M-theory circle rotates the planes $z_1$ and $z_2$ in the opposite directions.
The D6-brane lies at the fixed locus $z_1=z_2=0$ of the circle.

Since the M9-brane extends along the planes $z_a$, the circle lies along the M9-brane.
As in section \ref{sec_neck_M9} the reduction needs the Wilson line which breaks $E_8$ to $SO(16)$.
With this Wilson line the M9-brane becomes the O8-plane with the eight D8-branes.
Since the circle shrinks on its fixed locus, we realize the Wilson line as in section \ref{sec_A_M9}, i.e.~by the reduction along the circle generated by $R_2-R_1+F_8$.
Here the sign of $F_8$ is that of section \ref{sec_M2_M9_half}.
Then the gauge field on the D8-brane of the eighth flavor has a unit flux on the two-sphere which surrounds the D6-brane.
As in section \ref{sec_A_M9} we interpret this flux as that of the D6-brane which ends on this D8-brane.
Thus the D2-branes end on the O8-plane with the D8-branes at $y=0$, and the D6-brane ends on one of these D8-branes (Table \ref{tab_IIA_M2}).
\begin{table}[htbp]
\centering
\begin{tabular}{l|cc|c|cc|cc|ccc}
 & \multicolumn{2}{c|}{boundary} & $y$ & \multicolumn{2}{c|}{$z_3$} & \multicolumn{2}{c|}{$z_4$} & \multicolumn{3}{c}{$\mathbb{R}^3$} \\ \hline
D2-branes & $\scriptstyle\bigcirc$ & $\scriptstyle\bigcirc$ & $+$ & $\times$ & $\times$ & $\times$ & $\times$ & $\times$ & $\times$ & $\times$ \\
D6-brane & $\scriptstyle\bigcirc$ & $\scriptstyle\bigcirc$ & $+$ & $\scriptstyle\bigcirc$ & $\scriptstyle\bigcirc$ & $\scriptstyle\bigcirc$ & $\scriptstyle\bigcirc$ & $\times$ & $\times$ & $\times$ \\
O8-plane and D8-branes & $\scriptstyle\bigcirc$ & $\scriptstyle\bigcirc$ & $\times$ & $\scriptstyle\bigcirc$ & $\scriptstyle\bigcirc$ & $\scriptstyle\bigcirc$ & $\scriptstyle\bigcirc$ & $\scriptstyle\bigcirc$ & $\scriptstyle\bigcirc$ & $\scriptstyle\bigcirc$ \\
\end{tabular}
\caption{The directions of the D2-branes, the D6-brane, the O8-plane and the D8-branes in type IIA string theory for the M2-branes ending on the M9-brane.
The first two directions are those of the boundary of the D2-branes.
The space $\mathbb{R}^3$ is the quotient of the planes $z_1$ and $z_2$ by the M-theory circle.
The symbols $\scriptstyle\bigcirc$ and $\times$ are those of Table \ref{tab_IIA_A}, and $+$ denotes the half-line $y\ge0$.}
\label{tab_IIA_M2}
\end{table}

\paragraph{Action of the reflection}
We denote by $V$ the gauge field of $U(N)$.
We denote by $\Phi$, $X$ and $Y$ the scalar fields of the adjoint chiral multiplets with the weights $x_1x_2$, $x_3$ and $x_4$.
These scalar fields are $N\times N$ matrices.
We denote by $\phi$ and $\widetilde{\phi}$ the scalar fields of the fundamental hypermultiplet.
The orientifold projection of the O8-plane breaks the gauge group $U(N)$ to $O(N)$ on the boundary.
The theory of $N$ E-strings, i.e.~of $N$ D2-branes stretched between the O8-plane and an NS5-brane, has the gauge group $O(N)$ for the same reason \cite{Kim:2014dza}.
The reflection $y\rightarrow-y$ acts on the fields as
\begin{align}
\label{ADHM_M9_parity}
(\Phi,X,Y)&\rightarrow(\Phi^{\mathsf{T}},X^{\mathsf{T}},Y^{\mathsf{T}}),&V&\rightarrow-V^{\mathsf{T}},
\end{align}
where the fields on the right-hand sides are at $-y$ and the second relation holds for the components of $V$ along the boundary.

\paragraph{Neumann and Dirichlet boundary conditions}
As in section \ref{sec_M2_M9_bc} the fields which are even under this action satisfy the Neumann boundary condition, and those which are odd satisfy the Dirichlet boundary condition.
Hence the boundary condition is the following.
\begin{itemize}
\item The gauge fields of $O(N)$ satisfy the Neumann boundary condition $\mathcal{N}$.
The gauge fields of the other generators of $U(N)$ satisfy the Dirichlet boundary condition $\mathcal{D}$.
\item The symmetric parts of $\Phi$, $X$ and $Y$ satisfy the Neumann boundary condition N, and the antisymmetric parts satisfy the Dirichlet boundary condition D.
These are the conditions of $A_a$ and $B_a$ in the ABJM theory.
\item The fields $\phi$ and $\widetilde{\phi}$ come from the strings between the D2-branes and the D6-brane.
Since the D6-brane ends on a D8-brane, we take the Dirichlet boundary condition D for both of them.
\item The strings between the D2-branes and the other seven D8-branes give seven 2d chiral fermions in the vector representation of $O(N)$.
Their flavor symmetry is $SO(14)$ with the fugacities $y_1,\cdots,y_7$.
\end{itemize}
These are chiral half-BPS boundary conditions of the 3d $\mathcal{N}=4$ vector multiplet and hypermultiplets \cite{Chung:2016pgt,Okazaki:2019bok}.
The four real scalar fields in each component of a hypermultiplet satisfy the same boundary condition.
For the non-chiral half-BPS boundary conditions two of them satisfy N b.c.\ and the other two satisfy D b.c.\ \cite{Bullimore:2016nji,Chung:2016pgt}.
As for the ABJM theory only a subalgebra of the 2d $\mathcal{N}=(0,8)$ supersymmetry is manifest.

\paragraph{Consistency of the boundary condition}
The two consistency conditions of section \ref{sec_M2_M9_bc} are also satisfied.
The superpotential $\mathcal{W}\propto\Tr\Phi\bigl([X,Y]+\phi\widetilde{\phi}\bigr)$ vanishes on the boundary, since $\phi$ and $\widetilde{\phi}$ vanish there and $\Tr\Phi[X,Y]$ vanishes for symmetric matrices.
For the gauge anomaly of $O(N)$ we take the contribution of a complex 2d chiral fermion in the vector representation as the unit.
The gaugino of a 3d vector multiplet with the Neumann boundary condition contributes with the sign of a fermion of a 3d chiral multiplet with the Dirichlet boundary condition \cite{Dimofte:2017tpi}.
The gauge fields of $O(N)$ are the antisymmetric part of $V$.
Hence the vector multiplet contributes as an adjoint chiral multiplet whose symmetric part satisfies the Neumann boundary condition and whose antisymmetric part satisfies the Dirichlet boundary condition.
Hence the vector multiplet and the three adjoint chiral multiplets contribute $4\cdot\frac12\bigl((N+2)-(N-2)\bigr)=8$.
The two chiral multiplets of the fundamental hypermultiplet with the Dirichlet boundary condition contribute $-2\cdot\frac12=-1$.
The seven 2d chiral fermions contribute $-7$.
Hence the gauge anomaly cancels.

\subsubsection{Half-index of the ADHM theory}
\label{sec_M2_M9_ADHM}
In the same way we give the half-index (\ref{DEF_II3d}) of the ADHM theory with the boundary condition of section \ref{sec_M2_M9_ADHM_bc}.
We then compare it with the half-index of the ABJM theory.

\paragraph{Unfolding}
As in section \ref{sec_M2_M9_half} we unfold $HS^2$ to $S^2$.
We denote by $\varsigma_i$ the holonomy of the $i$-th color around $S^1$ and by $n_i$ the flux of this color through $S^2$.
The reflection (\ref{ADHM_M9_parity}) maps the $i$-th color to a color $i^*$ with the holonomy $\varsigma_i^{-1}$ and the same flux, where $(i^*)^*=i$.
The colors with $i^*\neq i$ form pairs.
We denote the number of these pairs by $r$.
The colors of the $c$-th pair are $2c-1$ and $2c$.
The other $N-2r$ colors are fixed, i.e.~they satisfy $i^*=i$.
Hence the holonomies are
\begin{align}
\label{hol_ADHM_refl}
(\varsigma_{2c-1},\varsigma_{2c})&=(s_c,s_c^{-1})\quad(1\le c\le r),&\varsigma_i&=\pm1\quad(2r<i\le N).
\end{align}
These are the eigenvalues of the elements of $O(N)$, as expected for the gauge group $O(N)$ on the boundary.
As for the ABJM theory each hemisphere carries one half of the flux $n_i$, and the holonomy of the gauge field around the boundary circle is $(-1)^{n_i}$.

\paragraph{Contributions of the fields}
The components $(i,j)$ and $(j^*,i^*)$ of $\Phi$, $X$, $Y$ and of the vector multiplet with $j\neq i^*$ form a single field on $S^2$.
This field feels the flux $n_i-n_j$.
Its contribution is the unfolding of the two boundary conditions as in section \ref{sec_M2_M9_half}.
The component $(i,i^*)$ is mapped to itself and belongs to the symmetric part.
Hence its scalar fields satisfy the Neumann boundary condition N, and its gauge field satisfies the Dirichlet boundary condition $\mathcal{D}$.
The fundamental hypermultiplet satisfies the Dirichlet boundary condition D.
Hence only the letters of its fermions contribute.

\paragraph{Formula}
We propose that the half-index of the ADHM theory is
\begin{align}
\label{ADHM_M9_flat}
&\II^{U(N)\,\textrm{ADHM-}[1]}_{\mathrm{M9}}
=\sum_{r=0}^{\lfloor\frac N2\rfloor}\frac{1}{2^{N-r}\,r!\,(N-2r)!}\sum_{n,\varsigma}\;\oint\prod_{c=1}^r\frac{ds_c}{2\pi is_c}\;
\underbrace{\prod_{i=1}^N(-1)^{\lfloor\frac{n_i}{2}\rfloor}(-\varsigma_i)^{n_i}\Bigl(\frac{x_2}{x_1}\Bigr)^{\frac{n_i}{4}}}_{\text{monopole operators}}
\nonumber\\*
&\times
\underbrace{\prod_{i=1}^N\prod_{l=1}^7\Psi_{n_i}(\varsigma_iy_l)}_{\text{2d chiral fermions}}\;
\underbrace{\prod_{i=1}^Nq^{\frac{n_i^2}{8}}\varsigma_i^{\frac{n_i}{2}}\bigl(q^{1+\frac{n_i}{2}}(x_3x_4)^{-\frac12}\varsigma_i;q\bigr)_{\infty}\bigl(q^{1-\frac{n_i}{2}}(x_3x_4)^{-\frac12}\varsigma_i^{-1};q\bigr)_{\infty}}_{\text{D b.c.\ of the fundamental hypermultiplet}}
\nonumber\\
&\times
\underbrace{\biggl[\frac{(x_3x_4;q)_{\infty}(qx_3^{-1};q)_{\infty}(qx_4^{-1};q)_{\infty}}{(x_1x_2;q)_{\infty}(x_3;q)_{\infty}(x_4;q)_{\infty}}\biggr]^r}_{\substack{\text{unfolding of N and D b.c.\ of}\\ \text{$\Phi_{ii}$, $X_{ii}$ and $Y_{ii}$ with $i\neq i^*$}}}\;
\underbrace{\prod_{i=1}^N\frac{1}{(x_1x_2\frac{\varsigma_i}{\varsigma_{i^*}};q)_{\infty}(q\frac{\varsigma_i}{\varsigma_{i^*}};q)_{\infty}(x_3\frac{\varsigma_i}{\varsigma_{i^*}};q)_{\infty}(x_4\frac{\varsigma_i}{\varsigma_{i^*}};q)_{\infty}}}_{\text{N b.c.\ of $\Phi_{ii^*}$, $X_{ii^*}$ and $Y_{ii^*}$ and $\mathcal{D}$ b.c.\ of $V_{ii^*}$}}
\nonumber\\*
&\times
\underbrace{\sideset{}{'}\prod_{(i,j)}\Bigl(1-q^{\mu_{ij}}\frac{\varsigma_i}{\varsigma_j}\Bigr)\frac{(q^{\mu_{ij}}x_3x_4\frac{\varsigma_i}{\varsigma_j};q)_{\infty}(q^{\mu_{ij}+1}x_3^{-1}\frac{\varsigma_i}{\varsigma_j};q)_{\infty}(q^{\mu_{ij}+1}x_4^{-1}\frac{\varsigma_i}{\varsigma_j};q)_{\infty}}{(q^{\mu_{ij}}x_1x_2\frac{\varsigma_i}{\varsigma_j};q)_{\infty}(q^{\mu_{ij}}x_3\frac{\varsigma_i}{\varsigma_j};q)_{\infty}(q^{\mu_{ij}}x_4\frac{\varsigma_i}{\varsigma_j};q)_{\infty}}}_{\text{unfolding of $\mathcal{N}$ and $\mathcal{D}$ b.c.\ of $V_{ij}$ and of N and D b.c.\ of $\Phi_{ij}$, $X_{ij}$ and $Y_{ij}$}}
\end{align}
with $\mu_{ij}=\frac12|n_i-n_j|$ and with the functions (\ref{F_NS_R}).
The sum is over the integers $n_{2c-1}=n_{2c}$ of the pairs, over the integers $n_i$ of the fixed colors and over the signs $\varsigma_i$ of the fixed colors.
The product with the prime is over $i\neq j$ with $j\neq i^*$ and contains one of the two pairs $(i,j)$ and $(j^*,i^*)$, since they are the components of a single field.
The factor $\frac{1}{2^{N-r}r!(N-2r)!}$ contains the order $2^rr!$ of the Weyl group of the pairs, the number $(N-2r)!$ of the permutations of the fixed colors and $\frac12$ for each sign $\varsigma_i$.
The factor $(x_2/x_1)^{\frac{n_i}{4}}=z^{\frac{n_i}{2}}$ is the weight of the topological charge.
The factor $(-\varsigma_i)^{n_i}$ has the same form as the factor $(-s_i)^{\mathfrak{m}_i}$ of the half-index (\ref{M9_half}).
When the flux is shifted by $2$, the fermion number of the vacuum of each 2d chiral fermion changes by $1$.
For the seven 2d chiral fermions this gives the sign $(-1)^{\lfloor\frac{n_i}{2}\rfloor}$.
For the eight 2d chiral fermions of the ABJM theory these signs cancel.
Section \ref{sec_M2_M9Zk_ADHM} gives the generalization of this formula to $HS^2/\mathbb{Z}_k$.

\paragraph{Relation to the ABJM theory}
The topological charge $f_z$ of the ADHM theory is the momentum along the M-theory circle.
Hence we have $f_z=R_2-R_1+F_8$ in the presence of the M9-brane.
In the half-index of the ABJM theory the fugacities $z$ and $y_8$ couple to $R_2-R_1$ and $F_8$.
Hence the two half-indices have the same weights at $y_8=z$, and we propose
\begin{align}
\label{M2_ADHM_M9}
\II^{U(N)\,\textrm{ADHM-}[1]}_{\mathrm{M9}}&=\II^{U(N)_1\times U(N)_{-1}\,\textrm{ABJM}}_{\mathrm{M9}}\Bigr|_{y_8=z},\qquad z=\Bigl(\frac{x_2}{x_1}\Bigr)^{\frac12}.
\end{align}

\paragraph{Single M2-brane}
For $N=1$ the relation (\ref{M2_ADHM_M9}) follows from a known duality of 3d $\mathcal{N}=4$ gauge theories with boundaries.
The gauge group on the boundary is $O(1)=\mathbb{Z}_2$.
The $U(1)$ gauge theory with a hypermultiplet and with the Dirichlet boundary conditions $\mathcal{D}$ and D is dual to a free twisted hypermultiplet with the Neumann boundary condition N and a 2d Fermi multiplet \cite{Okazaki:2019bok,Okazaki:2026epb}.
The scalar fields of the twisted hypermultiplet are the monopole operators of the weights $x_1$ and $x_2$.
The 2d Fermi multiplet is charged under the topological symmetry.
It is the eighth 2d chiral fermion with the fugacity $y_8=z$.
Hence the monopole operators restore the 2d chiral fermion of the D8-brane on which the D6-brane ends.
In the formula (\ref{ADHM_M9_flat}) this duality appears as the identity
\begin{align}
\label{mirror_ADHM_M9}
&\sum_{n_1\in2\mathbb{Z}+n}(-1)^{\lfloor\frac{n_1}{2}\rfloor}z^{\frac{n_1}{2}}\,q^{\frac{n_1^2}{8}}\varsigma_1^{\frac{n_1}{2}}\bigl(q^{1+\frac{n_1}{2}}(x_3x_4)^{-\frac12}\varsigma_1;q\bigr)_{\infty}\bigl(q^{1-\frac{n_1}{2}}(x_3x_4)^{-\frac12}\varsigma_1^{-1};q\bigr)_{\infty}
\nonumber\\
&=\frac{(q;q)_{\infty}(x_1x_2;q)_{\infty}}{(x_1;q)_{\infty}(x_2;q)_{\infty}}\,\Psi_n(\varsigma_1z),\qquad n=0,1.
\end{align}
This identity follows from Ramanujan's ${}_1\psi_1$ summation formula.

\paragraph{Comparison of the two descriptions}
For $N=2,3$ the two half-indices agree in all our evaluations (Appendix \ref{app_tests_M2}).
This agreement tests the duality of the ABJM and ADHM theories in the presence of the M9-brane.
Table \ref{tab_M9_two} compares the two descriptions.
In the ADHM theory only the subgroup $SO(14)$ of $E_8$ is manifest.
The Cartan generator $F_8$ appears only in the topological charge.
The same subgroup is manifest in the Higgsed Nekrasov partition function (\ref{HN_M9}), where the D6-brane also ends on the D8-brane of the eighth flavor.
\begin{table}[htbp]
\centering
\renewcommand{\arraystretch}{1.2}
\begin{tabular}{l|l|l}
 & ABJM theory & ADHM theory \\ \hline
gauge group & $U(N)_1\times U(N)_{-1}$ & $U(N)$ \\
gauge group on the boundary & $U(N)$ & $O(N)$ \\
2d chiral fermions & eight in the fundamental & seven in the vector \\[-3pt]
 & representation of $U(N)$ & representation of $O(N)$ \\
manifest subgroup of $E_8$ & $U(8)$ & $SO(14)$ \\
number of integrals & $N$ & $\le\frac N2$
\end{tabular}
\caption{The two descriptions of $N$ M2-branes ending on the M9-brane.}
\label{tab_M9_two}
\end{table}

\subsubsection{Giant graviton expansion for the M9-brane}
\label{sec_M2_M9_GG}
We define the grand canonical index of the M2-branes ending on the M9-brane as the generating function of the half-indices,
\begin{align}
\label{GC_M9_def}
\Xi_{\mathrm{M9}}(\Lambda;x_1,x_2,x_3,x_4)&=\sum_{N=0}^{\infty}\Lambda^N\,\II^{N\,\mathrm{M2}}_{\mathrm{M9}}(x_1,x_2,x_3,x_4).
\end{align}
We also write it as $\Xi_{\mathrm{M9}}(\Lambda)$.
As in the relation (\ref{GG_Xi}) for $\mathbb{C}^2/\mathbb{Z}_k$, we propose the giant graviton expansion
\begin{align}
\label{inv_M9}
\frac{\cI^{m\,\mathrm{M5}}_{\mathrm{M9}}(u_1,u_2;p_1,p_2,p_3)}{\cI^{AdS_7\times S^4/\mathbb{Z}_2}}&=\Xi_{\mathrm{M9}}(u_2^m;p_1,p_2,p_3,u_2^{-1}),
\end{align}
where the denominator is the index (\ref{grav_M9}) of the supergravity.
At each order in $p_i$ the half-indices are rational functions of $x_4$, which are expanded in $u_2=x_4^{-1}$ as in the expansion (\ref{GG_M2}).
The M2-branes of the weight $u_1^m$ wrap one half of the other two-sphere.
This two-sphere lies at the origin of the plane rotated by $R_{12}$.
As for $\mathbb{C}^2/\mathbb{Z}_k$, these M2-branes give no separate terms in this expansion.

The two sides of the expansion (\ref{inv_M9}) come from different theories.
The left-hand side is given by the Higgsed Nekrasov partition function (\ref{HN_M9}).
By the relation (\ref{telescope_M9}) each term of this partition function depends on $m$ only through $u_2^m$.
We replace $u_2^m$ by $\Lambda$, write the partition function in the fugacities (\ref{var_M2}) of the M2-branes and divide it by the index of the supergravity.
The letters (\ref{M9_letters}) and (\ref{M9_letters_2}) then give
\begin{align}
\label{Xi_M9}
\Xi_{\mathrm{M9}}(\Lambda)&=\PE\Biggl[\Lambda\,\II^{1\,\mathrm{M2}}_{\mathrm{M9}}-\Lambda^2q^2\,\frac{\chi^{\mathfrak{e}_8}_{\mathbf{3875}}+\chi^{\mathfrak{e}_8}_{\mathbf{248}}\sum_{a}x_a+\sum_{a\le b}x_ax_b+1}{\prod_{a}(1-x_a)}+\mathcal{O}(x_3^3)\Biggr]
\end{align}
with $a,b=1,\cdots,4$.
The right-hand side of the expansion (\ref{inv_M9}) is given by the half-indices (\ref{M9_half}).
The half-indices for $N=1,2,3$ are the coefficients of $\Lambda^N$ obtained from the Higgsed Nekrasov partition function (Appendix \ref{app_tests_GG}).
Table \ref{tab_M2_M9} of Appendix \ref{app_tests_M2_exp} shows their expansions.
For $N=4,5$ the half-indices of the ADHM theory agree with the coefficients of $\Lambda^N$ at $y_8=(x_2/x_1)^{\frac12}$ through the order $x_3^3$.
This agreement is a test of the Higgsed Nekrasov partition function (\ref{HN_M9}) and of the boundary conditions of sections \ref{sec_M2_M9_bc} and \ref{sec_M2_M9_ADHM_bc}.
The evaluated coefficients are symmetric in the fugacities $x_a$ of the four planes, as expected from the R-symmetry $SO(8)$ of the 2d $\mathcal{N}=(0,8)$ supersymmetry.
In the half-index (\ref{M9_half}) the permutations of $x_1$ and $x_2$ and those of $x_3$ and $x_4$ are manifest.
In the Higgsed Nekrasov partition function the symmetry is not manifest.

\subsubsection{\texorpdfstring{Current algebra of $E_8$ at level $N$}{Current algebra of E8 at level N}}
\label{sec_M2_M9_E8}
The fugacities $y_l$ enter the half-index (\ref{M9_half}) only through the functions $\Psi_{\mathfrak{m}_i}$.
This fixes its transformation under the shifts of $y_l$ by the $E_8$ lattice.
In all our evaluations the half-index is also invariant under the Weyl group of $E_8$.
With this invariance it is a sum of characters of the affine Lie algebra of $E_8$ at level $N$, as we now show.

We denote by $Q_{E_8}$ the $E_8$ lattice of the vectors $\gamma=(\gamma_1,\cdots,\gamma_8)$ whose components are all integers with an even sum or all half-integers with an odd sum.
The latter sum is odd since $y_8=x_8^{-1}$.
The functions (\ref{F_NS_R}) satisfy
\begin{align}
\label{F_shift}
\prod_{l=1}^8\Psi_{\mathfrak{m}_i}(q^{\gamma_l}s_iy_l)&=(-1)^{2\gamma_1}q^{-\frac{|\gamma|^2}{2}}\prod_{l=1}^8(s_iy_l)^{-\gamma_l}\Psi_{\mathfrak{m}'_i}(s_iy_l),
\end{align}
where $\mathfrak{m}'_i=\mathfrak{m}_i$ for integers $\gamma_l$ and $\mathfrak{m}'_i=\mathfrak{m}_i+1$ for half-integers $\gamma_l$.
The sign $(-1)^{2\gamma_1}$ is $1$ and $-1$ in these two cases, respectively.
The factors $s_i^{-\sum_l\gamma_l}$, the sign and the change from $\mathfrak{m}_i$ to $\mathfrak{m}_i+1$ are compensated by a common shift of the fluxes in the sum (\ref{M9_half}).
Hence the half-index satisfies
\begin{align}
\label{E8_quasi}
\II^{N\,\mathrm{M2}}_{\mathrm{M9}}\Bigr|_{y_l\rightarrow q^{\gamma_l}y_l}&=\Bigl(q^{-\frac{|\gamma|^2}{2}}\prod_{l=1}^8y_l^{-\gamma_l}\Bigr)^N\II^{N\,\mathrm{M2}}_{\mathrm{M9}},\qquad\gamma\in Q_{E_8}.
\end{align}
The characters of the affine Lie algebra of $E_8$ at level $N$ have the same property \cite{MR750341}.
The power $N$ is the level.
It is the sum of the contributions of the $N$ components of the 2d chiral fermions in the fundamental representation.
Only the permutations of $y_l$ in the Weyl group of $E_8$ are manifest in the half-index.
The functions which are holomorphic in $y_l$, have the property (\ref{E8_quasi}) and are invariant under the Weyl group are the linear combinations of the characters at level $N$ \cite{MR750341}.
Hence we obtain
\begin{align}
\label{E8_levelN}
\II^{N\,\mathrm{M2}}_{\mathrm{M9}}(x_1,x_2,x_3,x_4)&=\sum_{\mathcal{R}}B^{(N)}_{\mathcal{R}}(x_1,x_2,x_3,x_4)\,\chi^{\widehat{\mathfrak{e}}_8}_{N,\mathcal{R}}(q).
\end{align}
Here $\chi^{\widehat{\mathfrak{e}}_8}_{N,\mathcal{R}}(q)=\chi^{\mathfrak{e}_8}_{\mathcal{R}}+\cdots$ are the characters of the integrable representations of the affine Lie algebra of $E_8$ at level $N$.
Their highest weight states form the representations $\mathcal{R}$ of $E_8$.
The coefficients $B^{(N)}_{\mathcal{R}}$ do not depend on the fugacities of $E_8$.
For $N=1$ only the vacuum representation appears, and the relation (\ref{E8_levelN}) is the half-index (\ref{Xi_M9_1}).
For $N=2$ the representations $\mathcal{R}$ are $\mathbf{1}$, $\mathbf{248}$ and $\mathbf{3875}$.
For $N=3$ the representations $\mathbf{30380}$ and $\mathbf{147250}$ appear in addition.
These are all the integrable highest weight representations at these levels (Appendix \ref{app_tests_M2_M9}).

The physical origin of the relation (\ref{E8_levelN}) is the following.
The currents on the boundaries of the $N$ M2-branes form the current algebra of $E_8$ at level $N$.
This current algebra is the diagonal of the $N$ current algebras at level one.
For $n$ E-strings, i.e.~for $n$ M2-branes stretched between the M9-brane and an M5-brane, the current algebra of $E_8$ at level $n$ was found in \cite{Minahan:1998vr}.

Characters of affine Lie algebras and vertex algebras also appear in other giant graviton expansions \cite{Hayashi:2025ukc,Dorey:2025qht,Roehl:2026rob}.
The closest example is that of the D3-branes near a 7-brane with the gauge group $G$ \cite{Imamura:2021dya}.
There the wrapped D3-branes intersect the 7-brane, and each intersection contributes a character of the current algebra of $G$ at level one.
For $G=SO(8)$ this character was obtained from 2d chiral fermions with the projection onto the states which are invariant under $\mathbb{Z}_2$, as in section \ref{sec_M2_M9_bc}.
For the groups of type $E$ it was assumed.

\subsection{\texorpdfstring{M2-branes for the intersections of the M9-brane and $\mathbb{C}^2/\mathbb{Z}_k$}{M2-branes for the intersections of the M9-brane and C2/Zk}}
\label{sec_M2_M9_Zk}
For the M5-branes on the intersection of the M9-brane and $\mathbb{C}^2/\mathbb{Z}_k$ the group $\mathbb{Z}_k$ rotates the hemisphere $HS^2$ about its axis, as in section \ref{sec_M2_index}.
Hence the M2-branes on $HS^2$ wrap the quotient $HS^2/\mathbb{Z}_k$.
This quotient has one orbifold point, at which the 7d gauge field of $SU(k)_{\alpha}$ is located.
Its boundary circle lies on the M9-brane.
The world-volume theory is the ABJM theory or the ADHM theory on $S^1\times HS^2/\mathbb{Z}_k$ with the boundary condition of section \ref{sec_M2_M9}.
There are two new ingredients.
\begin{itemize}
\item At the orbifold point the gauge fields have holonomies whose $k$-th powers are $1$.
The multiplicities of their eigenvalues couple to $SU(k)_{\alpha}$ as in section \ref{sec_M2_index}.
Each M2-brane carries a weight $\alpha_A$ of the fundamental representation of $SU(k)_{\alpha}$.
\item The holonomy $\rho_{\infty}$ of the $E_8$ gauge field acts on the 2d chiral fermions around the boundary circle.
As in the relation (\ref{rho_xi}) we write it as $\rho_{\infty}=e^{\frac{2\pi i}{k}\sum_l\xi_lF_l}$ with a vector $\xi=(\xi_1,\cdots,\xi_8)$ of the lattice $Q_{E_8}$.
Since the charge $F_8$ of this section has the opposite sign, the component $\xi_8$ is minus that of section \ref{sec_A_M9Zk}.
For the holonomy (\ref{rho_n}) we have $k=2$ and $\xi=(1^n,0^{8-n})$.
For even $k$ with the holonomy of section \ref{sec_M5_index} we have $\xi=\bigl((\frac k2)^4,0^4\bigr)$.
\end{itemize}
The half-index $\II^{\mathcal{T}}_{\mathrm{M9},\mathbb{Z}_k,\rho_{\infty}}$ of such a theory $\mathcal{T}$ is the trace (\ref{DEF_II3d}) over the states on $HS^2/\mathbb{Z}_k$, summed over the multiplicities of the eigenvalues with the weights $\alpha_A$.
We denote by $\II^{N\,\mathrm{M2}}_{\mathrm{M9},\mathbb{Z}_k,\rho_{\infty}}(x_1,x_2,x_3,x_4;\alpha)$ the half-index of $N$ M2-branes on $HS^2/\mathbb{Z}_k$.
As in the relation (\ref{M2_ABJM_M9}) we propose that this half-index is equal to that of the ABJM theory (section \ref{sec_M2_M9Zk_ABJM}).
For the holonomies with $\xi_8=0$ the ADHM theory gives the same half-index at $y_8=(x_2/x_1)^{\frac12}$ (section \ref{sec_M2_M9Zk_ADHM}).
Finally we compare the half-indices with the indices of the M5-branes (section \ref{sec_M2_M9Zk_GG}).

\subsubsection{\texorpdfstring{ABJM theory on $S^1\times HS^2/\mathbb{Z}_k$}{ABJM theory on S1xHS2/Zk}}
\label{sec_M2_M9Zk_ABJM}
We unfold $HS^2/\mathbb{Z}_k$ as in section \ref{sec_M2_M9_half}.
We first describe the holonomies and the fluxes.
We then propose the formula for the half-index and explain its factors.

\paragraph{Holonomies and fluxes}
At the orbifold point the holonomies of the two gauge groups have the eigenvalues $e^{\frac{2\pi i}{k}a_i}$ and $e^{\frac{2\pi i}{k}a'_i}$ with $a_i,a'_i\in\{0,\cdots,k-1\}$.
As in the formula (\ref{ABJM_Zk}) we take them in the diagonal subgroup.
Hence the sequences $a=(a_1,\cdots,a_N)$ and $a'=(a'_1,\cdots,a'_N)$ agree up to the order of their components, i.e.~$a'\sim a$.
The flux of the $i$-th color of the unfolded gauge field through the covering two-sphere is
\begin{align}
\label{flux_refl}
\mathfrak{m}_i&=kn_i+a_i+a'_i
\end{align}
with an integer $n_i$.
In the notation of the relation (\ref{flux_Zk}) the holonomies of the unfolded gauge field at the two poles are given by the integers $a_i$ and $b_i\equiv-a'_i$.
Here the integer $n_i$ is defined with $b_i=-a'_i$ and not with its residue modulo $k$.

\paragraph{Formula}
We propose that the half-index of the ABJM theory is
\begin{align}
\label{M2_refl_M9}
&\II^{U(N)_1\times U(N)_{-1}\,\textrm{ABJM}}_{\mathrm{M9},\mathbb{Z}_k,\rho_{\infty}}
=\frac{1}{N!}\sum_{n\in\mathbb{Z}^N}\;\sum_{\substack{a,a'\in\{0,\cdots,k-1\}^N\\ a'\sim a}}\;\oint\prod_{i=1}^N\frac{\alpha_{a_i}\,ds_i}{2\pi is_i}\;
\underbrace{\varphi_{a,a'}(\mathfrak{m})}_{\text{sign}}\;
\underbrace{\prod_{i=1}^Ns_i^{-\nu}}_{\text{Wilson line}}
\nonumber\\*
&\times
\underbrace{\prod_{i=1}^N(-s_i)^{n_i}q^{-\frac{n_i(a_i-a'_i)}{2}}}_{\text{Chern-Simons terms}}\;
\underbrace{\prod_{\substack{i\neq j\\ d_{ij}=0}}\frac{1-q^{\mu_{ij}}s_i/s_j}{\bigl(q^{\mu_{ij}}s_i/s_j\bigr)^{\frac12}}}_{\substack{\text{unfolding of $\mathcal{N}$ and $\mathcal{D}$ b.c.}\\ \text{of vector multiplets}}}\;
\underbrace{\prod_{i=1}^N\prod_{l=1}^8\vartheta\Bigl(s_iy_l;\frac{k-d_i}{2}-\xi_l\Bigr)}_{\text{2d chiral fermions}}
\nonumber\\*
&\times
\underbrace{\prod_{i=1}^N\frac{q^{-\frac12(k-\frac1k)+\frac{1}{4k}\sum_{b}\epsilon_b(k-\epsilon_b)}\,s_i^{\frac{\epsilon_3+\epsilon_4-2\epsilon_1}{k}}\prod_{b=1}^4x_b^{\frac{k-1-2\epsilon_b}{4k}}}
{(q^{\epsilon_1}x_1s_i^2;q^k)_{\infty}(q^{\epsilon_2}x_2s_i^2;q^k)_{\infty}(q^{\epsilon_3}x_3s_i^{-2};q^k)_{\infty}(q^{\epsilon_4}x_4s_i^{-2};q^k)_{\infty}}}_{\text{N b.c.\ of $(A_a)_{ii}$ and $(B_a)_{ii}$}}
\nonumber\\
&\times
\underbrace{\prod_{i<j}\Bigl(q^{\frac{\hat{\ell}_{ij}-\sigma'_{ij}-3}{2}}x_1x_2x_4s_is_j\Bigr)^{\eta_{ij}}\Bigl(q^{\frac{\hat{\ell}'_{ij}-\sigma_{ij}-1}{2}}x_3s_i^{-1}s_j^{-1}\Bigr)^{\eta'_{ij}}}_{\text{zero-point charges of the off-diagonal components}}\;
\underbrace{\prod_{i<j}\prod_{b=1}^2\frac{(q^{\mu_{ij}+1+\sigma'_{ij}}x_b^{-1}s_i^{-1}s_j^{-1};q^k)_{\infty}}{(q^{\mu_{ij}+\hat{\ell}_{ij}}x_bs_is_j;q^k)_{\infty}}}_{\text{unfolding of N and D b.c.\ of $(A_a)_{ij}$}}
\nonumber\\*
&\times
\underbrace{\prod_{i<j}\frac{(q^{\mu_{ij}+1+\sigma_{ij}}x_3^{-1}s_is_j;q^k)_{\infty}(q^{\mu_{ij}+1+\hat{\ell}_{ij}}x_4^{-1}s_is_j;q^k)_{\infty}}{(q^{\mu_{ij}+\hat{\ell}'_{ij}}x_3s_i^{-1}s_j^{-1};q^k)_{\infty}(q^{\mu_{ij}+\sigma'_{ij}}x_4s_i^{-1}s_j^{-1};q^k)_{\infty}}}_{\text{unfolding of N and D b.c.\ of $(B_a)_{ij}$}}.
\end{align}
Here $\alpha_0=\alpha_k$, and the integral takes the term independent of $s_i$.
The sum contains each pair of the sequences $a$ and $a'$ with $a'\sim a$ once.
The numbers in the contributions of the 2d chiral fermions and of the diagonal components are
\begin{subequations}
\label{eps_refl}
\begin{align}
d_i&=a_i-a'_i+kn_i,\\
(\epsilon_1,\epsilon_2,\epsilon_3,\epsilon_4)&=\bigl([a'_i-a_i]_k,\ [a'_i-a_i]_k,\ [a_i-a'_i]_k,\ [a_i-a'_i-1]_k\bigr),
\end{align}
\end{subequations}
where $[j]_k$ is the residue of $j$ modulo $k$ as in section \ref{sec_M2_ADHM}.
Those in the contributions of the vector multiplets and of the off-diagonal components are
\begin{subequations}
\label{rho_refl}
\begin{align}
\mu_{ij}&=\frac{|\mathfrak{m}_i-\mathfrak{m}_j|}{2},\\
d_{ij}&=\begin{cases}a_i-a_j&\mathfrak{m}_i\ge\mathfrak{m}_j\cr a'_i-a'_j&\mathfrak{m}_i<\mathfrak{m}_j,\cr\end{cases}\\
(t_{ij},t'_{ij})&=\begin{cases}(a_i-a'_j,\ a'_i-a_j)&\mathfrak{m}_i\ge\mathfrak{m}_j\cr (a_j-a'_i,\ a'_j-a_i)&\mathfrak{m}_i<\mathfrak{m}_j,\cr\end{cases}\\
(\hat{\ell}_{ij},\sigma_{ij})&=\bigl([-t_{ij}]_k,\ [-1-t_{ij}]_k\bigr),\\
(\hat{\ell}'_{ij},\sigma'_{ij})&=\bigl([-t'_{ij}]_k,\ [-1-t'_{ij}]_k\bigr),\\
\eta_{ij}&=\frac{k-2\mu_{ij}-1-\hat{\ell}_{ij}-\sigma'_{ij}}{2k},\\
\eta'_{ij}&=\frac{k-2\mu_{ij}-1-\hat{\ell}'_{ij}-\sigma_{ij}}{2k}.
\end{align}
\end{subequations}
Here $t_{ij}$ and $t'_{ij}$ are the charges under $\mathbb{Z}_k$ of the off-diagonal components of $A_a$ and of $B_1$ at the pole whose holonomies they feel.
As in the formula (\ref{ABJM_Zk}) the factors of the vector multiplets and of the off-diagonal components are the determinants (\ref{chiral_Zk}) on $S^2/\mathbb{Z}_k$.
The Chern-Simons terms are those of the vortex-Wilson lines in section \ref{sec_M2_ABJM}, where the two gauge groups have the fluxes $\frac{a_i}{k}$ and $\frac{a'_i}{k}$ at the orbifold point.
For $k=1$ the sign $(-1)^{n_i}$ is the sign $(-1)^{\mathfrak{m}_i}$ of the half-index (\ref{M9_half}).
With this sign all the terms of the current algebra for $N=1$ are positive, as we show below.

The diagonal components satisfy the Neumann boundary condition N.
Hence only the letters of their scalar fields contribute.
The function
\begin{align}
\label{vartheta_refl}
\vartheta(z;e)&=\frac{1}{(q^k;q^k)_{\infty}}\sum_{j\in\mathbb{Z}}(-1)^jq^{\frac k2\left(j+\frac ek-\frac12\right)^2}z^{j+\frac ek-\frac12}
\end{align}
is the contribution of a 2d chiral fermion whose modes have the momenta in $e+k\mathbb{Z}$.
For $0\le e<k$ it is $(q^ez;q^k)_{\infty}(q^{k-e}z^{-1};q^k)_{\infty}$ times $q^{\frac k2(\frac ek-\frac12)^2}z^{\frac ek-\frac12}$.
Without holonomies and fluxes we have $e=\frac k2$, i.e.~the fermions are antiperiodic around the boundary circle.
The holonomy $\rho_{\infty}$ shifts the momenta by $-\xi_l$, and the holonomy of the gauge field around the boundary circle shifts them by $-\frac{d_i}{2}$.

The factor $s_i^{-\nu}$ with
\begin{align}
\label{nu_refl}
\nu&=\frac1k\Bigl(k-1-\sum_{l=1}^8\xi_l\Bigr)
\end{align}
is the contribution of a Wilson line at the orbifold point.
This Wilson line compensates the fractional gauge charge of the vacuum.
For $a_i=a'_i$ the zero-point charges of the diagonal components give the power $s_i^{\frac{k-1}{k}}$, and those of the eight 2d chiral fermions give the power $s_i^{-\frac1k\sum_l\xi_l}$ up to integers.
The Wilson line cancels these fractional powers.
For $a_i\neq a'_i$ the remaining power of $s_i$ in these factors is also an integer.
We regularize the sums of the zero-point charges of the diagonal components and of the 2d chiral fermions by the zeta function.
For $k=1$ and $\xi=0$ these sums give the factor $q^{-\frac14}$ for each color.
Its exponent is the supersymmetric Casimir energy.
For general $k$ we remove the factor $q^{-\frac{1}{4k}}$ for each color.
For $k=1$ and $\xi=0$ the formula (\ref{M2_refl_M9}) is the half-index (\ref{M9_half}).
As in section \ref{sec_M2_M9_half} the sum over the common shifts of all $n_i$ by $2$ restricts $\prod_{i=1}^Ns_i$ to the values $\pm1$.

\paragraph{Sign}
The sign $\varphi_{a,a'}(\mathfrak{m})$ is that of the vacuum of each configuration.
It includes the contribution of the diagonal components.
We determine it by the charge $R_b$ of the vacuum under the rotation of one of the planes $z_b$.
This charge is an integer for the scalar fields and a half-integer for the fermions of the 3d theory.
Hence these fields satisfy $(-1)^F=e^{2\pi iR_b}$.
The gauge charges do not contribute to this relation, in contrast to the relation for the spin in section \ref{sec_M2_ABJM}.
In all our evaluations both relations give the same sign for the formula (\ref{ABJM_Zk}).
The vacuum carries minus one half of the charges of the modes of the fermions on the two-sphere.
For the vector multiplets and the off-diagonal components the contributions of the modes of nonzero energy cancel, and the zero modes give a phase for each pair of colors.
The modes of the diagonal components are also projected by the reflection.
Hence their contributions do not cancel.
We regularize the sum over all these modes by their energies, including the modes which do not contribute to the index.
Then the diagonal components of the $i$-th color contribute to $R_1$ the charge
\begin{align}
\label{R1_refl}
\frac14\mathrm{sgn}(a'_i-a_i)+\frac{a_i-a'_i}{2k}.
\end{align}
Here $\mathrm{sgn}(x)$ is $1$, $0$ and $-1$ for $x>0$, $x=0$ and $x<0$.
The terms $\frac{a_i-a'_i}{2k}$ cancel in the sum over the colors, since $a'\sim a$.
The result is
\begin{align}
\label{sign_refl}
\varphi_{a,a'}(\mathfrak{m})&=\exp\Biggl[\frac{\pi i}{2}\Biggl(\sum_{j=1}^N\mathrm{sgn}(a'_j-a_j)+\sum_{j<l}\mathrm{sgn}(\mathfrak{m}_j-\mathfrak{m}_l)\,\varkappa_{jl}\Biggr)\Biggr],
\\
\varkappa_{jl}&=\mathrm{sgn}(a_j-a'_l)+\mathrm{sgn}(a'_j-a_l)-\mathrm{sgn}(a_j-a_l)-\mathrm{sgn}(a'_j-a'_l).
\nonumber
\end{align}
The function $\varphi_{a,a'}(\mathfrak{m})$ takes the values $\pm1$.
It is $1$ for $k\le2$, for $N\le2$ and for $a=a'$.

\paragraph{Single M2-brane}
For $N=1$ we have $a_1=a'_1$ and $d_1=kn_1$.
We insert the sums (\ref{vartheta_refl}).
The powers of $y_l$ are $\lambda_l-\frac{\xi_l}{k}$ with $\lambda_l=j_l-\frac{n_1}{2}$.
The power of $s_1$ is $n_1+\sum_l\lambda_l$ up to the even powers in the diagonal components, and the sign is $(-1)^{n_1+\sum_l\lambda_l}$.
The sum over $n_1$ of a fixed parity gives the average over $s_1=\pm1$, as in section \ref{sec_M2_M9_half}.
This average restricts $\lambda$ to the $E_8$ lattice $Q_{E_8}$, and all the signs are $+$.
The result is
\begin{align}
\label{M9_Zk_N1}
\II^{1\,\mathrm{M2}}_{\mathrm{M9},\mathbb{Z}_k,\rho_{\infty}}&=\underbrace{x_4^{-\frac{k-1}{2k}}q^{-\frac{k-1}{2}}}_{\text{vacuum}}\,\chi_{\mathbf{k}}(\alpha)\,\PE\left[\frac{x_1+x_2+x_3+q^{k-1}x_4}{1-q^k}\right]
\nonumber\\
&\quad\times\underbrace{\frac{\sum_{\lambda\in Q_{E_8}}q^{\frac k2\left|\lambda-\frac{\xi}{k}\right|^2}\prod_{l=1}^8y_l^{\lambda_l-\frac{\xi_l}{k}}}{\prod_{n=1}^{\infty}(1-q^{kn})^8}}_{\text{current algebra of $E_8$}}.
\end{align}
The letters are those of the four complex scalar fields which are invariant under $\mathbb{Z}_k$.
The last factor is the contribution of the 2d chiral fermions.
For $k=1$ it is the character (\ref{E8_level1}).
For $k\ge2$ it is this character on the circle of $1/k$ of the length with the twist by the holonomy $\rho_{\infty}$.
The first factor is the weight of the vacuum on $HS^2/\mathbb{Z}_k$.

\subsubsection{\texorpdfstring{ADHM theory on $S^1\times HS^2/\mathbb{Z}_k$}{ADHM theory on S1xHS2/Zk}}
\label{sec_M2_M9Zk_ADHM}
We generalize the half-index (\ref{ADHM_M9_flat}) of the ADHM theory to $S^1\times HS^2/\mathbb{Z}_k$.
For $k\ge2$ the holonomy $\rho_{\infty}$ acts on the gauge fields of the D8-branes.
The D6-brane ends on the D8-brane of the eighth flavor.
Hence we consider the holonomies with $\xi_8=0$, which leave this flavor invariant.
Then the other components $\xi_l$ are integers.

\paragraph{Holonomies and fluxes}
As in section \ref{sec_M2_ADHM} the integers $a_i$ and $b_i$ give the holonomies of the $i$-th color at the two poles of the covering $S^2$, and its flux is $\mathfrak{m}_i=kn_i+a_i-b_i$ with an integer $n_i$.
As in section \ref{sec_M2_M9_ADHM} the colors form $r$ pairs and $N-2r$ fixed colors with the holonomies (\ref{hol_ADHM_refl}).
The reflection $y\rightarrow-y$ exchanges the two poles.
It maps the eigenvalue $e^{\frac{2\pi i}{k}(a_{i^*}+\frac12)}$ of the holonomy at the north pole, which includes the common factor of section \ref{sec_M2_ADHM}, to its inverse.
Hence we have
\begin{align}
\label{b_ADHM_refl}
n_{i^*}&=n_i,&b_i&=k-1-a_{i^*}.
\end{align}
We define the integers
\begin{align}
\label{d_ADHM_M9}
\mathsf{d}_i&=a_{i^*}-a_i+kn_i,&\mathsf{g}_i&=[a_{i^*}-a_i]_k.
\end{align}

\paragraph{Contributions of the fields}
The components $(i,j)$ of the adjoint fields with $j\neq i^*$ form fields on $S^2/\mathbb{Z}_k$ and contribute as in the formula (\ref{ADHM_Zk}).
The contributions of the components $(i,i^*)$ and of the fundamental hypermultiplet follow from those in the formula (\ref{ADHM_M9_flat}) by the projection onto the letters which are invariant under $\mathbb{Z}_k$.
We regularize the sums of the zero-point charges by the zeta function.
For $k=1$ and $\xi=0$ these sums give the factor $q^{-\frac14}t^{-\frac12}$ for each color.
For general $k$ we remove the factor $q^{-\frac{1}{4k}}t^{-\frac{1}{2k}}$ for each color.
Then each color contributes the weight $x_4^{-\frac{k-1}{2k}}q^{-\frac{k-1}{2}}$ of the vacuum in the half-index (\ref{M9_Zk_N1}).
The pairs with $\mathsf{g}_{2c}\neq0$ contribute additional zero-point charges.

\paragraph{Formula}
We propose that the half-index of the ADHM theory is
\begin{align}
\label{ADHM_M9}
&\II^{U(N)\,\textrm{ADHM-}[1]}_{\mathrm{M9},\mathbb{Z}_k,\rho_{\infty}}
=\bigl(x_4^{-\frac{k-1}{2k}}q^{-\frac{k-1}{2}}\bigr)^N\sum_{r=0}^{\lfloor\frac N2\rfloor}\frac{1}{2^{N-r}\,r!\,(N-2r)!}\sum_{a,n,\varsigma}\;\oint\prod_{c=1}^r\frac{ds_c}{2\pi is_c}\;
\underbrace{\prod_{i=1}^N\alpha_{a_i}}_{\text{holonomies}}
\nonumber\\*
&\times
\underbrace{\prod_{\substack{c=1\\ \mathsf{g}_{2c}\neq0}}^rq^{\frac{2\mathsf{g}_{2c}(k-\mathsf{g}_{2c})}{k}-1}x_4s_c^{\frac{8\mathsf{g}_{2c}}{k}-4}}_{\text{zero-point charges of the pairs}}\;
\underbrace{\prod_{i=1}^N(-\varsigma_i)^{n_i}\varsigma_i^{\frac1k\sum_{l=1}^7\xi_l}\Bigl(\frac{x_2}{x_1}\Bigr)^{\frac{n_i}{4}}}_{\text{monopole operators}}\;
\underbrace{\prod_{i=1}^N\prod_{l=1}^7\vartheta\Bigl(\varsigma_iy_l;\frac{k+\mathsf{d}_i}{2}-\xi_l\Bigr)}_{\text{2d chiral fermions}}
\nonumber\\*
&\times
\underbrace{\prod_{i=1}^Nq^{\frac{\mathsf{d}_i^2}{8k}}\varsigma_i^{\frac{\mathsf{d}_i}{2k}}\bigl(q^{\frac{k+1+\mathsf{d}_i}{2}}(x_3x_4)^{-\frac12}\varsigma_i;q^k\bigr)_{\infty}\bigl(q^{\frac{k+1-\mathsf{d}_i}{2}}(x_3x_4)^{-\frac12}\varsigma_i^{-1};q^k\bigr)_{\infty}}_{\text{D b.c.\ of the fundamental hypermultiplet}}
\nonumber\\
&\times
\underbrace{\biggl[\frac{(q^{k-1}x_3x_4;q^k)_{\infty}(q^kx_3^{-1};q^k)_{\infty}(qx_4^{-1};q^k)_{\infty}}{(x_1x_2;q^k)_{\infty}(x_3;q^k)_{\infty}(q^{k-1}x_4;q^k)_{\infty}}\biggr]^r}_{\substack{\text{unfolding of N and D b.c.\ of}\\ \text{$\Phi_{ii}$, $X_{ii}$ and $Y_{ii}$ with $i\neq i^*$}}}
\nonumber\\*
&\times
\underbrace{\prod_{i=1}^N\frac{1}{(q^{\mathsf{g}_i}x_1x_2\frac{\varsigma_i}{\varsigma_{i^*}};q^k)_{\infty}(q^{k-[-\mathsf{g}_i]_k}\frac{\varsigma_i}{\varsigma_{i^*}};q^k)_{\infty}(q^{\mathsf{g}_i}x_3\frac{\varsigma_i}{\varsigma_{i^*}};q^k)_{\infty}(q^{[\mathsf{g}_i-1]_k}x_4\frac{\varsigma_i}{\varsigma_{i^*}};q^k)_{\infty}}}_{\text{N b.c.\ of $\Phi_{ii^*}$, $X_{ii^*}$ and $Y_{ii^*}$ and $\mathcal{D}$ b.c.\ of $V_{ii^*}$}}
\nonumber\\*
&\times
\underbrace{\sideset{}{'}\prod_{\substack{(i,j)\\ d_{ij}\equiv0}}\Bigl(1-q^{\ell_{ij}}\frac{\varsigma_i}{\varsigma_j}\Bigr)
\sideset{}{'}\prod_{(i,j)}\frac{(q^{\ell'_{ij}}x_3x_4\frac{\varsigma_i}{\varsigma_j};q^k)_{\infty}(q^{1+\ell'_{ij}}x_3^{-1}\frac{\varsigma_i}{\varsigma_j};q^k)_{\infty}(q^{1+\ell_{ij}}x_4^{-1}\frac{\varsigma_i}{\varsigma_j};q^k)_{\infty}}{(q^{\ell_{ij}}x_1x_2\frac{\varsigma_i}{\varsigma_j};q^k)_{\infty}(q^{\ell_{ij}}x_3\frac{\varsigma_i}{\varsigma_j};q^k)_{\infty}(q^{\ell'_{ij}}x_4\frac{\varsigma_i}{\varsigma_j};q^k)_{\infty}}}_{\text{unfolding of $\mathcal{N}$ and $\mathcal{D}$ b.c.\ of $V_{ij}$ and of N and D b.c.\ of $\Phi_{ij}$, $X_{ij}$ and $Y_{ij}$}}
\end{align}
with $\alpha_0=\alpha_k$ and with the function (\ref{vartheta_refl}).
The numbers $d_{ij}$, $\ell_{ij}$ and $\ell'_{ij}$ are given by the relations (\ref{rho_Zk}).
The sum is over $a\in\{0,\cdots,k-1\}^N$, over the integers $n_{2c-1}=n_{2c}$ of the pairs, over the integers $n_i$ of the fixed colors and over the signs $\varsigma_i$ of the fixed colors.
The products with the prime are those of the formula (\ref{ADHM_M9_flat}).
The factor $\varsigma_i^{\frac1k\sum_l\xi_l}$ is the contribution of a Wilson line at the orbifold point, as in the formula (\ref{M2_refl_M9}).
This factor cancels in the product over the two colors of a pair.
For a fixed color the fractional powers of $\varsigma_i=\pm1$ in this factor, in the contribution of the fundamental hypermultiplet and in the functions $\vartheta$ add up to an integer.
For $k=1$ we have $a_i=0$, $\mathsf{d}_i=n_i$ and $\mathsf{g}_i=0$, and the function $\vartheta\bigl(y;\frac{1+n}{2}\bigr)$ is $(-1)^{\lfloor\frac n2\rfloor}\Psi_n(y)$.
Then the formula is the half-index (\ref{ADHM_M9_flat}).

For $N=1$ we have $\mathsf{g}_1=0$ and $\mathsf{d}_1=kn_1$.
The sum over the integers $n_1$ of a fixed parity is given by the identity (\ref{mirror_ADHM_M9}) with $q$ replaced by $q^k$ and $x_4$ replaced by $q^{k-1}x_4$.
This sum gives the contribution of the eighth 2d chiral fermion with $\xi_8=0$ and $y_8=z$.
Hence the formula gives the half-index (\ref{M9_Zk_N1}) at $y_8=z$.

In all our evaluations for $N=2,3$ the formula (\ref{ADHM_M9}) agrees with the formula (\ref{M2_refl_M9}) at $y_8=(x_2/x_1)^{\frac12}$ (Appendix \ref{app_tests_M2}).

\subsubsection{Giant graviton expansion for the intersections}
\label{sec_M2_M9Zk_GG}
The weight of the wrapped M2-branes is determined by the M5-brane charge of the intersection.
The M9-brane on $\mathbb{C}^2/\mathbb{Z}_k$ with the holonomy $\rho_{\infty}$ itself carries an M5-brane charge, which we denote by $\delta_{\rho_{\infty}}$.
The $m$ M5-branes and the M9-brane together have the charge $m+\delta_{\rho_{\infty}}$.
Hence we propose the giant graviton expansion
\begin{align}
\label{GG_M9Zk}
\frac{\cI^{m\,\mathrm{M5}}_{\mathrm{M9},\mathbb{Z}_k,\rho_{\infty}}}{\cI^{AdS_7\times S^4/(\mathbb{Z}_2\times\mathbb{Z}_k)}}&=\sum_{N=0}^{\infty}u_2^{(m+\delta_{\rho_{\infty}})N}\,\II^{N\,\mathrm{M2}}_{\mathrm{M9},\mathbb{Z}_k,\rho_{\infty}}(p_1,p_2,p_3,u_2^{-1};\alpha),
\end{align}
where $\cI^{AdS_7\times S^4/(\mathbb{Z}_2\times\mathbb{Z}_k)}$ is the index (\ref{grav_refl}) of the supergravity for the holonomy $\rho_{\infty}$.

The charge $\delta_{\rho_{\infty}}$ is known from the local anomalies of the heterotic orbifolds \cite{Kaplunovsky:1999ia,Gorbatov:2001pw} and from the anomaly polynomials on the tensor branch \cite{Mekareeya:2017jgc}.
It has the form \cite{Mekareeya:2017jgc}
\begin{align}
\label{delta_rho}
\delta_{\rho_{\infty}}&=n_{\rho_{\infty}}-\frac12\Bigl(k-\frac1k\Bigr)-\frac{|\xi|^2}{2k},
\end{align}
where $\xi$ is a shortest vector for the given holonomy and $n_{\rho_{\infty}}$ is an integer.
The second term is the M5-brane charge induced by the curvature of $\mathbb{C}^2/\mathbb{Z}_k$.
The other two terms are the instanton number of the $E_8$ gauge field.
The holonomy $\rho_{\infty}$ fixes this number only modulo $1$.
The integer $n_{\rho_{\infty}}$ depends on the definition of $m$, which is here the number of the tensor multiplets on the tensor branch.
From the anomaly polynomials we find $n_{\rho_{\infty}}=k$ for the first line and the last two lines of Table \ref{tab_M9Zk} and $n_{\rho_{\infty}}=k-1$ for the other lines.\footnote{The anomaly polynomial \cite{Ohmori:2014pca} of the E-string theory of rank $m$ contains the terms $\bigl(\frac{m^3}{6}+\frac{m^2}{4}\bigr)c_2^2$ with the second Chern class $c_2$ of $SU(2)_R$.
For the charge $Q=m+\delta_{\rho_{\infty}}$ there are $kQ$ M5-branes on the covering space of $\mathbb{C}^2/\mathbb{Z}_k$.
The quotient has $\frac1k$ of their terms, i.e.~$\bigl(\frac{k^2Q^3}{6}+\frac{kQ^2}{4}\bigr)c_2^2$.
On the tensor branch the terms of the orders $m^3$ and $m^2$ come only from the Green-Schwarz term.
We denote by $h$ the dual Coxeter number of the first gauge algebra with $h=1$ for $\varnothing$.
The other gauge algebras of Table \ref{tab_M9Zk} are $\mathfrak{su}(k)$.
Hence the Green-Schwarz term is $\frac12\sum_{j=0}^{m-1}(h+jk)^2c_2^2$, and the comparison gives $\delta_{\rho_{\infty}}=\frac{2h-k-1}{2k}$.
For $\mathfrak{usp}(k')$ we have $h=\frac{k'}{2}+1$.}
Hence we have
\begin{align}
\label{delta_rho_values}
\delta_{\rho_{\infty}}&=\begin{cases}
\frac{k'-k+1}{2k}&\text{for the first gauge algebra }\mathfrak{usp}(k')\cr
\frac{k-1}{2k}&\text{for the first gauge algebra }\mathfrak{su}(k).\cr
\end{cases}
\end{align}
For the trivial holonomy with $k=2$ we find $n_{\rho_{\infty}}=0$ and $\delta_{\rho_{\infty}}=-\frac34$ in the same way.
The weights of the M2-branes give an independent check of these charges modulo $1$.
They should contain integer or half-integer powers of $p_i$ at fixed $v$, as the weights of the operators of a 6d theory.
This condition holds for the charges (\ref{delta_rho_values}).

The half-index (\ref{M9_Zk_N1}) of a single M2-brane explains the choice of the holonomies for the Higgsed Nekrasov partition function in section \ref{sec_A_M9Zk_red}.
Here we use the sign of $F_8$ and the vectors $\xi$ of that section.
At fixed $u_2$ and $x_l$ the eigenvalue of $J_{56}+R_{12}$ is the power of $p_3$, and we have $q=p_1p_2p_3/u_2$.
Hence the lowest eigenvalue of $J_{56}+R_{12}-F_8$ on the states of a single M2-brane is
\begin{align}
\label{Pmin_M9Zk}
\min_{\lambda}\left(\frac k2\Bigl|\lambda-\frac{\xi}{k}\Bigr|^2-\lambda_8+\frac{\xi_8}{k}\right)-\frac{k-1}{2},
\end{align}
where $\lambda=(\lambda_1,\cdots,\lambda_8)$ runs over the root lattice $Q_{E_8}$.
For the vectors $\xi$ of Table \ref{tab_M9Zk} this value is $0$.
Hence the expansion in the instantons can give the index for these holonomies.
For the trivial holonomy it is $-\frac{k-1}{2}$ for every choice of $\xi$.
For all the other holonomies for which the chain contains all the colors but one of each unitary gauge group it is also negative for every choice of $\xi$.\footnote{We have checked this for $k\le10$.}
The states of a single M2-brane with the eigenvalue $0$ are the letters of the set $\mathcal{X}$ in the partition function (\ref{HN_M9Zk}) with the single factor $\alpha_A$ or $\widetilde{\alpha}_A$.
The letters of $\mathcal{X}$ with two factors come from two M2-branes.

For the holonomies of Table \ref{tab_M9Zk} the left-hand side of the expansion (\ref{GG_M9Zk}) is given by the Higgsed Nekrasov partition function (\ref{HN_M9Zk}).
Each instanton term of this partition function depends on $m$ only through $u_2^m$ (section \ref{sec_A_M9Zk_prop}).
Hence the expansion (\ref{GG_M9Zk}) is the expansion of a single function of $u_2^m$.
The evaluated terms without $u_2^m$ are those of the index $\cI^{AdS_7\times S^4/(\mathbb{Z}_2\times\mathbb{Z}_k)}$ of the supergravity.
The evaluated terms of the first order in $u_2^m$ are those of the half-index (\ref{M9_Zk_N1}) of a single M2-brane to all orders in $p_1$, $p_2$ and $u_2$ (Appendix \ref{app_tests_GG}).
The terms without momentum along the circle are the letters of the set $\mathcal{X}$ in the partition function (\ref{HN_M9Zk}).
The terms with momentum test this partition function.
For $k=2$ the evaluated terms of the second order also agree with the half-indices for $N\le2$.
These comparisons confirm the charges (\ref{delta_rho_values}).

A single M2-brane gives the letters of the indices of section \ref{sec_B_M9Z2} which are absent in the index of the supergravity.
For $k=2$ the first terms of the expansion (\ref{GG_M9Zk}) are
\begin{align}
\label{M9Z2_leading}
u_2^{m+\delta_{\rho_{\infty}}}\,\II^{1\,\mathrm{M2}}_{\mathrm{M9},\mathbb{Z}_2,\rho_{\infty}}&=\frac{u_2^m\chi_{\mathbf{2}}(\alpha)}{(1-u_1u_2^{-1})\prod_{i=1}^3(1-p_i)}\begin{cases}
u^{-1}\bigl(1+\cdots\bigr)&\!\!n=0\cr
\chi_{\mathbf{2}}(x_+)+u_1\chi^{\mathfrak{e}_7}_{\mathbf{56}}+\cdots&\!\!n=2\cr
u\bigl(\chi^{\rho_{\infty}}_{\mathbf{16}}+u_1\chi^{\rho_{\infty}}_{\mathbf{128}'}+\cdots\bigr)&\!\!n=4\cr
\end{cases}
\end{align}
with $x_+=(y_1y_2)^{\frac12}$ in the notation of this section.
The characters are those of section \ref{sec_A_M9Zk_prop}.
The factor $\frac{u_2^m}{1-u_1u_2^{-1}}=u_2^m+u_2^{m-1}u_1+\cdots$ reproduces the function $h_m=u^m\chi_{\mathbf{m+1}}(v)$ up to the terms with negative powers of $u_2$.
These terms are cancelled by the contributions of more M2-branes.
Thus the first terms are the letters $e_3(\mathbf{p})\chi_{\mathbf{2}}(\alpha)\chi_{\mathbf{4}}(v)$ for $n=0$ and $m=3$, the letters $e_3(\mathbf{p})\chi_{\mathbf{2}}(x_+)\chi_{\mathbf{2}}(\alpha)\chi_{\mathbf{3}}(v)$ and $u^3\chi^{\mathfrak{e}_7}_{\mathbf{56}}\chi_{\mathbf{2}}(\alpha)\chi_{\mathbf{2}}(v)$ for $n=2$ and $m=2$ and the letters $u^3\chi^{\rho_{\infty}}_{\mathbf{16}}\chi_{\mathbf{3}}(v)\chi_{\mathbf{2}}(\alpha)$ for $n=4$ and $m=2$.
Hence the lowest states of the 2d chiral fermions on the boundary circle twisted by $\rho_{\infty}$ explain the representations of the centralizer of $\rho_{\infty}$ in these letters.
Table \ref{tab_M2_M9Z} of Appendix \ref{app_tests_M2_exp} shows the expansions of the half-indices for $n=2,4$ and $N=1,2$.

In the evaluations of the 5d Coulomb branch integral these letters come from the fractional instantons.
We compare the expansion (\ref{GG_M9Zk}) with the indices of sections \ref{sec_B_M9Z2} and \ref{sec_B_refl_M9} in Appendix \ref{app_tests_GG}.
The terms of one and two M2-branes for $k=2,3,4,6$ and those of three M2-branes for $k=2,4$ agree with these indices.
For $k\ge3$ the contributions of $N$ M2-branes with different weights $\alpha_A$ are the letters in the $N$-th antisymmetric representation of $SU(k)_{\alpha}$.
For example, for $\mathbb{Z}_4$ and $\mathbb{Z}_6$ with $m=1$ two M2-branes give the letters $e_3(\mathbf{p})\sum_{A<B}v^{2}\alpha_A\alpha_B$ of the character (\ref{SO4N16_adj}).

\subsection{\texorpdfstring{M2-branes for $(\mathbb{C}^2\times\mathbb{R})/\mathbb{Z}_{2k}$}{M2-branes for (C2xR)/Z2k}}
\label{sec_M2_refl}
Finally we consider the M5-branes at the fixed point of $(\mathbb{C}^2\times\mathbb{R})/\mathbb{Z}_{2k}$ with $\Gamma=\mathbb{Z}_k$.
As for $\mathbb{C}^2/\mathbb{Z}_k$ the M2-branes at the origin of the plane rotated by $R_{34}$ wrap the two-sphere which is rotated by $R_{12}$.
The generator of $\mathbb{Z}_{2k}$ acts on this two-sphere as the rotation by the angle $\frac{\pi}{k}$ about the axis through its two poles combined with the reflection $y\rightarrow-y$.
Hence the generator exchanges the two poles.
We denote the quotient by $S^2/\mathbb{Z}_{2k}$ in this section.
It differs from the quotient of section \ref{sec_M2_index} with $k$ replaced by $2k$, which is the quotient by a rotation.
The quotient $S^2/\mathbb{Z}_{2k}$ is a closed surface.
For $k\ge2$ it has a single orbifold point, at which the 7d gauge field of $SU(k)$ is located.
For $k=1$ it is the real projective plane $\mathbb{RP}^2$.

We denote by $\cI^{N\,\mathrm{M2}}_{\mathbb{Z}_{2k},\mathbb{Z}_k}(x_1,x_2,x_3,x_4;\alpha)$ the index of $N$ M2-branes on $S^1\times S^2/\mathbb{Z}_{2k}$, where $\alpha$ are the fugacities of $SU(k)$.
As in the relation (\ref{M2_ADHM_ABJM}) we propose that this index is the index of the ABJM theory (section \ref{sec_M2_refl_ABJM}) and that of the ADHM theory (section \ref{sec_M2_refl_ADHM}) on this space,
\begin{align}
\label{M2_ADHM_ABJM_refl}
\cI^{N\,\mathrm{M2}}_{\mathbb{Z}_{2k},\mathbb{Z}_k}&=\cI^{U(N)_1\times U(N)_{-1}\,\textrm{ABJM}}_{\mathbb{Z}_{2k},\mathbb{Z}_k}=\cI^{U(N)\,\textrm{ADHM-}[1]}_{\mathbb{Z}_{2k},\mathbb{Z}_k}.
\end{align}
We then compare these indices with those of the M5-branes (section \ref{sec_M2_refl_GG}).

\subsubsection{\texorpdfstring{ABJM theory on $S^1\times S^2/\mathbb{Z}_{2k}$}{ABJM theory on S1xS2/Z2k}}
\label{sec_M2_refl_ABJM}
\paragraph{Action of the reflection}
The reflection acts on the fields of the ABJM theory by the transposition (\ref{M9_parity}), as for the M9-brane.
For the M9-brane the reflection alone is an element of the orbifold group and fixes the boundary circle of $HS^2$.
Here the reflection is combined with the rotation and fixes no point of $S^2$.
Hence there is no boundary, and there are no 2d chiral fermions.
Instead the action (\ref{M9_parity}) relates the fields at the points which are exchanged by the generator.
The gauge field $V^{(2)}$ at each point of the covering $S^2$ is given by $V^{(1)}$ at the image of this point.
Hence a single $U(N)$ gauge field with the Chern-Simons level $1$ remains on $S^2/\mathbb{Z}_k$, as after the unfolding in section \ref{sec_M2_M9_half}.
The off-diagonal components of $A_a$ and $B_a$ also form fields on $S^2/\mathbb{Z}_k$.
Hence the vector multiplets and the off-diagonal components contribute as for $HS^2/\mathbb{Z}_k$.
The diagonal components are projected onto the modes which are invariant under $\mathbb{Z}_{2k}$.
Their scalar fields are even under the reflection, and their fermions are odd.
This agrees with the Neumann boundary condition of section \ref{sec_M2_M9_bc}, which keeps only the letters of the scalar fields.

\paragraph{Diagonal components}
We denote by $w_{i,b}$ with $b=1,\cdots,4$ the weights of the scalar fields of the diagonal components $(i,i)$ of $A_1$, $A_2$, $B_1$ and $B_2$ and by $-c_{i,b}$ their charges under $\mathbb{Z}_{2k}$ modulo $2k$.
They are
\begin{subequations}
\label{w_refl}
\begin{align}
(w_{i,1},w_{i,2},w_{i,3},w_{i,4})&=(x_1s_i^2,\ x_2s_i^2,\ x_3s_i^{-2},\ x_4s_i^{-2}),\\
(c_{i,1},c_{i,2},c_{i,3},c_{i,4})&=(-d_i,\ -d_i,\ d_i,\ d_i-1)
\end{align}
\end{subequations}
with $d_i$ in the relations (\ref{eps_refl}).
The components $(A_1)_{ii}$ and $(A_2)_{ii}$ have the charge $d_i$ for the following reason.
The generator of $\mathbb{Z}_{2k}$ maps a meridian of $S^2$ to a meridian at the relative angle $\frac{\pi}{k}$.
These two meridians enclose the fraction $\frac{1}{2k}$ of the flux $\mathfrak{m}_i$, which gives the phase $e^{\frac{\pi i}{k}\mathfrak{m}_i}$.
The holonomy at the south pole gives the phase $e^{-\frac{2\pi i}{k}a'_i}$.
The product of the two phases is $e^{\frac{\pi i}{k}d_i}$.

\paragraph{Formula}
We propose that the index of the ABJM theory is
\begin{align}
\label{M2_refl_X}
&\cI^{U(N)_1\times U(N)_{-1}\,\textrm{ABJM}}_{\mathbb{Z}_{2k},\mathbb{Z}_k}
=\frac{1}{N!}\sum_{n\in\mathbb{Z}^N}\;\sum_{\substack{a,a'\in\{0,\cdots,k-1\}^N\\ a'\sim a}}\;\oint\prod_{i=1}^N\frac{\alpha_{a_i}\,ds_i}{2\pi is_i}\;
\underbrace{\prod_{i=1}^Ns_i^{-1}}_{\makebox[0pt]{\scriptsize Wilson line}}\;\underbrace{\varphi_{a,a'}(\mathfrak{m})\prod_{\substack{i=1\\ a_i\neq a'_i}}^N(-1)^{n_i}}_{\text{sign}}
\nonumber\\*
&\times
\underbrace{\prod_{i=1}^Ns_i^{n_i}q^{-\frac{n_i(a_i-a'_i)}{2}}}_{\text{Chern-Simons terms}}\;
\underbrace{\prod_{\substack{i\neq j\\ d_{ij}=0}}\frac{1-q^{\mu_{ij}}s_i/s_j}{\bigl(q^{\mu_{ij}}s_i/s_j\bigr)^{\frac12}}}_{\text{vector multiplets}}\;
\underbrace{\prod_{i=1}^N\prod_{b=1}^4\Bigl(q^{[c_{i,b}]_k-\frac k2}w_{i,b}\Bigr)^{\pm\frac14}\,\frac{(q^{2k-[c_{i,b}+k]_{2k}}w_{i,b}^{-1};q^{2k})_{\infty}}{(q^{[c_{i,b}]_{2k}}w_{i,b};q^{2k})_{\infty}}}_{\text{diagonal components of $A_1$, $A_2$, $B_1$ and $B_2$}}
\nonumber\\
&\times
\underbrace{\prod_{i<j}\Bigl(q^{\frac{\hat{\ell}_{ij}-\sigma'_{ij}-3}{2}}x_1x_2x_4s_is_j\Bigr)^{\eta_{ij}}\Bigl(q^{\frac{\hat{\ell}'_{ij}-\sigma_{ij}-1}{2}}x_3s_i^{-1}s_j^{-1}\Bigr)^{\eta'_{ij}}}_{\text{zero-point charges of the off-diagonal components}}\;
\underbrace{\prod_{i<j}\prod_{b=1}^2\frac{(q^{\mu_{ij}+1+\sigma'_{ij}}x_b^{-1}s_i^{-1}s_j^{-1};q^k)_{\infty}}{(q^{\mu_{ij}+\hat{\ell}_{ij}}x_bs_is_j;q^k)_{\infty}}}_{\text{off-diagonal components of $A_1$ and $A_2$}}
\nonumber\\*
&\times
\underbrace{\prod_{i<j}\frac{(q^{\mu_{ij}+1+\sigma_{ij}}x_3^{-1}s_is_j;q^k)_{\infty}(q^{\mu_{ij}+1+\hat{\ell}_{ij}}x_4^{-1}s_is_j;q^k)_{\infty}}{(q^{\mu_{ij}+\hat{\ell}'_{ij}}x_3s_i^{-1}s_j^{-1};q^k)_{\infty}(q^{\mu_{ij}+\sigma'_{ij}}x_4s_i^{-1}s_j^{-1};q^k)_{\infty}}}_{\text{off-diagonal components of $B_1$ and $B_2$}}
\end{align}
with the numbers (\ref{rho_refl}).
The sign in the exponent $\pm\frac14$ is $+$ for $[c_{i,b}]_{2k}<k$ and $-$ otherwise.
The numerators and the denominators are the contributions of the fermions and of the scalar fields.
The factor $(\cdots)^{\pm\frac14}$ is the contribution of their zero-point charges.
The factor $s_i^{-1}$ compensates the gauge charge of the vacuum for $N=1$ and $n_1=0$, as the Wilson line of the formula (\ref{M2_refl_M9}).
In contrast to the formula (\ref{M2_refl_M9}) the Chern-Simons terms have no sign $(-1)^{n_i}$.
In the sign (\ref{sign_refl}) the charge (\ref{R1_refl}) of the diagonal components is replaced by $\frac{(-1)^{n_i}}{4}\mathrm{sgn}(a'_i-a_i)$.
This gives the factors $(-1)^{n_i}$ of the formula (\ref{M2_refl_X}) for the colors with $a_i\neq a'_i$.
For $N\le2$ these factors have no effect.

\paragraph{Single M2-brane}
For $N=1$ the integrand is odd in $s_1$ for odd $n_1$, and these terms vanish.
For even $n_1$ the integrand is that of $n_1=0$ times $s_1^{n_1}$.
Hence the sum over the even $n_1$ sets $s_1^2=1$, as in section \ref{sec_M2_M9_half}.
The result is
\begin{align}
\label{X_N1}
\cI^{1\,\mathrm{M2}}_{\mathbb{Z}_{2k},\mathbb{Z}_k}&=\underbrace{x_4^{-\frac12}q^{-\frac{k-1}{2}}}_{\text{vacuum}}\chi_{\mathbf{k}}(\alpha)\PE\left[\frac{\sum_{a=1}^3(x_a-q^kx_a^{-1})+q^{2k-1}x_4-q^{k+1}x_4^{-1}}{1-q^{2k}}\right].
\end{align}
The first factor is the weight of the vacuum on $S^2/\mathbb{Z}_{2k}$ in the zeta function regularization.
The letters are those of a single M2-brane which are invariant under $\mathbb{Z}_{2k}$.
The charge of a letter under the rotation is its power of $x_4$ as in section \ref{sec_M2_index}.
Hence this power is a multiple of $2k$ for the letters of the scalar fields and equal to $k$ modulo $2k$ for those of the fermions.
We test the formulas (\ref{M2_refl_M9}) and (\ref{M2_refl_X}) for $N\ge2$, including their signs for $N=3$, in Appendices \ref{app_tests_M2} and \ref{app_tests_GG}.

\subsubsection{\texorpdfstring{ADHM theory on $S^1\times S^2/\mathbb{Z}_{2k}$}{ADHM theory on S1xS2/Z2k}}
\label{sec_M2_refl_ADHM}
\paragraph{Action of the reflection}
We use the notation of section \ref{sec_M2_M9_ADHM_bc} for the fields.
We take the reflection to act on the fields as
\begin{align}
\label{ADHM_parity}
(\Phi,X,Y)&\rightarrow(\Phi^{\mathsf{T}},X^{\mathsf{T}},Y^{\mathsf{T}}),&\phi&\rightarrow\widetilde{\phi}^{\mathsf{T}},&\widetilde{\phi}&\rightarrow-\phi^{\mathsf{T}},&V&\rightarrow-V^{\mathsf{T}},
\end{align}
where the fields on the right-hand sides are at the image of the point.
The transpose of $\Phi[X,Y]$ is $-[X^{\mathsf{T}},Y^{\mathsf{T}}]\Phi^{\mathsf{T}}$, and the transpose of $\Phi\phi\widetilde{\phi}$ is $\widetilde{\phi}^{\mathsf{T}}\phi^{\mathsf{T}}\Phi^{\mathsf{T}}$.
Hence the superpotential $\mathcal{W}\propto\Tr\Phi\bigl([X,Y]+\phi\widetilde{\phi}\bigr)$ changes its sign, as for the action (\ref{M9_parity}) on the ABJM theory.
For $k=1$ and $N=1$ this is the reflection combined with the charge conjugation in \cite{Tanaka:2015pwa}.
The generator of $\mathbb{Z}_{2k}$ is this reflection combined with the rotations of $S^2$ and of the plane $z_4$ by the angle $\frac{\pi}{k}$.

\paragraph{Holonomies and fluxes}
The generator exchanges the two poles and maps a holonomy of $U(N)$ to its inverse, as the reflection in section \ref{sec_M2_M9Zk_ADHM}.
Hence the colors form $r$ pairs and $N-2r$ fixed colors with the holonomies (\ref{hol_ADHM_refl}) and the relations (\ref{b_ADHM_refl}).

The generator is combined with a gauge transformation, which multiplies the component $(i,i^*)$ of the adjoint fields by $e^{-\frac{\pi i}{k}\mathsf{d}_i}$ with the integers (\ref{d_ADHM_M9}).
For a fixed color this component is neutral under the gauge group.
Hence $\mathsf{d}_i=kn_i$ vanishes modulo $2k$, i.e.~$n_i$ is even in contrast to $HS^2/\mathbb{Z}_k$.
For $k=1$ this means that the flux of a fixed color through $S^2$ is twice its flux through $\mathbb{RP}^2$.

\paragraph{Contributions of the fields}
The components $(i,j)$ of the adjoint fields with $j\neq i^*$ contribute as for $HS^2/\mathbb{Z}_k$.
The component $(i,i^*)$ is mapped to itself, and only its modes which are invariant under $\mathbb{Z}_{2k}$ contribute.
Its contribution has the same form as that of the diagonal components in the formula (\ref{M2_refl_X}), including the rule for the sign in the exponent $\pm\frac14$.
The weights and the numbers are here
\begin{subequations}
\label{w_ADHM_refl}
\begin{align}
(w_{i,1},w_{i,2},w_{i,3},w_{i,4})&=\Bigl(x_1x_2\frac{\varsigma_i}{\varsigma_{i^*}},\ q\frac{\varsigma_i}{\varsigma_{i^*}},\ x_3\frac{\varsigma_i}{\varsigma_{i^*}},\ x_4\frac{\varsigma_i}{\varsigma_{i^*}}\Bigr),\\
(c_{i,1},c_{i,2},c_{i,3},c_{i,4})&=(\mathsf{d}_i,\ \mathsf{d}_i-1,\ \mathsf{d}_i,\ \mathsf{d}_i-1)
\end{align}
\end{subequations}
with $\mathsf{d}_i$ in the relations (\ref{d_ADHM_M9}).
The generator maps $\phi$ of the $i$-th color to $\widetilde{\phi}$ of the color $i^*$.
Hence each color contributes a single field on $S^2/\mathbb{Z}_k$ in place of the two fields $\phi$ and $\widetilde{\phi}$.

\paragraph{Formula}
We propose that the index of the ADHM theory is
\begin{align}
\label{ADHM_refl}
&\cI^{U(N)\,\textrm{ADHM-}[1]}_{\mathbb{Z}_{2k},\mathbb{Z}_k}
=\sum_{r=0}^{\lfloor\frac N2\rfloor}\frac{1}{2^{N-r}\,r!\,(N-2r)!}\sum_{a,n,\varsigma}\;\oint\prod_{c=1}^r\frac{ds_c}{2\pi is_c}\;
\underbrace{\prod_{i=1}^N\alpha_{a_i}}_{\text{holonomies}}\;
\underbrace{\prod_{i=1}^Nx_2^{\frac{\max(n_i,0)}{2}}x_1^{\frac{\max(-n_i,0)}{2}}}_{\text{monopole operators}}
\nonumber\\*
&\times
\underbrace{\prod_{i=1}^N\frac{((x_3x_4)^{\frac12}x_1x_2q^{\ell^{+}_i}\varsigma_i;q^k)_{\infty}}{((x_3x_4)^{\frac12}q^{\ell^{+}_i}\varsigma_i;q^k)_{\infty}}}_{\text{fundamental hypermultiplet}}\;
\underbrace{\biggl[\frac{(q^{k-1}x_3x_4;q^k)_{\infty}(q^kx_3^{-1};q^k)_{\infty}(qx_4^{-1};q^k)_{\infty}}{(x_1x_2;q^k)_{\infty}(x_3;q^k)_{\infty}(q^{k-1}x_4;q^k)_{\infty}}\biggr]^r}_{\text{components $(i,i)$ of the pairs}}
\nonumber\\
&\times
\underbrace{\prod_{i=1}^N\prod_{b=1}^4\Bigl(q^{[c_{i,b}]_k-\frac k2}w_{i,b}\Bigr)^{\pm\frac14}\,\frac{(q^{2k-[c_{i,b}+k]_{2k}}w_{i,b}^{-1};q^{2k})_{\infty}}{(q^{[c_{i,b}]_{2k}}w_{i,b};q^{2k})_{\infty}}}_{\text{components $(i,i^*)$ of $\Phi$, of the gauge field, of $X$ and of $Y$}}
\nonumber\\*
&\times
\underbrace{\sideset{}{'}\prod_{\substack{(i,j)\\ d_{ij}\equiv0}}\Bigl(1-q^{\ell_{ij}}\frac{\varsigma_i}{\varsigma_j}\Bigr)
\sideset{}{'}\prod_{(i,j)}\frac{(q^{\ell'_{ij}}x_3x_4\frac{\varsigma_i}{\varsigma_j};q^k)_{\infty}(q^{1+\ell'_{ij}}x_3^{-1}\frac{\varsigma_i}{\varsigma_j};q^k)_{\infty}(q^{1+\ell_{ij}}x_4^{-1}\frac{\varsigma_i}{\varsigma_j};q^k)_{\infty}}{(q^{\ell_{ij}}x_1x_2\frac{\varsigma_i}{\varsigma_j};q^k)_{\infty}(q^{\ell_{ij}}x_3\frac{\varsigma_i}{\varsigma_j};q^k)_{\infty}(q^{\ell'_{ij}}x_4\frac{\varsigma_i}{\varsigma_j};q^k)_{\infty}}}_{\text{other components of the vector multiplet and of the adjoint hypermultiplet}}
\end{align}
with $\alpha_0=\alpha_k$ and with the numbers $\ell^+_i$, $d_{ij}$, $\ell_{ij}$ and $\ell'_{ij}$ in the relations (\ref{rho_Zk}).
The sum is over $a\in\{0,\cdots,k-1\}^N$, over the integers $n_{2c-1}=n_{2c}$ of the pairs, over the even integers $n_i$ of the fixed colors and over the signs $\varsigma_i$ of the fixed colors.
The products with the prime are those of the formula (\ref{ADHM_M9_flat}).

We determine the sign of each term by the relation $(-1)^F=e^{2\pi iR_3}$ of section \ref{sec_M2_M9Zk_ABJM}.
The fermions of $X$ and $\Phi$ have the opposite charges $R_3$, and so do those of $Y$ and of the vector multiplet.
The fermions of the fundamental hypermultiplet have $R_3=0$.
The contributions of the components $(i,i^*)$ and $(i^*,i)$ of a pair cancel.
Hence all the terms have the sign $+$.
There are at most $\frac N2$ integrals, whereas the formula (\ref{M2_refl_X}) contains $N$ integrals.
For $N=1$ the formula gives the index (\ref{X_N1}).
In all our evaluations the formulas (\ref{ADHM_refl}) and (\ref{M2_refl_X}) give the same indices (Appendix \ref{app_tests_M2}).
This agreement tests the duality of the ABJM and ADHM theories on closed surfaces which are not orientable.

\subsubsection{Giant graviton expansion for the fixed point}
\label{sec_M2_refl_GG}
The fixed point carries the M5-brane charge $\delta=-\frac k2$ (Table \ref{tab_refl}).
As in the expansion (\ref{GG_M9Zk}) we propose
\begin{align}
\label{GG_refl}
\frac{\cI^{m\,\mathrm{M5}}_{\mathbb{Z}_{2k},\mathbb{Z}_k}}{\cI^{AdS_7\times S^4/\widetilde{\Gamma}}}&=\sum_{N=0}^{\infty}u_2^{(m-\frac k2)N}\,\cI^{N\,\mathrm{M2}}_{\mathbb{Z}_{2k},\mathbb{Z}_k}(p_1,p_2,p_3,u_2^{-1};\alpha),
\end{align}
where $\cI^{AdS_7\times S^4/\widetilde{\Gamma}}$ is the index (\ref{grav_refl}) of the supergravity with $(\widetilde{\Gamma},\Gamma)=(\mathbb{Z}_{2k},\mathbb{Z}_k)$.
The first term of a single M2-brane is
\begin{align}
\label{X_leading}
u_2^{m-\frac k2}\,\cI^{1\,\mathrm{M2}}_{\mathbb{Z}_{2k},\mathbb{Z}_k}&=u^{m-k+1}v^m\chi_{\mathbf{k}}(\alpha)+\cdots.
\end{align}
This is the contribution of the operators in the representation $\mathbf{k}$ of $SU(k)$ which lie beyond the supergravity (section \ref{sec_B_refl_fix}).
Their weight $u^{m-k+1}v^m$ is the product of $u_2^{m-\frac k2}$ and of the weight of the vacuum in the index (\ref{X_N1}).
Thus the M5-brane charge $-\frac k2$, which we found from the anomaly polynomials, gives the correct weight.
For $m=k\ge2$ the first term is the letter $uv^k\chi_{\mathbf{k}}(\alpha)$ of the free hypermultiplet in the relation (\ref{refl_mk}).
For $m=k+1$ the letters $e_3(\mathbf{p})v^{k+1}\chi_{\mathbf{k}}(\alpha)$ and $-e_2(\mathbf{p})e_3(\mathbf{p})^{\frac k2}v\chi_{\mathbf{k}}(\alpha)$ of a single M2-brane are among those of the index (\ref{refl_SU}).
We compare the terms of up to seven M2-branes for $k=2$ and those of up to five M2-branes for $k=3$ with the indices of the M5-branes in Appendix \ref{app_tests_GG}.
They agree at the orders of Table \ref{tab_tests_GG}.

As for $\mathbb{C}^2/\mathbb{Z}_k$, the M2-branes of the weight $u_1^m$ give no separate terms in the expansion (\ref{GG_refl}).
Their letters are among the terms of several M2-branes of the weight $u_2^m$.
For $k=2,3$ they are among the terms of $2k-1$ M2-branes.
For example, for $k=2$ and $m=3$ a single M2-brane gives the letters $e_3v^3\chi_{\mathbf{2}}(\alpha)$ and $-e_2e_3v\chi_{\mathbf{2}}(\alpha)$ with $e_i=e_i(\mathbf{p})$.
Three M2-branes give the letters $e_3v^{-3}\chi_{\mathbf{2}}(\alpha)$ and $-e_2e_3v^{-1}\chi_{\mathbf{2}}(\alpha)$.
Together these are the letters of the index (\ref{refl_SU}) in the representation $\mathbf{2}$ of $SU(2)$.
For $k=3$ and $m=4$ a single M2-brane gives the letters $e_3v^4\chi_{\mathbf{3}}(\alpha)$ and $-e_2e_3^{\frac32}v\chi_{\mathbf{3}}(\alpha)$.
Five M2-branes give the letters $e_3v^{-4}\chi_{\bar{\mathbf{3}}}(\alpha)$ and $-e_2e_3^{\frac32}v^{-1}\chi_{\bar{\mathbf{3}}}(\alpha)$.
Some of the terms of different numbers of M2-branes cancel each other (Appendix \ref{app_tests_GG_refl}).

For $k=1$ the M5-branes give the 6d $(2,0)$ theory of type $D_m$.
The M2-brane wrapped on $\mathbb{RP}^2$ corresponds to the operator of the degree $m$, i.e.~the Pfaffian of $SO(2m)$ \cite{Ahn:1998qe}.
The index (\ref{X_N1}) without the factor $x_4^{-\frac12}=u_2^{\frac12}$ of the vacuum is that of this M2-brane in \cite{Okazaki:2026gwj}.
There this factor is included in the weight $u_2^m$.
There the indices of several M2-branes on $\mathbb{RP}^2$ were obtained from the Higgsed Nekrasov partition function of the 5d $\mathcal{N}=1^*$ $SO(2m)$ gauge theory.
The indices of the ABJM and ADHM theories on $S^1\times\mathbb{RP}^2$ give them directly from the theories on the M2-branes.
They reproduce the results of \cite{Okazaki:2026gwj} for $N\le4$ up to the factor $x_4^{-\frac N2}$ of the vacuum (Appendix \ref{app_tests_M2}).
For 3d $U(1)$ gauge theories the indices on $S^1\times\mathbb{RP}^2$ were computed by the localization in \cite{Tanaka:2014oda,Tanaka:2015pwa,Mori:2015nca,Mori:2015urc}.
For $k=1$ the contributions of the diagonal components in the formula (\ref{M2_refl_X}) and of the colors which are mapped to themselves in the formula (\ref{ADHM_refl}) agree with these results.
In contrast to these theories the reflection exchanges the two gauge groups of the ABJM theory.

\section{M5-brane giant graviton expansion}
\label{sec_M5}
For $\mathbb{C}^2/\mathbb{Z}_k$ the grand canonical index (\ref{GC_Zk}) conversely gives the expansion of the indices (\ref{ADHM_Zk}) of the M2-branes in terms of the M5-brane giant gravitons, as for $k=1$ in \cite{Okazaki:2026gwj}.
Such an expansion for $k\ge2$ is suggested in \cite{Choi:2026ueu}.
In this section we obtain the large $N$ limits of the indices of the M2-branes from the poles of the grand canonical index at $\Lambda=\alpha_A/\beta_B$ (section \ref{sec_M2_largeN}).
We obtain the expansion from the other poles (section \ref{sec_M5_GG}).

\subsection{\texorpdfstring{Large $N$ limits of the M2-brane indices}{Large N limits of the M2-brane indices}}
\label{sec_M2_largeN}
\label{sec_M2_LN_der}
We first introduce a function which contains the index of the Kaluza-Klein modes on $(AdS_4\times S^7)/\mathbb{Z}_k$.
This function enters both the large $N$ limits and the expansion in terms of the M5-brane giant gravitons.
We denote by $\cI^{(AdS_4\times S^7)/\mathbb{Z}_k}$ the function
\begin{subequations}
\label{Iinf_M2}
\begin{align}
\cI^{(AdS_4\times S^7)/\mathbb{Z}_k}&=\PE\Biggl[\underbrace{P_k\,i^{AdS_4\times S^7}}_{\text{Kaluza-Klein modes}}-\underbrace{\frac{x_1x_2x_3\bigl(\chi_{\mathrm{adj}}(\alpha)+\chi_{\mathrm{adj}}(\beta)\bigr)}{(1-x_1)(1-x_2)(1-x_3)}}_{\text{7d vector multiplets}}\Biggr],\\
i^{AdS_4\times S^7}&=\frac{\prod_{a=1}^4(1-qx_a^{-1})}{(1-q)^2\prod_{a=1}^4(1-x_a)}-\frac{1-q+q^2}{(1-q)^2}.
\end{align}
\end{subequations}
Here $i^{AdS_4\times S^7}$ is the single-particle index of the Kaluza-Klein modes of the 11d supergravity on $AdS_4\times S^7$ \cite{Bhattacharya:2008zy,Okazaki:2026gwj}.
The projection $P_k$ onto the states invariant under $\mathbb{Z}_k$ acts here as
\begin{align}
\label{Pk}
P_kf(x_1,x_2,x_3,x_4)&=\frac{1}{k}\sum_{l=0}^{k-1}f(x_1,x_2,x_3,\omega^lx_4),
\end{align}
with $\omega=e^{\frac{2\pi i}{k}}$, where $f$ is regarded as a function of $x_a$ with $q=x_1x_2x_3x_4$.
The charge of a state under $\mathbb{Z}_k$ is its power of $x_4$.
Hence $P_k$ keeps the monomials whose powers of $x_4$ are multiples of $k$.
These monomials are the single-particle states of the Kaluza-Klein modes on $AdS_4\times S^7$ which survive the quotient by $\mathbb{Z}_k$.
The second term has the form of the letters of the 7d vector multiplets of $SU(k)_a\times SU(k)_b$ with the opposite sign.
This term comes from the division of the Higgsed Nekrasov partition function by the index of the supergravity (section \ref{sec_M5_GG}).
For $k=1$ the function (\ref{Iinf_M2}) is the large $N$ index of the M2-branes in flat space.
For $k\ge2$ this function is not the large $N$ limit of the indices of the M2-branes.
These limits are the functions (\ref{CAB}) below.
For $x_3=0$ the second term vanishes.

We define the large $N$ limits
\begin{align}
\label{largeN_Zk}
\mathcal{C}_{AB}&=\lim_{N\rightarrow\infty}\Bigl(\frac{\alpha_A}{\beta_B}\Bigr)^N\cI^{N\,\mathrm{M2}}_{\mathbb{Z}_k}
\end{align}
for $A,B=1,\cdots,k$.
In the sector with the multiplicities $r$ and $c$ we have $\sum_{A'}r_{A'}=\sum_{B'}c_{B'}=N$.
The weight of this sector is $\prod_{A'}\alpha_{A'}^{-r_{A'}}\prod_{B'}\beta_{B'}^{c_{B'}}$.
Hence the function $(\alpha_A/\beta_B)^N\cI^{N\,\mathrm{M2}}_{\mathbb{Z}_k}$ is a series in $x_a$ and in the ratios $\alpha_A/\alpha_{A'}$ and $\beta_{B'}/\beta_B$ with $A'\neq A$ and $B'\neq B$.
The powers $r_{A'}$ and $c_{B'}$ of these ratios are the numbers of the eigenvalues other than $e^{\frac{2\pi i}{k}A}$ at the north pole and other than $e^{\frac{2\pi i}{k}B}$ at the south pole.
We take the limit for each coefficient of this series, i.e.~with these numbers fixed.
Then all but finitely many eigenvalues are $e^{\frac{2\pi i}{k}A}$ at the north pole and $e^{\frac{2\pi i}{k}B}$ at the south pole.
The limit (\ref{largeN_Zk}) is thus the expansion in the region of the fugacities in which the weight $\beta_B/\alpha_A$ dominates the other weights.

We assume that at each order in $x_1$, $x_2$ and $x_3$ the function (\ref{GC_Zk}) with $|x_4|<1$ is meromorphic in $\Lambda$ with simple poles at $\Lambda=\alpha_A/\beta_B$ and at $\Lambda^k=x_4^{-km}$ with $m\ge1$ only.
We also assume that the coefficient of $\Lambda^N$ is the sum of the contributions of these poles, as in \cite{Gaiotto:2021xce,Okazaki:2026gwj}.
Both hold at $x_3=0$ and, by the closed form (\ref{p3first}), at the first order in $x_3$.
The tests of section \ref{sec_M5_GG} support them at higher orders in $x_3$.
In the region of the fugacities in which the weight $\beta_B/\alpha_A$ dominates the other weights, the pole at $\Lambda=\alpha_A/\beta_B$ is the closest to the origin.
Its contribution dominates for $N\rightarrow\infty$ and gives the large $N$ limits (\ref{largeN_Zk}) as the residues $\mathcal{C}_{AB}$.
The formula (\ref{GC_Zk}) gives
\begin{align}
\label{CAB}
\mathcal{C}_{AB}&=\underbrace{\PE\left[\frac{1}{(1-x_1)(1-x_2)}-1+\Bigl(\frac{\alpha_A}{\beta_B}\Bigr)^k\frac{x_4^k(1-x_1x_2)}{(1-x_4^k)(1-x_1)(1-x_2)}\right]}_{\text{Kaluza-Klein modes at $x_3=0$}}
\nonumber\\
&\times\PE\Biggl[\sum_{(A',B')\neq(A,B)}\frac{\beta_{B'}\alpha_A}{\alpha_{A'}\beta_B}\,\frac{1}{(1-x_1)(1-x_2)}\Biggr]\;
\underbrace{\frac{\mathcal{Z}(\alpha_A/\beta_B)}{\mathcal{Z}(0)}}_{\text{corrections in $x_3$}},
\end{align}
with the function $\mathcal{Z}(\Lambda)$ of the formula (\ref{GC_Zk}).
For $x_3=0$ the last factor is $1$.
For $x_4=0$ the closed form (\ref{GC_Zk_x4zero}) gives the residue
\begin{align}
\label{CAB_x4zero}
\mathcal{C}_{AB}\Bigr|_{x_4=0}&=\underbrace{\PE\left[\frac{1-x_1x_2x_3}{(1-x_1)(1-x_2)(1-x_3)}-1\right]}_{\text{Kaluza-Klein modes}}
\nonumber\\
&\times\PE\Biggl[\sum_{(A',B')\neq(A,B)}\frac{\beta_{B'}\alpha_A}{\alpha_{A'}\beta_B}\,\frac{1-x_1x_2x_3}{(1-x_1)(1-x_2)(1-x_3)}\Biggr].
\end{align}
For $k\ge2$ the first factor of the function (\ref{CAB}) is the function (\ref{Iinf_M2}) at $x_3=0$ with the weight $(\alpha_A/\beta_B)^k$ for the states with the powers of $x_4^k$.
The first factor of the limit (\ref{CAB_x4zero}) is the function (\ref{Iinf_M2}) at $x_4=0$ without the term of the 7d vector multiplets.
The second factors remain from the finitely many M2-branes whose eigenvalues at the poles of $S^2$ differ from $e^{\frac{2\pi i}{k}A}$ and $e^{\frac{2\pi i}{k}B}$.
Their single-particle indices are the index (\ref{M2_Zk_N1}) of a single M2-brane at $x_3=x_4=0$ and at $x_4=0$, respectively, relative to the weight $\beta_B/\alpha_A$.
In $AdS_4\times S^7$ the locus fixed by $\mathbb{Z}_k$ is $AdS_2\times S^5$ at $z_4=0$.
The two ends of this locus lie at the two poles of $S^2$.
When the eigenvalue differs at one pole of $S^2$, the single-particle index does not depend on $x_4$ in all our evaluations.
This means that these M2-branes stay at $z_4=0$ alone, as fractional branes at an orbifold singularity.
In contrast $k$ M2-branes with one eigenvalue of each kind at each pole can leave $z_4=0$.
The Kaluza-Klein modes with the powers of $x_4^k$ carry the weight $(\alpha_A/\beta_B)^k=\prod_{A'\neq A}(\alpha_A/\alpha_{A'})\prod_{B'\neq B}(\beta_{B'}/\beta_B)$ of these $k$ M2-branes.
These modes change the multiplicities of the eigenvalues at both poles.
Thus the large $N$ limits (\ref{largeN_Zk}) contain the Kaluza-Klein modes on $(AdS_4\times S^7)/\mathbb{Z}_k$ in the factor (\ref{Iinf_M2}) together with the M2-branes of the other weights.

For $k=2$ and $x_3=0$ we consider the contributions of the formula (\ref{ADHM_Zk}) in which one eigenvalue at the south pole or one eigenvalue at each pole differs from those of $A=B=2$.
We have confirmed that they approach the corresponding terms of the function (\ref{CAB}) for $A=B=2$ as $N$ grows (Appendix \ref{app_tests_M2}).

\subsection{Giant graviton expansion of the M2-brane indices}
\label{sec_M5_GG}
\label{sec_M2_M5}
The other poles of the function (\ref{GC_Zk}), at $\Lambda^k=x_4^{-km}$ with $m\ge1$, come from the second term in the exponent.
This term is expanded in $x_4$.
In the giant graviton expansion (\ref{GG_M2}) this term is expanded in $u_2=x_4^{-1}$ instead.
The function is then finite at the same points $\Lambda=u_2^m$.
Near $\Lambda=x_4^{-m}$ the function behaves as $\frac{1}{k}\mathcal{B}_m/(1-\Lambda x_4^m)$.
Here $\mathcal{B}_m$ is the formula (\ref{A_Zk}) with $(u_1,u_2)=(q,x_4^{-1})$ times the factor (\ref{Iinf_M2}), as for $k=1$ in \cite{Okazaki:2026gwj}.
For $k=1$ this relation between the indices of the M5-branes and the residues of the grand canonical index of the M2-branes was conjectured in \cite{Chen:2026fpe}.
The factor (\ref{Iinf_M2}) comes from the division of the Higgsed Nekrasov partition function by the index of the supergravity.
Indeed, at the fugacities (\ref{var_M2}) the single-particle indices satisfy $i^{AdS_4\times S^7}+i^{AdS_7\times S^4}=-1$ identically.
The projections $P_k$ of both are averages over the same phases of $x_4$.
Hence the exponent of the factor (\ref{Iinf_M2}) is $-1$ minus that of the index (\ref{grav_Zk}) of the supergravity, as for $k=1$.
The poles at $\Lambda=\omega^lx_4^{-m}$ with $\omega=e^{\frac{2\pi i}{k}}$ and $l=0,\cdots,k-1$ are related to the pole at $\Lambda=x_4^{-m}$ by
\begin{align}
\label{Xi_center}
\Xi_{\mathbb{Z}_k}(\omega\Lambda;\alpha,\beta)&=\Xi_{\mathbb{Z}_k}(\Lambda;\omega^{-1}\alpha,\beta).
\end{align}
This relation holds for the exponent in the formula (\ref{GC_Zk}) and for each term of the function $\mathcal{Z}(\Lambda)$.
This relation implies that $\cI^{N\,\mathrm{M2}}_{\mathbb{Z}_k}$ transforms under the center of $SU(k)_a$ as $\chi_{\bar{\mathbf{k}}}(\alpha)^N$, in accordance with the formula (\ref{ADHM_Zk}).
We sum the contributions of all the poles to the coefficient of $\Lambda^N$.
With the symmetry of the formula (\ref{A_Zk}) under $u_1\leftrightarrow u_2$ combined with $(\alpha,\beta)\rightarrow(\alpha^{-1},\beta^{-1})$ (section \ref{sec_A_prop}) we obtain the expansion of the indices of the M2-branes in terms of the M5-brane giant gravitons.

The giant gravitons are M5-branes wrapping $S^5=S^7\cap\{z_4=0\}$ \cite{McGreevy:2000cw,Gaiotto:2021xce,Arai:2020uwd,Beccaria:2023cuo,Hayashi:2024aaf}.
They lie in the locus fixed by $\mathbb{Z}_k$.
Hence their world-volume theory is the 6d $(1,0)$ theory on the M5-branes probing $\mathbb{C}^2/\mathbb{Z}_k$.
Its index (\ref{DEF_10}) has the fugacities
\begin{subequations}
\label{var_M5}
\begin{align}
u_1&=x_4^{-1},\\
u_2&=q,\\
(p_1,p_2,p_3)&=(x_1,x_2,x_3),
\end{align}
\end{subequations}
as for $k=1$.
These are the fugacities (\ref{var_M2}) with $u_1$ and $u_2$ exchanged.
The symmetry of section \ref{sec_A_prop} allows this exchange together with the inversion of $\alpha$ and $\beta$.
Under this identification the charge $R_{34}-R_{12}$ of a state under $\mathbb{Z}_k$ in section \ref{sec_M5_index} is its power of $x_4$, i.e.~its charge under $\mathbb{Z}_k$ in section \ref{sec_M2_index}.
By the sum over the poles, the index (\ref{ADHM_Zk}) of the M2-branes admits the giant graviton expansion
\begin{align}
\label{GG_Zk}
\cI^{N\,\mathrm{M2}}_{\mathbb{Z}_k}&=\underbrace{\sum_{A,B=1}^k\Bigl(\frac{\beta_B}{\alpha_A}\Bigr)^N\mathcal{C}_{AB}}_{\text{large $N$ limits}}
\nonumber\\
&+\cI^{(AdS_4\times S^7)/\mathbb{Z}_k}\sum_{m=1}^{\infty}x_4^{mN}\,\underbrace{\frac{1}{k}\sum_{l=0}^{k-1}\omega^{-lN}\,\cI^{m\,\mathrm{M5}}_{\mathbb{Z}_k}\bigl(x_4^{-1},q;x_1,x_2,x_3;\omega^l\alpha^{-1},\beta^{-1}\bigr)}_{\text{$m$ M5-branes}},
\end{align}
where $\omega^l\alpha^{-1}=(\omega^l\alpha_1^{-1},\cdots,\omega^l\alpha_k^{-1})$.
The large $N$ limits $\mathcal{C}_{AB}$ are the functions (\ref{CAB}), and $\cI^{(AdS_4\times S^7)/\mathbb{Z}_k}$ is the function (\ref{Iinf_M2}).
The indices of the M5-branes are continued to $u_1=x_4^{-1}$ \cite{Imamura:2022aua}.
The poles of the functions $\mathcal{C}_{AB}$ in the flavor fugacities cancel in the sum over $A$ and $B$.
The $m$ giant gravitons carry the charge $mN$ under the rotation of the plane $z_4$.
This charge gives the weight $x_4^{mN}$.
The sum over $l$ keeps the part of the index of the M5-branes on which the center of $SU(k)_a$ acts as $\chi_{\bar{\mathbf{k}}}(\alpha)^N$.
This is because each of the $N$ colors carries a weight of $\bar{\mathbf{k}}$.
For $k=1$ the first term is the large $N$ index $\cI^{AdS_4\times S^7}$ of the M2-branes, i.e.~the term of $m=0$.
The formula (\ref{GG_Zk}) is then the M5-brane giant graviton expansion of \cite{Okazaki:2026gwj}.
For $k\ge2$ this term is split into the $k^2$ terms of the weights $(\beta_B/\alpha_A)^N$ in accordance with the $k^2$ weights of each M2-brane (section \ref{sec_M2_index}).
The coefficients of these terms are the large $N$ limits (\ref{largeN_Zk}).
The factor of the terms of the M5-branes is the function (\ref{Iinf_M2}), as the large $N$ index for $k=1$.
The indices of the M5-branes in the expansion are given by the formulas of sections \ref{sec_A} and \ref{sec_B}.

The identification (\ref{var_M5}) also relates the Higgsing of section \ref{sec_A_Higgs} to the sectors of the M2-branes in which all the colors have the same eigenvalues at each pole.
Under the identification (\ref{var_M5}) the replacement of $(u_1,u_2)$ by $(u_1u_2^{1-k},u_2^k)$ at the poles of section \ref{sec_A_Higgs} is the replacement of $x_4$ by $q^{k-1}x_4$ in the relation (\ref{M2_Zk_top}) for the M2-branes.

The Higgsing of section \ref{sec_A_Higgs} also gives the large $N$ limits (\ref{largeN_Zk}).
For $\Lambda=u_2^m$ the pole of the function (\ref{GC_Zk}) at $\Lambda=\alpha_B/\beta_B$ is the pole (\ref{Higgs_pole}).
At this pole the 6d theory for $\mathbb{Z}_k$ is Higgsed to that for $\mathbb{Z}_{k-1}$.
In all our evaluations (Appendix \ref{app_tests_GG}) the relation (\ref{Higgs_partial}) of this Higgsing holds for the function (\ref{GC_Zk}) with a general $\Lambda$ in place of $u_2^m$.
By the Weyl group of $SU(k)_a\times SU(k)_b$ it then holds at the poles $\Lambda=\alpha_A/\beta_B$ for all $A$ and $B$.
With the relation above between the factor (\ref{Iinf_M2}) and the index (\ref{grav_Zk}) of the supergravity the relation (\ref{Higgs_partial}) gives the residues (\ref{CAB}) for $k\ge2$ as
\begin{align}
\label{CAB_Higgs}
\mathcal{C}_{AB}&=\frac{\cI^{(AdS_4\times S^7)/\mathbb{Z}_k}}{\cI^{(AdS_4\times S^7)/\mathbb{Z}_{k-1}}}\;
\underbrace{\Xi_{\mathbb{Z}_{k-1}}(\Lambda')}_{\text{M2-branes on $S^1\times S^2/\mathbb{Z}_{k-1}$}}\;
\underbrace{\PE\left[\frac{1+x_1x_2x_3}{(1-x_1)(1-x_2)(1-x_3)}-1\right]}_{\text{free 6d hypermultiplet with $X=1$}}
\nonumber\\
&\qquad\times\underbrace{\prod_{A'\neq A}\cI^{\textrm{6d $(1,0)$ hyp}}\Bigl(\frac{\alpha_A}{\alpha_{A'}}\Bigr)\prod_{B'\neq B}\cI^{\textrm{6d $(1,0)$ hyp}}\Bigl(\frac{\beta_{B'}}{\beta_B}\Bigr)}_{\text{$2k-2$ free 6d hypermultiplets}},
\end{align}
where $\Lambda'=(\alpha_A/\beta_B)^{\frac{k}{k-1}}$.
Here $\Xi_{\mathbb{Z}_{k-1}}$ and $\cI^{(AdS_4\times S^7)/\mathbb{Z}_{k-1}}$ are the functions (\ref{GC_Zk}) and (\ref{Iinf_M2}) for $\mathbb{Z}_{k-1}$ at $(x_1,x_2,x_3,x_4^{\frac{k}{k-1}})$.
Their fugacities of $SU(k-1)_a\times SU(k-1)_b$ are $\alpha'_{A'}=\alpha_A^{\frac{1}{k-1}}\alpha_{A'}$ with $A'\neq A$ and $\beta'_{B'}=\beta_B^{\frac{1}{k-1}}\beta_{B'}$ with $B'\neq B$.
These functions contain $x_4$ only in the powers of $x_4^k$.
The weights of the M2-branes in $\Xi_{\mathbb{Z}_{k-1}}$ are $\Lambda'\beta'_{B'}/\alpha'_{A'}=\frac{\beta_{B'}\alpha_A}{\alpha_{A'}\beta_B}$, i.e.~the ratios in the function (\ref{CAB}).
The index (\ref{hyper}) of the free 6d hypermultiplet is taken at $p_i=x_i$.
For the hypermultiplet with $X=1$ the letter $1$ of the pole is removed.
Thus in the large $N$ limit the M2-branes whose eigenvalues differ from $e^{\frac{2\pi i}{k}A}$ and $e^{\frac{2\pi i}{k}B}$ at both poles of $S^2$ form the M2-branes on $S^1\times S^2/\mathbb{Z}_{k-1}$.
The hypermultiplets with $X=\alpha_A/\alpha_{A'}$ and $X=\beta_{B'}/\beta_B$ contain the M2-branes whose eigenvalue differs at one pole of $S^2$.
Together with the letters of the 7d vector multiplets in the ratio of the factors (\ref{Iinf_M2}) their letters are $X\frac{1-x_1x_2x_3}{(1-x_1)(1-x_2)(1-x_3)}$.
These letters do not depend on $x_4$.
For $k=2$ the function $\Xi_{\mathbb{Z}_1}$ is the grand canonical index of the M2-branes in flat space \cite{Okazaki:2026gwj} at $(x_1,x_2,x_3,x_4^2)$ and $\Lambda'=(\alpha_A/\beta_B)^2$.

The expansion (\ref{GG_Zk}) relies on the assumptions above on the poles and on the symmetry of the formula (\ref{A_Zk}).
This symmetry holds in all our evaluations.
We first test the expansion in the limit $x_1,x_2,x_3\rightarrow0$.
In this limit the grand canonical index (\ref{GC_Zk}) becomes $\PE[\Lambda\chi_{\bar{\mathbf{k}}}(\alpha)\chi_{\mathbf{k}}(\beta)+\frac{\Lambda^kx_4^k}{1-x_4^k}]$.
The indices of the M5-branes in this limit are given by the closed form (\ref{p3zero}) with $u_1$ and $u_2$ exchanged and with the flavor fugacities inverted.
Then the expansion (\ref{GG_Zk}) becomes
\begin{align}
\label{Euler_Zk}
&\PE\bigl[\Lambda\chi_{\bar{\mathbf{k}}}(\alpha)\chi_{\mathbf{k}}(\beta)+\tfrac{\Lambda^kx_4^k}{1-x_4^k}\bigr]\bigr|_{\Lambda^N}
=\sum_{A,B=1}^k\Bigl(\frac{\beta_B}{\alpha_A}\Bigr)^N\frac{1}{((\alpha_A/\beta_B)^kx_4^k;x_4^k)_{\infty}}\prod_{(A',B')\neq(A,B)}\frac{1}{1-\frac{\alpha_A\beta_{B'}}{\beta_B\alpha_{A'}}}
\nonumber\\
&+\frac{1}{(x_4^k;x_4^k)_{\infty}}\sum_{m=1}^{\infty}x_4^{mN}\,\frac{1}{k}\sum_{l=0}^{k-1}\omega^{-lN}\prod_{n=1}^{m-1}\frac{1}{1-x_4^{-kn}}\prod_{A,B=1}^k\frac{1}{1-\omega^lx_4^{-m}\beta_B/\alpha_A},
\end{align}
where $|_{\Lambda^N}$ denotes the coefficient of $\Lambda^N$.
This is an identity for all $k$.
Indeed, the function of $\Lambda$ on the left-hand side has the simple poles above.
The right-hand side is the sum of the contributions of these poles to the coefficient of $\Lambda^N$.
For $k=1$ this is Euler's identity, as in \cite{Okazaki:2026gwj}.

We also test the expansion (\ref{GG_Zk}) at nonzero $x_1$, $x_2$ and $x_3$ (Appendix \ref{app_tests_GG}).
We compute the left-hand side from the formula (\ref{ADHM_Zk}).
On the right-hand side we compute the limits $\mathcal{C}_{AB}$ from the function (\ref{CAB}) and the indices of the M5-branes from the formula (\ref{A_Zk}).
The two sides agree through the orders $x_3^3$, $x_3^2$ and $x_3$ for $k=2$, $3$ and $4$, respectively, at the orders in $x_1$, $x_2$ and $x_4$ of Table \ref{tab_tests_GG}.
In these tests the terms of up to seven M5-branes contribute.
Without the 7d vector multiplets in the factor (\ref{Iinf_M2}) the two sides differ already at the order $x_3$ for $k=N=2$.
Hence the tests also confirm this contribution.

\acknowledgments
The author would like to thank Kimyeong Lee for useful discussions.
The work of T.O. was supported by the Startup Funding no.\ 4007012317 of Southeast University.

\appendix
\section{\texorpdfstring{Instanton partition functions of the 5d $USp$ and $SO$ gauge theories}{Instanton partition functions of the 5d USp and SO gauge theories}}
\label{app_USp}
We give the instanton partition functions of the 5d $USp(2m)$ gauge theory for the formulas (\ref{HN_M9}) and (\ref{B_M9}) and of the quiver gauge theories for the formulas (\ref{B_M9Z2}) and (\ref{B_M9Z2N}).
For the 5d $USp(2m)$ gauge theory with an antisymmetric hypermultiplet and eight fundamental flavors the quantum mechanics of the D0-branes and its integrands are known \cite{Kim:2012gu,Hwang:2014uwa}.
The contribution of the D0-branes which are not bound to the D4-branes is also known for $m=1$ \cite{Hwang:2014uwa} and was used for $m=2$ in \cite{Gadde:2015tra}.
We review these results in our conventions and check this contribution for $m=1,2,3$ (Appendix \ref{app_USp_check}).
For the 5d quiver gauge theories we propose the $\mathbb{Z}_2$ and $\mathbb{Z}_k$ projections of this quantum mechanics (Appendices \ref{app_USp_Z2} and \ref{app_USp_Z2N}).
We also propose prescriptions for the terms with two instantons of a gauge group and for the instantons of several gauge groups.
We then give the quantum mechanics for the quivers with $SO$, $USp$ and unitary gauge groups of the formulas (\ref{B_M9G}) and (\ref{B_refl}) (Appendix \ref{app_refl}).
Finally we give the $\mathbb{Z}_k$ projection for the formula (\ref{HN_M9Zk}) (Appendix \ref{app_USp_Zk}).

\subsection{\texorpdfstring{$USp(2m)$ gauge theory}{USp(2m) gauge theory}}
\label{app_USp_m}
We denote by $Z^{\mathrm{QM}}_k$ the index of the quantum mechanics of $k$ D0-branes on the D4-branes, the D8-branes and the O8-plane with the gauge group $O(k)$ \cite{Kim:2012gu,Hwang:2014uwa}.
In this subsection $k$ is the number of the D0-branes and not the order of $\mathbb{Z}_k$.
The generating function of these indices is $Z^{\mathrm{QM}}=1+\sum_{k\ge1}\fq^kZ^{\mathrm{QM}}_k$.
We denote by $Z^{\mathrm{D0}}$ the contribution of the D0-branes which are not bound to the D4-branes.
The instanton partition function in the formulas (\ref{HN_M9}) and (\ref{B_M9}) is the ratio
\begin{align}
\label{Z_Sp_QM}
Z^{USp(2m)}(\fq;y;z)&=\frac{Z^{\mathrm{QM}}(\fq;y;z)}{Z^{\mathrm{D0}}(\fq;y)}.
\end{align}
Its arguments are the instanton fugacity $\fq$, the fugacities $y=(y_1,\cdots,y_8)$ of the eight flavors and the Coulomb branch parameters $z=(z_1,\cdots,z_m)$.
It also depends on the parameters $q_1$ and $q_2$ of the $\Omega$-deformation and on the weights of the two scalar fields of the 5d antisymmetric hypermultiplet.
In this appendix we write these weights as $u_1=\kappa^{-1}$ and $u_2=\kappa q_1q_2$ and omit them from the arguments.
We also write $u=(q_1q_2)^{\frac12}=(u_1u_2)^{\frac12}$ and $v=(u_2/u_1)^{\frac12}$.
Table \ref{tab_USp_args} lists these arguments in the formulas (\ref{HN_M9}) and (\ref{B_M9}).
In all the cases the first seven flavors have the fugacities $x_l$, or $x_l^{-1}$ for the anti-instantons at the south pole of $S^4$.
The eighth flavor also carries the momentum along the circle through the Wilson line of section \ref{sec_neck_M9}.
Hence the fugacity of the eighth flavor depends on the circle of the reduction and on the pole.
For the formula (\ref{HN_M9}) the weight $u_1=p_1p_2/u_2$ of this appendix is $p_3^{-1}$ times the fugacity $u_1$ of the index (\ref{DEF_M9}).
For the formulas (\ref{B_M9}), (\ref{B_M9Z2}) and (\ref{B_M9Z2N}) the weights $u_1$ and $u_2$ are those of the definition (\ref{DEF_M9}).
\begin{table}[htbp]
\centering
\renewcommand{\arraystretch}{1.3}
\small
\begin{tabular}{l|c|c|c|c|c|c}
 & $\fq$ & $q_1$ & $q_2$ & $(u_1,u_2)$ & $y$ & $z$ \\ \hline
(\ref{HN_M9}) & $p_3^{\frac12}$ & $p_1$ & $p_2$ & $\bigl(\frac{p_1p_2}{u_2},u_2\bigr)$ & $y^{\mathrm{H}}=(x_1,\cdots,x_7,x_8p_3)$ & $w$ in (\ref{w_M9}) \\
(\ref{B_M9}), north pole & $p_2^{\frac12}$ & $p_1$ & $p_2p_3$ & $(u_1,u_2)$ & $y^{\mathrm{N}}=(x_1,\cdots,x_7,x_8p_2^{-1})$ & holonomies \\
(\ref{B_M9}), south pole & $p_3^{\frac12}$ & $p_1$ & $p_2p_3$ & $(u_1,u_2)$ & $y^{\mathrm{S}}=(x_1^{-1},\cdots,x_7^{-1},x_8^{-1}p_3^{-1})$ & holonomies
\end{tabular}
\caption{The arguments of the instanton partition function (\ref{Z_Sp_QM}) in the formulas (\ref{HN_M9}) and (\ref{B_M9}), where $(u_1,u_2)$ are the weights of the scalar fields of the 5d antisymmetric hypermultiplet and the holonomies $z_i$ lie on the unit circle.}
\label{tab_USp_args}
\end{table}

\subsubsection{Decoupled D0-branes}
\label{app_USp_D0}
The D0-branes which are not bound to the D4-branes decouple from the 5d gauge theory.
Their contribution is
\begin{align}
\label{Z_D0}
Z^{\mathrm{D0}}(\fq;y)&=\PE\Biggl[-\frac{\overbrace{u^2(\fq\chi_{\mathbf{128}}+\fq^2\chi_{\mathbf{120}})}^{\text{10d vector multiplet of $E_8$}}+\overbrace{\tfrac12\fq^2(1+u^2)(q_1+q_2+u_1+u_2)}^{\text{continuum}}}{(1-\fq^2)(1-q_1)(1-q_2)(1-u_1)(1-u_2)}\Biggr],
\end{align}
where $\chi_{\mathbf{128}}$ and $\chi_{\mathbf{120}}$ are the characters of $\mathfrak{so}(16)$ with the fugacities $y$.
The factors of the denominator other than $1-\fq^2$ come from the positions of these D0-branes in the eight spatial directions of the O8-plane.
The rotations act on these directions with the weights $q_1$, $q_2$, $u_1$ and $u_2$.
The first term comes from the 10d vector multiplet of $E_8$ on the M9-brane \cite{Hwang:2014uwa}.
Its Kaluza-Klein modes with positive instanton numbers are the D0-branes bound to the O8-plane and the D8-branes.
The parts $\mathbf{128}$ and $\mathbf{120}$ of this multiplet under $SO(16)\subset E_8$ carry the odd and even instanton numbers.
The second term is the continuum of the states of the D0-branes which move away from the O8-plane and the D8-branes along the transverse half-line \cite{Hwang:2014uwa}.
For eight flavors the charges of the D8-branes and the O8-plane cancel.
Hence the D0-branes are not confined to them.
The states of the continuum carry only the momentum $P_{\mathrm{KK}}$ of section \ref{sec_neck_M9} along the circle.
Hence their instanton numbers $2P_{\mathrm{KK}}$ are even.
The coefficient $\frac12$ is fixed in \cite{Hwang:2014uwa} by requiring that no poles of the states in the bulk remain in the instanton partition function.
The factor (\ref{Z_D0}) is given in \cite{Hwang:2014uwa} for $m=1$ and is used in \cite{Gadde:2015tra} for $m=2$.
Since these D0-branes are away from the D4-branes, we use it for all $m$ and check it at large holonomies in Appendix \ref{app_USp_check}.

\subsubsection{Index of the quantum mechanics}
\label{app_USp_QM}
The index $Z^{\mathrm{QM}}_k$ is given by the integrals over the holonomies $\phi_I$ of the two components $O(k)_\pm$ of $O(k)$ \cite{Hwang:2014uwa}.
In our conventions this index is
\begin{align}
\label{Z_QMk}
Z^{\mathrm{QM}}_k&=\frac12\bigl(Z_++Z_-\bigr),
\\
\label{Z_pm}
Z_\pm&=\frac{(-1)^{N_0}}{|W|}\sum_{\phi_*}\mathop{\mathrm{JK\text{-}Res}}_{\phi=\phi_*}\bigl(\eta\bigr)\,Z_{O(k)_\pm}(\phi)\,d\phi_1\wedge\cdots\wedge d\phi_r,
\end{align}
where $r$ is the number of the holonomies $\phi_I$ of each component.
We give below the integrand $Z_{O(k)_\pm}(\phi)$, the sign $(-1)^{N_0}$, the order $|W|$ of the Weyl group and the vector $\eta$ of the Jeffrey-Kirwan residues \cite{MR1318878,Benini:2013nda,Benini:2013xpa,Hori:2014tda}.
The sum $\frac12(Z_++Z_-)$ is the prescription of \cite{Kim:2012gu,Bergman:2013ala,Hwang:2014uwa} for the vanishing $\theta$ angle.
For eight flavors this prescription amounts to the choice of the chirality of $\mathbf{128}$ in the decomposition (\ref{E8_SO16}).
We write the fugacities as $q_a=e^{\epsilon_a}$, $u_a=e^{\mu_a}$, $z_i=e^{a_i}$ and $y_l=e^{m_l}$ with $\mu_1+\mu_2=\epsilon_1+\epsilon_2$.
We use $\mathrm{sh}(x)=2\sinh\frac x2$, which is $\mathrm{sh}(e^x)$ in the notation of the partition function (\ref{Nek_D}).
The two components $O(k)_\pm$ of $O(k)$ have the holonomies with the following weights $f$ of the fundamental representation \cite{Hwang:2014uwa}.
\begin{itemize}
\item For $O(2n+1)_+$ they are $\pm\phi_I$ with $I\le n$ and $0$.
\item For $O(2n+1)_-$ they are $\pm\phi_I$ with $I\le n$ and $i\pi$.
\item For $O(2n)_+$ they are $\pm\phi_I$ with $I\le n$.
\item For $O(2n)_-$ they are $\pm\phi_I$ with $I\le n-1$, $0$ and $i\pi$.
\end{itemize}
The weights $\alpha$ of the antisymmetric representation and $\varrho$ of the symmetric representation are the sums of two of them.
The integrand is
\begin{align}
\label{Z_Ok}
Z_{O(k)_\pm}(\phi)&=\underbrace{\frac{\prod_\alpha'\mathrm{sh}(\alpha)\prod_\alpha\mathrm{sh}(\alpha+\epsilon_1+\epsilon_2)\,\mathrm{sh}(\alpha+\mu_2-\epsilon_1)\,\mathrm{sh}(\alpha+\mu_2-\epsilon_2)}{\prod_\varrho\mathrm{sh}(\varrho+\epsilon_1)\,\mathrm{sh}(\varrho+\epsilon_2)\,\mathrm{sh}(\varrho-\mu_1)\,\mathrm{sh}(\varrho-\mu_2)}}_{\text{D0-D0 strings}}
\nonumber\\
&\quad\times\prod_f\Biggl[\underbrace{\prod_{l=1}^8\mathrm{sh}(f+m_l)}_{\text{D0-D8 strings}}\underbrace{\prod_{i=1}^m\prod_{s=\pm1}\frac{\mathrm{sh}\bigl(f+sa_i+\frac{\mu_2-\mu_1}{2}\bigr)}{\mathrm{sh}\bigl(f+sa_i+\frac{\epsilon_1+\epsilon_2}{2}\bigr)}}_{\text{D0-D4 strings}}\Biggr],
\end{align}
where the primed product omits the weights $\phi_I-\phi_I=0$.
The factors of this integrand are the contributions of the 1d multiplets of the quantum mechanics.
These 1d multiplets are the reductions of those of the 2d $\mathcal{N}=(0,4)$ gauge theories \cite{Hwang:2014uwa}.
In the D0-D0 strings the factors $\mathrm{sh}(\alpha)$ and $\mathrm{sh}(\alpha+\epsilon_1+\epsilon_2)$ are those of the 1d vector multiplet.
The factors $\mathrm{sh}(\alpha+\mu_2-\epsilon_a)$ are those of Fermi multiplets in the antisymmetric representation.
The factors $\mathrm{sh}(\varrho+\epsilon_a)$ are those of the 1d hypermultiplets which describe the positions of the D0-branes in the spatial directions $\mathbb{R}^4$ of the D4-branes.
The factors $\mathrm{sh}(\varrho-\mu_a)$ are those of the twisted hypermultiplets.
They describe the positions of the D0-branes in the directions $\mathbb{C}^2$ of the O8-plane transverse to the D4-branes \cite{Hwang:2014uwa}.
The D0-D8 strings give the D0-D8 Fermi multiplets.
The numerator and the denominator of the D0-D4 strings are those of the D0-D4 Fermi multiplets and the D0-D4 hypermultiplets.
In the expression (\ref{Z_pm}) the sum is over the poles $\phi_*$ of the integrand (\ref{Z_Ok}).
At these poles we take the Jeffrey-Kirwan residues with the vector $\eta=1$ for $r=1$, $\eta=(1,0.37)$ for $r=2$, $\eta=(1,0.37,0.11)$ for $r=3$ and $\eta=(1,0.37,0.11,0.053)$ for $r=4$.
From $r=4$ some of the poles are degenerate, and we define their contributions in Appendix \ref{app_USp_deg}.
For $r=0$ the sum of the residues is replaced by the value of the integrand (\ref{Z_Ok}).
Here $N_0$ is the number of the weights $\varrho$ which are $0$ modulo $2\pi i$, i.e.~of the zero weights of the twisted hypermultiplet.
The order $|W|$ is $2^nn!$ for $O(2n+1)_\pm$, $2^{n-1}n!$ for $O(2n)_+$ and $2^n(n-1)!$ for $O(2n)_-$.
These conventions differ from those of \cite{Hwang:2014uwa} by factors which compensate each other.
The primed product keeps the weight $i\pi$ of $O(2n)_-$.
This weight contributes the factor $\mathrm{sh}(i\pi)=2i$.
Accordingly $|W|$ for $O(2n)_-$ is twice that of \cite{Hwang:2014uwa}.
The sign $(-1)^{N_0}$ accounts for the orientation of the factors of the zero weights of the twisted hypermultiplet relative to \cite{Hwang:2014uwa}.

The gauge group $O(k)$ has no Fayet-Iliopoulos parameter which could select the vector $\eta$.
The integrand (\ref{Z_Ok}) is invariant under $\phi_I\rightarrow-\phi_I$ for each $I$ and under the permutations of $\phi_I$.
For $r\le2$ these transformations relate all the choices of $\eta$.
Hence the sum of the residues does not depend on $\eta$.
For $r=3$ these transformations do not relate the vectors $\eta$ whose largest $|\eta_I|$ is larger than the sum of the other two to those for which it is smaller.
In all our evaluations these two choices give the same result.
The same holds for the vectors $\eta$ which we have compared for $r=4$.
For eight flavors the integrand does not vanish at large $\phi_I$.
For $k=2$ it tends to the same constant for $\phi_1\rightarrow\pm\infty$, i.e.~to the first line of the expression (\ref{I_O2}) below.
Hence the residues at the two ends cancel \cite{Hwang:2014uwa}.
The index $Z^{\mathrm{QM}}_2$ contains the term $-\frac12I_+(0)$.
This term gives the half-integral coefficients of this index.
In the ratio (\ref{Z_Sp_QM}) these coefficients cancel those of the continuum in the factor (\ref{Z_D0}).

\subsubsection{Degenerate poles}
\label{app_USp_deg}
For $k\ge8$ the integrand (\ref{Z_Ok}) has poles at which the Jeffrey-Kirwan residue is not defined.
There the charges of the vanishing factors of the denominator do not lie in a half-space.
We define the contributions of these poles by the quantum mechanics of the fields which are massless there.

We write $\epsilon_3=-\mu_1$ and $\epsilon_4=-\mu_2$.
Then we have $\sum_{a=1}^4\epsilon_a=0$, and the denominator of the D0-D0 strings is $\prod_{\varrho}\prod_{a=1}^4\mathrm{sh}(\varrho+\epsilon_a)$.
For $O(8)_+$ we label the four holonomies by $\phi_0,\cdots,\phi_3$.
One of the degenerate poles is
\begin{align}
\label{deg_pole}
\phi_0&=\frac{\epsilon_1+\epsilon_2+\epsilon_3}{2},\qquad\phi_a=\phi_0-\epsilon_a,\qquad a=1,2,3.
\end{align}
The others follow from it by the permutations of $\epsilon_1,\cdots,\epsilon_4$, by the shift of all $\phi_I$ by $i\pi$ and by the Weyl group.
At the pole (\ref{deg_pole}) seven factors of the denominator vanish.
They belong to the components $X_a$ and $Y_a$ with $a=1,2,3$ and $Z$ of the 1d chiral fields.
Their weights $\varrho$ are $\phi_a-\phi_0$ for $X_a$, $-\phi_b-\phi_c$ for $Y_a$ and $2\phi_0$ for $Z$, where $(a,b,c)$ is a cyclic permutation of $(1,2,3)$.
The weights of $X_a$, $X_b$, $Y_c$ and $Z$ add up to zero.
Hence the charges of these fields do not lie in a half-space.
Three factors of the numerator also vanish.
They are the factors $\mathrm{sh}(\alpha-\epsilon_4-\epsilon_a)$ with the weights $\alpha=-\phi_0-\phi_a$.
For $a=1,2$ they belong to the Fermi multiplets in the antisymmetric representation.
For $a=3$ the factor is $\mathrm{sh}(\alpha+\epsilon_1+\epsilon_2)$ of the 1d vector multiplet, which contains a Fermi multiplet of two supercharges.
The potentials of these Fermi multiplets are the commutators of the 1d chiral fields.
For the massless fields these potentials are
\begin{align}
\label{deg_EJ}
E_a&=X_bY_c-X_cY_b,\qquad J_a=ZX_a
\end{align}
with $\sum_{a=1}^3E_aJ_a=0$.

The contribution of the pole is the index of this quantum mechanics with the gauge group $U(1)^4$ and with $\eta$ as the Fayet-Iliopoulos parameter.
It is the sum over the solutions of $E_a=J_a=0$ modulo the gauge transformations which exist for this parameter.
There are two solutions.
\begin{itemize}
\item For $\eta$ in the cone generated by the weights of $X_a$ and $Y_a$ there is the solution with $Z=0$ and $X_a=Y_a\neq0$.
Its unbroken gauge group is $\mathbb{Z}_2$.
\item For $\eta$ in the cone generated by the weights of $Y_a$ and $Z$ there is the solution with $X_a=0$, $Y_a\neq0$ and $Z\neq0$.
Its unbroken gauge group is $\mathbb{Z}_2\times\mathbb{Z}_2$.
\end{itemize}
At both solutions all the fluctuations are massive.
An odd number of the masses comes from the potentials $J_a$.
Hence the two solutions contribute $-\frac12$ and $-\frac14$, i.e.~$-1$ divided by the order of the unbroken gauge group.
These numbers replace the residue and are multiplied by the product of the other factors of the integrand (\ref{Z_Ok}) at the pole.
We treat the same poles for $O(9)_{\pm}$ in the same way.

\subsubsection{Terms of one and two instantons}
\label{app_USp_12}
We use the expression (\ref{Z_QMk}) for $k\le9$ in the formula (\ref{HN_M9}) and for $k\le2$ in the series of the formula (\ref{B_M9}).
For $3\le k\le6$ we use it in the formula (\ref{B_M9}) only for the lowest degrees of the terms (Appendix \ref{app_tests_M5_M9}).
For $k=1,2$ it gives the following.

For one instanton the gauge group is $O(1)$.
Its two components have no holonomies, i.e.~$r=0$.
The weights of $O(1)_+$ and $O(1)_-$ are $f=0$ and $f=i\pi$, respectively.
Hence $Z^{\mathrm{QM}}_1$ is $-\frac12$ times the sum of the values of the integrand (\ref{Z_Ok}) at these weights.
Together with the term of $Z^{\mathrm{D0}}$ at the order $\fq$ it gives the coefficient of $\fq$ in $Z^{USp(2m)}(\fq;y;z)$,
\begin{align}
\label{Z_Sp_1}
Z^{USp(2m)}_1(y;z)&=\frac{u^2}{2(1-q_1)(1-q_2)}\sum_{\sigma=\pm1}\underbrace{\prod_{l=1}^8\bigl(y_l^{\frac12}-\sigma y_l^{-\frac12}\bigr)}_{\text{D0-D8 strings}}
\nonumber\\
&\quad\times\underbrace{\frac{1}{(1-u_1)(1-u_2)}\Biggl[1-\prod_{i=1}^m\Bigl(1-\frac{(1-u_1)(1-u_2)}{(1-\sigma uz_i)(1-\sigma uz_i^{-1})}\Bigr)\Biggr]}_{\text{D0-D4 strings}},
\end{align}
where $\sigma$ is the holonomy of $O(1)$.
The term of $Z^{\mathrm{D0}}$ at the order $\fq$ removes the part of $Z^{\mathrm{QM}}_1$ which does not depend on the holonomies $z_i$.
Hence $Z^{USp(2m)}_1$ vanishes at large holonomies.
At the leading order in $u$ the sum over $\sigma$ keeps the weights of $\mathbf{128}$.
At the north pole of the formula (\ref{B_M9}) these weights are $\fq\prod_l(y^{\mathrm{N}}_l)^{\pm\frac12}=x_8^{\frac12}\prod_{l\le7}x_l^{\pm\frac12}$ and $p_2x_8^{-\frac12}\prod_{l\le7}x_l^{\pm\frac12}$.

For two instantons the gauge group is $O(2)$.
The component $O(2)_+$ of the identity has one holonomy $\phi_1$.
With $\Phi=e^{\phi_1}$ its integrand (\ref{Z_Ok}) is
\begin{align}
\label{I_O2}
I_+(\Phi)&=-\frac{(1-u^2)(u_1+u_2-q_1-q_2)}{(1-q_1)(1-q_2)(1-u_1)(1-u_2)}
\nonumber\\
&\quad\times\frac{u^4\prod_{l=1}^8\bigl(y_l+y_l^{-1}-\Phi-\Phi^{-1}\bigr)}{\prod_{a=1}^2\prod_{s=\pm1}\bigl(1-q_a\Phi^{2s}\bigr)\bigl(1-u_a\Phi^{2s}\bigr)}\prod_{i=1}^m\frac{u^2}{v^2}\prod_{s,s'=\pm1}\frac{1-v\Phi^sz_i^{s'}}{1-u\Phi^sz_i^{s'}}.
\end{align}
Since $N_0=1$ and $|W|=1$, the contribution $Z_+$ is minus the sum of the Jeffrey-Kirwan residues of $I_+(\Phi)/\Phi$ in $\Phi$.
These residues are taken at the poles $\Phi=u^{-1}z_i^{\mp1}$ of the D0-D4 hypermultiplets, $\Phi^2=q_a^{-1}$ of the 1d hypermultiplets for the directions $\mathbb{R}^4$ and $\Phi^2=u_a$ of the twisted hypermultiplets.
By the symmetry of $I_+(\Phi)$ under $\Phi\rightarrow\Phi^{-1}$ this gives $Z_+$ as the sum of the residues at the poles $\Phi=uz_i^{\pm1}$ and $\Phi=\pm q_a^{\frac12}$ minus the sum of those at the poles $\Phi=\pm u_a^{\frac12}$.
The other component $O(2)_-$, with the holonomy $\mathrm{diag}(1,-1)$, has $r=0$, $N_0=2$ and $|W|=2$.
Its contribution is
\begin{align}
\label{Z_O2_minus}
Z_-&=\frac{u^4(1+u^2)(q_1+q_2+u_1+u_2)}{\prod_{a=1}^2(1-q_a)(1-q_a^2)(1-u_a)(1-u_a^2)}\prod_{l=1}^8\bigl(y_l-y_l^{-1}\bigr)\prod_{i=1}^m\frac{u^2}{v^2}\prod_{s=\pm1}\frac{1-v^2z_i^{2s}}{1-u^2z_i^{2s}}.
\end{align}

\subsubsection{Evaluation of the residues}
\label{app_USp_res}
For the formula (\ref{B_M9}) the holonomies $z_i$ lie on the unit circle.
In this case the contribution $Z_+$ for $k=2$ is the integral of $I_+(\Phi)/\Phi$ over the unit circle minus twice the residues at the poles $\Phi=\pm u_a^{\frac12}$ and minus the value $I_+(0)$ at $\Phi\rightarrow0$.
This value is the first line of the expression (\ref{I_O2}), since the second line tends to $1$.
The integral over the unit circle and the contribution of the other component of $O(2)$ start at the degree $14+6m$.
Hence the residues at the four poles $\Phi=\pm u_a^{\frac12}$ and the value $I_+(0)$ give the two-instanton terms through the degrees of section \ref{sec_B_M9}.

For the formula (\ref{HN_M9}) the Coulomb branch parameters (\ref{w_M9}) are not on the unit circle.
In this case we take the residues at the poles of Appendices \ref{app_USp_QM}--\ref{app_USp_12} with $z_i=w_i$.
For $k\ge4$ poles of the integrand (\ref{Z_Ok}) collide at these parameters.
We separate them by adding random multiples of a formal parameter to the constants in the factors of the denominator.
We then take the limit in which this parameter vanishes.
In all our evaluations the result depends neither on the random numbers nor on the choice of $\eta$.

\subsubsection{\texorpdfstring{Tests of the factor $Z^{\mathrm{D0}}$}{Tests of the factor ZD0}}
\label{app_USp_check}
We have checked the factor (\ref{Z_D0}) as follows.
We evaluate the index $Z^{\mathrm{QM}}$ numerically for $m=1,2,3$ by the residues of Appendix \ref{app_USp_res}.
At large holonomies $z_i$ and large ratios $z_i/z_j$ this index tends to
\begin{align}
Z^{\mathrm{D0}}\,\PE\Bigl[m\,\frac{u_1+u_2-q_1-q_2}{(1-q_1)(1-q_2)}\,\frac{\fq^2}{1-\fq^2}\Bigr]
\nonumber
\end{align}
through the order $\fq^6$.
For $m=1$ this agrees with \cite{Hwang:2014uwa}.
Without the 5d antisymmetric hypermultiplet the sum of the residues for eight flavors grows with the holonomy.
Hence this hypermultiplet is necessary already for $m=1$.
For $3\le k\le9$ and $m=0$, where no D4-branes are present, $Z^{\mathrm{QM}}_k$ agrees with the terms of $Z^{\mathrm{D0}}$ at random values of $q_a$, $u_a$ and $y_l$.
For $k=8,9$ this agreement requires the contributions of the degenerate poles.

\subsection{\texorpdfstring{$\mathbb{Z}_2$ projection}{Z2 projection}}
\label{app_USp_Z2}
For the formula (\ref{B_M9Z2}) we propose the $\mathbb{Z}_2$ projection of the quantum mechanics of Appendix \ref{app_USp_m}.
The instanton partition function is
\begin{align}
\label{Z_USpUSp}
Z^{USp\times USp}(\fq_a,\fq_b;y;z)&=\frac{Z^{\mathrm{QM}}_{\mathbb{Z}_2}(\fq_a,\fq_b;y;z)}{Z^{\mathrm{D0}}_{\mathbb{Z}_2}(\fq_a,\fq_b;y)},
\end{align}
where $Z^{\mathrm{QM}}_{\mathbb{Z}_2}=\sum_{k_a,k_b\ge0}\fq_a^{k_a}\fq_b^{k_b}Z^{\mathrm{QM}}_{(k_a,k_b)}$ is the index of the $\mathbb{Z}_2$ projection of the quantum mechanics.
The gauge group of the quantum mechanics is $O(k_a)\times O(k_b)$ for $k_a$ and $k_b$ fractional D0-branes of the two types.
The projection keeps the strings between the D0-branes, the D4-branes and the D8-branes of the same type.
For the fields which come from the 5d antisymmetric hypermultiplet it keeps the strings between the two types.
The term of one instanton of $USp(2m_a)$ is
\begin{align}
\label{Z_10}
Z^{\mathrm{QM}}_{(1,0)}&=\frac{u}{2(1-q_1)(1-q_2)}\sum_{\sigma=\pm1}\underbrace{\prod_{l=n+1}^8\bigl(y_l^{\frac12}-\sigma y_l^{-\frac12}\bigr)}_{\text{D0-D8 strings}}\;\underbrace{\prod_{i=1}^{m_a}\frac{u}{\prod_{s=\pm1}\bigl(1-\sigma u(z^{(a)}_i)^s\bigr)}}_{\text{D0-D4 strings}}
\nonumber\\
&\quad\times\underbrace{\prod_{j=1}^{m_b}\frac1v\prod_{s=\pm1}\bigl(1-\sigma v(z^{(b)}_j)^s\bigr)}_{\text{5d bifundamental hypermultiplet}}
\end{align}
with $v=(u_2/u_1)^{\frac12}$.
The term $Z^{\mathrm{QM}}_{(0,1)}$ is the same expression with the two gauge groups exchanged and with the flavors $l=1,\cdots,n$.
Since $u$ has the degree $3$ and $v$ has the degree $0$, the terms $Z^{\mathrm{QM}}_{(1,0)}$ and $Z^{\mathrm{QM}}_{(0,1)}$ start at the degrees $3(1+m_a)$ and $3(1+m_b)$.
The 5d bifundamental hypermultiplet enters the instantons of each gauge group as flavors with the fugacities $vz^{\pm1}$ for the holonomies $z$ of the other gauge group, since $\frac1v\prod_{s}(1-\sigma vz^s)=\prod_{s}\bigl((vz^s)^{\frac12}-\sigma(vz^s)^{-\frac12}\bigr)$.
For one instanton of each gauge group the term is
\begin{align}
\label{Z_11}
Z^{\mathrm{QM}}_{(1,1)}&=\frac{u^2}{4(1-q_1)^2(1-q_2)^2}\sum_{\sigma_a,\sigma_b=\pm1}\frac{q_1+q_2-\sigma_a\sigma_b(u_1+u_2)}{(1-\sigma_a\sigma_bu_1)(1-\sigma_a\sigma_bu_2)}\prod_{l=n+1}^8\bigl(y_l^{\frac12}-\sigma_ay_l^{-\frac12}\bigr)
\nonumber\\
&\quad\times\prod_{l=1}^n\bigl(y_l^{\frac12}-\sigma_by_l^{-\frac12}\bigr)\prod_{i=1}^{m_a}\frac uv\prod_{s=\pm1}\frac{1-\sigma_bv(z^{(a)}_i)^s}{1-\sigma_au(z^{(a)}_i)^s}\;\prod_{j=1}^{m_b}\frac uv\prod_{s=\pm1}\frac{1-\sigma_av(z^{(b)}_j)^s}{1-\sigma_bu(z^{(b)}_j)^s}.
\end{align}
This term starts at the degree $8+3(m_a+m_b)$ and does not enter the evaluations of section \ref{sec_B_M9Z2}.
The factor
\begin{align}
\label{Z_D0_Z2}
Z^{\mathrm{D0}}_{\mathbb{Z}_2}(\fq_a,\fq_b;y)&=\PE\Biggl[-\frac{u^2\fq_a\fq_b}{(1-q_1)(1-q_2)}\,\frac{\overbrace{(1+u_1u_2)\chi^{+}(y)}^{\rho_{\infty}=1}+\overbrace{(u_1+u_2)\chi^{-}(y)}^{\rho_{\infty}=-1}}{(1-u_1^2)(1-u_2^2)}+\cdots\Biggr]
\end{align}
is the $\mathbb{Z}_2$ projection of the term of the order $\fq$ of the 10d vector multiplet of $E_8$ in the function (\ref{Z_D0}).
The dots are the terms with the other powers of $\fq_a$ and $\fq_b$.
In this projection $\frac{1}{(1-u_1)(1-u_2)}$ is replaced by the generating functions of the even and odd functions on $\mathbb{C}^2$.
Here $\chi^{+}(y)$ is the sum of the weights $\prod_ly_l^{\pm\frac12}$ of $\mathbf{128}$ with $\rho_{\infty}=1$, i.e.~those whose number of the minus signs among $y_1,\cdots,y_n$ is $\frac n2$ modulo $2$.
The function $\chi^{-}(y)$ is the sum of the other weights of $\mathbf{128}$.
The term of the order $\fq_a\fq_b$ of $Z^{\mathrm{D0}}_{\mathbb{Z}_2}$ is the limit of the connected part $Z^{\mathrm{QM}}_{(1,1)}-Z^{\mathrm{QM}}_{(1,0)}Z^{\mathrm{QM}}_{(0,1)}$ at large holonomies, as for the function (\ref{Z_D0}).
In this limit the products over $i$ and $j$ in the term (\ref{Z_11}) tend to $(\sigma_a\sigma_b)^{m_a+m_b}$.
We write $\prod_{l=n+1}^8(y_l^{\frac12}-\sigma y_l^{-\frac12})=S_a-\sigma C_a$ and $\prod_{l=1}^n(y_l^{\frac12}-\sigma y_l^{-\frac12})=S_b-\sigma C_b$.
Here $S_a,S_b$ and $C_a,C_b$ are the sums of the weights $\prod_ly_l^{\pm\frac12}$ with even and odd numbers of the minus signs, respectively.
We denote by $f_+=\frac{1+u_1u_2}{(1-u_1^2)(1-u_2^2)}$ and $f_-=\frac{u_1+u_2}{(1-u_1^2)(1-u_2^2)}$ the even and odd generating functions in the function (\ref{Z_D0_Z2}).
For $\sigma=\sigma_a\sigma_b$ the first fraction in the sum (\ref{Z_11}) is $1-\frac{(1-q_1)(1-q_2)}{(1-\sigma u_1)(1-\sigma u_2)}$.
Then the sum over $\sigma_a$ and $\sigma_b$ gives
$-\frac{u^2}{(1-q_1)(1-q_2)}\bigl(S_aS_bf_++C_aC_bf_-\bigr)+\frac{u^2S_aS_b}{(1-q_1)^2(1-q_2)^2}$ for even $m_a+m_b$ and the same with $S_aS_b$ and $C_aC_b$ exchanged for odd $m_a+m_b$.
The last term is the product of the limits of $Z^{\mathrm{QM}}_{(1,0)}$ and $Z^{\mathrm{QM}}_{(0,1)}$.
These limits do not vanish in general.
This term cancels in the connected part.
By the relation (\ref{rank_M9Z2}) the sum $m_a+m_b$ is odd exactly for $n=2,6$.
For these $n$ we have $\chi^{+}(y)=C_aC_b$.
Hence the limit is the factor (\ref{Z_D0_Z2}) for all $n$.
The terms of $Z^{\mathrm{D0}}_{\mathbb{Z}_2}$ of the higher orders and those with $\fq_a^2$ or $\fq_b^2$ do not enter the evaluations of section \ref{sec_B_M9Z2}.

The $\mathbb{Z}_2$ projection of the integrand (\ref{Z_Ok}) gives these terms for all $k_a$ and $k_b$.
For $O(k_a)\times O(k_b)$ the 1d multiplets of the quantum mechanics are the following.
\begin{itemize}
\item The vector multiplets, the hypermultiplets for the directions $\mathbb{R}^4$ and the D0-D4 hypermultiplets are those of each gauge group with the weights of its own antisymmetric, symmetric and fundamental representations and its own D4-branes.
\item The Fermi multiplets of the D0-D0 strings and the twisted hypermultiplets have the weights $f_a+f_b$ of the bifundamental representation.
\item The D0-D4 Fermi multiplets of each gauge group are those with the D4-branes of the other.
\item The D0-D8 Fermi multiplets of each gauge group are those of its own flavors.
\end{itemize}
With the sign $(-1)^{N_0}$ for the zero weights of the twisted hypermultiplet and $\frac12$ for each factor $O(k)$ this reproduces these two terms and the term (\ref{Z_11}).
For an empty gauge group, e.g.~$m_b=0$, the integrand of $O(2)_+$ for $k_b=2$ tends to the constant $-\frac{1-u^2}{(1-q_1)(1-q_2)}$ at large $\Phi$.
We take $Z_+$ to be the sum of the Jeffrey-Kirwan residues plus $\frac{1+u^2}{(1-q_1)(1-q_2)}$.
The additional term is the contribution of a real root of the 7d gauge group to $1/Z^{\mathrm{D0}}$ in the factor (\ref{ZD0_refl_7d}), which is fixed by the large $m$ limit.
With this term $Z^{\mathrm{QM}}_{(0,2)}$ is the coefficient of $\fq_b^2$ in $\PE\bigl[\fq_bZ^{\mathrm{QM}}_{(0,1)}\bigr]$.
This prescription gives the contribution $\frac{q_1q_2\fq_b^2}{(1-q_1)(1-q_2)}$ to $Z^{\mathrm{QM}}_{\mathbb{Z}_2}$.
Here $\fq_b^2$ is the weight $\alpha^2$ or $\alpha^{-2}$ of a root of $SU(2)_{\alpha}$ at the two poles of $S^4$.
For $(k_a,k_b)=(1,2)$ the residues and minus the limit of the integrand give $\frac12Z^{\mathrm{QM}}_{(1,0)}$ each at the leading degree.
Hence with this prescription the terms of $k_b\le2$ fractional instantons of the empty gauge group at one pole are those of the free gas $\PE\bigl[\fq_bZ^{\mathrm{QM}}_{(0,1)}\bigr]$.
Moreover $Z^{\mathrm{QM}}_{(1,2)}=Z^{\mathrm{QM}}_{(1,0)}$ at the leading degree.
The fractional instantons of an empty gauge group have no D0-D4 hypermultiplets and start at the degree $3$.
Hence all their numbers enter the terms below the degree $12$ in section \ref{sec_B_M9Z2}.
For $(n,m)=(2,1)$ and $(0,2)$ with $m_b=0$ we take the terms of any number of them at one pole to be those of the free gas.
We take the term of one fractional instanton of $USp(2m_a)$ with two of the empty gauge group to be $\fq_a\fq_b^2Z^{\mathrm{QM}}_{(1,0)}$ at the leading degree.

For $m_a,m_b\ge1$ the integrand of each $O(2)_+$ tends to the same constant $-\frac{1-u^2}{(1-q_1)(1-q_2)}$ by the relation (\ref{rank_M9Z2}).
The residues alone give the terms $Z^{\mathrm{QM}}_{(2,0)}$ and $Z^{\mathrm{QM}}_{(0,2)}$ with the constant $-\frac{1+u^2}{2(1-q_1)(1-q_2)}$.
This constant depends neither on the holonomies nor on the flavors.
We remove it by adding $\frac{1+u^2}{(1-q_1)(1-q_2)}$ to $Z_+$ for each gauge group $O(2)$ as above.
In the formula (\ref{B_M9G}) this contribution of a real root is a part of $Z^{\mathrm{D0}}$ and is not added to $Z_+$.
With these additional constants the terms with $(k_a,k_b)=(2,0)$ and $(0,2)$ at the north pole of $S^4$ start at the degrees $8$ and $6$ in all our evaluations.
The integral of the leading coefficient of the term $(0,2)$ over the holonomies is $e_3(\mathbf{p})\alpha^2$, in agreement with the letters $e_3(\mathbf{p})\chi_{\mathbf{3}}(\alpha)$ of section \ref{sec_B_M9Z2}.

\subsection{\texorpdfstring{$\mathbb{Z}_k$ projection for even $k$}{Zk projection for even k}}
\label{app_USp_Z2N}
For the formula (\ref{B_M9Z2N}) we use the $\mathbb{Z}_k$ projection of the quantum mechanics in the same way.
The term of one instanton of the gauge group $j$ is
\begin{align}
\label{Z_Z2N_1}
Z_{(j)}&=\frac{u^2}{2(1-q_1)(1-q_2)}\sum_{\sigma=\pm1}\frac{F_j(\sigma)}{\mu_j\mu_{j+1}}\prod_{s=\pm1}\frac{\bigl(1-\sigma\mu_jz_{j-1}^s\bigr)\bigl(1-\sigma\mu_{j+1}z_{j+1}^s\bigr)}{1-\sigma uz_j^s},
\end{align}
where $\mu_j=v\beta_j$ are the masses (\ref{mu_Z2N}) of the 5d bifundamental hypermultiplets.
The factors with $\mu_j$ are absent for $j=0$, and those with $\mu_{j+1}$ are absent for $j=\frac k2$.
The functions $F_j(\sigma)$ are $F_0(\sigma)=\prod_{l=5}^8(y_l^{\frac12}-\sigma y_l^{-\frac12})$, $F_{k/2}(\sigma)=\prod_{l=1}^4(y_l^{\frac12}-\sigma y_l^{-\frac12})$ and $F_j(\sigma)=1$ for $0<j<\frac k2$.
For $0<j<\frac k2$ the $\mathbb{Z}_k$ projection gives the quantum mechanics with the gauge group $U(1)$ for one instanton.
The sum of the Jeffrey-Kirwan residues of its integrand minus their limit at large holonomies $z_j$ is the term (\ref{Z_Z2N_1}) for $k=4$.
This is the term of $USp(2)$ with the vanishing $\theta$ angle.
The subtraction of the limit is the division by the contribution of the simple roots of the 7d gauge group in the factor (\ref{ZD0_refl_7d}).
For $k\ge4$ and one instanton of each of the gauge groups $i,\cdots,j$ with $i<j$ the term of $Z^{USp(2)^{\frac k2+1}}$ is
\begin{align}
\label{Z_Z2N_range}
Z_{(i,\cdots,j)}&=\frac{u^2L_iR_j}{(1-q_1)(1-q_2)}+\cdots
\end{align}
with $L_0=S_0$, $L_i=\mu_i+\mu_i^{-1}$ for $i>0$, $R_{k/2}=S_{k/2}$ and $R_j=\mu_{j+1}+\mu_{j+1}^{-1}$ for $j<\frac k2$.
Here $S_0=\frac12\sum_{\sigma}F_0(\sigma)$ and $S_{k/2}=\frac12\sum_{\sigma}F_{k/2}(\sigma)$.
The dots are the terms which contribute to the index only from the degree $12$.
For $i=0$ and $j=\frac k2$ this term comes from the division by the $\mathbb{Z}_k$ projection of the contribution of the 10d vector multiplet of $E_8$.
Hence its sign is opposite to that of the exponent of the factor (\ref{Z_D0_Z2}).
For the other ranges it follows from the quantum mechanics of Appendix \ref{app_refl} with the gauge groups $U(n)$ for the nodes $0<j<\frac k2$ after the division by the contribution of the 7d vector multiplet.
We have checked this numerically for the range $(0,1)$ with $k=4$ and for the ranges $(1,2)$ and $(0,1,2)$ with $k=6$.

\subsection{Orthosymplectic quivers}
\label{app_refl}
We give the functions $Z^{\mathrm{QM}}$ and $Z^{\mathrm{D0}}$ of the formulas (\ref{B_M9G}) and (\ref{B_refl}) for the quivers of section \ref{sec_neck_refl}.
The instanton partition functions of the gauge theories with orthogonal and symplectic gauge groups were obtained in \cite{Nekrasov:2004vw}.
The quantum mechanics of the fractional D0-branes is the orientifold projection of that of the affine quiver of $\Gamma$.
For $(\mathbb{Z}_2,\mathbb{Z}_1)$ it is the quantum mechanics of the D0-branes on the D4-branes and the O4$^-$-plane in \cite{Hwang:2016gfw}.
For $n_I$ instantons of the gauge group of the node $I$ the gauge group of the quantum mechanics is $USp(2n_I)$ for $SO(N)$, $O(n_I)$ for $USp(2N)$ and $U(n_I)$ for $U(N)$.
For $O(n_I)$ we average over its two components as in the expression (\ref{Z_QMk}).
We use the notation of the integrand (\ref{Z_Ok}) with $\epsilon_{\pm}=\frac{\epsilon_1\pm\epsilon_2}{2}$.
In this subsection we write $p_1=e^{-\epsilon_1}$ and $p_2p_3=e^{-\epsilon_2}$, so that $\epsilon_+$ is positive.
We denote by $a_i$ the weights of the fundamental representation of the gauge group of a node.
They are given by the logarithms of the holonomies of the D4-branes and are not the fugacities $a$ of $G$ below.
We denote by $f$ the weights of the fundamental representation of the gauge group of the quantum mechanics of this node.
They are given by the holonomies $\phi$ of the D0-branes.
For another node we write $a'_i$ and $f'$.
The 1d multiplets are the following.
\begin{itemize}
\item At each node there is the vector multiplet with the factors $\prod_{\alpha}'\mathrm{sh}(\alpha)\prod_{\alpha}\mathrm{sh}(\alpha+2\epsilon_+)$ of the adjoint representation.
The D0-D0 strings also give the hypermultiplets with the factors $\prod_{\varrho}\mathrm{sh}(\varrho+\epsilon_1)^{-1}\mathrm{sh}(\varrho+\epsilon_2)^{-1}$.
Here $\varrho$ runs over the weights of the antisymmetric representation of $USp(2n)$, of the symmetric representation of $O(n)$ and of the adjoint representation of $U(n)$.
The D0-D4 strings give the hypermultiplets with the factors $\prod\mathrm{sh}(\pm(f-a_i)+\epsilon_+)^{-1}$.
For $USp(2n)$ and $O(n)$ they are $\prod\mathrm{sh}(f+a_i+\epsilon_+)^{-1}$, since the weights $f$ and $a_i$ come in pairs of opposite signs.
\item Consider a 5d bifundamental hypermultiplet.
The components of its scalar fields have the weights $ue^{\pm(a_i+a'_j+\mu)}$ with the mass $\mu$.
The D0-D4 strings between its two nodes give the Fermi multiplets with the factors $\prod\mathrm{sh}(f+a'_i+\mu)\prod\mathrm{sh}(f'+a_i+\mu)$.
The D0-D0 strings between these nodes give the Fermi multiplets with the factors $\prod\mathrm{sh}(f+f'+\mu\pm\epsilon_-)$ and the twisted hypermultiplets with the factors $\prod\mathrm{sh}(f+f'+\mu\pm\epsilon_+)^{-1}$.
For a 5d half-hypermultiplet one half of these factors remains.
For the weights $f=0$ and $f=i\pi$ of $O(n)$ this half contains one of the weights $\pm a_i$ of $SO(N)$ for each $i$.
For the circular quivers of $(\widehat{D}_n,\mathbb{Z}_{2n})$ we take the same weights for the two edges of each $SO(2m)$.
The opposite choice for one $a_i$ at one edge changes the $\theta$ angle of a gauge group $USp(2m-4)$.
For the intersections with the M9-brane this choice amounts to that of the chirality of $\mathbf{128}$ in the contribution (\ref{ZD0_refl_E8}) below.
\item Consider a 5d antisymmetric hypermultiplet of $U(N)$.
The components of its scalar fields have the weights $ue^{\pm(a_i+a_j+\mu)}$.
The D0-D4 strings give the Fermi multiplets with the factors $\prod\mathrm{sh}(f+a_i+\mu)$.
The D0-D0 strings give Fermi multiplets in the antisymmetric representation of $U(n)$ and twisted hypermultiplets in the symmetric representation.
Their factors are those of the bifundamental hypermultiplet with $f+f'$ replaced by the weights of these representations.
For $(\mathbb{Z}_2,\mathbb{Z}_1)$ the 5d adjoint hypermultiplet of $SO(2m)$ gives the same factors with $USp(2n)$ in place of $U(n)$.
\item The components of the scalar fields of a flavor with the mass $m_l$ have the weights $ue^{\pm(a_i+m_l)}$.
The D0-D8 strings for this flavor give the Fermi multiplets with the factors $\prod\mathrm{sh}(f+m_l)$.
\end{itemize}
In this form the products need no further signs when the ranks of all the unitary gauge groups are even.
This is the case for the quivers of $(\mathbb{C}^2\times\mathbb{R})/\widetilde{\Gamma}$ and for the quivers with the M9-brane which we evaluate.
For a gauge group $U(N)$ with odd $N$ each instanton has the additional sign $-1$, and the $\theta$ angles of the $USp$ gauge groups depend on the holonomy $\rho_{\infty}$.
An example is the fifth line of Table \ref{tab_M9Zk} (Appendix \ref{app_USp_Zk}).
The products of the D0-D4 strings can contain half-integral powers of the holonomies of $SO(N)$.
Such terms are not invariant under the center of $Spin(N)$ and do not contribute to the integrals (\ref{B_M9G}) and (\ref{B_refl}).

The integral over the holonomies $\phi$ is the sum of the residues inside the unit circles of $e^{\phi}$ except those at $e^{\phi}=0$, divided by the order of the Weyl group.
In the twisted hypermultiplets we treat $-\epsilon_+$ as an independent positive parameter and set it to its value after the residues are taken.
We integrate over the holonomies of the unitary gauge groups first.
For example, for one instanton of $SU(N)$ with an antisymmetric hypermultiplet the poles are $\phi=a_i-\epsilon_+$ for the D0-D4 strings and $2\phi=-\mu+\epsilon_+$ for the twisted hypermultiplet.
We test this choice of the poles in two cases.
For $N=2$ the antisymmetric representation is trivial.
In this case the partition function does not depend on the mass $\mu$.
For $N=4$ the antisymmetric representation is real, and the antisymmetric hypermultiplet has the flavor symmetry $SU(2)$.
In this case the partition function is invariant under the Weyl group of this $SU(2)$.
Both statements hold up to terms which do not depend on the holonomies.

The factor $Z^{\mathrm{D0}}$ at the north pole contains the factors (\ref{ZD0_refl}).
For the intersections with the M9-brane it contains in addition the contribution of the 10d vector multiplet of $E_8$,
\begin{align}
\label{ZD0_refl_E8}
&\PE\Biggl[-\frac{e_3(\mathbf{p})}{|\Gamma|(1-p_1)(1-p_2p_3)}\sum_{g\in\Gamma}\frac{p_2^{\frac12}\chi^{\mathfrak{so}(16)}_{\mathbf{128}}(\rho_{\infty}(g)y^{\mathrm{N}})+p_2\,\chi^{\mathfrak{so}(16)}_{\mathbf{120}}(\rho_{\infty}(g)y^{\mathrm{N}})}{(1-p_2)\det(1-ug)}\Biggr],
\end{align}
with the fugacities (\ref{yN_M9}).
For $\Gamma=\mathbb{Z}_1$ the factor (\ref{ZD0_refl_cont}) and this factor form the factor (\ref{Z_D0}) with $\fq=p_2^{\frac12}$.
For $\Gamma=\mathbb{Z}_2$ the terms of the real roots in the factor (\ref{ZD0_refl_7d}) remove the constants $-\frac{1+u^2}{2(1-q_1)(1-q_2)}$ of Appendix \ref{app_USp_Z2}.
At the south pole $p_2$ is replaced by $p_3$.
The other fugacities and the holonomies are inverted because of the anti-instantons.
Thus $a$, $v$, $y^{\mathrm{N}}$ and $z$ are replaced by $a^{-1}$, $v^{-1}$, $y^{\mathrm{S}}$ and $z^{-1}$.
The inversions of $v$ and $z$ matter only for the unitary gauge groups.

The holonomies of the $U(1)$ factors of the unitary gauge groups are not integrated over.
The instanton fugacities and these holonomies combine into the affine simple roots of $G$ as follows.
For the node $I$ of a gauge group $U(N)$ we denote by $W_I$ the product of the holonomies of this group.
For its image $I'$ on the covering space we have $W_{I'}=W_I^{-1}$.
For $SO(N)$ and $USp(2N)$ we have $W_I=1$.
At the north pole the relations are $\fq_I=e^{\alpha_I}(a)$ for $SO(N)$, $\fq_I^2=e^{\alpha_I}(a)$ for $USp(2N)$ and
\begin{align}
\label{roots_refl}
\fq_I\,v^{c_I}\prod_{l}y_l^{-\frac12}\prod_JW_J^{-\frac12C_{IJ}}&=e^{\alpha_I}(a)
\end{align}
for $U(N)$.
The factor which multiplies $\fq_I$ in this relation is the limit of the integrand of one instanton at $e^{\phi}\rightarrow0$ divided by $\frac{1-e_3(\mathbf{p})}{(1-p_1)(1-p_2p_3)}$.
It is the weight of a D0-brane far away from the D4-branes.
Here $C_{IJ}$ is the Cartan matrix of the affine Lie algebra of $G$, and we have $e^{\alpha_0}=p_2e^{-\psi}$ with the highest root $\psi$ of $\mathfrak{g}$.
The product over $l$ is over the flavors of the node, which are present only for the intersections with the M9-brane.
The exponent $c_I$ enters only for the linear quivers for $\Gamma=\mathbb{Z}_k$, since $v=1$ in the other cases.
For these quivers we number the nodes $I=0,1,2,\cdots$ from that of the trivial representation such that the bifundamental hypermultiplets have the components with $u_2$ and $u_1$ as in the formula (\ref{B_Zk}).
Let $N_I$ be the dimension of the fundamental representation of the gauge group of the node $I$ on the covering space.
Then we have $c_I=\frac12(N_{I-1}-N_{I+1})$ for $I=1,2,\cdots$.
When $U(N)$ has an antisymmetric hypermultiplet, $1$ is added to this value.
For the image $I'$ the relation (\ref{roots_refl}) holds with the inverses of the factors which multiply $\fq_I$.

The split of the terms between $Z^{\mathrm{QM}}$ and $Z^{\mathrm{D0}}$ depends on the order of the integrations.
With the order above there is one change in the factor (\ref{ZD0_refl_7d}).
It concerns the real roots whose instanton numbers vanish at all the nodes with orthogonal and symplectic gauge groups.
For such a root $\gamma$ and its image $\gamma'$ the terms $\frac{1+e_3(\mathbf{p})}{2}(e^{\gamma}+e^{\gamma'})$ are replaced by $e^{\gamma}+e_3(\mathbf{p})e^{\gamma'}$.
For example, for the node $I$ of a gauge group $U(N)$ and its image $I'$ the roots are $\gamma=\alpha_I$ and $\gamma'=\alpha_{I'}$.
For two adjacent nodes $I$ and $J$ with unitary gauge groups they are also $\gamma=\alpha_I+\alpha_J$ and $\gamma'=\alpha_{I'}+\alpha_{J'}$.

\subsection{\texorpdfstring{$\mathbb{Z}_k$ projection for the Higgsed Nekrasov partition function}{Zk projection for the Higgsed Nekrasov partition function}}
\label{app_USp_Zk}
We give the instanton partition function $Z^{\mathrm{M9}}_{\mathbb{Z}_k,\rho_{\infty}}$ of the formula (\ref{HN_M9Zk}).
We propose that it is the ratio
\begin{align}
\label{Z_rho}
Z^{\mathrm{M9}}_{\mathbb{Z}_k,\rho_{\infty}}&=\frac{1}{Z^{\mathrm{D0}}_{\mathbb{Z}_k,\rho_{\infty}}}\sum_{n_0,n_1,\cdots\ge0}Z^{\mathrm{QM}}_{(n_0,n_1,\cdots)}\prod_{j=0}^{\lfloor\frac k2\rfloor}\fq_j^{n_j}.
\end{align}
Here $n_j$ is the instanton number of the gauge group of the node $j$, i.e.~the number of the fractional D0-branes of this node.
The function $Z^{\mathrm{QM}}_{(n_0,n_1,\cdots)}$ is the index of the $\mathbb{Z}_k$ projection of the quantum mechanics of Appendix \ref{app_USp_m}.
Its gauge group is the product of $O(n_j)$ for the nodes with $USp$ gauge groups and of $U(n_j)$ for the nodes with unitary gauge groups.

We use the notation of the integrand (\ref{Z_Ok}) with
\begin{align}
\label{par_rho}
e^{\epsilon_1}&=p_1,\qquad e^{\epsilon_2}=p_2,\qquad e^{\mu_1}=\frac{p_1p_2}{u_2},\qquad e^{\mu_2}=u_2,\qquad e^{m_l}=y^{\mathrm{H}}_l.
\end{align}
We denote by $f$ the weights of the fundamental representations of all the factors of the gauge group of the quantum mechanics.
For $O(n_j)_{\pm}$ they are those of Appendix \ref{app_USp_QM}.
For $U(n_j)$ they are $\pm\phi_I$ with $I\le n_j$.
We denote by $\nu$ and $\varrho$ the weights of the antisymmetric and symmetric squares, i.e.~the sums of two weights $f$.
They are the weights $\alpha$ and $\varrho$ of Appendix \ref{app_USp_QM}, respectively.
We denote by $a$ the logarithms of the Coulomb branch parameters $w_i^{\pm1}$ and $W_j^{\pm1}$.
The function $\mathrm{sh}$ contains half-integral powers of these parameters.
We fix them by $\log w_i=\frac{\epsilon_1+\epsilon_2}{2}+m_8+(M-i)\mu_2$.
We choose $\log\alpha_A$ with $\sum_A\log\alpha_A=0$.
Then $\log\tau_j$, $\log\widetilde{\alpha}_A$ and $\log W_j$ are the linear combinations of $\log\alpha_A$, $\log u_1$, $\log u_2$, $\epsilon_1$, $\epsilon_2$ and $\log x_l$ which follow from the relations (\ref{alpha_M9Zk}), (\ref{W_D8}), (\ref{alpha_tilde}) and (\ref{W_gen}).
The generator of $\mathbb{Z}_k$ multiplies the exponential of each weight by a power of $\omega=e^{\frac{2\pi i}{k}}$.
We call this power modulo $k$ the charge $c$ of the weight.
The weights $f$ of $O(n_j)$ have the charge $j$, and the weights $\pm\phi_I$ of $U(n_j)$ have the charges $\pm j$.
The logarithms of $w_i$ and $W_j$ have the charges $M-i-\xi_8$ and $j$.
The projection keeps the factors of the integrand (\ref{Z_Ok}) whose arguments are invariant under $\mathbb{Z}_k$.
The integrand of $Z^{\mathrm{QM}}_{(n_0,n_1,\cdots)}$ is
\begin{align}
\label{Z_Zk_int}
&\frac{\prod_{c(\nu)=0}'\mathrm{sh}(\nu)\;\prod_{c(\nu)=0}\mathrm{sh}(\nu+\epsilon_1+\epsilon_2)\;\prod_{c(\nu)=-1}\mathrm{sh}(\nu+\mu_2-\epsilon_1)\,\mathrm{sh}(\nu+\mu_2-\epsilon_2)}{\prod_{c(\varrho)=0}\mathrm{sh}(\varrho+\epsilon_1)\,\mathrm{sh}(\varrho+\epsilon_2)\;\prod_{c(\varrho)=-1}\bigl[-\mathrm{sh}(\varrho-\mu_1)\,\mathrm{sh}(-\varrho-\mu_2)\bigr]}
\nonumber\\
&\quad\times\prod_f\Biggl[\,\prod_{\xi_l=c(f)}\mathrm{sh}(f+m_l)\;\frac{\prod_{c(a)=-c(f)-1}\mathrm{sh}\bigl(f+a+\frac{\mu_2-\mu_1}{2}\bigr)}{\prod_{c(a)=-c(f)}\mathrm{sh}\bigl(f+a+\frac{\epsilon_1+\epsilon_2}{2}\bigr)}\Biggr],
\end{align}
where the conditions on the charges are modulo $k$.
For $k=1$ this is the integrand (\ref{Z_Ok}) times $(-1)^{N_0}$.
In this form the integrand needs no further signs.

The index $Z^{\mathrm{QM}}_{(n_0,n_1,\cdots)}$ is the sum of the Jeffrey-Kirwan residues of this integrand divided by the order $|W|$ of the Weyl group.
The order $|W|$ is the product of the orders of Appendix \ref{app_USp_QM} for the groups $O(n_j)_{\pm}$ and of $n_j!$ for the groups $U(n_j)$.
For each $O(n_j)$ with $n_j\ge1$ we average over the two components as in the expression (\ref{Z_QMk}).
The only exception is the gauge group $USp(2m-2)$ in the fifth line of Table \ref{tab_M9Zk}.
This gauge group has the $\theta$ angle $\pi$.
Then $\frac12(-1)^{n_N}(Z_+-Z_-)$ replaces the average $\frac12(Z_++Z_-)$ over the components of $O(n_N)$ \cite{Bergman:2013ala,Hwang:2014uwa}.
We take the vector $\eta$ with generic components for the orthogonal gauge groups.
The components for the unitary gauge groups are positive and much smaller.

The contribution of the D0-branes which are not bound to the D4-branes is
\begin{align}
\label{ZD0_rho}
Z^{\mathrm{D0}}_{\mathbb{Z}_k,\rho_{\infty}}&=\PE\Biggl[-\frac{1}{(1-p_1)(1-p_2)}\Biggl(\underbrace{\frac{1+p_1p_2}{2}\sum_{\gamma}e^{\gamma}(\alpha)}_{\text{7d vector multiplet of $SU(k)_{\alpha}$}}-\underbrace{\frac{1+p_1p_2}{2}\,\frac{p_3}{1-p_3}}_{\text{continuum}}
\nonumber\\
&+\frac{1}{1-p_3}\Biggl[\frac{\overbrace{\tfrac12p_3(1+p_1p_2)(1+p_1)(1+p_2)}^{\text{continuum}}+\overbrace{p_1p_2(p_3^{\frac12}\chi_{\mathbf{128}}+p_3\chi_{\mathbf{120}})}^{\text{10d vector multiplet of $E_8$}}}{(1-p_1p_2/u_2)(1-u_2)}\Biggr]_{\mathbb{Z}_k}\Biggr)\Biggr].
\end{align}
Here $\chi_{\mathbf{128}}$ and $\chi_{\mathbf{120}}$ are the characters of $\mathfrak{so}(16)$ with the fugacities $y^{\mathrm{H}}$.
As in the formula (\ref{HN_M9Zk}) the bracket with the subscript $\mathbb{Z}_k$ denotes the part invariant under the action (\ref{Zk_M9}).
The sum over $\gamma$ is over the positive roots of the affine Lie algebra of $SU(k)_{\alpha}$.
The real roots have the weights $e^{\gamma}(\alpha)=p_3^n\alpha_A/\alpha_B$ with $A\neq B$.
Their instanton numbers are non-negative and do not all vanish.
The imaginary roots have the weights $p_3^n$ with $n\ge1$ and the multiplicity $k-1$.
The factor (\ref{ZD0_rho}) consists of the factors (\ref{ZD0_refl_7d}), (\ref{ZD0_refl_cont}) and (\ref{ZD0_refl_E8}) for $\Gamma=\mathbb{Z}_k$ at the parameters of the formula (\ref{HN_M9Zk}).
For $k=1$ it is the factor (\ref{Z_D0}) with $\fq=p_3^{\frac12}$.
As in Appendix \ref{app_refl} there is one change for the real roots whose instanton numbers vanish at all the nodes with $USp$ gauge groups.
When two of these roots $\gamma$ and $\gamma'$ have the same instanton numbers, the terms $\frac{1+p_1p_2}{2}(e^{\gamma}+e^{\gamma'})$ are replaced by $e^{\gamma}+p_1p_2e^{\gamma'}$.
Here $\gamma$ is the root for which $e^{\gamma}(\alpha)$, written in terms of $\fq_j$ and $W_j$, contains the parameters $W_j$ of the nodes with $n_j\neq0$ with a positive total power.
This choice corresponds to the sign of the components of $\eta$ for the unitary gauge groups.

At the parameters (\ref{w_M9Zk}) many poles of the integrand coincide.
We separate these poles as in Appendix \ref{app_USp_res}.
In all our evaluations the limit of the sum of the residues exists and does not depend on the random numbers.

\section{Tests}
\label{app_tests}
In this appendix we summarize the tests of the formulas for the indices of the M5-branes (Appendix \ref{app_tests_M5}) and of the M2-branes (Appendix \ref{app_tests_M2}) and of the giant graviton expansions (Appendix \ref{app_tests_GG}).
We compare the expansions of the two sides.
Unless stated otherwise, we evaluate their coefficients at random values of the fugacities modulo a large prime, i.e.~without rounding errors.
The expansions with all the fugacities are given in the main text by the letters in the exponents of $\PE$.
We also give the expansions of the indices in terms of the characters of the global symmetries (Tables \ref{tab_M5_Z2}--\ref{tab_M5_M9Z} and \ref{tab_M2_Z2}--\ref{tab_M2_M9Z}).

\subsection{M5-brane indices}
\label{app_tests_M5}
Tables \ref{tab_tests} and \ref{tab_tests_refl} list the tests of the formulas of sections \ref{sec_A} and \ref{sec_B}.
We use the grading of section \ref{sec_M5_dual}, in which $p_i$, $u_1$ and $u_2$ have the degrees $2$, $3$ and $3$.
For $\mathbb{C}^2/\mathbb{Z}_k$ with $m=1$ the formulas (\ref{A_Zk}) and (\ref{B_Zk}) give the free index (\ref{free_10}) exactly.
We first describe the assumptions which enter the evaluations.
We then give the expansions of the indices (Appendix \ref{app_tests_M5_exp}).

{\footnotesize
\renewcommand{\arraystretch}{1.2}
\setlength{\tabcolsep}{4pt}
\setlength{\LTcapwidth}{\textwidth}
\setlength{\LTpre}{6pt}\setlength{\LTpost}{-6pt}
\begin{longtable}{>{\raggedright\arraybackslash}p{3.2cm}|>{\raggedright\arraybackslash}p{4.2cm}|>{\raggedright\arraybackslash}p{6.8cm}}
formula & compared with & range \\ \hline
\endhead
\multicolumn{3}{l}{Higgsed Nekrasov partition function} \\* \nobreakhline
6d $(2,0)$ theory (\ref{HN_20}) & coefficients of \cite{Kim:2026czh} for $m=2$ & degree $54$ at unit fugacities \\
 & Kim-Razamat formula \cite{Kim:2026tej} & degree $24$ for $m=2$ \\
$\mathbb{C}^2/\mathbb{Z}_k$ (\ref{A_Zk}) & index of \cite{Fujiwara:2021xgu} & degree $10$, $11$, $11$, $10$, $8$ for $m=2$, $k=2,\cdots,6$\newline degree $17$, $17$, $12$, $10$ for $m=3$, $k=2,\cdots,5$\newline degree $20$, $13$ for $m=4$, $k=2,3$\newline degree $20$, $15$ for $m=5$, $k=2,3$ \\
 & index of \cite{Choi:2026ueu} & first two terms from the degree $6m$ for $m=2,3$, $k=2,3$ \\
 & Kim-Razamat formula \cite{Kim:2026tej} & degree $22$, $16$, $14$ for $m=2$, $k=2,3,4$ and $14$ for $m=3$, $k=2$ \\
 & index (\ref{grav_Zk}) for $u_2^m\rightarrow0$ & orders through $p_3^2$ for $k=2,3,4$ \\
 & closed form (\ref{p3first}) & order $p_3$ for $2\le m\le5$, $k\le4$ and $m=2,3$, $k=5$ \\
M9-brane (\ref{HN_M9}) & letters (\ref{M9_letters}), (\ref{M9_letters_2}), (\ref{M9_letters_3}) & orders through $p_3^3$ in the terms of at most nine instantons for $m\le5$ \\
 & Kim-Razamat formula \cite{Kim:2026tej} & degree $28$ for $m=1$ in the terms through the order $p_3^3$ and $14$ for $m=2$ \\
M9-brane and $\mathbb{C}^2/\mathbb{Z}_k$ (\ref{HN_M9Zk}) & letters (\ref{m1_M9Zk}), (\ref{m2_M9Zk}) & degree $11$ in the evaluated terms for $m=1,2$ and all the lines of Table \ref{tab_M9Zk} with $k\le6$ \\
 & closed forms (\ref{M9Z2_closed_4}), (\ref{M9Z2_closed_2}) & orders through $p_3^{\frac32}$ for $m\le5$ \\
E-strings (\ref{Estring_EG}) & letters (\ref{M9_letters_3}) for $m=1$ & orders through $p_3^3$ \\
Higgsing (\ref{Higgs_Z}) & both sides & terms of at most four instantons for $m=2,3$, $k=2$ and $m=2$, $k=3,4$ \\
Higgsing (\ref{Higgs_partial}) & both sides & ratio $1$ within $3\times10^{-9}$ for $(k,m)=(3,2),(3,3),(4,2)$ \\
Higgsing (\ref{Higgs_moment}) & letters (\ref{Higgs_moment_G2}), (\ref{Higgs_moment_SU3}), (\ref{Higgs_moment_SU4}) & degree $10$ \\
defect (\ref{Higgs_defect}) & both sides & ratio $1$ within $10^{-8}$ for $(k,m)=(2,2),(3,2)$ and $3\times10^{-7}$ for $(2,3)$ \\
defect (\ref{Higgs_defect10}) & both sides & ratio $1$ within $10^{-8}$ for $(k,m)=(3,3),(4,2)$ and for $(3,2)$ at two points, $10^{-5}$ for $(3,2)$ at a third point and $2\times10^{-5}$ for $(5,2)$ \\ \hline
\multicolumn{3}{l}{5d Coulomb branch integral} \\* \nobreakhline
$\mathbb{C}^2/\mathbb{Z}_k$ (\ref{B_Zk}) & formula (\ref{A_Zk}) & degree $20$, $12$, $8$ for $m=2$, $k=2,3,4$\newline degree $12$, $6$ for $m=3$, $k=2,3$ \\
$\mathbb{C}^2/\widehat{D}_{k-2}$ (\ref{B_D}) & expansions of section \ref{sec_B_D} & degree $20$, $24$, $18$, $12$ for $k=4$, $m=1,\cdots,4$\newline degree $12$, $18$, $12$ for $k=5$, $m=1,2,3$\newline degree $12$, $12$ for $k=6$, $m=1,2$\newline degree $12$ for $k=7$, $m=1$ \\
 & Kim-Razamat formula \cite{Kim:2026tej} & degree $12$ for $k=5$, $m=1$ \\
$\mathbb{C}^2/\widehat{E}_k$ (\ref{B_E}) & expansions of section \ref{sec_B_E} & degree $18$, $12$, $9$ for $k=6$, $m=1,2,3$\newline degree $12$, $7$ for $k=7$, $m=1,2$\newline degree $7$ for $k=8$, $m=1$ \\
M9-brane (\ref{B_M9}) & letters (\ref{M9_letters}), (\ref{M9_letters_2}) & degree $13$, $13$, $12$ for $m=1,2,3$ in the terms with $|P|\le1$ \\
M9-brane and $\mathbb{C}^2/\mathbb{Z}_2$ (\ref{B_M9Z2}) & letters of section \ref{sec_B_M9Z2} & degree $11$ for (\ref{N_4_1})--(\ref{N_0_3}) and $8$ for (\ref{N_2_1}), (\ref{N_0_2}) in the evaluated terms \\
M9-brane and $\mathbb{C}^2/\mathbb{Z}_k$ (\ref{B_M9Z2N}) & index (\ref{SO4N16_PE}) & degree $11$ for $k=4,6$ in the evaluated terms \\* \nobreakhline
\caption{The tests of the formulas for the M5-brane indices.
The last column gives the degrees or the orders through which the two sides agree, or the deviation of their ratio from $1$ in the numerical evaluations.
The evaluated terms are described in the section of each formula.}
\label{tab_tests}
\end{longtable}
}

\subsubsection{\texorpdfstring{$\mathbb{C}^2/\mathbb{Z}_k$}{C2/Zk}}
\label{app_tests_M5_Zk}
The index of \cite{Fujiwara:2021xgu} is valid below the degree $6m$.
From this degree the M2-branes wrapped twice contribute.
The coefficients of the ratio in the expression (\ref{A_Zk_ratio}) with $n_I>2n_{k-1}$ vanish at least through the degree $8$ for $2\le m\le5$ with $k\le5$.
For the relations (\ref{Higgs_partial}), (\ref{Higgs_defect}) and (\ref{Higgs_defect10}) we evaluate the two sides numerically with a bounded number of instantons.
Their difference decreases when this bound is raised.

\subsubsection{\texorpdfstring{Singularities of types $D$ and $E$}{Singularities of types D and E}}
\label{app_tests_M5_DE}
For $\widehat{D}_2$ with $m=1$ we sum all the instanton terms which contribute through the computed degree.
For the other theories we consider the letters at each pole, i.e.~the terms of the plethystic logarithm of the product of the instanton partition function and $1/Z_{\mathrm{extra}}$.
We compute them for the lowest instanton numbers $n_0$ of the affine node.
We denote by $n=(n_0,\cdots,n_k)$ the fractional instanton numbers and by $\delta=(d_0,\cdots,d_k)$ the vector of the marks.
At the highest computed values of $n_0$ the letter of the order $n+\delta$ is $\prod_I\fq_I^{d_I}$ times that of the order $n$.
The only exceptions are one letter for $\widehat{D}_3$ with $m=2$ and one for $\widehat{E}_6$ with $m=1$, for which the letter of the order $n+\delta$ vanishes.
We assume that these relations hold also for larger $n_0$.
For $\widehat{D}_{k-2}$ with $m\ge2$ and for $\widehat{E}_6$ with $m=1$ we have tested them at the next value of $n_0$.
For $\widehat{D}_2$ with $m=2$ and for $\widehat{E}_6$ with $m=1$ the direct sums of the series through the degree $12$ give the same results.
The component at the degree $18$ for $\widehat{E}_7$ with $m=1$ in section \ref{sec_B_E} comes only from the orders with $n_0=0$ at both poles.
Hence it does not need the extrapolation.

\subsubsection{M9-brane}
\label{app_tests_M5_M9}
For the formula (\ref{B_M9}) with $m\le3$ the terms of $1,\cdots,6$ instantons at a pole start at the degrees $6$, $6$, $8$, $8$, $10$ and $10$ in all our evaluations.
This supports the assumption of section \ref{sec_B_M9} on the terms of seven or more instantons.
The terms with $|P|\le1$ and three or more instantons at a pole have instantons also at the other pole.
Hence the instanton numbers $k_{\mathrm{N}},k_{\mathrm{S}}\le2$ give the terms with $|P|\le1$ below the degree $14$.

\subsubsection{\texorpdfstring{Intersections of the M9-brane and $\mathbb{C}^2/\mathbb{Z}_k$}{Intersections of the M9-brane and C2/Zk}}
\label{app_tests_M5_M9Z}
For the formula (\ref{B_M9Z2}) the evaluated terms with two or three instantons of a gauge group at a pole start at the degree $6$ or higher degrees.
In the terms with $2P$ and $2(P+F_{\alpha})$ in $\{0,\pm1\}$ two or more instantons of a gauge group at a pole come with an instanton of the same gauge group at the other pole.
This instanton starts at the degree $3(1+m_a)$ or $3(1+m_b)$.
Hence with the assumption of section \ref{sec_B_M9Z2} the terms with at most one instanton of each gauge group at each pole give all these terms below the degree $12$ for $m_a,m_b\ge1$.
For the empty $USp(2m_b)$ we include up to three fractional instantons of this gauge group at each pole.

\subsubsection{Orbifolds with a reflection}
\label{app_tests_M5_refl}
Table \ref{tab_tests_refl} lists the terms of the formulas (\ref{B_M9G}) and (\ref{B_refl}) which we have evaluated.
The instanton numbers are those at the north pole.
The terms at the south pole follow from the symmetry of the formulas under the exchange of the two poles.
The terms with instantons at both poles start at the degree $12$ or higher degrees.
The exceptions are $(\mathbb{Z}_4,\mathbb{Z}_2)$ and $(\widehat{D}_2,\mathbb{Z}_4)$ with $m=2$, for which they start at the degree $6$ and are included.
We compare the evaluated terms with those of the same charges in the index given by the letters of section \ref{sec_B_refl}.
In the following cases we specify the letters further.
\begin{itemize}
\item For $(\mathbb{Z}_2,\mathbb{Z}_1)$ they are the letters $\sum_d\bigl(h_d-e_2(\mathbf{p})h_{d-1}+e_1(\mathbf{p})e_3(\mathbf{p})h_{d-2}-e_3(\mathbf{p})^2h_{d-3}\bigr)$ of the 6d $(2,0)$ theory of type $D_m$.
Here $d$ runs over the degrees $2,4,\cdots,2m-2$ and $m$ of the Casimir invariants, and $h_j$ is the function (\ref{h_j}) with $h_{-1}=0$.
The terms which we have evaluated from the Higgsed Nekrasov partition function of \cite{Okazaki:2026gwj} for this theory agree with the same letters.
\item For $(\mathbb{Z}_4,\mathbb{Z}_2)$ with $m=3$ the terms with $P=0$ at the degree $12$ give in addition the letters $e_3(\mathbf{p})^2\bigl(\chi^{\mathfrak{su}(3)}_{\mathbf{6}}+\chi^{\mathfrak{su}(3)}_{\bar{\mathbf{6}}}\bigr)$, which are again covariant under $SU(3)$.
\item For $(\mathbb{Z}_6,\mathbb{Z}_3)$ with $m=4$ the terms with one instanton of $SO(8)$ and at most two instantons of $U(4)$ agree through the degree $13$.
This includes the letters with $-e_2(\mathbf{p})e_3(\mathbf{p})^{\frac32}$ of the index (\ref{refl_SU}).
\item For $(\widehat{D}_4,\widehat{D}_2)$ with $m=3$ they are the letters $e_3(\mathbf{p})\chi^{\mathfrak{so}(9)}_{\mathbf{36}}+e_1(\mathbf{p})e_3(\mathbf{p})$.
\item For $(\mathbb{Z}_6,\mathbb{Z}_3)$ with $m=5$, for $(\widehat{D}_4,\widehat{D}_2)$ with $m=4$, for $(\widehat{E}_7,\widehat{E}_6)$ with $m=3$ and for the M9-brane with $\widehat{D}_2$ they are the letters of the index (\ref{grav_refl}) of the supergravity.
In the first case there are in addition the letters $e_3(\mathbf{p})^{\frac32}\bigl(v^5\chi_{\mathbf{3}}(\alpha)+v^{-5}\chi_{\bar{\mathbf{3}}}(\alpha)\bigr)$.
\end{itemize}

{\footnotesize
\renewcommand{\arraystretch}{1.0}
\setlength{\tabcolsep}{4pt}
\setlength{\LTcapwidth}{\textwidth}
\setlength{\LTpre}{6pt}\setlength{\LTpost}{-6pt}
\begin{longtable}{l|c|l|l|l|c}
orbifold & $m$ & 5d gauge group & instanton numbers & symmetry & degree \\ \hline
\endhead
$(\mathbb{Z}_2,\mathbb{Z}_1)$ & $3$ & $SO(6)$ & $\le2$ & & $12$ \\
 & $4$ & $SO(8)$ & $\le2$ & & $10$ \\
 & $5$ & $SO(10)$ & $\le1$ & & $11$ \\
$(\mathbb{Z}_4,\mathbb{Z}_2)$ & $2$ & $SO(4)\times USp(0)$ & $\le(1,5)$ & $SU(2)^2$ & $11$ \\
 & $3$ & $SO(6)\times USp(2)$ & $\le(1,4)$ & $SU(3)$ & $11$ \\
$(\mathbb{Z}_6,\mathbb{Z}_3)$ & $4$ & $SO(8)\times U(4)$ & $\le(1,3)$ & $SU(4)$ & $11$ \\
 & $5$ & $SO(10)\times U(6)$ & $(0,1)$ & $SU(3)\times U(1)_L$ & $10$ \\
$(\mathbb{Z}_8,\mathbb{Z}_4)$ & $5$ & $SO(10)\times U(6)\times USp(2)$ & $\le(1,2,2)$ & $SU(5)$ & $11$ \\
$(\widehat{D}_2,\mathbb{Z}_4)$ & $2$ & $SO(4)^2\times USp(0)^2$ & $\le(1,1,1,1)$ & $SO(7)^2$ & $11$ \\
 & & & $\le(1,1,2,0)$ & & \\
$(\widehat{D}_4,\widehat{D}_2)$ & $3$ & $SO(6)^2\times USp(4)\times U(2)$ & $\le(1,1,2,2)$ & $SO(9)$ & $9$ \\
 & $4$ & $SO(8)^2\times USp(8)\times U(4)$ & $(0,0,0,1)$ & $SO(8)$ & $9$ \\
$(\widehat{E}_7,\widehat{E}_6)$ & $3$ & $SO(6)^3\times USp(4)^3\times SO(10)$ & one for $SO(10)$ & $E_6$ & $9$ \\
M9 and $\widehat{D}_2$ & $1$ & $SO(8)\times USp(2)^4$ & one for $SO(8)$ & $SO(8)$ & $11$ \\
M9 and $\mathbb{Z}_3$ & $2$ & $USp(4)\times U(4)$ & $\le(2,2)$ & $SO(14)\times SU(4)\times U(1)$ & $11$ \\* \nobreakhline
\caption{The terms of the formulas (\ref{B_M9G}) and (\ref{B_refl}) which we have evaluated.
The instanton numbers are listed in the order of the gauge groups.
The symbol $\le$ means all the instanton numbers up to those listed.
For $USp(2N)$ the instanton number is the $n$ of the gauge group $O(n)$ of the quantum mechanics.
In this case $n=2$ corresponds to a root of $G$.
The fifth column is the flavor symmetry of the letters.
The last column is the degree through which the terms agree with the expected letters.}
\label{tab_tests_refl}
\end{longtable}
}

\subsubsection{Expansions of the indices}
\label{app_tests_M5_exp}
Tables \ref{tab_M5_Z2}--\ref{tab_M5_M9Z} show the expansions of the indices in terms of the characters.
We use the variables
\begin{subequations}
\label{var_tab}
\begin{align}
p_{\ell}&=q^2y_{\ell},\\
u_1&=q^3v^{-1},\\
u_2&=q^3v,
\end{align}
\end{subequations}
with $y_1y_2y_3=1$.
Then the power of $q$ is the degree.
Here $v=(u_2/u_1)^{\frac12}$ is the fugacity of $SU(2)_L$.
We denote by $\chi^{\mathfrak{su}(3)}_{\lambda}$ the character of the representation of $\mathfrak{su}(3)$ with the Young diagram $\lambda=(\lambda_1,\lambda_2)$, i.e.~the Schur polynomial $s_{\lambda}(y_1,y_2,y_3)$.
For example, we have $\chi^{\mathfrak{su}(3)}_{(1)}=y_1+y_2+y_3$ and $\chi^{\mathfrak{su}(3)}_{(1,1)}=y_1^{-1}+y_2^{-1}+y_3^{-1}$.
The function $\chi_n$ is the character of $\mathfrak{su}(2)$ in section \ref{sec_M5_index}, e.g.~$\chi_3(v)=v^2+1+v^{-2}$.
We write $\chi_{i,j}=\chi_i(\alpha)\chi_j(\beta)$.
We omit the superscripts of the characters of $\mathfrak{su}(3)$ and of the flavor symmetries in the tables.

For $\mathbb{C}^2/\mathbb{Z}_2$ Table \ref{tab_M5_Z2} shows the expansions for $m=2,3$ and the limit $m\rightarrow\infty$, i.e.~the index (\ref{grav_Zk}) of the supergravity.
For $m=2,3$ the difference from this limit starts with $q^{3m}\chi_{m+1}(v)\chi_{2,2}$.
Here $\chi_{m+1}(v)$ is the character of $SU(2)_L$ into which the leading terms of the M2-branes of the weights $u_1^m$ and $u_2^m$ combine.
The coefficient of $q^6$ contains the character $\chi_3(v)+\chi_{3,1}+\chi_{1,3}$ of the adjoint representation of $SU(2)_L\times SU(2)_a\times SU(2)_b$.
For $m=2$ the term $\chi_3(v)\chi_{2,2}$ of the M2-branes completes it to the character of the adjoint representation of $SO(7)$.

{\renewcommand{\arraystretch}{1.0}
\setlength{\tabcolsep}{4pt}
\setlength{\LTcapwidth}{\textwidth}
\setlength{\LTpre}{6pt}\setlength{\LTpost}{-6pt}
\footnotesize
\begin{longtable}{>{\footnotesize}c>{\footnotesize\raggedright\arraybackslash}p{0.9\textwidth}}
\hline
$m$ & $\cI^{m\,\mathrm{M5}}_{\mathbb{Z}_2}$ \\ \hline
\endhead
$2$ & $1-\chi_{(1,1)}q^{4}+\bigl(\chi_{3}(v)\chi_{2,2}+\chi_{3}(v)+\chi_{3,1}+\chi_{1,3}-\chi_{(2,1)}\bigr)q^{6}$ \\
 & $+\bigl(\chi_{(1)}(\chi_{3}(v)\chi_{2,2}+\chi_{3}(v)+\chi_{3,1}+\chi_{1,3}+2)-\chi_{(3,1)}\bigr)q^{8}$ \\
 & $+\bigl(\chi_{(2)}(\chi_{3}(v)\chi_{2,2}+\chi_{3}(v)+\chi_{3,1}+\chi_{1,3}+2)-\chi_{(1,1)}(\chi_{3}(v)\chi_{2,2}+2\chi_{3}(v)+\chi_{3,1}+\chi_{1,3}+\chi_{2,2}-2)-\chi_{(4,1)}+\chi_{(3,2)}\bigr)q^{10}$ \\
 & $+\bigl(\chi_{5}(v)\chi_{3,3}+\chi_{5}(v)\chi_{2,2}+2\chi_{5}(v)+\chi_{3}(v)\chi_{4,2}+\chi_{3}(v)\chi_{2,4}+\chi_{3}(v)\chi_{3,1}+\chi_{3}(v)\chi_{1,3}+\chi_{3}(v)\chi_{2,2}-2\chi_{3}(v)+\chi_{5,1}+\chi_{1,5}+2\chi_{3,3}-\chi_{3,1}-\chi_{1,3}-\chi_{2,2}+\chi_{(3)}(\chi_{3}(v)\chi_{2,2}+\chi_{3}(v)+\chi_{3,1}+\chi_{1,3}+3)-\chi_{(2,1)}(2\chi_{3}(v)\chi_{2,2}+3\chi_{3}(v)+2\chi_{3,1}+2\chi_{1,3}+\chi_{2,2}-2)-\chi_{(5,1)}+\chi_{(4,2)}+\chi_{(3,3)}\bigr)q^{12}+\mathcal{O}(q^{13})$ \\ \hline
$3$ & $1-\chi_{(1,1)}q^{4}+\bigl(\chi_{3}(v)+\chi_{3,1}+\chi_{1,3}-\chi_{(2,1)}\bigr)q^{6}$ \\
 & $+\bigl(\chi_{(1)}(\chi_{3}(v)+\chi_{3,1}+\chi_{1,3}+2)-\chi_{(3,1)}\bigr)q^{8}+\chi_{4}(v)\chi_{2,2}q^{9}$ \\
 & $+\bigl(\chi_{(2)}(\chi_{3}(v)+\chi_{3,1}+\chi_{1,3}+2)-\chi_{(1,1)}(2\chi_{3}(v)+\chi_{3,1}+\chi_{1,3}-2)-\chi_{(4,1)}+\chi_{(3,2)}\bigr)q^{10}$ \\
 & $+\chi_{(1)}\chi_{4}(v)\chi_{2,2}q^{11}+\bigl(2\chi_{5}(v)+\chi_{3}(v)\chi_{3,1}+\chi_{3}(v)\chi_{1,3}-2\chi_{3}(v)+\chi_{5,1}+\chi_{1,5}+\chi_{3,3}-\chi_{3,1}-\chi_{1,3}+\chi_{(3)}(\chi_{3}(v)+\chi_{3,1}+\chi_{1,3}+3)-\chi_{(2,1)}(3\chi_{3}(v)+2\chi_{3,1}+2\chi_{1,3}-2)-\chi_{(5,1)}+\chi_{(4,2)}+\chi_{(3,3)}\bigr)q^{12}+\mathcal{O}(q^{13})$ \\ \hline
$\infty$ & $1-\chi_{(1,1)}q^{4}+\bigl(\chi_{3}(v)+\chi_{3,1}+\chi_{1,3}-\chi_{(2,1)}\bigr)q^{6}$ \\
 & $+\bigl(\chi_{(1)}(\chi_{3}(v)+\chi_{3,1}+\chi_{1,3}+2)-\chi_{(3,1)}\bigr)q^{8}$ \\
 & $+\bigl(\chi_{(2)}(\chi_{3}(v)+\chi_{3,1}+\chi_{1,3}+2)-\chi_{(1,1)}(2\chi_{3}(v)+\chi_{3,1}+\chi_{1,3}-2)-\chi_{(4,1)}+\chi_{(3,2)}\bigr)q^{10}$ \\
 & $+\bigl(2\chi_{5}(v)+\chi_{3}(v)\chi_{3,1}+\chi_{3}(v)\chi_{1,3}-2\chi_{3}(v)+\chi_{5,1}+\chi_{1,5}+\chi_{3,3}-\chi_{3,1}-\chi_{1,3}+\chi_{(3)}(\chi_{3}(v)+\chi_{3,1}+\chi_{1,3}+3)-\chi_{(2,1)}(3\chi_{3}(v)+2\chi_{3,1}+2\chi_{1,3}-2)-\chi_{(5,1)}+\chi_{(4,2)}+\chi_{(3,3)}\bigr)q^{12}+\mathcal{O}(q^{13})$ \\* \nobreakhline
\caption{The expansions of the indices $\cI^{m\,\mathrm{M5}}_{\mathbb{Z}_2}$ given by the formula (\ref{A_Zk}) for $m=2,3$ and of the index (\ref{grav_Zk}) of the supergravity for $k=2$ in the variables (\ref{var_tab}), where $\chi_{i,j}=\chi_i(\alpha)\chi_j(\beta)$.}
\label{tab_M5_Z2}
\end{longtable}
}

For the singularities of types $D$ and $E$ we set $v=1$, i.e.~$u=q^3$.
The rows of Tables \ref{tab_M5_D} and \ref{tab_M5_E} follow from the expansions (\ref{Estring}), (\ref{SO4k}), (\ref{D4_m2}), (\ref{D5_m2}) and (\ref{E6_m1}) and the index (\ref{grav_G}).
They contain the symmetric squares $\mathrm{Sym}^2\mathbf{248}=\mathbf{1}\oplus\mathbf{3875}\oplus\mathbf{27000}$ of $E_8$, $\mathrm{Sym}^2\mathbf{28}=\mathbf{1}\oplus\mathbf{35}_v\oplus\mathbf{35}_s\oplus\mathbf{35}_c\oplus\mathbf{300}$ of $SO(8)$, $\mathrm{Sym}^2\mathbf{45}=\mathbf{1}\oplus\mathbf{54}\oplus\mathbf{210}\oplus\mathbf{770}$ of $SO(10)$, $\mathrm{Sym}^2\mathbf{66}=\mathbf{1}\oplus\mathbf{77}\oplus\mathbf{495}\oplus\mathbf{1638}$ of $SO(12)$, $\mathrm{Sym}^2\mathbf{78}=\mathbf{1}\oplus\mathbf{650}\oplus\mathbf{2430}$ of $E_6$ and $\mathrm{Sym}^2\mathbf{133}=\mathbf{1}\oplus\mathbf{1539}\oplus\mathbf{7371}$ of $E_7$.
The terms $\chi^{\mathfrak{so}(20)}_{\mathbf{512}}q^9$, $\chi^{\mathfrak{so}(8)\oplus\mathfrak{so}(8)}_{(\mathbf{8}_v,\mathbf{8}_v)\oplus(\mathbf{8}_s,\mathbf{8}_s)\oplus(\mathbf{8}_c,\mathbf{8}_c)}q^{12}$, $\chi^{\mathfrak{so}(10)\oplus\mathfrak{so}(10)}_{(\mathbf{10},\mathbf{10})}q^{12}$, $\chi^{\mathfrak{so}(12)\oplus\mathfrak{so}(12)}_{(\mathbf{12},\mathbf{12})}q^{12}$ and $\chi^{\mathfrak{e}_6\oplus\mathfrak{e}_6}_{(\mathbf{27},\overline{\mathbf{27}})\oplus(\overline{\mathbf{27}},\mathbf{27})}q^{12}$ are the contributions of the M2-branes.
For $m=1$ the parts $(\mathbf{8}_v,\mathbf{8}_v)\oplus(\mathbf{8}_s,\mathbf{8}_s)\oplus(\mathbf{8}_c,\mathbf{8}_c)$ of $\chi_{\mathbf{248}}$ and $(\mathbf{10},\mathbf{10})$ of $\chi_{\mathbf{190}}$ at $q^6$ also come from the M2-branes.

{\renewcommand{\arraystretch}{1.0}
\setlength{\tabcolsep}{4pt}
\setlength{\LTcapwidth}{\textwidth}
\setlength{\LTpre}{6pt}\setlength{\LTpost}{-6pt}
\footnotesize
\begin{longtable}{>{\footnotesize}c>{\footnotesize\raggedright\arraybackslash}p{0.85\textwidth}}
\hline
$(k,m)$ & $\cI^{m\,\mathrm{M5}}_{\widehat{D}_{k-2}}$ \\ \hline
\endhead
$(4,1)$ & $1-\chi_{(1,1)}q^{4}+\bigl(\chi_{\mathbf{248}}-\chi_{(2,1)}\bigr)q^{6}$ \\
 & $+\bigl(\chi_{(1)}(\chi_{\mathbf{248}}+2)-\chi_{(3,1)}\bigr)q^{8}$ \\
 & $+\bigl(\chi_{(2)}(\chi_{\mathbf{248}}+2)-\chi_{(1,1)}(\chi_{\mathbf{248}}-2)-\chi_{(4,1)}+\chi_{(3,2)}\bigr)q^{10}$ \\
 & $+\bigl(\chi_{\mathbf{27000}}-\chi_{\mathbf{248}}-2+\chi_{(3)}(\chi_{\mathbf{248}}+3)-\chi_{(2,1)}(2\chi_{\mathbf{248}}-2)-\chi_{(5,1)}+\chi_{(4,2)}+\chi_{(3,3)}\bigr)q^{12}+\mathcal{O}(q^{13})$ \\ \hline
$(4,2)$ & $1-\chi_{(1,1)}q^{4}+\bigl(\chi_{(\mathbf{28},\mathbf{1})\oplus(\mathbf{1},\mathbf{28})}-\chi_{(2,1)}\bigr)q^{6}$ \\
 & $+\bigl(\chi_{(1)}(\chi_{(\mathbf{28},\mathbf{1})\oplus(\mathbf{1},\mathbf{28})}+2)-\chi_{(3,1)}\bigr)q^{8}$ \\
 & $+\bigl(\chi_{(2)}(\chi_{(\mathbf{28},\mathbf{1})\oplus(\mathbf{1},\mathbf{28})}+2)-\chi_{(1,1)}(\chi_{(\mathbf{28},\mathbf{1})\oplus(\mathbf{1},\mathbf{28})}-2)-\chi_{(4,1)}+\chi_{(3,2)}\bigr)q^{10}$ \\
 & $+\bigl(\chi_{(\mathbf{300},\mathbf{1})\oplus(\mathbf{1},\mathbf{300})}+\chi_{(\mathbf{35}_{v},\mathbf{1})\oplus(\mathbf{1},\mathbf{35}_{v})}+\chi_{(\mathbf{35}_{s},\mathbf{1})\oplus(\mathbf{1},\mathbf{35}_{s})}+\chi_{(\mathbf{35}_{c},\mathbf{1})\oplus(\mathbf{1},\mathbf{35}_{c})}+\chi_{(\mathbf{28},\mathbf{28})}+\chi_{(\mathbf{8}_v,\mathbf{8}_v)\oplus(\mathbf{8}_s,\mathbf{8}_s)\oplus(\mathbf{8}_c,\mathbf{8}_c)}-\chi_{(\mathbf{28},\mathbf{1})\oplus(\mathbf{1},\mathbf{28})}+1+\chi_{(3)}(\chi_{(\mathbf{28},\mathbf{1})\oplus(\mathbf{1},\mathbf{28})}+3)-\chi_{(2,1)}(2\chi_{(\mathbf{28},\mathbf{1})\oplus(\mathbf{1},\mathbf{28})}-2)-\chi_{(5,1)}+\chi_{(4,2)}+\chi_{(3,3)}\bigr)q^{12}+\mathcal{O}(q^{13})$ \\ \hline
$(4,3),(4,4)$ & $1-\chi_{(1,1)}q^{4}+\bigl(\chi_{(\mathbf{28},\mathbf{1})\oplus(\mathbf{1},\mathbf{28})}-\chi_{(2,1)}\bigr)q^{6}$ \\
 & $+\bigl(\chi_{(1)}(\chi_{(\mathbf{28},\mathbf{1})\oplus(\mathbf{1},\mathbf{28})}+2)-\chi_{(3,1)}\bigr)q^{8}$ \\
 & $+\bigl(\chi_{(2)}(\chi_{(\mathbf{28},\mathbf{1})\oplus(\mathbf{1},\mathbf{28})}+2)-\chi_{(1,1)}(\chi_{(\mathbf{28},\mathbf{1})\oplus(\mathbf{1},\mathbf{28})}-2)-\chi_{(4,1)}+\chi_{(3,2)}\bigr)q^{10}$ \\
 & $+\bigl(\chi_{(\mathbf{300},\mathbf{1})\oplus(\mathbf{1},\mathbf{300})}+\chi_{(\mathbf{35}_{v},\mathbf{1})\oplus(\mathbf{1},\mathbf{35}_{v})}+\chi_{(\mathbf{35}_{s},\mathbf{1})\oplus(\mathbf{1},\mathbf{35}_{s})}+\chi_{(\mathbf{35}_{c},\mathbf{1})\oplus(\mathbf{1},\mathbf{35}_{c})}+\chi_{(\mathbf{28},\mathbf{28})}-\chi_{(\mathbf{28},\mathbf{1})\oplus(\mathbf{1},\mathbf{28})}+1+\chi_{(3)}(\chi_{(\mathbf{28},\mathbf{1})\oplus(\mathbf{1},\mathbf{28})}+3)-\chi_{(2,1)}(2\chi_{(\mathbf{28},\mathbf{1})\oplus(\mathbf{1},\mathbf{28})}-2)-\chi_{(5,1)}+\chi_{(4,2)}+\chi_{(3,3)}\bigr)q^{12}+\mathcal{O}(q^{13})$ \\ \hline
$(5,1)$ & $1-\chi_{(1,1)}q^{4}+\bigl(\chi_{\mathbf{190}}-\chi_{(2,1)}\bigr)q^{6}$ \\
 & $+\bigl(\chi_{(1)}(\chi_{\mathbf{190}}+2)-\chi_{(3,1)}\bigr)q^{8}+\chi_{\mathbf{512}}q^{9}+\mathcal{O}(q^{10})$ \\ \hline
$(5,2)$ & $1-\chi_{(1,1)}q^{4}+\bigl(\chi_{(\mathbf{45},\mathbf{1})\oplus(\mathbf{1},\mathbf{45})}-\chi_{(2,1)}\bigr)q^{6}$ \\
 & $+\bigl(\chi_{(1)}(\chi_{(\mathbf{45},\mathbf{1})\oplus(\mathbf{1},\mathbf{45})}+2)-\chi_{(3,1)}\bigr)q^{8}$ \\
 & $+\bigl(\chi_{(2)}(\chi_{(\mathbf{45},\mathbf{1})\oplus(\mathbf{1},\mathbf{45})}+2)-\chi_{(1,1)}(\chi_{(\mathbf{45},\mathbf{1})\oplus(\mathbf{1},\mathbf{45})}-2)-\chi_{(4,1)}+\chi_{(3,2)}\bigr)q^{10}$ \\
 & $+\bigl(\chi_{(\mathbf{770},\mathbf{1})\oplus(\mathbf{1},\mathbf{770})}+\chi_{(\mathbf{210},\mathbf{1})\oplus(\mathbf{1},\mathbf{210})}+\chi_{(\mathbf{54},\mathbf{1})\oplus(\mathbf{1},\mathbf{54})}+\chi_{(\mathbf{45},\mathbf{45})}+\chi_{(\mathbf{10},\mathbf{10})}-\chi_{(\mathbf{45},\mathbf{1})\oplus(\mathbf{1},\mathbf{45})}+\chi_{(3)}(\chi_{(\mathbf{45},\mathbf{1})\oplus(\mathbf{1},\mathbf{45})}+3)-\chi_{(2,1)}(2\chi_{(\mathbf{45},\mathbf{1})\oplus(\mathbf{1},\mathbf{45})}-2)-\chi_{(5,1)}+\chi_{(4,2)}+\chi_{(3,3)}\bigr)q^{12}+\mathcal{O}(q^{13})$ \\ \hline
$(5,3)$ & $1-\chi_{(1,1)}q^{4}+\bigl(\chi_{(\mathbf{45},\mathbf{1})\oplus(\mathbf{1},\mathbf{45})}-\chi_{(2,1)}\bigr)q^{6}$ \\
 & $+\bigl(\chi_{(1)}(\chi_{(\mathbf{45},\mathbf{1})\oplus(\mathbf{1},\mathbf{45})}+2)-\chi_{(3,1)}\bigr)q^{8}$ \\
 & $+\bigl(\chi_{(2)}(\chi_{(\mathbf{45},\mathbf{1})\oplus(\mathbf{1},\mathbf{45})}+2)-\chi_{(1,1)}(\chi_{(\mathbf{45},\mathbf{1})\oplus(\mathbf{1},\mathbf{45})}-2)-\chi_{(4,1)}+\chi_{(3,2)}\bigr)q^{10}$ \\
 & $+\bigl(\chi_{(\mathbf{770},\mathbf{1})\oplus(\mathbf{1},\mathbf{770})}+\chi_{(\mathbf{210},\mathbf{1})\oplus(\mathbf{1},\mathbf{210})}+\chi_{(\mathbf{54},\mathbf{1})\oplus(\mathbf{1},\mathbf{54})}+\chi_{(\mathbf{45},\mathbf{45})}-\chi_{(\mathbf{45},\mathbf{1})\oplus(\mathbf{1},\mathbf{45})}+\chi_{(3)}(\chi_{(\mathbf{45},\mathbf{1})\oplus(\mathbf{1},\mathbf{45})}+3)-\chi_{(2,1)}(2\chi_{(\mathbf{45},\mathbf{1})\oplus(\mathbf{1},\mathbf{45})}-2)-\chi_{(5,1)}+\chi_{(4,2)}+\chi_{(3,3)}\bigr)q^{12}+\mathcal{O}(q^{13})$ \\ \hline
$(6,2)$ & $1-\chi_{(1,1)}q^{4}+\bigl(\chi_{(\mathbf{66},\mathbf{1})\oplus(\mathbf{1},\mathbf{66})}-\chi_{(2,1)}\bigr)q^{6}$ \\
 & $+\bigl(\chi_{(1)}(\chi_{(\mathbf{66},\mathbf{1})\oplus(\mathbf{1},\mathbf{66})}+2)-\chi_{(3,1)}\bigr)q^{8}$ \\
 & $+\bigl(\chi_{(2)}(\chi_{(\mathbf{66},\mathbf{1})\oplus(\mathbf{1},\mathbf{66})}+2)-\chi_{(1,1)}(\chi_{(\mathbf{66},\mathbf{1})\oplus(\mathbf{1},\mathbf{66})}-2)-\chi_{(4,1)}+\chi_{(3,2)}\bigr)q^{10}$ \\
 & $+\bigl(\chi_{(\mathbf{1638},\mathbf{1})\oplus(\mathbf{1},\mathbf{1638})}+\chi_{(\mathbf{495},\mathbf{1})\oplus(\mathbf{1},\mathbf{495})}+\chi_{(\mathbf{77},\mathbf{1})\oplus(\mathbf{1},\mathbf{77})}+\chi_{(\mathbf{66},\mathbf{66})}+\chi_{(\mathbf{12},\mathbf{12})}-\chi_{(\mathbf{66},\mathbf{1})\oplus(\mathbf{1},\mathbf{66})}+\chi_{(3)}(\chi_{(\mathbf{66},\mathbf{1})\oplus(\mathbf{1},\mathbf{66})}+3)-\chi_{(2,1)}(2\chi_{(\mathbf{66},\mathbf{1})\oplus(\mathbf{1},\mathbf{66})}-2)-\chi_{(5,1)}+\chi_{(4,2)}+\chi_{(3,3)}\bigr)q^{12}+\mathcal{O}(q^{13})$ \\* \nobreakhline
\caption{The expansions of the indices $\cI^{m\,\mathrm{M5}}_{\widehat{D}_{k-2}}$ given by the formula (\ref{B_D}) in the variables (\ref{var_tab}) with $v=1$.}
\label{tab_M5_D}
\end{longtable}
}

{\renewcommand{\arraystretch}{1.0}
\setlength{\tabcolsep}{4pt}
\setlength{\LTcapwidth}{\textwidth}
\setlength{\LTpre}{6pt}\setlength{\LTpost}{-6pt}
\footnotesize
\begin{longtable}{>{\footnotesize}c>{\footnotesize\raggedright\arraybackslash}p{0.88\textwidth}}
\hline
$(k,m)$ & $\cI^{m\,\mathrm{M5}}_{\widehat{E}_k}$ \\ \hline
\endhead
$(6,1)$ & $1-\chi_{(1,1)}q^{4}+\bigl(\chi_{(\mathbf{78},\mathbf{1})\oplus(\mathbf{1},\mathbf{78})}-\chi_{(2,1)}\bigr)q^{6}$ \\
 & $+\bigl(\chi_{(1)}(\chi_{(\mathbf{78},\mathbf{1})\oplus(\mathbf{1},\mathbf{78})}+2)-\chi_{(3,1)}\bigr)q^{8}$ \\
 & $+\bigl(\chi_{(2)}(\chi_{(\mathbf{78},\mathbf{1})\oplus(\mathbf{1},\mathbf{78})}+2)-\chi_{(1,1)}(\chi_{(\mathbf{78},\mathbf{1})\oplus(\mathbf{1},\mathbf{78})}-2)-\chi_{(4,1)}+\chi_{(3,2)}\bigr)q^{10}$ \\
 & $+\bigl(\chi_{(\mathbf{2430},\mathbf{1})\oplus(\mathbf{1},\mathbf{2430})}+\chi_{(\mathbf{650},\mathbf{1})\oplus(\mathbf{1},\mathbf{650})}+\chi_{(\mathbf{78},\mathbf{78})}+\chi_{(\mathbf{27},\overline{\mathbf{27}})\oplus(\overline{\mathbf{27}},\mathbf{27})}-\chi_{(\mathbf{78},\mathbf{1})\oplus(\mathbf{1},\mathbf{78})}-1+\chi_{(3)}(\chi_{(\mathbf{78},\mathbf{1})\oplus(\mathbf{1},\mathbf{78})}+3)-\chi_{(2,1)}(2\chi_{(\mathbf{78},\mathbf{1})\oplus(\mathbf{1},\mathbf{78})}-2)-\chi_{(5,1)}+\chi_{(4,2)}+\chi_{(3,3)}\bigr)q^{12}+\mathcal{O}(q^{13})$ \\ \hline
$(6,2)$ & $1-\chi_{(1,1)}q^{4}+\bigl(\chi_{(\mathbf{78},\mathbf{1})\oplus(\mathbf{1},\mathbf{78})}-\chi_{(2,1)}\bigr)q^{6}$ \\
 & $+\bigl(\chi_{(1)}(\chi_{(\mathbf{78},\mathbf{1})\oplus(\mathbf{1},\mathbf{78})}+2)-\chi_{(3,1)}\bigr)q^{8}$ \\
 & $+\bigl(\chi_{(2)}(\chi_{(\mathbf{78},\mathbf{1})\oplus(\mathbf{1},\mathbf{78})}+2)-\chi_{(1,1)}(\chi_{(\mathbf{78},\mathbf{1})\oplus(\mathbf{1},\mathbf{78})}-2)-\chi_{(4,1)}+\chi_{(3,2)}\bigr)q^{10}$ \\
 & $+\bigl(\chi_{(\mathbf{2430},\mathbf{1})\oplus(\mathbf{1},\mathbf{2430})}+\chi_{(\mathbf{650},\mathbf{1})\oplus(\mathbf{1},\mathbf{650})}+\chi_{(\mathbf{78},\mathbf{78})}-\chi_{(\mathbf{78},\mathbf{1})\oplus(\mathbf{1},\mathbf{78})}-1+\chi_{(3)}(\chi_{(\mathbf{78},\mathbf{1})\oplus(\mathbf{1},\mathbf{78})}+3)-\chi_{(2,1)}(2\chi_{(\mathbf{78},\mathbf{1})\oplus(\mathbf{1},\mathbf{78})}-2)-\chi_{(5,1)}+\chi_{(4,2)}+\chi_{(3,3)}\bigr)q^{12}+\mathcal{O}(q^{13})$ \\ \hline
$(6,3)$ & $1-\chi_{(1,1)}q^{4}+\bigl(\chi_{(\mathbf{78},\mathbf{1})\oplus(\mathbf{1},\mathbf{78})}-\chi_{(2,1)}\bigr)q^{6}$ \\
 & $+\bigl(\chi_{(1)}(\chi_{(\mathbf{78},\mathbf{1})\oplus(\mathbf{1},\mathbf{78})}+2)-\chi_{(3,1)}\bigr)q^{8}+\mathcal{O}(q^{10})$ \\ \hline
$(7,1)$ & $1-\chi_{(1,1)}q^{4}+\bigl(\chi_{(\mathbf{133},\mathbf{1})\oplus(\mathbf{1},\mathbf{133})}-\chi_{(2,1)}\bigr)q^{6}$ \\
 & $+\bigl(\chi_{(1)}(\chi_{(\mathbf{133},\mathbf{1})\oplus(\mathbf{1},\mathbf{133})}+2)-\chi_{(3,1)}\bigr)q^{8}$ \\
 & $+\bigl(\chi_{(2)}(\chi_{(\mathbf{133},\mathbf{1})\oplus(\mathbf{1},\mathbf{133})}+2)-\chi_{(1,1)}(\chi_{(\mathbf{133},\mathbf{1})\oplus(\mathbf{1},\mathbf{133})}-2)-\chi_{(4,1)}+\chi_{(3,2)}\bigr)q^{10}$ \\
 & $+\bigl(\chi_{(\mathbf{7371},\mathbf{1})\oplus(\mathbf{1},\mathbf{7371})}+\chi_{(\mathbf{1539},\mathbf{1})\oplus(\mathbf{1},\mathbf{1539})}+\chi_{(\mathbf{133},\mathbf{133})}-\chi_{(\mathbf{133},\mathbf{1})\oplus(\mathbf{1},\mathbf{133})}-1+\chi_{(3)}(\chi_{(\mathbf{133},\mathbf{1})\oplus(\mathbf{1},\mathbf{133})}+3)-\chi_{(2,1)}(2\chi_{(\mathbf{133},\mathbf{1})\oplus(\mathbf{1},\mathbf{133})}-2)-\chi_{(5,1)}+\chi_{(4,2)}+\chi_{(3,3)}\bigr)q^{12}+\mathcal{O}(q^{13})$ \\ \hline
$(7,2)$ & $1-\chi_{(1,1)}q^{4}+\bigl(\chi_{(\mathbf{133},\mathbf{1})\oplus(\mathbf{1},\mathbf{133})}-\chi_{(2,1)}\bigr)q^{6}+\mathcal{O}(q^{8})$ \\ \hline
$(8,1)$ & $1-\chi_{(1,1)}q^{4}+\bigl(\chi_{(\mathbf{248},\mathbf{1})\oplus(\mathbf{1},\mathbf{248})}-\chi_{(2,1)}\bigr)q^{6}+\mathcal{O}(q^{8})$ \\* \nobreakhline
\caption{The expansions of the indices $\cI^{m\,\mathrm{M5}}_{\widehat{E}_k}$ given by the formula (\ref{B_E}) in the variables (\ref{var_tab}) with $v=1$.}
\label{tab_M5_E}
\end{longtable}
}

For the M5-branes on the M9-brane Table \ref{tab_M5_M9} shows the expansions for $m=1,2,3$ and that of the index (\ref{grav_M9}) of the supergravity.
They contain the index $\PE\bigl[\frac{u_1+u_2}{(1-p_1)(1-p_2)(1-p_3)}\bigr]$ of the free 6d hypermultiplet of the center of mass.
For $m=1$ the expansion is that of the index (\ref{Estring}) of the E-string theory with the free 6d tensor multiplet replaced by this hypermultiplet.
The expansions for $m=3$ and $m=\infty$ differ only by the term $\chi_5(v)q^{12}$ of the letter $h_4$, where $h_j$ are the functions (\ref{h_j}).

{\renewcommand{\arraystretch}{1.0}
\setlength{\tabcolsep}{4pt}
\setlength{\LTcapwidth}{\textwidth}
\setlength{\LTpre}{6pt}\setlength{\LTpost}{-6pt}
\footnotesize
\begin{longtable}{>{\footnotesize}c>{\footnotesize\raggedright\arraybackslash}p{0.9\textwidth}}
\hline
$m$ & $\cI^{m\,\mathrm{M5}}_{\mathrm{M9}}$ \\ \hline
\endhead
$1$ & $1+\chi_{2}(v)q^{3}+\chi_{(1)}\chi_{2}(v)q^{5}+\bigl(\chi_{\mathbf{248}}+\chi_{3}(v)\bigr)q^{6}+\chi_{(2)}\chi_{2}(v)q^{7}$ \\
 & $+\chi_{(1)}(\chi_{\mathbf{248}}+\chi_{3}(v)+2)q^{8}+\bigl(\chi_{2}(v)\chi_{\mathbf{248}}+\chi_{4}(v)+\chi_{(3)}\chi_{2}(v)\bigr)q^{9}$ \\
 & $+\bigl(\chi_{(2)}(\chi_{\mathbf{248}}+2\chi_{3}(v)+2)+2\chi_{(1,1)}\bigr)q^{10}$ \\
 & $+\bigl(\chi_{(1)}(2\chi_{2}(v)\chi_{\mathbf{248}}+\chi_{4}(v)+2\chi_{2}(v))+\chi_{(4)}\chi_{2}(v)\bigr)q^{11}$ \\
 & $+\bigl(\chi_{\mathbf{27000}}+\chi_{3}(v)\chi_{\mathbf{248}}+\chi_{5}(v)+\chi_{(3)}(\chi_{\mathbf{248}}+2\chi_{3}(v)+3)+\chi_{(2,1)}(\chi_{3}(v)+2)\bigr)q^{12}+\mathcal{O}(q^{13})$ \\ \hline
$2$ & $1+\chi_{2}(v)q^{3}+\chi_{(1)}\chi_{2}(v)q^{5}+\bigl(\chi_{\mathbf{248}}+2\chi_{3}(v)\bigr)q^{6}+\chi_{(2)}\chi_{2}(v)q^{7}$ \\
 & $+\chi_{(1)}(\chi_{\mathbf{248}}+2\chi_{3}(v)+2)q^{8}+\bigl(2\chi_{2}(v)\chi_{\mathbf{248}}+2\chi_{4}(v)+\chi_{2}(v)+\chi_{(3)}\chi_{2}(v)\bigr)q^{9}$ \\
 & $+\bigl(\chi_{(2)}(\chi_{\mathbf{248}}+3\chi_{3}(v)+2)+2\chi_{(1,1)}\bigr)q^{10}$ \\
 & $+\bigl(\chi_{(1)}(3\chi_{2}(v)\chi_{\mathbf{248}}+3\chi_{4}(v)+5\chi_{2}(v))+\chi_{(4)}\chi_{2}(v)\bigr)q^{11}$ \\
 & $+\bigl(\chi_{\mathbf{27000}}+\chi_{\mathbf{3875}}+3\chi_{3}(v)\chi_{\mathbf{248}}+\chi_{\mathbf{248}}+3\chi_{5}(v)+\chi_{3}(v)+2+\chi_{(3)}(\chi_{\mathbf{248}}+3\chi_{3}(v)+3)+\chi_{(2,1)}(\chi_{3}(v)+2)\bigr)q^{12}+\mathcal{O}(q^{13})$ \\ \hline
$3$ & $1+\chi_{2}(v)q^{3}+\chi_{(1)}\chi_{2}(v)q^{5}+\bigl(\chi_{\mathbf{248}}+2\chi_{3}(v)\bigr)q^{6}+\chi_{(2)}\chi_{2}(v)q^{7}$ \\
 & $+\chi_{(1)}(\chi_{\mathbf{248}}+2\chi_{3}(v)+2)q^{8}+\bigl(2\chi_{2}(v)\chi_{\mathbf{248}}+3\chi_{4}(v)+\chi_{2}(v)+\chi_{(3)}\chi_{2}(v)\bigr)q^{9}$ \\
 & $+\bigl(\chi_{(2)}(\chi_{\mathbf{248}}+3\chi_{3}(v)+2)+2\chi_{(1,1)}\bigr)q^{10}$ \\
 & $+\bigl(\chi_{(1)}(3\chi_{2}(v)\chi_{\mathbf{248}}+4\chi_{4}(v)+5\chi_{2}(v))+\chi_{(4)}\chi_{2}(v)\bigr)q^{11}$ \\
 & $+\bigl(\chi_{\mathbf{27000}}+\chi_{\mathbf{3875}}+4\chi_{3}(v)\chi_{\mathbf{248}}+\chi_{\mathbf{248}}+4\chi_{5}(v)+2\chi_{3}(v)+3+\chi_{(3)}(\chi_{\mathbf{248}}+3\chi_{3}(v)+3)+\chi_{(2,1)}(\chi_{3}(v)+2)\bigr)q^{12}+\mathcal{O}(q^{13})$ \\ \hline
$\infty$ & $1+\chi_{2}(v)q^{3}+\chi_{(1)}\chi_{2}(v)q^{5}+\bigl(\chi_{\mathbf{248}}+2\chi_{3}(v)\bigr)q^{6}+\chi_{(2)}\chi_{2}(v)q^{7}$ \\
 & $+\chi_{(1)}(\chi_{\mathbf{248}}+2\chi_{3}(v)+2)q^{8}+\bigl(2\chi_{2}(v)\chi_{\mathbf{248}}+3\chi_{4}(v)+\chi_{2}(v)+\chi_{(3)}\chi_{2}(v)\bigr)q^{9}$ \\
 & $+\bigl(\chi_{(2)}(\chi_{\mathbf{248}}+3\chi_{3}(v)+2)+2\chi_{(1,1)}\bigr)q^{10}$ \\
 & $+\bigl(\chi_{(1)}(3\chi_{2}(v)\chi_{\mathbf{248}}+4\chi_{4}(v)+5\chi_{2}(v))+\chi_{(4)}\chi_{2}(v)\bigr)q^{11}$ \\
 & $+\bigl(\chi_{\mathbf{27000}}+\chi_{\mathbf{3875}}+4\chi_{3}(v)\chi_{\mathbf{248}}+\chi_{\mathbf{248}}+5\chi_{5}(v)+2\chi_{3}(v)+3+\chi_{(3)}(\chi_{\mathbf{248}}+3\chi_{3}(v)+3)+\chi_{(2,1)}(\chi_{3}(v)+2)\bigr)q^{12}+\mathcal{O}(q^{13})$ \\* \nobreakhline
\caption{The expansions of the indices $\cI^{m\,\mathrm{M5}}_{\mathrm{M9}}$ given by the function (\ref{M9_letters}) with the letters (\ref{M9_letters_2}) of the degree $12$ for $m=1,2,3$ and of the index (\ref{grav_M9}) in the variables (\ref{var_tab}).}
\label{tab_M5_M9}
\end{longtable}
}

For the intersections of the M9-brane and $\mathbb{C}^2/\mathbb{Z}_k$ with even $k$ Table \ref{tab_M5_M9Z} shows the expansions of the functions (\ref{M9Z2_PE}) and (\ref{SO4N16_PE}) through $q^{11}$.
They are labeled by $(\mathbb{Z}_k,n,m)$ with $n=4$ for $k=4,6$.
We use the characters (\ref{chi_rho_16})--(\ref{G2_14}) with $\chi_{\mathbf{j}}(v)=\chi_j(v)$ and $\chi_{\mathbf{j}}(\alpha)=\chi_j(\alpha)$.
The characters $\chi_{\mathbf{276}}$ and $\chi_{\mathbf{378}}$ are given by the relation (\ref{SO4N16_adj}) for $k=4,6$.
For $n=4$ and $m=1$ the expansion is that of the index (\ref{SO4k}) for $k=5$ without the free tensor multiplet.

{\renewcommand{\arraystretch}{1.0}
\setlength{\tabcolsep}{4pt}
\setlength{\LTcapwidth}{\textwidth}
\setlength{\LTpre}{6pt}\setlength{\LTpost}{-6pt}
\footnotesize
\begin{longtable}{>{\footnotesize}c>{\footnotesize\raggedright\arraybackslash}p{0.84\textwidth}}
\hline
$(\mathbb{Z}_k,n,m)$ & $\cI^{m\,\mathrm{M5}}_{\mathrm{M9},\mathbb{Z}_2,n}$ and $\cI^{1\,\mathrm{M5}}_{\mathrm{M9},\mathbb{Z}_k,4}$ \\ \hline
\endhead
$(\mathbb{Z}_2,4,1)$ & $1+\chi_{\mathbf{190}}q^{6}+\chi_{(1)}(\chi_{\mathbf{190}}+1)q^{8}+\chi_{\mathbf{512}}q^{9}$ \\
 & $+\bigl(\chi_{(2)}(\chi_{\mathbf{190}}+1)+\chi_{(1,1)}\bigr)q^{10}+\chi_{(1)}\chi_{\mathbf{512}}q^{11}+\mathcal{O}(q^{12})$ \\ \hline
$(\mathbb{Z}_2,4,2)$ & $1+\bigl(\chi^{\rho_{\infty}}_{\mathbf{120}}+\chi_{3}(v)+\chi_{3}(\alpha)\bigr)q^{6}+\chi_{(1)}(\chi^{\rho_{\infty}}_{\mathbf{120}}+\chi_{3}(v)+\chi_{3}(\alpha)+1)q^{8}$ \\
 & $+\bigl(\chi_{2}(v)\chi^{\rho_{\infty}}_{\mathbf{128}}+\chi_{3}(v)\chi^{\rho_{\infty}}_{\mathbf{16}}\chi_{2}(\alpha)\bigr)q^{9}$ \\
 & $+\bigl(\chi_{(2)}(\chi^{\rho_{\infty}}_{\mathbf{120}}+\chi_{3}(v)+\chi_{3}(\alpha)+1)+\chi_{(1,1)}\bigr)q^{10}$ \\
 & $+\chi_{(1)}(\chi_{2}(v)\chi^{\rho_{\infty}}_{\mathbf{128}}+\chi_{3}(v)\chi^{\rho_{\infty}}_{\mathbf{16}}\chi_{2}(\alpha))q^{11}+\mathcal{O}(q^{12})$ \\ \hline
$(\mathbb{Z}_2,2,2)$ & $1+\bigl(\chi_{\mathbf{133}}+\chi_{\mathbf{21}}\bigr)q^{6}+\chi_{(1)}(\chi_{\mathbf{133}}+\chi_{\mathbf{21}}+1)q^{8}$ \\
 & $+\chi_{\mathbf{56}}\chi_{\mathbf{8}}q^{9}+\bigl(\chi_{(2)}(\chi_{\mathbf{133}}+\chi_{\mathbf{21}}+1)+\chi_{(1,1)}\bigr)q^{10}$ \\
 & $+\chi_{(1)}\chi_{\mathbf{56}}\chi_{\mathbf{8}}q^{11}+\mathcal{O}(q^{12})$ \\ \hline
$(\mathbb{Z}_2,0,3)$ & $1+\bigl(\chi_{\mathbf{248}}+\chi_{\mathbf{14}}\bigr)q^{6}+\chi_{(1)}(\chi_{\mathbf{248}}+\chi_{\mathbf{14}}+1)q^{8}$ \\
 & $+\bigl(\chi_{(2)}(\chi_{\mathbf{248}}+\chi_{\mathbf{14}}+1)+\chi_{(1,1)}\bigr)q^{10}+\mathcal{O}(q^{12})$ \\ \hline
$(\mathbb{Z}_4,4,1)$ & $1+\chi_{\mathbf{276}}q^{6}+\chi_{(1)}(\chi_{\mathbf{276}}+1)q^{8}+\bigl(\chi_{(2)}(\chi_{\mathbf{276}}+1)+\chi_{(1,1)}\bigr)q^{10}+\mathcal{O}(q^{12})$ \\ \hline
$(\mathbb{Z}_6,4,1)$ & $1+\chi_{\mathbf{378}}q^{6}+\chi_{(1)}(\chi_{\mathbf{378}}+1)q^{8}+\bigl(\chi_{(2)}(\chi_{\mathbf{378}}+1)+\chi_{(1,1)}\bigr)q^{10}+\mathcal{O}(q^{12})$ \\* \nobreakhline
\caption{The expansions of the indices $\cI^{m\,\mathrm{M5}}_{\mathrm{M9},\mathbb{Z}_2,n}$ and $\cI^{1\,\mathrm{M5}}_{\mathrm{M9},\mathbb{Z}_k,4}$ given by the functions (\ref{M9Z2_PE}) and (\ref{SO4N16_PE}) in the variables (\ref{var_tab}).}
\label{tab_M5_M9Z}
\end{longtable}
}

\subsection{M2-brane indices}
\label{app_tests_M2}
Table \ref{tab_tests_M2} lists the tests of the formulas for the indices of the M2-branes.
The total degree is the total power of $x_1$, $x_2$, $x_3$ and $x_4$ above that of the leading term.
We give the expansions of the indices in Appendix \ref{app_tests_M2_exp}.

{\footnotesize
\renewcommand{\arraystretch}{1.2}
\setlength{\tabcolsep}{4pt}
\setlength{\LTcapwidth}{\textwidth}
\setlength{\LTpre}{6pt}\setlength{\LTpost}{-6pt}
\begin{longtable}{>{\raggedright\arraybackslash}p{3.3cm}|>{\raggedright\arraybackslash}p{4.4cm}|>{\raggedright\arraybackslash}p{6.5cm}}
formula & compared with & range \\ \hline
\endhead
\multicolumn{3}{l}{$\mathbb{C}^2/\mathbb{Z}_k$} \\* \nobreakhline
ABJM theory (\ref{ABJM_Zk}) & ADHM theory (\ref{ADHM_Zk}) & total degrees $8$ for $N=1$ with $k\le5$, $7$, $5$, $5$, $4$ for $N=2$ with $k=2,\cdots,5$ and $5$, $3$ for $N=3$ with $k=2,3$ \\
large $N$ limits (\ref{largeN_Zk}) & ADHM theory (\ref{ADHM_Zk}) with one eigenvalue at the south pole or one at each pole & total degrees $N-1$ and $N-2$ for $N\le6$ with $k=2$ \\ \hline
\multicolumn{3}{l}{M9-brane and its intersections with $\mathbb{C}^2/\mathbb{Z}_k$} \\* \nobreakhline
half-indices (\ref{ADHM_M9_flat}), (\ref{ADHM_M9}) & half-indices (\ref{M9_half}), (\ref{M2_refl_M9}) & numerical values for $N=2,3$ with $k\le4$ \\ \hline
\multicolumn{3}{l}{$(\mathbb{C}^2\times\mathbb{R})/\mathbb{Z}_{2k}$} \\* \nobreakhline
ADHM theory (\ref{ADHM_refl}) & ABJM theory (\ref{M2_refl_X}) & total powers of $x_1$, $x_2$, $x_3$ through $16$ for $N=2$ with $k\le4$ and at least $10$ for $N=3$ with $k\le3$ (for $k=3$ in the terms with $\alpha_0^2\alpha_1$ and $\alpha_0\alpha_1\alpha_2$) \\
both formulas for $k=1$ & $S^1\times\mathbb{RP}^2$ in \cite{Okazaki:2026gwj} & total degree $6$ for $N\le4$ \\* \nobreakhline
\caption{The tests of the formulas for the M2-brane indices.}
\label{tab_tests_M2}
\end{longtable}
}

\subsubsection{\texorpdfstring{$\mathbb{C}^2/\mathbb{Z}_k$}{C2/Zk}}
\label{app_tests_M2_Zk}
For $N=3$ with $k=2,3$ and for $N=4$ with $k=2$ we have also compared the formulas (\ref{ABJM_Zk}) and (\ref{ADHM_Zk}) at the total degree $5$ in terms to which the configurations with $\varphi^{(12)}=-1$ contribute.
Without this sign the two formulas would differ at this degree.

\subsubsection{M9-brane}
\label{app_tests_M2_M9}
The terms of $\Lambda^2$ in the exponent of the function (\ref{Xi_M9}) test the relation (\ref{E8_levelN}) at the level two.
The characters at this level are
\begin{align}
\label{E8_level2}
\chi^{\widehat{\mathfrak{e}}_8}_{2,\mathbf{1}}(q)&=1+\chi^{\mathfrak{e}_8}_{\mathbf{248}}\,q+\mathcal{O}(q^2),
\nonumber\\
\chi^{\widehat{\mathfrak{e}}_8}_{2,\mathbf{248}}(q)&=\chi^{\mathfrak{e}_8}_{\mathbf{248}}+\bigl(\chi^{\mathfrak{e}_8}_{\mathbf{30380}}+\chi^{\mathfrak{e}_8}_{\mathbf{3875}}+\chi^{\mathfrak{e}_8}_{\mathbf{248}}+1\bigr)q+\mathcal{O}(q^2),
\nonumber\\
\chi^{\widehat{\mathfrak{e}}_8}_{2,\mathbf{3875}}(q)&=\chi^{\mathfrak{e}_8}_{\mathbf{3875}}+\bigl(\chi^{\mathfrak{e}_8}_{\mathbf{147250}}+\chi^{\mathfrak{e}_8}_{\mathbf{30380}}+\chi^{\mathfrak{e}_8}_{\mathbf{3875}}+\chi^{\mathfrak{e}_8}_{\mathbf{248}}\bigr)q+\mathcal{O}(q^2).
\end{align}
The terms of the order $\Lambda^2q^2$ fix the leading coefficients of these characters.
These coefficients determine the terms in $\mathbf{147250}$ and $\mathbf{30380}$ of the order $\Lambda^2q^3$, in agreement with the letters (\ref{M9_letters_3}).
The terms of the order $\Lambda^3q^3$ contain only the five representations $\mathcal{R}$ at the level three.

\subsubsection{Orbifolds with a reflection}
\label{app_tests_M2_refl}
The sign (\ref{sign_refl}) and the factors $(-1)^{n_i}$ of the formula (\ref{M2_refl_X}) contribute from $N=3$.
Without them the indices for $N=3$ would not be symmetric in $x_1$, $x_2$ and $x_3$.
The formula (\ref{M2_refl_X}) would also differ from the formula (\ref{ADHM_refl}).

\subsubsection{Expansions of the indices}
\label{app_tests_M2_exp}
Tables \ref{tab_M2_Z2}--\ref{tab_M2_M9Z} show the expansions of the indices in terms of the characters.
We set $x_a=q^{\frac14}\mathsf{x}_a$ with $q=x_1x_2x_3x_4$, as for the variables $\xi_a$ of \cite{Okazaki:2026gwj}.
Then $\mathsf{x}_1\mathsf{x}_2\mathsf{x}_3\mathsf{x}_4=1$, and the terms of degree $n$ in $x_a$ are those of $q^{n/4}$.
This $q$ is the fugacity $u_1$ of the identification (\ref{var_M2}) and differs from $q$ in the variables (\ref{var_tab}).

For $\mathbb{C}^2/\mathbb{Z}_2$ and $\mathbb{C}^2/\mathbb{Z}_3$ Tables \ref{tab_M2_Z2} and \ref{tab_M2_Z3} show the expansions of the indices $\cI^{N\,\mathrm{M2}}_{\mathbb{Z}_k}$.
We write the coefficients in terms of $\mathsf{x}_4$, the Schur polynomials $s_{\lambda}$ of $\mathsf{x}_1$, $\mathsf{x}_2$ and $\mathsf{x}_3$, e.g.~$s_{1}=\mathsf{x}_1+\mathsf{x}_2+\mathsf{x}_3$, $s_{11}=\mathsf{x}_1\mathsf{x}_2+\mathsf{x}_1\mathsf{x}_3+\mathsf{x}_2\mathsf{x}_3$ and $s_{111}=\mathsf{x}_1\mathsf{x}_2\mathsf{x}_3$, and the characters of $SU(k)_a\times SU(k)_b$.
For $k=2$ these are $\chi_{i,j}=\chi_i(\alpha)\chi_j(\beta)$.
For $k=3$ we write $\chi_{(\mathcal{R},\mathcal{R}')}=\chi_{\mathcal{R}}(\alpha)\chi_{\mathcal{R}'}(\beta)$ for the representations $\mathcal{R}$ and $\mathcal{R}'$ of $SU(3)$.
The coefficient of $q^{n/4}$ is written as the homogeneous polynomial of the degree $n$ in $\mathsf{x}_a$ given by the terms of the degree $n$ in $x_a$, before imposing $\mathsf{x}_1\mathsf{x}_2\mathsf{x}_3\mathsf{x}_4=1$.
Only the powers of $\mathsf{x}_4$ which are multiples of $k$ appear, since the power of $x_4$ is the charge under $\mathbb{Z}_k$.
The leading terms are the characters of $\mathrm{Sym}^N(\bar{\mathbf{k}},\mathbf{k})$, e.g.~$\chi_{3,3}+\chi_{1,1}$ for $k=N=2$.
The terms without $\mathsf{x}_4$ are those of the limit (\ref{GC_Zk_x4zero}).
For $N=k$ the first term with $\mathsf{x}_4$ is $\mathsf{x}_4^kq^{k/4}$.
This is the first term of $k$ M2-branes away from $z_4=0$ in the function (\ref{GC_Zk}).

{\renewcommand{\arraystretch}{1.0}
\setlength{\tabcolsep}{4pt}
\setlength{\LTcapwidth}{\textwidth}
\setlength{\LTpre}{6pt}\setlength{\LTpost}{-6pt}
\footnotesize
\begin{longtable}{>{\footnotesize}c>{\footnotesize\raggedright\arraybackslash}p{0.9\textwidth}}
\hline
$N$ & $\cI^{N\,\mathrm{M2}}_{\mathbb{Z}_2}$ \\ \hline
\endhead
$1$ & $\chi_{2,2}\bigl(1+s_{1}q^{1/4}+s_{2}q^{1/2}+(s_{3}-s_{111})q^{3/4}+(s_{4}-s_{211})q$ \\
 & $+(s_{5}-s_{311}+\mathsf{x}_4^{2}s_{111})q^{5/4}+(s_{6}-s_{411}+\mathsf{x}_4^{2}s_{211})q^{3/2}\bigr)+\mathcal{O}(q^{7/4})$ \\ \hline
$2$ & $\chi_{3,3}+\chi_{1,1}+(\chi_{3,3}+\chi_{3,1}+\chi_{1,3}+\chi_{1,1})s_{1}q^{1/4}$ \\
 & $+\bigl((2\chi_{3,3}+\chi_{3,1}+\chi_{1,3}+2\chi_{1,1})s_{2}+(\chi_{3,1}+\chi_{1,3})s_{11}+\chi_{1,1}\mathsf{x}_4^{2}\bigr)q^{1/2}$ \\
 & $+\bigl((2\chi_{3,3}+2\chi_{3,1}+2\chi_{1,3}+2\chi_{1,1})s_{3}+(\chi_{3,3}+\chi_{3,1}+\chi_{1,3}+\chi_{1,1})s_{21}-(\chi_{3,3}+\chi_{3,1}+\chi_{1,3}+\chi_{1,1})s_{111}+\chi_{1,1}\mathsf{x}_4^{2}s_{1}\bigr)q^{3/4}$ \\
 & $+\bigl((3\chi_{3,3}+2\chi_{3,1}+2\chi_{1,3}+3\chi_{1,1})s_{4}+(\chi_{3,3}+2\chi_{3,1}+2\chi_{1,3}+\chi_{1,1})s_{31}+(\chi_{3,3}+\chi_{1,1})s_{22}-(2\chi_{3,3}+2\chi_{3,1}+2\chi_{1,3}+2\chi_{1,1})s_{211}+\chi_{1,1}\mathsf{x}_4^{2}s_{2}-\chi_{1,1}\mathsf{x}_4^{2}s_{11}+\chi_{1,1}\mathsf{x}_4^{4}\bigr)q$ \\
 & $+\bigl((3\chi_{3,3}+3\chi_{3,1}+3\chi_{1,3}+3\chi_{1,1})s_{5}+(2\chi_{3,3}+2\chi_{3,1}+2\chi_{1,3}+2\chi_{1,1})s_{41}+(\chi_{3,3}+\chi_{3,1}+\chi_{1,3}+\chi_{1,1})s_{32}-(3\chi_{3,3}+3\chi_{3,1}+3\chi_{1,3}+3\chi_{1,1})s_{311}-(\chi_{3,3}+\chi_{3,1}+\chi_{1,3}+\chi_{1,1})s_{221}+\chi_{1,1}\mathsf{x}_4^{2}s_{3}-\chi_{1,1}\mathsf{x}_4^{2}s_{21}+(\chi_{3,3}-\chi_{1,1})\mathsf{x}_4^{2}s_{111}+\chi_{1,1}\mathsf{x}_4^{4}s_{1}\bigr)q^{5/4}$ \\
 & $+\bigl((4\chi_{3,3}+3\chi_{3,1}+3\chi_{1,3}+4\chi_{1,1})s_{6}+(2\chi_{3,3}+3\chi_{3,1}+3\chi_{1,3}+2\chi_{1,1})s_{51}+(2\chi_{3,3}+\chi_{3,1}+\chi_{1,3}+2\chi_{1,1})s_{42}-(4\chi_{3,3}+4\chi_{3,1}+4\chi_{1,3}+4\chi_{1,1})s_{411}+(\chi_{3,1}+\chi_{1,3})s_{33}-(2\chi_{3,3}+2\chi_{3,1}+2\chi_{1,3}+2\chi_{1,1})s_{321}+(\chi_{3,1}+\chi_{1,3})s_{222}+\chi_{1,1}\mathsf{x}_4^{2}s_{4}-\chi_{1,1}\mathsf{x}_4^{2}s_{31}+(2\chi_{3,3}+\chi_{3,1}+\chi_{1,3}+\chi_{1,1})\mathsf{x}_4^{2}s_{211}+\chi_{1,1}\mathsf{x}_4^{4}s_{2}-\chi_{1,1}\mathsf{x}_4^{4}s_{11}+\chi_{1,1}\mathsf{x}_4^{6}\bigr)q^{3/2}+\mathcal{O}(q^{7/4})$ \\* \nobreakhline
\caption{The indices $\cI^{N\,\mathrm{M2}}_{\mathbb{Z}_2}$ of $N$ M2-branes on $S^1\times S^2/\mathbb{Z}_2$ for $N=1,2$ given by the grand canonical index (\ref{GC_Zk}), which agrees with the formula (\ref{ADHM_Zk}) at these orders, in the variables $x_a=q^{\frac14}\mathsf{x}_a$ with $q=x_1x_2x_3x_4$, where $\chi_{i,j}=\chi_i(\alpha)\chi_j(\beta)$.}
\label{tab_M2_Z2}
\end{longtable}
}

{\renewcommand{\arraystretch}{1.0}
\setlength{\tabcolsep}{4pt}
\setlength{\LTcapwidth}{\textwidth}
\setlength{\LTpre}{6pt}\setlength{\LTpost}{-6pt}
\footnotesize
\begin{longtable}{>{\footnotesize}c>{\footnotesize\raggedright\arraybackslash}p{0.9\textwidth}}
\hline
$N$ & $\cI^{N\,\mathrm{M2}}_{\mathbb{Z}_3}$ \\ \hline
\endhead
$1$ & $\chi_{(\bar{\mathbf{3}},\mathbf{3})}\bigl(1+s_{1}q^{1/4}+s_{2}q^{1/2}+\bigl(s_{3}-s_{111}\bigr)q^{3/4}+\bigl(s_{4}-s_{211}\bigr)q+\bigl(s_{5}-s_{311}\bigr)q^{5/4}\bigr)+\mathcal{O}(q^{3/2})$ \\ \hline
$2$ & $\chi_{(\bar{\mathbf{6}},\mathbf{6})}+\chi_{(\mathbf{3},\bar{\mathbf{3}})}+(\chi_{(\bar{\mathbf{6}},\mathbf{6})}+\chi_{(\bar{\mathbf{6}},\bar{\mathbf{3}})}+\chi_{(\mathbf{3},\mathbf{6})}+\chi_{(\mathbf{3},\bar{\mathbf{3}})})s_{1}q^{1/4}$ \\
 & $+\bigl((2\chi_{(\bar{\mathbf{6}},\mathbf{6})}+\chi_{(\bar{\mathbf{6}},\bar{\mathbf{3}})}+\chi_{(\mathbf{3},\mathbf{6})}+2\chi_{(\mathbf{3},\bar{\mathbf{3}})})s_{2}+(\chi_{(\bar{\mathbf{6}},\bar{\mathbf{3}})}+\chi_{(\mathbf{3},\mathbf{6})})s_{11}\bigr)q^{1/2}$ \\
 & $+\bigl((2\chi_{(\bar{\mathbf{6}},\mathbf{6})}+2\chi_{(\bar{\mathbf{6}},\bar{\mathbf{3}})}+2\chi_{(\mathbf{3},\mathbf{6})}+2\chi_{(\mathbf{3},\bar{\mathbf{3}})})s_{3}+(\chi_{(\bar{\mathbf{6}},\mathbf{6})}+\chi_{(\bar{\mathbf{6}},\bar{\mathbf{3}})}+\chi_{(\mathbf{3},\mathbf{6})}+\chi_{(\mathbf{3},\bar{\mathbf{3}})})s_{21}-(\chi_{(\bar{\mathbf{6}},\mathbf{6})}+\chi_{(\bar{\mathbf{6}},\bar{\mathbf{3}})}+\chi_{(\mathbf{3},\mathbf{6})}+\chi_{(\mathbf{3},\bar{\mathbf{3}})})s_{111}\bigr)q^{3/4}$ \\
 & $+\bigl((3\chi_{(\bar{\mathbf{6}},\mathbf{6})}+2\chi_{(\bar{\mathbf{6}},\bar{\mathbf{3}})}+2\chi_{(\mathbf{3},\mathbf{6})}+3\chi_{(\mathbf{3},\bar{\mathbf{3}})})s_{4}+(\chi_{(\bar{\mathbf{6}},\mathbf{6})}+2\chi_{(\bar{\mathbf{6}},\bar{\mathbf{3}})}+2\chi_{(\mathbf{3},\mathbf{6})}+\chi_{(\mathbf{3},\bar{\mathbf{3}})})s_{31}+(\chi_{(\bar{\mathbf{6}},\mathbf{6})}+\chi_{(\mathbf{3},\bar{\mathbf{3}})})s_{22}-(2\chi_{(\bar{\mathbf{6}},\mathbf{6})}+2\chi_{(\bar{\mathbf{6}},\bar{\mathbf{3}})}+2\chi_{(\mathbf{3},\mathbf{6})}+2\chi_{(\mathbf{3},\bar{\mathbf{3}})})s_{211}\bigr)q+\mathcal{O}(q^{5/4})$ \\ \hline
$3$ & $\chi_{(\overline{\mathbf{10}},\mathbf{10})}+\chi_{(\mathbf{8},\mathbf{8})}+1$ \\
 & $+(\chi_{(\overline{\mathbf{10}},\mathbf{10})}+\chi_{(\overline{\mathbf{10}},\mathbf{8})}+\chi_{(\mathbf{8},\mathbf{10})}+2\chi_{(\mathbf{8},\mathbf{8})}+\chi_{(\mathbf{8},\mathbf{1})}+\chi_{(\mathbf{1},\mathbf{8})}+1)s_{1}q^{1/4}$ \\
 & $+\bigl((2\chi_{(\overline{\mathbf{10}},\mathbf{10})}+2\chi_{(\overline{\mathbf{10}},\mathbf{8})}+2\chi_{(\mathbf{8},\mathbf{10})}+4\chi_{(\mathbf{8},\mathbf{8})}+2\chi_{(\mathbf{8},\mathbf{1})}+2\chi_{(\mathbf{1},\mathbf{8})}+2)s_{2}+(\chi_{(\overline{\mathbf{10}},\mathbf{8})}+\chi_{(\overline{\mathbf{10}},\mathbf{1})}+\chi_{(\mathbf{8},\mathbf{10})}+2\chi_{(\mathbf{8},\mathbf{8})}+\chi_{(\mathbf{8},\mathbf{1})}+\chi_{(\mathbf{1},\mathbf{10})}+\chi_{(\mathbf{1},\mathbf{8})})s_{11}\bigr)q^{1/2}$ \\
 & $+\bigl((3\chi_{(\overline{\mathbf{10}},\mathbf{10})}+3\chi_{(\overline{\mathbf{10}},\mathbf{8})}+\chi_{(\overline{\mathbf{10}},\mathbf{1})}+3\chi_{(\mathbf{8},\mathbf{10})}+7\chi_{(\mathbf{8},\mathbf{8})}+3\chi_{(\mathbf{8},\mathbf{1})}+\chi_{(\mathbf{1},\mathbf{10})}+3\chi_{(\mathbf{1},\mathbf{8})}+3)s_{3}+(\chi_{(\overline{\mathbf{10}},\mathbf{10})}+3\chi_{(\overline{\mathbf{10}},\mathbf{8})}+\chi_{(\overline{\mathbf{10}},\mathbf{1})}+3\chi_{(\mathbf{8},\mathbf{10})}+5\chi_{(\mathbf{8},\mathbf{8})}+3\chi_{(\mathbf{8},\mathbf{1})}+\chi_{(\mathbf{1},\mathbf{10})}+3\chi_{(\mathbf{1},\mathbf{8})}+1)s_{21}-(\chi_{(\overline{\mathbf{10}},\mathbf{10})}+\chi_{(\overline{\mathbf{10}},\mathbf{8})}-\chi_{(\overline{\mathbf{10}},\mathbf{1})}+\chi_{(\mathbf{8},\mathbf{10})}+\chi_{(\mathbf{8},\mathbf{8})}+\chi_{(\mathbf{8},\mathbf{1})}-\chi_{(\mathbf{1},\mathbf{10})}+\chi_{(\mathbf{1},\mathbf{8})}+1)s_{111}+\mathsf{x}_4^{3}\bigr)q^{3/4}+\mathcal{O}(q)$ \\* \nobreakhline
\caption{The indices $\cI^{N\,\mathrm{M2}}_{\mathbb{Z}_3}$ of $N$ M2-branes on $S^1\times S^2/\mathbb{Z}_3$ for $N=1,2,3$ given by the grand canonical index (\ref{GC_Zk}), which agrees with the formula (\ref{ADHM_Zk}) at these orders, in the variables $x_a=q^{\frac14}\mathsf{x}_a$ with $q=x_1x_2x_3x_4$, where $\chi_{(\mathcal{R},\mathcal{R}')}=\chi_{\mathcal{R}}(\alpha)\chi_{\mathcal{R}'}(\beta)$.}
\label{tab_M2_Z3}
\end{longtable}
}

For the M9-brane Table \ref{tab_M2_M9} shows the expansions of the half-indices $\II^{N\,\mathrm{M2}}_{\mathrm{M9}}$ for $N=1,2,3$.
They follow from the function (\ref{Xi_M9}) and agree with the formula (\ref{M9_half}).
The half-indices are symmetric in the four fugacities $x_a$.
Hence we write the coefficients in terms of the characters of $E_8$ and the characters $\chi^{\mathfrak{su}(4)}_{\lambda}$ of the representations with the Young diagrams $\lambda$, i.e.~the Schur polynomials of $\mathsf{x}_1,\cdots,\mathsf{x}_4$.
For example, we have $\chi^{\mathfrak{su}(4)}_{(1)}=\sum_a\mathsf{x}_a$ and $\chi^{\mathfrak{su}(4)}_{(1,1)}=\sum_{a<b}\mathsf{x}_a\mathsf{x}_b$.
We omit the superscripts of the characters in the table.
The term $\chi_{\mathbf{248}}q$ is the contribution of the currents of $E_8$ on the boundary.
Below the order $q^2$ the half-indices are those of the symmetric products of $N$ copies of the theory of a single M2-brane.
The terms of $\Lambda^2$ in the exponent of the function (\ref{Xi_M9}) contribute from this order.

{\renewcommand{\arraystretch}{1.0}
\setlength{\tabcolsep}{4pt}
\setlength{\LTcapwidth}{\textwidth}
\setlength{\LTpre}{6pt}\setlength{\LTpost}{-6pt}
\footnotesize
\begin{longtable}{>{\footnotesize}c>{\footnotesize\raggedright\arraybackslash}p{0.9\textwidth}}
\hline
$N$ & $\II^{N\,\mathrm{M2}}_{\mathrm{M9}}$ \\ \hline
\endhead
$1$ & $1+\chi_{(1)}q^{1/4}+\chi_{(2)}q^{1/2}+\chi_{(3)}q^{3/4}+\bigl(\chi_{\mathbf{248}}+\chi_{(4)}\bigr)q+\bigl(\chi_{\mathbf{248}}\chi_{(1)}+\chi_{(5)}+\chi_{(1)}\bigr)q^{5/4}$ \\
 & $+\bigl(\chi_{\mathbf{248}}\chi_{(2)}+\chi_{(6)}+\chi_{(2)}+\chi_{(1,1)}\bigr)q^{3/2}+\bigl(\chi_{\mathbf{248}}\chi_{(3)}+\chi_{(7)}+\chi_{(3)}+\chi_{(2,1)}\bigr)q^{7/4}+\bigl(\chi_{\mathbf{3875}}+\chi_{\mathbf{248}}(\chi_{(4)}+1)+\chi_{(8)}+\chi_{(4)}+\chi_{(3,1)}+1\bigr)q^{2}+\mathcal{O}(q^{9/4})$ \\ \hline
$2$ & $1+\chi_{(1)}q^{1/4}+2\chi_{(2)}q^{1/2}+\bigl(2\chi_{(3)}+\chi_{(2,1)}\bigr)q^{3/4}+\bigl(\chi_{\mathbf{248}}+3\chi_{(4)}+\chi_{(3,1)}+\chi_{(2,2)}\bigr)q$ \\
 & $+\bigl(2\chi_{\mathbf{248}}\chi_{(1)}+3\chi_{(5)}+2\chi_{(4,1)}+\chi_{(3,2)}+\chi_{(1)}\bigr)q^{5/4}+\bigl(\chi_{\mathbf{248}}(3\chi_{(2)}+\chi_{(1,1)})+4\chi_{(6)}+2\chi_{(5,1)}+2\chi_{(4,2)}+2\chi_{(2)}+2\chi_{(1,1)}\bigr)q^{3/2}$ \\
 & $+\bigl(\chi_{\mathbf{248}}(4\chi_{(3)}+2\chi_{(2,1)})+4\chi_{(7)}+3\chi_{(6,1)}+2\chi_{(5,2)}+\chi_{(4,3)}+3\chi_{(3)}+4\chi_{(2,1)}+\chi_{(1,1,1)}\bigr)q^{7/4}$ \\
 & $+\bigl(\chi_{\mathbf{27000}}+\chi_{\mathbf{3875}}+\chi_{\mathbf{248}}(5\chi_{(4)}+3\chi_{(3,1)}+\chi_{(2,2)}+1)+5\chi_{(8)}+3\chi_{(7,1)}+3\chi_{(6,2)}+\chi_{(5,3)}+\chi_{(4,4)}+4\chi_{(4)}+6\chi_{(3,1)}+2\chi_{(2,2)}+2\chi_{(2,1,1)}+1\bigr)q^{2}+\mathcal{O}(q^{9/4})$ \\ \hline
$3$ & $1+\chi_{(1)}q^{1/4}+2\chi_{(2)}q^{1/2}+\bigl(3\chi_{(3)}+\chi_{(2,1)}\bigr)q^{3/4}+\bigl(\chi_{\mathbf{248}}+4\chi_{(4)}+2\chi_{(3,1)}+2\chi_{(2,2)}\bigr)q$ \\
 & $+\bigl(2\chi_{\mathbf{248}}\chi_{(1)}+5\chi_{(5)}+4\chi_{(4,1)}+3\chi_{(3,2)}+\chi_{(2,2,1)}+\chi_{(1)}\bigr)q^{5/4}$ \\
 & $+\bigl(\chi_{\mathbf{248}}(4\chi_{(2)}+\chi_{(1,1)})+7\chi_{(6)}+5\chi_{(5,1)}+6\chi_{(4,2)}+\chi_{(4,1,1)}+\chi_{(3,3)}+\chi_{(3,2,1)}+\chi_{(2,2,2)}+2\chi_{(2)}+2\chi_{(1,1)}\bigr)q^{3/2}$ \\
 & $+\bigl(\chi_{\mathbf{248}}(6\chi_{(3)}+4\chi_{(2,1)})+8\chi_{(7)}+8\chi_{(6,1)}+8\chi_{(5,2)}+\chi_{(5,1,1)}+4\chi_{(4,3)}+3\chi_{(4,2,1)}+\chi_{(3,2,2)}+4\chi_{(3)}+5\chi_{(2,1)}+\chi_{(1,1,1)}\bigr)q^{7/4}$ \\
 & $+\bigl(\chi_{\mathbf{27000}}+\chi_{\mathbf{3875}}+\chi_{\mathbf{248}}(9\chi_{(4)}+7\chi_{(3,1)}+4\chi_{(2,2)}+\chi_{(2,1,1)}+1)+10\chi_{(8)}+10\chi_{(7,1)}+12\chi_{(6,2)}+2\chi_{(6,1,1)}+6\chi_{(5,3)}+4\chi_{(5,2,1)}+4\chi_{(4,4)}+2\chi_{(4,3,1)}+2\chi_{(4,2,2)}+6\chi_{(4)}+10\chi_{(3,1)}+4\chi_{(2,2)}+4\chi_{(2,1,1)}+1\bigr)q^{2}+\mathcal{O}(q^{9/4})$ \\* \nobreakhline
\caption{The half-indices $\II^{N\,\mathrm{M2}}_{\mathrm{M9}}$ of $N$ M2-branes ending on the M9-brane for $N=1,2,3$ given by the function (\ref{Xi_M9}) in the variables $x_a=q^{\frac14}\mathsf{x}_a$ with $q=x_1x_2x_3x_4$.}
\label{tab_M2_M9}
\end{longtable}
}

For the intersections of the M9-brane and $\mathbb{C}^2/\mathbb{Z}_2$ Table \ref{tab_M2_M9Z} shows the expansions of the half-indices $\II^{N\,\mathrm{M2}}_{\mathrm{M9},\mathbb{Z}_2,\rho_{\infty}}$ for $N=1,2$ and the holonomies (\ref{rho_n}) with $n=2,4$.
By the expansion (\ref{GG_M9Zk}) they follow from the closed forms (\ref{M9Z2_closed_4}) and (\ref{M9Z2_closed_2}).
They agree with the formula (\ref{M2_refl_M9}).
We omit the factor $x_4^{\delta_{\rho_{\infty}}N}$, where the charge (\ref{delta_rho_values}) is $\delta_{\rho_{\infty}}=-\frac14$ for $n=2$ and $\frac14$ for $n=4$.
The polynomials $s_{\lambda}$ are those of Table \ref{tab_M2_Z2}.
For $n=2$ we write $\chi_{i,j}=\chi_i(\alpha)\chi_j(x_+)$ with $x_+=(y_1y_2)^{\frac12}$, and $\chi_{\mathbf{56}}$ and $\chi_{\mathbf{133}}$ are the characters of $E_7$.
For $n=4$ the characters are those of $Spin(16)/\mathbb{Z}_2$ in section \ref{sec_A_M9Zk_prop} with $\chi^{\rho_{\infty}}_{\mathbf{135}}=(\chi^{\rho_{\infty}}_{\mathbf{16}})^2-\chi^{\rho_{\infty}}_{\mathbf{120}}-1$.
For $N=2$ the terms $\mathsf{x}_4^2q^{1/2}$ and $\mathsf{x}_4^4q$ are those of two M2-branes away from $z_4=0$, as in the function (\ref{GC_Zk}).

{\renewcommand{\arraystretch}{1.0}
\setlength{\tabcolsep}{4pt}
\setlength{\LTcapwidth}{\textwidth}
\setlength{\LTpre}{6pt}\setlength{\LTpost}{-6pt}
\footnotesize
\begin{longtable}{>{\footnotesize}c>{\footnotesize\raggedright\arraybackslash}p{0.87\textwidth}}
\hline
$(n,N)$ & $x_4^{-\delta_{\rho_{\infty}}N}\,\II^{N\,\mathrm{M2}}_{\mathrm{M9},\mathbb{Z}_2,\rho_{\infty}}$ \\ \hline
\endhead
$(2,1)$ & $\chi_{2,2}\bigl(1+s_{1}q^{1/4}+s_{2}q^{1/2}+s_{3}q^{3/4}+s_{4}q+(s_{5}+\mathsf{x}_4^{2}s_{111})q^{5/4}\bigr)$ \\
 & $+\chi_{2,1}\chi_{\mathbf{56}}\bigl(\mathsf{x}_4s_{111}q+\mathsf{x}_4s_{211}q^{5/4}\bigr)+\mathcal{O}(q^{3/2})$ \\ \hline
$(2,2)$ & $\chi_{3,3}+1+(\chi_{3,3}+\chi_{3,1}+\chi_{1,3}+1)s_{1}q^{1/4}$ \\
 & $+\bigl((2\chi_{3,3}+\chi_{3,1}+\chi_{1,3}+2)s_{2}+(\chi_{3,1}+\chi_{1,3})s_{11}+\mathsf{x}_4^{2}\bigr)q^{1/2}$ \\
 & $+\bigl((2\chi_{3,3}+2\chi_{3,1}+2\chi_{1,3}+2)s_{3}+(\chi_{3,3}+\chi_{3,1}+\chi_{1,3}+1)s_{21}+\mathsf{x}_4^{2}s_{1}\bigr)q^{3/4}$ \\
 & $+\bigl((3\chi_{3,3}+2\chi_{3,1}+2\chi_{1,3}+3)s_{4}+(\chi_{3,3}+2\chi_{3,1}+2\chi_{1,3}+1)s_{31}+(\chi_{3,3}+1)s_{22}+(\chi_{3,2}+\chi_{1,2})\chi_{\mathbf{56}}\mathsf{x}_4s_{111}+\mathsf{x}_4^{2}s_{2}+\mathsf{x}_4^{4}\bigr)q$ \\
 & $+\bigl((3\chi_{3,3}+3\chi_{3,1}+3\chi_{1,3}+3)s_{5}+(2\chi_{3,3}+2\chi_{3,1}+2\chi_{1,3}+2)s_{41}+(\chi_{3,3}+\chi_{3,1}+\chi_{1,3}+1)s_{32}+2(\chi_{3,2}+\chi_{1,2})\chi_{\mathbf{56}}\mathsf{x}_4s_{211}+\mathsf{x}_4^{2}s_{3}+(\chi_{\mathbf{133}}+\chi_{3,3}+\chi_{3,1}+\chi_{1,3}+1)\mathsf{x}_4^{2}s_{111}+\mathsf{x}_4^{4}s_{1}\bigr)q^{5/4}+\mathcal{O}(q^{3/2})$ \\ \hline
$(4,1)$ & $\chi_{2}(\alpha)\,s_{111}^{1/2}q^{3/8}\bigl[\chi^{\rho_{\infty}}_{\mathbf{16}}\bigl(1+s_{1}q^{1/4}+s_{2}q^{1/2}+s_{3}q^{3/4}+s_{4}q+(s_{5}+\mathsf{x}_4^{2}s_{111})q^{5/4}\bigr)$ \\
 & $+\chi^{\rho_{\infty}}_{\mathbf{128}'}\bigl(\mathsf{x}_4s_{111}q+\mathsf{x}_4s_{211}q^{5/4}\bigr)+\mathcal{O}(q^{3/2})\bigr]$ \\ \hline
$(4,2)$ & $1+s_{1}q^{1/4}+\bigl(s_{2}+\mathsf{x}_4^{2}\bigr)q^{1/2}+\bigl(s_{3}+(\chi_{3}(\alpha)\chi^{\rho_{\infty}}_{\mathbf{135}}+\chi^{\rho_{\infty}}_{\mathbf{120}})s_{111}+\mathsf{x}_4^{2}s_{1}\bigr)q^{3/4}$ \\
 & $+\bigl(s_{4}+\bigl((\chi_{3}(\alpha)+1)(\chi^{\rho_{\infty}}_{\mathbf{135}}+\chi^{\rho_{\infty}}_{\mathbf{120}})+1\bigr)s_{211}+\chi^{\rho_{\infty}}_{\mathbf{128}}\mathsf{x}_4s_{111}+\mathsf{x}_4^{2}s_{2}+\mathsf{x}_4^{4}\bigr)q$ \\
 & $+\bigl(s_{5}+\bigl((2\chi_{3}(\alpha)+1)\chi^{\rho_{\infty}}_{\mathbf{135}}+(\chi_{3}(\alpha)+2)\chi^{\rho_{\infty}}_{\mathbf{120}}+\chi_{3}(\alpha)+1\bigr)s_{311}+(\chi^{\rho_{\infty}}_{\mathbf{135}}+\chi_{3}(\alpha)\chi^{\rho_{\infty}}_{\mathbf{120}}+1)s_{221}+\chi^{\rho_{\infty}}_{\mathbf{128}}\mathsf{x}_4s_{211}+\mathsf{x}_4^{2}s_{3}+(\chi^{\rho_{\infty}}_{\mathbf{120}}+1)\mathsf{x}_4^{2}s_{111}+\mathsf{x}_4^{4}s_{1}\bigr)q^{5/4}+\mathcal{O}(q^{3/2})$ \\* \nobreakhline
\caption{The half-indices $\II^{N\,\mathrm{M2}}_{\mathrm{M9},\mathbb{Z}_2,\rho_{\infty}}$ of $N$ M2-branes on $S^1\times HS^2/\mathbb{Z}_2$ for $N=1,2$ and the holonomies (\ref{rho_n}) with $n=2,4$ in the variables $x_a=q^{\frac14}\mathsf{x}_a$ with $q=x_1x_2x_3x_4$. The factor $x_4^{\delta_{\rho_{\infty}}N}$ is omitted.}
\label{tab_M2_M9Z}
\end{longtable}
}

For $(\mathbb{C}^2\times\mathbb{R})/\mathbb{Z}_2$, i.e.~for the M2-branes on $S^1\times\mathbb{RP}^2$, the expansions for $N\le4$ are given in \cite{Okazaki:2026gwj}.
For $(\mathbb{C}^2\times\mathbb{R})/\mathbb{Z}_4$ the index of two M2-branes is
\begin{align}
\label{X_N2}
\cI^{2\,\mathrm{M2}}_{\mathbb{Z}_4,\mathbb{Z}_2}(x_a;\alpha)&=\frac12\Bigl[\cI^{1\,\mathrm{M2}}_{\mathbb{Z}_4,\mathbb{Z}_2}(x_a;\alpha)^2+\cI^{1\,\mathrm{M2}}_{\mathbb{Z}_4,\mathbb{Z}_2}(x_a^2;\alpha^2)\Bigr]
\nonumber\\
&\quad+qx_4\Bigl[\chi_{\mathbf{3}}(\alpha)+\bigl(\chi_{\mathbf{3}}(\alpha)+1\bigr)(x_1+x_2+x_3)+\cdots\Bigr].
\end{align}
The first line is the index of the symmetric product of two copies of the theory of a single M2-brane, whose index is given by the formula (\ref{X_N1}).
The second line starts at the total degree $10$.

\subsection{Giant graviton expansions}
\label{app_tests_GG}
Table \ref{tab_tests_GG} lists the tests of the giant graviton expansions of sections \ref{sec_M2} and \ref{sec_M5}.
The total degree and the degree are those of Appendices \ref{app_tests_M2} and \ref{app_tests_M5}.
In the tests of the expansions (\ref{GG_M9Zk}) and (\ref{GG_refl}) we include the M2-branes up to the numbers $N$ of Table \ref{tab_tests_GG}.
There we compare the terms at the powers of $p_i$ to which more M2-branes do not contribute.
In the expansion (\ref{GG_refl}) these are terms with nonzero weights of $SU(k)$.

{\footnotesize
\renewcommand{\arraystretch}{1.2}
\setlength{\tabcolsep}{4pt}
\setlength{\LTcapwidth}{\textwidth}
\setlength{\LTpre}{6pt}\setlength{\LTpost}{-6pt}
\begin{longtable}{>{\raggedright\arraybackslash}p{3.3cm}|>{\raggedright\arraybackslash}p{4.4cm}|>{\raggedright\arraybackslash}p{6.5cm}}
formula & compared with & range \\ \hline
\endhead
\multicolumn{3}{l}{$\mathbb{C}^2/\mathbb{Z}_k$} \\* \nobreakhline
grand canonical index (\ref{GC_Zk}) & ADHM theory (\ref{ADHM_Zk}) & total degrees $6$ for $N\le4$ with $k=2$, $5$ for $N\le4$ with $k=3$ and for $N\le3$ with $k=4$ and $4$ for $N\le3$ with $k=5$ \\
relation (\ref{CAB_Higgs}) & functions $\mathcal{Z}(\Lambda)$ for $\mathbb{Z}_k$ and $\mathbb{Z}_{k-1}$ & orders $x_3^4$, $x_3^3$, $x_3^2$, $x_3^2$ for $k=2,\cdots,5$ \\
M5-brane expansion (\ref{GG_Zk}) & ADHM theory (\ref{ADHM_Zk}) & orders $x_3^3$, $x_3^2$, $x_3$ and total orders $3$, $3$, $2$ in $x_1$, $x_2$ for $k=2,3,4$ with $N\le3$, $3$, $2$, at least through $x_4^{10}$ \\ \hline
\multicolumn{3}{l}{M9-brane and its intersections with $\mathbb{C}^2/\mathbb{Z}_k$} \\* \nobreakhline
half-index (\ref{M9_half}) & function (\ref{Xi_M9}) with the letters (\ref{M9_letters_3}) & total degree $15$ for $N\le3$ \\
partition function (\ref{HN_M9Zk}) & index (\ref{grav_refl}) and half-index (\ref{M9_Zk_N1}) & zeroth and first orders in $u_2^m$ in the terms of section \ref{sec_A_M9Zk_prop} for all the lines of Table \ref{tab_M9Zk} with $k\le6$ \\
M2-brane expansion (\ref{GG_M9Zk}) & letters (\ref{N_4_1})--(\ref{N_0_3}), (\ref{SO4N16_PE}), (\ref{refl_M9Z3}) & degree $11$ for $N\le2$ with $k=2,3,4,6$ and for $N=3$ with $k=2,4$ \\ \hline
\multicolumn{3}{l}{$(\mathbb{C}^2\times\mathbb{R})/\mathbb{Z}_{2k}$} \\* \nobreakhline
M2-brane expansion (\ref{GG_refl}) & index (\ref{refl_SU}) and relation (\ref{refl_mk}) & degree $12$ for $k=2$ with $m=3$ and $N\le7$ and $11$ for $k=3$ with $m=3,4$ and $N\le5$ \\* \nobreakhline
\caption{The tests of the giant graviton expansions.}
\label{tab_tests_GG}
\end{longtable}
}

\subsubsection{\texorpdfstring{$\mathbb{C}^2/\mathbb{Z}_k$}{C2/Zk}}
\label{app_tests_GG_Zk}
We obtain the terms of the function (\ref{GC_Zk}) from the closed form (\ref{p3first}), from the order $x_3^2$ for $k=2$ and from the symmetry under the permutations of $x_1$, $x_2$ and $x_3$.
In all our evaluations the coefficients of the monomials $\prod_I\fq_I^{n_I}$ in the function $\mathcal{Z}(\Lambda)$ are regular at $\Lambda=0$ and vanish for $n_I>2n_{k-1}$.

\subsubsection{M9-brane}
\label{app_tests_GG_M9}
Through the order $x_3^3$ the exponent of the function (\ref{Xi_M9}) contains no terms of $\Lambda^N$ with $N\ge4$.
We have tested this for $\Lambda^4$ and $\Lambda^5$ with the half-indices of the ADHM theory for $N\le5$.

\subsubsection{Orbifolds with a reflection}
\label{app_tests_GG_refl}
For $k=2$ and $m=3$ the coefficient of $e_3(\mathbf{p})^2v^{-1}\chi_{\mathbf{2}}(\alpha)$ is the sum of the contributions $1$, $-1$, $0$ and $1$ of one, three, five and seven M2-branes.
The result $1$ agrees with the index of the M5-branes.
For $k=m=2$, which is not listed in Table \ref{tab_tests_GG}, three M2-branes give the terms $-e_3(\mathbf{p})^{\frac32}\prod_{i=1}^3(1-p_iu_2^{-2})\chi_{\mathbf{2}}(\alpha)$, which do not appear in the index of the M5-branes.
Seven M2-branes give the same terms with the opposite sign.

\bibliographystyle{utphys}
\bibliography{ref}

\end{document}